\documentclass[11pt,letterpaper]{article}
\usepackage[T1]{fontenc}
\usepackage{lmodern}
\usepackage[letterpaper,margin=0.96in,top=0.89in,bottom=0.98in,headheight=14pt,headsep=14pt,footskip=26pt]{geometry}
\usepackage{microtype,graphicx,booktabs}
\usepackage{amsmath,amssymb,mathtools,amsthm}
\usepackage{xcolor}
\definecolor{linkblue}{HTML}{154E63}
\definecolor{ink}{HTML}{203E4D}
\usepackage[round,authoryear,sort]{natbib}
\usepackage{xurl}
\usepackage{fancyhdr,tikz}
\usetikzlibrary{plotmarks}
\usepackage[colorlinks=true,linkcolor=linkblue,citecolor=linkblue,urlcolor=linkblue,bookmarksnumbered=true,hypertexnames=false]{hyperref}
\usepackage[capitalize,noabbrev]{cleveref}
\hypersetup{pdftitle={Excluding One Model Update Can Require More Timeout Rules},pdfauthor={Zi Ye},pdfsubject={Support, precision and stability for timeout policies and model releases},pdfkeywords={robust decision making, model updates, sparse strategies, timeout policies}}
\providecommand{\doi}[1]{\href{https://doi.org/#1}{doi:\nolinkurl{#1}}}
\theoremstyle{plain}
\newtheorem{theorem}{Theorem}
\newtheorem{proposition}[theorem]{Proposition}
\newtheorem{lemma}[theorem]{Lemma}
\newtheorem{corollary}[theorem]{Corollary}
\theoremstyle{definition}
\newtheorem{example}[theorem]{Example}
\crefname{example}{Example}{Examples}
\Crefname{example}{Example}{Examples}
\crefname{corollary}{Corollary}{Corollaries}
\Crefname{corollary}{Corollary}{Corollaries}
\crefname{lemma}{Lemma}{Lemmas}
\Crefname{lemma}{Lemma}{Lemmas}
\crefname{proposition}{Proposition}{Propositions}
\Crefname{proposition}{Proposition}{Propositions}
\newcommand{\ind}{\mathbf{1}}

\DeclareMathOperator{\supp}{supp}
\newcommand{\model}[1]{\textsf{#1}}
\newcommand{\Z}{\mathbb Z}

\newcommand{\ee}{\mathbb E}

\definecolor{teal}{RGB}{0,103,108}
\definecolor{warm}{RGB}{166,69,19}
\definecolor{gridgray}{RGB}{198,207,216}
\begin{document}
\thispagestyle{plain}
\begin{center}
{\fontsize{19}{23}\selectfont\bfseries\color{ink}Excluding One Model Update\\[2pt] Can Require More Timeout Rules\par}
\vspace{12pt}
{\large Zi Ye}\par
\vspace{3pt}
{\small Shanghai Advanced Institute of Finance, Shanghai Jiao Tong University}\par
\end{center}
\vspace{2pt}
\begin{abstract}
An agent must decide whether to submit a draft or wait for a review that may arrive too late. It commits to a lottery over stopping rules before learning how the reviewer will change. When at most $k$ review errors can be fixed, four rules on two ordered lists suffice for the best guarantee relative to the better endpoint. Excluding one possible placement of fixes can raise the minimum from four to $2k+2$ for every $k\ge6$. If every review is timely, the new maximum after a four-rule start is only $k+O(1)$. We quantify the loss from a rule limit and give a polynomial algorithm with one group cap. A second nested cap can make even the existence of a win NP-complete.

A second constraint is how finely the agent can randomize. Even when every old lottery remains feasible, exact reoptimization on successively finer grids can force repeated losses on the same update. We characterize the least asymptotic cost of avoiding these losses in any finite rational game. For two timeout rules we compute when one pair can remain in use forever. In a fixes-only audit of recorded calls, a single rule was optimal at $99.56\%$ of 15,306,600 unevenly weighted budget points. We therefore also study an implementation in which both versions must serve. For integer replicas we give sharp bounds on the cost of fixing a candidate and a percentage before capacity changes. In a prospective test on a local service over 16 hours, fixing the candidate with the best continuous mixture increased the mean largest class recall drop from 3.04 to 3.88 percentage points. With three prescribed stages, planning reduced the drop from 6.31 to 4.88 points. Keeping the initial winner gave 4.86.
\end{abstract}
\begin{center}\small
\hyperref[app:match]{One exclusion}\quad$\cdot$\quad
\hyperref[sec:prices]{Rule budgets}\quad$\cdot$\quad
\hyperref[sec:bridge]{Probability precision}\quad$\cdot$\quad
\hyperref[rrsec:service]{Release decisions}\quad$\cdot$\quad
\hyperref[rrapp:probe]{Single-rule audit}
\end{center}

\section{Introduction}
A quiz agent has a draft answer and a few seconds to spare. A second model might catch an error, but another player could answer first. The agent can submit now, wait, or stop at a timer or a confidence threshold. When the reviewer improves, waiting becomes a stronger benchmark. The location of its improvements matters. On one recorded table, three targeted fixes erase a timer's lead, whereas a random order of fixes takes a median of 128.

Suppose an agent must commit before learning which fixes arrive. It can draw a rule privately from a lottery. The \emph{support} is the set of distinct behaviors with positive probability. Maintaining six behaviors calls for six specified rules, even though any particular request uses only one. Two different design questions follow. How many behaviors does optimality require? If the implementation can maintain only two, what does it lose?

\paragraph{One exclusion.}
Keep all requests, scores, timings and rules fixed. With six possible fixes, a table of 35 requests needs four rules to attain the best guarantee. If one particular placement of the six fixes is impossible, twelve rules become necessary. Another table needs four and then fourteen. The penalty for a wrong answer differs between examples but stays fixed within each comparison. With a half-point penalty the sharp maximum after a four-rule start is eleven at this budget. A 27-request example reaches eleven for an increase of only $1/72$ of a point. Two rules already beat both endpoints there.

\paragraph{What if every review arrives on time?}
For a four-rule start the worst possible size after one exclusion drops to $k+O(1)$. We prove an upper bound of $k+5$ and construct tables with at most $2k+1$ requests on which every improvement requires at least $k-4$ rules (\cref{th:integer}). If we relax the four-rule requirement, even an all-timely table can go from one to $2k$ (\cref{th:single}). \Cref{th:latecount} quantifies the effect of late reviews. At the half-point penalty a single late review changes the worst case from $k+O(1)$ to $3k/2+O(1)$, even with both guarantees positive. On a fixed set of 23 requests, changing one deadline to a tie, with all answers, service times and decisions unchanged, changes the two minimum supports from $(2,2)$ to $(4,11)$ (\cref{fig:latecount}).

\paragraph{What does exact optimality buy?}
In one example the agent needs 147 rules to do any better than four. The gain on the whole table is only $1/384{,}280$ of a point. With a rule limit $r\ge2$, put $s=\min\{r,2k+2\}$. For reduced rational penalty $a/b$ put $M=a+b$. At the same limit before and after exclusion, the smallest positive total gain in correction units has order $1/(M^2 k^2s)$ and the largest number of equal sampling slots needed for an optimal lottery has order $Mks$ (\cref{th:smallest}).

\paragraph{From one exclusion to support budgets.}
Excluding a particular $k$-set amounts to allowing at most $k-1$ fixes within that set. More generally we can cap the number of fixes in any designated group. We prove that on two ordered lists the two prices of these budgets arrange the supported rules along a path. This gives an exact algorithm with the number of allowed rules as part of the input. A second nested group cap, or a third order under a pooled budget, suffices for hardness (\cref{th:boundary}). The hard instances allow every review to arrive on time.

\paragraph{Winning versus optimizing.}
When waiting starts at least as good as submission, limiting the policy to $r\ge2$ rules after one exclusion costs at most $1/(r+1)$ of a correction. Counting errors and other rows also gives the sharp loss per request (\cref{th:onemean}). Allowing either initial leader gives a sharp total bound of $1/r$ for $r\ge4$ and worst mean loss asymptotic to $4/(5r^2)$, both in correction units (\cref{th:exacttotal,th:bothmean}). For a general group cap with waiting initially ahead or tied, we reduce the worst loss curves to weighted staircases (\cref{th:ladder}). On all-timely tables, if at most $\ell$ of $k$ fixes may be in the group, a win whenever possible needs at most $2(\ell+1)$ rules. Exact optimality can require $2k$. Both bounds are attained on the same table for every $1\le\ell<k$. With late reviews the bounds depend on score spacing. At any support limit, the exact worst loss is the largest of at most six explicit numbers. Odd and even limits can have different worst cases.

\paragraph{What confidence resolution changes.}
Exact empirical calibration limits the number of distinct gates. For one exclusion it changes the worst mean loss to $3\sqrt{6}/(\pi r^{5/2})$ corrections asymptotically. Any strictly positive tolerance, even one vanishing with $r$, can restore the unrestricted leading term. The ratio of tolerance to spacing limits how many scores can share an empirical frequency (\cref{cor:calibrated-loss,th:resolution}). As tolerance vanishes and $r$ times the spacing converges in $(0,2)$, overlap between different frequencies changes the leading loss exactly above $6/\pi^2$ (\cref{th:packing,th:onset}). At spacing $\rho/r$ with fixed $0<\rho<2$, the leading loss jumps each time the tolerance reaches another multiple of half a spacing (\cref{cor:pack-jumps}). At full spacing, the loss depends on the denominators of the forced grid and on whether reviews may be late (\cref{app:endgrid}). On the exactly calibrated grid $0,1/m,\ldots,1$, one exclusion can raise the minimum support from three to the maximum $2m+2$ while both values are positive and every review is timely (\cref{th:gridwin}). Merging just two adjacent levels can raise the minimum winning support from one to $2k$, even with exact calibration on both menus (\cref{th:merge}).

\paragraph{A few changes, many rules.}
A better reviewer may also break answers it used to get right. Consider updates that change at most three answers and always improve the number correct by one. Ruling out a single placement can raise the number of rules needed from one to an arbitrarily large number (\cref{th:moves}). When both the draft and the review start with the same pattern of right and wrong answers, exchanging one correct and one incorrect review leads to a linear-time calculation of both the number of rules and the margin. With more general counts, only the extreme attainable net changes matter under interval restrictions (\cref{th:window}). Counting just one subgroup of fixes as well as both totals can make the problem hard even when every replacement improves accuracy (\cref{th:knownhard}).

\paragraph{Evidence and scope.}
On 3,813 recorded requests a win required six rules and was worth a quarter of a point. In another panel merging confidence levels cut the optimal gain from nine points to $3/14$ and raised the minimum winning support from one to seven. Given the final number of correct reviews, one of two rules selected without review grades attains the optimum in all 864 comparisons. On different questions, changing the calibration objective can reverse the mean tradeoff between worst and measured replacements (\cref{sec:transfer,app:objective}). The largest three gains on recorded replacements account for half the improvement on the main panel. On 1,686 further requests with choices frozen in advance, the same three triples account for $58.4\%$ of the net gain at the measured replacement times. A test of forecasts made before calling one reviewer fails on the number of new errors in all 30 triples (\cref{app:prospect}).

\paragraph{The second resource.}
Support controls how many behaviors to maintain. Precision controls how much traffic each behavior can receive. The two constraints interact. A pair of rules can be satisfactory with one mixture and harmful with another. \Cref{sec:bridge} asks what happens as the number of private random bits increases while the number of rules stays fixed. The payoffs remain exactly the same throughout this comparison. We distinguish the cost of long-run stability from the cost of planning one transition.

\paragraph{How to read the results.}
For the original exclusion question, start with the decision model below and the sharp examples in \cref{app:match,app:fixedgrid}. For probability precision, the example in \cref{rrfig:roll} and the criterion in \cref{rrth:price} need only finite games. \Cref{rrsec:game} specializes the criterion to timed answers. For a release decision with two live versions, \cref{rrsec:canary,rrsec:service} give the bounds and measurements. The two experiments have different units. A correction is a change in a scored answer. A percentage point in the release experiment refers to recall on an observed class.

\paragraph{Relation to the first version.}
The \href{https://arxiv.org/abs/2612.44137v1}{first version} gave the single-exclusion results, score-dependent bounds, multiple-exclusion examples and the original audit. This revision retains those results and adds the support-constrained algorithms, complexity boundary, sharp group-budget analysis, bounds on the role of late reviews, score resolution results and two-sided update model. The empirical additions analyze archived calls and new questions with a held-back reviewer. This revision also studies stability under probability constraints and its implications for model releases. The sharp finite half-point bound after a four-rule start still uses exact computations for small budgets.
\begin{figure*}[t]
\centering
\includegraphics[width=\linewidth]{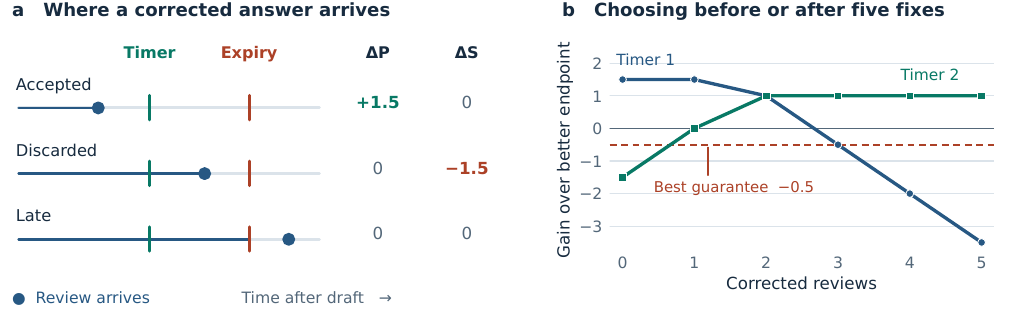}
\caption{The value of a fix depends on its arrival. (a) Changes in the policy's gains over submitting the draft ($\Delta P$) and waiting ($\Delta S$), for one correction at fixed times with $c=0.5$. A late correction has no effect and is excluded from the budget. (b) On the seven requests of \cref{ex:seven}, the better timer always beats both endpoints by at least one point. The dashed line gives the best advance guarantee against all placements and budgets up to five.}
\label{fig:when}
\end{figure*}

\section{Two decisions about an update}
\label{sec:setup}

Consider a fixed table of $N$ requests, each with an external deadline. At the instant the draft is ready, let $e_i$ be the time left. We omit drafts with $e_i\leq0$ from sums and retain the original denominator $N$ when reporting means. The draft is worth $b_i\in\{1,-c\}$, with $c\geq0$ and $h=1+c$. The reviewer takes $d_i>0$ and returns an answer worth $w_i\in\{1,-c\}$. The agent knows neither the remaining time nor a future return. The evaluator can observe both after execution. A late answer earns zero.

A rule $j$ chooses a time $t_{ji}\in[0,\infty]$ from information available with the draft. It uses the reviewer if the reply has arrived at the cap. If still waiting it submits the draft. Ties with the external deadline lose. Set
\begin{align}
 T_i&=\min(d_i,e_i),&
 J_i&=w_i\ind\{d_i<e_i\}-b_i. \label{eq:jump}
\end{align}
The score on a timely draft (\cref{fig:when}) is $b_i+J_i\ind\{T_i\leq t_{ji}\}$. This also handles a wrong draft whose penalty disappears when a deadline is missed. The rule switches without delay at its cap. The evaluator retains both potential outcomes even when the rule would stop early.

The menus used here include both endpoints, immediate submission ($t=0$) and waiting after the draft ($t=\infty$). Launching the reviewer directly from time zero is an additional empirical baseline. Let
\begin{align*}
 P_j&=\sum_i J_i\ind\{T_i\le t_{ji}\},\\
 S_j&=-\sum_i J_i\ind\{T_i>t_{ji}\}
\end{align*}
be the two gains. The difference $P_j-S_j=\Delta=\sum_iJ_i$ is the same for every rule. Thus the best gain over the better endpoint is $\min(\max_j P_j,\max_j S_j)$.

A chain is a family ordered by $t_{ji}\le t_{\ell i}$ on every request. Constant caps form one chain. Sending now at confidence at least a threshold and otherwise waiting gives another. We consider finite menus. We identify cutoffs inducing the same indicators $\ind\{T_i\le t_{ji}\}$ on all timely drafts. In particular all real timer and confidence cutoffs give only finitely many distinct behaviors on a fixed table. A shared behavior can be assigned to either list.

\paragraph{Uncertainty.}
Let $E=\{i:d_i<e_i,\ w_i=-c\}$ be the timely reviewer errors, with a wrong answer worth zero if $c=0$. An update $H\subseteq E$ replaces precisely the reviews in $H$ by correct answers. Timings, drafts, confidences and the menu stay fixed. The \emph{pooled} family allows every such $H$ with $|H|\le k$, including no change. We take integer $0\le k\le |E|$, truncating larger budgets. An exclusion removes exactly one named nonempty set $D$ from this family. All other sets, including proper subsets of $D$, remain possible.

For a stated family of updates write $g_j(H)$ for the total gain of rule $j$ over the better endpoint on the updated table. We compare
\begin{align}
 V_k&=\min_{H}\max_j g_j(H),&
 C_k&=\max_\pi\min_{H}\sum_j\pi_j g_j(H), \label{eq:game}
\end{align}
where $\pi$ is a probability vector. $V_k$ allows reselection after the update. $C_k$ commits in advance. The update may depend on the distribution but cannot see its private draw. The guarantee is in expectation over private randomization. The same distribution applies to the whole table, so independent draws per request give the same expected total as one draw for the table. The benchmark may depend on $H$ but never on the draw. By \emph{minimum support} we mean the smallest $|\supp(\pi)|$ among lotteries attaining $C_k$. A \emph{win} is a strictly positive guarantee. An \emph{improvement} is a strict increase over the previous optimum, whatever its sign.

\begin{example}[Every update admits a win, yet no commitment does]\label[example]{ex:seven}
One review corrects a draft at time 1. At time 2, two reviews spoil correct drafts and three leave wrong drafts wrong. These six requests expire at 4. One more correct draft gets a correct review at 4 but expires at 3. There are five review errors. After $r$ fixes, gains $(P,S)$ at times 1 and 2 are
\[
 (h,1+2h-rh),\qquad (-h+rh,1).
\]
For $r\le2$ the first timer gains at least one point over both endpoints. For $r\ge2$ the second does. Yet $C_5=(2-3h)/5<0$, including when $c=0$.
Indeed, for times $0,1,2,\infty$ the original $P$ is $(0,h,-h,-1-h)$ and the fully corrected $S'$ is $(1-4h,1-3h,1,0)$. The four entries of $(3P+2S')/5$ are at most $(2-3h)/5$. Mixing time 1 with probability $(1+h)/(5h)$ and time 2 otherwise attains the bound. No other time gives a different behavior.
\end{example}

\section{Committing to a timeout}
\label{sec:commit}

Write $L_j=\{i\in E:t_{ji}<d_i\}$.
These are precisely the timely reviewer mistakes discarded by rule $j$. A correction cannot decrease $P_j$ and decreases $S_j$ by $h$ exactly on $L_j$. More explicitly, waiting gains $h|H|$ and rule $j$ gains $h(|H|-|L_j\cap H|)$ relative to their own starting scores. Thus
\begin{equation}\label{eq:physical}
 g_j(H)= S_j-h|L_j\cap H|+\min\{0,\Delta+h|H|\}.
\end{equation}
For a mixture, let $a_i=\sum_j\pi_j\ind\{i\in L_j\}$ and let $H_k(a)$ sum its largest $k$ entries, padding with zeros if necessary.

\begin{lemma}[Value of a commitment]\label[lemma]{lem:budget}
Under at most $k$ favorable edits the worst-case gain is
\begin{equation}\label{eq:worst}
 G_k(\pi)=\min\{P^\top\pi,\ S^\top\pi-hH_k(a)\}.
\end{equation}
\end{lemma}
\begin{proof}
The minimum over updates commutes with choosing the smaller of the two gains. No change minimizes the first gain. On the second, fixing the $k$ errors with greatest discarded probability is optimal.
\end{proof}

While \cref{eq:worst} uses standard budgeted uncertainty \citep{bs}, the structure of the policies determines how complex a deployment needs to be. Call $H_k(a)$ the \emph{hit mass}. An \emph{elementary choice} is one rule or an equal mixture of two rules from different chains.

\begin{theorem}[Sharp support bound]\label[theorem]{th:four}
On two chains any policy can be decomposed into elementary choices preserving its hit mass on average. An optimal commitment mixes at most two such choices. Four rules can be necessary. If $\Delta\ge0$, one elementary choice suffices.
\end{theorem}

\paragraph{Algorithm.}
For each elementary choice $r$ compute the point
\[
 (u_r,v_r)=(P^\top r,\ S^\top r-hH_k(a(r))).
\]
A single rule has hit mass $\min(k,|L_j|)$. For a fair pair $j,\ell$ the mass is
\begin{equation}\label{eq:pair}
 \min\left\{k,\ \frac{k+|L_j\cap L_\ell|}{2},\
              \frac{|L_j|+|L_\ell|}{2}\right\}.
\end{equation}
The only exposures are $1,1/2,0$. Take the convex hull of the points and maximize the smaller coordinate. One vertex or an edge crossing the diagonal attains the optimum. Deploy the corresponding one or two choices. Given the ordered lists, gains and membership ranks, all intersections can be counted by a two-dimensional cumulative sum. For chain sizes $K_1,K_2$, setting $D=K_1+K_2+K_1K_2$, this costs $O(N+D\log D)$ including the hull.

\begin{proof}
We prove a stronger fact. For \emph{every} policy $\pi$, its hit mass equals the least average hit mass of elementary choices that reproduce $\pi$. Convexity gives one inequality. For equality, use the usual tail-sum formula \citep{bs,ru}
\[
 H_k(a)=\min_{0\le z\le1}\left[kz+\sum_i (a_i-z)_+\right].
\]
Sorting proves the formula, including ties. Fix a minimizer $z$.

Write $A,B$ for the chain masses. Put the first chain's shares consecutively rightwards from 0, the second's leftwards from $z$, each in order of increasing patience. The strips $[0,A]$ and $[z-B,z]$ cover $[0,z]$ since $A+B=1$. The shares discarding error $i$ form the intervals $[0,u_i]$ and $[z-v_i,z]$ up to endpoints, where $a_i=u_i+v_i$. Thus $(a_i-z)_+$ equals their overlap length plus their total length outside $[0,z]$.

Cut both strips at all boundaries. A single layer represents one rule. Where both are present, use a fair pair with twice the length as weight. This keeps every rule's share. Outside $[0,z]$ the formula charges $|L_j|$ per unit length. Inside it charges $k$ for one layer or $k+|L_j\cap L_\ell|$ for two. Each charge covers the corresponding elementary hit mass with its weight, by \cref{eq:pair}. Zero-length pieces need no mass. If a chain has zero mass the same argument uses only single layers. Thus the average cannot exceed $H_k(a)$, proving equality.

Both linear gains are preserved, so the true gain pair lies on or in the hull. Conversely any hull point is guaranteed by mixing its choices, by convexity. If $\Delta\ge0$, waiting binds and one vertex suffices. The four-rule necessity is proved in \cref{app:sharp}. The two comparisons are essential to this count.
\end{proof}
\section{Excluding one update}\label{sec:single}
\subsection{Why many rules can be necessary}
Call an initially correct draft overturned by a timely wrong review a \emph{spoil}. To beat waiting when every return is timely, the reviewer must leave some spoil uncorrected. Suppose we learn precisely this necessary condition.

\begin{theorem}[Excluding a single update]\label[theorem]{th:single}
For every $k\ge1$ there are $3k+1$ requests with timely reviews and all timer and gate cutoffs available. With up to $k$ corrections waiting itself is optimal. Excluding just the set of all $k$ spoils makes a strict win possible. Every winning lottery uses at least $2k$ rules. Equal weights uniquely attain the best gain $h/(2k)$ over distinct behaviors.
\end{theorem}

\begin{proof}
A row $(i,j)$ uses the draft on the first $i$ of $k$ interior timers and first $j$ of $k$ interior gates. Take duration $i+1/2$, deadline $k+1$ and confidence increasing strictly in $j=0,\ldots,k$. Include
\begin{itemize}
\item one spoil at $(i,k+1-i)$ for $1\le i\le k$,
\item two wrong answers on one row $(i,k-i)$ for each $0\le i\le k$,
\item $k$ wrong drafts repaired at $(0,0)$.
\end{itemize}
The endpoints tie initially. Fixing all spoils leaves no opportunity. Neither endpoint can improve a positive guarantee, so consider interior mixtures. Let $u_i,v_i$ be draft probabilities on the first two families. The updater can fix all but one spoil and any one double error. This bounds the normalized gain by $\min u_i-\max v_i$. The differences
\[
              u_i-v_{i-1},\quad u_i-v_i
\]
are the weights on timer $i$ and gate $k+1-i$. All must be positive. Uniform mixing gives $u_i=(k+1)/(2k)$ and $v_i=1/2$. The indicated updates are then worst, achieving the bound. Each of the $2k$ weights must reach its average to attain equality.
\end{proof}

\begin{figure*}[tbp]
\centering
\includegraphics[width=\linewidth]{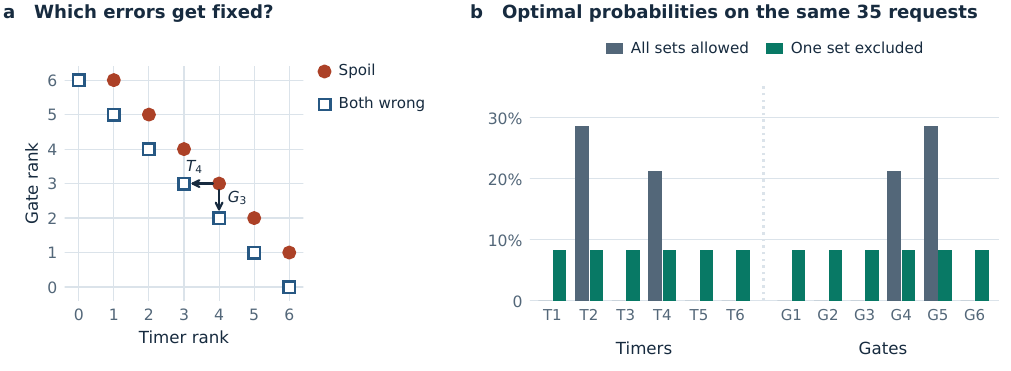}
\caption{One table with $k=6$. (a) A cell's ranks count how many timers and gates use the draft. The six red circles form the excluded set. Replacing the central red circle with either neighboring square isolates the mass on $T_4$ or $G_3$. (b) With the late returns of \cref{th:literal}, exactly four actions are optimal together before deletion. Afterwards each of twelve is indispensable for a win. The 22 noneditable requests are omitted from (a).}
\label{fig:exclusion}
\end{figure*}

\subsection{Starting from four on the same table}

With all reviews timely a four-rule start changes the worst possible leading term from $2k$ to $k$ (\cref{th:integer}). In \cref{th:single} the minimum support starts at \emph{one}, even though four can be needed on other pooled tables. We now attain both sides on a single instance. In each comparison only the admissible updates change. In particular, the penalty stays fixed across the two games, though it may depend on $k$ across tables.

\begin{theorem}[One exclusion, sharp upper bound]\label[theorem]{th:literal}
For two chains with up to $k\ge1$ fixes, exclude one nonempty set and keep the empty update. The minimum supports obey the following bounds.
\begin{enumerate}
\item At most $2k+2$ rules suffice for optimality, or $2k$ if $\Delta\ge0$ or all calls finish on time. The general bound is sharp for each $k\ge2$. For $k=1$ the sharp bound is three.
\item On at most $6k$ requests the minimum can change from four to $2k$ for each $k\ge4$. On $O(k)$ requests it can change from four to $2k+2$ for each $k\ge6$. In both families the optima before and after exclusion are unique on distinct behaviors, and the new support is required even for a win.
\item At $c=1/2$, the sharp maximum of the new minimum optimal support is $2k+1$ for every $k$. Given initial minimum support four, the sharp bound is $2k-1$ for $k\ge4$. Attaining any strict improvement on a positive old optimum can require all $2k-1$ rules. At $k=2,3$ the sharp bounds given the same start are four and six, respectively.
\end{enumerate}
\end{theorem}

\begin{proof}[Proof of the general upper bound]
The draft bound in \cref{eq:worst} stays unchanged. A nonmaximal deletion cannot reduce the worst waiting charge because all exposures are nonnegative. For a deleted $k$-set $D$ let $b$ be its smallest exposure and $z$ the largest exposure outside, including a zero dummy. The reduction in charge is exactly $(b-z)_+$. If $b>z$, a worst remaining update drops a least exposed member and inserts a most exposed outsider. Otherwise an equally good update remains available to the adversary.

If the optimum improves, every new optimizer has $b>z$. Write $x$ for the lottery. In this region use variables $b,z$ with lower bounds $a_i\ge b$ on $D$, upper bounds $a_i\le z$ outside, and $b\ge z$. Maximize $g$ subject to the probability simplex and
\begin{align*}
 g&\le P^\top x,\\
 g&\le S^\top x-h\Big(\sum_{i\in D}a_i-b+z\Big).
\end{align*}
For any $x$ in this region the best choice uses the actual extremes. At an optimal vertex restrict to the $r=r_1+r_2$ positive weights on the two lists. There are $r+3$ variables and at most three independent tight equations besides the exposure comparisons. We need at least $r$ distinct tight comparisons. At most $k$ come from $D$.

Each exposure is a sum of two prefix masses. At the common value $z$, a prefix of one list can match only one prefix of the other because positive weights give strictly increasing prefix sums. Thus
\[
r\le k+\min(r_1+1,r_2+1)\le k+1+r/2.
\]
This gives $2k+2$. If waiting initially wins weakly, the first bound on $g$ drops out and we need one more comparison, giving $2k$. If the value stays unchanged, the pooled optimizer remains available. The small-budget and integral-score refinements are proved in \cref{app:match}. Sharpness without a specified starting support is proved in \cref{app:saturation,app:fixedgrid}. For the fixed penalty with a four-rule start see \cref{sec:dozen,app:frontier,app:obstruction,app:equal,app:finite}.
\end{proof}

\paragraph{How many late reviews does the jump require?}
At $c=1/2$, let $L$ bound the number of late reviews and require an initial minimum of four. By \cref{th:integer,th:latecount} the largest minimum after exclusion, up to a bounded additive error, is
\[
             \begin{cases}
                 k & L=0,\\
                 3k/2 & 1\le L\le 5k/8,\\
                 (2k+4L)/3 & 5k/8<L<k,\\
                 2k & L\ge k .
             \end{cases}
\]
A single late review changes the possible score differences between the two pairs in the original optimum. Reaching the upper plateau requires late reviews in many of the steps between consecutive rules in the new optimum. At $c=2$, the score grid is the same but the transition points double to $5k/4$ and $2k$. \Cref{th:latecount} gives the leading term at every fixed penalty. \Cref{fig:latecount} illustrates both the worst case and a single-deadline comparison. The latter adds seven rules for a gain of $1/90$ of a point.

\paragraph{How small can a strict improvement be?}
On 228 requests with $k=100$ and one late review at $c=1/2$, the minimum changes from four to 147. Every improvement on the old value requires at least 147 rules. The full gain is $1/384{,}280$ of a point. More generally, at any fixed rational penalty, the smallest strict improvement in total correction units has order $k^{-3}$. The largest required common denominator for an optimal lottery has order $k^2$. Both rates hold even if we require all reviews to arrive on time. With unrestricted late reviews and an irrational penalty, neither quantity admits the corresponding bound in terms of $k$ alone (\cref{th:smallest}).

\paragraph{How the lower bound works.}
Use the same error cells as in \cref{th:single}. Write $d_j$ for the number of spoils on which rule $j$ uses the draft. The first construction adds late calls so that, in units $h$, each interior action has starting gain over waiting
\[
 s_j=d_j-\varepsilon(d_j-I_j),\qquad
 \varepsilon=1/(4k^2).
\]
Here $I_j$ selects exactly $T_2,G_{k-1},T_4,G_{k-2}$. The penalty $(1+\varepsilon)/(2-\varepsilon)$ allows a late row with a correct draft and two with wrong drafts to contribute $-\varepsilon$ together. Late reviews cannot be corrected for credit. They adjust the scores while leaving the set of eligible errors intact.

In the pooled game put weights $\varepsilon$ and $1-\varepsilon$ on the draft comparison and the waiting comparison after fixing $D$. Only the four selected rules maximize this upper bound. Ties in the ranking of the two kinds of errors force equal shares within each of two pairs. Balancing the endpoint gains fixes a unique positive mass on each pair. After deleting $D$, every neighboring swap in \cref{fig:exclusion} bounds the gain by the same nonpositive linear term plus one rule's probability. A win requires all rules. Uniform mixing uniquely maximizes this bound (\cref{app:literal}).

Two more rules become possible when both payoff constraints bind and both prefix lists use one more level. We give the full construction and a linear-size implementation in \cref{app:saturation,app:compact}. The top row of \cref{tab:frontier} illustrates why these constructions cannot be inferred by juxtaposing separate worst cases. We can also shift the interior scores while keeping the endpoints fixed. Then both optima are positive and their supports stay the same, though four rules already win.

\begin{table}[t]
\caption{Five distinct games at $k=6$. Each row compares exactly the same requests before and after deleting one set. Values are total gains divided by $h$. The first three require all the new rules for a strict win.}
\label{tab:frontier}
\centering\small
\begin{tabular}{@{}lrrcc@{}}
\toprule
Case & Rows & Rules & Before & After\\
\midrule
All timely & 19 & $1\to12$ & $0$ & $1/12$\\
$c=145/287$ & 35 & $4\to12$ & $-247/15552$ & $53/864$\\
$c=24/89$ & 990 & $4\to14$ & $-112/12769$ & $1/12769$\\
Fixed $c=1/2$ & 23 & $2\to13$ & $1/6$ & $13/63$\\
Fixed, four first & 27 & $4\to11$ & $1/18$ & $7/108$\\
\bottomrule
\end{tabular}
\end{table}

\paragraph{Why the penalty matters.}
With no late returns, all $s_j$ are integers. On a minimal optimal support two rules in the same list must have score difference strictly between zero and $k$, since otherwise one dominates the other. Each list contributes at most $k$. At $c=1/2$ late returns allow thirds. At saturation the two tight matchings form paths, and positivity of the dual prices forces at least $k$ units on a price scale with less than three available. A separate divisibility condition handles $k=2$. We give the proof and examples for every budget in \cref{app:fixedgrid}. Even $2k+1$ cannot be needed from a four-rule start. At that size the price equations force two overlapping pairs that suffice before deletion, or prevent the two distinct active pairs needed to start at four. \Cref{th:incompatible} gives the argument. Ruling out $2k$ as well for $k\ge4$ requires treating tied optima and an inside row whose exposure is strictly above the others (\cref{th:equal}). The two refinements use exact finite calculations for small budgets. The next construction attains $2k-1$. The penalties in the literal four-rule jumps vary with $k$. Simply substituting $1/2$ in the first one cancels every late triple. The minimum then changes from \emph{one} to $2k$.

\paragraph{An attaining family at the experimental score.}
Take $k$ timers and $k-1$ gates. Place double errors along $i+j=k-1$. Put spoils at $(i,k-i)$ for $2\le i\le k$ and one extra spoil at $(k,k-2)$. With a few late returns the initial half-point gains become $2d_j$ plus a common constant and an adjustment of $+1$ on gates, $-1$ on timer two and zero elsewhere. At waiting price two, the only active pair with charge below the balance target is $(T_1,G_{k-1})$. No active pair above it shares either action. This forces four rules initially. After deletion, the last spoil is more exposed than all others. The other spoils and the double errors each tie within their own type. Differencing the ties forces every weight except the first timer and last gate to have the same positive mass. The remaining two masses are equal and much larger. For any support limit from four through $2k-2$ the new value stays exactly at the old optimum. Only the final rule gives a gain, of order $1/k^2$ per request (\cref{th:frontier}).

For $k=6$, give $T_1,G_5$ probability $1/4$ each and each of the other nine rules $1/18$. This raises the guarantee on 27 requests from $1/12$ to $7/72$ of a point. Two or three rules already win $1/18$ of a point, while even the best ten-rule policy can only match the old score. With just two edits, the direction can reverse. On a single ten-request table three different exclusions leave the minimum at four, reduce it to three, or reduce it to two (\cref{app:obstruction}).

\subsection{Twelve requests at the experimental penalty}\label{sec:dozen}

The four-to-$(2k-1)$ formula has an exception at $k=3$. With the same half-point penalty we can attain $2k=6$ from a four-rule start. Both guarantees are positive. It is useful to see all twelve requests because one of the excluded errors has a strictly greater exposure than the others at the new optimum.

\begin{center}
\small
\begin{tabular}{@{}ll@{}}
\toprule
Outcome & Cells, one request each\\
\midrule
Spoils $D$ & $(1,3),(2,2),(2,3)$\\
Double errors $U$ & $(0,3),(1,2),(2,1),(3,0)$\\
Timely repair & $(0,0)$\\
Late, right draft & $(3,1)$\\
Late, wrong draft & $(1,1),(1,3),(0,0)$\\
\bottomrule
\end{tabular}
\end{center}
Use the same rank convention with three rules per list. On late requests the first rank is determined by expiry. In order $T_1,T_2,T_3,G_1,G_2,G_3$, the gains over waiting in half-points are
\[
                     (9,8,2,9,8,5).
\]
The draft leads waiting by five half-points. One fix is worth three. The optimal policies before and after deleting $D$ are
\[
 \tfrac1{12}(0,1,5,5,1,0),\qquad
 \tfrac1{18}(1,1,7,7,1,1).
\]
They guarantee $11/24$ and $17/36$ \emph{points}, respectively. We give matching certificates in the order $D,U$ above. Mix the waiting comparison with probability $q$ and the unedited draft comparison otherwise. The conditional correction probabilities given waiting are
\begin{align*}
 q=5/6&:\quad (6,20,20,1,3,8,2)/20,\\
 q=8/9&:\quad (2,14,16,3,4,6,3)/16 .
\end{align*}
The first always fixes the second and third spoils and draws the last correction from the remaining entries. The second fixes the third spoil, draws one of the first two and then one double error. Both obey their budgets. Multiplication gives the stated upper bounds with equality only on actions used. Direct substitution gives matching lower bounds.

To see why the support is forced, equality requires the exposures of the four double errors to tie, since a positive amount can move between any two of them. Thus timer and gate weights mirror each other and each list has mass $1/2$. Write $a,b$ for the first two timer masses. The spoil exposures are $1/2+a,1/2+b,1/2+a+b$. In the first game $a=0$ by the strict upper bound on $T_1$. Equating the two comparisons gives $3/2+2b=5/3$. In the second game $a=b$ since the first two spoils interchange, giving $3/2+3a=5/3$. This fixes both optima. The gain from two more rules is just $1/72$ of a point over the entire table.

\subsection{Several exclusions and approximate optimality}
\paragraph{Several exclusions.}
Join two forbidden $k$-sets if they differ by one exchange. Suppose each connected component has at most $l$ vertices and every smaller update is allowed. For $k\ge2$ the sharp worst minimum support is
\[
 \begin{cases}
    2k+2,& l=1,2,\\
    2k+2l,& l\ge3.
 \end{cases}
\]
Both bounds drop by two if $\Delta\ge0$. The penalty may vary across examples. Sets charging more than the worst allowed update must lie in the same component, since greedy exchanges towards any fixed top set preserve this strict inequality. Only that component can matter at the lottery in question. In \cref{th:components} we count tight comparisons on its union and construct an attaining family sharing $k-1$ common edits. In particular, even exponentially many pairwise nonadjacent exclusions obey the single-deletion bound.

\paragraph{The price of using fewer rules.}
For a single deletion, the worst mean loss at support limit $m\ge4$ is $\Theta(h/m^2)$, or $\Theta(h/m^{5/2})$ with exactly empirically calibrated confidence and all global timers and gates. We vary the table size and budget. The lower rates hold even for a four-rule start, half-point penalties and strictly positive guarantees. The paths permitting large support also limit the possible improvement (\cref{app:smallgain,app:frontier}). A large support requirement can thus arise at a very small margin.
\section{What a fixed number of rules can buy}\label{sec:budget}

The examples above ask how many rules an exact optimizer needs. A designer may already know how many rules can be maintained. In that case the relevant object is the entire curve of guaranteed score against support. We derive that curve under a restriction that includes every deletion of a full update.

Let $D\subseteq E$ be a designated group of timely review errors, $U=E\setminus D$ and $d_i=\ind\{i\in D\}$. An update obeys
\begin{equation}\label{eq:twoquota}
                     |H|\le k,\qquad |H\cap D|\le\ell,\qquad 0\le\ell\le k .
\end{equation}
If $|D|=k$ and $\ell=k-1$, only $D$ is excluded. A different choice is to put all spoils in $D$ and allow only some of them to be corrected. Group membership can be known to the evaluator without being an input to a timeout rule.

In this section we divide scores by $h$. Write $s_j=S_j/h$, $\tau=\max(0,-\Delta/h)$ and $A_{ji}=\ind\{i\in L_j\}$. For a lottery $x$, its exposure vector is $\boldsymbol a=A^\top x$. Write $H_{k,\ell}(\boldsymbol a)$ for the maximum sum of exposures on an allowed update. By the reasoning of \cref{lem:budget} the value at support limit $r\ge1$ is
\begin{equation}\label{eq:Vrnew}
 W_r(k,\ell)=\max_{|\supp x|\le r}
       \big\{s^\top x-\max\{\tau,H_{k,\ell}(A^\top x)\}\big\}.
\end{equation}
Write $W$ when support is unrestricted and $P_r=W_r(k,k)$ for the pooled comparison, suppressing the budgets where clear. We use $P$ for its unrestricted value in this section. These are total gains in units of one correction. The earlier notation $V_k$ continues to denote reselection.

\begin{theorem}[Boundary for computing a sparse commitment]\label[theorem]{th:boundary}
Consider fixed tables with $N$ explicit rows, rational scores and a support limit given as input. The budgets consist of a total and possibly additional upper bounds on nested subsets of errors.
\begin{enumerate}
\item On one ordered list the optimum is computable in polynomial time for any number of these budgets. On two lists it is computable in polynomial time with at most one additional budget, including when both comparisons matter.
\item With two lists and $\Delta\ge0$, one preprocessing pass of
$O(N+K_1+K_2+rK_1K_2)$ arithmetic operations produces $O(r)$ coefficients for \emph{all} budget pairs in \cref{eq:twoquota} and every support limit through $r$. Here $K_1,K_2$ are the list lengths, and the orders and row ranks are given. Some optimum at each limit is uniform on its support.
\item Deciding whether a strictly positive guarantee is possible is NP-complete on two lists with two additional nested budgets, and on three lists with only a total budget. In the hard instances all reviews are timely, the endpoints tie initially, and the unrestricted value is one. The lists can be all timers and all thresholds on one or two individually calibrated scores.
\end{enumerate}
\end{theorem}

We first prove the preprocessing claim. The rest of the boundary is proved in \cref{sec:switch,sec:hard}. The running time with both comparisons can be much larger. The polynomial claim concerns explicit requests, so expanding exponentially large binary multiplicities would change the input model.

\subsection{Two prices and a path of rules}\label{sec:prices}
The correction polytope is $0\le f\le1$, $\sum f_i\le k$, $\sum_{i\in D}f_i\le\ell$. It is integral. For instance, one can send up to $k$ units of flow, with a capacity-$\ell$ branch for $D$ and unit outlets for the individual rows. Linear programming duality gives
\begin{equation}\label{eq:hinge-new}
 H_{k,\ell}(\boldsymbol a)=
 \min_{\alpha,\beta\ge0}
 \left\{k\alpha+\ell\beta+\sum_{i\in E}(a_i-\alpha-d_i\beta)_+\right\}.
\end{equation}
The common price $\alpha$ applies to every fix. Only fixes in $D$ incur the surcharge $\beta$. The expression is homogeneous in the lottery weights and prices, so we may postpone normalization.

Write the lists as $T,G$ in order of increasing patience. A row discards its review on prefixes of these lists. If we select some rules, write them in the original orders as $T_1,\ldots,T_{a+p}$ and $G_1,\ldots,G_{a+q}$, where $a\ge0$ is an integer and $p,q\in\{0,1\}$. The scalar $a$ indexes a path. Form the alternating sequence
\begin{equation}\label{eq:alt}
  [G_{a+1}],\quad T_1,G_a,T_2,G_{a-1},\ldots,T_a,G_1,\quad [T_{a+1}].
\end{equation}
The left bracket is present for $q=1$ and the right for $p=1$. The middle is empty for $a=0$. The length $d=2a+p+q$ must be positive.

\begin{lemma}[Form of an optimal policy]\label[lemma]{lem:path-form}
For $\tau=0$ there is an optimum on any restricted menu that is either an elementary choice or uniform on a path \eqref{eq:alt}. In the path case, the prices $(a,1)$ in \cref{eq:hinge-new} are exact for unit weights on the selected rules. With $\tau>0$ a mixture of at most two such choices suffices.
\end{lemma}
\begin{proof}
Fix the weak sign of each hinge argument at an optimal lottery and minimizing prices. These inequalities, nonnegativity and the prescribed zero weights give a pointed cone on which the charge expression is linear. Intersect it with the normalization of the weights. For $\tau=0$ a vertex suffices. More generally, split this slice along the plane where the linear cost equals $\tau$. On each piece the objective is linear. An optimal vertex lies on a face of the original cone of dimension at most two, since the normalization and the split add at most two independent equations. A pointed two-dimensional face has two generating rays. A ray of zero lottery mass can be dropped, since it contributes only a nonnegative cost. Normalizing the others gives the asserted mixture once we identify the rays. In the one-comparison case an overcharge would contradict optimality.

For any ray let $X_i$ be the sum of the first $i$ timer weights, with $X_0=0$. Let $Y_j$ be $\alpha$ minus the sum of the first $j$ gate weights, with $Y_0=\alpha$. Thus $X$ increases weakly and $Y$ decreases weakly. An error with prefix lengths $i,j$ gives a hinge on $X_i-Y_j-d\beta$, where $d$ is its group indicator. The tight equations other than $\beta=0$ equate consecutive potentials, impose $Y_0=X_0$ if $\alpha=0$, or have the form $X_i-Y_j=d\beta$.

When $\beta=0$, all tight equations identify potentials. On an extreme ray only one component can move relative to $X_0$. There are at most two levels, giving at most one positive increment per list, with the same absolute size. These are elementary choices. For $\beta>0$, scale to $\beta=1$. This gives a vertex in the slice. The graph of tight differences must be connected to $X_0$. Otherwise one can translate another component in both directions by a small amount. The potentials are integral since every tight difference is integral.

Contract equal consecutive levels in each list. Label a node by its list and its potential. The only possible links are between $X(u)$ and $Y(u)$ or between $Y(u)$ and $X(u+1)$. Consequently the connected graph, ignoring parallel links, is a subpath of
\[
 \cdots,\ Y(-1),\ X(0),\ Y(0),\ X(1),\ Y(1),\ X(2),\ \cdots .
\]
It contains $X(0)$ and $Y(a)$ with $a=\alpha\ge0$. Since $X$ has minimum zero and $Y$ maximum $a$, the only possible extensions are $Y(-1)$ on the left and $X(a+1)$ on the right. The corresponding flags are $q$ and $p$. All nonzero rule weights are one. Reading the increments by level gives \cref{eq:alt}.
\end{proof}

\subsection{Computing the curve}\label{sec:curve}
For a path $J$ let $n_i(J)$ count its rules that discard review $i$. Define
\[
 B(J)=\sum_{j\in J}s_j-\sum_{i\in E}\big(n_i(J)-a-d_i\big)_+,
 \qquad B_{apq}=\max_{J\text{ of shape }(a,p,q)}B(J).
\]
Infeasible shapes are omitted. At $\tau=0$ the exact answer is
\begin{equation}\label{eq:curve-new}
 W_r(k,\ell)=\max\left\{P_r,\ 
     \max_{1\le 2a+p+q\le r}\frac{B_{apq}-ka-\ell}{2a+p+q}\right\}.
\end{equation}
Every term is achievable as a lower bound by using the displayed prices. An optimal policy on a best restricted menu supplies equality by \cref{lem:path-form}. In the elementary case with zero surcharge the pooled optimum suffices. For $r\ge2$ the pooled terms reduce by \cref{eq:pair} to
\begin{equation}\label{eq:pool-lines}
 P_r=\max\left\{\max_j s_j-k,\ \max_j(s_j-|L_j|),\
      \frac{\max_{t\in T,\,g\in G}(s_t+s_g-|L_t\cap L_g|)-k}{2}\right\}.
\end{equation}
Omit the third term for $r=1$ or an empty list. The first support limit attaining a given value gives the minimum number of rules needed for it.

\paragraph{Local costs.}
Give every selected rule its gain $s_j$. For $C=U,D$, let $I_C(t,g)=|C\cap L_t\cap L_g|$. Subtract $I_U$ on every adjacent $T,G$ in \cref{eq:alt} and $I_D$ on every adjacent $G,T$. Also subtract $|U\cap L_j|$ for each bracketed endpoint. The result is $B(J)$.

To see this, let a row hit $u$ selected timers and $v$ selected gates. The number of hit pairs on the $T,G$ edges is $(\min(u,a)+\min(v,a)-a)_+$. Each bracketed rule hit adds one, giving $(u+v-a)_+$ in total. The reverse edges pair indices summing to $a+2$, so exactly $(u+v-a-1)_+$ of them are hit. This includes the two-bracket path at $a=0$.

\paragraph{Recursion.}
Tabulate both intersection matrices by two-dimensional cumulative counts. Start a path at a timer with its gain or at a gate with its gain less its $U$ count. Extend alternately, tracking the last indices $i,j$ from the two lists. If the previous rule was a gate, appending timer $i$ gives
\[
 M_{\rm next}(i,j)=s_{T_i}-I_D(T_i,G_j)+\max_{i'<i} M(i',j).
\]
Here indices refer to the original lists. To append gate $j$, add $s_{G_j}-I_U(T_i,G_j)$ to $\max_{j'>j}M(i,j')$. Initialize the first two indices directly by the stated local costs. For a path ending at a timer, subtract its $U$ count when reporting the terminal value only. Handle a singleton directly. Prefix or suffix maxima take constant amortized time per entry. Two starting types and the last rule determine the flags and $a$ at each length. This proves part 2 of \cref{th:boundary}. Rolling arrays suffice for values. Back pointers, or recomputation after selecting a budget, recover the lottery. A behavior in both lists can be assigned to either occurrence. Conversely, merging duplicate behaviors in a computed path cannot increase support or change the payoff.

\paragraph{A consequence for simple groups.}
If $D$ is obtained by a single cut along one of the two orders, then three rules suffice at $\tau=0$. Indeed, for $a>0$ the tight path in \cref{lem:path-form} uses a genuine $U$ link at every level $0,\ldots,a$. At $a+q$ different timer nodes both colors meet, and at $a+p$ gate nodes both meet. Each such node gathers a disjoint interval of original prefix ranks containing both colors. A threshold, including a consistent treatment of ties, permits at most one such interval on its own order. The two list lengths differ by at most one. If $a=0$ the path already has length at most two. An observed example with three rules is given in \cref{sec:quota-audit}.
\subsection{Sharp loss from one exclusion}\label{sec:onemean}

A single deletion admits a simpler answer, independent of the score grid. It also gives a sharp constant for the mean loss in a special case of \cref{app:smallgain}.

\begin{theorem}[One deleted update, waiting initially ahead or tied]\label[theorem]{th:onemean}
Suppose $\Delta\ge0$ and waiting is available. Fix a limit of $r\ge2$ rules. After excluding one nonempty correction set, the largest possible difference between the unrestricted and restricted guarantees in total points is
\[
        \begin{cases}
            h/(r+1),& r<2k,\\
            0,&r\ge2k .
        \end{cases}
\]
Over table sizes and budgets, the largest possible loss per original request is
\begin{equation}\label{eq:onemean}
               \frac{h}{(r+1)\big(r+2+\lceil(r+1)/2\rceil\big)} .
\end{equation}
Both bounds allow late reviews and are attained with all reviews timely, for every penalty $c\ge0$.
\end{theorem}

\begin{proof}
Assume positive loss. The pooled value $P$ is available using two rules, so the unrestricted optimum has strictly improved. Only a full $k$-set can matter. Let $d>r$ be the minimum optimal support after deletion, with $d\le2k$ by \cref{th:literal}. By \cref{lem:path-form} take a path with $d$ unit weights and exact prices $(a,1)$ before normalization. Increasing $\ell=k-1$ to $k$ in this price certificate costs only $1/d$. Therefore
\[
                        W-W_r\le W-P\le1/d .
\]
The same argument gives $(k-\ell)/d$ for a general group cap.

The path has $d+2$ potential nodes after contracting zero increments. Since $d\ge3$, $a\ge1$ and neither price vanishes. Every connecting edge must come from a real timely error. Thus there are at least $d+1$ such errors. Also $W>0$, so a supported rule with nonpositive starting gain could be replaced by waiting and then dropped by renormalizing, strictly improving the positive guarantee. On either list, an earlier rule whose gain is no larger than a later supported one's could be merged into the latter since it discards a superset of errors. This would contradict minimality. The longer list therefore has at least $\lceil d/2\rceil$ strictly decreasing positive gains. Each successive difference, including the last gain relative to waiting, requires a distinct row contributing positively when its review is discarded. These rows are spoils or correct drafts with late reviews.

Every spoil is worth one correction. Since $\Delta\ge0$ and a negative contribution has magnitude at most one correction, the table must contain at least as many negative rows as spoils. Neither negative rows nor correct drafts with late reviews are timely errors. Hence $N\ge d+1+\lceil d/2\rceil$. This gives \cref{eq:onemean}.

For equality put $d=r+1$, $a=\lfloor d/2\rfloor$, $f=\lceil d/2\rceil$ and start with $k=f$. Take $f$ timers and $a$ gates, with one spoil at each $(i,a+1-i)$ for $1\le i\le f$, one double error at each $(j,a-j)$ for $0\le j\le a$, and $f$ repairs at $(0,0)$. All calls are timely. Exclude the set of all spoils. For any interior lottery, leaving spoil $i$ uncorrected and correcting double error $i-1$ instead isolates the probability of timer $i$. For $i\le a$, using double error $i$ instead isolates the probability of gate $a+1-i$. Endpoints cannot help. Uniform mixing gives exposure $(a+1)/d$ on spoils and $a/d$ on double errors, so these attacks are worst and the value is $1/d$. Waiting attains zero below size $d$. The row count is exactly $d+1+f$. To attain the same total bound at any $k>f$, add $k-f$ further copies of the first spoil and as many repairs at $(0,0)$, again excluding all spoils together.
\end{proof}

\subsection{When the leading endpoint can change}\label{sec:twoloss}

\begin{proposition}[Loss under two caps]\label[proposition]{prop:bothloss}
On two lists with either initial leader, at every $r\ge4$ the loss in correction units satisfies
\[
                    W-W_r\le \frac{k-\ell}{r-1}.
\]
\end{proposition}
\begin{proof}
Take an optimal policy as in \cref{lem:path-form}. Think of it as one or two choices with weights $\theta_i$ and sizes $d_i$. Record for each choice the two gains using its certified charge. For an elementary ray of zero surcharge use the pooled charge. The weighted average guarantees $W$, since the price bound is linear on the generating face.

We may replace a positive-surcharge path by elementary choices with the same probabilities on rules and with its \emph{pooled} charge on average, by \cref{th:four}. The first gain is unchanged. The second drops by at most $(k-\ell)/d_i$ because raising $\ell$ to $k$ changes its displayed price bound by just this amount. In the resulting planar hull we need at most two points to maximize the smaller gain. Thus if we replace all paths of size at least $r-1$ and leave at most one other choice, the resulting value is attainable as a lower bound within $r$ rules. An elementary choice takes at most two, and $2+2\le r$. The total drop is at most $(k-\ell)/(r-1)$.

The only outstanding case has two choices both of size at most $r-2$ with $d_1+d_2>r$. Replacing either one suffices. The cheaper replacement costs at most
\[
       (k-\ell)\min_i\frac{\theta_i}{d_i}
           \le\frac{k-\ell}{d_1+d_2}.
\]
This proves the upper bound.
\end{proof}

\begin{theorem}[Sharp total loss for either initial leader]\label[theorem]{th:exacttotal}
For every $r\ge4$ and every fixed penalty, the supremum of $W-W_r$ after one exclusion, over tables and budgets, is
\[
                              \frac1r .
\]
For $1\le r\le3$ the supremum is infinite. Both statements hold even if all reviews must arrive on time.
\end{theorem}

The upper bound, proved in \cref{app:sharp-total}, sharpens the preceding estimate at $k-\ell=1$. It exploits a property of the deleted update. Wherever removal helps, the updater's best response to a lottery differs from that one update by a single exchange. We track the two lists through a change in which endpoint sets the benchmark. This controls the extra rule that could otherwise be needed when one constituent lottery uses exactly $r-1$ rules.

\begin{proof}[Proof of sharpness]
For the small limits start with \cref{app:sharp}. Triple all timely rows and the budget, and replace each late row by two timely spoils with its mask. In correction units the resulting initial gains and submission lead are exactly the numbers in that appendix. The new errors have exposure below $1/2$ on the stated optimizer, so they do not enter a maximizing attack. All old attacks can be tripled. The same unique optimum therefore still requires four rules. The ranks realize global timers and gates with no late replies, for any penalty.

Exclude a set of 27 errors containing 12 from mask $1100$ and 15 from $0011$. Exchanging identical copies leaves the hit count unchanged for every policy. Replicate the resulting table, total cap and named set by any common integer factor, excluding just the union of the named copies. Identical replacements remain possible, and the entire pooled payoff function scales by this factor. The loss with fewer than four rules can therefore be arbitrarily large. The exclusion in this construction is redundant. The lower bound comes from the pooled game itself.

Now take $r\ge4$. Set $a=\lfloor r/2\rfloor$, $f=r-a$ and choose an integer $M>r+2$. Use $f$ timers, $a$ gates and one extra gate after the first $a$. Call the original $r$ rules the core. All reviews are timely. Use $k=M(M+1)$ and exclude the set $D$ of exactly $k$ errors in the first three rows of the following table.
\begin{center}
\small
\begin{tabular}{@{}llrl@{}}
\toprule
Ranks & Outcome & Count & Class\\
\midrule
$(i,a+1-i)$, $1\le i\le f$ & Spoil & $1$ per rank & $D$\\
$(f,a)$ & Spoil & $k-f-1$ & $D$\\
$(f,a)$ & Double error & $1$ & $D$\\
$(j,a-j)$, $0\le j\le a$ & Double error & $1$ per rank & Outside $D$\\
$(0,a+1)$ & Spoil & $M$ & Outside $D$\\
$(0,a)$ & Repair & $M$ & \\
$(0,0)$ & Repair & $M-1$ & \\
\bottomrule
\end{tabular}
\end{center}
The initial submission lead is $t=M^2$. If a core rule discards $b$ errors of $D$, its initial gain against waiting is $b-1$, between $k-f$ and $k-1$. The extra gate has initial gain $M$ and discards none of $D$.

As in \cref{th:onemean}, exchanging a first-row spoil for a neighboring double error outside $D$ saves just the probability of one core rule. If one core rule is absent, use its exchange and put weight $1/M$ on the draft comparison and the rest on the waiting comparison against this attack. On a core rule in the support the resulting gain is $b/M-M-1\le0$, and on the extra gate it is zero. If the extra gate is absent, the waiting comparison after any neighboring exchange gives at most zero. Endpoint mass cannot help a win. Conversely, putting weights $M,1$ on the first timer and the extra gate and normalizing guarantees zero even against pooled updates. Indeed the timer discards every error in $D$ and no error hits both rules. Thus $W_r=0$.

Place mass $\varepsilon=(M-f-1)/(M^2-f)$ on the extra gate and spread the rest uniformly over the core. The draft comparison gives at least $M-f-\varepsilon(M^2-f)=1$. The least exposure inside $D$ is $(a+1)(1-\varepsilon)/r$, while the largest outside is $a(1-\varepsilon)/r+\varepsilon$. The former is larger. The worst waiting comparison thus gives
\[
               -1+M\varepsilon+\frac{1-\varepsilon}{r}
                       \ \longrightarrow\ \frac1r .
\]
This proves sharpness for both parities of $r$.
\end{proof}

\begin{theorem}[The mean loss with either initial leader]\label[theorem]{th:bothmean}
Let $M_r$ be the supremum of the loss after one exclusion divided by $N$, in correction units per original request, over all tables and budgets at any fixed penalty. Then
\[
             M_r\le \frac{4}{r(5r-9)}\quad(r\ge4),
            \qquad \lim_{r\to\infty}r^2 M_r=\frac45 .
\]
In contrast, \cref{eq:onemean} gives limiting constant $2/3$ when waiting starts ahead or tied.
\end{theorem}
\begin{proof}
Let the total loss $A$ be positive. The pooled optimum fits in $r$ rules, so excluding a $k$-set $D$ strictly improved the unrestricted optimum. Take a vertex of \cref{eq:delete-lp} on a minimum optimal support of size $n>r$. Use the two matching labels $b,z$ of \cref{app:match} and write $\delta=b-z>0$. The $n+2$ prefix vertices form at most two alternating paths, with at least $n$ edges in all. Each label occurs at least $(n-2)/2$ times. In particular $z>0$, since only the two initial zero prefixes could give an edge at zero. Thus all the edges count real errors.

Write $d$ for the sum of exposures on $D$ and $t=-\Delta/h$. We have $t<d$ since otherwise the pooled value at this policy already equals its draft comparison. The pooled charge is $d$, so $A\le\delta$. Along a path, successive vertices on the same list differ by $\delta$ in the same direction. Summing the spans as in \cref{app:smallgain} gives $(n-2)\delta\le2$.

\paragraph{Exposure and available mass.}
Put $\lambda=\min(1,2(1-z))$. We claim $A\le\lambda/r$. For $z\le1/2$ this is \cref{th:exacttotal}. Otherwise one initial zero prefix must be isolated, since if both had incident edges each list would have mass at least $z$. The other $n+1$ vertices lie on one path. Each list's span on that path is at most $1-z$. Indeed, if its total mass is $p$, each of its incident prefixes has mass at least $z-(1-p)$ and at most $p$. Thus $(n-1)\delta\le2(1-z)$, proving the claim.

\paragraph{Counting rows.}
The longer list needs at least $n/2-1$ strictly positive successive score differences by the dominance argument in \cref{th:onemean}. Each needs a distinct spoil or correct draft with a late review. Let their total counts be $s$ and $l$, and let $m$ count rows contributing negatively to $t$. Then $t\ge s-m$, and all $l+m$ rows lie outside $E$. Consequently
\[
 \begin{aligned}
 N &\ge |E|+n/2-1-t > |E|-d+n/2-1\\
   &\ge \tfrac{n-2}2(3-b)
    \ge (n-2)(1+\lambda/4)-1 .
 \end{aligned}
\]
Indeed every $z$ edge outside $D$ adds one to $|E|-d$ and each $b$ edge in $D$ adds $1-b$. Finally $b=z+\delta$ and $(n-2)\delta\le2$. Divide the bound on $A$ by the bound on $N$ and use $n\ge r+1$. The resulting expression increases with $\lambda$, giving the displayed upper bound at one.

\paragraph{Saving repairs.}
Return to the all-timely construction of \cref{th:onemean} with $d=r+1$, $a=\lfloor d/2\rfloor$ and $k=f=d-a$. Use only $f-t$ repairs where
\[
                      t=\left\lfloor\frac{f(a+1)-1}{d}\right\rfloor .
\]
This makes submission lead by $t$. The uniform lottery still gains at least $1/d$ over submission. Its worst waiting comparison remains $1/d$. The same neighboring swaps show optimality and exclude any shorter win. The first timer guarantees zero since it discards every spoil. Now $N=d+1+f-t$ and $N/d\to5/4$, proving the limit.
\end{proof}
\section{Winning, optimizing and the cost of a short menu}\label{sec:compression}

Here $\tau=0$ and the menu contains waiting. We first give sharp bounds, then explain why a small family of examples describes even the worst intermediate losses. Let every normalized gain $s_j$ be a multiple of $1/m$ with $m$ a positive integer. We may use $m=1$ on an all-timely table. If $c=u/v$ in lowest terms, $m=u+v$ always works. In particular $m=3$ works at the half-point penalty. Write
\[
   K=mk,\qquad L=m\ell.
\]
One tick is $1/m$ of a correction, or $h/m$ points on the table. We take $1\le\ell<k$ except where specified.

\begin{theorem}[Two sharp support thresholds]\label[theorem]{th:thresholds}
An optimum uses at most $2K$ rules. If a strict win exists, some lottery on at most $2(L+1)$ rules guarantees at least $1/[2m(L+1)]$ in correction units. The same bound on support and excess applies to beating any target on the $1/m$ grid. A strict improvement on the pooled optimum, even off that grid, needs at most $2(L+1)$ rules.

There is one table for each $m,k$ on which, simultaneously for every $1\le\ell<k$, the minimum supports for a win and for optimality are $2(L+1)$ and $2K$. On that table, with $b=\min(K,\lfloor r/2\rfloor)$,
\begin{equation}\label{eq:canonical}
  W_r(k,\ell)=\frac{1}{2m}\left(1-\frac{L}{b}\right)_+,
\end{equation}
interpreted as zero for $b=0$. The guaranteed excess in the strict-win statement is also best possible.
\end{theorem}

For example, with $m=3$, $k=4$ and $\ell=1$, seven rules can fail to win. Eight guarantee $1/24$ of a correction in \cref{eq:canonical}. The full $1/8$ takes twenty-four. For $m=1$ and $\ell=k-1$ the two thresholds coincide, recovering the staircase of \cref{th:single}. Varying $\ell$ separates the two questions without changing the table.

\begin{figure}[t]
\centering
\includegraphics[width=\linewidth]{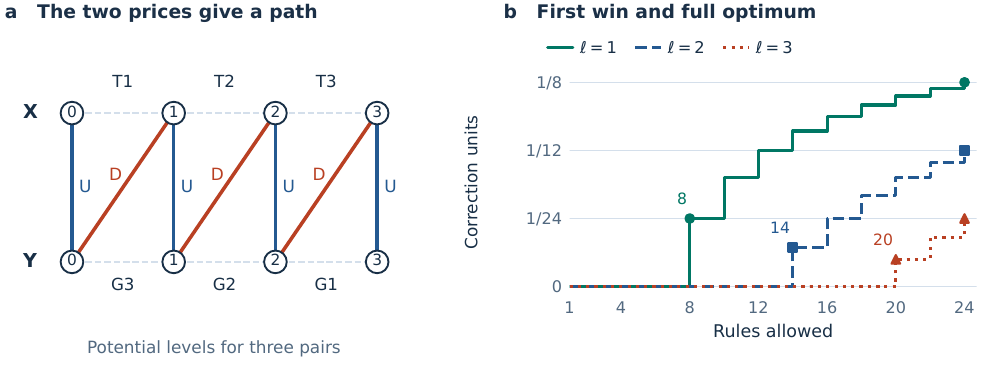}
\caption{Left, outside and group equalities link the two rows of potentials in \cref{lem:path-form}. Horizontal steps index the selected rules, with the gate order reversed. Right, the exact curves of \cref{eq:canonical} on a single table at $m=3$ and $k=4$. Markers give the first strict win and the first full optimum for each group cap.}
\label{fig:paths}
\end{figure}

\subsection{Deleting levels of a path}\label{sec:levels}

First remove any rule with $s_j\le\max_i s_i-k$. A maximizer of the initial gain weakly dominates it against every update. In each list retain only rules whose gain strictly exceeds every later gain, since later rules discard a subset of the reviews. Each list now has at most $K$ distinct scores. These operations preserve all support-limited values by replacing a removed rule with a dominator. The $2K$ bound works even with the draft comparison.

For the other bounds use the path of \cref{lem:path-form}. It traverses integer levels from $-q$ to $a+p$. A step across a unit interval carries the rules whose prefix potentials cross that interval. There are $a$ steps carrying two rules and $p+q$ carrying one. For a subset $S$ of steps keep just these rules and collapse all other unit intervals. Write $c_i$ for the number of rules on step $i$, $d(S)=\sum_{i\in S}c_i$ and $a(S)$ for its number of two-rule steps.

\begin{lemma}[A simultaneous lower bound]\label[lemma]{lem:assign}
There are integer weights $w_i$ on the steps such that, for every nonempty $S$, the uniform policy on its rules guarantees at least
\begin{equation}\label{eq:assigned}
                   \frac{\sum_{i\in S} w_i-L}{m\,d(S)} .
\end{equation}
For the full path the expression equals its price bound in \cref{eq:curve-new}.
\end{lemma}
\begin{proof}
Use threshold prices $a(S),1$ before normalization. Start each step with the sum of its rule scores in ticks and subtract $K$ from each two-rule step. On a row where the original potentials satisfy $X\le Y$, no selection incurs a hinge. If $X>Y$, let $I$ consist of the unit intervals from $Y$ to $X$. After contraction the difference is $|S\cap I|$. Subtract $m$ from each weight in $I$. This exactly accounts for an outsider. A row in $D$ refunds $m$ ticks whenever $S$ meets $I$. Assign that refund in advance to any one step of $I$. A selection that misses the designated step may forgo a refund, but the full path receives every refund. The remaining group price is $L$.
\end{proof}

\begin{proof}[Upper bounds in \cref{th:thresholds}]
Fix a smallest support beating the target. If its size is at most two, the uniform choice in \cref{lem:path-form} suffices, including for the margin assertion. Otherwise take the path given by that lemma. Join the two single steps into one pair when both occur. Subtract the target in ticks times $c_i$ from each weight in \cref{lem:assign}. The sum exceeds $L$. Each adjusted weight must be positive, since removing a nonpositive step would still beat the target. Any proper selection has sum at most $L$. On-grid every step contributes at least one integer tick. Thus at most $L+1$ steps suffice, and the full numerator above target is at least one.

For a pooled target, \cref{eq:pool-lines} makes $mP$ a half integer. Every pair still has an integer adjusted weight. With one single step, dropping it leaves at most $L$ pairs. With none, there are at most $L+1$ pairs. This proves the support bound in both cases.
\end{proof}

\subsection{A least favorable curve for every table}\label{sec:ladder}

The following result compares \emph{all} support budgets at once. It reduces a worst-case search over arbitrary lists and error placements to a search over a few integers.

\begin{theorem}[Reduction to a weighted staircase]\label[theorem]{th:ladder}
Let $d\ge3$ be the minimum support of an optimizer. Put $a=\lfloor d/2\rfloor$ and $e=d-2a$. There are $a$ positive integer weights $w_1,\ldots,w_a$ differing by at most one and, if $e=1$, a positive half-integer weight $u$ (integers allowed). Set $u=0$ when $e=0$. They satisfy
\[
 L<\sum_i w_i+u\le K .
\]
For $r\ge2$ define a number in ticks
\begin{equation}\label{eq:profile}
 Z_r=\max\left(\{0\}\cup
 \left\{\frac{\sum_{i=1}^j w_i+f u-L}{2j+f}:
       0\le j\le a,\ 0\le f\le e,\ 1\le 2j+f\le r\right\}\right),
\end{equation}
where the weights are in decreasing order and $j,f$ are integers. Then
\[
      m(W_r-P)\ \ge\ Z_r,\qquad
      m(W-P)=Z_d=\frac{\sum_i w_i+u-L}{d}.
\]
A second timeout table with the same budgets and grid achieves equality for every $r\ge2$ and has the same minimum optimal support $d$.

Conversely any such weights with total at most $K$ and greater than $L$ give a table with $m(W_r-P)=Z_r$ for every $r\ge2$. For arbitrary weights the maximum in \cref{eq:profile} need not use all steps.
\end{theorem}

\begin{proof}
Since two rules attain $P$, the unrestricted value is strictly larger. Choose a minimum optimal path, combine two single steps if present, and subtract $mP$ per rule in \cref{lem:assign}. Dropping any nonpositive step would preserve optimality. The resulting pairs have positive integer weights, and a remaining single has positive half-integer weight. The full numerator relative to the pooled value is the sum of these weights less $L$. Pricing this same path with $\ell=k$ shows that their sum cannot exceed $K$. Balancing the pair weights by moving a unit from a largest to a smallest whenever they differ by at least two cannot increase the sum of the $j$ largest for any $j$. The full sum is unchanged. Taking the best retained subset proves the stated inequalities.

\paragraph{Construction.}
Let $\delta=K-\sum_i w_i-u$, and set $p_0=0$ for integral $u$ and $p_0=1/2$ otherwise. Take $a+e$ interior timers and $a$ interior gates. A cell $(i,j)$ discards on the first $i$ timers and $j$ gates. Give the cells the following initial contributions in ticks, counted whenever the rule discards at that cell.
\begin{center}
\begin{tabular}{@{}llr@{}}
\toprule
Cell & Rank & Contribution\\
\midrule
$D_i$, $1\le i\le a$ & $(i,a+1-i)$ & $w_i$\\
$D_{a+1}$, only if $e=1$ & $(a+1,0)$ & $u+p_0$\\
$U_0$ & $(0,a)$ & $\delta+p_0$\\
$U_i$, $1\le i\le a$ & $(i,a-i)$ & $0$\\
\bottomrule
\end{tabular}
\end{center}
Errors at cells $D_i$ constitute the group. Provide enough copies at each cell for the fractional corrections below. All displayed contributions are integers.

For a chosen set of $j$ pairs $(T_i,G_{a+1-i})$ and possibly the last timer, every outsider has count $j$. The group cells have count $j$ plus one exactly for the chosen steps. Prices $(j,1)$ give the corresponding term in \cref{eq:profile} plus $p_0$ in ticks. For $p_0=0$, waiting gives the baseline. For $p_0=1/2$, the last timer and the first gate have disjoint discard sets on errors and scores summing to $K+2p_0$, giving at least $p_0$ by equal mixing even under the pooled budget.

\paragraph{Upper bound for every lottery.}
First use only interior rules. Start from fractional corrections of $w_i/m$ at each $D_i$, $u/m$ at the last single if present, and $\delta/m$ at $U_0$. These pooled marginals cost $k$ and leave exactly $p_0$ ticks, since the two list masses sum to one. To meet the group limit, move $\sum_i w_i+u-L$ ticks of corrections from the group to outsiders. Moving one tick from $D_i$ to $U_{i-1}$ or $U_i$ raises the policy's payoff by the weight on $T_i$ or $G_{a+1-i}$ respectively. Use the smaller, say $z_i$. For the single step move to $U_a$, at cost its timer mass. Leave $L$ ticks at the largest such costs, with capacities $w_i$ and $u$. These are admissible marginals by integrality of the correction polytope.

Let $S_t$ contain the steps with $z_i>t$, including the single when applicable. Write $w(S_t)$ for their total weight. The resulting extra payoff in ticks is
\[
   \int_0^\infty (w(S_t)-L)_+\,dt
    \ \le\ Z_r \int_0^\infty d(S_t)\,dt\ \le\ Z_r .
\]
Indeed a positive $z_i$ on a pair requires both its rules, and the sum of twice the smaller masses plus the possible single mass is at most one. The first equality for the extra payoff follows by integrating the costs of the moved ticks, since the most expensive $L$ ticks stay in place. Either endpoint contributes nonpositively against every update, so adding endpoint mass cannot improve the bound. This also proves that the pooled value is $p_0$ ticks. The constructed profile is exact. For the weights extracted from an original minimum optimum, every smaller support has strictly smaller value by the proved comparison. Hence the new minimum is also $d$.

\paragraph{Physical rows.}
For $m=1$ use timely spoils for all positive contributions. For $m>1$ and $c=u_0/v_0$ with $u_0+v_0=m$ in lowest terms, one spoil contributes $m$ ticks. With a late review, a correct draft contributes $v_0$ ticks and an incorrect one contributes $-u_0$ ticks. For any required contribution $g$ start with $\lceil g/m\rceil$ spoils and use nonnegative counts of the two late types to make up the difference. Coprimality gives an integer solution, and adding multiples of $(u_0,v_0)$ makes it nonnegative. At each outsider cell supply enough timely double errors for its initial allocation plus all transfers from its neighboring group cells, rounded up to whole rows. Each pair can send to two neighbors and the single to one. Thus the total required capacity, including rounding, is at most $2k+a+1$ across the outsiders. For fixed penalty the construction uses only $O(k)$ rows. Enough timely repairs at $(0,0)$ ensure $\Delta\ge0$. To realize every cutoff, use trigger time $i+1$ and increasing confidence by rank $j$. At trigger time use a timely return or a deadline with a still later review as required. All possible cutoffs yield the indicated behaviors and endpoints. The designated group in this general construction need not contain every spoil.
\end{proof}

\begin{proof}[Sharpness in \cref{th:thresholds}]
Choose $a=K$, all pair weights one and no single. Then $p_0=\delta=0$, and \cref{eq:profile} gives \cref{eq:canonical}. A single interior rule also has zero upper bound by the transfer argument. The curve first becomes positive at $2(L+1)$ and first reaches its maximum at $2K$. For the smallest possible winning margin use $a=L+1$ unit pairs, seeding the remainder at $U_0$.
\end{proof}

\begin{corollary}[Sharp additive loss]\label[corollary]{cor:parity}
For $L\le b=\lfloor r/2\rfloor<K$, the largest possible $m(W-W_r)$ is
\begin{equation}\label{eq:parity}
 \begin{cases}
 A_b,& r=2b+1,\\
 \max\{A_b,B_b\},& r=2b,
 \end{cases}
 \qquad
 \begin{aligned}
 A_b&=L\left(\frac1{2b}-\frac1{2K}\right),\\
 B_b&=(L-\tfrac12)\left(\frac1{2b-1}-\frac1{2K-1}\right).
 \end{aligned}
\end{equation}
For $2\le r<2L$, the exact worst loss is the largest of at most six explicit numbers in \cref{prop:sixloss}. 
\end{corollary}
\begin{proof}
See \cref{app:parity} for the optimization. The parity effect is largest in relative terms near the first win. At $b=L$ the second expression exceeds the first.
\end{proof}
\subsection{How one fewer cutoff can require more rules}\label{sec:merge}

Calibration restricts the number of available confidence levels. It does not make minimum support monotone in that number.

\begin{theorem}[Merging two levels]\label[theorem]{th:merge}
For every $k\ge1$ and every positive tolerance, one can merge two adjacent confidence levels less than that distance apart while keeping the scores exactly calibrated before and after. This removes a single gate. The minimum number of rules to win, and also to attain the optimum, rises from one to $2k$. All returns are timely and the endpoints tie initially. Timers, outcomes and the allowed updates stay fixed. The same example works with either one excluded set or a cap of $k-1$ fixes on the set of all spoils.
\end{theorem}
\begin{proof}
Begin with \cref{th:single}, including its $k$ original spoils. Column zero has only wrong drafts. In columns $1,\ldots,k-1$ choose any distinct increasing rational scores below $1/3$. Each column starts with one right and one wrong draft. Pad it to the required fraction using rows on which draft and review agree in correctness, all at timer rank zero.

Split the top column into two levels. Keep its original spoil and double error at the lower level. Add $2k$ repairs there and $2k$ new spoils at the upper level, all at timer rank zero. For an integer $M\ge2k$ use the same padding operation to reach the following counts of drafts.
\begin{center}
\begin{tabular}{@{}lrrc@{}}
\toprule
Level & Right & Wrong & Reported score\\
\midrule
Lower & $M$ & $M+1$ & $M/(2M+1)$\\
Upper & $M$ & $M-1$ & $M/(2M-1)$\\
Merged & $2M$ & $2M$ & $1/2$\\
\bottomrule
\end{tabular}
\end{center}
These scores are exactly calibrated. The separation tends to zero with $M$. Even ordinary rounding suffices. Choose a uniform grid containing $1/2$ and every unchanged score, then take $M$ large enough for the top two to round to $1/2$.

Use the total cap $k$. Either exclude the set of the original $k$ spoils or cap fixes of all spoils at $k-1$. Before merging, the extra gate discards exactly the upper level. It starts at $2k$ corrections above waiting and can lose at most $k$. Fixing $k$ upper-level double errors is allowed in both games and attains that loss. Every other rule starts at most $k$ above waiting, so this gate alone is optimal.

After merging, the added spoils and repairs cancel in every initial score. Each new error has exposure at most $1/2$ on the original uniform lottery. The original neighboring swaps are still allowed, and they still maximize the charge on this lottery under either restriction. The proof of \cref{th:single} gives value $1/(2k)$ and requires all $2k$ rules. This is the largest possible minimum on an all-timely table by \cref{th:thresholds}, with $k=1$ covered by \cref{th:literal} for one exclusion and the pooled bound for a zero group cap.
\end{proof}

\paragraph{When must the value fall?}
More generally suppose $\tau=0$, scores use the $1/m$ grid, and restricting the menu changes minimum optimal support from $j$ to $d>2$. Denote the new optimum and pooled value by $W'$ and $P'$. Then
\[
         W-W'\ \ge\ \frac{1}{m\,\operatorname{lcm}(j,2)}
                                  -\frac{k-\ell}{d}.
\]
Indeed $W\ge W'>P'$ since a pooled optimum with at most two rules would otherwise suffice. By uniform optimality, $mjW$ and $2mP'$ are integers. Apply $W'-P'\le(k-\ell)/d$ from \cref{th:onemean}. In particular, after a single exclusion on an all-timely table, a change from one or two rules to more than two under menu restriction must cost score.
\section{A single exclusion with new mistakes}\label{sec:moves}

A reviewer can get better overall and still introduce errors. Let $R$ be the timely reviews that start correct. Allow the update to fix $H\subseteq E$ and break $J\subseteq R$. Its \emph{net change} $g=|H|-|J|$ counts the additional correct timely reviews. Both kinds of changes preserve the clocks. We continue to use correction units.

\begin{theorem}[A fixed number of changes]\label[theorem]{th:moves}
Suppose every review is timely and the two endpoints tie after each allowed update. On $N\ge2$ requests, if the optimal guarantee is positive it can be attained with at most $N-1$ rules, for any menu and any update family.

For every $d\ge3$ and every penalty, a timer list and a confidence list realize both of the following jumps in minimum optimal support from one to $d$ after a single exclusion.
\begin{enumerate}
\item On $N=d+1$ requests allow one fix and one new error together, or no change. Exclude no change.
\item On $N=d+2$ requests allow up to two fixes and one new error with $g=1$. Exclude one specified fix made alone.
\end{enumerate}
In each case the value increases from zero to $1/d$. Every win requires all $d$ interior rules. Their uniform mixture is uniquely optimal.
\end{theorem}
\begin{proof}
Write $c_i$ for the indicator of a correct draft and $y_i$ for the indicator of a correct review after an update. Let $a_i$ be the probability of using the draft. The gain is $\sum_i(c_i-y_i)a_i$. The coefficient sum is zero by the tie. Thus each rule's discard vector matters only up to adding a constant vector, a space of dimension $N-1$. Take a minimum-support positive optimizer. A linear dependence of its rule vectors in that space would let us subtract a multiple of the dependence until a weight vanished, choosing the sign so the total weight did not increase. The gain against every update would be unchanged before renormalization. Some mass must remain by positivity. Normalization would give at least the optimum with fewer rules.

For the construction write $a=\lfloor d/2\rfloor$ and $f=d-a$. A rank $(i,j)$ discards the review on the first $i$ of $f$ interior timers and first $j$ of $a$ interior gates. Use these rows, one per rank shown.
\begin{center}
\begin{tabular}{@{}lll@{}}
\toprule
Initial answers & Rank & Index\\
\midrule
Both correct & $(i,a+1-i)$ & $1\le i\le f$\\
Both wrong & $(j,a-j)$ & $0\le j\le a$\\
\bottomrule
\end{tabular}
\end{center}
All timer and gate ranks occur. Use durations and increasing confidence scores as in \cref{th:single}, with the common deadline after all returns. Write $u_i,v_j$ for the discard probabilities on the first and second rows of the display, respectively. The endpoints earn zero. With no change all rules do. After its exclusion the worst gain is $\min_i u_i-\max_j v_j$. This is at most every timer weight $u_i-v_{i-1}$ and every gate weight $u_i-v_i$ for $i\le a$ (gate $a+1-i$). The guarantee is at most $1/d$, with equality requiring equal interior weights. These give $u_i=(a+1)/d$ and $v_j=a/d$.

For the second claim add one spoil at $(f,a)$. Submission starts ahead by one and all allowed updates tie the endpoints. Fixing this spoil alone makes the two answers equally good on every row. Exclude that update. On an interior lottery the extra row has discard probability one. For two fixes and one new error the worst attack can fix the extra row first, giving the same $\min_i u_i-\max_j v_j$. Fixing just a double error gives $1-v_j$, which cannot be smaller. The endpoints can be removed from any positive lottery. This proves both claims.
\end{proof}

In the first example the minimum size of a win also determines the optimal value. This reciprocal relation holds on \emph{every} two-list table with initially matching correctness and one change each way. We give a linear-time test and the exact minimum sample size under empirical calibration in \cref{app:exchange}.

The second example keeps the reviewer improvement fixed at one even before the exclusion. It also works if the remaining updates are restricted to exactly two fixes and one new error. The change in support comes from information about \emph{where} a few changes can occur. In contrast, if only the net change is given and every placement is feasible, a strict win is impossible on an all-timely table. Choose the final set of correct reviews inside the correct drafts, or containing them, according to its size. One endpoint then does at least as well as every rule on every request.

\paragraph{What can be computed?}
With separate upper bounds on fixes and new errors, two lists still admit polynomial optimization at a prescribed support limit (\cref{prop:signed}). If the net change is known, even intervals for both counts and their sum admit the fast path calculation (\cref{th:window}). Adding a cap on fixes of spoils gives NP-completeness in both settings (\cref{th:signedhard,th:knownhard}). These distinctions matter when interpreting the reviewer comparisons below.
\section{Checking all single exclusions}\label{sec:audit}
How often does the support actually grow? A single panel can have thousands of review errors and exponentially many admissible updates. We can screen entire budgets and classes of deletions by computing a dual adversary.

\subsection{A certificate for each value}

Use normalized scores $s=S/h$ and $p=P/h$, exposure matrix $A_{ji}=\ind\{i\in L_j\}$, and $m$ editable errors. A lottery supplies a lower bound. An upper certificate at value $g$ puts probability $q$ on the waiting comparison. Its conditional correction marginals $f$ satisfy
\begin{align}
 (1-q)p+q(s-Af)&\le g{\bf1},\label{eq:blocker}\\
 0\le q\le1,\quad 0\le f\le1,\quad {\bf1}^\top f&\le k.\nonumber
\end{align}
The inequality holds on every individual rule. Averaging proves the bound. Conversely these certificates are exact by finite minimax, using no edits for the draft comparison and the box with one sum constraint for waiting.

For a deleted $k$-set $D$, add $f(D)\le k-1$, where $f(D)$ sums the coordinates indexed by $D$. The two nested quotas give an integral polytope. Indeed two fractional entries within either block $D,E\setminus D$ permit a two-sided transfer. With at most one in each, two fractional entries permit a transfer across the blocks, and a lone fractional entry can move both ways. Thus a strict improvement requires $q>0$ and $f(D)>k-1$ for \emph{every} original optimal certificate. The original optimum is always a lower bound after deletion.

\begin{proposition}[One certificate screens many sets]\label[proposition]{prop:screen}
If two distinct $k$-sets can each increase the optimum when deleted individually, they differ by one exchange. At most $\max(k+1,m-k+1)$ sets can do so. For a change from nonpositive to positive only the first nonpositive budget need be tested.
\end{proposition}
\begin{proof}
If $q=0$ the upper bound survives all exclusions. Otherwise two candidate sets $D,E$ satisfy
\[
  2(k-1)<f(D)+f(E)\le k+|D\cap E|.
\]
Hence they are adjacent. The count follows from the clique structure of the Johnson graph \citep{johnson}. Alternatively, starting at one candidate, any two single exchanges must share their removed or their inserted element. Finally, at a budget above the first failure all updates witnessing that failure remain available under any maximal deletion.
\end{proof}

\paragraph{Skipping budgets.}
When $q>0$, divide \cref{eq:blocker} by $q$. The inequalities are affine in $1/q,g/q,f$ and the budget. Between endpoint budgets $a<b$ we may interpolate these quantities. Check the resulting upper values against lotteries at every integer budget. If they agree, an interior $k$-set $D$ has interpolated mass at most
\[
 f(D)\le k-\frac{(k-a)(b-k)}{b-a}.
\]
The endpoint contributions are bounded by $a$ and $k$, respectively. Thus all deletions are harmless at least two steps from both ends. \Cref{app:pivots} details the exact checks, including tie handling and tests for the smallest support.

\section{How often does one exclusion matter?}\label{sec:emp}

\paragraph{Recorded calls.}
We use questions and human buzz times from the QANTA Protobowl release \citep{quiz,qb}. An archived correct buzz in the final five seconds sets a hidden deadline. A model receives the full question at the start of this window. Each completed answer earns $1$ or $-1/2$ and a miss earns zero. We use warm, separately measured four-bit MLX calls on one Apple M5 Pro. This is a replay conditional on the archived clock. It does not reconstruct a live match. All policies in an audit see the same table of potential calls.

We examine all 42 ordered pairs of seven answerers on 4,096 questions, plus three pairs on 1,536 new-player questions. We evaluate both the full tables and the subset with both calls timely, under the historical aliases and a complete alternative grading by Qwen3.5-9B. This gives 180 panels. Each includes all real timer and gate cutoffs. We enumerate all positive integer budgets through the number of timely review errors, retaining failures and ties. Different budgets on a panel and panels sharing calls are dependent. This retrospective analysis is exploratory.

\begin{table}[t]
\centering\small
\caption{Minimum support for a pooled optimum. Each entry counts panel--budget combinations. Last column counts deletions raising the optimum. A deletion that cannot raise the value cannot require more rules.}
\label{tab:measured-support}
\begin{tabular}{@{}lrrrrr@{}}
\toprule
Grading and scope & 1 & 2 & 3 & 4 & Raised\\
\midrule
Aliases, full & 46,786 & 27,271 & 738 & 0 & 0\\
Aliases, timely & 47,798 & 25,041 & 1,925 & 31 & 0\\
9B, full & 40,485 & 15,872 & 0 & 0 & 3\\
9B, timely & 39,280 & 16,633 & 440 & 4 & 1\\
\midrule
Total & 174,349 & 84,817 & 3,103 & 35 & 4\\
\bottomrule
\end{tabular}
\end{table}

\paragraph{No large jump on these panels.}
\Cref{tab:measured-support} gives exact minimum supports. All 35 cases requiring four rules have \emph{negative} values. Of 67,795 positive pooled values, only ten require three rules to attain the optimum. Four single exclusions raise a value. Each raised value is attained by a pure rule, so no minimum support increases. The same conclusion holds jointly for any family of pairwise nonadjacent exclusions.

Two of the four arise from the same question under both scopes, where 9B credits the 0.5B draft and rejects the 7B review. Excluding this fix at $k=1$ changes zero to 1.5 total points. The other two raise positive values on the new-player table, where the 9B judge also supplies the review. The largest increase per original request is $1/1536$ of a point. These are effects of retrospectively chosen restrictions. We have no evidence that a deployer could know these particular restrictions in advance.

\paragraph{A small increase that disappears.}
We conducted a further 51,284 comparisons on 194 supplementary panels, including another grader, repeated calls and a separate set of 827 questions. Five deletions raised a value. Exactly one raised the minimum support, from one to two. On 512 matched questions with a SmolLM3-3B draft and a Phi-4-mini review, a timer and gate discard 40 and 10 timely errors respectively. Exactly one is shared. Excluding its correction at $k=1$ makes the remaining sets disjoint. Their fair mixture then guarantees 11 total points. The best pure choice and the original optimum both give 10.5.

Repeating the calls gives three shared errors at these same cutoffs. The optimum stays at 10.5 before and after the same exclusion. Replacing just the times, keeping the original scores and answers, also eliminates the increase. The other supplementary comparisons include no sign change. Some of these panels reuse requests or calls from the principal analysis. \Cref{app:pivots} reports the full breakdown and the timing control.

\paragraph{A further timing check.}
On 1,686 new questions we found no increase in 299,252 combined comparisons. Running the same analysis separately on three shards gave three one-to-two increases, all under strict grading with one fix. Two used the same calls. Both disappeared on remeasurement with grades and confidence unchanged. On this pair, changing one reviewer time on the original run could eliminate the increase even without crossing a deadline. Starting from the repeat, at least three substitutions were necessary to restore it with draft times and timeliness fixed (\cref{app:newexclusions,app:localtime}). These findings concern very small supports. In these new panels the pooled optimum never needed four.

\paragraph{What if the update is only unlikely?}
Allow the updater any distribution with probability at most $\rho$ on the named set. Take the expectation \emph{after} comparing with the better endpoint for each realized update. In the 512-question case the optimal guarantee in points is $\max\{10.5,11-3\rho/4\}$. The pair is necessary exactly when $\rho<2/3$. For the 27-request example with a positive four-rule start, the improvement is $(1-6\rho)_+/72$. At $1/6$ four rules suffice again.

Even an arbitrarily weak restriction $\rho<1$ can force $2k+2$ rules from four for $k\ge6$ if the table and penalty can depend on $\rho$. On the \emph{fixed} 35- and 990-request tables in \cref{tab:frontier}, a strict win requires $\rho<53/72$ and $\rho<1/1808$, respectively. \Cref{app:probability} proves these thresholds and gives the curves for the nine changes in the original and supplementary panels. We do not estimate these probabilities from the data.

\paragraph{What such a certificate means.}
The timer whose lead disappears after three targeted fixes uses a 1.5B draft and 4B review. The measured mean lead over waiting is $.00085$ with a player-group bootstrap interval of $[-.00172,.00324]$. Launching the 4B solver at time zero beats the timer by $.01221$. The timer's lead over waiting changes sign under alternative grades. The robust game isolates a comparison after the draft and does not make this timer a competitive substitute for direct launch.
\section{When does a group budget matter on recorded calls?}\label{sec:quota-audit}

A large change after a single deletion was difficult to find in \cref{sec:emp}. A restriction on a group can rule out many placements at once. We return to the same calls and ask how much this changes the payoff available with just two rules.

\paragraph{Panels and budgets.}
The primary group $D$ is the set of timely review errors on correct drafts. It is a property of the initial labeled table. Two comparisons group errors at or above the lower median of draft confidence or of review duration among timely errors. Ties stay together. The two comparisons align with one of the orders and so have a three-rule upper bound at $\Delta\ge0$.

We evaluate the entire support curve on the 92 of 180 main panels and 100 of 194 supplementary panels where waiting initially weakly beats submission. These counts include both timing scopes and all available grading variants. We include every pair
\[
              0\le\ell<|D|,\qquad \ell<k\le\ell+|U|.
\]
This gives $|D|\,|U|$ pairs per panel and grouping. Total caps below $\ell+1$ make the group cap redundant. Those above $\ell+|U|$ cannot permit more changes. We retain $\ell=0$ and the upper endpoint. Each pair is compared with the pooled game at the same $k$. All numbers count deterministic comparisons on fixed tables. They carry no interpretation as independent replications or as frequencies of real updates.

\begin{table}[t]
\centering\small
\caption{Group restrictions on the panels with $\Delta\ge0$. \emph{Higher} counts value increases. \emph{More} counts increases in minimum optimal support. The last two columns count cases and distinct panels where optimality requires more than two rules.}\label{tab:group-audit}
\begin{tabular}{@{}llrrrrr@{}}
\toprule
Panels & Group & Pairs & Higher & More & Need $>2$ & Panels with $>2$\\
\midrule
Main & Spoils & 15,306,600 & 653,494 & 30,365 & 7,188 & 19/92\\
 & Confidence & 27,560,978 & 1,984,406 & 4,681 & 0 & 0/92\\
 & Duration & 27,560,978 & 914,266 & 87,512 & 0 & 0/92\\
\midrule
Supplement & Spoils & 1,362,270 & 63,486 & 5,777 & 740 & 22/100\\
 & Confidence & 1,811,566 & 297,304 & 608 & 0 & 0/100\\
 & Duration & 1,811,566 & 120,981 & 2,387 & 1 & 1/100\\
\bottomrule
\end{tabular}
\end{table}

\paragraph{How much do two rules leave on the table?}
Of the 7,188 main spoil comparisons requiring more, 6,462 required three, 526 four, 196 five and four required six. Two rules still won in 5,679 of the 7,188. In the remaining 1,509, no strict win was possible at size two. The largest loss from using two rules across all main spoil comparisons was $9.5$ points on 3,813 requests, less than $0.0025$ points per request. It occurred with three rules at the optimum. The largest support and the largest payoff loss pick out different cases. A duration threshold needed three rules in one supplementary comparison, attaining the order-aligned bound (\cref{app:group-check}).

\begin{figure}[t]
\centering
\includegraphics[width=\linewidth]{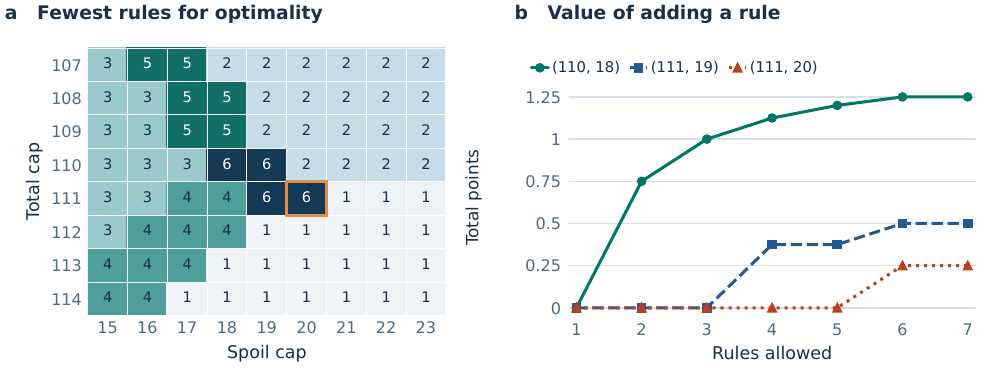}
\caption{A local view of the main panel needing six rules. Left, minimum optimal support at each total and spoil cap. The outlined cell has $(k,\ell)=(111,20)$. Right, total point guarantees as the support limit varies. The legend gives $(k,\ell)$. The panel and neighborhood were selected after the sweep.}
\label{fig:observed}
\end{figure}

\paragraph{One quarter of a point.}
Take the \model{SmolLM3-3B} draft, \model{Phi-4-mini-instruct} review and historical grades on the 3,813 jointly timely calls. Of 1,575 review errors, 495 are spoils. At $(111,20)$, waiting is pooled-optimal. Under the group restriction the best guarantee is exactly $1/6$ of a correction, or $1/4$ of a point over the whole panel. All six rules are necessary for a strict win. The certificate in \cref{app:group-check} gives both bounds without relying on floating-point equality. Waiting starts ahead by 187 corrections, so \cref{prop:signed} also covers up to 187 new review mistakes at the original clocks.

\paragraph{Sensitivity of the selected example.}
Changing just the cap from 20 to 21 removes the win (\cref{fig:observed}). At the original caps, including late calls reduces the minimum optimal support to two. Regrading with \model{Qwen3.5-9B} gives one under either timing scope. On the matched subset and repeated calls, rescale $k$ by the ratio of error counts and $\ell$ by the ratio of spoil counts, rounding each to the nearest integer. The timely comparisons then have caps $(13,2)$ and $(12,2)$ respectively, both with value zero. The six-rule effect is specific to a choice of labels, rows and budgets.

\subsection{Coarsening the confidence score}\label{sec:precision}
A strictly increasing recalibration preserves every gate. Pooling scores into ties can remove gates. The optimal guarantee can then only decrease or stay constant. The number of rules needed to attain it can move in either direction (\cref{th:merge}).

We repeat the main comparison on spoils with five transformations of the draft's token probability score. Three round to the nearest tenth, hundredth or thousandth. The fourth fits a nondecreasing least squares calibration map to historical grades on the timely drafts of the 2,048 calibration questions, separately by draft model. We extend the fit as a step function taking the preceding fitted value between training levels. Finally, to study exact empirical calibration, we fit a separate map on each evaluation panel itself. This last comparison uses evaluation grades for fitting. All comparisons keep the original answers, labels, times and budgets.

\begin{table}[t]
\centering\small
\caption{The same 15,306,600 pairs of total and spoil budgets on 92 panels with different gate menus. Levels is the median number of distinct scores. Wins counts positive optimal guarantees. Need $>2$ counts optima requiring more than two rules. New counts those among them for which two rules sufficed on the original menu. Max is the largest minimum optimal support.}\label{tab:precision}
\begin{tabular}{@{}lrrrrr@{}}
\toprule
Score & Levels & Wins & Need $>2$ & New & Max\\
\midrule
Original & 3,900 & 5,501,539 & 7,188 & & 6\\
Tenths & 10 & 873,575 & 3,139 & 1,457 & 5\\
Hundredths & 89 & 2,393,991 & 6,043 & 755 & 6\\
Thousandths & 678 & 4,632,547 & 6,587 & 257 & 6\\
Calibration fit & 22 & 4,367,859 & 5,844 & 1,333 & 7\\
Same-panel fit & 27 & 5,494,973 & 7,630 & 792 & 6\\
\bottomrule
\end{tabular}
\end{table}

\paragraph{From one rule to seven.}
All five transformations erase the six-rule win in \cref{fig:observed}. Yet the fit on different questions creates a seven-rule case. Take the same 3,813 timely calls with 9B grades and $(k,\ell)=(129,54)$. There are 1,047 initial review errors, including 528 spoils. A single rule with the original score attains nine points. With the fitted score, every policy of size at most six fails to win. Seven rules give $3/14$ of a point. These last two conclusions hold for \emph{every} monotone interpolation of the fitted levels (\cref{app:precision}). Access to fewer cutoffs both lowers the attainable score and makes that smaller score harder to attain. The case was found in a sweep. It illustrates a possible effect of the score representation and supplies no estimated frequency of its occurrence.

\subsection{What if the budgets come from another reviewer?}\label{sec:swaps}

The full sweep treats every budget as equally worth checking. To see where recorded alternatives fall, hold the draft, confidence and initial review timing fixed. Compare every ordered triple of distinct draft, initial reviewer and alternative on the seven-model panel. On the new-player panel retain the 1.5B draft and take all six ordered pairs of distinct reviewers. Across both grading rules and timing scopes this gives $(210+6)\times2\times2=864$ comparisons. Scopes are selected using the original calls.

Among initial timely review errors, count those answered correctly by the alternative as $k$ and the subset on correct drafts as $\ell$. Also count the $b$ initial timely correct reviews that the alternative gets wrong. The pair $(k,\ell)$ is the smallest componentwise budget covering the observed fixes. It is known only after looking at the alternative. A measured mask need not be the worst placement within these counts.

\paragraph{Fixes alone.}
Among the 424 comparisons with $\Delta\ge0$, imposing the observed spoil cap never raised the pooled value at the observed $k$. Loosening the total cap can change this answer (\cref{app:group-check}). Among the other 440, only one value increased, from $-11959/143$ to $-14905/179$ in correction units. This was the timely \model{Qwen3-4B} draft and \model{Phi-4-mini} review under 9B grading, with \model{SmolLM3-3B} as the alternative. It fixed 517 errors including 382 spoils and broke 536 previously correct answers. Both guarantees were negative.

\paragraph{New mistakes.}
All 864 comparisons had $b>0$. We therefore recompute the unrestricted optimum allowing up to $b$ adverse changes as well as the observed correction budgets, using \cref{prop:signed}. We include all cutoffs. The dominance test based only on $S_j$ can remove a useful rule when a later rule would accept additional regressions. Under the two-sided budgets, the spoil cap never raised the value, and the number of strictly positive guarantees fell from 317 to 63 (\cref{tab:both-sides}). The value declined in 607 comparisons. Of the 424 waiting-leading or tied comparisons, 200 had $b\le\Delta/h$ and therefore could not be affected.

\begin{table}[t]
\centering\small
\caption{Signs of the best unrestricted guarantee under observed counts, with the spoil cap. Each row contains 216 comparisons. The two-sided model permits adverse changes anywhere among the initially correct timely reviews. The cap on fixes still applies only to old spoils.}\label{tab:both-sides}
\begin{tabular}{@{}llrrrrrr@{}}
\toprule
&&\multicolumn{3}{c}{Fixes only}&\multicolumn{3}{c}{Fixes and new errors}\\
\cmidrule(lr){3-5}\cmidrule(l){6-8}
Scope & Grades & Positive & Zero & Negative & Positive & Zero & Negative\\
\midrule
Full & Aliases & 109&54&53&29&70&117\\
Full & 9B & 127&46&43&34&76&106\\
Timely & Aliases & 40&116&60&0&92&124\\
Timely & 9B & 41&118&57&0&100&116\\
\midrule
Total &&317&334&213&63&338&463\\
\bottomrule
\end{tabular}
\end{table}

A loss of guarantee is a worst-case statement. It does not imply that the measured alternative itself causes a loss. We check the distinction by replaying the changes on the same calls.

\paragraph{Replaying the measured changes.}
For each of the 317 positive fixes-only guarantees, keep the entire set of optimal lotteries. Evaluate each lottery on the corrections \emph{and} new mistakes actually made by the alternative reviewer. The benchmark uses the better endpoint on that replacement. One replay retains the original service times. Another substitutes the measured alternative times, holding the selected requests fixed. Both optimize over all original real cutoffs, including ties between different cutoffs on the original calls (\cref{app:range}).

\begin{table}[t]
\centering\small
\caption{Number of comparisons in which all, some but not all, or none of the fixes-only optimizers beat the better endpoint after replacement. Rows are grouped by the sign of the best two-sided guarantee at \emph{fixed} times. The alternative times affect only the last three columns.}\label{tab:placements}
\begin{tabular}{@{}lrrrrrrr@{}}
\toprule
& &\multicolumn{3}{c}{Original times}&\multicolumn{3}{c}{Alternative times}\\
\cmidrule(lr){3-5}\cmidrule(l){6-8}
Two-sided guarantee & Cases & All & Some & None & All & Some & None\\
\midrule
Positive & 63 &46&0&17&46&0&17\\
Zero or negative & 254 &105&3&146&111&3&140\\
\midrule
Total &317&151&3&163&157&3&157\\
\bottomrule
\end{tabular}
\end{table}

Two errors of interpretation are possible (\cref{tab:placements}). First, in 105 of the 254 comparisons that lost their guarantee, \emph{every} original optimizer still won on the measured changes at fixed times. Another placement within the same budgets can be much worse. Second, in 17 of the 63 comparisons still admitting a robust win, \emph{every} original optimizer lost on those changes. In those 17 cases even choosing among ties with knowledge of the alternative would not have worked.

For example, consider the full 4,096-question panel under historical grading, with a \model{Qwen2.5-3B} draft and a \model{Qwen2.5-1.5B} review. Replacing the reviewer by \model{Qwen2.5-0.5B} fixed 38 errors, including 25 spoils, but broke 1,711 previously correct reviews at the original times. The fixes-only guarantee was 64 corrections. Every optimizer for that game earned $-197$ on the measured replacement. Optimizing for both directions guaranteed $1/3$ of a correction. The example was selected after the replay.

The two-sided unrestricted problem is a linear program. With a support limit, the very same three counts give a hard problem even with timely reviews and a calibrated draft confidence (\cref{th:signedhard}). Neither result makes the measured counts available in advance.

\paragraph{Net direction changes the interpretation.}
For 430 comparisons there were more fixes than new errors at the original clocks. The remaining 434 had fewer. The split was chosen after the replay. All 17 losses despite an available robust win occurred in the second group. In the first group 82 comparisons had positive fixes-only value. Every fixes-only optimizer won at the original clocks in 80 of these. In the other two the choice of optimizer mattered. No comparison in the first group made all such optimizers lose.

The two exceptions came from the same \model{Qwen2.5-7B} draft, \model{SmolLM3-3B} review and \model{Phi-4-mini} alternative under 9B grading. The replacement fixed 487 errors including 400 spoils and broke 472 correct answers. The range in corrections at fixed clocks was $[-1,5]$ on the timely subset and $[-1/3,2/3]$ on the full panel. At the alternative clocks the respective ranges were $[-4/3,13/3]$ and $[1,2]$. These are two views of one model triple.

\paragraph{How much can be assumed about an improvement?}
In the 430 comparisons with $k>b$, retain the same upper bounds on fixes, fixes of spoils and new mistakes, but require at least as many fixes as new mistakes. This includes no change. We also condition on the exact counts of fixes and new errors. The latter fixes the better endpoint, which alone guarantees at least zero. The fixes-only family and the exact-count family are generally incomparable. All these counts are measured retrospectively.

\begin{table}[t]
\centering\small
\caption{Gains in reviewer accuracy at the original clocks. Each row uses the same 430 comparisons. The last two columns split the positive guarantees by timing scope, with 215 comparisons per scope. The third row adds nondegradation to the second.}\label{tab:conditions}
\begin{tabular}{@{}lrrrrr@{}}
\toprule
&\multicolumn{3}{c}{Optimal guarantee}&\multicolumn{2}{c}{Positive}\\
\cmidrule(lr){2-4}\cmidrule(l){5-6}
Assumption&Positive&Zero&Negative&Full&Timely\\
\midrule
Fixes only, upper bounds &82&168&180&66&16\\
Both directions, upper bounds &29&169&232&29&0\\
Nondecreasing accuracy &44&198&188&44&0\\
Exact fixes and new errors &92&338&0&92&0\\
All three counts exact &92&338&0&92&0\\
\bottomrule
\end{tabular}
\end{table}

Knowing that the reviewer does at least as well increases the guarantee in 150 comparisons and creates 15 wins. Fixing the two totals increases it in 188 comparisons relative to the nondecreasing case, creating 48 wins (\cref{tab:conditions}). The same counts can conceal a very large set of placements. We next ask whether the specific information about which answers \emph{used} to be right contributes anything once the final count is known.
\subsection{Two candidate rules without review grades}\label{sec:extreme}

If the final number of correct timely reviews is known, how much information do the old review grades add? Two very simple policies give a lower bound. To choose them offline we need the recorded clocks, draft labels and rule menu. Their execution uses the same timer or confidence information as before.

For rule $j$ let $D_j$ be all timely draft rows on which it discards the review, including cases where the review would be late. Let $A_j$ be the complementary rows on which it waits for the review or the deadline. Define
\begin{align}
 w_j&=\sum_{i\in D_j:\ d_i\ge e_i} b_i/h
           -|\{i\in D_j:d_i<e_i,\ b_i=-c\}|,\nonumber\\
 p_j&=-\sum_{i\in A_j:\ d_i\ge e_i} b_i/h
           -|\{i\in A_j:d_i<e_i,\ b_i=1\}|.\label{eq:simple}
\end{align}
These are the gains over waiting if every timely review is right and over submission if every timely review is wrong, respectively. Write $w_*=\max_j w_j$, $p_*=\max_j p_j$ and $t=-\Delta/h$.

\begin{proposition}[Two pure lower bounds]\label[proposition]{prop:simple}
If every update has net change between $g_-$ and $g_+$, a single rule guarantees at least
\begin{equation}\label{eq:extreme}
 \max\{w_*-(t-g_-)_+,\ p_*-(g_+-t)_+\}.
\end{equation}
If only the final number of correct timely reviews is specified, the bound is the exact pure optimum. The choice between the two rules depends on that number through just one threshold.
\end{proposition}
\begin{proof}
The comparison with waiting always gives at least $w_j$, and the comparison with submission gives at least $p_j$. Switching to the better endpoint costs at most the respective subtracted terms. For the second claim write $m=|R|+g$ for the prescribed final number. A worst placement for a pure rule puts as many of these $m$ correct reviews as possible on the timely reviews it discards. Thus either all such discarded reviews are correct or all timely reviews the rule accepts are wrong. One of the two bounds for that rule is exact. Maximize over rules. The $w_*$ rule is optimal among pure rules if $g\ge t+p_*-w_*$, and the $p_*$ rule is optimal if the inequality is reversed. Equivalently compare $m$ with $|R|+t+p_*-w_*$. The quantity $|R|+t$ uses just the draft scores and the number of timely reviews.
\end{proof}

The qualification about pure rules matters. For example take $c=1$, two timely correct drafts at ranks $(1,0),(0,1)$ and two wrong drafts with late reviews at $(0,0)$. The ranks use the actual triggers $T_i$ from \cref{eq:jump}. Require exactly one correct timely review, in either position. The endpoints tie. Both interior rules can earn zero in the worst case. Mixing them equally earns $1/2$ against either placement. On an all-timely table both terms in \cref{eq:simple} are nonpositive and each maximum is zero.

\paragraph{An empirical equality.}
In \emph{all 864} comparisons, the pure lower bound at the measured final count equals the unrestricted optimum with all three counts $k,\ell,b$ prescribed exactly. The latter is an upper bound even for a randomized policy told just the final count, since knowing all three counts restricts placements further. Thus every intermediate choice of these restrictions gives the same value. In particular the extra information about which initial errors were spoils has no value here once the final count is prescribed. All 208 positive values occur on the full panels. For the 430 comparisons with a net increase, the 92 positive values come from 40 original panels.

For 863 comparisons it sufficed to use the rule for the endpoint that led after the update. For the exception, the full historical panel with a \model{Qwen2.5-1.5B} draft, a \model{Qwen2.5-7B} review and a \model{SmolLM3-3B} replacement, the $183$ fixes and $919$ new errors gave submission a lead of $7/3$. Here $p_*=1/3$, yet $w_*=22/3$ more than covered the switch of benchmark. The optimal guarantee was five corrections.

\paragraph{Uncertain counts.}
In 397 of the 864 comparisons with separate upper bounds on fixes and new errors, the same endpoint weakly led throughout. In all 397 the corresponding rule in \cref{eq:simple} attained the unrestricted optimum. Of the 63 positive guarantees, 60 came from these comparisons. A pure rule won in all 63 and was optimal in 62. In the remaining case, using a \model{Qwen2.5-1.5B} draft, a \model{Qwen2.5-3B} review and a \model{Qwen3-4B} alternative with 9B grading, a pure rule guaranteed one correction. The unrestricted optimum was $5/4$. A pure guarantee is a multiple of $1/3$, so one was best among pure rules.

These equalities concern particular update families on recorded data. For example, under a fixes-only budget, 181 of the 621 comparisons with a common better endpoint had value strictly above the corresponding rule in \cref{eq:simple}. A strict improvement can thus depend on which changes are assumed possible.
\subsection{What transfers to different questions?}\label{sec:transfer}

The optimizations above use the same requests to choose and to score a policy. We next select and freeze policies on 2,048 calibration questions and evaluate on the 4,096 principal questions. This is an exploratory transfer analysis. We devised the comparison after looking at the principal panels. No evaluation question enters the calibration optimization. The two sets also use separate player groups. We use all 210 ordered triples of distinct models on the seven-model panel, full timing scope and historical grading for calibration.

\paragraph{Information at selection.}
An \emph{old} policy uses the initial reviewer on the calibration calls. A \emph{pilot} policy may also inspect the alternative answers on those calls at the old clocks. For each choice of reviewer, select the better endpoint, a pure rule maximizing observed score, or the rule from \cref{eq:simple} for the leading endpoint. Two more policies use the pilot counts $k,\ell,b$ as upper bounds on changes to the old calibration reviewer. They maximize the two-sided guarantee, either over pure rules or allowing lotteries. This last comparison isolates the effect of relaxing the support constraint on a fixed optimization problem.

\begin{table}[t]
\centering\small
\caption{Transfer to the principal evaluation with historical grades. Each entry is the mean total point gain over the better endpoint on 4,096 requests across 210 ordered triples, followed by the number of strict wins. The first two columns score the recorded alternative. The last pair of columns takes a worst placement at the original clocks with the counts \emph{on the evaluation questions}.}\label{tab:transfer}
\begin{tabular}{@{}lrrrrrr@{}}
\toprule
 & \multicolumn{2}{c}{Original times}&\multicolumn{2}{c}{Alternative times}&\multicolumn{2}{c}{Worst placement}\\
\cmidrule(lr){2-3}\cmidrule(lr){4-5}\cmidrule(l){6-7}
Calibration objective & Mean & Wins & Mean & Wins & Mean & Wins\\
\midrule
Old endpoint & $-324.21$ & 0 & $-302.93$ & 0 & $-479.59$ & 0\\
Old observed score & $-165.96$ & 79 & $-188.47$ & 88 & $-441.64$ & 2\\
Old endpoint rule \eqref{eq:simple} & $-312.65$ & 43 & $-294.99$ & 47 & $-474.47$ & 8\\
\midrule
Pilot endpoint & $-0.27$ & 0 & $-2.80$ & 0 & $-478.50$ & 0\\
Pilot observed score & $56.45$ & 140 & $58.42$ & 142 & $-365.50$ & 3\\
Pilot endpoint rule \eqref{eq:simple} & $1.32$ & 65 & $-3.98$ & 61 & $-476.48$ & 8\\
\midrule
Two-sided, pure & $0.55$ & 101 & $9.75$ & 109 & $-202.87$ & 7\\
Two-sided, unrestricted & $-40.27$ & 66 & $-30.10$ & 78 & $-183.83$ & 3\\
\bottomrule
\end{tabular}
\end{table}

\paragraph{Different objectives give different rankings.}
On calibration, randomization strictly improved the optimum in 119 triples. In all 119 the leading endpoint could change within the budget and even the improved guarantee was negative. There were 30 positive calibration optima, all attained by a single rule. Of the 30 chosen unrestricted optimizers in these cases, 13 won on the actual changes at the original times on the evaluation set. Only three still guaranteed a win under the evaluation budgets.

On average the unrestricted policies improved the worst placement score by $19.04$ points over the pure policies, yet lost $40.82$ points relative to them on the recorded changes at the original times (\cref{tab:transfer}). These differences are $0.00465$ and $-0.00997$ per request. The worst placement score rose in 75 comparisons and fell in 56. The recorded score rose in 31 and fell in 103. The median paired difference was zero for both objectives. Pilot optimization of the observed score did best on average on the measured replacements. It left more exposure to adverse placements. These comparisons give no reason to prefer the same policy for the two objectives.

\begin{figure}[t]
\centering
\includegraphics[width=\linewidth]{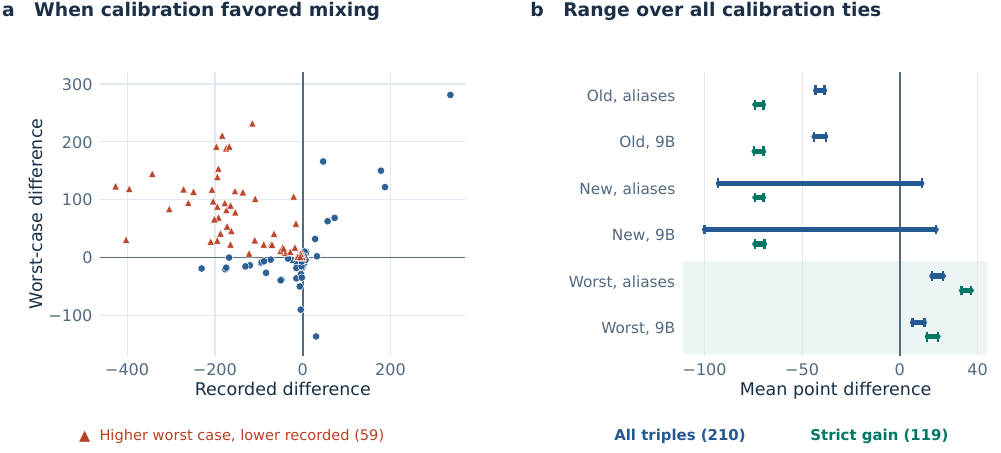}
\caption{Changes in evaluation points, unrestricted minus pure, for the last two rows of \cref{tab:transfer}. (a) Each point is one of the 119 triples with a strict calibration gain. At original clocks with historical grading, 59 improved the worst placement score and lost on the measured changes. Points can coincide. (b) Mean differences over every way of breaking calibration ties, for all triples and the same 119. Old and new use recorded replacements at the original and alternative clocks. Worst uses adverse placements at the original clocks. The bars join attainable extrema and have no sampling interpretation.}\label{fig:transfer}
\end{figure}

\paragraph{Sensitivity.}
With measured alternative times the average recorded difference between the last two policies was $-39.85$ points. Regrading the evaluation questions with \model{Qwen3.5-9B}, without refitting, gave $-41.05$ at the original times and $+8.99$ on worst placements. At the original times under historical grading, omitting all triples involving any one model left 120 triples. Across the seven omissions the mean recorded difference ranged from $-63.03$ to $-29.32$ and the worst placement difference from $11.52$ to $27.60$. These are dependent comparisons. Even the most favorable resolution of all calibration ties leaves a mean recorded deficit of $38.54$ points at the original times with historical grades (\cref{tab:ties}). Every resolution also leaves a mean \emph{advantage} on worst placements, between $16.46$ and $22.31$ points. In 53 triples both statements hold individually for every tie choice. At the alternative times the recorded range across all 210 triples includes zero. In the 119 triples where randomization strictly improves the calibration guarantee, the mean deficit persists for every resolution of ties under both clocks and grades.

\paragraph{A comparison fixed before new data.}
We subsequently froze 360 fitted triples and tested them on 1,686 further questions. On the original 210 triples the rule in \cref{eq:pilotfloor} with $\alpha=0$ maximizes pilot score subject to the best single-rule guarantee. Against its matched pure control it gained $3.56$ quiz points per 1,000 requests using measured replacement times and lost $3.08$ against worst placements. Both median differences were zero. The single rule fitted to the pilot score alone beat the lottery by $6.65$ on measured replacements. Of 30 overlapping forecasts on a held-back replacement, even the wider count limits missed all 30 regression counts. \Cref{app:prospect} reports the locked comparisons, failures and additional timing analysis.
\clearpage
\section{From the number of rules to the stability of their probabilities}\label{sec:bridge}
There are two ways a good guarantee can conceal a large implementation change.
In the exclusion problem the menu and the payoffs stay fixed, but one scenario is removed. A small increase in the value may require many more rules.
We now hold \emph{every} scenario fixed, impose the rule limit in advance and vary only the attainable probabilities. Even two rules suffice for a new obstruction.

\paragraph{Private bits and named outcomes.}
A router with two fair bits has four equally probable slots. With a third bit it can duplicate each slot and preserve every conditional score. Thus the best guarantee cannot go down. A person who faces one particular model update, however, receives the score on that update. Can a strict improvement in the guarantee force a loss on that very same update, again and again? We require the loss to vanish and ask how much of the guarantee this costs.

\paragraph{The two problems have different quantifiers.}
The probability bounds in \cref{app:mindelta} ask for one denominator large enough to express \emph{an} optimum. Here the denominator is imposed at every level. A distribution with a small odd denominator may never occur exactly. Even comparing the optimizers on two consecutive levels can miss an incompatibility that appears only over the whole sequence.

We first state the criterion in a general game and return to the timeout model. We then examine the case of a release service with a stable model, one trial model and an integer number of replicas. Both applications impose a support constraint. Only the second requires both versions to receive positive mass. For the deployment, the named scores are class recalls. The common mathematical object is a lottery with a vector of scores.

\subsection{A three-class example}
A classifier runs on four replicas. The base model runs on one and a candidate on three. Both versions must stay in service while the release is under evaluation. With eight replicas the operator can preserve the old split, adjust it, or evaluate a different release. Reoptimizing for worst-class recall can only improve its guarantee on a fixed table. But can the extra flexibility itself force a particular class to lose, and what would it cost to prevent this?

Consider the following counts of correct predictions out of 40 on each of three classes. Each request goes to one uniformly random replica.

\begin{figure}[ht]
\centering
\begin{minipage}{.46\linewidth}\centering\small
\begin{tabular}{lrrr}
\toprule
Version & Class 1 & Class 2 & Class 3\\
\midrule
Base & 16 & 40 & 40\\
Candidate X & 36 & 20 & 20\\
Candidate M & 31 & 25 & 40\\
\bottomrule
\end{tabular}
\end{minipage}\hfill
\begin{minipage}{.52\linewidth}\centering
\begin{tikzpicture}[x=.90cm,y=.62cm,font=\footnotesize]
\node[anchor=west,inner sep=0pt,text=teal] at (-.70,5.40){Worst-class recall (\%)};
\node[anchor=west,inner sep=0pt,text=warm] at (-.70,2.43){Recall of class 3 (\%)};
\foreach \y/\v in {3.10/68,4.00/69,4.90/70,0/70,.925/85,1.85/100}{
 \draw[gridgray,line width=.42pt] (0,\y)--(7,\y);
 \node[left=2pt,inner sep=1pt,text=ink] at (0,\y){\v};
}
\draw[teal,line width=1.05pt] plot coordinates {(0,3.2125)(1,3.775)(2,4.478125)(3,4.61875)(4,4.79453)(5,4.82969)(6,4.87363)(7,4.88242)};
\draw[warm,line width=1.05pt] plot coordinates {(0,1.85)(1,-.077083)(2,1.85)(3,.01927)(4,1.85)(5,-.00482)(6,1.85)(7,.00120)};
\foreach \i/\a/\z in {0/3.2125/1.85,1/3.775/-.077083,2/4.478125/1.85,3/4.61875/.01927,4/4.79453/1.85,5/4.82969/-.00482,6/4.87363/1.85,7/4.88242/.00120}{
 \fill[teal] (\i,\a) circle (1.6pt);
 \draw[warm,line width=.95pt,fill=white] (\i,\z) circle (1.7pt);
}
\foreach \i/\v in {0/4,1/8,2/16,3/32,4/64,5/128,6/256,7/512}{
 \node[below,inner sep=2pt] at (\i,-.13){\v};
}
\node[anchor=north,inner sep=0pt] at (3.5,-.88){Number of replicas};
\end{tikzpicture}
\end{minipage}
\caption{A constructed deployment with 40 items per class. At each doubling the best minimum recall strictly increases. The same class repeatedly loses about 30 percentage points. Every optimizing allocation is unique. The two axes differ in scale.}
\label{rrfig:roll}
\end{figure}
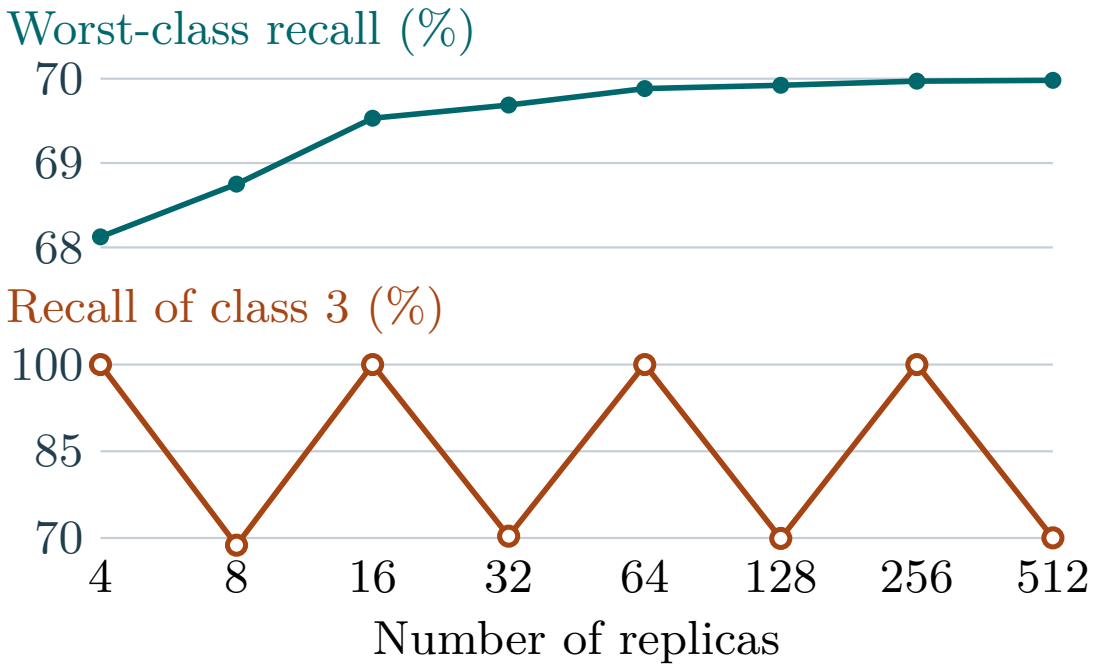

With four replicas the best active rollout uses three copies of M. At eight it uses five of X. Worst-class recall rises from $68.125\%$ to $68.75\%$, yet class 3 falls from $100\%$ to $68.75\%$. This continues on the \emph{same} data at arbitrarily high precision (\cref{rrfig:roll}). No tie-breaking rule can help.

The constraint occurs in basic canary deployments. Without managed traffic routing, an operator can use integer replica counts to split load between a base and a trial version \citep{argocanary}. A fixed setting can avoid candidate switches. In this example requesting $80\%$ for M suffices at every size $B=4,8,\ldots$, at the smallest possible eventual bound of $1/(20B)$ on lost worst-class recall. Scaling itself does not replace a candidate. When retaining the entire split is feasible it gives zero expected regression. The practical question is how much improvement this gives up.

\section{The Price of Stable Refinement}\label{rrsec:price}
Consider any finite game. A pure decision $j$ has rational payoff $A_{\omega j}$ in scenario $\omega$ from a nonempty finite set $\Omega$. For this part let $x$ be a probability vector, $G(x)=Ax$ its entire payoff vector and
\[
  F(x)=\min_\omega G_\omega(x),\quad
  D(x,y)=\|[G(x)-G(y)]_+\|_\infty .
\]
Here $D$ measures the largest loss relative to an incumbent on the \emph{same} scenario. It is the positive part of worst-case baseline regret \citep{petrik}. It satisfies the directed triangle inequality. Both policies are evaluated in expectation. The adversary sees their probabilities, never their private draws.

Fix an integer cap $r\ge1$. For integer $B\ge1$ let $\mathcal X_B$ contain distributions on at most $r$ decisions with $Bx$ integral. Put $V_B=\max_{x\in\mathcal X_B}F(x)$ and use $V_\infty$ for the value without the grid at the same support bound. Grids at $B=2^m$ are nested. A sequence $x_m\in\mathcal X_{2^m}$ is \emph{stable} if $D(x_m,x_{m+1})\to0$. We ask for the smallest asymptotic sacrifice relative to the best attainable guarantee \emph{at each precision},
\begin{equation}\label{rreq:price}
 c_*=\inf_{\text{stable }(x_m)}
       \limsup_{m\to\infty} 2^m\bigl(V_{2^m}-F(x_m)\bigr).
\end{equation}
The factor $2^m$ is natural. Rounding a continuous optimizer on its support to adjacent counts loses at most $O(2^{-m})$ and gives a stable sequence. The issue is the constant, including whether it can be zero.

\subsection{A finite test}
A support $S$ is a nonempty set of at most $r$ decisions. Its simplex $\Delta_S$ includes the boundary. Keep all $S$ for which $\max_{\Delta_S}F=V_\infty$ and write
\[
 P_S=\{G(x): x\in\Delta_S,\ F(x)=V_\infty\}.
\]
These are rational polytopes. Let $V_{S,B}$ be the best grid value within $\Delta_S$. Other supports have a fixed continuous gap and eventually cannot compete.

\begin{lemma}[Periodic loss]\label[lemma]{rrlem:phase}
On retained supports, $B(V_B-V_{S,B})$ is eventually periodic as a function of $B$ over positive integers. Along powers of two it therefore has a finite repeating list of values $e_{S,h}$ indexed by a common phase $h$.
\end{lemma}
\begin{proof}
Subdivide each simplex according to which scenario attains the minimum. Let $L$ clear the denominators of all vertices of these cells. Appending $L$ slots at a maximizing vertex increases the optimal total payoff by at least $L V_\infty$. Conversely, take an optimum at $B+L\ge rL$ slots on a retained support. Within its cell it is a convex combination of at most $r$ vertices. Some coefficient is at least $L/(B+L)$. Subtract $L$ copies of this vertex in count units. The remaining $B$ slots have integer counts and stay in the same cell after normalization. By affinity the loss in total payoff is at most $L V_\infty$. Thus $B(V_\infty-V_{S,B})$ repeats modulo $L$. Subtract the minimum such loss to get the assertion. Doubling modulo $L$ eventually cycles.
\end{proof}

The period may be very large. This elementary instance of parametric integer programming \citep{shen} supplies the input to the stability test. For a price $c\ge0$ define
\[
 U_h(c)=\bigcup_{S:\ e_{S,h}\le c} P_S .
\]
Each union includes only retained supports. Intersections compare \emph{payoffs}. Two different lotteries can agree on every scenario.

\begin{theorem}[Stability price]\label[theorem]{rrth:price}
For every finite rational game,
\begin{equation}\label{rreq:test}
 c_*=\min\{c\ge0:\ \bigcap_h U_h(c)\ne\varnothing\}.
\end{equation}
At this price there is a sequence with loss at most $c_*/B$ for all sufficiently large $B=2^m$ and with $\|G(x_m)-G(x_{m+1})\|_\infty=O(1/B)$. Below this price every sequence respecting the eventual loss bound has strictly positive lower time-average $D$.
\end{theorem}
\begin{proof}
The right side is attained among finitely many premiums $e_{S,h}$. At that price choose a common rational payoff vector $u$. For each phase choose an eligible support and a rational maximizer $p_h$ giving $u$. Such choices exist by rational linear feasibility. Refine the cycle modulus to clear all these probabilities as well. For each recurrent residue take one sufficiently large grid optimum \emph{within the selected support}. On a later visit to that residue append enough copies of $p_h$ to fill the additional slots. The counts are integral. Concavity and periodicity give the required value, and only the original bounded number of slots can cause a deviation from $u$. All constants here may depend on the game.

Conversely, fix $c$ below the test threshold. For any sequence within $c/B$ of $V_B$, the distance of $G(x_m)$ from $U_h(c)$ tends to zero in the current phase. Indeed, every limit point along a fixed phase and support maximizes $F$ there, and the support premium cannot exceed $c$. With $p$ phases, any choice of one vector per union has diameter at least some $\eta>0$ by compactness and the empty intersection. Hence every sufficiently late block of $p$ consecutive payoffs has diameter at least $\eta/2$. The sum of absolute coordinate changes grows at least linearly in the number of blocks. For each coordinate the sum of increases differs from the sum of decreases by a bounded amount. Total decreases per step are at most $|\Omega|D$. This gives a positive lower time-average. If the limsup in \eqref{rreq:price} were below the threshold, one could choose $c$ strictly in between.
\end{proof}

In particular, zero price is equivalent to the existence of a stable path of \emph{exact} optima. With unlimited support the full simplex is always eligible at zero price. With a cap, even unique grid optima need not admit such a path. This is a fixed-game statement. Constants need not be uniform over table sizes.

\paragraph{Price of the three-class example.}
At candidate share $p$ the guarantee is $.7-|s p-.3|$ for $s=1/2$ on X or $3/8$ on M. Even allowing two arbitrary versions, the pair X,M scores at most $.625$ on class 2. The two optimal peaks at $3/5$ and $4/5$ have different class-3 recalls. Rounding to the nearest count at $B=2^m\ge4$ gives scaled losses $B(.7-V_{S,B})$ of $(1/5,1/10)$ for X and $(3/40,3/20)$ for M, in even and odd phases. Thus \eqref{rreq:test} gives $\min\{1/8,1/20\}=1/20$. This calculation also checks that limiting the rollout to two active versions leaves its optima unchanged.

\subsection{A complexity gap with a common base}\label{rrsec:hard}
The support convention matters. Under the cap $r=2$, either decision can receive zero probability. In an \emph{active} rollout, every admissible pair consists of the base and one candidate, and both must receive at least one slot. Let $c_{\rm act}$ be \eqref{rreq:price} with this feasible set and its own benchmarks, starting at $m=1$. Here we still permit all integer allocations. We will treat percentage controls separately.

\begin{theorem}[Decision complexity]\label[theorem]{rrth:hard}
With at most two scenarios $c_*=0$. In the active model one scenario gives $c_{\rm act}=0$. At the next dimension in each case, deciding zero price is coNP-complete. Specifically, for
\begin{itemize}
\item $r=2$ and three scenarios, or
\item active rollouts and two scenarios,
\end{itemize}
it is coNP-hard to distinguish price zero from exactly $1/31$, even with binary-encoded rational entries in $[1/4,3/4]$ and a common base on every segment maximizing in the continuous closure.
\end{theorem}

With two scenarios under a support cap, a pure rule attaining $V_\infty$ works forever. If none exists, every continuous optimum must equalize the scores. If one were slack, the binding score could be improved within the support, or all supported rules would tie on that score and some single rule would suffice. All maximizing payoff vectors thus coincide. For one active scenario take the best candidate, giving it either one or all but one slot according to whether it is worse or better than the base.

\paragraph{Why the active case changes.}
On a maximizing pair with a strict interior peak at probability $p$, let $a>0$ and $-b<0$ be the adjacent slopes. The eventual loss from the continuous value, multiplied by $B$, is
\begin{equation}\label{rreq:tent}
       d(B)=\min\{a\{Bp\},\, b(1-\{Bp\})\}.
\end{equation}
Only the adjacent counts can be best. A pure optimum forbidden by activity instead pays a constant scaled loss to keep one base replica. These two kinds of loss can exchange order indefinitely.

Here is the reduction in outline. In sixteenths use base $(7,11)$ and challengers $(7+1/p,11-3/p)$, all peaking at $(8,8)$. A further candidate $(8,11)$ can receive at most $B-1$ slots, so it loses one scaled unit. We set the binary digits of each $p$ so that beating this unit in selected phases encodes coverage by arithmetic progressions. A third scenario can impose the same unit loss with an interior peak when pure decisions are allowed. \Cref{rrapp:hard} proves the gap and supplies short certificates for positive price. The gap concerns the coefficient of $1/B$. It implies no constant loss in unscaled recall.

\paragraph{Why require a whole path?}
For any $H\ge2$ a four-scenario game with two rules allowed admits exact optimizers with successive changes $O(1/B)$ on every sufficiently late window of $H$ levels. Yet every infinite exact path repeatedly loses at least $1/2-o(1)$ on one scenario. Locally safe choices conflict on overlaps (\cref{rrapp:window}).

\section{The Price of One Step}\label{rrsec:one}
Even when the asymptotic price is zero, a particular doubling can force a costly change. Define the least loss across two adjacent grids when the allowed drop is $\eta$,
\begin{equation}\label{rreq:two}
 \pi_B(\eta)=\min_{\substack{x\in\mathcal X_B,\ y\in\mathcal X_{2B}\\D(x,y)\le\eta}}
 \max\{V_B-F(x),V_{2B}-F(y)\}.
\end{equation}
This permits planning both policies. An already deployed policy leaves less freedom.

\begin{theorem}[Sharp one-step price]\label[theorem]{rrth:general}
Suppose the payoff range within each scenario is at most one. Let $u=\min(B,\lfloor r/2\rfloor)/(2B)$. Then
\[
          \pi_B(u)\le u/2.
\]
For every $r\ge2$ and even $B\ge r^2$, equality is possible with all scenarios binding at the fine optimum. Each can be uniquely worst at some fine policy.
\end{theorem}
\begin{proof}
A fine optimum has at most $2\min(B,\lfloor r/2\rfloor)$ odd counts. Round half of these up and half down after division by two. This gives a coarse policy at total variation distance at most $u$. All scenario scores change by at most $u$. If the optimal gain on doubling is $\Delta=V_{2B}-V_B$, this choice costs at most $u-\Delta$ on the coarse grid. Keeping a coarse optimum at both precisions costs $\Delta$ on the fine grid. Take the better of the two.

For equality, a target on $r$ ordinary decisions forces the maximal rounding error by parity. A pair of reserve decisions sacrifices half that error. Giving any mass to the reserves forces omission of an ordinary decision, so one cannot interpolate freely between the two solutions. \Cref{rrapp:step} verifies the construction including the scenario ranges.
\end{proof}

\subsection{Does the phenomenon depend on exact ties?}
Draw one offset per decision independently and uniformly from $[-\sigma,\sigma]$, $\sigma>0$. Use it in every scenario at every precision, including in $D$. Let $J$ count decisions and $C$ bound all perturbed within-scenario ranges.
\begin{theorem}[Last large drop]\label[theorem]{rrth:smooth}
For $B=2^m$ and $\tau>0$, the probability that \emph{some} transition between exact optima on adjacent grids at or beyond $B$ has $D\ge\tau$ is at most
\[
             \frac{Jr^2 C^3}{2\sigma B\tau^2}.
\]
On the table in \cref{rrfig:roll} with $r=2$, $\sigma=1/320$ and $\tau=1/4$, this probability times $B$ tends to 30 for even $m$ and 15 for odd $m$.
\end{theorem}
Thus almost surely every exact path eventually has small drops, although there is no deterministic precision cutoff uniform over these perturbations. The proof controls the diameter of the entire set of near-optima by varying one offset at a time (\cref{rrapp:smooth}). This sensitivity test concerns scores, with no sampling assumption on future cases.

\section{When Can We Keep a Pair Forever?}\label{rrsec:game}
Return to the model of a draft and a timed review. Suppose probabilities can be retuned without replacing the rules. For an arbitrary game, \cref{rrth:price} can still require several supports with the same limiting scores. We show why a simpler prescription works for a timed model router.

\paragraph{Model.}
On each of $N$ requests a timer or a confidence gate takes a fast draft or waits for a second model. Correct, incorrect and late answers score $1,-c,0$ respectively. Divide by $1+c$ to make a correction worth one. Use total expected score relative to the better of immediate submission and waiting on the updated table. A scenario fixes up to $k$ timely review errors, at most $\ell$ of them on originally correct drafts, and introduces up to $b$ mistakes on correct timely reviews. The clocks and gates stay fixed. The choices of fixes and mistakes are independent. Let $K,R$ be their attainable maxima and $t$ the initial advantage of immediate submission over waiting.

\begin{theorem}[One permanent pair]\label[theorem]{rrth:poly}
For $r=2$ and fixed rational penalty, one fixed pair attains loss at most $c_*/B$ from some bit
\[
              m_0\le 3\log_2 N+O_c(1)
\]
onward, changing only its probabilities. The coefficient three is sharp even for timers alone. The price and the least such $m_0\ge1$ are polynomial-time computable on explicit tables for any finite menu of binary draft decisions. If $t\le-R$ or $t\ge K$, one bit attains $V_\infty$.
\end{theorem}
\paragraph{Mechanism.}
For a fixed pair the worst advantage over each endpoint is affine on either half of the probability interval. Indeed, within a half the order of request exposures to a correction is fixed. Greedy selection maximizes the cost of the edits. If one bit is insufficient, an optimal pair has a strict interior peak, away from $1/2$. Subtracting the no-edit payoff from each singleton-edit payoff determines the probability of taking each editable draft up to a known baseline correction. At least one such request distinguishes the decisions. This identifies the smaller probability and both rules' actions on every editable request. Thus continuously optimal pairs in the same payoff class have identical losses on the grid. This makes one pair sufficient for the entire cycle. Rational separation and a matching family give the cutoff in \cref{rrapp:routerdetails,rrapp:permanent}.

\subsection{How often does it matter?}
We replay recorded model calls on 5,632 timed quiz questions \citep{quiz,qb} with an error penalty of $1/2$. In a fixes-only audit with $t\le0$, a single rule is optimal at 99.56\% of 15,306,600 budget points. These are unevenly weighted. By \cref{rrth:poly} one bit already suffices for pairs in all 92 panels.

Allowing both fixes and new mistakes, we use 216 ordered triples of models, two request filters and two grading methods, for 864 overlapping settings. We take the replacement's edit counts as caps, without revealing their locations to the policy. Just one setting has $c_*>0$. At two to three bits, however, 84 settings force a drop of at least 11 corrections per 1,000 requests on some admissible update, even allowing both policies to give up one per 1,000. All 84 have $c_*=0$. On the recorded replacement at the original clocks, only 27 of the 84 force a drop and 11 force a gain. These are retrospective comparisons. \Cref{rrsec:finite,rrsec:emp} give the constrained algorithms, tolerances and full results.

\paragraph{Why insist on two active versions?}
Nothing in the answer logs suggests that an operator should commit to multiple rules merely to make the selection problem interesting. The empirical starting point for the next question is the opposite. A single rule often suffices. We therefore study an application where a team has a separate reason to keep two alternatives active. A trial deployment exposes some traffic to a candidate while a stable version continues to serve. We ask how to choose that candidate and the requested traffic share before the capacity is known. A class plays the role of a named scenario. The same guarantee, drop and price definitions now refer to class recalls on the same requests at both capacities.

\section{One Configuration Through a Scale Change}\label{rrsec:canary}
A canary rollout gives a candidate some of a service's traffic. In one vLLM experiment two pods filled the available capacity. The controller had to replace a pod to try a new version \citep{labrollout}. We study this count constraint in basic Argo Rollouts without extra replicas or a traffic manager. We assume a settled pool, both versions active, each request equally likely to reach each replica. The vLLM example itself used load-dependent routing, which would require different analysis (\cref{rrapp:protection}).

The base has scores $a\in[0,1]^d$. Candidate $j$ has scores $b_j$ on the same $d$ scenarios. Its guarantee at share $p$ is
\[
 f_j(p)=\min_i\{(1-p)a_i+p b_{ji}\}.
\]
Write $U_{j,n}$ for its best guarantee at shares $k/n$, $1\le k<n$, and $U_n=\max_j U_{j,n}$. A configuration specifies $j$ and a fraction $w/M$ with integer $0<w<M$. At each size $n$ it requests the closest feasible count to $nw/M$, breaking half ties upward. Here $M=100$ represents whole percentages. The setting remains unchanged across sizes.

\paragraph{Choosing a candidate.}
Given sizes $B,2B$, define
\begin{equation}\label{rreq:can}
 T_B=\min_j\max_{n\in\{B,2B\}}(U_n-U_{j,n}).
\end{equation}
This minimizes the larger regret at the two capacities. It seemingly lets the operator retune the percentage at each size. Can one setting attain it?

\begin{theorem}[One configuration]\label[theorem]{rrth:config}
For $B\ge4$, a single configuration can attain $T_B$ on every table if and only if
\[
 M\ge4B\quad\text{or}\quad 4B-M\text{ is a positive divisor of }B.
\]
In these cases it can attain both optima of its chosen pair. For even $B$, putting $q=1/(2B)$,
\[
             T_B\le q(1-2q)/(2-3q).
\]
The bound is sharp with two classes.
\end{theorem}
\begin{proof}
Let $k$ be optimal for a candidate at $B$. By concavity some fine optimum uses $2k$ or $2k\pm1$ copies. Each of the $3(B-1)$ adjacent pairs can be uniquely necessary. Center a symmetric tent-shaped guarantee at a request producing that pair and avoiding all ties. Thus every pair must be reachable.

In units of $1/(4B)$ the preimages for $2k-1,2k,2k+1$ have widths $1,2,1$, respectively, with extensions at the two extremes. For $M\ge4B$ none can be missed. For $s=4B-M>0$ the omitted unit cells start at $\lceil 4Bj/s\rceil-1$ for $j=1,\ldots,s$. If $s\mid B$, these miss at most half of a width-two interval in the required range. Otherwise a width-one interval is lost or there are too few commands (\cref{rrprop:gamma}).

For any fixed candidate the two shares then differ by at most $q$. Let $h$ be the improvement on a fine-optimal candidate. Staying with a coarse-optimal candidate costs at most $U_{2B}-U_B$, whereas choosing the fine candidate costs $h-(U_{2B}-U_B)$. Thus $T_B\le h/2\le q/2$. The sharp improvement exploits the shared base. A candidate gaining nearly $q$ on its final half-step must have a nearly unit slope on a limiting class. Its competitor has little room to beat it there on the coarse grid. \Cref{rrapp:replicas} treats both boundary cells and interior peaks.
\end{proof}

For four to eight replicas this gives $3/52$, about 5.77 percentage points. We can also set unequal tolerances. If the team allows only 0.25 point of shortfall at four, the best remaining choice can still fall nearly 12.21 points short at eight. The exact tradeoff for every initial tolerance is given in \cref{rrth:frontier}. These are worst cases over score tables.

At 32 to 64, a denominator of 96 works universally but 100 does not. With whole percentages, requests of 35 and 36 give $(11,22)$ and $(12,23)$, skipping $(11,23)$. This costs up to $1/128$ in additional shortfall, attained with only one candidate. The fields are not nested. For any controller whose shares are nondecreasing in the request, two classes suffice to attain the sharp extra cost (\cref{rrprop:ordered}).

\paragraph{Computing and explaining the choice.}
List the attainable shares at each capacity, including other controller builds as separate states if needed. For a given candidate and allowed shortfall, acceptable commands form an interval at each state by concavity and monotonicity. Intersect these intervals and search for the smallest attainable shortfall. If a candidate cannot meet a target, a single empty interval or two disjoint intervals suffice to explain why. For $J$ candidates the resulting $2J$ bound on the number of states needed to certify the optimum is tight even with two classes (\cref{rrapp:ordered}). The supplement includes the planner and its certificates.

\paragraph{Protection on future cases.} Consider a release team that wants to bound the same-class drop on \emph{any new common table} with entries in $[0,1]$. Let $P_B(\eta)$ be the minimum of the larger planning shortfall over all active policy pairs giving this protection at level $\eta$. They may choose versions and counts separately.

\begin{corollary}[Future protection]\label[corollary]{rrcor:protect}
For even $B\ge4$, write $q=1/(2B)$ and $t=q(1-2q)/(2-3q)$. Over all planning tables,
\[
 \sup P_B(\eta)=
 \begin{cases}
 q & 0\le\eta<q,\\
 t & q\le\eta<1-q,\\
 0 & \eta\ge1-q.
 \end{cases}
\]
Thus at four to eight copies one setting is minimax for \emph{every} drop allowance from 12.5 to just below 87.5 percentage points, even when separate releases are allowed.
\end{corollary}
\begin{proof}
The largest possible drop on a new table is total variation between version distributions. Give score one to each version losing mass and zero to the rest. Below $q$ only exact duplication works. This costs $U_{2B}-U_B\le q$, sharp for $f(p)=p$. From $q$ up to $2q$ (exclusive), switching candidates is impossible and adjacent optima suffice, so the price on each table is $T_B$.

This upper bound holds at all larger radii. To see why it stays sharp so long, put $c=1-2q$. Use base $(0,c)$ and candidates $(1,c)$ and $(1-t/c,1)$. The first wins at $B$, the second at $2B$, each sacrificing $t$ at the other size. To do better one must switch and exceed share $c$ at the larger size. This requires total variation $1-q$, at which all pairs are feasible. \Cref{rrth:robust} gives the exact curve with unequal tolerances and covers odd $B$ as well.
\end{proof}

With a fixed candidate and adjacent counts the drop on class $i$ is at most $q$ times the two versions' disagreement rate on that class. Thus the bound can be small even for $B=4$. It compares decisions on the same new cases. It cannot rule out a deterioration of the input distribution itself.

\paragraph{Beyond one doubling.}
For a single candidate, optimal counts $1,3,7$ on $4,8,16$ can require incompatible requests. The first two need a request below $3/8$, the last at least $13/32$. For $B\ge4$ the command field preserves the sharp unrestricted worst-case bound across all candidate menus and all horizons of at least two doublings if and only if $B\mid M$ and $M\ge3B$. To attain this bound it suffices to inspect the first two sizes and the last (\cref{rrapp:long,rrth:many}). Whole percentages qualify starting at four, but can fail starting at eight.

\subsection{Does hardness apply to a percentage field?}
If every contender, including the per-size benchmark, must use one of $M-1$ requested fractions, we can compute the stability price in time polynomial in $M$ and the input size. Each candidate and command has a limiting vector. For large $B$ its scores are this vector plus $1/B$ times a correction determined by $B\bmod M$. Keep the best limits and group by vector. For each group take the worst recurrent shortfall of its best member in each phase. Minimize over groups, as in \cref{rrth:price}. There are just 20 recurrent phases for whole percentages. The distinction between fixed and variable fields is necessary. For binary-encoded $M$, testing zero price is coNP-complete (\cref{rrapp:cmd}).

The command grid can itself create instability. With two classes and correct counts out of 400, take a base $(160,360)$ and candidates $(240,360)$ and $(259,209)$. Without the percentage field the first eventually wins forever. With it, the second wins at two of the 20 recurrent residues, forcing repeated losses tending to 30.2 points on class two. This example uses ordinary class accuracies, with every model scoring between 40 and 90 percent on each class.

\section{Does Planning Ahead Help?}\label{rrsec:service}
A basic canary release has two active versions. Without a traffic manager its attainable shares depend on the number of replicas. We ran the count routine from Argo Rollouts v1.11.0 with zero surge \citep{argocode}. It matched the active rounding model on every internal whole percentage tested at sizes $4$ through $128$ by doubling. Four to eight admits all nine adjacent count pairs. At 32 to 64 only 77 of 93 are attainable. At size 30 a 65\% request gave 19 or 20 copies on two builds of the same code. Both counts can be optimal, yet excluding this command can cost $1/78$ in recall at size 60 (\cref{rrapp:ordered}).

\paragraph{Prospective comparison.}
From January 1 to 2, 2027 (UTC) we collected hourly public surface observations \citep{metar}. For each reporting station, predict the direction of change in temperature, dew point and wind speed at the next hourly snapshot. The three classes use cutoffs of $\pm1$ degree Celsius for temperature and dew point, or $\pm1$ knot for wind speed. The scores are class recalls. At a release boundary, a team has a standard forest and 16 alternatives varying depth and training weights. It must plan for both capacities before the next outcomes. Our local inference service used separate replica listeners and random routing through NGINX \citep{nginx}. We did not run a Kubernetes cluster or route customer traffic. Scaling never picks a model on its own. We compare alternative release decisions on the same requests.

\paragraph{Choices.}
Using the last three completed transitions for calibration, \emph{Reselect} maximizes the minimum recall at each size, keeping the old policy on ties when possible. \emph{Continuous}, our primary intervention, chooses a candidate by its best continuous mixture with the base and optimizes its active counts. \emph{One setting} minimizes \eqref{rreq:can}. Both implement their counts with a single percentage. \emph{Keep candidate} fixes the four-replica winner and retunes its share. \emph{Hold} retains that split as well, making expected drop zero. We also evaluate the base and the strongest single version selected on calibration.

\paragraph{Why compare both plans?}
Continuous ignores the active count floor when picking a model. With base $(1,.99)$ and candidates $(0,1)$ and $(.99,.99)$, it prefers the first, whose continuous peak $100/101$ barely beats $.99$. The smallest share at four is $1/4$, leaving a guarantee of $.75$. The second attains $.99$ at both sizes. In general Continuous can lose almost 25 points at four. Keeping the winner at either size can cost up to 12.5 points. One setting has the smaller sharp bound above. We kept Continuous as the prespecified primary comparison.

\paragraph{Measurement.}
We fixed the acquisition, policies and success criterion in local time-stamped plans. We score only subsequent reports timed after forecasts and dispatch were committed. Integrating over the logged version predictions gives expected recalls conditional on these cases. We take $D$ and the two minima within each variable-hour before averaging equally. We also evaluate actual dispatched predictions separately. Our practical screen requires at least 0.25 percentage point lower mean $D$ than Reselect with at most 0.25 point loss in either minimum. This is a study-specific threshold.

\paragraph{The cost of random assignment.}
The realized drop $\widehat D$ need not vanish even under Hold. Its expectation is at least $D$ by convexity. Among routings independent across requests, a common uniform key per request minimizes $\ee\widehat D$ for all labels. Indeed success at both sizes is nested in that key since both releases share a base. This minimizes the spread of each correctness difference. We compute both reference laws separately from the actual dispatches (\cref{rrapp:routing}).

\paragraph{Fixed release stages.}
We also ran a second service comparison with the active stages of a public model-server example \citep{modelpattern}. It prescribes 10, 25 and 50 percent before promotion. Use its initial size of five, add a possible doubling to ten and allow one surge replica. The routine gives
\[
  (1/6,\,1/5,\,1/2)\ \longrightarrow\ (1/10,\,3/11,\,1/2).
\]
Here the same stages apply to every candidate. One can no longer hold the old splits. We take the minimum over stage and class, and measure $D$ over matched stage--class pairs. \emph{Plan} picks the candidate minimizing maximum shortfall over the two sizes for this entire progression.

The same analysis applies to any number of capacities with a common maximum share. Let $X$ collect their minimum shares, $P=\max X$. The sharp worst-case cost of Plan is
\[
            \max_{x\in X} \frac{x(P-x)}{P+x}.
\]
Concavity reduces each progression to its extreme shares. Among capacities whose optima are within this bound of the best one, take the largest improvement over the base per unit of minimum share. Its winning candidate works at every capacity (\cref{rrth:stages}). Here Plan costs at most 2.5 points, versus four for keeping a winner at five or $6\tfrac23$ for one at ten. The worst drop with one candidate is $4/55$, attained at the middle stage, versus $1/2$ for changing candidates.

\begin{table}[t]
\caption{Incoming observations, mean over 48 variable-hours. $D$ and $F_4,F_8$ use expected recalls. $D_{\rm log}$ uses the actual assignments. Lower is better for either drop, higher for minimum recall. Units are percentage points.}\label{rrtab:prospective}
\centering
\small
\begin{tabular}{@{}lrrrr@{}}
\toprule
Policy & $D$ & $F_4$ & $F_8$ & $D_{\rm log}$\\
\midrule
Reselect & 3.04 & 37.10 & 38.17 & 3.58\\
Continuous & 3.88 & 36.04 & 37.49 & 4.10\\
One setting & 3.00 & 37.19 & 38.22 & 3.45\\
Keep candidate & 2.34 & 37.10 & 37.81 & 2.87\\
Hold & 0.00 & 37.10 & 37.10 & 0.96\\
\midrule
Base & 0.00 & 14.40 & 14.40 & 0.00\\
Best single & 0.00 & 33.14 & 33.14 & 0.00\\
\bottomrule
\end{tabular}
\end{table}
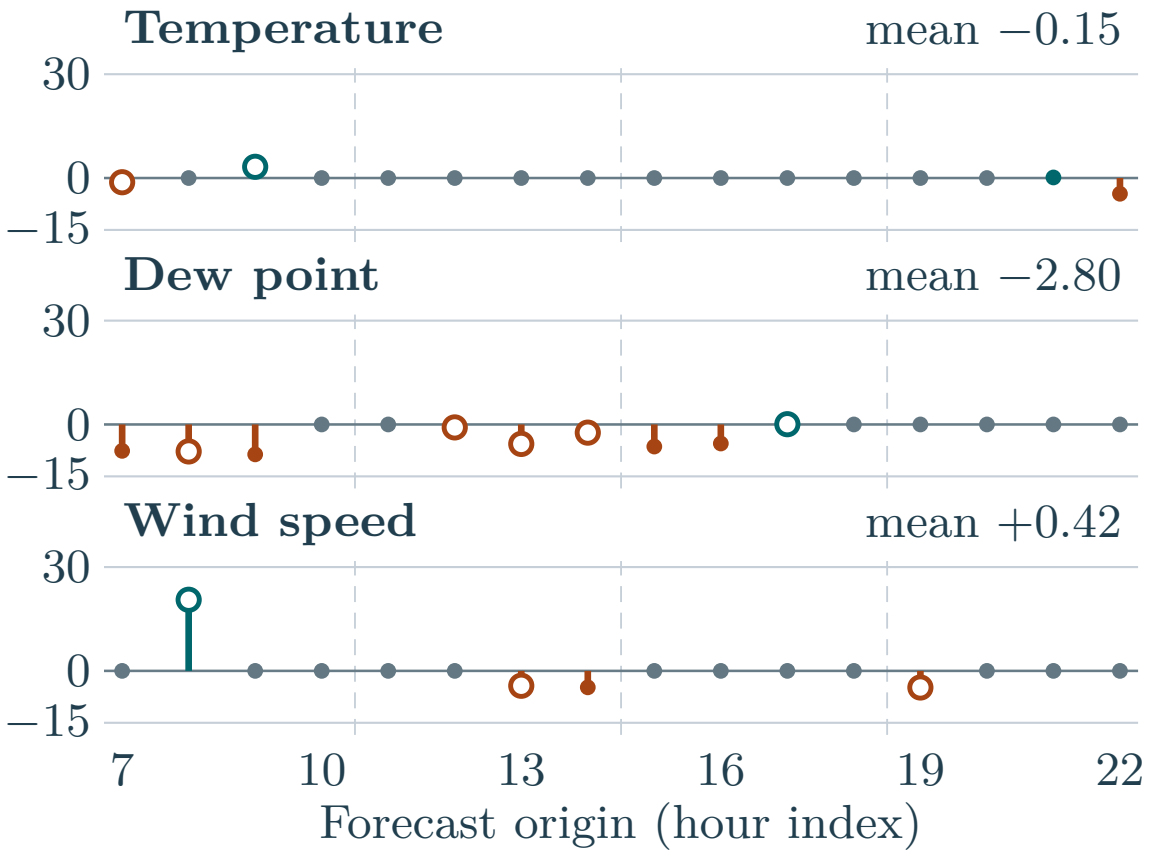
\begin{figure}[t]
\centering
\begin{tikzpicture}[font=\footnotesize,x=1cm,y=1cm]
\node[inner sep=0pt,anchor=west,text=ink] at (0.0000,4.5750) {\textbf{Temperature}};
\node[inner sep=0pt,anchor=east,text=ink] at (6.6200,4.5750) {mean $-0.15$};
\draw[gridgray,line width=.35pt,densely dashed] (1.5400,3.1800)--(1.5400,4.3300);
\draw[gridgray,line width=.35pt,densely dashed] (3.3000,3.1800)--(3.3000,4.3300);
\draw[gridgray,line width=.35pt,densely dashed] (5.0600,3.1800)--(5.0600,4.3300);
\draw[gridgray,line width=.4pt] (-0.1200,3.2600)--(6.7200,3.2600);
\node[inner sep=0pt,anchor=east,text=ink] at (-0.2000,3.2600) {$-15$};
\draw[ink!68,line width=.48pt] (-0.1200,3.6033)--(6.7200,3.6033);
\node[inner sep=0pt,anchor=east,text=ink] at (-0.2000,3.6033) {$0$};
\draw[gridgray,line width=.4pt] (-0.1200,4.2900)--(6.7200,4.2900);
\node[inner sep=0pt,anchor=east,text=ink] at (-0.2000,4.2900) {$30$};
\draw[warm,line width=1.25pt] (0.0000,3.6033)--(0.0000,3.5755);
\draw[warm,fill=white,line width=.92pt] (0.0000,3.5755) circle (2pt);
\draw[ink!70,line width=1.25pt] (0.4400,3.6033)--(0.4400,3.6033);
\fill[ink!70] (0.4400,3.6033) circle (1.48pt);
\draw[teal,line width=1.25pt] (0.8800,3.6033)--(0.8800,3.6776);
\draw[teal,fill=white,line width=.92pt] (0.8800,3.6776) circle (2pt);
\draw[ink!70,line width=1.25pt] (1.3200,3.6033)--(1.3200,3.6033);
\fill[ink!70] (1.3200,3.6033) circle (1.48pt);
\draw[ink!70,line width=1.25pt] (1.7600,3.6033)--(1.7600,3.6033);
\fill[ink!70] (1.7600,3.6033) circle (1.48pt);
\draw[ink!70,line width=1.25pt] (2.2000,3.6033)--(2.2000,3.6033);
\fill[ink!70] (2.2000,3.6033) circle (1.48pt);
\draw[ink!70,line width=1.25pt] (2.6400,3.6033)--(2.6400,3.6033);
\fill[ink!70] (2.6400,3.6033) circle (1.48pt);
\draw[ink!70,line width=1.25pt] (3.0800,3.6033)--(3.0800,3.6033);
\fill[ink!70] (3.0800,3.6033) circle (1.48pt);
\draw[ink!70,line width=1.25pt] (3.5200,3.6033)--(3.5200,3.6033);
\fill[ink!70] (3.5200,3.6033) circle (1.48pt);
\draw[ink!70,line width=1.25pt] (3.9600,3.6033)--(3.9600,3.6033);
\fill[ink!70] (3.9600,3.6033) circle (1.48pt);
\draw[ink!70,line width=1.25pt] (4.4000,3.6033)--(4.4000,3.6033);
\fill[ink!70] (4.4000,3.6033) circle (1.48pt);
\draw[ink!70,line width=1.25pt] (4.8400,3.6033)--(4.8400,3.6033);
\fill[ink!70] (4.8400,3.6033) circle (1.48pt);
\draw[ink!70,line width=1.25pt] (5.2800,3.6033)--(5.2800,3.6033);
\fill[ink!70] (5.2800,3.6033) circle (1.48pt);
\draw[ink!70,line width=1.25pt] (5.7200,3.6033)--(5.7200,3.6033);
\fill[ink!70] (5.7200,3.6033) circle (1.48pt);
\draw[teal,line width=1.25pt] (6.1600,3.6033)--(6.1600,3.6071);
\fill[teal] (6.1600,3.6071) circle (1.48pt);
\draw[warm,line width=1.25pt] (6.6000,3.6033)--(6.6000,3.4992);
\fill[warm] (6.6000,3.4992) circle (1.48pt);
\node[inner sep=0pt,anchor=west,text=ink] at (0.0000,2.9450) {\textbf{Dew point}};
\node[inner sep=0pt,anchor=east,text=ink] at (6.6200,2.9450) {mean $-2.80$};
\draw[gridgray,line width=.35pt,densely dashed] (1.5400,1.5500)--(1.5400,2.7000);
\draw[gridgray,line width=.35pt,densely dashed] (3.3000,1.5500)--(3.3000,2.7000);
\draw[gridgray,line width=.35pt,densely dashed] (5.0600,1.5500)--(5.0600,2.7000);
\draw[gridgray,line width=.4pt] (-0.1200,1.6300)--(6.7200,1.6300);
\node[inner sep=0pt,anchor=east,text=ink] at (-0.2000,1.6300) {$-15$};
\draw[ink!68,line width=.48pt] (-0.1200,1.9733)--(6.7200,1.9733);
\node[inner sep=0pt,anchor=east,text=ink] at (-0.2000,1.9733) {$0$};
\draw[gridgray,line width=.4pt] (-0.1200,2.6600)--(6.7200,2.6600);
\node[inner sep=0pt,anchor=east,text=ink] at (-0.2000,2.6600) {$30$};
\draw[warm,line width=1.25pt] (0.0000,1.9733)--(0.0000,1.7987);
\fill[warm] (0.0000,1.7987) circle (1.48pt);
\draw[warm,line width=1.25pt] (0.4400,1.9733)--(0.4400,1.7948);
\draw[warm,fill=white,line width=.92pt] (0.4400,1.7948) circle (2pt);
\draw[warm,line width=1.25pt] (0.8800,1.9733)--(0.8800,1.7754);
\fill[warm] (0.8800,1.7754) circle (1.48pt);
\draw[ink!70,line width=1.25pt] (1.3200,1.9733)--(1.3200,1.9733);
\fill[ink!70] (1.3200,1.9733) circle (1.48pt);
\draw[ink!70,line width=1.25pt] (1.7600,1.9733)--(1.7600,1.9733);
\fill[ink!70] (1.7600,1.9733) circle (1.48pt);
\draw[warm,line width=1.25pt] (2.2000,1.9733)--(2.2000,1.9537);
\draw[warm,fill=white,line width=.92pt] (2.2000,1.9537) circle (2pt);
\draw[warm,line width=1.25pt] (2.6400,1.9733)--(2.6400,1.8445);
\draw[warm,fill=white,line width=.92pt] (2.6400,1.8445) circle (2pt);
\draw[warm,line width=1.25pt] (3.0800,1.9733)--(3.0800,1.9192);
\draw[warm,fill=white,line width=.92pt] (3.0800,1.9192) circle (2pt);
\draw[warm,line width=1.25pt] (3.5200,1.9733)--(3.5200,1.8272);
\fill[warm] (3.5200,1.8272) circle (1.48pt);
\draw[warm,line width=1.25pt] (3.9600,1.9733)--(3.9600,1.8473);
\fill[warm] (3.9600,1.8473) circle (1.48pt);
\draw[teal,line width=1.25pt] (4.4000,1.9733)--(4.4000,1.9750);
\draw[teal,fill=white,line width=.92pt] (4.4000,1.9750) circle (2pt);
\draw[ink!70,line width=1.25pt] (4.8400,1.9733)--(4.8400,1.9733);
\fill[ink!70] (4.8400,1.9733) circle (1.48pt);
\draw[ink!70,line width=1.25pt] (5.2800,1.9733)--(5.2800,1.9733);
\fill[ink!70] (5.2800,1.9733) circle (1.48pt);
\draw[ink!70,line width=1.25pt] (5.7200,1.9733)--(5.7200,1.9733);
\fill[ink!70] (5.7200,1.9733) circle (1.48pt);
\draw[ink!70,line width=1.25pt] (6.1600,1.9733)--(6.1600,1.9733);
\fill[ink!70] (6.1600,1.9733) circle (1.48pt);
\draw[ink!70,line width=1.25pt] (6.6000,1.9733)--(6.6000,1.9733);
\fill[ink!70] (6.6000,1.9733) circle (1.48pt);
\node[inner sep=0pt,anchor=west,text=ink] at (0.0000,1.3150) {\textbf{Wind speed}};
\node[inner sep=0pt,anchor=east,text=ink] at (6.6200,1.3150) {mean $+0.42$};
\draw[gridgray,line width=.35pt,densely dashed] (1.5400,-0.0800)--(1.5400,1.0700);
\draw[gridgray,line width=.35pt,densely dashed] (3.3000,-0.0800)--(3.3000,1.0700);
\draw[gridgray,line width=.35pt,densely dashed] (5.0600,-0.0800)--(5.0600,1.0700);
\draw[gridgray,line width=.4pt] (-0.1200,0.0000)--(6.7200,0.0000);
\node[inner sep=0pt,anchor=east,text=ink] at (-0.2000,0.0000) {$-15$};
\draw[ink!68,line width=.48pt] (-0.1200,0.3433)--(6.7200,0.3433);
\node[inner sep=0pt,anchor=east,text=ink] at (-0.2000,0.3433) {$0$};
\draw[gridgray,line width=.4pt] (-0.1200,1.0300)--(6.7200,1.0300);
\node[inner sep=0pt,anchor=east,text=ink] at (-0.2000,1.0300) {$30$};
\draw[ink!70,line width=1.25pt] (0.0000,0.3433)--(0.0000,0.3433);
\fill[ink!70] (0.0000,0.3433) circle (1.48pt);
\draw[teal,line width=1.25pt] (0.4400,0.3433)--(0.4400,0.8138);
\draw[teal,fill=white,line width=.92pt] (0.4400,0.8138) circle (2pt);
\draw[ink!70,line width=1.25pt] (0.8800,0.3433)--(0.8800,0.3433);
\fill[ink!70] (0.8800,0.3433) circle (1.48pt);
\draw[ink!70,line width=1.25pt] (1.3200,0.3433)--(1.3200,0.3433);
\fill[ink!70] (1.3200,0.3433) circle (1.48pt);
\draw[ink!70,line width=1.25pt] (1.7600,0.3433)--(1.7600,0.3433);
\fill[ink!70] (1.7600,0.3433) circle (1.48pt);
\draw[ink!70,line width=1.25pt] (2.2000,0.3433)--(2.2000,0.3433);
\fill[ink!70] (2.2000,0.3433) circle (1.48pt);
\draw[warm,line width=1.25pt] (2.6400,0.3433)--(2.6400,0.2449);
\draw[warm,fill=white,line width=.92pt] (2.6400,0.2449) circle (2pt);
\draw[warm,line width=1.25pt] (3.0800,0.3433)--(3.0800,0.2344);
\fill[warm] (3.0800,0.2344) circle (1.48pt);
\draw[ink!70,line width=1.25pt] (3.5200,0.3433)--(3.5200,0.3433);
\fill[ink!70] (3.5200,0.3433) circle (1.48pt);
\draw[ink!70,line width=1.25pt] (3.9600,0.3433)--(3.9600,0.3433);
\fill[ink!70] (3.9600,0.3433) circle (1.48pt);
\draw[ink!70,line width=1.25pt] (4.4000,0.3433)--(4.4000,0.3433);
\fill[ink!70] (4.4000,0.3433) circle (1.48pt);
\draw[ink!70,line width=1.25pt] (4.8400,0.3433)--(4.8400,0.3433);
\fill[ink!70] (4.8400,0.3433) circle (1.48pt);
\draw[warm,line width=1.25pt] (5.2800,0.3433)--(5.2800,0.2334);
\draw[warm,fill=white,line width=.92pt] (5.2800,0.2334) circle (2pt);
\draw[ink!70,line width=1.25pt] (5.7200,0.3433)--(5.7200,0.3433);
\fill[ink!70] (5.7200,0.3433) circle (1.48pt);
\draw[ink!70,line width=1.25pt] (6.1600,0.3433)--(6.1600,0.3433);
\fill[ink!70] (6.1600,0.3433) circle (1.48pt);
\draw[ink!70,line width=1.25pt] (6.6000,0.3433)--(6.6000,0.3433);
\fill[ink!70] (6.6000,0.3433) circle (1.48pt);
\node[inner sep=0pt,text=ink] at (0.0000,-0.3100) {7};
\node[inner sep=0pt,text=ink] at (1.3200,-0.3100) {10};
\node[inner sep=0pt,text=ink] at (2.6400,-0.3100) {13};
\node[inner sep=0pt,text=ink] at (3.9600,-0.3100) {16};
\node[inner sep=0pt,text=ink] at (5.2800,-0.3100) {19};
\node[inner sep=0pt,text=ink] at (6.6000,-0.3100) {22};
\node[inner sep=0pt,text=ink] at (3.3000,-0.6800) {Forecast origin (hour index)};
\end{tikzpicture}
\caption{Reduction in expected drop ($D$ of Reselect minus $D$ of Continuous), in points. Open circles mark candidate changes by Reselect. Each panel uses the same scale. Dashed lines divide the four time blocks.}\label{rrfig:live}
\end{figure}

\begin{table}[t]
\caption{Gains relative to Reselect. $G$ means reduction in $D$, and $\Delta F$ measures the change in minimum recall. The last column compares final minimum recall with Hold. Positive favors the indicated plan. C, S, K and H denote Continuous, One setting, Keep candidate and Hold.}\label{rrtab:replicate}
\centering
\small
\begin{tabular}{@{}llrrrr@{}}
\toprule
Source & Plan & $G$ & $\Delta F_4$ & $\Delta F_8$ & vs.\ H\\
\midrule
Incoming & C & $-0.84$ & $-1.06$ & $-0.68$ & $+0.38$\\
 & S & $+0.04$ & $+0.09$ & $+0.05$ & $+1.11$\\
 & K & $+0.70$ & $0.00$ & $-0.35$ & $+0.71$\\
 & H & $+3.04$ & $0.00$ & $-1.06$ & $0.00$\\
\midrule
Calendar & C & $+0.10$ & $-0.93$ & $-0.07$ & $+0.92$\\
 & S & $+0.88$ & $-0.19$ & $+0.06$ & $+1.05$\\
 & K & $+1.38$ & $0.00$ & $+0.05$ & $+1.04$\\
 & H & $+3.93$ & $0.00$ & $-0.98$ & $0.00$\\
\midrule
UCI & C & $+0.06$ & $-0.17$ & $-0.11$ & $+0.99$\\
 & S & $-0.04$ & $+0.05$ & $-0.21$ & $+0.89$\\
 & K & $-0.04$ & $0.00$ & $-0.26$ & $+0.84$\\
 & H & $+0.35$ & $0.00$ & $-1.10$ & $0.00$\\
\bottomrule
\end{tabular}
\end{table}

\paragraph{The primary comparison failed.}
We matched 74,669 station observations across 16 forecast origins, giving 48 variable-hours. Reselect changed candidate in ten. All ten changes were necessary for exact calibration optimality. Even allowing 0.25 point of shortfall at each size still forced nine changes (\cref{rrtab:required}).

Continuous increased mean $D$ by 0.842 point and lost 1.060 and 0.678 points in the two minimum recalls (\cref{rrtab:prospective}). The drop worsened in each four-hour block. Most of the excess came from the 38 tasks where Reselect could keep its candidate (\cref{rrfig:live}). Choosing the continuous winner can change the starting model even there. One setting improved mean $D$ by only 0.043 point, with three wins, seven losses and 38 ties. Omitting one block at a time gave improvements from $-0.390$ to $0.471$.

\paragraph{What beats inaction?}
One setting gained 1.115 points at eight over Hold. Keeping the four-replica winner reduced $D$ by 0.698 point relative to Reselect but cost 0.354 point at eight. A simple secondary control cleared the screen numerically. Hold the split unless Reselect gains more than one point on calibration. This reduced $D$ by 0.657 point and raised the final minimum by 0.052 (\cref{rrtab:allservice}). The best single model trailed both Reselect minima.

\paragraph{Fixed stages.}
Reselect switched in nine tasks. Plan reduced $D$ from 6.309 to 4.879 points and improved the two minima by 0.032 and 0.060. Simply retaining the first winner gave $D=4.860$. The benefit here is compatible with avoiding switches alone. With actual dispatches the three drops were 6.424, 5.084 and 5.151, respectively (\cref{rrtab:stages}). \Cref{rrapp:worked} reconstructs the first switch in each service.

\paragraph{Across days and tasks.}
On twelve archived weather dates, keeping the four-replica winner reduced $D$ on every date. On eight archived classification tasks, only two of 40 rotations required a change of candidate. Both advance plans had two wins and two losses there (\cref{rrtab:replicate}). We keep these comparisons separate from the incoming observations.

\paragraph{Finite traffic.}
Under Hold, mean $D$ was zero by construction. With independent assignments the expected measured drop was 1.044 points. It was zero with shared keys and 0.964 in the actual logs. These are different measurements of the same policies.

\section{Related work and limitations}\label{sec:prior}

\paragraph{Review and routing.}
Model cascades and learned routers trade performance against cost \citep{frugal,route,gate}. Work on changing expert pools \citep{vary,admit}, backward compatibility \citep{compat}, and time-constrained agents \citep{agents,timely,agentclock} motivates our application. We fix the available rules and model changes in the correctness of reviews on the same requests.

\paragraph{Support-constrained commitments.}
Randomized regret, robust optimization and sparse commitment have substantial literatures \citep{mastin,rco,delage,guan,sparseplay}. \citet{sparseplay} explicitly optimize a lottery with bounded support in two-player games and give mixed-integer formulations. \citet{defsupport} study minimum support in security games. Our computational question concerns the structure that remains when every payoff must come from ordered rules and nested sets of corrections. In particular the hardness constructions use binary outcomes, timely service and a known unrestricted optimum. Small-support approximation is also classical \citep{althofer,ly}. Here the worst-case comparison in \cref{th:ladder} preserves the minimum optimal support and the gain over the pooled game, simultaneously over every smaller support budget of at least two.

\paragraph{Optimization under uncertainty.}
In some models with a small set of preselected policies the decision maker can observe the state before choosing a policy \citep{discreteK,smallmdp}. Our draw precedes that information. For a fixed menu, minimax gives a link to convex objective uncertainty in $K$-adaptability \citep{mmmk,kurtzK,approxx}. Budget prices and local budgets are established tools \citep{bs,localbudget}. \citet{jointfinite} give budget-independent candidates for a fixed number of alternatives. Here the number of rules is part of the input. The alternating representation and interlacing of two adjacent choices allow us to optimize over supports without enumerating the submenus. \Cref{app:nearest} spells out the connection and the different information structures.

\paragraph{Late responses.}
\citet{late} measure the joint effect of value and latency when a deadline triggers a fallback in a laboratory decision task. Here each late row contributes a particular fractional score to the rules that submit early. \Cref{th:latecount} shows how the count of such rows limits the number of rules needed to absorb a change in the admissible updates. The substitution tests in \cref{app:localtime} also detect sensitivity to the ordering of timely arrivals.

\paragraph{Exclusions.}
Forbidden vertices and scenario removal have established theories \citep{forbidden,scenarios}. Threshold separation on ordered cells is related to difference graphs \citep{diffgraph,dynsep}. The same-table bounds after an exclusion use both endpoint comparisons, the order of the policies and the score grid. A restriction on the updater may have substantial effects on an optimizer even when its effect on the guaranteed score is small.

\paragraph{Stability and representation.}
Robust regret compares policies on common scenarios \citep{petrik,mastin,regretml}. Pareto efficiency, worst-group performance and lexicographic fairness motivate richer comparisons than an aggregate guarantee \citep{pareto,diana,martinez,lexi,abernethy}. Randomization can improve adversarial performance \citep{randrob}. \citet{fairclass} mix cost-sensitive classifiers to meet fairness constraints. We optimize minimum recall across labels and charge for sharing a candidate across capacities. Prediction churn, multiplicity and model-update regressions are established concerns \citep{churn,marx,yan,nlpregression}. \citet{queues} bounds the variation of aggregate queue loads when updating classifiers. We keep the payoff table fixed and ask how the precision constraint alone can create regressions, even with unique optimizers.

\paragraph{Across budgets.}
Incremental maximization compares nested solutions to independent optima \citep{increment}. Apportionment considers consistency across house sizes \citep{apportion}. Stability itself can entail approximation costs \citep{stability}. We control changes of named payoffs on nested grids of distributions. Small uniform strategies, sparse commitments, denominator complexity, approximate sampling and dyadic feasibility address other aspects of representation \citep{ly,sparseplay,distributioncomplex,saad,dyadic}. We use classical periodicity \citep{shen,bogart} to test compatibility across phases.

\paragraph{Model serving.}
Inference systems select model variants and provision replicas \citep{infaas,loki}. InfAdapter jointly chooses model variants, capacity and workload quotas, charging for loading models \citep{infadapter}. Our cost is the worst-class recall a release team forgoes by keeping a model or setting. A separate traffic manager could remove the link to replica counts. In the timed-call problem \citep{dekoninck,late}, we use the same recorded calls to compare different paths of probability grids. Budgeted uncertainty and two-rule exposure orders have close precedents \citep{bs,mmmk,chassein,jointfinite}. Recovering the mixing probability from equality of the whole payoff vector makes the permanent-pair calculation possible.

\paragraph{Limitations.}
Support counts behaviors. Deployment cost need not scale with this count. Exact hardness leaves room for useful approximations, and our polynomial algorithms can still be costly. The sharp loss curves for general group caps assume that waiting starts ahead or tied. For one exclusion the total bound and asymptotic mean cover either leader.

Our two-sided guarantee allows adverse changes to correctness at fixed times. Replaying alternative times misses queues, contention and changes to the draft or routing signals. Caps from observed replacements are retrospective. A deployment guarantee needs a defensible restriction on future changes. Tests use one hardware configuration. Panels share questions, models and players. Historical grading can penalize alternative names. A judge can score its own response. In the main group sweep the cost of restricting support was small. Maximizing the guarantee helped on worst placements but hurt on recorded replacements on average. Requiring only the best single-rule guarantee reversed both comparisons on the main panel. Three triples account for half the recorded gain (\cref{app:outside}). For the new questions the mean improvement over the matched rule still leaves a negative mean score against the better endpoint. The count forecasts in \cref{app:forecast} miss every regression budget. A guarantee under a cap only protects against replacements satisfying that cap and the stated clock assumptions.

\paragraph{Implications for choosing a policy.}
Report the gain available at the intended support limit alongside the size of an exact optimizer. For instance, after one exclusion, four rules always come within $h/4$ total points of the optimum. A margin strictly greater than $h/4$ therefore certifies a four-rule win. For smaller margins the support curve can settle the question on a given table. Evaluating the same frozen policy on recorded replacements is a separate check on whether the guaranteed gain predicts the outcome of interest.

For deployments using a fixed number of equally likely slots, a support count is only part of the specification. At $k=100$ one all-timely example has a unique optimum with five rules and needs exactly 195 slots. The smallest three weights are $1/195$ each. Keeping four rules loses only $1/(194\cdot195)$ of a correction on that table (\cref{app:jointprecision}). A slot count describes one exact implementation and gives no lower bound on running time.

\paragraph{Which resource binds?}
First check the single-rule benchmark. If it is acceptable and the deployment permits it, it provides a stable reference at every precision. When a support constraint does bind, report the attainable gain under that constraint. Only then ask what the probability grid and an additional stability requirement cost. Under a cap of two rules, \cref{rrth:poly} locates a permanent pair in the timeout model. In a release that requires both versions to remain live, compare the plan with leaving the entire allocation unchanged whenever that is possible. A theoretical worst-case price is neither a forecast of the observed loss nor an estimate of the frequency of a switch.

\paragraph{Scope of the release example.}
The local routing study concerns simultaneous choices on common cases. It cannot determine how often independent reoptimization happens in a production service. Changes to model quality, request mix or load-dependent scheduling can dominate the effect of rounding. Replacing a version and changing the number of replicas are distinct decisions. The environmental observations are used to evaluate routing. The predictions are not aviation guidance.

\section*{Guide to the proofs}
\begin{center}
\small
\renewcommand{\arraystretch}{1.07}
\begin{tabular}{@{}p{0.49\linewidth}p{0.46\linewidth}@{}}
\toprule
Question & Where to check it\\
\midrule
Why are four rules enough initially? & \Cref{th:four} and \cref{app:sharp}\\
Why can one exclusion require $2k+2$? & \Cref{app:chamber,app:match,app:literal,app:saturation,app:compact}\\
How does the half-point penalty limit support? & \Cref{app:fixedgrid,app:obstruction,app:equal,app:finite}\\
Which half-point examples attain the bounds? & \Cref{sec:dozen,app:fixedgrid,app:frontier}\\
What changes if all reviews are timely? & \Cref{th:single,app:integral}\\
How many late reviews matter? & \Cref{app:latecount,fig:latecount}\\
How small can probabilities and gains be? & \Cref{app:mindelta}\\
What if the named update remains possible? & \Cref{app:probability}\\
How do we compute a support curve? & \Cref{sec:prices,sec:curve,sec:switch}\\
How much can a support budget cost? & \Cref{sec:onemean,sec:twoloss,app:sharp-total,sec:levels,sec:ladder,app:parity,app:smallgain,cor:calibrated-loss,th:resolution,app:packing,app:endgrid}\\
Which structural changes cause hardness? & \Cref{app:threeprices,app:third,app:hardcal}\\
What if an update introduces errors? & \Cref{th:moves,sec:signed,app:exchange,app:signedhard}\\
How much do count promises reveal? & \Cref{app:window,app:knownhard}\\
How are measured results checked? & \Cref{app:focuseddata,app:group-check,app:precision,app:range,app:transfer,app:checks,app:objective,app:prospect}\\
\bottomrule
\end{tabular}
\end{center}

\section*{Data and verification code}
From \texttt{anc}, run the checks with Python 3.12 or later using only the standard library.
\begin{center}
\small\ttfamily
\begin{tabular}{@{}l@{\hspace{2em}}l@{}}
python3 -B -S check.py & python3 -B -S budgets/check.py\\
python3 -B -S spacing/verify.py & python3 -B -S pilot/verify.py\\
python3 -B -S grid/verify.py & python3 -B -S prospect/verify.py
\end{tabular}
\end{center}
These check synthetic instances, certificates and aggregates. The files omit questions, answers, player records, individual traces and weights. The READMEs detail which steps require original logs or a numerical solver. Results on recorded calls are conditional on the supplied aggregates.

For the precision extension, start in \texttt{anc/precision}. Run \texttt{python3 -B -S check.py --full} in \texttt{general} and \texttt{python3 -B -S verify.py --full} in \texttt{rollouts}. Refitting the prospective forests also requires a C++17 compiler with 128-bit integers. The accompanying documentation lists the public sources for optional historical refits. The new material includes time-filtered observations in transformed form and experimental dispatch records without station identifiers. Recomputing these results cannot independently establish when the local commitments were made.

\section*{Guide to the precision results}
The preceding appendices A--W address support, exclusion, computation and the effect of changes to the reviewer. The appendices numbered P1 onward concern probability precision. For the complexity and one-step results see \cref{rrapp:hard,rrapp:step,rrapp:smooth}. For model rollouts see \cref{rrapp:replicas,rrapp:service}. The remaining appendices cover the permanent pair, finite optimization and precision audit for the timed tables (\cref{rrapp:peaks,rrsec:finite,rrsec:emp,rrapp:probe}).

\section*{Use of generative AI}
The author proposed the original research idea and directed the project. OpenAI Codex contributed substantially to formulating the research questions and extensions, reviewing literature, deriving results, constructing and checking proofs, writing code, conducting experiments, analyzing results, preparing figures and drafting and revising this manuscript. Its contributions include the support-constrained algorithms, extremal arguments, analysis of score spacing and the full grid, the results on integral scores, late reviews and probability denominators, pilot comparisons, new timed model calls, timing bounds, substitution tests and complexity reductions in this revision. Codex also contributed to the stability question, reductions and proofs, the rollout design, implementation, data processing and analysis. Computational checks verify the stated finite calculations conditional on the reductions. The author personally reviewed and verified the entire revised manuscript, including all mathematical proofs, reported results and this disclosure, and takes responsibility for its contents.
\clearpage
\appendix
\section{Why the policy order matters}\label{app:dual}

All statements about gains in the paper take the total across a pool unless a mean is explicitly reported. A simulated correction changes a reviewer's binary outcome, keeping all other quantities fixed. This abstraction isolates accuracy from the software, hardware and behavioral changes that a real upgrade may bring.

\subsection{A covering identity for two chains}\label{app:cover}
Let each request $i$ carry capacity $m_i\ge0$. Put $m(L)=\sum_{i\in L}m_i$. Consider sets $L_j$ in two families, each ordered by inclusion. Add an empty set of demand zero to each family. For any demands $0\le r_j\le m(L_j)$, the linear program
\[
 \min_{0\le f_i\le m_i}\ \sum_i f_i
 \quad\text{subject to}\quad f(L_j)\ge r_j\quad\text{for all }j
\]
has value $\max_{j,\ell}(r_j+r_\ell-m(L_j\cap L_\ell))$, with one index in each family. For integer capacities and demands a solution exists with integer $f$.

\begin{proof}
Let $A_{ji}=\ind\{i\in L_j\}$. Order the first family by increasing inclusion and the second by decreasing inclusion. Every column of $A$ is an interval of ones, possibly empty. Such a matrix is totally unimodular. For completeness, in any square submatrix preserve the row order and subtract the preceding row from each row except the first, working from bottom to top. This leaves the determinant unchanged. Each resulting column has at most one $+1$ and one $-1$. Expand along a column of at most one nonzero, or, if all have two, use the zero sum of rows. Induction gives determinant in $\{0,1,-1\}$. Augmenting by unit columns or rows, changing signs and transposing preserve this property. This gives integrality for integer primal data by the basis determinant formula. More general interval multicover problems are studied by \citet{cover}.

The dual maximizes $r^\top y-m^\top z$ subject to $A^\top y-z\le \mathbf1$ and $y,z\ge0$. The dual right-hand side is integral even for real capacities and demands. An integral optimal dual vertex exists since the primal is feasible and bounded, and the dual feasible set is pointed. Take $z_i=(\sum_j A_{ji}y_j-1)_+$. Interpret $y_j$ as a number of copies of set $j$. If two copies from one family occur, remove a copy of the smaller set $L$. Its lost demand is at most $m(L)$. Every element of $L$ is still covered at least once, so the penalty falls by $m(L)$. Repetition leaves at most one set from each family. The penalty for the remaining pair is its intersection mass, proving the identity. Empty sets account for a single selected set or none.
\end{proof}

For a constructive minimum-cardinality solution on unit rows, scan constraints in interval order. When a constraint is short, select unused intervals containing it in decreasing order of right endpoint. At that position an optimum extending the previous choices can exchange a selected shorter interval for the new one. Earlier constraints are already satisfied and later ones do not lose coverage. Multiple units at a position follow by repetition. A priority queue and expiration counts give $O((N+K)\log(N+K))$ time with $K$ constraints and known interval endpoints. This is the ordinary interval-cover algorithm. The result specific to our setup is the form of the demands and their relationship to both endpoint comparisons.

\subsection{An alternative dual proof}
Mix the two endpoint comparisons with weight $q$ on waiting. The minimum in \cref{eq:worst} equals a minimum over $q\in[0,1]$. The objective is affine in $q$ and concave in $\pi$, so minimax \citep{sion} puts $q$ outside the maximum. For fixed $q>0$, express $H_k$ as a maximum over $0\le f_i\le1$ with $\sum_i f_i\le k$. Linear minimax gives the inner value, up to the additive $(1-q)\Delta$, as
\begin{equation}
 \min_f \max_j\{S_j-qh f(L_j)\}, \label{eq:inner}
\end{equation}
where $f(L)=\sum_{i\in L}f_i$. At a target level $g$, rule $j$ demands $r_j=(S_j-g)_+/(qh)$ units of mass on $L_j$.

Within a chain these sets are nested. For two chains with feasible individual demands, the least required mass is
\begin{equation}\label{eq:overlap}
 \max_{j,\ell} \{r_j+r_\ell-|L_j\cap L_\ell|\},
\end{equation}
where the indices come from different chains with one empty zero-demand set added to each. This follows from \cref{app:cover}.

For $q>0$, put $v=qh$ and ask for a level $g$ in \cref{eq:inner}. Individual feasibility and the empty-set comparisons require
\[
 g\ge\max_j\{S_j-v\min(k,|L_j|)\}.
\]
For a pair with $S_j,S_\ell>g$, the overlap test is equivalent to $2g\ge S_j+S_\ell-v(k+|L_j\cap L_\ell|)$. If either $S$ is at most $g$, this inequality follows from the individual tests. Conversely, when one demand vanishes, the overlap constraint follows from the other individual bound. Taking the maximum of these affine lower bounds therefore gives the exact minimum. The same argument works with noninteger budgets using a fraction of the last hit. At integer budgets, relaxing the attack to $[0,1]$ in a \emph{fixed} commitment gives exactly the same answer as taking the top $k$ whole exposures. The relaxation is used inside minimax and need not return an integer best response to a mixed endpoint test.

\section{Four policies can be necessary}\label{app:sharp}

The following example proves sharpness in \cref{th:four}. Use units of half a point, so correct is 2, wrong is $-1$ and the change is 3. There are two chains $(A_1,A_2)$ and $(B_1,B_2)$. In each mask a one sends the draft immediately and a zero waits. All timely reviews take 1 with 2 units available. Misses take 3 with 2 available.
\begin{center}
\begin{tabular}{rcccc}
\toprule
Rows & Mask $A_1 A_2 B_1 B_2$ & Draft & Review & Timely\\
\midrule
6&1100&correct&wrong&yes\\
2&1100&wrong&wrong&yes\\
6&0011&correct&wrong&yes\\
1&1110&wrong&wrong&yes\\
3&1011&wrong&wrong&yes\\
1&1010&wrong&wrong&yes\\
1&1000&correct&wrong&yes\\
1&1000&correct&correct&no\\
1&0010&correct&correct&no\\
9&0000&wrong&correct&yes\\
\bottomrule
\end{tabular}
\end{center}

The vectors are $P=(7,2,4,2)$ and $S=(23,18,20,18)$. Let $k=9$. The distribution $\pi=(1,2,2,1)/6$ gives $H_9=16/3$ with guarantee $7/2$. The best deterministic guarantee is $-4$ for the four original rules.

For an upper bound put unit correction weight on each of the four rows in groups 1110 and 1011. Spread $10/3$ uniformly over the eight rows of 1100, $4/3$ uniformly over the six of 0011, and assign $1/3$ to 1010. These weights $f$ sum to nine. Every rule gives $(P_j+S_j-3f(L_j))/2=7/2$. Averaging the two endpoint comparisons upper bounds their minimum, so equality requires equal gains and this $f$ must maximize the damage. All rows with strictly fractional correction weight must then have the same exposure by exchange. Consequently
\[
 \pi_1+\pi_2=\pi_3+\pi_4=\pi_1+\pi_3,\qquad
 \pi=(x,1/2-x,1/2-x,x).
\]
The exposure of $f$ is $5+2x$. Equal gains require $3(5+2x)=16$ and give $x=1/6$, proving uniqueness. If the two endpoints are added, the same weighted comparison gives $-11/2$ for immediate submission and $-8$ for waiting. They cannot appear in an optimal commitment.

To realize all global and confidence thresholds, let $i,j$ be the numbers of ones in the two halves of each mask. Give timely rows $d=i+1/2$ and $e=3$. Give misses $e=i+1/2$ and $d=3$. Assign confidence $(j+1/2)/3$. The constant timeouts 1 and 2 and the send thresholds $1/3$ and $2/3$ reproduce the masks, and no extra behaviors arise from real cutoffs beyond those and the two endpoints.
\section{Deleting one correction set}\label{app:deletion}
We give the full argument for the support bounds, including what changes if the deleted set contains both kinds of review errors. Unless noted, divide all gains by $h=1+c$, the value of one timely correction. The unscaled endpoint difference is $\Delta=P_j-S_j$ for any rule $j$. For a policy $x$ write $G_{\rm del}(x)$ for its worst total gain in points after deletion, so that $G_{\rm del}(x)/h$ is normalized. We count distinct behaviors. A duplicate action can be assigned to either of its lists and given all of the duplicated mass.

\subsection{The chamber in which deletion matters}\label{app:chamber}

Let $E$ consist of timely review errors. Write $A_{ji}=\ind\{i\in L_j\}$, $a=A^\top x$, $s_j=S_j/h$ and $p_j=P_j/h$. A commitment $x$ scores
\[
             \min\{p^\top x,\ s^\top x-H_k(a)\}.
\]
For an excluded nonempty set $D$ of size $k$, put $U=E\setminus D$ and include in $U$ one dummy of exposure zero. Define
\[
     d=\sum_{i\in D}a_i,\qquad u=\min_{i\in D}a_i,\qquad v=\max_{i\in U}a_i .
\]
Removing $D$ reduces the maximum charge by exactly $(u-v)_+$. If $u>v$, a best remaining set exchanges a least exposed member of $D$ for a most exposed member of $U$, using a smaller set if it chooses the dummy. Any further exchange can only reduce damage. If $u\le v$, $D$ was not a unique maximizer. The same conclusion holds at ties. This identity also shows why simply counting allowed placements says little about their importance. Excluding a nonmaximal set has no effect, since an allowed superset weakly increases damage. If the budget exceeds $|E|$, replace it by $|E|$. We keep the empty set throughout. Our main game counts only timely errors. If inert edits were included as distinct possibilities, a deletion containing one could be replaced by dropping the inert edit.

Let $C$ and $C'$ denote the normalized optima before and after deletion. If $C'>C$, \emph{every} new optimum has $u>v$. It is therefore enough to solve this linear program on the weakly ordered region.
\begin{align}
 \max\ &g \quad\text{over }x\ge0,\ {\bf1}^\top x=1,\quad b\ge z,\nonumber\\
 &a_i\ge b\ (i\in D),\quad a_i\le z\ (i\in U), \label{eq:delete-lp}\\
 &g\le p^\top x,\qquad g\le s^\top x-d+b-z.\nonumber
\end{align}
For arbitrary input take the better of $C$ and this program. A strict improvement occurs only if the second inequality on $g$ is necessary. At an optimum with improvement, $b>z$ even if these auxiliary variables are not as tight as possible. The dummy supplies $z\ge0$.

\subsection{Two matchings suffice to count the support}\label{app:match}

Take an optimal vertex in \cref{eq:delete-lp}. Such a vertex exists since the optimal face is nonempty and bounded. Restrict to its $r=r_1+r_2$ positive weights. Each error uses prefixes of the two remaining lists. Make a vertex for each cumulative mass on each list, including each initial zero. For tight inequalities in \cref{eq:delete-lp} on exposures draw an edge between the two corresponding prefix vertices. Count identical tight rows only once. The $r+2$ vertices are split between the lists.

\begin{enumerate}
\item Tight edges at $b$ are a matching, as are those at $z$. On each list the cumulative masses now increase strictly. The two matchings are disjoint since $b>z$.
\item There is no cycle. It would alternate labels and summing the edge equations with alternating signs would give $j(b-z)=0$ for some $j>0$. Thus we have paths, counting isolated vertices as paths.
\item There are $r+3$ variables on this support. Apart from the exposure edges, at most three independent equalities can be tight, namely normalization and the two bounds on $g$. Hence at least $r$ edges are needed. There are at most two components. In a waiting-only program the same count gives at least $r+1$ edges and only one component.
\end{enumerate}
Write $a_*$ for the number of components and $b_*$ for the number of tight edges at $b$. Each path has at most one more edge at $z$ than at $b$. Consequently
\[
      r+2-a_*\le 2b_*+a_*,\qquad
      r\le2k+2a_*-2 .
\]
This proves $2k+2$ in general and $2k$ when $\Delta\ge0$. In the latter case the draft bound can always be omitted, since $p\ge s$ and $d-b+z\ge0$. If $C'=C$ the pooled result suffices, including for the waiting-only case.

\paragraph{An independent bound from the scores.}
Suppose the $s_j$ are integral. Among optimal lotteries take one of smallest support. If two supported rules in the same chain have early and late scores $s_e,s_l$, then
\[
                         0<s_e-s_l<k.
\]
Indeed, a nonpositive difference permits moving all mass to the later rule. A difference of at least $k$ permits moving all mass to the earlier one, since it can discard at most $k$ more corrected answers. The draft gain has the same score difference before corrections. Both transfers preserve or improve the two guarantees. Thus a list contributes at most $k$ supported rules. This works for \emph{any} subfamily of the budget that retains the empty update. All timely tables have integral scores in these units. In particular they cannot give the larger $2k+2$ example below.

\paragraph{One edit.}
For $k=1$ deletion just makes one error uneditable. The pooled elementary choices have hit masses $0,1/2,1$. Choices at zero or one can be replaced by a single constituent without worsening their gain pair. At mass $1/2$ keep only the best starting gain. The hull argument therefore gives at most three rules, a refinement for this small budget.

\subsection{Large exact support and small gains}\label{app:smallgain}
Assume $C'>C$ and use the vertex just constructed. Along a path, two successive vertices of one list have masses differing by exactly $b-z$, always in the same direction when traversing the path. A path on $t$ vertices contributes at least $(t-2)(b-z)$ to the sum of the two spans within that path. Each such sum is at most one. Summing over components yields
\[
                      (r+2-2a_*)(b-z)\le a_* .
\]
Moreover $C'-C\le b-z$ since the old charge at this $x$ is $d$. For a support limit $m\ge4$ the old optimum is available. If there is any loss relative to the new optimum, $r>m$, so the loss is at most $2h/(m-1)$ in total. \Cref{th:exacttotal} improves this total bound to $h/m$. The relation $r\le2k+2$ and $N\ge k$ yield a worst mean loss of order at most $h/m^2$.

For the calibrated statement use global timers and confidence gates. If the optimum is positive after deletion, endpoint behaviors cannot occur in an optimal lottery. Even without positivity one can have at most $q+1$ gate behaviors on $q$ distinct scores. The two sides of a union of at most two alternating paths differ in size by at most two, so $r\le2q+4$. By the empirical score-count bound in \cref{app:granularity}, $q=O(N^{2/3})$ under exact calibration. Hence the worst mean loss is $O(h/m^{5/2})$. The all-timely examples of \cref{app:exclusion} give matching lower bounds for both rates. \Cref{th:bothmean,cor:calibrated-loss} identify the two leading constants. These are worst-case rates over finite input tables.
\subsection{Four to exactly \texorpdfstring{$2k$}{2k} on a linear-size table}\label{app:literal}

This example changes just the admissible updates. It uses integer ranks, a single penalty for all requests in a table, and at most $6k$ rows. It complements \cref{th:single}, where waiting is optimal before deletion.

\paragraph{Realizing ranks.}
With $n$ interior rules on each list, let $(i,j)$ mean that exactly the first $i$ timers and $j$ gates use the draft. Give timely records duration $i+1/2$ and expiry $n+1$. Give late records expiry $i+1/2$ and duration $n+1$. Assign confidence $(j+1/2)/(n+1)$. Timers $1,\ldots,n$ and gates $r/(n+1)$, $1\le r\le n$, realize the indicated ranks. The cells below cover every rank of both coordinates. No additional real cutoff yields a different behavior. There are also the two endpoints. A common positive rescaling fits any positive time window.

\paragraph{Data.}
For $k\ge4$ put $n=k$, $\varepsilon=1/(4k^2)$ and $c=(1+\varepsilon)/(2-\varepsilon)$. Thus a late correct draft has normalized fallback value $(2-\varepsilon)/3$ and a late wrong draft $-(1+\varepsilon)/3$. Use the $k$ spoils $D$ and $k+1$ double errors $U$ of \cref{th:single}. Set $a=\lfloor(k-1)/2\rfloor$ and $l=k-2a\in\{1,2\}$. At $(0,0)$ add $a$ timely repairs and $l$ late returns with wrong drafts. For each $j=1,\ldots,k$ put three late returns, one right draft and two wrong, in cell
\[
            (j-\ind\{j\in\{2,4\}\},\ j-\ind\{j\in\{k-1,k-2\}\}).
\]
All late reviewers can be correct. Each triple contributes $-\varepsilon$ on its fallback prefixes. The row count is $5k+1+a+l\le6k$.

For an interior rule write $d_j$ for the number of spoils it discards and $I_j$ for membership in
\[
                    T_2,\ G_{k-1},\ T_4,\ G_{k-2}.
\]
Here $T$ and $G$ identify timers and gates. For index $i$ on either list $d_j=k+1-i$. The triples cover each rule $d_j-I_j$ times. Hence
\[
          s_j=d_j-\varepsilon(d_j-I_j),\qquad
          t=-\Delta/h=k/2+l/6-(k+l/3)\varepsilon,\quad p=s-t{\bf1}.
\]
In particular $k/2<t<(k+1)/2$ and $t\le(k+1)/2-1/(2k)$.

\paragraph{Before deletion.}
Put weight $\varepsilon$ on the draft comparison with no edits and $1-\varepsilon$ on waiting after fixing $D$. Their average on an interior rule is $\varepsilon(I_j-t)$. On waiting and immediate submission it is respectively $-\varepsilon t$ and $(1-\varepsilon)(t-k)$, both strictly below $\varepsilon(1-t)$. Thus equality requires the four displayed rules, allowing some weights to vanish initially, $d(x)=t$, and $D$ to maximize the full charge.

Write the four weights in displayed order as $a_1,b_1,a_2,b_2$. The exposures $b_1+b_2$, $a_1+b_2$ and $a_1+a_2$ each occur on both $D$ and $U$. They must coincide. This forces $a_i=b_i$. Conversely the two fair pairs so obtained each put all spoils weakly above all double errors. Their $d$ values are $(k+1)/2$ and $k/2$, respectively. The unique mix assigning weight $2t-k$ to the first pair attains the upper bound. All four weights are positive.

\paragraph{After deletion.}
For any interior lottery, minimizing over the neighboring swaps gives the upper bound
\[
       \sum_j x_j(s_j-d_j)+\min_j x_j
\]
by the neighboring differences in \cref{th:single}. The linear term is nonpositive. Uniform weights achieve
\[
        C'=\frac1{2k}-\varepsilon\left(\frac{k+1}2-\frac2k\right)>0.
\]
Indeed all $D$ exposures are $(k+1)/(2k)$ and all $U$ exposures are $1/2$. The draft comparison is slack or ties by the bound on $t$. Write $x$ as $2k\min_j x_j$ times the uniform lottery plus the residual mass on another lottery. The displayed upper bound is at most that coefficient times $C'$. This proves uniqueness and the need for every interior rule even for a strict win. Endpoints earn nonpositive gains against the better endpoint in every scenario, so deleting their mass and renormalizing can only help a winning policy.

The example requires no score change between the two games. The penalty varies with $k$ and approaches $1/2$. Substituting $c=1/2$ cancels every late triple. In fact the minimum on this same table now changes from \emph{one} to $2k$. We have $s_j=d_j$ and $t=k/2+l/6$. Waiting under $D$ upper bounds the pooled value by zero, and $T_1$ alone attains zero, since it discards every spoil and at most $k$ corrections are possible. After the exclusion the same uniform lottery attains $1/(2k)$, as $t\le(k+1)/2-1/(2k)$. This is a counterexample to carrying over the four-rule start just by rounding the penalty.
\subsection{The two additional rules can be necessary}\label{app:saturation}

We construct a single table on which the pooled optimum uniquely needs four behaviors. After excluding exactly one set, the optimum uniquely needs $2k+2$ behaviors and even a strict win requires all of them. The construction works for every $k\ge6$.

\paragraph{The two paths.}
Let $e=k\bmod 2$, $n=k+1$, $L=n+e$ and $M=2L$. Use the rank convention of \cref{app:literal}. Take $k$ spoils and $k+2$ double errors:
\[
 D_i=(i+2-e\ind\{i=0\},n-i)\quad (0\le i<k),\qquad
 U_j=(j,n-j)\quad (0\le j\le n).
\]
Only the set $D$ of all spoils will be excluded. Write $u_i$ and $v_j$ for the exposures of $D_i$ and $U_j$. From now on, $d=\sum u_i$ and $z=\min_i u_i-\max_j v_j$. Take two positive integer vectors of sum $M$:
\begin{align*}
 b&=(4,\ [4],\ 1,1,3,1,\ \underbrace{2,\ldots,2}_{k-6-e},\ 4),\\
 a&=(2,\ [4],\ 1,2,2,2,1,\ \underbrace{2,\ldots,2}_{k-4-e}).
\end{align*}
Include the entry in brackets only for odd $k$. Set $w=b^\top u-a^\top v$ and $\gamma=w/M$. Thus $\gamma\ge z$, with equality only if both exposure lists are constant. Define
\begin{equation}\label{eq:sharpscore}
 t=\frac k2+\frac{k-1}{L},\qquad \eta=\frac1{8L^3},\qquad
 s(x)=\frac{t+d(x)-\gamma(x)}2+\eta,\qquad p(x)=s(x)-t
\end{equation}
for interior lotteries. We realize these starting gains by actual rows below. Here $(k+1)/2<t<(k+2)/2$ and $t<k$.

\paragraph{Pooled game.}
For each interior rule $w\ge1$, with equality precisely at the four rules
\[
       T_f,\quad G_{n+1-f},\quad T_{f+3},\quad G_{n-1-f},
                   \qquad f=3+e .
\]
For verification the timer list of $w$ values is $(2,[2],3,1,2,3,1,2,\ldots,2)$ and the gate list can be computed as follows. On gate $G_{n-j}$ for $0\le j<n$, take $\sum_{i=0}^{\min(j,k-1)}b_i-\sum_{i=0}^j a_i$. On a timer $T_r$ take the sum of the $b_i$ with first coordinate at least $r$, minus $\sum_{j\ge r}a_j$.

Half on the unedited draft comparison and half on waiting under $D$ give average payoff $\eta-\gamma/2$. Both endpoints give strictly less than $\eta-1/(2M)$, with averages $-t/2$ and $(t-k)/2$. Attaining the upper bound therefore requires support in the displayed four, $d=t$, and $D$ weakly on top. With masses $x_1,y_1,x_2,y_2$ in displayed order, each of $y_1+y_2,x_1+y_2,x_1+x_2$ occurs on both lists of exposures. For the middle value use $D_f$ and $U_f$. The other two use the first and last entries. The three values must be equal, so $x_1=y_1$ and $x_2=y_2$. The fair pairs put every spoil weakly above every double error and have respective sums $d=(k+2)/2,(k+1)/2$. Thus the first receives total mass $2t-(k+1)$, strictly between zero and one. This is the unique optimum, of value $\eta-1/(2M)<0$.

\paragraph{Deleted game.}
The draft comparison and every attack swapping one spoil for one double error are available. Their minimum gives
\begin{equation}\label{eq:sharpbound}
   G_{\rm del}(x)/h \le \min\{s(x)-t,\ s(x)-d+z\}
       =\eta-\tfrac12\{\gamma-z+|d-t-z|\}.
\end{equation}
Write $X_j$ for the mass at $T_j$ and $Y_j$ for the mass at $G_{n+1-j}$. Use
\[
                      X_j=Y_j=\frac{1+e\ind\{j=1\}}{2L},\qquad 1\le j\le n .
\]
All $v_j=1/2$, all $u_i=1/2+1/L$, and $d-t=z=1/L$. Every swap is worst among the remaining attacks. Hence the optimum is $\eta$. Equality forces both lists constant, $X_j=Y_j$ by differencing consecutive $v_j$, and $z=1/L$ by $d-t=z$. For even $k$, consecutive pairs of $X$ sum to $z$ and the odd list length and total $1/2$ fix every weight. For odd $k$, $X_1=z$ and the same argument applies to the odd tail. This proves uniqueness.

\paragraph{Requiring all the rules even to win.}
For any interior lottery put $m=\min u_i$, $B=\max v_j$, $R=\sum_i(u_i-m)+\sum_j(B-v_j)$ and $E=|d-t-z|$. Every coefficient in $b,a$ is at least one. Thus $R\le M(\gamma-z)$. The two bookend exposures sum to one, so $0\le B-1/2\le R/2$ and each list mass lies within $R/2$ of $1/2$. Substituting $d=k(B+z)+\sum_i(u_i-m)$ gives
\[
            |z-1/L|\le\frac{E+kR/2}{k-1}.
\]
On either list, every adjacent pair in positions $1+e,\ldots,n$ has sum $z$ plus a nonnegative error. For odd $k$ the same holds for the singleton at position one. On each list these errors sum to at most $R$: subtract $v_i$ from $u_i$ on the timer list and $v_{i+2-e\ind\{i=0\}}$ from $u_i$ on the reversed gate list. No discrepancy occurs twice on a given list.

For clarity, the tail has $2j+1$ positions where $j=(k-e)/2$. Removing any odd position within this tail leaves $j$ adjacent pairs, as well as the initial singleton if $e=1$. That position has mass between the list total minus $(j+e)z-R$ and the list total minus $(j+e)z$. Each even position has mass at least $(j+e+1)z$ minus the list total by subtracting its odd neighbor from a pair. The initial singleton, if present, has mass at least $z$. Every supported or missing interior weight therefore satisfies
\[
     x_i\ \ge\ \frac1{2L}-\frac32R-(j+e+1)|z-1/L|
          \ \ge\ \frac1{2L}-E-kR .
\]
The second inequality uses $k\ge6$. A strict win in \cref{eq:sharpbound} implies $E+kR<2kM\eta<1/(2L)$. All $2k+2$ interior weights must be positive. The endpoint removal argument of \cref{app:literal} still applies.

\paragraph{Realization with a common score.}
Rows $D,U$ alone give normalized $s(x)=d(x)$ and $-\Delta/h=k$. All required corrections to these linear coefficients and to the initial endpoint difference are multiples of $1/Q$ for $Q=8L^3$. Take $c=(1+1/Q)/(2-1/Q)$. A late triple as in \cref{app:literal} gives $-1/Q$. Three late correct drafts and $2Q-2$ such triples give $1/Q$. More efficiently, any desired multiple $j/Q$ can be obtained by first using enough blocks of three correct drafts, each worth $2-1/Q$, then subtracting triples until reaching the target. All late reviewers can be correct.

To realize a list correction $b_1,\ldots,b_n$ put $b_i-b_{i+1}$ at rank $(i,0)$ on that list, taking $b_{n+1}=0$ and using $(0,i)$ for the other list. Finally adjust the value of immediate submission against waiting to $t$ at $(0,0)$, which affects neither list's interior rules. This yields \cref{eq:sharpscore}. The construction uses $O(k^4)$ rows by this direct implementation. All ranks already occur on $U$. No additional behaviors or correctable errors arise. The same late rows and score apply in both games.

\paragraph{A fixed penalty.}
One can fix any positive irrational $c$ for all these examples if the row count is unrestricted. The numbers $(a-bc)/(1+c)$ with nonnegative integers $a,b$ are dense in the real line. Indeed among the fractional parts of $0,c,\ldots,mc$ two are within $1/m$. Some positive multiple of $c$ thus gives a nonzero step of size at most $1/m$ modulo one in one of the two directions. Repeating it from any sufficiently large starting multiple covers the circle to that accuracy. Choose the nearest integer $a$ after adding the desired offset to $bc$, with $b$ large enough for $a\ge0$. Approximate each required list difference and the endpoint offset to arbitrary accuracy using late rows. On the finite menu the best pooled value over supports of size at most three is strictly below its four-rule optimum. The best post-deletion value on each face missing an interior rule, including the endpoints, is strictly negative: the preceding argument also excludes zero since $2kM\eta<1/(2L)$, and an endpoint-only mixture has negative worst payoff as $0<t<k$. Compactness and the uniform payoff bound on perturbations preserve both strict gaps. The pooled upper bound is still four. Hence the minimum support counts, though not necessarily the probabilities or exact values, persist. This argument gives no uniform bound on the required number of rows. It does not establish the literal four-to-$2k+2$ change for the experimental penalty $1/2$.
\subsection{A linear-size realization of the largest jump}\label{app:compact}

The score design above makes $\eta$ small by using many near-cancelling late rows. We next give a linear-size alternative. It achieves the same change from four to $2k+2$, again requiring every interior action even to win. It uses a different penalty. At $k=6$ this reduces the row count from $101{,}150$ to $990$. The normalized post-deletion value in the smaller example is only $1/12{,}769$.

Keep $D,U,e,n,L$ from \cref{app:saturation}. We choose coprime positive integers $B,Q$ with $Q\ge12L$ and $M=Q-B\ge4L$. Choose integers $R,T$ with
\[
                  RQ-BT=1,\qquad t=T/Q .
\]
We will arrange
\begin{equation}\label{eq:smalltilt}
 \frac{k+1}2<t<\frac{k+2}2,\qquad
 \delta=\frac{t-k/2}{k-1},\qquad
 \min\{u,\delta-u\}>\frac1{4L},\qquad
 u=\frac12-\frac{L-1}2\delta.
\end{equation}

\paragraph{Payoffs and support.}
Split $M-2L$ as evenly as possible between the first and last entries of each of the two integer vectors of \cref{app:saturation}, giving the extra unit to the last entry if needed. Continue to write $w$ for the difference of the two weighted exposure sums with the new vectors. This adds nonnegative multiples of $u_0-v_0$ and $u_{k-1}-v_n$, affecting only the first two timers and gates. Here $u_i,v_j$ still denote exposures. None of the four minimizing actions changes. The two bookend entries of the vector on $U$ are now at least $L$.

Set
\[
       c=B/M,\qquad
       s(x)=\frac{R+M d(x)-w(x)}Q,\qquad p(x)=s(x)-t
\]
on interior lotteries. Average the two pooled comparison inequalities with weights $B/Q$ on the draft and $M/Q$ on waiting under $D$. On the interior this gives $1/Q^2-w/Q$. On the endpoints it gives $-Bt/Q$ and $M(t-k)/Q$, both strictly smaller than $(1-Q)/Q^2$. The pooled equality argument of \cref{app:saturation} is unchanged, since $t$ is strictly between the same two sums. The unique optimum uses four actions and earns $(1-Q)/Q^2$.

After deletion let $m_0=\min u_i$, $V=\max v_j$, $z=m_0-V$, $W=w-Mz$ and $E=|d-t-z|$. Using all the single swaps gives the bound
\[
     Q G_{\rm del}(x)/h\le 1/Q-W-M(d-t-z)_+-B(t+z-d)_+ .
\]
Take identical masses on the timer and reversed gate lists. If $e=1$ start each with the singleton $\delta$. Fill the odd remaining tail alternately with $u$ and $\delta-u$, starting with $u$. Their sum on each list is $1/2$. They give $V=1/2$, $z=\delta$, $d-t=z$ and $W=0$. Hence they achieve $1/Q^2$ and, by the same consecutive-sum equations, uniquely so.

For any interior lottery that does at least as well as both benchmarks, $W\le1/Q$ and $E\le1/(Q\min(B,M))$. The sum of all exposure deviations from their respective extremes is at most $W$. Moreover $0\le V-1/2\le W/(2L)$ by the two bookend coefficients. Thus
\[
   |z-\delta|\le \frac{E+kW/(2L)+W}{k-1}
                       \le\frac{2}{Q(k-1)} .
\]
Repeat the odd-position and even-position bounds of \cref{app:saturation}. Each weight is at least its stated optimal weight minus
\[
 \frac{1}{2LQ}+\frac1Q+\frac{L+1}{Q(k-1)}<\frac3Q .
\]
Indeed the list total changes by at most the first term, all the pair-sum errors by at most the second, and the common spacing contributes the last. By \cref{eq:smalltilt} all weights are positive. This also proves the strict support assertion when endpoints are allowed by the removal argument above.

\paragraph{Parameters.}
For $r=2+e$ choose $B$ nearest to $7L/r$ among multiples of four not divisible by seven, breaking ties downwards. Select $a$ among $16r+e/2,16r+1+e/2,\ldots,16r+6+e/2$ so $Ba\equiv1\pmod7$. These choices exhaust the residues. Put
\[
 Q=(Ba-1)/7,\quad T=(k+2)Q/2-a,\quad R=(k+2)B/2-7 .
\]
Here $Q$ is odd, $T$ is integral, and $RQ-BT=1$. Since $|rB-7L|\le 4r\le12$, we have $B\ge 2$, $B\le5L$, $Q\ge16L-193/7\ge12L$ and $Q=O(L)$. In particular $M\ge4L$. To verify \cref{eq:smalltilt}, note that $a/Q=(7+1/Q)/B$ lies between zero and $1/2$. Also
\[
   L(L+1)|\delta-1/L|
     \le \frac{L+1}{k-1}\frac{12+L/Q}{B}.
\]
For $L\ge17$ the right side is below $1/2$, using $B\ge7L/3-4$ and $k-1\ge L-3$. This gives the asserted bound on both tail weights. For $k=6,\ldots,14$ direct substitution of the following pairs $(B,Q)$ gives $L\min\{u,\delta-u\}>1/3$:
\[
  (24,113),(20,147),(32,169),(24,173),(40,217),
  (32,249),(44,201),(36,275),(52,245).
\]

\paragraph{Realization and size.}
After the timely rows the score correction in units $1/Q$ on a rule is $R-Bd_j-w_j$. Apply successive differences on each list and offset the endpoints as in \cref{app:saturation}. For any required signed increment $J$, choose the least nonnegative $m$ satisfying $mB\equiv-J\bmod Q$, $mB\ge -J$ and $mM\ge J$. Use $m$ late drafts of which $(J+mB)/Q$ are correct. These are valid integers because of coprimality and the two inequalities. Except at a bounded number of ranks on either list, $w_j$ is constant and $d_j$ falls by one, so $J=-B$ and only one row is needed. Every exceptional increment, including the offset at $(0,0)$, is $O(kQ)$. Since $\min(B,M)=\Omega(k)$, each costs only $O(k)$ rows. This proves the claimed linear size, the same order as the necessary $k$ distinct correctable errors.

\paragraph{Positive guarantees on both sides.}
The sign change is optional. In any of the three rational constructions in \cref{app:literal,app:saturation,app:compact}, write $c=B/M$ for positive integers and let $Q'=B+M$. Add $Q'$ late rows at $(n,n)$ with $B+1$ right drafts and $M-1$ wrong ones. Together these contribute exactly one normalized unit. Add a single timely repair at $(0,0)$ to restore the initial endpoint difference. All editable rows are unchanged. Both guarantees rise by one on every interior lottery, with no change on either endpoint. The old and new maximum values are now positive, so neither optimum can include an endpoint. Both unique optimal supports persist. This argument preserves linear size for the construction of this subsection. After the shift, all the rules are needed for \emph{optimality}, while the former four-rule policy itself still wins.
\subsection{What is possible at the experimental score?}\label{app:fixedgrid}

\begin{theorem}[Score granularity]\label[theorem]{th:gridlimit}
Suppose the unit of a correction is $h$ and $m s_j$ is integral for all rules, with $m$ a positive integer. For $k\ge2$, if the minimum optimal support after one deletion equals $2k+2$, then $m>k$ and $(k-1)Q$ is an integer for some $k<Q<m$. In particular at $c=1/2$ at most $2k+1$ rules suffice for every $k\ge1$. This last bound is attained at every $k$, even over all real timers and all confidence thresholds.
\end{theorem}

\begin{proof}[Upper bound]
Suppose $r=2k+2$ rules are necessary. The pooled bound implies strict improvement. Restrict the program in \cref{eq:delete-lp} to an optimal support of size $r$. Every optimal vertex still uses it all. The matching count forces both lists to have length $n=k+1$, all $k$ distinct $D$ edges tight, and $k+2$ distinct $U$ edges tight, including the dummy if active. Both payoff inequalities are tight. After merging identical inequalities on this support, the $r$ active exposure equations, the two on $g$ and normalization must be independent. They define the same point at any optimal vertex. Indeed the tight $U$ matching must pair the two lists of strictly increasing cumulative masses in reverse order. The optimal face is bounded, so the optimum on this support is unique.

In particular every active inequality has a strictly positive multiplier. To see this without a nondegeneracy assumption, solve for a direction that relaxes that one inequality by one unit and keeps all the other active equations fixed. A sufficiently small step is feasible and must strictly lower $g$. This gives the sign of the corresponding coefficient when expressing the objective gradient in the active basis.

Write $X_i$ for the timer prefixes and $Y_j$ for $z$ minus the gate prefixes. Every $U$ equality is $X_i=Y_{n-i}$, so $X_0=0$ and $X_n=z=1/2$. Contract these pairs. Each $D$ equality gives an arrow from a smaller level to a larger one, differing by $b-z$. These are two directed paths, allowing a singleton. The extreme levels $0,n$ are on different paths. Otherwise translate the other path a small distance, moving both $X$ and $Y$. This preserves both list totals, all tight comparisons and $d$. Changing $g$ by the common change in the two payoff bounds preserves their equalities, contradicting independence.

Let $q\in(0,1)$ be the multiplier on the waiting bound, so the draft multiplier is $1-q$. Let the multipliers of the $D$ and $U$ inequalities be $\alpha_i,\beta_j>0$ respectively, each list summing to $q$ by stationarity in $b,z$. Put
\[
    Q=mq,\qquad x_i=m(q-\alpha_i),\qquad y_j=m\beta_j ,
\]
indexing $y_j$ by its timer level. Stationarity in each supported weight says that $m s_l$ minus the sum of the $x_i,y_j$ it hits is constant across rules. This uses only that $p_l-s_l$ is constant. For $1\le i<n$, difference successive rules on each list. Both
\[
               y_i+x_{\rm in}(i),\qquad y_i+x_{\rm out}(i)
\]
are integers, counting an absent arrow as zero. Each path with an arrow has an internal endpoint (an index in $1,\ldots,n-1$). Propagating along the path from that endpoint proves integrality of all arrow costs and all internal $y_i$. Thus
\[
           k\le \sum_{i=1}^{n-1} y_i < Q <m,
           \qquad (k-1)Q=\sum_i x_i\in\mathbb Z.
\]
At $c=1/2$, $m=3$ works, ruling out saturation for $k\ge3$ and also for $k=2$, since then $2<Q<3$ would be integral. The $k=1$ argument is in \cref{app:match}.
\end{proof}

\paragraph{Sharp examples at $c=1/2$.}
We give the details in order to distinguish a fixed experimental penalty from a sequence of penalties converging to it. These examples concern the minimum support of an optimum. A smaller policy may already win.

For $k=1$ use a spoil $(2,1)$ and double errors $(2,0),(1,1)$, in the rank convention of \cref{app:literal} with two timers and one gate. Set $(s_1,s_2,s_3)=(1,2/3,2/3)$ and $t=-\Delta/h=2/3$. Use one right and one wrong late draft at $(1,0)$ and one wrong late draft at each of $(2,0),(0,1)$. The original optimum is zero, attained by timer one. After removing the spoil update the three gains on interior masses $a,b,d$ are
\[
       a/3,\qquad 2/3+a/3-a-b,\qquad 2/3+a/3-a-d .
\]
The first equals $a/3$ and the other two average $1/6-a/6$. The optimum $1/9$ requires $a=b=d=1/3$. As in \cref{app:literal}, neither endpoint can appear in a positive optimum.

Now let $k\ge2$. Use $k+1$ timers and $k$ gates. Put $j=1$ for even $k$ or $k=3$, and $j=2$ for odd $k\ge5$. Set $a=k-2j$ and take
\[
 D_i=(i+1+\ind\{i\ge a\},k-i)\ (0\le i<k),\quad
 U_i=(i,k-i)\ (0\le i\le k),
\]
again spoils and double errors. Every coordinate rank occurs. The following recipes specify $T=3t$, a constant $R$, and hit costs $x_i,y_i$ on $D,U$.
\begin{itemize}
\item If $k=2$, use $T=4$, $R=1$, $x=(4/3,1)$ and $y=(2/3,1,2/3)$.
\item If $j=1$ and $k\ge3$, let $T=\lfloor3k/2\rfloor+1$, $R=1$, $f=(2k-1)/(k^2-1)$. Use $x_i=3-f$, $y_i=f$, except that $x_{k-1}=y_{k-1}=1$.
\item If $j=2$, let $T=3(k+1)/2$, $R=(k-1)/2$, $f=2/(k^2-k-1)$. Use $x_i=2-f$, $y_i=f$, except at $i=k-3,k-1$, where $x_i=2$ and $y_i=1$.
\end{itemize}
Write $Q=\sum y_i$. In each case $0<x_i<Q<3$, $y_i>0$ and $\sum x_i=(k-1)Q$. For an interior rule $l$ set
\begin{equation}\label{eq:gridscores}
       3s_l= R+\sum_{D_i\text{ hit}} x_i+\sum_{U_i\text{ hit}} y_i.
\end{equation}
These scores in half-points are integral. For example the fractional contributions $-f$ and $f$ cancel at every interior timer and gate difference, and the last action on each list has an integral score. At $k=2$ the five scores are $(5,4,2,5,3)$. The score differences can be implemented as in \cref{app:saturation}. Relative to $D,U$, add late records by successive differences, using a wrong late draft for $-1$ and a right and a wrong one together for $+1$ in half-points. Offset the immediate action to $T$ at $(0,0)$. All changes are bounded per adjacent rank and the endpoint offset is $O(k)$, giving $O(k)$ rows.

\paragraph{Certifying the optimum.}
Use the draft comparison with probability $1-Q/3$. Otherwise take the waiting comparison and independently drop $D_i$ with probability $(Q-x_i)/Q$ and insert $U_l$ with probability $y_l/Q$. This is a lottery over the available inequalities and it gives the same upper bound on every interior rule:
\[
                    C'=\{R-(3-Q)t\}/3>0 .
\]
For $k=2$ it is $1/27$, for $j=2$ it is $k/[3(k^2-k-1)]$, and otherwise $3-Q=(k-2)/(k^2-1)$. Equality requires all swaps and the draft comparison to tie, since all probabilities are positive. In particular all $U$ exposures have a common value $B$, all $D$ exposures a common value $B+\delta$, with $kB+(k-1)\delta=t$.

For timer prefix sums $X_i$, the $U$ equations force the gate weights to be the reverse of the first $k$ timer weights, $X_k=B$ and $X_{k+1}=1-B$. The $D$ equations force
\[
       X_{i+1+\ind\{i\ge a\}}-X_i=\delta .
\]
Consequently $X_i=i\delta$ up to $a$, $B=(k-j)\delta$ and $\delta=t/[k(k-j+1)-1]$. The last $2j+1$ increments alternate between $1-2B$ and $(2(k-j)+1)\delta-1$, starting with $1-2B$. They are strictly positive, since
\[
               \frac1{2(k-j)+1}<\delta<\frac1{2(k-j)} .
\]
For $j=1$ substitute $k=2,3$ directly, and for even $k\ge4$ the lower inequality reduces to $k+4>0$ after clearing denominators, the upper to $k>1$. For $j=2$ substitution gives strict inequalities for $k\ge5$. Thus every interior rule is used. Conversely these masses make all swaps worst after deletion because $\delta>0$ and $B>0$. They attain the bound uniquely.

\paragraph{Pooled comparison on these same tables.}
These calculations are optional for sharpness but help interpret what changes.
\begin{itemize}
\item For $k=2$ mix $(T_1,G_k,\text{wait})$ in proportions $(4,4,1)/9$. The normalized value is $-4/27$. A matching upper bound uses the unedited draft comparison, waiting under $D$, and waiting after exchanging $D_{k-1}$ for $U_0$ in proportions $(1,7,1)/9$. Equality requires just the three displayed actions, equal first two masses and both payoff comparisons tight.
\item For $j=1$ and $k\ge3$, mix $T_1$ and $G_k$ equally. The value is $1/6$. Put weights $5/6,1/6$ on waiting under $D$ and under the same exchange, respectively, for an upper bound. No single rule attains this value, since each pure guarantee is a multiple of $1/3$.
\item For $j=2$, use masses $1/k,(k-1)/(2k),(k-1)/(2k)$ on $T_1,T_2,G_k$. The value is $1/(3k)$. For an upper bound take $P=2+2/k$, weight $1-P/3$ on the draft bound and the remaining weight on waiting. Conditional on waiting use correction marginals $2/P$ on each $D_i$ and $1/P$ on each of $U_{k-3},U_{k-1}$. They sum to $k$ and are realized by a mixture of $k$-sets. Substitution into \cref{eq:gridscores} gives the bound, strictly so for the endpoints. Equality requires all these fractional items tied in exposure, since one may transfer mass in either direction. Their common exposure must be $t/k=(k+1)/(2k)$. With only two rules, a common exposure strictly between $1/2$ and $1$ requires the lighter rule to miss every spoil. Every interior rule hits at least one.
\end{itemize}

\paragraph{Small budgets without the score restriction.}
For completeness, the $2k+2$ optimum bound is attained also at $2\le k<6$, without the assertion of a four-rule start or the need for all rules to win. For any $k\ge2$ take $n=k+1$, $D_i=(i+1,n-i)$ for $0\le i<k$, and $U_i=(i,n-i)$ for $0\le i\le n$. Use the gains \cref{eq:sharpscore} with $t=k/2+(k-1)/(4k)$, $\eta=1$, and $\gamma$ the mean $D$ exposure minus the mean $U$ exposure. The same realization uses $Q=8k(k+2)$ in the late-row recipe, independently of $\eta$. In \cref{eq:sharpbound} equality at value one requires both exposure lists constant, symmetric masses across the two lists in reverse order, and $d-t=z$. The $D$ equations now set the first $k$ timer masses to $z=1/(4k)$ each, leaving $1/4$ for the last. These masses, mirrored on the gates, indeed attain equality. Both endpoints are excluded by positivity. At $k=1$ the three-rule example above already suffices.
\subsection{Sharpness from a four-rule start at the experimental penalty}\label{app:frontier}

\begin{theorem}[An exact four-to-$(2k-1)$ change]\label[theorem]{th:frontier}
For every $k\ge4$, with $c=1/2$ and all timer and gate cutoffs available, a single table of at most $5k$ requests has minimum optimal support four before deletion and $2k-1$ afterwards. Both values are positive. Every improvement on the old optimum needs all $2k-1$ rules. The new optimum is unique on distinct behaviors. The per-request value gain is $\Theta(k^{-2})$.
\end{theorem}

\paragraph{Data and starting scores.}
Use $k$ interior timers and $k-1$ interior gates. A row of rank $(i,j)$ uses the draft on the first $i$ timers and $j$ gates, as in \cref{app:literal}. Include $k$ spoils $D$ and $k$ double errors $U$ at
\[
    D_i=(i,k-i)\quad(2\le i\le k),\qquad D_*=(k,k-2),\qquad
    U_i=(i,k-1-i)\quad(0\le i<k).
\]
Delete the set of all $k$ spoils. Every rank occurs. Put
\[
     L=\lceil k/2\rceil,\quad T=\lfloor3k/2\rfloor+1,\quad t=T/3,\qquad
     \tau=2t-k\in\{1/3,2/3\}.
\]
Use half-points. For each spoil add a late return in the same cell with a wrong draft, reducing that spoil's contribution from three to two on its prefixes. Add one right and one wrong late draft at $(1,k-1)$ and a wrong late draft at $(2,0)$. These contribute $+1$ on every interior gate and $-1$ on timer two only, with net zero on immediate submission. At $(k,k-1)$ add $\lceil L/2\rceil$ late correct drafts and, if $L$ is odd, one late wrong draft. The common increase is $L$. Finally at $(0,0)$ subtract $2k+L-T$ from immediate submission only, in blocks of three with timely repairs and any remainder with late wrong drafts. The resulting count is
\[
     3k+3+\lceil L/2\rceil+(L\bmod2)
           +\left\lfloor(2k+L-T)/3\right\rfloor+((2k+L-T)\bmod3)\le5k .
\]
For example one may bound the constant terms directly for $k\ge5$ using $2k+L-T\le k$ and check $k=4$ separately. No new editable errors were added.

Writing $d_j$ for the number of discarded spoils, we have obtained
\[
     s^*_j=L+2d_j+r_j,\qquad
     r_j=\begin{cases}
             -1 & \text{timer two},\\
              0 & \text{all other timers},\\
              1 & \text{all gates}.
           \end{cases}
\]
The draft leads waiting by $T$ half-points. We exhibit positive values below, so endpoint actions cannot occur in an optimum.

\paragraph{Before deletion.}
At waiting price $P=2$ the tilted score before subtracting $(3-P)t$ is $s^*-2H$ for an elementary choice of charge $H$. Each timer has $H\ge d_j$. Each gate has $H\ge d_j+1$, since it hits at least one double error and misses at least one spoil. All pure scores at this price are at most $L$. Every fair pair scores at most $L+1/2$, with equality precisely when it avoids timer two and $D$ is a top set.

For clarity, $U_i$ is hit by both members of $(T_a,G_b)$ if and only if $a\le i\le k-1-b$. Some double error is always hit and some spoil is hit at most once. Thus a maximizing pair cannot double an outsider and must hit every spoil. With $a=1$ this forces $b=k-1$. The pair $(T_1,G_{k-1})$ hits every spoil once and has charge $k/2$. With $a\ge3$ the conditions reduce to $a+b=k$ or $k+1$. Both rules then hit $D_*$. These pairs have charge $(k+2)/2$ or $(k+1)/2$, respectively. None shares either member of the lower pair.

Put mass $1-\tau$ on the lower pair and mass $\tau$ on $(T_k,G_1)$. Their common top set makes the charge exactly $t$. This attains
\[
                          C_{\rm old}^{*}=L+1/2-t>0 .
\]
Every optimum decomposes within its support into active choices of mean charge $t$ by \cref{th:four}. Thus it uses the lower pair and at least one disjoint higher pair. Four rules are necessary.

\paragraph{After deletion.}
Put $f=1/[3(k-2)]$, $Q=2+f$. Give the inside rows $D_2,\ldots,D_k,D_*$ and outside rows $U_0,\ldots,U_{k-1}$ prices
\begin{align*}
 x&=(1-f,\underbrace{2-f,\ldots,2-f}_{k-3},5/3,Q),\\
 y&=(2/3+f,1,\underbrace{f,\ldots,f}_{k-2}).
\end{align*}
These are strictly positive, sum to $(k-1)Q$ and $Q$ respectively, and only the last inside price equals $Q$. They are realized by putting probability $Q/3$ on waiting. Conditional on waiting, drop one $D_i$ with probability $(Q-x_i)/Q$ and add one $U_j$ with probability $y_j/Q$, independently. Put the remaining probability on the unedited draft bound. Subtracting the hit prices from $s^*$ gives $L+(k-3)f$ on each interior action. For example the last gate hits just $U_0$ and the last timer hits $D_k,D_*$. Successive differences along the lists give the same intercept.

Let $\delta=\tau f$, $a=(1-(2k-3)\delta)/2$. Use the following lottery in timer then gate order:
\[
              (a,\underbrace{\delta,\ldots,\delta}_{2k-3},a).
\]
All masses are positive. Outside exposures equal $z=(1-\delta)/2$. The first $k-1$ inside exposures equal $z+\delta$. The last is $1-a>z+\delta$. Every priced swap is worst and charges exactly $t=k/2+3(k-2)\delta/2$. Hence the two comparisons tie at
\[
 C_{\rm new}^{*}=L+(k-3)f-(3-Q)t=C_{\rm old}^{*}+\delta/2 .
\]
Conversely attaining this bound requires every priced swap and the draft bound to tie. Equal outside exposures mirror the first $k-1$ timer weights on the gates in reverse order. Subtracting the exposure of $U_{i-1}$ from that of $D_i$ makes all timer weights $2,\ldots,k$ equal. Normalization and the charge $t$ now fix $\delta$ and $a$. This proves uniqueness. The gain of $\delta/4$ points on the whole table is of order $1/k$, proving the mean claim.

\paragraph{No intermediate improvement.}
On these same tables \emph{every} policy beating the old optimum needs all $2k-1$ interior rules. In particular the best value under a support limit is exactly the old value for every limit between four and $2k-2$. This is stronger than uniqueness. It is also different from requiring every rule to beat zero, since the old optimum is positive.

Remove any endpoint mass and renormalize, which preserves a strict improvement over the positive old optimum. Let $p_i,q_j$ be the timer and gate masses, $B=\sum_j q_j$, $d$ the sum of the spoil exposures and $\lambda$ the smallest spoil exposure minus the largest outside exposure. Improvement implies $\lambda>0$. Subtract the exposures of $U_{i-1}$ and, when available, $U_i$ from that of $D_i$. This gives
\[
        p_i\ge\lambda\quad(2\le i\le k),\qquad
        q_j\ge\lambda\quad(1\le j\le k-2).
\]
Since $U_0$ has exposure $B$, row $D_2$ gives $p_1+p_2-q_{k-1}\ge\lambda$. Write $u=p_2-\lambda\ge0$. If either remaining rule is missing, $q_{k-1}\le u$.

The two upper bounds in half-points are $L+2d+B-p_2-3t$ and $L-d+B-p_2+3\lambda$. Their weighted average with waiting probability $2/3$ must exceed $L+1/2-t$. Consequently $z_0=B+\lambda-1/2>u$. The waiting bound alone requires
\[
 z_0+\lambda-u>d-t
       \ \ge\ (1-\tau)/2+(k-1)z_0-q_{k-1}.
\]
The lower bound uses exposure at least $B+\lambda$ on every $D_i$ and exactly $1-q_{k-1}$ on $D_*$. If $q_{k-1}\le u$ this forces $\lambda>(1-\tau)/2+(k-2)z_0$. On the other hand $B\ge(k-2)\lambda$ gives
\[
     \lambda\le\frac{1/2+z_0}{k-1}
        \le \frac16+\frac{z_0}3
        < \frac{1-\tau}{2}+(k-2)z_0 ,
\]
a contradiction. This also checks the endpoint case $k=4$ of the construction.

\paragraph{What two or three rules buy.}
In fact the same family has two flat portions of its optimal value curve. Let $V_m^*$ be the best value in half-points under a limit of $m$ rules, in either game. Then
\[
  V_1^*<0,\qquad
  V_2^*=V_3^*= C_{\rm old}^*
      -\min\left\{\frac{\tau}{2k},\frac{1-\tau}{2(k-3)}\right\}>0 .
\]
Together with the preceding argument this gives all thresholds for a gain. In particular two rules suffice to win. The larger numbers here concern the \emph{quality} of that win.

For any policy with at most three rules, deletion cannot change its value. Indeed $\lambda>0$ would require at least $2k-3$ positive interior rules by the adjacent differences above. Endpoint probabilities cancel in each difference. For a pure timer with $d$ discarded spoils the pooled charge is $\min(k,2d-2)$, with $2\le d\le k$. Timer one actually discards $2k-1$ errors but the charge is capped at $k$. For a gate other than the last it is $\min(k,2d)$, with $2\le d\le k-1$. The last gate has $d=0$ and charge one. Substitution gives a negative pure value in every case. For example a nonsaturated timer has value at most $L+2-2t<0$, and a saturated one at most $L-k$. The endpoints also lose.

For an elementary choice of charge $H$ define its shortfall
\[
                 b=L+1/2-(s^*-2H)\in\{0,1/2,1,\ldots\}.
\]
For any fixed menu of at most three rules apply the hull proof of \cref{th:four} within this menu. A fair pair whose charge is the mean of its pure charges can be replaced by those two points. An optimum is either a single remaining point or an interpolation of two points at mean charge $t$. At a point the gap to $C_{\rm old}^*$ equals $b+(H-t)_++2(t-H)_+$. The active charges are $k/2,(k+1)/2,(k+2)/2$, so every point has gap at least the displayed minimum.

For an interpolation write $H_- \le k/2 < t < (k+1)/2\le H_+$. The gap is the average shortfall. If the low point is active, the high one cannot be active because the two pairs would be disjoint. Its weight is at least $\tau/k$ and its shortfall at least $1/2$. Otherwise the low shortfall $b_-$ is at least $1/2$, and the low weight is at least
\[
              \frac{1-\tau}{k+1-2H_-}.
\]
This gives the second bound if $H_-\ge2$. Below two, only waiting at charge zero and the last gate at charge one need consideration. A nonlinear fair pair has charge at least $k/2$. These two pure choices have shortfalls $L+1/2$ and $3/2$, respectively. Each satisfies $2b_-(k-3)\ge k+1-2H_-$.

Both gaps are realized with just two rules. For the first mix the low active pair with $T_1$ alone, with mass $\tau/k$ on the latter. For the second mix the high active pair $(T_k,G_1)$ with $T_k$ alone, with mass $(1-\tau)/(k-3)$ on the latter. In both cases $D$ is a common top set, so the charges interpolate exactly. This proves the formula.

For $k=6$ the entire curve in \emph{points} is
\[
\begin{array}{c|rrrr}
 \text{rule limit}&1&2\text{--}3&4\text{--}10&11\text{--}13\\ \hline
 \text{old}&-3/2&1/18&1/12&1/12\\
 \text{new}&-3/2&1/18&1/12&7/72 .
\end{array}
\]
The standalone file \texttt{src/halfpoint\_example.py} checks this table without the exposure formula or any optimization software. It scores all 2,510 simultaneous correction sets against their actual better benchmark. Four lotteries on allowed sets certify upper bounds for all 286 triples. Eleven further lotteries certify the middle plateau by omitting each interior action in turn. The endpoint rules are available throughout.

\paragraph{Calibration and the price of a smaller support.}
The rates in \cref{app:smallgain} still hold with fixed $c=1/2$, an initial minimum of four and positive values on both sides. For limit $m\ge4$ take $k=m$ above. The loss is exactly $\delta/4$ points before dividing by the table size. For the calibrated variant, assign the ordered confidence columns distinct rational scores $p_j/q_j$ in $[1/3,2/3]$ with $q_j=O(\sqrt{k})$. For example, use the coprime-pair argument of \cref{app:granularity} to get fractions in $[0,1]$ and map $x$ to $(1+x)/3$. In each column with $a$ right and $b$ wrong drafts pad to the smallest multiple of $(p_j,q_j-p_j)$ dominating $(a,b)$. The new size is at most $3(a+b)+q_j$. Add correct drafts with timely unchanged right answers and wrong drafts with timely unchanged wrong answers, all at timer rank zero. The new starting scores are unchanged. Every new editable exposure is bounded by that of $U_0$ for every interior lottery. The pooled witness and the new optimum retain their values since $U_0$ is no higher than any spoil at these two policies. Additional attacks cannot help smaller supports. The calibrated size is $O(k^{3/2})$, proving the matching mean lower rate. The same padding preserves the witnesses of \cref{app:literal,app:compact}, where both lists have equal mass on the new policy.
\subsection{Why the fixed-score maximum cannot start at four}\label{app:obstruction}

\begin{theorem}[The two maxima at the half-point penalty are incompatible]\label[theorem]{th:incompatible}
At $c=1/2$, if the minimum pooled support is four, then after a single exclusion some optimum uses at most $2k$ rules. Equivalently, needing $2k+1$ afterwards implies that at most three were needed before. The proof for $k\ge8$ is analytic. For $2\le k\le7$ we give an exhaustive rational calculation. It covers arbitrary menus on two chains, including rules outside the new optimal support.
\end{theorem}

We use half-points, so each correction is worth three. Write $s^*_j=3s_j$, $t=-\Delta/h$, $T=3t$. Both $s^*_j$ and $T$ are integers. We keep $k$ for the number of corrections and assume for contradiction that the two minima are four and $2k+1$. For $k=1$ even the pooled problem needs at most three by \cref{app:match}. Hence $k\ge2$ and there must be a strict improvement.

\paragraph{Which pooled choices could require four?}
For a pure or fair elementary choice write $H$ for its pooled charge and $s^*$ for its mean starting score. By \cref{th:four}, the old optimum in half-points is the minimum over $0\le P\le3$ of
\[
                 \max_{\text{choices}}\{s^*-P H\}-(3-P)t.
\]
Call maximizers at an optimal $P$ active. At a boundary minimum an active choice alone suffices. At an interior minimum either an active choice has $H=t$ or two active choices strictly straddle $t$. Needing four requires the latter and rules out any active singleton. No two active choices straddling $t$ can share a rule. In particular $0<t<k$.

The same $P$ admits a pooled upper certificate as in \cref{eq:blocker}, with waiting probability $P/3$. Its conditional marginals satisfy $f(D)>k-1$, since otherwise it survives deletion. Every active choice must maximize its own charge at these marginals. Indeed the average upper bound using $f$ cannot exceed the common maximum, and replacing $H$ by the charge at $f$ cannot decrease it. Every member of $D$ has positive marginal and every outsider has marginal below one. Transferring mass implies that $D$ is a top set for each active choice.

If the charge of an active fair pair equals the average of its two pure charges then those two singletons are active. Thus every active pair hits each member of $D$ at least once and each outsider at most once. Missing a member would require missing all outsiders, and doubling an outsider would require doubling every member. Either case gives a linear charge. Let $J$ count doubled members of $D$. We have
\[
            2H=k+J,\qquad 0\le J\le k-1 .
\]
In particular $t>k/2$. The sum $v$ of the two rules' starting scores in half-points is an integer.

\paragraph{A price bound valid even for rules outside the new support.}
Restrict \cref{eq:delete-lp} to an optimal support of size $2k+1$. All optimal vertices use all its rules. The matching count requires list lengths $k+1,k$, all $k$ tight inside rows, $k+1$ distinct tight outside rows, and both payoff bounds tight. In particular $z>0$. The outside matching covers every prefix of the shorter list. For each such prefix the tight timer rank must be the greatest available at that prefix. Thus all optimal vertices have the same equations. The optimum on this support is unique, and the active basis argument in \cref{app:fixedgrid} gives strictly positive multipliers after merging duplicate comparisons.

Take an optimal dual for the program on the \emph{whole} menu. Its multipliers restricted to the positive columns must equal those just obtained, aggregating rows identical on that support. The order constraint $b\ge z$ is slack. Write $Q/3\in(0,1)$ for the waiting multiplier and $\alpha_i,\beta_j$ for the inside and outside comparison multipliers on the half-point scale. Both lists sum to $Q$. Inside prices are $x_i=Q-\alpha_i$ and outside prices are $\beta_j$, possibly split among copies of an outside edge. All $x_i$ and all aggregate $\beta_j$ are positive. Stationarity gives
\[
 s^*_\ell-\sum_{i\in D\ \mathrm{hit}}x_i-\sum_{j\in U\ \mathrm{hit}}\beta_j
       \ \le\ R
 \qquad\text{with equality on supported rules.}
\]
The new value is $R-(3-Q)t$. For any potentially active old pair the loss
\begin{equation}\label{eq:lossgrid}
  \rho=2R+Q(k+J)-v
     \ \ge\ \sum_{i\in D\ \mathrm{doubled}}\alpha_i+
                     \sum_{j\in U\ \mathrm{missed}}\beta_j
\end{equation}
follows by addition. This bound applies even when neither rule belongs to the new support. Equality holds for a pair on that support.

\paragraph{Geometry for $k\ge8$.}
Call the longer list timers. Write $X_0<\cdots<X_{k+1}$ for their cumulative masses including zero, and use $z$ minus the gate prefixes on the other side. Put $\delta=b-z>0$. Outside edges pair equal levels. The shorter list matches all but one timer level, say $X_p$. Each inside edge is an arrow from a matched level to a timer level exactly $\delta$ higher. These $k$ arrows on $k+2$ levels form two increasing paths, counting an isolated vertex as a path. All inside exposures equal $b$, so
\[
                        t=kz+(k-1)\delta .
\]
At any internal prefix the sum of incident prices is integral by differencing the two adjacent supported scores.

\emph{Case $0<p<k+1$.}
The two list totals equal $z=1/2$. The two extreme levels must lie on different paths. Otherwise translating the other path slightly, changing both kinds of prefix levels, preserves all active comparisons and both list totals. Adjusting the value variable by the common change of the payoff bounds contradicts independence. On each path start from its internal endpoint. There the only incident edge in the uncontracted graph has integral price. Propagating to the outer end proves that all $k-1$ outside edges at internal levels have integer prices. To see the starting edge explicitly, a path starting at an internal level has no incoming arrow at its first timer prefix. A path ending at an internal level either ends at the unmatched timer or has no outgoing arrow at its last gate prefix. In all cases the internal prefix equation starts the propagation. Positive integer prices would sum to more than $Q<3$.

\emph{Case $p=0$.}
The unmatched zero is isolated and the other levels form a single path. The timer total is $z>1/2$, the gate total is $k\delta=1-z$, and $t>(k+1)/2-1/(2k)$. Hence $t\ge(k+1)/2$ by the grid. The first timer hits every priced error. Its pure pooled charge is $k$. At price $Q$ its tilted payoff including the draft term equals the new value. At any smaller price this payoff only increases, since $t<k$. The old minimizing price therefore has $P>Q$.

The inside ranks are $(i+1,k+1-i)$ for $1\le i\le k$ and the tight outside ranks are $(j+1,k-j)$ for $0\le j\le k$. Pair timer $i+1$ with gate $k+1-i$. It covers all tight outsiders exactly once and doubles just inside row $i$. Other outsiders are dominated in rank by the tight row at the same gate prefix. Thus its $J$ is one and its loss is exactly $\alpha_i$. Any proposed active pair with $J>1$ doubling row $i$ has at least this loss and a strictly larger charge. At $P>Q$ it is strictly worse. No active choice can lie above $t$, a contradiction.

\emph{Case $p=k+1$.}
The gate total is $z<1/2$, and the tight outside ranks are $(i,k-i)$ for $0\le i\le k$. Label their prices $\beta_i$. The timer differences and the reversed gate differences show respectively that
\[
 \beta_i+x_{\rm in}(i)\in\mathbb Z\quad(1\le i\le k),\qquad
 \beta_i+x_{\rm out}(i)\in\mathbb Z\quad(1\le i<k)
\]
with absent arrow prices zero. Consider the path from zero. Of levels $1,\ldots,k$, let $w$ belong to it and $a=k-w$ to the other path. Each of the latter outside prices is integral by propagation from the other start, where there is no incoming arrow. Thus $a\le2$. We have $w\delta\le z$, so
\[
     k/2<t\le \left(k+\frac{k-1}{k-2}\right)z
           < (k+1)/2+1/6 .
\]
The grid implies $t\le(k+1)/2$.

The $w$ outside prices on the path from zero, at indices $1,\ldots,k$ on that path, have the same fractional part. The $w$ incoming $\alpha$ prices there also have the same fractional part, since $x_{\rm in}=Q-\alpha_{\rm in}$. At least $w-1-a$ steps are of the form $j\to j+1$ with $1\le j<k$, since each skipped level interrupts at most one such adjacency. At most $2-a$ of these steps have $\beta_j\ge1$ and at most two have $\alpha_{j\to j+1}\ge1$. Since $k\ge8$ there is a step with
\[
       f=\beta_j<1,\qquad g=\alpha_{j\to j+1}<1 .
\]
Every one of the $w$ incoming $\alpha$ prices is at least $g$, so $g<3/w\le1/2$.

Pair timer $j+1$ first with gate $k+1-j$ and then with gate $k-j$. The first pair covers every inside row once and misses only tight outside level $j$ among priced outsiders. The second covers all priced outsiders once and doubles just the displayed arrow. Indeed no other arrow can cross that step, which already spans the full spacing $\delta$. Unpriced outsiders are dominated at their gate rank. The pairs therefore have $(J,\rho)=(0,f),(1,g)$.

The line joining their two scores at $J=0,1$ upper bounds the score of \emph{every} potentially active pair. For $J=0$ this follows from $\rho\ge0$, $f<1$ and integrality of the scores. For $J\ge1$, at least $J-a$ doubled edges pay at least $g$. Hence
\[
           f+J(g-f)-\rho\ \le\ a g-(J-1)f <1 .
\]
The left side is the integer difference between the candidate score and the line. It is therefore nonpositive. Any two active choices bracketing $t$ can be matched or improved by interpolating our two pairs at the same charge. They share a timer and have the common top set $D$. Mixing preserves the interpolated charge. This gives an optimum on at most three rules, the desired contradiction.

\paragraph{Which outside rows can the finite test ignore?}
The original charge of a choice can change when a duplicate outsider is removed. We justify the reduction used below and in \cref{app:equal}. On the new support keep all $k$ members of $D$ with multiplicity and one representative of every maximal outside rank. This retains the largest outside exposure $v$ for \emph{every} policy on the support, since exposures are monotone in both ranks. Let $u$ be its smallest inside exposure, $d$ the sum inside, and $\widehat H$ the pooled charge computed on the retained rows. For the old optimal upper certificate write $\epsilon=k-f(D)<1$. The total outside marginal is at most $\epsilon$. Hence
\[
     a^\top f\ \le\ d+\epsilon(v-u)
                    \ \le\ d+(v-u)_+\ \le\ \widehat H .
\]
The final inequality uses just $D$ and a single swap. Thus at the putative optimal old price $P>0$, even the tilted scores computed with $\widehat H$ cannot exceed the old optimal intercept. If one ties, then $v\le u$, since the middle inequality is strict otherwise. Now $D$ is top in the original game and both charges equal $d$. In particular every tie used to disprove a four-rule start is genuine. This reduction keeps the original scores fixed and is only used to test a necessary condition.

\paragraph{Finite calculation for $2\le k\le7$.}
We give the exact procedure, counts and a standard-library implementation in \texttt{src/grid\_obstruction.py}. For each of the two matchings select the required number of distinct prefixes on both lists and pair them in reverse order. Discard a matching pair if any inside edge is coordinatewise dominated by an outside edge. Let $A$ have the resulting exposure masks as columns, the $k$ inside columns first. For every integer $1\le T<3k$ solve
\[
 A^\top\pi=(b{\bf1}_k,z{\bf1}_{k+1}),\qquad
 {\bf1}^\top\pi=1,\qquad (k-1)b+z=T/3 .
\]
Require full rank, positive weights and $b>z>0$. The table reports the number of matching pairs with at least one solution and the total number of solutions including the different $T$.

For each surviving configuration the price equations are
\[
 A(x,\beta)+R{\bf1}=s^*,\qquad
 {\bf1}^\top x=(k-1)Q,\qquad {\bf1}^\top\beta=Q.
\]
Here $(x,\beta)$ means vertical concatenation. These equations are square and nonsingular by the active basis argument. Apply their inverse to integer score vectors with the last two right sides zero. Modulo one its first $2k+1$ columns generate all possible residue vectors. Start at zero and close the group under addition of each column, reducing modulo one throughout. This ends since a common denominator is finite. Take $R$ in $[0,1)$ by shifting every score and $0<Q<3$. For each residue vector, start each $\beta$ at its least positive representative and each $x$ at its greatest representative below $Q$. Add integer units to the former and subtract them from the latter to meet the two sums. Each operation distributes at most two units since $Q<3$. Keep only positive prices. This enumerates all profiles, possibly including ones that have no physical realization.

For two hypothetical active pairs with $0\le i<j<k$, $3(k+i)<2T<3(k+j)$, put $d=j-i$. The old price must be $P=u/d$ for an integer $0<u<3d$ by equating the two active scores. Write $c_J$ for the floor of $2R+Q(k+J)$ minus the sum of the $J$ smallest $\alpha$ prices, taking the floor \emph{after} subtraction. By \cref{eq:lossgrid}, enumerate each possible common intercept
\[
 Z=dv_i-u(k+i)=dv_j-u(k+j)
       \ \le\ \min_{J=i,j}\{dc_J-u(k+J)\}
\]
downwards in steps of $d$. Stop below the largest $d v-u(2H)$ of any pure or fair choice on the post-deletion support, using twice the score for a singleton. Lower intercepts cannot be optimal. Discard an intercept if the putative old optimum $Z/(2d)-(3-u/d)t$ is at least the new value $R-(3-Q)t$. A tied singleton or a tied choice at charge $t$ rules out four, as do two tied choices sharing a rule on opposite sides. These tests exclude every remaining intercept. They use the old choices on the new support only as necessary tests, never as an exhaustive menu.

\begin{center}\small
\begin{tabular}{rrrrrrrr}
\toprule
$k$ & Matchings & Solutions & Profiles & Slopes & Intercepts & Single or at $t$ & Shared rule\\
\midrule
2 & 4 & 7 & 128 & 30 & 4 & 4 & 0\\
3 & 7 & 13 & 563 & 1,107 & 27 & 21 & 6\\
4 & 11 & 21 & 1,353 & 4,410 & 39 & 31 & 8\\
5 & 9 & 21 & 2,417 & 10,866 & 38 & 33 & 5\\
6 & 15 & 31 & 4,640 & 30,900 & 69 & 57 & 12\\
7 & 20 & 38 & 7,247 & 61,245 & 66 & 59 & 7\\
\bottomrule
\end{tabular}
\end{center}
As a cross-check, \texttt{src/grid\_cross.py} constructs the two directed paths explicitly. It describes each level by its starting height and a multiple of $\delta$, solves two scalar equations for the starting height and spacing, propagates price residues along the paths and tests integer score pairs directly. It reproduces the same 16,348 profiles and finds no viable crossing. \Cref{app:finite} gives a third calculation using the swaps directly. This completes the finite part of \cref{th:incompatible}. \Cref{sec:dozen} attains $2k$ at $k=3$. We next show why this example cannot extend to larger budgets at the same penalty.

\paragraph{A consequence for any fixed rational scoring grid.}
Suppose $m s_j$ and $m t$ are integral with $m\ge3$, and $k\ge m^2-1$. Then a four-rule start again permits at most $2k$ rules afterwards. The larger $2k+2$ is already excluded by \cref{th:gridlimit}. In the analytic proof for $2k+1$, replace the three units per correction by $m$. The interior omission would force $k-1\ge m$ units of outside prices. When $p=0$ the distance $1/(2k)$ cannot bridge a grid step below $(k+1)/2$. When $p=k+1$ we have $a\le m-1$ and $w\ge k-m+1$. Thus
\[
   t<\frac{k+1}{2}+\frac{m-2}{2(k-m+1)}
        \ \le\ \frac{k+1}{2}+\frac{1}{2m}.
\]
The first strict bound follows as before from $w\delta\le z<1/2$. Of at least $k-2a-1$ consecutive steps, at most $2(m-1)-a$ can have a price of at least one of the two indicated kinds. The former count is strictly larger. Finally $a g<(m-1)m/(k-m+1)\le1$ when $a>0$, and the zero case is immediate. This gives the same integer line bound. In particular a four-to-$(2k+1)$ jump at large budgets requires an increasingly fine score grid.

\paragraph{Two edits and the reverse direction.}
At $k=2$ the conditional bound of four can be attained by a value-preserving deletion. A change in value can also reduce the minimum support. To see both, use two timers and two gates. In order $A,B,C,D$ use cells $(1,2),(1,1),(2,0),(0,2)$ with $B,C$ spoils and the others double errors. Add two late correct drafts at $(0,2)$, two late wrong drafts at $(0,1)$, a late wrong draft at $(2,0)$ and a timely repair at $(0,0)$. The starting scores in half-points are $(5,2,5,4)$ and $T=4$.

The pooled value is $1/6$ of a half-point, attained by $(2,1,1,2)/6$. Put $1/3$ on the draft comparison and $2/3$ on waiting with correction marginals $(1,1/2,1/4,1/4)$. This always corrects $A$ and draws one other correction. The tilted upper bound is tight on every interior action. In particular the two rules of the higher-charge pair have marginal hit sums $7/4$ and $5/4$, even though they have the same tilted score. Equality requires $B,C,D$ tied, and equating the draft and attacked comparisons then fixes the stated masses. The certificate survives deletion of $\{B,C\}$, so both the value and the minimum of four persist.

Excluding $\{A,C\}$ instead yields $2/9$ of a half-point with $(4,1,0,4)/9$. A matching upper bound uses the draft, waiting under $\{A,B\}$ and waiting under $\{A,D\}$ in proportions $(4,4,1)/9$. The third action is strictly below this bound, and tying the three comparisons determines the other three weights. Finally, excluding $\{A,B\}$ instead gives $1/2$ of a half-point with $(1,0,1,0)/2$, certified by waiting under $\{A,C\}$ and $\{A,D\}$ equally. No pure rule has this nonintegral value. Thus three different single deletions on the same table give new minima of four, three and two.
\subsection{A four-to-\texorpdfstring{$2k$}{2k} jump also depends on the score}\label{app:equal}

\begin{theorem}[Half-point penalty, four-rule start]\label[theorem]{th:equal}
For $k\ge4$, if the minimum pooled support is four and $c=1/2$, the minimum optimal support after excluding a single nonempty update is at most $2k-1$. This statement would be false at $k=3$ by \cref{sec:dozen}. The bound is attained by \cref{th:frontier}.
\end{theorem}

Thus the penalty in \cref{app:literal} is a genuine qualification. Here is the argument, including the additional finite cases. We use the notation of \cref{app:obstruction}. By \cref{th:incompatible} it suffices to rule out exactly $2k$. There would then be a strict improvement. Fix a smallest new support and restrict attention to it for the vertex calculation. Denote its list sizes by $l,r$. Wherever we speak of ranks we mean ranks on these lists. The old optimal pairs need not lie on them.

\paragraph{Common tests.}
The old active pairs, their doubled hit counts $k+J$ and the price bound \cref{eq:lossgrid} still apply. In the presence of a slack inside row its $\alpha$ is zero, so it has price $Q$. Aggregate identical active comparisons on the chosen support. Inactive outside rows have zero price. We must have $Q>0$. Otherwise all comparison prices vanish and stationarity gives identical scores on the support. Moving each list's mass to its last supported rule then weakly decreases every charge while preserving the scores, contradicting minimality. In particular the new attacked comparison binds. We use the following tests repeatedly.

\begin{enumerate}
\item If two pairs sharing a rule have a common top set $D$, charges bracketing $t$ (allowing equality) and a line through their scores that upper bounds all potentially active pairs at their respective charges, the old minimum is at most three. This is the interpolation argument in \cref{app:obstruction}. A pure rule and a pair work as well.
\item In particular suppose $k/2<t\le(k+1)/2$ and two such pairs at $J=0,1$ have losses $f,g$ in $[0,1)$. If all but $a$ inside drop prices $\alpha$ are at least $g$ and $ag<1$, the line condition follows. At $J=0$ the excess above the line is at most $f$. At $J\ge1$ it is at most $ag-(J-1)f$. In either case this excess is integral.
\item If a supported rule hits all priced errors and all of $D$, then $P>Q$ by the pure comparison in the case $p=0$ of \cref{app:obstruction}. At $P>Q$, any pair doubling a row $i$ and at least one other row is beaten by a pair at $J=1$ with loss $\alpha_i$ whenever that latter pair exists. The inequality follows from \cref{eq:lossgrid}.
\end{enumerate}

\paragraph{Exhausting the possible shapes.}
At an optimal vertex, at least $2k$ distinct exposure equalities are needed. Each type has at most $\min(l,r)+1$ edges and there are at most $k$ inside edges. Thus up to interchanging lists the sizes are $(k,k)$ or $(k+1,k-1)$. Delete repeated outside ranks and all outside ranks dominated by another outside rank in both coordinates, retaining the maximal ones. Every distinct tight outside rank survives, since the weights are positive. The maximal outside ranks are an antichain, meaning that neither coordinate pair dominates the other. They number $k$ or $k+1$.

With $k$ maximal outside ranks all $k$ inside and $k$ maximal outside rows have to be tight and distinct within each type. Both payoff comparisons are tight. Call this case I. With $k+1$ maximal outside ranks both lists have length $k$ and the outside ranks are precisely
\[
                          U_i=(i,k-i),\qquad 0\le i\le k.
\]
Every inside row has rank sum at least $k+1$, since its exposure exceeds the greatest outside exposure. If the $k$ inside ranks are distinct and pairwise incomparable they must be $D_i=(i,k+1-i)$, $1\le i\le k$. Call this case II. Otherwise there must be $k-1$ distinct tight inside ranks and all outside ranks are tight. Call this case III. Either one inside rank repeats or one row is strictly above the minimum. In the latter case that row is determined by a strict dominance among the inside ranks, since at least $k-1$ distinct ranks must tie. These alternatives also exhaust degeneracies.

In cases I and III all optimal vertices on the restricted support have the same equations. They all have full support by minimality. The basis and strict multiplier argument from \cref{app:obstruction} therefore applies, with $0<Q<3$ and positive multipliers on the distinct active rows. Case II will not use strict multipliers or uniqueness.

\paragraph{Case I for $k\ge12$.}
All inside exposures equal $b$, and $t=kz+(k-1)\delta$, where $\delta=b-z>0$. Order the lists so their masses satisfy $A\ge B$, $A+B=1$. Since $t>k/2$ we have $b>1/2\ge B$. The first list's zero prefix cannot occur on an inside edge. Thus its length $l$ is at least $k$.

Use timer prefixes $X_i$ and transformed gate prefixes $Y_j=z-\text{(gate prefix at $j$)}$. Each tight outsider identifies one $X$ with one $Y$. An inside arrow goes from a $Y$ to an $X$ exactly $\delta$ higher. At an internal prefix the sum of incident prices is integral. A chain of matched levels joined by arrows, with all connecting prefixes internal, therefore has a common residue modulo one for the outside prices and a common residue for the connecting $\alpha$ prices. An unpaired internal prefix with just one incident edge forces its price to be integral.

\emph{Terminal matches.}
First dispose of $z\ge A$. Both inside zero ranks are absent, so $l=r=k$ and the $D$ cells are $(i,k+1-i)$ for $1\le i\le k$. If $z>A$, both $X_0$ and $Y_0$ are isolated, impossible since there are exactly two paths and at least one edge. Suppose $z=A$.

If $X_0$ is isolated, the other path uses all positive timer prefixes. Its outside cells are $(i,k-i)$ for $1\le i\le k$. Indeed all positive $X_i$ must match and even $X_1=Y_r+\delta$ exceeds $Y_r$, so just this lowest gate level is unmatched. Hence $B=k\delta$ and $t=k-(k^2-k+1)\delta\ge(k+1)/2-1/(2k)$. The grid gives $t\ge(k+1)/2$. The first timer hits every priced row. The pair at the two ranks of each $D_i$ covers all priced outside rows once and doubles just that $D_i$. The third common test rules out the required higher active pair.

Otherwise $X_0$ is matched, forcing $z=A=B=1/2$ and $X_0=Y_r$. If $Y_0$ is isolated, $X_k$ is unmatched and the single remaining path joins zero to $1/2$ in $k$ steps of size $\delta$. This gives $t=(k+1)/2-1/(2k)$ off the grid. Finally suppose both ends are matched. They must be on different paths, since translating a path with only internal prefixes preserves normalization, all exposure equations and the balance of the two payoffs. Each path then has an internal endpoint, where the one incident price is integral. Propagation towards the boundary forces all $k-2$ internal outside prices to be integral, contradicting $Q<3$.

\emph{A long sequence of matched levels.}
First consider either of the following configurations.
\begin{itemize}
\item $B\le z<A$, including the possibility that $X_0$ is unmatched.
\item $z<B$ and some inside arrow starts at $Y_0$.
\end{itemize}
The $w\ge k-2$ matched levels with nonintegral outside prices form a single sequence along arrows. We justify this carefully as there may be two paths. In the first configuration follow any nonintegral outside price backwards, towards lower levels. A matched positive timer prefix is internal since $z<A$. There the incoming arrow must exist and have nonintegral price. Its lower gate prefix must also have an outside edge of nonintegral price unless it is an end prefix. The gate prefix $Y_0=z$ cannot be the start of such a backwards step from a matched level at most $z$. The backward sequence must therefore start at $X_0$ or at the bottom gate prefix $Y_r=z-B$. If $z>B$, $X_0$ is isolated. If $z=B$, the two starts coincide when matched, and otherwise $X_0$ is isolated. Thus there is just one possible start. In the second configuration the two ends $X_l,Y_r$ are unmatched by outside edges since $z<B\le A$. Both lists have length $k$. The edge starting at $Y_0$ must end at $X_l$, since it is the highest arrow and all $k$ positive timer prefixes are used. Now follow a nonintegral outside price forwards. It must reach the outside level at $Y_0$, since only that prefix or $X_l$ could stop propagation, and $X_l$ has its unique incoming arrow from $Y_0$. These arguments show that the nonintegral outside prices belong to a single sequence with a common residue. Its complement has size $a=k-w\le2$ by the outside price sum.

Suppose first that $t\le(k+1)/2$. At least $w-1-a-2$ consecutive links of this sequence have no intervening prefix on either list. Indeed each of the $a$ other matched levels can interrupt at most one link, and there are only two unmatched individual prefixes in total. Drop one further link if its lower gate index is $r$. The remaining links have outside cells $(i,j),(i+1,j-1)$, inside cell $(i+1,j)$ and $j<r$. At most $2-a$ have lower outside price at least one and at most two have inside drop price at least one. Since $k-2a-4>4-a$ for $k\ge12$, we have a link with both prices $f,g$ below one. The pairs
\[
             (T_{i+1},G_{j+1}),\qquad (T_{i+1},G_j)
\]
have $J=0,1$ and losses $f,g$. The former misses just the lower priced outside cell, the latter doubles just that inside cell. This follows by the two rank orders and the strict separation of inside and outside rows. All $w-1$ link drop prices are at least $g$ by their common residue. Hence $(a+1)g<3(a+1)/(k-a-1)\le1$, and the second common test applies with $a+1$ exceptions.

To bound $t$, in the second configuration $b=A$ so $A-B<\delta$, giving $t<k/2+(k-2)\delta/2<(k+1)/2$. The last inequality uses $\delta\le1/(k-1)$ from \cref{app:smallgain}. In the first configuration with $z=B$, the $w$ matched levels fit between zero and $z$, so $(k-3)\delta\le z$. Then $t\le k/2+(k-1)/(2(k-3))<(k+1)/2+1/6$, enough by the grid.

It remains here to consider $z>B$ and $t>(k+1)/2$. The first timer then sees every priced row. Both $X_0$ and $X_l$ are unmatched by outside edges, so $l=k+1$ and $r=k-1$. All gate prefixes are used by both matchings. The $k$ outside timer ranks are $1,\ldots,k$ and at each gate rank the inside match has strictly larger timer rank. Hence
\[
          U_i=(i,k-i),\qquad D_i=(i+1,k-i),
                           \quad 1\le i\le k.
\] For any doubled $D_i$ with positive second coordinate the pair at its two coordinates covers every priced outside cell once and doubles just $D_i$. At most one $D_i$ has second coordinate zero. Hence the third common test rules out every active $J>1$. This contradicts the required charge above $t$.

\emph{Both outside extremes are below the two list totals.}
The remaining configuration is $z<B$ with no arrow from $Y_0$. The ranks must be
\[
   U_i=(i,k-1-i)\quad(0\le i<k),\qquad
   D_i=(i,k+1-i)\quad(1\le i\le k).
\]
Indeed each list has $k$ nonterminal prefixes and both inside zero ranks are absent. The equalities give $X_{i+2}=X_i+\delta$ for $0\le i\le k-2$, and the same recurrence for the ordinary gate prefixes. The first timer weight is $b-B$ and the first gate weight is $b-A$. Both ordinary prefixes at index $k-1$ equal $z$. If $k$ is odd, each final weight equals the first weight of that list. Thus the two initial weights, one from each list, sum to $\delta$. Moving them oppositely while preserving the recurrences leaves all equalities fixed, including normalization. This contradicts independence. If $k$ is even, both list totals are $k\delta/2=1/2$. Thus $\delta=1/k$ and $k/2<t=kz+(k-1)\delta<k/2+1$.

The inside prices $x_i$ are congruent for indices two apart, by differencing the two lists at the same outside row. The terminal scores give $x_1\equiv x_k$ modulo one, joining both parities. Consequently all $\alpha$ share a residue and all $\beta$ do as well. Let $g=\min\alpha$, $f=\min\beta$, both less than $3/k$. For some $1\le j\le k-2$,
\[
                 \alpha_{j+1}=\alpha_{j+2}=g,\qquad
                 \beta_{j-1}=\beta_j=f .
\]
At most two prices on each list can exceed the respective minimum and each eliminates at most two indices. Pair $T_{j+1}$ successively with gates $G_{k+1-j},G_{k-j},G_{k-1-j}$. They give $J=0,1,2$ with losses $2f,f+g,2g$. This line bounds every eligible score. For $J=0,1$ a possible excess is bounded by $(2-J)f<1$, using $\rho\ge Jg$. For $J\ge2$ it is nonpositive. Apply integrality and interpolate adjacent pairs bracketing $t$.

\paragraph{Case II, allowing nonunique optima.}
The outside cells are now $U_i=(i,k-i)$ for $0\le i\le k$ and $D_i=(i,k+1-i)$ for $1\le i\le k$. Prices on slack edges are zero. Differencing scores gives
\[
     \alpha_i\equiv\alpha_{i+1},\qquad
     \beta_i\equiv\alpha_i-Q\pmod1,\qquad 1\le i<k .
\]
At every $D_i$ the pair at its coordinates doubles just this row and covers all priced outside rows once. At $U_i$, $1\le i<k$, increasing both coordinates by one gives a pair with no doubled member and just this priced outsider missed. Their losses are $\alpha_i$ and $\beta_i$ respectively, with a zero price allowed. Neighboring entries of the sequence
\[
             \alpha_1,\beta_1,\alpha_2,\ldots,\beta_{k-1},\alpha_k
\]
give pairs sharing an action.

If $t\ge(k+1)/2$, at least one outside end is slack. Otherwise $z=1/2$, and the sum of the $D$ exposures equals the sum of the $U$ exposures, at most $(k+1)/2$. The reduced charge is strictly less, yet must be at least $t$ because waiting binds. An unpriced end gives a first rule hitting all priced rows. The third common test excludes $J>1$.

Now $k/2<t<(k+1)/2$. Put $g=\min\alpha\le3/k<1$. If $Q=3$, every potential $J=0$ pair has loss congruent to $g$ by \cref{eq:lossgrid} and integrality of scores, hence at least $g$. The $J=1$ pair with loss $g$ beats it at any old price $P<3$. This rules out the lower active pair. If $Q<3$, then $f=\min_{1\le i<k}\beta_i<1$. Any adjacent $f,g$ in the sequence gives the second common test with no exceptions. Since at most two entries of each kind reach one, an absence of adjacency requires $k=4$. Indeed each minimal $\beta$ would need two nonminimal neighboring $\alpha$ entries, so only one minimal $\beta$ is possible.

For $k=4$ with no such adjacency, there are two $\alpha$ prices equal to $1+g$, two equal to $g$, two internal $\beta$ prices equal to $1+f$ and one equal to $f$. Thus $Q=2+4g$. If $g=0$ then $f=0$ and the two minimizing pairs interpolate the new value already in the old game. Otherwise $f>0$ since $0<3g<1$ and $f\equiv-3g$. All inside rows and all internal outside rows are tight. At an optimal vertex at least one outside end is tight as well. Let $v_i$ be the outside exposures. Each timer weight is $b-v_{i-1}$ and each reversed gate weight $b-v_i$. Thus $\delta\le1/(2k)$ and one list has total $k\delta$, with the other total $z=1-k\delta$. Both payoff bounds bind since $0<Q<3$. It follows that
\[
        t=k-(k^2-k+1)\delta\ge (k+1)/2-1/(2k),
\]
which for $k=4$ contains no allowed grid value strictly below $(k+1)/2$.

\paragraph{Case III.}
The $k+1$ outside equalities give $z=1/2$ and mirrored lists. Contract the matched pairs into levels $0=X_0<X_1<\cdots<X_k=1/2$. The $k-1$ distinct tight inside ranks give two increasing paths of arrows of spacing $\delta$. A cell $(j,k-i)$ corresponds to an arrow from $i$ to $j$. If an inside rank repeats, apply the path translation and integrality proof of \cref{app:fixedgrid}, using the sum of prices on a repeated edge. The extreme levels must lie on different paths. Every internal $\beta$ is integral, impossible since $k-1\ge3$. Otherwise write $u\to v$ for the one loose inside arrow, meaning
\[
            \omega=X_v-X_u>\delta,\qquad
            t=k/2+(k-2)\delta+\omega .
\]
Only the tight arrows form the two paths. The loose arrow has price $Q$. At an internal level $i$ the two integers given by the score differences are
\begin{equation}\label{eq:loose}
 \beta_i+x_{\rm in}(i)+Q\ind\{i=v\},\qquad
 \beta_i+x_{\rm out}(i)+Q\ind\{i=u\} .
\end{equation}
Here $x$ refers only to tight arrows, counting absent arrows as zero.

\emph{The two extremes are on one path.}
The loose arrow must join the two paths, since otherwise the other path can be translated without changing the equations. Summing the differences in \cref{eq:loose} along that other path forces $Q$ integral. Propagating from its start makes all its outside prices integral. Since $Q<3$ and the other outside prices are positive, this path is a singleton $p$, $\beta_p=1$ and $Q=2$. Thus the long path has $k-1$ steps of spacing $1/(2(k-1))$, skipping just $p$ in the rank order. The tight $\alpha$ prices have a common fractional part. The internal outside prices other than $\beta_p$ have that same fractional part, and sum to less than one. Write that part as $g>0$. Then $(k-2)g<1$ and $(k-1)g$ is integral, hence $g=1/(k-1)$. All these internal outside prices equal $g$. Exactly one tight $\alpha$ exceeds $g$, by one.

Take any internal level $i$ strictly between $u$ and $v$. Such a level exists since the loose arrow spans more than one spacing and has $p$ as one end. It belongs to the long path. The pair $(T_{i+1},G_{k+1-i})$ misses $U_i$ and doubles only the loose arrow. Its loss is $g$. Each of the two adjacent pairs $(T_i,G_{k+1-i})$, $(T_{i+1},G_{k-i})$ covers every priced outside row once and doubles the loose arrow and one of the two different neighboring tight arrows. At least one has loss $g$. At integer $Q$ every potentially active loss is congruent to $g$, so none is smaller. Since $1<2t-k<2$, interpolation at $J=1,2$ suffices.

\emph{The extremes are on different paths, $k\ge6$.}
Write $L$ for the path starting at zero, $H$ for the path ending at $k$. Integer $Q$ would make all internal $\beta$ integral by propagation from the internal ends. To detail the other possibilities, subtract the two congruences in \cref{eq:loose}. On $L$ work backwards from its end. The incoming price at $i$ is congruent to $Q$ times the number of starts of the loose arrow minus the number of its ends on the suffix of $L$ beginning at $i$. On $H$ work forwards from its start. The outgoing price at $i$ is congruent to $Q$ times the number of ends minus the number of starts on the prefix through $i$.

If $u\in L,v\in H$, each internal index yields an integral price. On $L$ through $u$ use the incoming $\alpha$ and after $u$ use $\beta$. On $H$ from $v$ use the outgoing $\alpha$ and before $v$ use $\beta$. They are distinct. This would require at least $k-1>4$ integer prices while the two sums are each below three. If $u\in H,v\in L$, both $\beta_u,\beta_v$ are integral. Every other internal $\beta$ is either integral or congruent to $Q$. Writing $Q=2+f$ with $0<f<1$, just these two integer prices and one other such $\beta$ already cost $Q$, leaving no room for the rest.

It remains that $u,v$ are on the same path, say $L$ after reversing and exchanging the lists. Now internal $\beta$ prices are integral except strictly between $u,v$ on $L$, where they are congruent to $Q$. At least $\beta_v$ is integral. There cannot be two, by the preceding argument. Hence $u=0$, $v=k-1$, and $H$ consists of $k$ alone. We must have $Q=2+f$ with $0<f<1$, since $Q=1+f$ cannot pay one integral outside price and the other positive prices. Thus $\beta_{k-1}=1$, $\beta_i=f$ for $1\le i\le k-2$, and $f<1/(k-3)$. The two outside end prices are equal by terminal score congruence and sum to $1-(k-3)f$. Every tight inside price is congruent to $-f$ and is below $Q$. It must be $2-f$ or $1-f$. If there are $d$ occurrences of $1-f$, summing the tight inside prices gives $f=(2-d)/(2k-3)$, so $d=0$ or $1$.

The pair $(T_k,G_1)$ covers all priced rows once and has $J=0$ and zero loss. For $J\ge2$ the loss is at least $2f(J-1)\ge Jf$ because every doubled tight arrow costs at least $2f$. For $J=1$ the loss is congruent to $f$ and nonnegative. Thus the line $2R+Qk+2J$ upper bounds all potentially active doubled scores. The first timer has charge $k$ and score $R+Qk-\beta_0$. Twice this score is at least the line at $J=k$ since $2\beta_0=1-(k-3)f\le kf$. Interpolate this pure action and the pair to contradict the four-rule start.

\paragraph{Remaining finite cases and treatment of unseen rules.}
For case I at $4\le k\le11$ and case III with a loose arrow at $k=4,5$, \texttt{src/grid\_equal.py} uses the rational procedure of \cref{app:obstruction} with the following changes. Use $2k$ rules, list sizes $k,k$ or $k+1,k-1$ and $3k/2<T<3k$. In case I both matchings have $k$ edges. In case III use $k-1$ tight inside and $k+1$ tight outside edges. Enumerate every possible loose cell strictly dominating at least one inside cell, testing that its exposure $a_*$ is strictly greater than $b$. Use $(k-2)b+z+a_*=T/3$ and give the loose column price $Q$ rather than a variable price. Thus the remaining inside prices sum to $(k-2)Q$. The loose row contributes zero to the list of drop prices. The strict comparison, integrality and crossing tests are otherwise unchanged.
\begin{center}\small
\begin{tabular}{rrrrrr}
\toprule
$k$ & Case I, $k,k$ & Case I, $k+1,k-1$ & Case III & Intercepts & Extra rank test\\
\midrule
4 & 1,494 & 400 & 52 & 332 & 2\\
5 & 1,896 & 792 & 38 & 154 & 0\\
6 & 4,688 & 1,624 & -- & 426 & 0\\
7 & 7,172 & 3,011 & -- & 880 & 0\\
8 & 11,946 & 4,554 & -- & 688 & 0\\
9 & 16,700 & 7,363 & -- & 1,376 & 0\\
10 & 25,552 & 10,318 & -- & 1,014 & 0\\
11 & 33,692 & 15,291 & -- & 1,984 & 0\\
\bottomrule
\end{tabular}
\end{center}
The first three count columns give profiles including $T$. Of 6,854 candidate intercepts, 4,213 admit a singleton or a choice at $t$, and 2,639 have opposite choices sharing a rule. This leaves two intercepts at $k=4$, with the same prices. We include the last calculation explicitly.

In half-points the remaining system, up to an integer shift of all scores, has
\[
\begin{split}
    D_i&=(i,5-i),\quad 1\le i\le4,\qquad U_i=(i,3-i),\quad 0\le i\le3,\\
    x&=(22,38,38,22)/16,\qquad \beta=(10,10,10,10)/16,\\
    Q&=5/2,\qquad R=-22/16 .
\end{split}
\]
The two values are $T=7,8$. Both crossings would require a pair at $J=0$ of score sum seven. Suppose it hits $a$ members of $D$ on the timer side, hence $4-a$ on the gate side. The hit members are the largest $a$ timer ranks and the largest $4-a$ gate ranks respectively. On either list an action hitting $a$ inside rows can reach at most $a$ of the priced outside ranks. Indeed if $a<4$ it misses inside rank $4-a$, so must miss all strictly smaller ranks. This permits arbitrary splitting at tied ranks by additional rules, including splitting duplicate outside rows. For $a=0,1,2,3,4$ the upper bounds on one integer score are
\[
     \left\lfloor\frac{-22+\text{sum of the first $a$ entries of }(22,38,38,22)+10a}{16}\right\rfloor
                        = -2,\ 0,\ 3,\ 6,\ 8 ,
\]
using symmetry of the prices. The bounds at $a$ and $4-a$ sum to six in every case. Thus even these crossings fail.

For a second calculation, \texttt{src/grid\_equal\_cross.py} builds the paths by rank omissions, propagates equation residues at internal vertices and compares pairs of integer scores. All 146,583 profiles (including the integer balance) agree entry by entry in \texttt{tests/test\_deletions.py}. It recovers the same two rank tests. Neither calculation restricts the original optimal policies to the new support. A third method reaches the same two cases in \cref{app:finite}. This completes \cref{th:equal}.

\paragraph{Checks beyond the enumeration.}
We repeated the path calculation where it is unnecessary for the proofs. For support $2k+1$ we checked $8\le k\le10$, for case I we checked $12\le k\le16$, and for case III with a loose row we checked $6\le k\le8$. All 683,645 additional profiles were excluded (\texttt{src/grid\_overlap.py}). In a separate numerical check we also built games using the better endpoint after each edit set. On the twelve-request table and the four-rule examples of \cref{th:frontier} at $k=4,5,6$ a numerical LP over each possible triple, including endpoints, gives a strictly smaller old guarantee. These optional numerical tests are not needed for the proofs.
\subsection{When several updates are ruled out}\label{app:components}

There is a distinction between the number of forbidden sets and how many of them can matter together. In this subsection all sets of size less than $k$ are allowed. Join two forbidden $k$-sets when one exchange turns one into the other. This is the induced subgraph of a Johnson graph. Let $l$ be an upper bound on the number of vertices in any connected component, with $l\ge1$.

\begin{theorem}[Several exclusions]\label[theorem]{th:components}
For $k\ge2$ define
\[
      h_*=\begin{cases} k & l=1,2,\\ k+l-1 & l\ge3.\end{cases}
\]
On two chains the worst minimum support is $2h_*+2$. If waiting initially weakly wins it is $2h_*$. Both statements concern the optimum and both are sharp even for the support needed to achieve a strictly positive value, conditional on one being attainable. The bounds allow the penalty to vary across instances. For $k=1$, any number of exclusions just removes editable rows and the bounds are three and two.
\end{theorem}

\paragraph{Decomposition.}
At a fixed lottery, the $k$-sets whose charge strictly exceeds a given cutoff induce a connected graph when nonempty. To see this, exchange towards a fixed sorted top set, never decreasing the charge. This is the elementary special case of the geometry behind forbidden-vertex decomposition \citep[Proposition 7]{forbidden}. Choose the cutoff equal to the largest allowed charge. All strictly worse sets lie in one forbidden component. Therefore the gain after all exclusions is the \emph{maximum} of the gains after excluding one component at a time. If nothing is excluded above the cutoff, each component alone gives that same gain. Maximization over lotteries commutes with this maximum, even with any fixed support limit. In particular the one-deletion analysis applies jointly to any number of pairwise nonadjacent exclusions. For example, number the $m$ errors from 1 to $m$ and take a largest class of $k$-sets with fixed index sum modulo $m$. It has at least $\binom mk/m$ members and no two differ by one exchange.

\paragraph{Upper bound.}
If the value stays unchanged use the pooled solution. Otherwise keep a smallest subfamily $\mathcal D$ of the exclusions retaining the improved optimum. By decomposition it is connected. At every optimum of this smaller problem, each forbidden set has charge strictly above the largest allowed charge, since otherwise we could restore it. Let $H$ be their union and $b=|H|$. Adding vertices along a spanning tree gives $b\le k+|\mathcal D|-1$. Each error in $H$ is strictly more exposed than every outsider, including a zero dummy. Indeed, in a forbidden set containing it, replacing it by an outsider is allowed. Replacement by the dummy means not spending the last correction.

As in \cref{eq:delete-lp}, take $x,z,g$ as variables. Bound outside exposures above by $z$ and inside ones below by $z$. On this region the allowed charge is the maximum over allowed $k$-sets in $H$ and over $k-1$ elements of $H$ plus the largest outsider. Any set with two outsiders can be improved weakly by replacing all but one from $H$. In the waiting inequalities use $z$ for that last exposure, and retain the draft bound if necessary. This program is conservative for larger $z$ and exact for the least feasible $z$. Choose an optimal vertex minimizing $z$ among optima. All inequalities $a_i\ge z$ on $H$ are slack there.

On the $r$ supported rules there are $r+2$ variables. There are at most $r/2+1$ distinct tight outside equations by the matching argument. The waiting rows have rank at most $b$. Indeed regard attacks as incidence vectors on $H$ and a single outside symbol. All active vectors have size $k$ and the same scalar product with $(a_H,z)$. Their differences are orthogonal to two independent vectors, the vector of ones and $(a_H,z)$, in dimension $b+1$. They span dimension at most $b-1$. Add one waiting row. Including normalization and the draft bound yields
\[
       r+2\le 1+1+b+r/2+1 .
\]
Dropping the draft bound saves two rules. A solution for the smaller subfamily is optimal under all the exclusions, since their optima agree.

For two adjacent excluded sets write their intersection as $C$ of size $k-1$, with remaining elements $u,v$. When both are indispensable, each member of $C$ has exposure strictly larger than either $u$ or $v$. For example, compare $C+u$ with $C-i+u+v$. Thus at most $k$ waiting rows matter locally, namely $C$ plus the outside symbol and the $k-1$ sets $C-i+u+v$. This replaces $b=k+1$ by $k$ in the count. It explains why two exclusions cannot increase the sharp bound.

\paragraph{Matching lower bounds.}
The cases $l=1,2$ already allow one exclusion. Use \cref{app:literal,app:saturation,app:fixedgrid} for the optimal support examples and \cref{th:single} in the waiting case. In the small-budget construction at the end of \cref{app:fixedgrid} the common interior offset $\eta=1$ may be replaced by a sufficiently small positive rational, with the score denominator enlarged as below. The optimum over the interior simplex is unique for every offset. By compactness every face missing an action has a strict gap at offset zero. Thus a strict win can be made to require every action as well. The three-rule $k=1$ example can likewise use $s$ shifted down uniformly on the interiors, keeping $t$ fixed and using late rows to realize the rational scores.

For $l\ge3$ put $m=k+l-1$. Use $n=m+1$ rules per list when both comparisons matter, or $n=m$ in the waiting case. Use double errors at $U_j=(j,n-j)$ for $0\le j\le n$ and spoils on the following two sets of cells:
\[
  W_i=(i,n+1-i)\quad(1\le i\le l),\qquad
  C_i=(i+1,n+1-i)\quad(l\le i\le m-1).
\]
The forbidden family consists of the $l$ sets $C\cup\{W_i\}$. There are $k-1$ core elements. Allow every other correction set within the budget. At the uniform interior policy, the exposures on $U,W,C$ are respectively $1/2$, $1/2+\delta$, $1/2+2\delta$, with $\delta=1/(2n)$. The following two kinds of attacks are worst and tied:
\begin{enumerate}
\item the whole core and one $U$,
\item all but one member of the core and two distinct $W$.
\end{enumerate}
Indeed each missing core member can add at most one more leaf, and the first missing core member already permits two. Write $A(x)$ for the uniform average charge of the displayed attacks. Their common charge at the uniform policy is $t_*=k/2+2(k-1)\delta$.

In the two-comparison case use $t=t_*$ and $s(x)=(t+A(x))/2+\eta$ on interiors. In the waiting case take $t=0$ and $s(x)=A(x)+\eta$. Averaging the attacked comparisons, with half the weight on the draft bound in the first case, proves the upper bound $\eta$. Uniform play attains it. Equality requires every displayed attack tied. The $U$ exposures therefore all equal $1/2$ and the gate weights mirror the timers. Varying the two leaves, possible since $l\ge3$, forces all leaf exposures to coincide. All core exposures coincide as well, and their excess above $1/2$ is twice the leaf excess $d$. The first $l$ timer weights equal $d$. Each consecutive pair beginning at positions $l,\ldots,m-1$ sums to $2d$, forcing all weights through $m$ to equal $d$. When $n=m$, the list total gives $d=\delta$. When $n=m+1$, equality with the draft bound gives $k/2+2(k-1)d=t_*$, also forcing $d=\delta$ and fixing the last weight. This proves uniqueness.

At offset zero the best interior value is zero and all proper faces are strictly worse. Choose a positive rational $\eta$ smaller than the minimum gap to a proper face and smaller than $\delta/2$. Even breaking even on the interior now requires every rule. Removing endpoint mass preserves a strict win. All these rational gains can be realized by choosing a common denominator $Q$ and using the late blocks of \cref{app:saturation} at penalty $(1+1/Q)/(2-1/Q)$, with the matching endpoint offset. No editable rows are added. Every rank is already represented by $U$. In particular, for $k=2$ a single group of $l$ adjacent exclusions can force $2l+4$ rules. The general integer-score bound in \cref{app:match} shows why this last growth at fixed $k$ cannot occur on entirely timely data.
\section{A complete audit of single-set restrictions}\label{app:pivots}

\subsection{From a value bound to a short list}
Keep the empty update. After deleting a $k$-set $D$ the polytope of conditional correction marginals is
\[
       0\le f\le1,\qquad {\bf1}^\top f\le k,\qquad f(D)\le k-1 .
\]
Expand any square subdeterminant along unit rows. At most the two sum rows remain, giving only $0,\pm1$ as determinants. With integral right-hand sides the vertices are therefore integral. The binary points are exactly the allowed edits. In \cref{eq:blocker} use $y=qf$, $0\le y_i\le q$ and multiply the budgets by $q$ for a linear program. A worst payoff is independently computed from the gains and a sorted list of exposures. If $D$ is uniquely on top, reduce the charge by the gap to the best replacement. At ties the reduction is zero.

For $q>0$ let $J$ be any top $k$ indices of $f$. If $f(J)\le k-1$, there is no candidate. Otherwise enumerate $J$ and each single exchange losing less than $f(J)-(k-1)$ in mass. By \cref{prop:screen} these exhaust the candidates and form a clique. If two exchanges remove different indices, they share an inserted index. Every other exchange must then share the same inserted index. Otherwise all exchanges remove the same index. This proves the count, including when only one exchange is possible. For $k=m$ test just $J$. Membership alone is inconclusive. A second optimal adversary retaining a candidate's upper bound may eliminate many more candidates at once.

\paragraph{Separate sign calculation.}
When the initial value is positive, attaining a nonpositive upper bound requires $q>0$. Write $w=(1-q)/q$. The minimum fractional budget for failure is
\[
       \min_{w\ge0,\,0\le f\le1}\ {\bf1}^\top f
                  \quad\text{subject to}\quad Af\ge s+w p .
\]
Infeasibility means that even allowing every error to be corrected leaves a strict win. Otherwise take the ceiling for the first integer failure and verify a winning policy one step earlier. A candidate $D$ is pivotal for the sign exactly when adding the budget and $f(D)\le k-1$ makes this system infeasible. An initial failure persists since the empty update remains. The separate sign and value calculations agree on every sign change.

\subsection{Verifying all budgets}

\paragraph{Lower bounds.}
Project a proposed list of elementary choices onto the two comparisons. The optimum in the convex hull of these points is attained by a vertex or an edge crossing the diagonal. Equivalently minimize the maximum weighted payoff over waiting weights $q$. Where two slopes straddle zero, their mixture cancelling the slope gives a feasible policy. Each point is a singleton or a fair pair whose hit is recomputed via its intersection and sizes. This gives a lower bound at every integer budget. The proposal need not be trusted to contain all useful choices.

\paragraph{Upper bounds.}
For $q>0$ write $w=1/q$, $v=g/q$. The conditional marginals satisfy
\[
      Af\ge s+(w-1)p-v{\bf1},\quad 0\le f\le1,\quad {\bf1}^\top f\le k .
\]
Group consecutive budgets while $w,v$ have constant first differences. At both ends construct a cover. Process one nested list from smallest set to largest, filling each deficit by prioritizing edits useful on the most sets of the other list. Then fill residual deficits there. In the first pass the mass forced outside a given set on the second list equals the running maximum positive deficit relative to available capacity inside it. Indeed the order puts mass outside only once that capacity is exhausted. This gives the covering identity in \cref{app:cover}. Certification uses only checked inequalities. The code reconstructs ranks and scores from the individual traces.

Interpolating $w,v,f$ proves every intermediate upper bound. For a $k$-set use $f_a(D)\le a$ and $f_b(D)\le k$ to obtain the mass bound in \cref{sec:audit}. At $q=0$ the draft itself is an upper certificate. A budget with the same value as its predecessor cannot improve by deletion since all smaller updates remain allowed. Check the remaining endpoints and neighbors directly. Over 3,571 boundary budgets examined, the first adversary left 31,903 candidates. A reverse-order cover reduced these to 370. A further 271 restricted linear programs sufficed. Every increase has a policy and an adversary attaining exactly the same rational value. All other candidates have an upper bound retaining the original value.

\paragraph{Minimum support, including ties.}
A later rule with at least the same $s_j$ dominates an earlier one on its list against all attacks. Replacing dominated choices cannot raise support. At an optimal $q$, every elementary point used by an optimal hull mixture must attain the common maximum weighted payoff. Conversely one such point on the diagonal or two with opposite slopes suffice at an interior $q$. At either endpoint one elementary choice suffices.

The decomposition in \cref{th:four} uses only the original support. A subset of at most two of its elementary points can still attain the optimum. Thus it suffices to minimize the union of their supports. Test singletons first. A fair pair with a charge linear between its constituents adds no new point. For a remaining pair, \cref{eq:pair} and equality of the weighted payoff recover the required sum of starting scores at each possible intersection size. Scores are strictly decreasing on each retained list, so that sum identifies the partner of a given rule, if any. Check its actual overlap, the active branch and slope. Opposite pairs sharing a rule require at most three actions. A singleton and an opposite pair sharing it require at most two. For each restricted game below with a two-rule witness we recompute the best pure guarantee. For a deleted $k$-set $D$, only a rule with discarded-error set exactly $D$ can have its pure charge reduced.

\subsection{What was evaluated}\label{app:pivotdata}
The seven principal answerers are Qwen2.5 at 0.5B, 1.5B, 3B and 7B, Qwen3-4B-Instruct-2507, Phi-4-mini and SmolLM3-3B. The second set uses the 1.5B draft with Qwen3-4B, Qwen3.5-4B or Qwen3.5-9B. The latter also serves as the alternative judge. Under this grading rule empty answers receive no credit and exact normalized canonical matches receive credit. For each question the grader sees each remaining unique normalized response with the question and reference in both label orders. A positive sum of signed credit versus reject logit differences gives credit. This sensitivity analysis reuses the same answers and times. It supplies no independent human gold labels.

The full table retains the original denominator and expiry behavior. The timely scope conditions on both calls finishing in sequence before the deadline. The ground set contains timely wrong reviews. In the sign calculation \emph{never} means a win remains possible with every timely error editable. \emph{First loss} means a positive finite budget. The final column is a subset of the preceding one.
\begin{center}
\begin{tabular}{lrrrr}
\toprule
Panels & Fails initially & Never & First loss & Sign restored by one exclusion\\
\midrule
Aliases, full & 8 & 12 & 25 & 0\\
Aliases, timely & 11 & 0 & 34 & 0\\
9B judge, full & 8 & 18 & 19 & 1\\
9B judge, timely & 12 & 0 & 33 & 1\\
\bottomrule
\end{tabular}
\end{center}
Both sign restorations occur for 0.5B to 7B at budget one. A timer of $858.276542$ ms falls back on the slowest timely error, at $1082.001041$ ms. Historical aliases reject both answers. The alternative judge accepts the draft and rejects the review in both orders. The two other increases use a 1.5B draft and 9B reviewer on the full 1,536 questions. At budgets two and three the optima increase from $1.5$ to $2.5$ and from $1$ to $1.5$ points. All four transitions require one rule before and after.

The 31 four-rule cases under historical grading are on the jointly timely 4B to Phi table at $k=696,\ldots,721$ and $723,\ldots,727$. Under 9B grading there are four on the jointly timely SmolLM3 to 0.5B table at $k=2828,\ldots,2831$. All are negative. A separate interval search confirms each lower bound by ruling out even a slightly smaller target for every support of size at most three.

\subsection{Exploratory follow-up panels}
We specified these controls after seeing the first value results. They use the same exact procedure. They do not supply independent tests of a generalization hypothesis.
\begin{center}
\begin{tabular}{lrrr}
\toprule
Source & Panels & Budget comparisons & Deletions raising value\\
\midrule
Second grader on new-player set & 6 & 1,026 & 2\\
Separate 827 questions & 4 & 1,740 & 0\\
Original calls on matched 512 & 86 & 18,126 & 2\\
Repeated calls on matched 512 & 86 & 18,646 & 1\\
3B and Phi retimed on three sets & 12 & 11,746 & 0\\
\midrule
Total & 194 & 51,284 & 5\\
\bottomrule
\end{tabular}
\end{center}
With Phi-4-mini as judge the full 1.5B to 9B table exhibits increases at budgets one and two. Error indices are specific to each grader. The 827 questions were reserved for evaluation of an acquisition order. We retrospectively use the complete table for both directions of the 1.5B and 4B pair. The matched 512 include both runs for all 42 directions under historical labels and the original 0.5B to 7B answers and 9B labels with two clocks. The separate 3B/Phi retiming used 4,096, 1,536 and 1,109 questions, in both directions. Each comparison uses both full and timely tables. The matched-set increases are an original SmolLM3 to 7B comparison at budget six (5 to 6.5 points), the example below and a repeated 3B to SmolLM3 comparison at budget 82 ($-911/144$ to $-893/142$ points). This last case requires two rules before and after.

\paragraph{Freezing the observed pair.}
Among 512 questions, 488 original SmolLM3 drafts finish in time and 180 Phi reviews are timely errors. Set the timer to $141.684125$ ms and send immediately at confidence at least $0.9538345475693569$. The rules have initial gains over waiting of 11.5 and 12 points. The one shared discarded error has review time $174.243375$ ms. Each rule separately still discards at least one error when the shared error is made uneditable. The fair pair's worst loss to waiting falls from $1.5$ to $0.75$. Its guarantee changes from $10.25$ to $11$. The pure maximum is $10.5$ both before and after deletion.

Taking the answers, confidences and times from either run gives eight tables. We recomputed all pure choices and all cross-list fair pairs, 1,920,808 pairs across the eight tables per uncertainty condition. Waiting is initially ahead on all eight. Only the two tables using original answers and original times require two rules after exclusion, for either set of confidences. Substituting the later times alone raises the shared count from one to three and leaves the best guarantee at $10.5$. Substituting only answers also removes the increase. The hybrids diagnose sensitivity on the records, with no causal interpretation.

\paragraph{Implementation checks.}
The verification files check 81 single-deletion tables and 1,663 upper bounds on faces missing specified actions by rational arithmetic. It scores all 595,771 possible updates on the examples with $k\le8$, counting the original updates before exclusion. A separate direct check covers 188,915 updates on four examples of \cref{prop:dimension}. For several exclusions it verifies 40 examples by exact matrix inversion and checks 520,542 small exposure/family combinations. In an additional internal check, a dense enumeration on 167 small tables checks 782 pooled values and 14,175 deletions, including 10,250 nonmaximal ones. It encounters 145 strict value increases, 32 sign changes and eight budgets with multiple improving deletions. The screen is also checked on 87,376 fractional input cases. The public panel summaries in \texttt{results/panels.csv} reproduce the reported counts by aggregation. They do not provide the underlying per-request inputs to the audit. The internal checks are supplementary and are not needed for the theoretical results.
\section{If the named update is still possible}\label{app:probability}

Suppose a review procedure limits the probability of an exact correction pattern $D$ without ruling it out. This is a sensitivity analysis. We have no estimate of that probability. Bounds on probabilities of events are standard in distributionally robust optimization \citep{wiesemann}. Our questions concern the minimum support and the size of the gain for the update games above.

Let the updater choose a distribution on the original sets, with probability at most $\rho\in[0,1]$ on $D$. It knows the rule distribution but does not see the draw. Compare to the better endpoint \emph{for each realized set} before taking expectations. Write $G_{\rm all}(x),G_{\rm del}(x)$ for the original guarantees, with and without $D$, and $F_\rho(x)$ for the guarantee under the cap. Then
\begin{equation}\label{eq:capped}
 F_\rho(x)=(1-\rho)G_{\rm del}(x)+\rho G_{\rm all}(x),
 \qquad C(\rho)=\max_x F_\rho(x).
\end{equation}
If $D$ is worst, put mass $\rho$ on it and the rest on a worst alternative. Otherwise ignore it. Thus $C(0)$ is the value after deletion, $C(1)$ the pooled value. The optimized value need not interpolate its two endpoints linearly. $C$ is nonincreasing, convex and piecewise linear since pairs of minimizing sets partition the simplex into finitely many polyhedra with vertices independent of $\rho$. In particular, if deletion leaves the value unchanged, one pooled optimum works at every cap and the minimum support cannot increase above the pooled minimum.

\paragraph{An upper certificate.}
By finite minimax the first cap at which $C(\rho)=C(1)$ is the least probability of $D$ among optimal pooled adversaries. In \cref{eq:blocker} the additional constraint is
\[
                         q\big(f(D)-(k-1)\big)\le \rho
\]
for $|D|=k$. To see this, the adversary can choose the comparator as well as the update. Move all draft comparisons to the empty update, which weakly reduces every rule's payoff. For the waiting part, $f(D)\le k-1$ needs no $D$ by \cref{app:pivots}. Otherwise intersect the budget polytope with $f(D)\ge k-1$. Its vertices are still binary by the same determinant argument. In any such decomposition a fraction $f(D)-(k-1)$ must be $D$ and all remaining sets hit exactly $k-1$ members. Multiply by the waiting probability $q$. The converse holds since every set other than $D$ contributes at most $k-1$. This argument also covers $q=0$ by taking zero unconditional marginals. Capping the probability conditional on the waiting comparison would give a different constraint.

\begin{theorem}[Arbitrarily weak probability restrictions]\label[theorem]{th:cap}
For every $k\ge6$ and every $\rho<1$ in $[0,1]$, the sharp worst minimum support at the cap is $2k+2$, even starting from a pooled minimum of four. There is a table on which all $2k+2$ are needed to win. The table and penalty may depend on both parameters. For $k\ge4$ the change from four to $2k$ is possible on at most $6k$ requests for every such cap.
\end{theorem}

\begin{proof}
Use units of $h$ and the notation of \cref{app:chamber}, with $t=-\Delta/h$. If the optimal value rises, at a new optimum deletion must strictly help. Thus $|D|=k$, the exposure gap $u-v$ is positive, and $d>t$. In this region $G_{\rm all}=s^\top x-d$. Replace the two objective bounds in the proof of \cref{th:literal} by
\[
        g\le s^\top x-\rho d-(1-\rho)t,\qquad
        g\le s^\top x-d+(1-\rho)(u-v).
\]
Use $u,v$ as bounds as in that proof and add $d\ge t$, which is slack at every improving optimum. The same count gives $2k+2$. If the value stays unchanged, four suffice.

For $2k+2$ start from \cref{app:compact}. Denote by $g_H$ the original normalized payoff against update $H$. For every rule
\[
            g_H=s-\sum_{i\in H}A_{\cdot i}-(t-|H|)_+{\bf1}.
\]
Here $g_D=s-d$ in column notation since $t<k$. For a rational $0\le\alpha<1$ retain $t$ and the editable rows. Change only the interior normalized scores to $s^\alpha=(1-\alpha)s+\alpha d$. On every interior rule the new payoff against \emph{every} $H$ is $g_H-\alpha g_D$. Waiting satisfies the same identity. The draft, left unchanged, satisfies the corresponding upper bound since its $g_D=t-k<0$.

The pooled guarantee of any policy on this new table is therefore at most $(1-\alpha)G_{\rm all}(x)$. Equality holds for the old four-rule optimum since $D$ was worst there. The optimum remains unique. At cap $\alpha$, an adversary putting mass $\alpha$ on $D$ and the rest on a worst remaining set gives at most $(1-\alpha)G_{\rm del}(x)$. Equality holds for the original post-deletion optimizer $x_*$ since $D$ is worst before deletion there as well. Hence it wins and the original necessity proof applies to any win. For a real $\rho$, choose rational $\alpha\le\rho$ sufficiently close. The upper bound persists by monotonicity. The guarantee of $x_*$ is exactly
\[
              (1-\alpha)/Q^2-(\rho-\alpha)\delta ,
\]
positive for this choice. Both games being compared use the very same modified table.

For realization put $N=4Q$ times the denominator of $\alpha$, $B'=N/2-1$ and $c'=B'/(N-B')$. Then $\gcd(B',N)=1$. The needed score changes and the endpoint offset are multiples of $1/N$. The late-row construction of \cref{app:compact}, with $B',N$ replacing $B,Q$, realizes each of them. More explicitly, a block of $m$ late rows with $p$ correct drafts contributes $(Np-mB')/N$ on its fallback prefixes. For any desired numerator choose $m$ in the required residue class and large enough that $0\le p\le m$. Apply successive differences along each axis, then adjust the draft alone at $(0,0)$. No linear size bound uniform in the cap is asserted for this construction.

For $2k$ use \cref{app:literal} with $\varepsilon=(1-\rho)/(4k^2)$. The pooled argument holds unchanged since $k/2<t\le(k+1)/2-1/(2k)$. Against the uniform lottery the capped value is
\[
      \frac{1-\rho}{2k}-\varepsilon\left(\frac{k+1}{2}-\frac{2}{k}\right)>0.
\]
The same adjacent swaps still require every rule to win, even against an adversary that never uses $D$.
\end{proof}

\subsection{Holding the table fixed}\label{app:capfixed}

The last theorem varies the table with the probability bound. Here are the margins for three \emph{unchanged} constructions. In the first two statements the endpoint of the interval is the loss of a strict win. In the third it is the loss of any improvement over a positive pooled value.

\paragraph{Four to $2k$.}
Use the original $\varepsilon=1/(4k^2)$ of \cref{app:literal}. Write $C_*=C(0)$ in normalized units. Up to $\rho_*=2k C_*$ the value is $C_*-\rho/(2k)$. The uniform lottery attains it. For an interior lottery the attack mixing $D$ with the worst adjacent swap gives an upper bound $\sum_j x_j(s_j-d_j)+(1-\rho)\min_j x_j$. Subtract the least mass from each weight. Since each $s_j-d_j\le0$, this yields at most $2k\min_j x_j$ times the stated nonnegative value. Endpoint rules earn at most zero under each update. At the threshold no policy wins, hence none wins at a larger cap. For $k=6$ the threshold is $53/72$.

\paragraph{Four to $2k+2$.}
For \cref{app:compact} the value in normalized units is $1/Q^2-\rho\delta$ up to $\rho_*=1/(Q^2\delta)$. The optimizer there attains this line. To certify the upper bound write $\xi=\rho/(k-1)$. Use the empty update with probability $B/Q+\xi$ and $D$ with probability $\rho$. Spend the remainder on swaps. The unconditional masses for dropping $D_i$ and adding $U_j$ are
\[
                 b_i/Q-\xi,\qquad
        a_j/Q-\tfrac{k}2\xi\ind\{j=0\text{ or }j=n\},
\]
using the adjusted vectors of \cref{app:compact}. Both sums are the required remainder. They are positive since $\xi<2/Q^2$ and $Q\ge12L$. Draw the two indices independently conditional on a swap. At zero cap the mean payoff on every interior rule is $1/Q^2$ by the score formula. The change is
\[
             \xi(d-t)-\xi d+\tfrac{k}2\xi(v_0+v_n)
                         =-\rho\delta ,
\]
since the two extreme exposures sum to one. The endpoints cannot exceed zero. Again there is no strict win at or above the threshold. For $k=6$, $Q=113$ and $\delta=16/113$, giving $\rho_*=1/1808$. This table is highly sensitive to allowing the named update.

\paragraph{Four to $2k-1$ with a half-point penalty.}
In \cref{app:frontier}, measured in \emph{points}, the entire curve is
\[
                C(\rho)= C(1)+\frac{\delta}{4}(1-6\rho)_+ .
\]
The post-deletion optimizer from that construction loses $3\delta$ half-points on $D$ relative to its post-deletion guarantee. It gives the claimed line up to $1/6$. For an upper bound at $1/6$, put probabilities $1/3,1/6,1/3,1/6$ on the empty update, $D$, the swap $D_2$ for $U_1$ and the swap $D_k$ for $U_0$, respectively. On any interior lottery the two swaps save $p_2$ and $1-2B$ in exposure relative to $D$. With scores in half-points the weighted payoff is
\[
             s^*-t-2d+p_2+(1-2B)/2=L+1/2-t .
\]
This is the pooled optimum. Interpolate the two upper certificates at zero and $1/6$, then use monotonicity. Every strict improvement needs all $2k-1$ interior rules by \cref{app:frontier}. At and above $1/6$ exactly four suffice and are necessary since even after deletion three fall short. On the 27 requests the gain in total points is $(1-6\rho)_+/72$.

\subsection{All measured changes under probability bounds}\label{app:capdata}

We examined this question after seeing the outcomes of the deletion audit. Only the nine value increases from \cref{app:pivots} need calculation. For all other exclusions, the identical endpoint values imply a constant curve. The table uses total points. In each row the exact answer is $\max\{C(1),C(0)-a\rho\}$. The final column is the minimum support at $\rho<\rho_*$ and at $\rho\ge\rho_*$, respectively. Model codes for drafts and reviews are given below.

\begin{center}\small
\begin{tabular}{@{}llcrrrrrc@{}}
\toprule
Set & Grader & Pair & $k$ & $C(1)$ & $C(0)$ & $a$ & $\rho_*$ & Rules\\
\midrule
Original full & 9B & $sx$ & 1 & 0 & $3/2$ & $3/2$ & 1 & 1 / 1\\
Original timely & 9B & $sx$ & 1 & 0 & $3/2$ & $3/2$ & 1 & 1 / 1\\
New players & 9B & $my$ & 2 & $3/2$ & $5/2$ & $3/2$ & $2/3$ & 1 / 1\\
New players & 9B & $my$ & 3 & 1 & $3/2$ & $3/2$ & $1/3$ & 1 / 1\\
New players & Phi & $my$ & 1 & $15/2$ & 8 & $3/2$ & $1/3$ & 1 / 1\\
New players & Phi & $my$ & 2 & $13/2$ & $15/2$ & $3/2$ & $2/3$ & 1 / 1\\
Matched & Aliases & $hx$ & 6 & 5 & $13/2$ & $3/2$ & 1 & 1 / 1\\
Matched & Aliases & $hp$ & 1 & $21/2$ & 11 & $3/4$ & $2/3$ & 2 / 1\\
Repeated & Aliases & $lh$ & 82 & $-911/144$ & $-893/142$ & $15/142$ & $77/216$ & 2 / 2\\
\bottomrule
\end{tabular}
\end{center}
Pair labels give the draft first. Here $s,m,l,x$ are the 0.5B, 1.5B, 3B and 7B Qwen2.5 models, $y$ is Qwen3.5-9B, $h$ is SmolLM3-3B and $p$ is Phi-4-mini. These labels are local to the table.

For each line we verify a single policy at both ends of $[0,\rho_*]$ and one pooled policy from $\rho_*$ onwards. The upper certificates are distributions on actual update sets at zero and at the breakpoint. Mixing them linearly certifies all intermediate caps. The breakpoint certificate remains feasible at larger caps. Whenever the minimum is two, the best pure guarantee at cap zero is strictly below the curve throughout the stated interval. In particular a tie at the breakpoint is allowed if the minimum there falls to one.

\paragraph{What the public counts certify.}
The file \texttt{results/curve\_counts.json} groups the 30,203 menu entries across the nine comparisons into 291 classes. Multiple thresholds may give the same behavior. For the upper bounds, group cutoffs by the number of discarded errors clipped at $k+1$ and the counts of discarded errors in each update used by either adversary. Keep the largest initial score in each class. These statistics suffice by \cref{eq:physical}, including for the best pure value after deletion. For the lower bounds, group errors by membership in those updates and in the discard sets of the proposed rules. A dynamic program processes one group at a time, trying every feasible number of corrections from it. At each total size and flag recording exact agreement with $D$ so far, keep the greatest total discarded mass. This computes both unrestricted and deletion guarantees. The program \texttt{src/curves.py} verifies the scores and breakpoints from these statistics. It cannot reconstruct the original calls, validate their grading or check that all cutoffs were included.

For example, in the $hp$ row let $A$ be the shared error. With the timer and gate in \cref{app:pivots}, choose $B$ discarded only by the timer and $C$ discarded only by the gate as specified by the aggregate certificate. At zero cap correct $B$ or $C$ with probabilities $1/3,2/3$. At cap $2/3$ correct $A$ or $C$ with probabilities $2/3,1/3$. These give upper bounds of 11 and 10.5 points, attained by the same fair pair. At the latter cap a pure gate ties. Repeating the calls gives a constant value of 10.5 at every cap. No measured probability law is implied by these breakpoints.
\section{Scope of the contribution}\label{app:nearest}

\paragraph{Column deletion alone is easy to illustrate.}
Add one column of $-1$ entries to an identity payoff matrix. Any pure row is optimal. Deleting this column makes uniform play uniquely optimal. Arbitrary support growth is thus immediate for unrestricted games. \citet[Definition 1]{scenarios} study support constraints through changes in the optimizer upon removal. We test a strict change in optimal value and separately count positive weights in a policy. Ties make these questions different. \citet[Propositions 1--3]{sparseplay} establish that varying the \emph{player's} support cap can cause nonnested optimal strategies and irregular returns to extra support. \citet{defsupport} study minimum support for commitment in security games. Here the policy set remains fixed while the opponent loses one action.

\paragraph{The adversary's polytope.}
Let $m$ be the number of errors. At most $k$ edits give the usual budget polytope of \citet{bs}. Excluding a full set $D$ adds $f(D)\le k-1$. For $k<m$, the new maximal sets are the bases of the uniform matroid with one basis made a circuit-hyperplane, reversing the familiar relaxation operation \citep{relax}. For $k=m$, the remaining budget is simply $m-1$. Optimization over tractable binary polytopes with forbidden vertices is already addressed by \citet[Theorem 16]{forbidden}. Their Proposition 7 treats nonadjacent classes of deletions. Regional budgets and related uncertainty models have also been studied \citep{localbudget}. We do not claim novelty for removing a vertex, the additional quota, adjacency decomposition or the top-sum formula. The questions here are about the best \emph{policy's} support given these operations.

\paragraph{A precise minimax connection.}
For a fixed sub-menu $J$ and convex hull $P$ of admissible edit vectors, the waiting-only value on $J$ in normalized units is
\[
  \max_{x\in\Delta(J)}\min_{f\in P}\sum_j x_j(s_j-A_j f)
     =\min_{f\in P}\max_{j\in J}(s_j-A_j f).
\]
This is a finite objective-uncertainty problem with offsets. Optimizing over $|J|\le r$ gives the corresponding menu-selection problem. Reversing the sign gives the usual min--max--min order \citep{mmmk}. With both benchmarks, use the convex hull of the payoff vector $p$ and the family $s-Af$ before interchanging extrema. Keeping only binary edits on the right generally changes the value. Selecting a rule from a small menu after observing a discrete scenario, as in \citet{discreteK,smallmdp}, permits a response to that scenario. In \cref{ex:seven} two timers already ensure $V_5\ge1$ under reselection, whereas even the full menu gives $C_5=-1/2$ at $c=1/2$. Randomized regret against an adversary that sees a distribution but not its draw has a direct precedent in \citet{mastin}. The symbols $r$ (number of alternatives), $m$ (uncertainty dimension) and $k$ (edit budget) have different roles.

The affine hinge representation of \citet[Proposition 2.1 and Theorem 3.1]{jointfinite} supplies a finite, budget-independent candidate construction for a fixed number of coordinated binary alternatives. We need no claim of novelty for the hinge coordinates or for searching their arrangement. The generic bound in \citet[Theorem 2 and Remark 3 in the preprint]{kurtzK} uses the uncertainty dimension and can exploit lower rank in a linear image. Randomized robust pricing also admits dimension-based support bounds \citep{guan}. Neither a small number of possible best replies nor low affine dimension of the payoff columns is needed here. In \cref{prop:dimension}, even retaining only strict pure best replies and removing column constants leaves arbitrarily large affine dimension at fixed $k$. This comparison concerns the dimension of the given payoff representation. It does not rule out other formulations or reductions to fewer relevant scenarios. For a limited menu, \citet[Lemma~3 in the preprint]{approxx} bounds the change between two menu sizes using coefficient and solution-size bounds. In the two-list group-budget model we compute the exact largest additive loss as a function of the two budgets, the score spacing and the support limit (\cref{prop:sixloss,cor:parity}). It is independent of the number of update vectors and can be attained on an explicit table. Our loss compares an optimum with its best restricted mixture on the same table. We bound the worst additive gap per request after excluding one update, uniformly over table sizes and budgets. The two-chain decomposition in \cref{th:four} instead holds for every lottery, before a support cap is imposed. The matched upper and lower bounds after exclusion use the edit budget and, for several exclusions, the size of a connected component. The lower bounds realize binary outcomes, a common penalty, feasible timing ranks and both endpoint comparisons on the same table.

\paragraph{Thresholds and ranking.}
In \cref{th:single} separating two labeled sets by a sum of two monotone scores is related to the threshold representation of difference graphs \citep{diffgraph}. The complete staircase is a canonical pattern there. \citet[Theorem 10 in the author version]{dynsep} give a minimal integral separator from bipartite degree classes. Ranking with a margin over a collection of rules also has clear predecessors \citep{rankboost,marginrank}. We use a partially observed rank grid, with the sum of the two score ranges constrained by the probability simplex. A score separator by itself does not certify which actions were necessary before deletion, or realize the score offsets by correct, incorrect and late replies. Those are the extra steps in \cref{app:literal,app:saturation,app:fixedgrid}.

\paragraph{Boundary of the evidence.}
These are existence results, even at arbitrarily small margins. Knowing an exclusion in advance requires external evidence. The measured games share players, models and answers. Their counts do not estimate the population frequency of extremal instances.
\section{Support and calibration of confidence scores}\label{app:exclusion}
For the lower rate in \cref{app:smallgain}, take $k=\lfloor m/2\rfloor+1$ in \cref{th:single}. Waiting guarantees zero and a strict win requires all $2k$ rules, so the loss at limit $m$ is $h/(2kN)$ in mean score. Here $N=3k+1$.

\subsection{Exactly calibrated scores}\label{app:granularity}
A score is empirically calibrated if the fraction of correct drafts with that exact score equals the score, over the timely drafts. A reduced fraction of denominator $d$ requires at least $d$ observations. Denominators at most $b$ yield $O(b^2)$ scores. Larger ones yield at most $N/b$. Take $b=\lceil N^{1/3}\rceil$. This count is well known \citep{levels,calgap}. For a matching construction give the rank-zero confidence column of \cref{th:single} score zero. For each positive column $j$ choose a distinct reduced fraction $p_j/q_j$ in increasing order in $(0,1)$ with $q_j=O(\sqrt k)$. Such fractions exist since among pairs in $\{1,\ldots,b\}^2$ at most $b^2\sum_{d\ge2}1/d^2$ are noncoprime. Reflect about the diagonal for fractions below one.

Column $j>0$ already has one right and one wrong draft. At timer rank zero in this column add $p_j-1$ unchanged right and $q_j-p_j-1$ unchanged wrong answers. They do not change initial gains. Under the uniform policy each new error has exposure at most $1/2$. The same optimality and necessity proof applies, now with $N=O(k^{3/2})$. This proves the calibrated lower rate.

\begin{corollary}[Calibrated leading constant]\label[corollary]{cor:calibrated-loss}
Let $M_r^{\rm cal}$ impose on \cref{th:bothmean} the use of timers and thresholds on one exactly calibrated draft confidence score. Then for every fixed penalty,
\[
               \lim_{r\to\infty} r^{5/2} M_r^{\rm cal}
                           = \frac{3\sqrt{6}}{\pi}.
\]
The same limit holds under the additional requirement $\Delta\ge0$.
\end{corollary}
\begin{proof}
Let $Q(a)$ sum the $a$ smallest denominators of distinct reduced fractions in $(0,1)$, with $Q(0)=0$. The count of levels is classical. Following \citet[Theorem~1, Remark~2 and Eq.~(5)]{levels}, the counts through denominator $b$ and the corresponding sums of denominators are asymptotic to $3b^2/\pi^2$ and $2b^3/\pi^2$. The last, possibly partial, denominator contributes at most $b$ fractions and total weight $b^2$. Consequently
\[
                   Q(a)\sim \frac{2\pi}{3\sqrt3}\,a^{3/2}.
\]
For positive loss the two alternating paths in \cref{app:match} imply $r+1\le 2q+4$ with $q$ distinct scores. At most two are zero or one. Thus $N\ge Q(q-2)$ for large $r$, giving $\liminf N/r^{3/2}\ge\pi/(3\sqrt6)$ along any sequence with positive loss. Apply \cref{th:exacttotal}. For the reverse inequality take $k=\lfloor r/2\rfloor+1$ and use the preceding construction with the $k$ smallest denominators. The row count is exactly $Q(k)+k+1$ including rank zero. The total loss is $1/(2k)$, and the endpoints initially tie.
\end{proof}

\subsection{How accurate must the scores be?}\label{app:resolution}

Call a score $\epsilon$-calibrated on the table if, at \emph{every} distinct reported score, the observed fraction of right drafts differs from it by at most $\epsilon$. This condition uses no binning. Write $M_r(\epsilon,\sigma)$ for the supremum in \cref{th:bothmean} with timers and confidence thresholds on such a score in $[0,1]$. Distinct reported scores must be at least $\sigma$ apart. We impose no minimum separation when $\sigma=0$. The following sensitivity concerns the policy menu. Work on continuity of calibration measures addresses a different question \citep{caldistance}.

\begin{theorem}[Tolerance and score spacing]\label[theorem]{th:resolution}
For every sequence $\epsilon_r>0$, however quickly it tends to zero,
\[
                   M_r(\epsilon_r,0)\sim \frac{4}{5r^2}.
\]
For $0<\sigma_r=o(1/r)$ and $\epsilon_r\ge0$, put $B_r=1+\lfloor 2\epsilon_r/\sigma_r\rfloor$. If $B_r=o(r)$, then
\[
                   M_r(\epsilon_r,\sigma_r)
                         \sim \frac{3\sqrt{6B_r}}{\pi r^{5/2}}.
\]
If $B_r\ge\lfloor(r+1)/2\rfloor$ eventually, the first asymptotic holds also at this spacing.
\end{theorem}
\begin{proof}
For the first assertion, every positive-index gate column in the last construction of \cref{th:bothmean} has exactly one right draft and one wrong draft. The first column, of index zero, has empirical fraction at most $1/3$ for $r\ge4$. Report its empirical fraction exactly. Give the other $a=\lfloor(r+1)/2\rfloor$ columns strictly increasing scores arbitrarily close to $1/2$. The same ranks and the same payoff curve result. With a spacing requirement, center $a$ consecutive scores of spacing $\sigma_r$ at $1/2$. If $B_r\ge a$, each score has the required accuracy. Since $a\sigma_r\to0$, the first column still fits for large $r$. \Cref{th:bothmean} gives the upper bound.

For the second assertion, abbreviate $B=B_r$. A single empirical fraction can support at most $B$ reported levels. Charge each level at least the reduced denominator of its empirical fraction. With $q$ reported levels there are at most $2B$ at the extreme fractions zero and one. For positive loss, $q\ge(r-3)/2$. Since $B=o(r)$ we obtain, for large $r$,
\[
                 N\ \ge\ B Q\big(\lfloor(q-2B)/B\rfloor\big).
\]
Apply the asymptotic for $Q$ and the total bound in \cref{th:exacttotal}.

For sharpness use $k=\lfloor r/2\rfloor+1$ in the calibrated construction of \cref{app:granularity}. Fill its $k$ positive columns from the smallest denominators, now taking each distinct reduced fraction up to $B$ times. Sort the resulting multiset. For each group of equal fractions, space its reports $\sigma_r$ apart symmetrically about that fraction. This respects the tolerance. All denominators are $O(\sqrt{r/B})$, so distinct fractions, including zero and one, have separation $\Omega(B/r)$ by cross multiplication. The groups have width at most $B\sigma_r=o(B/r)$, so their order and the required spacing hold. The row count is asymptotic to $B Q(\lfloor k/B\rfloor)$ since the last group and rank zero together cost $O(\sqrt{rB}+r)$ rows. The loss remains $1/(2k)$. Substitution gives the asserted constant.
\end{proof}

In particular, a tolerance below half the minimum score separation preserves the calibrated leading constant in this regime. A strictly increasing score transformation alone leaves every cutoff behavior available. A transformation that creates ties can remove rules, which motivates the comparisons in \cref{sec:precision}.

\section{Data and measurement protocol}\label{app:focuseddata}

\paragraph{Source and clock.}
We use the \href{https://qanta-org.github.io/research/data/protobowl/README.md}{QANTA Protobowl research release} of questions and buzz histories \citep{quiz,qb}. We thank the maintainers, developers and contributing players. For a successful archived buzz on a question whose total recorded time exceeds 5,000 milliseconds set
\[
 D=5000+\texttt{time\_elapsed}-\texttt{time\_remaining}\in(0,5000].
\]
In the \href{https://github.com/neotenic/protobowl/blob/300633f8b5e8368247981374a8208f8ecee69493/server/main.coffee\#L176-L196}{logging code} the second field is total duration. A response 8.5 seconds after the start of a 13-second question thus gives 0.5 seconds. This conditional sample excludes the early reading phase. The models receive the full English question. No player information enters the model prompt.

\paragraph{Selection.}
The archive is split by player. We select English factual questions of 35--180 words in history, geography, science, arts, literature, humanities and social science. We keep cleaned references of 2--48 characters with at most seven words. Filters remove pilot items, exposed canonical answers, some markup and problematic instructions. We require distinct normalized questions and references and exclude shared spans of 12 consecutive normalized words. These tests cannot detect every paraphrase or pretraining overlap. Within a question a salted hash selects one eligible press for each player, then one of the player groups. We allocate the principal evaluation first and calibration second.

\begin{center}\small
\begin{tabular}{@{}llrrr@{}}
\toprule
Use & Shards & Questions & Player groups & Median $D$ (ms)\\
\midrule
Calibration & a, b & 2,048 & 854 & 1,041\\
Principal evaluation & c & 4,096 & 743 & 1,041\\
New players & d & 1,536 & 450 & 988\\
Supplementary comparison & g & 827 & 307 & 1,190\\
\bottomrule
\end{tabular}
\end{center}
The largest principal group contributes 233 questions. The matched 512 are a subset of the principal evaluation. Other timing controls reuse questions from the same archive (\cref{app:pivots}). Shard labels do not imply chronological order or independent sampling.

\paragraph{Models and calls.}
The seven answerers are Qwen2.5-Instruct at 0.5B, 1.5B, 3B and 7B, Qwen3-4B-Instruct-2507, SmolLM3-3B and Phi-4-mini-instruct. On the new-player set we pair a Qwen2.5-1.5B draft with Qwen3-4B-Instruct-2507, Qwen3.5-4B or Qwen3.5-9B. The main runtime uses MLX 0.32.4, MLX-LM 0.28.3 and Transformers 4.57.1. The new checkpoints use MLX-LM 0.32.2. All use four-bit MLX community checkpoints, text inputs and no optional thinking. Calls run warm on one Apple M5 Pro with 24\,GB of unified memory, a single request stream and fresh caches. We measure from prompt formation through synchronous output materialization, excluding model loading, network transport and queueing.

The independent reviewer sees the same question without the draft. We request the shortest unambiguous answer without explanation. Decoding is greedy for at most 16 tokens, stopping on a newline or end token. Confidence is the geometric mean probability of selected tokens excluding the end token, or zero for an empty generation. This score need not be calibrated. A full panel retains the original denominator. The timely subset requires both a timely draft and a timely sequential review.

\paragraph{Grading.}
We lowercase, strip accents, keep ASCII alphanumeric runs and drop an initial English article. The historical score requires nonempty exact normalized agreement with the cleaned answer or a short historically accepted alias on the same question, filtering obvious nonanswers. Aliases have at most eight words and 64 characters. We use aliases through shard c for the principal set, d for the new-player set and g for the 827 questions. In the 9B sensitivity analysis we keep canonical matches and reject empty strings. Otherwise the judge sees the question, full original reference and one masked answer, without model or clock. Credit requires a positive sum of the credit-minus-reject logit differences over both label orders. Identical normalized answers share a grade within a question. The judge can therefore change both draft and review grades between panels. In the single-exclusion audit, an update can only repair a timely reviewer error. \Cref{sec:swaps} also considers new errors.

\paragraph{The introductory example.}
The timer illustration uses the 1.5B draft, Qwen3-4B-Instruct-2507 as reviewer and a fixed 300 ms cap chosen on calibration. There are 1,209 review errors on timely drafts including late reviews. Twenty-five corrections would raise waiting relative to the timer. The lead is $3.5$ total points, so three such corrections erase it. Under a uniform random permutation, the number seen by position $j$ is hypergeometric with population 1,209, 25 marked items and $j$ draws. The first position at which the probability of three or more hits reaches one half is 128. This illustration includes late errors as inert positions. The single-exclusion analysis uses only timely errors. The interval for the lead uses 5,000 paired resamples of player groups conditional on the measured calls and fitted choices. The direction of the timer comparison is grade dependent. A separate direct-launch baseline starts the larger model without first running a draft.

\paragraph{Scope of reproduction.}
The accompanying files include synthetic examples, theory checks and aggregate counts. They omit questions, answers, player records, model weights and individual inference traces. The released statistics support the count and score checks described in \cref{app:pivots,app:capdata,app:group-check}. They cannot regenerate a call, its latency, the grading decisions or the original input tables.
\section{The budget can stay small in high dimension}\label{app:dimension}

A bound proportional to the dimension of the uncertainty set can be large when many different mistakes could be fixed. Is this just an artifact of duplicated or dominated rules? The next result keeps the budget fixed and counts only rules that can be uniquely best against an actual update.

Write $g(H)$ for the vector of gains over the better benchmark after correcting $H$, in units of $h$. A \emph{pure winner} is a rule strictly better than every other distinct behavior for at least one allowed $H$, possibly the empty set. This is a property of a best reply to a known update. It does not require that the rule appear in a minimax policy.

\begin{proposition}[Large affine dimension even on pure winners]\label[proposition]{prop:dimension}
Fix $k\ge6$. For every positive integer $d$ there is a table with the sharp four-to-$(2k+2)$ change of \cref{th:literal} in which the affine dimension of the payoff columns $g(H)$ is at least $d$ both before and after deletion. This holds even when the coordinates are restricted to pure winners, and even modulo adding a constant to all payoffs in a column. The penalty may depend on $k,d$.
\end{proposition}

\begin{proof}
Use the compact example of \cref{app:compact} with its parameters $Q,B,M,L,R$ and $t$. Denote by $s_1$ the first timer's initial score against waiting. It beats every other rule by at least $1/Q$ before any edit. Here is a direct check. Put $a=2+\lfloor(M-2L)/2\rfloor$. The first timer hits all $k$ spoils and has $w=a$. The first gate has $w=a+1$ since $M$ is odd. The second gate has larger $w$. The second timer either misses a spoil or has $w=a+1$. All remaining interior rules miss a spoil, and $M>a$. Finally
\[
 s_1-t=\frac{M(k-t)-a}{Q}+\frac{1}{Q^2}>1/Q
\]
by $k\ge6$ and $t<(k+2)/2$, so this also covers the two endpoints.

Insert $d$ new timer cutoffs $A_1,\ldots,A_d$ between $A_0=T_1$ and $T_2$, all acting like $T_1$ on the old editable errors. Shift each positive timer rank up by $d$ and leave rank zero unchanged. Add one timely double error at each rank $(i,0)$ for $1\le i\le d$. Keep all old normalized scores and $t$ and set
\[
            s(A_i)=s_1-i/J,\qquad J=4(d+1)Q.
\]
Here $i/J<1/Q$. These are actual binary tables. Take $B'=J/2-1$ and $c=B'/(J-B')$. Since $\gcd(B',J)=1$, a block of late rows realizes any multiple of $1/J$ at a specified rank, as in \cref{app:compact}. Reproduce each old late block's normalized contribution on its shifted rank. Add $1/J$ at each $(i,0)$ for $1\le i\le d$ and $-d/J$ at $(d+1,0)$. These additions cancel for $T_1$ and immediate submission and do not affect any gate. All ranks occur.

Against updates using only old errors, projecting $A_i$ to $T_1$ improves its payoff by $i/J$. Thus the two original optima are upper bounds, and any winning policy still needs the original number of rules after deletion. Conversely, give zero mass to the new rules. In the old four-rule policy each added error has exposure zero. In the new optimum each has exposure $\Pr(T_1)<1/2$, below the common original outside exposure $1/2$. Hence neither worst charge changes. This proves both minimum supports, including the necessity of the larger number to win.

Let $H_j$ correct just the newly added error at rank $j$. Of the rules $A_i$, precisely those with $i<j$ discard this correction. Thus $A_j$ uniquely wins against $H_j$, since all other original rules start more than $j/J$ below $s_1$. Also $A_0$ wins with no correction. All these updates remain allowed. On the $d+1$ winners take consecutive differences of coordinates. Applied to $g(H_j)-g(\varnothing)$ these give
\[
     [g_{A_i}(H_j)-g_{A_{i-1}}(H_j)]-
     [g_{A_i}(\varnothing)-g_{A_{i-1}}(\varnothing)]
       =\ind\{i=j\},\qquad 1\le i,j\le d .
\]
The identity matrix proves the dimension claim. This construction need not have the linear size of \cref{app:compact}.
\end{proof}

\paragraph{What a fixed rational penalty changes.}
For $c=a/b\ge0$ in lowest terms put $m=a+b$. A single ordered list has at most $mk$ pure winners for $k\ge1$. Indeed, the dominance argument in \cref{app:match} puts the scores of these winners in an interval of length strictly less than $k$ on a grid of spacing $1/m$. This auxiliary bound is sharp even for timers with all confidence gates present.

To see sharpness, take $n=mk$ interior timers and just one confidence level. For every timer rank $1,\dots,n$ add late drafts with normalized total $1/m$ on the corresponding prefix. Such a block exists since $pb-qa=1$ has nonnegative integer solutions, including $p=1,q=0$ if $a=0$. At ranks $1,\dots,n-1$ add two timely double errors per rank. Add $k$ timely repairs at rank zero, making the endpoints tie. Include $k$ timely double errors there too, so even the smallest example has at least $k$ editable errors. All rows have the same confidence. Timer $j$ starts at $(n+1-j)/m$. Fix $k$ double errors from the largest ranks strictly below $j$, using the extra rank-zero errors if necessary. Timer $j$ keeps its score, every later timer starts lower and each earlier $i$ loses $\min\{k,2(j-i)\}>(j-i)/m$. The endpoints score at most zero against the better endpoint. Thus every one of the $mk$ timers is a pure winner. This last example concerns the number of possible best replies alone.
\section{Rechecking the finite cases with actual swaps}\label{app:finite}

The universal claims in \cref{th:incompatible,th:equal} use finite exclusions for the ranges specified there. Here is another way to check them, implemented in \texttt{src/swap\_basis.py}. It uses the same mathematical reductions to matchings and to compressed outside rows, but constructs a different square system and tests the old optimum by bounding a line. It uses integer arithmetic throughout.

\paragraph{From a shape to a square matrix.}
Let $r$ be the proposed support size, $a$ the number of tight inside ranks and $c'$ the number of tight outside ranks. In the cases to check, $a+c'=r$. Use the matching sizes, possible loose inside row and integer targets $T$ from \cref{app:obstruction,app:equal}. Enumerate the two matchings by choosing their two sets of prefix indices and pairing them in reverse order. Discard any shape with an inside rank weakly below an outside rank in both coordinates, since it would contradict $b>z$.

For a set $F$ let $w(F)$ be the length-$r$ vector counting how many of its rows each rule discards. Start $W$ with a row of ones. Append $w(D-i+j)$ for the swaps between each tight inside row $i$ and the first tight outside row, then between the first tight inside row and every remaining tight outside row. A loose member stays in each set. These $r-1$ swaps span all the tight swap equations by addition and subtraction. With the draft and waiting comparisons tight the lottery $x$ must satisfy
\[
                       Wx=(1,t,\ldots,t)^\top,\qquad t=T/3.
\]
Subtracting the first swap recovers the equalities of each type of exposure. Its own equation sets the reduced charge to $t$. Thus the unique basis in the reduction requires $W$ nonsingular. Solve and test $x>0$, $b>z>0$ and, when present, strict slack of the last inside row.

\paragraph{Prices from integer elimination.}
The supported half-point scores form the integer vector $W^\top\lambda$. The normalization coefficient is $R$. The remaining coefficients are a \emph{signed} array on the selected swaps, with drop sums $\alpha_i$ and insertion sums $\beta_j$. Its total is $Q$. The sums determine the array uniquely, since away from the first row and column the entries vanish. Only the marginals have to be positive on the tight ranks. Any positive marginals with equal total admit a nonnegative array on the full set of swaps, for example their outer product divided by the total. Set $\alpha=0$ on a loose row.

By integer row operations with determinant $\pm1$ obtain $L=UW^\top$ upper triangular with positive diagonal. Enumerate the integer vectors $y$ with $0\le y_i<L_{ii}$ and solve $L\lambda=y$ modulo one. These yield precisely $|\det W|$ distinct residues. Indeed subtracting integer multiples of columns of $L$ reduces any integer right side to this box from bottom to top, uniquely. Recover the residues of $R,\alpha,\beta$ by addition. Keep $0\le R<1$ by a common integer shift, try all lifts $0<Q<3$, and distribute the remaining whole units on each side after using the least positive residues. The sum on each side must be $Q$.

\paragraph{Could the old optimum need four rules?}
For each compressed elementary choice on the proposed support put $u=2H$, $v=2s^*$ and $\theta=2T/3$. A supporting line at the old optimal price $P$ has slope $0<P<3$. Its height at $\theta$ is twice the old optimum in half-points plus $2T$. Compute $B$ as the greatest of
\begin{itemize}
\item $v-\max\{3u-2T,0\}$ for each known point,
\item linear interpolants at $\theta$ from known points bracketing $\theta$ that together use at most three rules.
\end{itemize}
The line must lie above or on all known points and have height \emph{strictly} greater than $B$ at $\theta$. Equality would use at most three rules, since every compressed contact is genuine by \cref{app:obstruction}. In particular no singleton or point at $\theta$ can touch the line.

Allow putative active pairs even on rules outside the new support. For $u=k+J$, $0\le J<k$, their integer ordinate is at most
\[
    M_J=\left\lfloor 2R+Q(k+J)-\sum_{\nu=1}^J\alpha_{(\nu)}\right\rfloor
\]
by \cref{eq:lossgrid}, with $\alpha_{(\nu)}$ in increasing order. Try every $l<\theta<r'$ from those abscissae. First interpolate their two ceilings. If this does not beat $B$, discard the pair. Otherwise the true ordinates $p,q$ obey
\[
  1\le q-p\le 3(r'-l)-1,\qquad
  (r'-l)v+\epsilon\le(r'-u)p+(u-l)q
\]
at each known point, with $\epsilon=1$ for singletons or $u=\theta$, zero otherwise. For $u<l$ the second inequality gives an upper bound on $q$ from the current ceiling on $p$. For $u>r'$ it gives one on $p$ from that on $q$. Round down and repeat with the slope bounds. Stop if the interpolant no longer beats $B$ or if the ceilings stabilize. This terminates since any decrease is integral and both coefficients at $\theta$ are positive. At stabilization check the interior points at both ceilings. These steps can only discard impossible crossings.

\paragraph{Counts and controls.}
There are 440 shapes with a feasible balance, 758 shape--balance combinations and 162,931 profiles with prices. Of these, 89 pass the first interpolation test. Only the two $k=4$ cases with $T=7,8$ survive the line inequalities. Separate rounding on each list excludes them as in \cref{app:equal}. A positive control confirms that the tests accept the actual crossing of \cref{sec:dozen} when run on that example outside the claimed exclusion range. Tests compare the complete sets of profiles, after ordering the ranks and reducing fractions, against the matrix calculation. Agreement does not verify the shared analytic reduction or any unbounded range of budgets.
\section{When immediate submission starts ahead}\label{sec:switch}

We complete the algorithmic part of \cref{th:boundary}. We give a polynomial bound to distinguish tractability from the hardness in \cref{sec:hard}. The construction for the two-comparison case has a high degree. The large support sweeps in \cref{sec:quota-audit} use the faster one-comparison recursion.

\paragraph{One list.}
On one list order the errors by decreasing prefix length. For any nested caps, adding each error whenever feasible simultaneously maximizes the number corrected in every prefix of this order. Indeed, inside the smallest group the maximum feasible count is its observed count truncated at its cap. Inside each successive group add the number of newly available rows and truncate at its cap. The greedy scan attains these counts at the root on every prefix. Thus one fixed attack realizes every rule's largest charge. The attainable points for the two payoff comparisons form the planar convex hull of the pure points. One point suffices for a singleton budget, and otherwise two suffice.

\paragraph{Why two paths can be processed together.}
The mixture statement in \cref{lem:path-form} does not by itself give a polynomial algorithm. Two long paths may use many of the same rules, and the budget limits the size of their union. The following property limits where shared rules can appear.

\begin{lemma}[Interlacing]\label[lemma]{lem:interlace}
If an optimum needs two positive-surcharge rays, they can be chosen so that on every prefix of $T$ and of the \emph{reversed} list $G$ their numbers of selected rules differ by at most one.
\end{lemma}
\begin{proof}
Work on a best restricted menu. By the face argument in \cref{lem:path-form} the two rays span a two-dimensional face of the same price cone. Both meet $\beta=1$. The segment between those intersections is an edge in this slice. At a relative interior point its common tight equations are differences between potentials. There must be exactly two connected components, since fixing $X_0$ leaves one free translation. Orient the edge so that the component disjoint from $X_0$ moves upward.

Each nonzero weight at an endpoint is one. If any weight changes, its two potentials lie in different components and their relative displacement changes by exactly one. If no weight changes, both endpoints give the same lottery and the one with lower cost suffices. The shift can therefore be taken to be one. Prefix counts on $T$ are $X_i$. On reversed $G$ they are $Y_j-Y_{K_2}$. Each of these expressions changes by at most one.
\end{proof}

\paragraph{Price certificates and crossings.}
A unit path has length $d$, raw score $S=\sum_{j\in J}s_j$ and integer price
\[
 C=ka+\ell+\sum_i(n_i(J)-a-d_i)_+ .
\]
For elementary choices take $d=1,2$ and $C$ its exact charge multiplied by $d$, an integer because each legal placement has integer hit count before normalization. Each point $(C/d,S/d)$ certifies a value at least $S/d-\max(\tau,C/d)$. On a mixture the interpolated cost is still an upper bound by convexity. The price cone argument gives equality for some candidate, since on the chosen face the cost before minimization is linear. Replacing the price of an elementary choice by its minimum can only help.

In addition to the individual points, it suffices to consider crossings of $C/d=\tau$ on segments between points. For fixed lengths and final prices strictly straddling $\tau$, assign the two \emph{unnormalized} paths multipliers
\[
 \lambda_1=|C_2-\tau d_2|,\qquad
 \lambda_2=|C_1-\tau d_1|.
\]
The combined mass is $\lambda_1 d_1+\lambda_2 d_2$. The price per unit mass is $\tau$, so the remaining objective is to maximize $\lambda_1 S_1+\lambda_2 S_2$. A path of length at most $r$ has $0\le C\le 2Nr$, since $k\le N$, $a+1\le d$ and every hinge is bounded by $d$. Thus guessing the two final prices takes polynomially many possibilities. There is no enumeration over the denominators of the scores.

\paragraph{Two positive-surcharge paths.}
Enumerate the two shapes and the final prices. For each path label its selected timers in increasing order and its selected gates in reverse order. In block $j$ choose the $j$th index of each list on each path, omitting a position if its length is exhausted. This makes at most four indices per block. In \cref{eq:alt}, each edge lies within one block or between successive blocks. Thus the price updates are local. Add $ka+\ell$ initially and the appropriate unscaled intersection counts and endpoint counts as their indices become available.

Within a path require strict increase of the indices in the chosen orders. For each list require that each current index be at least the other path's preceding index when both exist. Require the two final lengths on each list to differ by at most one. All optimal interlaced paths pass these tests. If a rule occurs on both paths, its two block numbers differ by at most one. Indeed a gap of two would contradict one cross inequality followed by one strict increase. The number of newly used distinct rules is therefore the cardinality of the union in the current block after removing any rules present in the preceding block.

For each block store the best weighted raw score by the last block's indices, the number of distinct rules used, and the two partial prices. Extend by all possible next blocks passing the tests. Reject states over budget and read the maximum at the prescribed final prices. Induction on the number of blocks proves the recursion since every continuation depends only on the stored data. Writing $J=1+K_1+K_2$, there are at most $J^4(r+1)(2Nr+1)^2$ such states in a layer, each with at most $J^4$ extensions. These deliberately coarse bounds establish polynomial time.

\paragraph{Remaining cases.}
For a single path, track one partial price and its raw score. To combine with an elementary choice, enumerate that choice and count only new indices outside its fixed support. Two elementary choices can be enumerated directly. Comparisons and score additions use polynomial bit length for rational inputs. This proves the algorithmic claim. The reference implementation stores the reachable states as a directed acyclic graph and optimizes only the ratios determined by reachable terminal prices.
\section{The sharp total loss with either initial leader}
\label{app:sharp-total}

We prove the upper bound in \cref{th:exacttotal}. In this appendix all scores are in correction units. The only potentially difficult size is $r-1$. A lottery on this many rules can be mixed with one new rule, but a pair of new rules could exceed the budget. We show how the order of the two lists resolves this case.

\subsection{A dual comparison on the optimal support}
Suppose the loss is strictly larger than $1/r$, where $r\ge4$. Since four rules implement the pooled optimum, deletion strictly improves the unrestricted optimum. Hence the excluded set $D$ has size $k$. Submission leads initially by $t=-\Delta/h>0$, by \cref{th:onemean}. Use a minimum optimal support $I$, assigning each behavior to one list. All vectors below are on $I$. For a nonnegative vector $y$ write $|y|$ for its mass and $a_i(y)$ for its exposure on error $i$. Let $U$ include the zero dummy as in \cref{app:chamber}. Write
\[
 D(y)=\sum_{i\in D}a_i(y),\qquad
 g(y)=\min_{i\in D}a_i(y)-\max_{i\in U}a_i(y).
\]
Call $y$ separated if $g(y)\ge0$. Its unnormalized worst hit count after deletion is $D(y)-g(y)$.

Consider the finite game with columns given by the draft comparison and the waiting comparisons against all remaining attacks. An optimal dual distribution puts positive probability $q$ on waiting comparisons. Otherwise every supported rule maximizes its initial score. Within a list one may then retain just the most patient of those rules. This contradicts $|I|>r$. All waiting attacks used by the dual exchange a least exposed member of $D$ for a most exposed member of $U$ at any optimal lottery. Indeed the optimal lottery has strict separation, so more exchanges strictly reduce the hit count. Let $B(y)$ be the expected hit count conditional on a waiting comparison and set $F(y)=D(y)-B(y)$. Thus $F$ is an average of exposure differences, one per exchange. In particular $F(y)\ge g(y)$ and $F_j=F(\mathbf e_j)\le1$, with $\mathbf e_j$ denoting unit mass on rule $j$. The coefficients $B_j$ are nonincreasing on each list. By indifference on $I$,
\begin{equation}\label{eq:support-dual}
     s^\top y = W|y|+(1-q)t|y|+qB(y).
\end{equation}
If $B(y)=t|y|$ and $y$ is separated, its normalized loss is $(F(y)-g(y))/|y|$. With pooled attacks its loss is $F(y)/|y|$. We use both formulas only at nonzero mass.

\paragraph{Two generating rays.}
Work with the cone
\[
 y\ge0,\quad\beta\ge0,\quad
 a_i(y)\ge\alpha+\beta\quad(i\in D),\qquad
 a_i(y)\le\alpha\quad(i\in U).
\]
The dummy enforces $\alpha\ge0$. Impose also $F(y)=\beta$. This selects a face since $F(y)\ge g(y)\ge\beta$. An optimal lottery belongs to this face with $\beta=g(y)>0$. On it the deletion hit count is $B(y)$. Normalize to $|y|=1$ and cut by $B(y)=t$ into the two closed halves. The objective on each half is linear. As in \cref{lem:path-form}, an optimal vertex comes either from one ray or from two adjacent rays straddling the cut. The classification by tight differences is identical, since the cone fixes a sign for every hinge. All rays have positive mass.

On a ray with $\beta>0$, scale to $\beta=1$. Call this a unit path. It has unit weights on its support and $F=g=1$. On a ray with $\beta=0$ take a singleton or fair pair with unit weights, giving $F=g=0$. The difference between the two hit counts at a normalized ray is therefore at most the reciprocal of its support. A single ray of size at most $r$ is feasible. A larger ray would already give a pooled value within $1/r$ of $W$. Both contradict our supposition.

\paragraph{Why one size must be $r-1$.}
Two rays straddle the cut, and their support union has more than $r$ rules. We may replace either by its pooled elementary choices as in \cref{prop:bothloss}, losing at most its mixing probability divided by its size. Replacing both works if both sizes are at least $r$. If both are at most $r-2$, replacing the cheaper one works since the sizes sum to more than $r$. If one is at most $r-2$ and the other at least $r$, replace the latter. Hence one ray $v$ has size $d=r-1$ and is a unit path. Denote the other by $w$ with size $e\ge2$.

\subsection{A test for mixing in one more rule}
For any vector on $I$ put
\[
             Q(y)=rF(y)-|y|.
\]
Among nonzero separated vectors with $Q(y)\le0$, the linear form $B(y)-t|y|$ has a common strict sign, if any such vectors exist. Otherwise a nonnegative combination of them gives zero for this form and loss at most $1/r$ under pooled attacks, by \cref{eq:support-dual}. The pooled optimum itself fits the budget. We may continuously interpolate two separated vectors on a union of at most $r$ rules if both satisfy
\begin{equation}\label{eq:allowance}
              F(y)-g(y)\le |y|/r.
\end{equation}
Indeed $g$ is concave, so this inequality persists. The sign cannot change along such a segment by \cref{eq:support-dual}.

Choose a sign for $L(y)=\pm(B(y)-t|y|)$ so that
\[
               L(v)=d\eta>0,\qquad L(w)=-e\theta<0 .
\]
If $e=d$, first name as $v$ an endpoint on the side opposite the common sign just described, if it exists. We have $\eta>1/r$, and also $\theta>1/r$ when $e\le r$. In fact each endpoint has $F=g$ and by \cref{eq:support-dual} its normalized loss is at most its absolute normalized $L$.

\begin{lemma}[Adding one rule]\label[lemma]{lem:one-added}
Suppose $z$ is nonzero and separated. If all its timers are in $v$ or all its gates are in $v$, then
\begin{equation}\label{eq:compatible}
                  Q(z)>0,\qquad L(z)>-\eta Q(z).
\end{equation}
When $e\le r$, for a separated unit rule $j$ in $w$ we also have $L_j<\theta Q_j$, where subscripts denote the value on unit mass.
\end{lemma}
\begin{proof}
Every separated vector decomposes into separated singletons and separated fair pairs across the lists. Use the cone above with $\beta=0$, without the dual face condition, and its zero-surcharge ray description. The decomposition uses only rules already present. Under the hypothesis each piece introduces at most one rule beyond $v$.

Let $z$ now denote one such piece. If $Q(z)\le0$, it satisfies \cref{eq:allowance}, so interpolating with $v$ gives $L(z)>0$. For $e\ge r$, $Q(w)\le0$, violating the common sign. For $e=d$ this contradicts the naming of $v$. For $e\le r-2$ the piece fits with $w$, so interpolation with $w$ would give $L(z)<0$.

Thus $Q(z)>0$. The vector $z+(Q(z)/d)v$ satisfies \cref{eq:allowance}, since its mass is $rF(z)$ and superadditivity of $g$ bounds its left side by $F(z)$. Interpolating with $v$ gives $L(z)+\eta Q(z)>0$. Add these inequalities over the pieces. For a separated unit rule in $w$, use the same argument with $w$ in place of $v$, now using $Q_j>0$ and staying within the support of $w$.
\end{proof}

Adding one unit to $v$, deleting a unit, or replacing a unit by another on the same list preserves weak separation. In each case every difference between a $D$ and a $U$ exposure drops by at most one. Since $Q(v)=1$, \cref{lem:one-added} implies
\begin{equation}\label{eq:shiftcost}
 F_j>0\ (j\in I),\qquad F_i<2/r\ (i\in\supp v),\qquad
 F_i-F_j<1/r\ (i\in\supp v,\ j\text{ on the same list}).
\end{equation}
In particular $F(w)>0$, so $w$ is also a unit path.

\paragraph{Exchanging lists.}
In the slice $\beta=1$, $v,w$ are adjacent vertices. By \cref{lem:interlace}, with $X$ the timer prefixes and $Y$ the common price $\alpha$ minus the gate prefixes, one component translates by one unit and the other stays fixed. Thus on each list all prefixes change weakly in the same direction by at most one. In particular
\[
              v_T+w_G,\qquad w_T+v_G
\]
are separated, where subscripts restrict a vector to one list. In each case on changing just one list from $v$, the exposures all change in an interval of length one. Both vectors are nonzero since $v$ uses both lists. Adding \cref{eq:compatible} for these two vectors gives
\begin{equation}\label{eq:two-list-sum}
             1+r-e>0,\qquad e\theta<(2r-e)\eta .
\end{equation}
If $e\le r-2$, replacing $v$ by pooled choices costs at most $\theta/[d(\eta+\theta)]$ since the two rays are mixed at the cut. Our supposition would require $\theta>d\eta$, impossible by \cref{eq:two-list-sum} for $e\ge2$. We are left with $e=d$ and $e=r$.

\subsection{Equal path lengths}

Writing $\alpha=a$ on a unit path, its list lengths are $a+p,a+q'$ with $p,q'\in\{0,1\}$. We use two observations. For either list, its last rule hits no $U$ row when the list has length $a+1$. Its first rule hits every $D$ row when the opposite list has length $a$. Either property makes that rule separated. These statements follow from the thresholds $a,a+1$ on the two classes. Rules below are ordered within the support union.

\paragraph{One list gains a rule and the other loses one.}
Name the gaining list $T$. The common price is unchanged, say $a$, and the lengths change from $(a,a+1)$ to $(a+1,a)$. By interlacing, $w$ owns the extreme timer rules and $v$ owns the extreme gates. All four are separated by the observations above. If $L_j$ decreases weakly on each list, interlacing gives
\[
           L(w)\ge L(v)+L_{T,\rm last}-L_{G,\rm first}.
\]
Indeed drop the last timer from $w$ and the first gate from $v$ and compare ranks. If $L_j$ increases, drop the first timer and last gate instead. In either case each new term has $Q_j\le r-1=d$ and $-\eta Q_j<L_j<\theta Q_j$. This contradicts $L(w)=-d\theta$.

\paragraph{The lengths stay fixed but the price changes.}
The lists both have length $a+1$, where $a$ is the lower price. The higher-price path is weakly earlier on both lists. This follows since the price increases by one, both $X$ and $Y$ move weakly up by at most one, and the gate prefixes are $\alpha-Y$. If $v$ is the earlier path, $L_j$ must be weakly decreasing, since $L(v)>L(w)$. Select its two first rules. Otherwise select its two last rules. These are separated singletons, and the two selected scores average at least $\eta$.

The vector left after removing both is also nonzero and separated. At the higher price a $D$ exposure drops by at most two and every positive $U$ exposure drops by at least one. At the lower price, neither last rule hits $U$, and a row hit by both last rules loses two from $2a+2$. Thus the selected rules have combined $Q$ less than one by \cref{lem:one-added}. Both fit individually with $w$, so $2\eta<\theta$, contradicting \cref{eq:two-list-sum}.

\paragraph{Both lengths and the price stay fixed.}
Only internal prefix potentials move. Shift the moving component one node at a time by one, from $v$ toward $w$. Use the path order
\[
                  \cdots,Y(u-1),X(u),Y(u),X(u+1),\cdots
\]
from right to left when increasing potentials, and from left to right when decreasing them. Separation by at least one is preserved. Indeed tight $D$ links require $X\ge Y+1$, and tight $U$ links require $X\le Y$. The order respects these inequalities. A constraint between components takes one of its two endpoint values. Inside a component any nontight inequality has at least one unit of slack by integrality.

Each move transfers one unit between adjacent rules on a list. The source has positive mass in $v$ because its weight cannot decrease along the original edge from zero, and the two bordering potentials cannot coincide throughout that edge on $I$. More explicitly, if both potentials move, their positive difference is fixed. If only one moves, a decreasing weight starts at one. The sources are distinct. Thus all intermediate vectors have mass $d$, nonnegative integer entries and at most $d$ positive rules. The line segment of a transfer uses at most $d+1=r$ rules.

At every intermediate vector $y$, $F(y)-g(y)\le F(y)-1$. The right side is at most the sum of all remaining decreases needed to end at $F(w)=1$. There are at most $d$ transfers, each decreasing $F$ by less than $1/r$ if it decreases it at all, by \cref{eq:shiftcost}. Hence \cref{eq:allowance} holds all along the motion. This precludes the required change of sign.

\subsection{Paths whose lengths differ by one}

Name the list gaining a rule $T$. The timer prefixes increase by zero or one. The price stays fixed or increases by one. Write $T_i^v,T_i^w$ for the ordered timer rules in the two paths, and similarly for gates. Thus $T^w_i$ is no later than $T^v_i$, which is no later than $T^w_{i+1}$.

\paragraph{A minimum test.}
No separated singleton $j$ in $w$ minimizes $L$ among its rules. Otherwise $w-\mathbf e_j$ is separated and has $Q=-Q_j$, since $Q(w)=0$. Adding $Q_jv$ gives a separated vector of zero $Q$ with
\[
       L(w-\mathbf e_j+Q_jv)\ge dL_j+Q_jd\eta>0
\]
by \cref{lem:one-added}. This contradicts the common sign with $w$.

We also use that a rule hitting every member of $D$ has $B_j\ge k-1$. Any rule missing a member has $B_j<k-1$ by \cref{eq:shiftcost}. Call the first rule of a path on either list its head on that list.

\paragraph{Fixed price.}
Write the lengths as $(a,a+q')$ and $(a+1,a+q')$. The gates of $w$ are weakly later than those of $v$. If $L=t|\cdot|-B$ the coefficients are weakly increasing, so
\[
                       L(w)\ge L(v)+L_{T^w_1}.
\]
The first timer of $w$ either hits all of $D$ or has larger $L$ than the first gate of $v$, which hits all of $D$. In both cases $L_{T^w_1}>-d\eta$ by \cref{eq:compatible} and $Q_j\le d$. This is impossible.

Thus $L=B-t|\cdot|$ and its coefficients are weakly decreasing. The last timer of $w$ hits no $U$ row. If $q'=1$ the same holds for the last gate and the minimum test applies. Hence $q'=0$, so $r=2a+1$. Form $z$ from the timers of $v$, the gates of $w$, and the last timer of $w$. Its first two parts together are a separated vector to which \cref{eq:compatible} applies. The last timer is a separated singleton. Therefore
\[
 \begin{split}
     -r\theta=L(w)&\ge L(z)>-\eta Q(z),\\
     Q(z)&=r\sum_{i=1}^a (F_{T_i^v}-F_{T_i^w})<a
 \end{split}
\]
by \cref{eq:shiftcost}. This gives $2\theta<\eta$.

Both heads of $v$ hit all of $D$. Removing both leaves a nonzero separated vector as in the higher-price case above. Thus $Q$ is positive on each head and their sum is less than one. The timer head of $w$ also hits all of $D$ and is no later than that of $v$. Consequently its $F$ and $Q$ coefficients are no larger. By \cref{lem:one-added},
\[
 L_{T^w_1}<\theta,\qquad L_{G^v_1}-L_{T^w_1}
       =F_{T^w_1}-F_{G^v_1}<1/r.
\]
Here the last inequality uses $0<Q_j<1$ on the two heads being compared. It follows that $\eta<\theta+1/r<2\theta$, a contradiction.

\paragraph{Price rising by one.}
The lengths are $(a+p,a+1)$ and $(a+1+p,a+1)$. Now the gates of $w$ are weakly earlier. For $L=t|\cdot|-B$, the timer head of $w$ hits all of $D$. Thus the minimum coefficient of $L$ on $w$ is achieved by a rule hitting all of $D$, contradicting the minimum test.

For $L=B-t|\cdot|$, write $j$ for the last timer of $w$. We have $L(w)\ge L(v)+L_j$. If $p=1$ this rule hits no $U$ row, so $L_j>-d\eta$, impossible. Take $p=0$. The gate head of $v$ and both heads of $w$ hit all of $D$. Removing the gate head of $v$ leaves a nonzero separated vector. As above,
\[
  0<Q_{G^w_1}\le Q_{G^v_1}<1,\qquad
  L_{G^v_1}\le L_{G^w_1}<\theta,\qquad
  L_{T^w_1}-L_{G^w_1}=F_{G^w_1}-F_{T^w_1}<1/r .
\]
The two heads of $w$ dominate all coefficients of $v$, so $\eta<2\theta$.

Finally $z=\mathbf e_j+\mathbf e_{G^v_1}$ is separated. Its gate hits all of $D$. Any $U$ row hitting the last timer of $w$ already hits $a+1$ timers, so it hits no gate of $w$. To see that it also misses the gate head of $v$, use that the latter is no earlier than the gate head of $w$. Since $F_j\le1$ and $F_{G^v_1}<2/r$, we have $Q(z)<r$. Applying \cref{eq:compatible} yields
\[
              -r\theta=L(w)\ge d\eta+L_j
                     >d\eta-r\eta-\theta=-\eta-\theta .
\]
Thus $(r-1)\theta<\eta<2\theta$, the last contradiction. This completes the upper bound in \cref{th:exacttotal}.
\section{An exact loss formula for every support limit}\label{app:parity}

Here is a constant-size version of the search in \cref{th:ladder}, including the range where a short menu may fail to win. Work in ticks and take $1\le L<K$, $2\le r<2K$. Put
\[
        b=\lfloor r/2\rfloor,\qquad g=L/b,\qquad
        q=\lfloor g\rfloor,\qquad Q=\lceil g\rceil .
\]

\begin{proposition}[At most six candidates]\label[proposition]{prop:sixloss}
If $b<L$, the largest possible loss $m(W-W_r)$ is the maximum of
\begin{equation}\label{eq:smallprice}
               \frac{\min(K,ax+y)-L}{2a+e}-v
\end{equation}
over the rows matching the parity of $r$ in the following table. For each row use only the floor and ceiling of $(K-y)/x$, each clipped to the indicated integer interval.
\begin{center}\small
\begin{tabular}{@{}lccccc@{}}
\toprule
$r$ & $e$ & $x$ & $y$ & $v$ & Range of $a$\\
\midrule
Odd &0&$q$&$L-bq$&0&$[b+1,K]$\\
Odd &0&$Q$&0&$(Q-g)/2$&$[b+1,K]$\\
\midrule
Even &1&$q$&$L-(b-1)q$&0&$[b,K-1]$\\
Even &1&$Q$&$(Q+q)/2$&$(Q-g)/2$&$[b,K-1]$\\
Even &1&$Q$&$Q$&$(bQ-L)/(2b-1)$&$[b,K-1]$\\
\bottomrule
\end{tabular}
\end{center}
For $b\ge L$, \cref{eq:parity} applies.
\end{proposition}

\begin{proof}[Proof of \cref{prop:sixloss,cor:parity}]
If the loss is positive, take the staircase from a minimum optimizer in \cref{th:ladder}. Its size is $d=2a+e>r$. Write $T$ for the total weight, $v=Z_r$, and $x$ for the $b$th largest pair weight. In particular $x\ge1$. Retaining the $b$ largest pairs gives
\[
             v\ge p=\max\{0,(x-g)/2\}.
\]
We bound $(T-L)/d-v$. We first allow the first two rows for either parity of $r$, omitting any row with $x=0$.

\paragraph{Even $d$ or odd $r$.}
Keep the $b$ largest pairs and also the single if present. They fit because either $e=0$ or $r=2b+1$. Each omitted pair weighs at most $x$. Thus the loss is bounded by
\[
    \min\left\{\frac{K-L}{d}-p,\ \frac{(a-b)(x-2p)}d\right\}.
\]
Replacing $d$ by $2a$ only increases the bound. For $x\le g$ the best choice is $q$ and for $x\ge g$ it is $Q$. This gives the first two rows.

\paragraph{Odd $d$ and even $r$.}
Keep $b-1$ pairs and the single. With $\lfloor z\rfloor_{1/2}=\lfloor2z\rfloor/2$ this gives
\[
 T\le (a-b+1)x+\lfloor L+(2b-1)v\rfloor_{1/2}.
\]
For fixed $a,x$ use the smaller of this upper bound and $K$. Between jumps of the floor, the bound on loss decreases with $v$. Successive jump values decrease as well. The numerator increases by at most $1/2$ while $v$ increases by $1/(2(2b-1))$, and $d>2b-1$. It suffices to test $p$ and the next jump, the latter only if $p$ is not itself a jump.

For $x\le g$, $p=0$ is a jump and the largest $x=q$ suffices. For $x\ge g$, at $p$ the bound on $T$ before the cap is $ax+(x+q)/2$. If $g$ is nonintegral the next jump is at $p+(Q-g)/(2(2b-1))$ with bound $ax+(x+Q)/2$. Increasing $x$ by one increases these uncapped bounds by $d/2$ and their prices by $1/2$. It cannot improve the loss. Taking $x=Q$ gives the last two rows.

\paragraph{Eliminating the two extra rows.}
Suppose $b<L$ and $r$ is even. The first row with $a$ pairs is dominated by the third with $a-1$ pairs. Both have the same numerator and price. The second row likewise reduces to the fourth when $g$ is integral. Otherwise $Q=q+1$. If $aQ>K$, the fourth row at $a-1$ still reaches $K$ in the numerator before subtracting $L$. If $aQ\le K$, subtract the second row's value from the fourth at $a-1$. The difference is
\[
                 \frac{a q-L}{2a(2a-1)}.
\]
When this is negative, the fifth row at $a-1$ suffices. Its advantage over the second is
\[
       \frac{aQ-L}{2a(2a-1)}-\frac{bQ-L}{2b(2b-1)}\ \ge\ 0 ,
\]
since $L>aq$ and $q(2a-1)\ge 2b$ imply $L(2a+2b-1)\ge2abQ$. For each remaining row \cref{eq:smallprice} is monotone on each side of $(K-y)/x$. This justifies the two integer tests per row.

\paragraph{Attainment.}
For the first row use $a$ pairs of weight $q$, increasing the first $L-bq$ by one. For the second row use $a$ pairs of weight $Q$. For each other row use $a$ pairs of weight $x$ and one single of weight $y$. Any selection fitting in $r$ has improvement at most $v$ by \cref{eq:profile}. For profiles with a single it suffices to check $b$ pairs and $b-1$ pairs with the single, since $x\ge2v$. If the total exceeds $K$, reduce the weights to reach $K$, first rounding a half-integral single down and then reducing positive integers without going below one. This is possible because $a+e\le K$. The only possible single below one occurs when $q=0$, $Q=1$ and $y=1/2$, in which case $a+y<K$. Pair weights can be kept balanced. The construction in \cref{th:ladder} attains at least the asserted gap by using the full selection and bounding all shorter selections. This argument does not require uniqueness of the full selection.

\paragraph{Larger support limits.}
When $b\ge L$, $Q=1$. The even size with $K$ unit pairs attains $A_b$. For even $r$, $K-1$ unit pairs and one single of weight one give $B_b$. When $b>L$, the remaining half-unit option gives at most $L(1/(2b)-1/(2K-1))\le A_b$. When $b=L$ the rows with the same parity coincide. This proves \cref{eq:parity}. The ratio $B_b/A_b$ decreases with $b$ and equals $2K/(2K-1)$ at $b=L$.
\end{proof}

For instance $(K,L,r)=(8,3,4)$ needs the fourth row. Three pairs of weight two and a single of weight $3/2$ give $9/14$ ticks with all rules and $1/4$ at size four, a loss of $11/28$. With $(10,5,6)$ the fifth row gives $16/45$.

\paragraph{Support one and inactive budgets.}
The loss with one rule is at most $k/2$ in correction units. Choose a list carrying at least half the optimal mass. A single update can maximize the number of hits for every rule in that list at once. Scan rows in decreasing discard-prefix length, taking a row whenever the two budgets allow it. On every prefix of this scan the chosen count is the smaller of $k$ and the number of outsiders seen plus the smaller of $\ell$ and the group count seen. All rules of the chosen list then earn at most $W_1$. Each other rule earns at most $W_1+k$. This proves the bound. Two disjoint sets of $k$ spoils at ranks $(1,0),(0,1)$, with $2k$ repairs at $(0,0)$, attain it by equal mixing. The group may consist of additional double errors at $(0,0)$. For $\ell=0$ the updater may simply ignore $D$, and for $\ell=k$ the group cap is inactive. In either case two rules suffice at $\tau=0$.
\section{Why one more cap or one more order changes the problem}\label{sec:hard}

Both reductions concern the policy chosen \emph{before} the update. Throughout this section every review is timely, the endpoints tie initially, and scores are in correction units. We prove hardness even when the optimum without a support budget is known exactly.

\paragraph{Physical conventions.}
A rank vector prescribes, on each list, the length of the prefix discarding the review. On the timer list realize rank $i$ by returning at time $i+1$, with a common deadline later than every return. On each other list assign a strictly increasing score to the ranks. Increasing a threshold for immediate submission at high confidence then increases patience. All threshold behaviors are then the indicated interior rules and the endpoints. Add a timely repair at rank zero on every list for each spoil to ensure $\Delta=0$. These repairs do not affect interior gains. Waiting always gives zero and immediate submission gives $-|H|$. A positive policy can drop both endpoints and renormalize. Unchanged correct rows can distinguish consecutive cutoffs without affecting payoffs. If a behavior is shared, assigning it to one occurrence preserves support.

\paragraph{Membership in NP.}
Guess the support. The best value on it is a polynomial-size rational linear program. Indeed the correction polytope for nested sets is integral by a flow through successively smaller groups, and dualizing its support function gives one price per budget and one nonnegative excess per error, as in \cref{eq:hinge-new}. Exact comparison with zero is polynomial. We next give both lower bounds.

\subsection{Two lists and two additional nested budgets}\label{app:threeprices}

\begin{theorem}\label[theorem]{th:threeprices}
With a total cap and two further caps on nested error sets, it is NP-hard to distinguish $W_r=1$ from $W_r=0$ on two ordered lists, even when $W=1$. The same holds for three separately capped disjoint groups.
\end{theorem}

We reduce from independent set in planar graphs of maximum degree three, equivalently the complement of planar node cover \citep[Lemma~1]{gjplanar}. The reduction first represents graph edges by adjacent grid positions. It then uses three different exposure levels to copy a bit along a grid. Each rewarded contact saves exactly one rule.

\paragraph{The grid.}
Use a weak bar visibility representation of the graph \citep{bars}, rotated so vertices are disjoint vertical segments and edges are horizontal segments meeting only their endpoints. Such a representation can be constructed in polynomial time. Compress coordinates by their ranks and scale by 100. Mark the grid slots on each vertex bar. On each edge choose one horizontal step near its midpoint as a contact. Assign the two halves up to and including their own contact slot to their respective vertices. All other steps along the segments are wires, joining slots of the same vertex. Thus the wires of a vertex form a connected set. Only marked steps impose constraints.

Orient an edge from its left endpoint $v$ to its right endpoint $w$. Its contact rewards $(1-x_v)x_w$ for Boolean vertex bits. If $v$ has indegree zero, add a contact rewarding $x_v$. If its indegree $d_v$ exceeds one, add $d_v-1$ contacts rewarding $1-x_v$. These unary contacts have one blank slot. Place the bit on the right for $x_v$ and on the left for $1-x_v$. They fit on a short extension above the vertex bar, four and eight slots from its end, with the extension wired to the bar. Scaling leaves this space free since no unrelated segment meets that endpoint. Add blank margins. In particular contacts are disjoint, and no two contact centers are within one column and one row of one another.

The reward is
\[
       C+\sum_v x_v-\sum_{\{v,w\}\in E_G}x_vx_w,\qquad
       C=\sum_v(d_v-1)_+,
\]
where $E_G$ is the graph edge set. Its maximum is $C+\alpha(G)$ with $\alpha(G)$ the independence number. Removing a selected vertex incident to a selected edge cannot decrease the objective, and every independent set gives its cardinality plus $C$.

\begin{figure}[t]
\centering
\includegraphics[width=\linewidth]{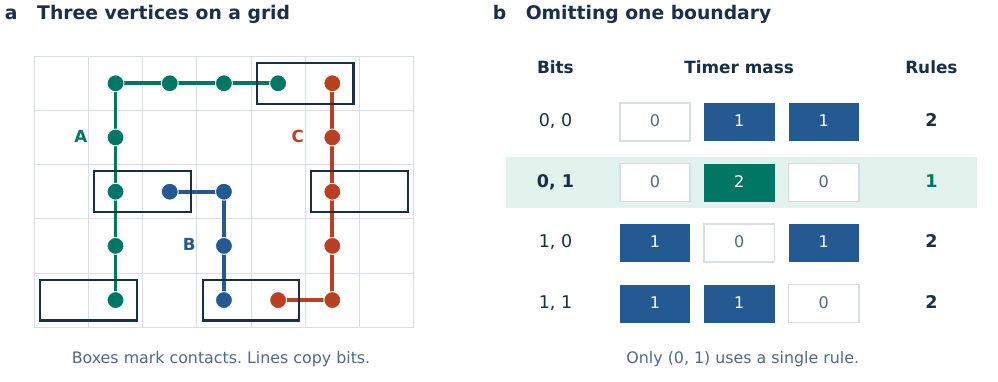}
\caption{The two-list hardness reduction. Left, a compact grid for a triangle, omitting the blank margins. A single occupied slot in a box implements a unary reward. Right, removing the boundary inside a two-bit contact gives three timer increments. Entries are in units of $\lambda$. The rewarded case needs one positive increment.}
\label{fig:contacts}
\end{figure}

\paragraph{Slots as prefixes.}
Index the rectangular grid in row-major order from $0$ through $H-1$ with row stride $B>1$. A wire goes from $j$ to $j+h$ with $h=1$ or $B$. If slots $i-1,i$ are a designated contact, call boundary $i$ omitted. By the spacing and bottom margin, $i+B-1$ and $i+B$ are present boundaries.

Make an increasing list of timer prefix potentials $X_j$, $0\le j\le H$, leaving out the omitted boundaries. In the reversed gate order make potentials $Y_j$ at every boundary. Both start at zero. Insert $X'_j,Y'_j$ in each occupied slot $j$, keeping the indicated order even across an omitted boundary. A successive increment is the probability of one rule. The two terminal values sum to one. In this proof $Y$ is the cumulative mass in \emph{reverse} gate order. Thus each potential pair $(X,Y)$ realizes the exposure
\[
                          X+Y_H-Y .
\]
The corresponding gate prefix in its original order has length equal to the number of gates minus the index of $Y$ in the reversed list of potentials.

Use the following three classes of core cells. Each displayed pair is included whenever its two entries exist.
\begin{center}\small
\begin{tabular}{@{}cll@{}}
\toprule
Class & Boundary pairs & Other pairs\\
\midrule
$0$ & $(X_j,Y_j)$ & $(X'_j,Y'_j)$ in every occupied slot\\
$1$ & $(X_{j+1},Y_j)$ & $(X'_{j+1},Y'_j)$ on horizontal wires\\
$B$ & $(X_{j+B},Y_j)$ & $(X'_{j+B},Y'_j)$ on vertical wires\\
\bottomrule
\end{tabular}
\end{center}
Use all available boundary pairs of the indicated difference, including those that cross the end of a grid row. Only the pairs in the rightmost column of the table require an actual wire when the class is $1$ or $B$.

\paragraph{The update.}
Let $R=10^4 H^3$. At each core cell place $R$ spoils and $R$ double errors. Add one further spoil in class zero at each of $(X_0,Y_0)$ and $(X_H,Y_H)$. Write $K_s$ for $R$ times the number of core cells of class $s$, before these extras. Bound the total by $K_0+K_1+K_B$, the union of classes $1,B$ by $K_1+K_B$, and class $B$ by $K_B$.

Correcting $R$ rows per cell leaves exactly one unit, the sum of the exposures on the two extra spoils. Within any class one can move $R$ corrections from one core cell to another. Thus any positive policy has within-class exposure spread less than $\varepsilon=1/R$. Conversely if exposures are constant within each class and increase in class order $0,1,B$, the attack with $R$ per cell is optimal. These arguments also apply to separate caps $K_s$ on the three disjoint classes.

\paragraph{From bits to a lottery.}
Put $\lambda=1/(2H)$, set all present boundaries to $X_j=Y_j=j\lambda$ and use $X'_j=Y'_j=(j+x_v)\lambda$ on the slots assigned to vertex $v$. The exposures in class $s$ are $1/2+s\lambda$. Thus the value is one. Each gate slot and each unmerged timer slot costs one positive rule. A contact with bits $x,y$ has successive timer masses, in units of $\lambda$,
\[
                             x,\quad 1+y-x,\quad 1-y .
\]
It costs two rules except when $(x,y)=(0,1)$, when it costs one. With just one occupied slot the same conclusion holds for the unary reward. The support is $2H$ less the reward.

\paragraph{From a positive lottery to bits.}
Drop endpoint mass as above. Subtract the common $Y_H$ from all exposures. Class zero includes the origin, so $|X_j-Y_j|<\varepsilon$ and $|X'_j-Y'_j|<\varepsilon$ wherever defined. Choose one boundary difference $\mu_s$ in each class $s=1,B$. At every present timer boundary $j>0$, the step $Y_j-Y_{j-1}$ is within $2\varepsilon$ of $\mu_1$. At a missing boundary $i$, compare $Y_i-Y_{i-1}$ with $X_{i+B}-X_{i+B-1}$ using class $B$. Their difference is at most $2\varepsilon$, and the latter increment is within $2\varepsilon$ of $\mu_1$ by classes one and zero. All gate steps are therefore within $4\varepsilon$ of $\mu_1$. Since $|Y_H-1/2|<\varepsilon/2$, averaging shows that each step differs from $\lambda$ by at most $9\varepsilon$.

Write $z_j=Y'_j-Y_j$. On a wire of step $s$, the two inserted potentials satisfy $|X'_{j+s}-Y'_j-\mu_s|<\varepsilon$. Also
\[
  |Y_{j+s}-Y_j-s\lambda|\le9H\varepsilon,\qquad
  |\mu_s-s\lambda|\le(9H+1)\varepsilon .
\]
The second bound uses the boundary pair defining $\mu_s$. Hence
$|z_{j+s}-z_j|\le(18H+3)\varepsilon$. Along a simple path of wires the variation is less than $\lambda/4$. Round one representative $z_j$ per vertex at $\lambda/2$.

Every gate slot, unmerged timer slot and merged timer block has strictly positive total mass by the boundary estimates. A merged block that uses just one positive increment must have each inserted timer potential equal to an outer endpoint. A left insertion cannot equal the far right endpoint, since its gate insertion is bounded above by the middle gate boundary and $|X'_j-Y'_j|<\varepsilon$. The right insertion likewise cannot equal the far left endpoint. A left insertion at the left endpoint gives $z_j\le2\varepsilon$, and a right insertion at the right endpoint gives $z_j\ge\lambda-11\varepsilon$. The rounded bits therefore earn every saving, including unary ones. The support is at least $2H$ less the rounded reward.

Taking $r=2H-C-s$ for a requested independent set of size $s$ proves \cref{th:threeprices}. The drawing, the lists and the expanded table all have polynomial size. The calibration step below preserves the construction.

\subsection{Three lists and a pooled budget}\label{app:third}

\begin{theorem}\label[theorem]{th:third}
For $\gamma=1/10000$ it is NP-hard on three ordered lists to distinguish
\[
                 W_r=1\qquad\text{from}\qquad
                 W_{\lfloor(1+\gamma)r\rfloor}=0
\]
even with one pooled budget and $W=1$. Without calibration the number of requests and the correction budget can both be linear in $r$.
\end{theorem}

\paragraph{Starting problem.}
By \citet[Theorem~6.5]{hastad}, distinguishing satisfiable exact-three-literal CNF instances from ones with at least $1/16$ of the clauses false under every assignment is NP-hard. We convert this into positive triples requiring exactly one true entry. Repeated variable names within a triple are allowed. For each source variable introduce two names $X,\bar X$. Use two shared names $f,t$. For each source clause with literals $l_1,l_2,l_3$, add eight triples
\[
 (f,f,t),\quad (X_i,\bar X_i,f)\quad (i=1,2,3),\quad
 (u_1,u_2,u_3),\quad (u_i,\overline{l_i},w_i)\quad(i=1,2,3).
\]
Here $X_i$ names the variable of $l_i$, $\overline{l_i}$ is the name for its opposite, and $u_i,w_i$ are fresh within each clause. A satisfying assignment extends by selecting one true literal with the $u_i$ and filling in the $w_i$. Conversely, if all eight triples hold, $f=0$, complements are consistent and at least one literal is true under the values of the unbarred names. Thus in a no instance every Boolean assignment violates at least a fraction $\delta=1/128$ of the triples. Write $M$ for their number, $v\le3M$ for the number of used names, and index both from zero.

\paragraph{Representing exact-one constraints.}
Set $n=3v+2M-1\le11M$. Each of the three lists $X,Y,Z$ has $n$ blocks of two rules. Write $m_{A,i}$ for the total probability of block $i$ on list $A$ and $w_{A,i}$ for its first probability. A boundary has prefix length $B_i=2i$ and an interior position has length $I_i=2i+1$. Each row has exposure equal to the sum of its three prefix masses. The following tests compare two exposures. The first two rows of the display use any order of the three lists, with $A,B$ first and second.
\begin{center}\small
\begin{tabular}{@{}lll@{}}
\toprule
Equality tested & First row & Second row\\
\midrule
$m_{A,i}=m_{B,0}$
 & $(B_{i+1},0,B_{n-1-i})$ & $(B_i,B_1,B_{n-1-i})$\\
$w_{A,i}+w_{B,j}=m_{B,j}$
 & $(I_i,I_j,B_{n-1-i-j})$ & $(B_i,B_{j+1},B_{n-1-i-j})$\\
$w_{X,i}+w_{Y,j}+w_{Z,k}=m_{X,i}$
 & $(I_i,I_j,I_k)$ & $(B_{i+1},B_j,B_k)$\\
\bottomrule
\end{tabular}
\end{center}
The second type requires $i+j\le n-1$, and the third uses $i+j+k=n-1$. The differences of the displayed exposures equal the residuals in the first column.

Use the first type to compare every $X,Y$ block to $Z$ block zero and every $Z$ block to $X$ block zero. Repeat the comparison between $X$ and $Z$ at zero another $n$ times. With $b=m_{Z,0}$ the sum of these absolute residuals bounds $\sum_{A,i}|m_{A,i}-b|$ by the triangle inequality.

The first $v$ blocks of $Z$ store truth values and the first $v$ blocks of $X,Y$ store complements. Triple $c$ has three private occurrence blocks, one on each list, at indices
\[
               i=v+c,\qquad j=v+c,\qquad k=v+2(M-1-c).
\]
Their sum is $n-1$. For an occurrence $O$ of name $z$, use a helper block $F$ at index $z$ on $Y$ if the occurrence is on $X$, and on $X$ otherwise. Use two tests of the second type to compare
\[
                   w_O+w_F=m_F,\qquad w_{Z,z}+w_F=m_F .
\]
All filler indices are nonnegative. The two absolute residuals together bound $|w_O-w_{Z,z}|$. Use one test of the third type for each triple.

\paragraph{Scores and updates.}
For each test $(P,Q)$ place $R=10^6$ spoils and $R$ double errors at each of its two rows, with separate copies even when ranks coincide. Include one more spoil at each of the three coordinate vertices $(2n,0,0),(0,2n,0),(0,0,2n)$. The pooled budget is $2R$ times the number of tests. Balance the endpoints as before. On any interior policy the vertex contributions sum to one. Spending $2R$ corrections on the larger exposure in each test yields the upper bound
\begin{equation}\label{eq:amplify}
                    1-R\sum_{(P,Q)} |a_P-a_Q| .
\end{equation}

Give every block mass $1/(3n)$. Split its mass according to a truth value, complement or occurrence, with the indicated fraction on the first rule. Unused blocks put their mass on one rule. When the triples hold, all test exposures are exactly $1/3$, since the boundary row of every test has block indices summing to $n$. The vertices also have this exposure. Therefore the value is exactly one. A satisfying Boolean assignment uses $r=3n$ rules. Even in a no instance we can use truth and occurrence fractions $1/3$ and complement fractions $2/3$, so the unrestricted optimum stays one.

\paragraph{Rounding a positive lottery.}
By \cref{eq:amplify}, the sum of the three kinds of errors
\[
 \sum_{A,i}|m_{A,i}-b|
 +\sum_{O\text{ of }z}|w_O-w_{Z,z}|
 +\sum_c |w_{X,i}+w_{Y,j}+w_{Z,k}-m_{X,i}|
\]
is less than $1/R$, where the last indices are those of triple $c$. Consequently $b>(1-1/R)/(3n)\ge1/(4n)$, and at most $4n/R$ blocks are empty. Round the truth masses at $b/2$.

Except in at most $40n/R$ triples, each of their three block-mass errors, occurrence errors and the last displayed clause error is below $b/10$. This count uses private occurrence blocks, so a name may appear arbitrarily often. If the three blocks of such a triple use at most one rule each, all three are nonempty. Their first masses are zero or within $b/10$ of $b$ and round consistently with the names. Their sum is within $b/5$ of $b$. Exactly one is nonzero, so the rounded triple holds. Every other violated triple outside the exceptions requires a block with two positive entries. In a no instance the support is at least
\[
           3n+\delta M-44n/R>(1+\gamma)3n .
\]
The number of tests is linear in $n$, and $R$ is constant. This proves \cref{th:third}.

\subsection{Calibration without changing either reduction}\label{app:hardcal}

For either reduction, give every positive rank on a confidence list a distinct increasing target fraction in $[1/2,2/3]$. To obtain $s$ such fractions of denominator $O(\sqrt s)$, apply $p/q\mapsto(q+p)/(2q+p)$ to the fractions used in \cref{app:exclusion}. At each positive rank add unchanged correct rows and double errors, all other ranks zero, to realize the target draft accuracy exactly. For a reduced target $p/q$ choose the smallest positive multiple of $(p,q-p)$ dominating the existing counts of right and wrong drafts. This uses $O(m_j+q)$ new rows for $m_j$ existing ones. At the origin add enough double errors to put every rank-zero frequency strictly below the first positive one. Use the observed frequencies as the confidence scores. This is separate empirical calibration of each signal.

The added errors have exposure at most $1/3$ in the equalized three-list solution. In the two-list construction their exposure is at most $1/2$ and they can all be assigned to class zero. Hence the optimal attacks used for the lower bounds on value still suffice. All upper attacks can ignore the new rows. The budgets remain fixed. For the three-list construction the resulting table has $O(n^{3/2})$ requests. This completes the hardness part of \cref{th:boundary}.
\section{When updates can also spoil a correct review}\label{sec:signed}

A replacement can repair some answers and break others. Let $R$ be the timely reviews initially correct. For this section allow a set $H\subseteq E$ of fixes and a set $J\subseteq R$ of newly introduced errors. Assume the family is downward closed, so removing changes from either set preserves feasibility. Let $a_i$ denote the probability of discarding the review on either kind of row. Keep $t=-\Delta/h$ signed.

\begin{proposition}[Two opposite exposures]\label[proposition]{prop:signed}
With at most $k$ fixes and $b$ newly introduced errors the normalized guarantee is
\begin{equation}\label{eq:signed}
 s^\top x-\max\{H_k(a_E),\ t+H_b({\bf1}-a_R)\}.
\end{equation}
If the fixes obey \cref{eq:twoquota}, replace just the first charge by $H_{k,\ell}$. More generally the two charges use the two projections of the downward-closed family. When $b\le\Delta/h$ the comparison with waiting suffices, so the earlier one-sided values and optimal policies are unchanged. On two lists with just the two total budgets $k,b$, optimizing \cref{eq:signed} at a prescribed support limit is polynomial.
\end{proposition}
\begin{proof}
A fix subtracts $a_i$ from the gain over waiting and adds $1-a_i$ to the gain over submission. A new error does the reverse. The worst comparison with waiting can drop all new errors and the worst comparison with submission can drop all fixes. This proves \cref{eq:signed}. Its second charge is nonpositive when $b\le\Delta/h$.

For the algorithm, assume $b\le |R|$ by truncation. For unit total mass,
\[
 H_b({\bf1}-a_R)=b-\sum_{i\in R}a_i+H_{|R|-b}(a_R).
\]
The same formula holds for mass $d$ with $\mathbf{1}$ replaced by $d\mathbf{1}$ and $b$ on the right by $bd$. Price the two top sums independently. Consider the two possible orders of the prices. In each order write the lower one as $\alpha$ and the higher one as $\alpha+\beta$. Fixing hinge signs gives exactly the cones in \cref{lem:path-form} with the high-price color playing the role of $D$. The objective now compares two linear costs. Splitting along their equality still selects one ray or two rays sharing a face. Thus the interlacing statement is unchanged. If a pair of rays has the same rule weights, the two exact top sums for those weights can be evaluated directly, since their prices minimize independently.

For a unit path with $d$ rules let $p_E,p_R$ be the chosen prices, $a$ and $a+1$ in the prescribed order. Its two unnormalized costs are
\begin{align*}
 C_E&=kp_E+\sum_{i\in E}(n_i-p_E)_+,\\
 C_R&=td+bd-\sum_{i\in R}n_i+(|R|-b)p_R+\sum_{i\in R}(n_i-p_R)_+ .
\end{align*}
The two hinge sums are the two colors of local costs in \cref{sec:curve}, including the lower-color endpoint costs. The linear sum is a rule-by-rule subtraction. With fixed length, $C_E$ and $C_R-td$ are integers of magnitude $O(Nr)$. Track these two counters per path in \cref{sec:switch}. Equivalently use score $S-C_R$ and signed cost $C_E-C_R$ with split at zero. For elementary choices use the exact two costs directly. All other states and the support union calculation carry over. This proves the claim for two total budgets. We use only unrestricted-support linear programs in the numerical extension with an additional group cap.
\end{proof}

\paragraph{Interpreting the guarantee.}
Separate budgets allow a one-sided subset of a measured replacement. This is conservative when all changes are expected to occur together. It protects the two endpoint comparisons against different placements. In particular a negative robust value does not establish that the observed alternative reviewer performed poorly. For uncertainty about service times as well, see \cref{prop:timebound}.
\subsection{An exact test for a single exchange}\label{app:exchange}

For the first family in \cref{th:moves} we can read off the minimum winning support from two longest-path calculations. Feasibility is related to threshold separation for difference graphs \citep{diffgraph,dynsep}. In the chain graph sandwich problem one seeks a completion with prescribed and forbidden edges \citep{sandwich}. Here both orders are given. The additional quantities of interest are the normalized margin and the number of positive rule weights.

\begin{theorem}[Value and support from two paths]\label[theorem]{th:exchange}
Suppose the initial draft and review agree in correctness on each request, every review is timely, and both $E$ and $R$ are nonempty. Allow exactly one fix and one new error, in all combinations. On two lists either no policy wins or, writing $d$ for the fewest rules needed to win, the optimum is $1/d$ and is attained by a uniform lottery of size $d$. Given the ranks, the answer and a lottery if one wins take $O(N+K_1+K_2)$ time.
\end{theorem}
\begin{proof}
The gain is the minimum discard probability on $R$ less the maximum on $E$. Introduce nodes $X_0,\ldots,X_f$ and $Y_0,\ldots,Y_h$ for the two lists of lengths $f,h$ (here $h$ denotes a length). Insert zero-weight arcs $X_i\to X_{i+1}$ and $Y_{j+1}\to Y_j$. At prefix ranks $(i,j)$ insert
\[
  Y_j\to X_i\ \text{of weight one for }R,\qquad
  X_i\to Y_j\ \text{of weight zero for }E .
\]
An arc of weight $w$ requires the target potential to exceed or equal the source potential plus $w$. A positive margin $\eta$ yields feasible potentials. Start $X_0=0$ and $Y_0=\max_E a_i/\eta$. Increase $X$ and decrease $Y$ by each rule weight divided by $\eta$. Conversely, for feasible potentials normalize the nonnegative increments by
\[
                    D=X_f-X_0+Y_0-Y_h .
\]
The margin is at least $1/D$, with $D>0$ since both labels occur. A directed cycle necessarily contains a weight-one arc, so it rules out a win.

In the acyclic case let $p,q$ be the longest path lengths from $X_0,Y_h$ to $X_f,Y_0$, respectively, and let $u,v$ be those from $X_0,Y_h$ to $Y_0,X_f$, respectively. All four paths exist. Every feasible assignment satisfies $D\ge\max(p+q,u+v)$. Write $A(z),B(z)$ for longest distances from $X_0,Y_h$, assigning $-\infty$ when unreachable. Set
\[
                     P(z)=\max\{A(z),u-q+B(z)\}.
\]
These potentials are feasible. They give $P(X_0)=0$ and $P(Y_h)=u-q$, since a path between the sources could be extended to $Y_0$, where the two terms tie. Therefore $D=\max(p+q,u+v)$.

Every node is reached from a source by tight arcs, and the tie at $Y_0$ connects the two sources in the undirected tight graph. All potentials are integral. Contract equal consecutive potentials on each list. The remaining tight links join $X(i)$ to $Y(i)$ or $Y(i)$ to $X(i+1)$, using parentheses for potential levels. As in \cref{lem:path-form}, connectivity makes all nonzero increments one. We have a uniform lottery on exactly $D$ rules with margin $1/D$, and the range bound proves optimality. Restricting the lists to any winning support of size $r$ and repeating the construction gives a margin at least $1/r$. Hence $r\ge D$. Topological sorting and two scans in that order suffice.
\end{proof}

\paragraph{The exact cost of calibration.}
Use the denominator sum $Q(a)$ from \cref{cor:calibrated-loss}, counting equal denominators for distinct fractions. For example $Q(3)=2+3+3$. With timers and a single empirically calibrated confidence score, the least possible number of requests for minimum winning support $d\ge1$ under \cref{th:exchange} is
\begin{equation}\label{eq:exchange-cal}
                  Q(\lfloor d/2\rfloor)+1+(d\bmod 2).
\end{equation}

To prove necessity, let $a=\lfloor d/2\rfloor$. The connected path just obtained has $d+2$ nodes. Each internal gate node is incident to both colors, so its block of confidence levels contains right and wrong drafts. It must contain some score strictly between zero and one. Indeed, a block mixing the extreme scores zero and one alone would contain all scores by order, leaving no other gate node with a row. Every node is incident to a row. The sole-gate-node case has $d=1$ and requires at least two rows directly. Distinct internal gate nodes use disjoint blocks. By calibration each selected interior score requires at least its reduced denominator in observations. For even $d$ there are $a$ internal gate nodes and one gate endpoint. For odd $d$ there are either $a$ internal gate nodes and two gate endpoints, or $a+1$ internal gate nodes. Each gate endpoint requires a row, and $Q(a+1)\ge Q(a)+2$.

For attainment use $a$ timers and $d-a$ gates. Place both-wrong rows at $(j,a-j)$ for $0\le j\le a$, and both-correct rows at $(i,a+1-i)$ for $1\le i\le a$, including $i=0$ as well for odd $d$. The differences in \cref{th:moves}, exchanging the two lists for odd $d$, force every rule. Rank zero on the gate list has score zero and the extra last rank for odd $d$ has score one. Assign the $a$ chosen fractions to columns $1,\ldots,a$ in increasing order. Each has one row of each color. For a fraction $p/q$ add $p-1$ both-correct rows at timer rank $a$ and $q-p-1$ double errors at timer rank zero. Under uniform play their exposures are at least $(a+1)/d$ and at most $a/d$, respectively. Thus they preserve the margin. The number of rows is \cref{eq:exchange-cal}.
\subsection{Adding the observed cap on spoils}\label{app:signedhard}

The particular group in \cref{sec:swaps} is determined by the original answers. It contains exactly the review errors on correct drafts. The following lower bound requires no freedom to label other errors as group members.

\begin{theorem}[Two directions and a spoil cap]\label[theorem]{th:signedhard}
On a timer and a confidence list, allow at most $k$ fixes, of which at most $\ell$ are on correct drafts, and at most $b$ new errors among initially correct reviews. It is NP-hard to distinguish support-limited values one and zero, even if all reviews are timely, the original endpoints tie, the confidence is empirically calibrated and the unrestricted optimum is one. Deciding strict positivity is NP-complete.
\end{theorem}

\begin{proof}
Membership follows by guessing the support and dualizing the two charges in \cref{prop:signed}. We reuse the grid, contacts, potentials and three classes of core cells from \cref{app:threeprices}. Here a class specifies the rows to create. It is invisible to the update constraints. The constraints refer only to correctness.

Let $n_s$ count the core cells of class $s=0,1,B$. Put $R=10^4 H^3$ and define
\[
 M=n_0R,\quad C=M(n_1+n_B),\quad
 Q=\frac{M(n_1+B n_B)}{2H},\qquad M'=\frac{C+2Q}{n_0}.
\]
These are integers since $2H$ divides $R$, and $M,M'\ge R$. Use the following counts \emph{per core cell}.
\begin{center}\small
\begin{tabular}{@{}lrrrr@{}}
\toprule
Class & Both wrong & Spoil & Repair & Both correct\\
\midrule
$0$ & $0$ & $0$ & $M'$ & $3M'$\\
$1$ & $4M$ & $M$ & $0$ & $0$\\
$B$ & $0$ & $4M$ & $3M$ & $0$\\
\bottomrule
\end{tabular}
\end{center}
These rows contribute $-2Q$ to $t=-\Delta/h$. Add $Q$ spoils at each of $(X_0,Y_0)$ and $(X_H,Y_H)$, so $t=0$. Set
\[
                k=2C,\qquad \ell=2M n_B,\qquad b=2(C+2Q).
\]
As in the earlier construction, we may drop the two endpoints from a strictly winning strategy. Against fixes alone in the comparison with waiting, and against new errors alone in the comparison with submission, both endpoints earn at most zero.

We need a constant initial gain without affecting the endpoint tie. For each two successive \emph{present} timer boundaries $i<j$, add two spoils at $(X_j,Y_i)$ and one repair at each of $(X_i,Y_i)$ and $(X_j,Y_j)$. Their total contribution to $s^\top x$ is
\[
                         X_j-X_i+Y_j-Y_i .
\]
Summing over the gaps gives one on every interior lottery. Use $C+Q+1$ copies of this whole block. Each gap has length one or two.

For an interior lottery let $A_s$ denote the sum of exposures over the core cells of class $s$, counting each cell once. In the waiting comparison fix $2M$ double errors in each class-one cell and $2M$ spoils in each class-$B$ cell. In the submission comparison introduce $2M'$ errors per class-zero cell. Both attacks are feasible. The respective payoffs are
\[
                   1+z,\qquad 1-z,\qquad
 z=C+2Q-M(A_1+A_B)-M'A_0 .
\]
Thus the optimum is at most one. If a lottery wins, each payoff is strictly below two. Within class $1$ or $B$ shift $2M$ fixes from a cell of smallest exposure to one of largest exposure. Within class zero shift $2M'$ new errors in the opposite direction. The required copies exist by the table. Each shift must cost less than two. The exposure spread in each class is therefore below $1/R$. The entire rounding and support lower bound of \cref{app:threeprices} follows.

Conversely take the lottery there for any assignment of the vertex bits. In class $s$ the exposure is $1/2+s/(2H)$, hence $z=0$. All double errors have exposure $1/2+1/(2H)$. No spoil has exposure larger than that of the class-$B$ spoils, since every added gap is at most $2\le B$. No correct review has exposure below $1/2$. Both specified attacks are therefore optimal. This realizes one with support exactly $2H$ minus the reward. The same independent-set threshold as before proves the gap.

Finally apply the calibration procedure in \cref{app:hardcal} with one change. Put added double errors at timer rank zero and added unchanged correct rows at the \emph{maximum} timer rank. On the displayed lotteries the former have exposure at most $1/2$ and the latter at least $1/2$. Neither attack improves. Padding rank zero with double errors at the origin is still valid. The earlier upper attacks can ignore all added rows, and the expanded table is polynomial in the grid size.
\end{proof}
\subsection{What knowing the net change buys}\label{app:window}

The two charges in \cref{eq:signed} rely on downward closure. A promise that a reviewer does at least as well after replacement need not preserve that property. The following result allows such information. It also covers a bound on the total number of answers that change correctness in either direction.

\begin{theorem}[Only the extreme attainable net changes matter]\label[theorem]{th:window}
Allow integer intervals for $|H|,|J|,|H|+|J|$ and $|H\cap D|$, with $D\subseteq E$. Within these restrictions allow any specified set of net changes $g=|H|-|J|$. Assume feasibility and write $g_-,g_+$ for the least and greatest attainable net changes. Removing all intermediate net changes preserves the guarantee of \emph{every} lottery, on any menu.

When the group restriction on $D$ is absent and the same endpoint is weakly better throughout, two lists admit the preprocessing bound in \cref{th:boundary}, part 2, with a uniform optimum at every support limit. This includes every known net change and every pair of prescribed counts $|H|,|J|$.
\end{theorem}

\begin{proof}
Write $L=H\cup(R\setminus J)$ for the final set of correct timely reviews and $m_g=|R|+g$. Put $a(L)=\sum_{i\in L}a_i$ and $\widetilde{s}^\top x=s^\top x+a(R)$. For a given placement the payoff is
\[
          \widetilde{s}^\top x-a(L)-(t-g)_+,\qquad |L|=m_g.
\]
Let $F_g$ maximize $a(L)$ at net change $g$. For each feasible $g<g'$ we will show that every feasible $L$ at $g$ extends to a feasible superset at $g'$ and every feasible set at $g'$ contains a feasible subset at $g$.

Intersect the fix interval with the possible cardinalities under the group bound. For a group interval $[\ell_0,\ell_1]\subseteq[0,|D|]$ these cardinalities are $[\ell_0,\ell_1+|E\setminus D|]$. Write $[k_0,k_1]$ for the resulting interval, and $[b_0,b_1]$, $[w_0,w_1]$ for those on $|J|$ and $|H|+|J|$, truncating to physical ranges. At net change $g$ the allowed fix counts form the integer interval
\[
 \left[
 \max\{k_0,b_0+g,\lceil(w_0+g)/2\rceil\},
 \ \min\{k_1,b_1+g,\lfloor(w_1+g)/2\rfloor\}
 \right]=[l_g,u_g].
\]
Both endpoints are nondecreasing with increments at most one. From a feasible fix count at $g$, project to the nearest count in the interval at $g'$. The count increases by between zero and $g'-g$, so the number of new mistakes does not increase. Add the required fixes within the group bound and remove the requisite mistakes. This is always possible since a fix set can grow up to the upper feasible size by filling outside the group and up to its cap inside. The reverse operation works by removing fixes down to the lower feasible size and adding mistakes. This proves the claim.

Since $0\le a_i\le1$, we have $0\le F_{g'}-F_g\le g'-g$. Waiting thus charges the most at $g_+$ and submission at $g_-$. The guarantee equals
\begin{equation}\label{eq:gaps}
         \widetilde{s}^\top x-\max\{F_{g_+},\ t-g_-+F_{g_-}\}.
\end{equation}
At a prescribed $g$, the possible final sets can also be described by their cardinality $m_g$, the interval on $|L\cap E|$ and the group interval on $|L\cap D|$. These are nested flow constraints, with integral lower and upper capacities. Consequently each charge can be dualized in a polynomial-size linear program on any fixed menu.

When $t\le g_-$ or $t\ge g_+$, just one extreme suffices in \cref{eq:gaps}. Without the group restriction, write $H^C_{m,u}$ for \cref{eq:hinge-new} on $E\cup R$ with total cap $m$ and group cap $u$ on $C$. Then
\begin{equation}\label{eq:disjoint}
         F_g=\min\{H^E_{m_g,u_g}(\boldsymbol a),
                         H^R_{m_g,m_g-l_g}(\boldsymbol a)\}.
\end{equation}
Both charges can fill $m_g$ places by nonnegativity and feasibility. At fixed size, the best sum with $j$ fixes is the sum of the $j$ largest entries in $E$ and the $m_g-j$ largest in $R$. Its successive differences are nonincreasing. Maximizing this concave sequence with each one-sided restriction separately and taking the smaller maximum is exact on their nonempty intersection. This proves \cref{eq:disjoint}. Subtracting that minimum and optimizing takes the larger of two optima. Apply \cref{eq:curve-new} twice with scores $\widetilde{s}$ and the respective groups. Both passes are independent of the count bounds. A constant benchmark adjustment does not affect their optimizers.
\end{proof}

\paragraph{Two specializations.}
With upper bounds $k,\ell,b$ on fixes, fixes of spoils and new errors, impose $g\ge0$. In the waiting comparison only fixes are needed. For submission we may remove surplus fixes until the two counts agree. Thus the amount subtracted from $s^\top x$ is
\begin{equation}\label{eq:nondegrade}
 \max\left\{H_{k,\ell}(a_E),\
 t+\max_{0\le z\le\min(k,b)}
          \big[H_{z,\ell}(a_E)-B_z(a_R)\big]\right\},
\end{equation}
where $B_z$ sums the smallest $z$ entries. Use only feasible sizes $z$ and truncate the group cap to $z$ if larger. When $t\le0$ the first term always suffices. With \emph{exactly} $k$ fixes and $b$ new errors and the same upper bound $\ell$, the payoff instead equals
\begin{equation}\label{eq:given}
         s^\top x-H_{k,\ell}(a_E)+B_b(a_R)-(t-k+b)_+ .
\end{equation}
If the number of fixes inside $D$ is also prescribed, replace the top sum by $H_\ell(a_D)+H_{k-\ell}(a_{E\setminus D})$. The examples of \cref{th:moves} show that the fast calculation in \cref{th:window} can return a long support for just a few changes.

\subsection{Even when every replacement improves the reviewer}\label{app:knownhard}

\begin{theorem}[Prescribed totals and a spoil restriction]\label[theorem]{th:knownhard}
The hardness and membership claims of \cref{th:signedhard} hold also with \emph{exactly} $k$ fixes and $b$ new errors, $k-b=2$. The number $\ell$ of fixes on correct drafts may be an upper bound or an equality.
\end{theorem}
\begin{proof}
Membership follows from the flow description above. Use the grid of \cref{app:threeprices} and its notation. Let $R_0=10^4H^3$, $M=n_0R_0$, $k=M(n_1+n_B)$, $\ell=Mn_B$, and $b=k-2$. Distribute $b$ as integer counts $m_i\ge R_0$ over the $n_0$ class-zero cells, possible since $n_1+n_B\ge2$. Place the following counts in each core cell.
\begin{center}\small
\begin{tabular}{@{}lrrrr@{}}
\toprule
Class & Both wrong & Spoil & Repair & Both correct\\
\midrule
$0$ (cell $i$) & $0$ & $0$ & $m_i$ & $m_i$\\
$1$ & $2M$ & $M$ & $0$ & $0$\\
$B$ & $0$ & $2M$ & $M$ & $0$\\
\bottomrule
\end{tabular}
\end{center}
The initial submission advantage is two. Add a repair at each of $(X_0,Y_0),(X_H,Y_H)$ to tie the endpoints. Add two copies of the telescoping block in \cref{app:signedhard}. For an interior lottery these modifications together increase $s^\top x$ by one. Waiting now beats submission after every allowed replacement, so neither endpoint helps a win.

Fix $M$ double errors at each class-one cell and $M$ spoils at each class-$B$ cell. Break $m_i$ correct reviews at each class-zero cell. In \cref{eq:given} the resulting changes cancel the contributions of the entire core to the initial score. Thus the payoff is exactly one for every interior lottery against this particular placement. Shifting $M$ fixes within either class from one cell to another preserves even the exact spoil count. The same holds for shifting $R_0$ new errors between class-zero cells, using the correct reviews on both right and wrong drafts. A positive guarantee forces exposure spread below $1/R_0$ in each class. The rounding argument of \cref{app:threeprices} applies unchanged.

On the bit lotteries all class-zero exposures are $1/2$, the smallest among correct reviews. All double errors have class-one exposure, and the largest spoil exposure is that of class $B$. The given placement is therefore optimal in either interpretation of $\ell$. The calibration padding in \cref{app:signedhard} preserves these comparisons. The value is one on the bit lotteries. The same support threshold proves the claim.
\end{proof}
\section{Verifying the support curves}\label{app:group-check}

\paragraph{Two computations of the same curve.}
For each eligible panel we collapse ties and remove dominated rules as in \cref{sec:levels}. We use $m=3$ throughout the audit. A late review contributes to $s$ but never enters the editable cells. The main and supplementary analyses are kept separate. There are 48 timely and 44 full eligible main panels. The corresponding supplementary counts are 51 and 49. The model calls, timing measurements and grades are those described in \cref{app:focuseddata}. No new calls were made for this analysis.

For one ordering of the colors, a shape $(a,p,q)$ requires $a+p$ timers and $a+q$ gates. Write $w_i$ for cell multiplicity and $d_i$ for the group flag. Relax a selection vector $x$ to the unit box with these two sums. The path intercept in ticks is bounded above by
\begin{equation}\label{eq:shape-dual}
 \sum_i(a+d_i)y_i+
 \operatorname{Top}_{a+p}\big((ms-Ay)_T\big)+
 \operatorname{Top}_{a+q}\big((ms-Ay)_G\big),
 \qquad 0\le y_i\le mw_i .
\end{equation}
Here $\operatorname{Top}_j$ sums exactly $j$ largest entries, including negative ones if needed. Each hinge times $mw_i$ dominates its argument times $y_i$. Maximizing the remaining linear form proves the bound. A binary selection supplies a lower bound.

The relaxation is exact. In the potentials of \cref{lem:path-form}, fix $X_0=0$, $X_{K_1}=a+p$, $Y_0=a$ and $Y_{K_2}=-q$. The bounds on increments are differences of potentials, and each hinge introduces a difference inequality with one separate excess variable. The constraint matrix is a transpose of a directed incidence matrix with columns removed for fixed potentials, augmented by unit columns and bound rows. It is totally unimodular. Integer right sides therefore admit integral optimizers. This also implies that $B_{apq}$ is discretely concave in $a$ for fixed flags. Indeed convex combinations of feasible solutions at adjacent shapes are feasible at their interpolated boundary values, and the relaxed objective is concave.

An independent LP computation proposed binary selections and integer $y$ vectors for 22,536 shapes on the $192\times3$ panel and grouping combinations. Integer evaluation gave equality in every case. After combining identical slopes and adding the pooled lines, all 18,741 coefficients agreed with the path recursion. A direct integer scan of all 75,413,958 panel, grouping and budget combinations agreed with the faster envelope calculation on the joint counts of pooled support, new support, minimum winning support and minimum support to improve the pooled value. Only the latter two counts use zero to mean that the target cannot be exceeded.

\paragraph{The six-rule certificate.}
Index each list from zero after keeping strict records scanned from its patient end, including waiting. For the jointly timely table of \cref{fig:observed}, the timer indices are $3,14,68$ with scores $66,55,1$ and the gate indices $4,11,65$ with scores $78,71,17$, all in correction units. The numbers of errors discarded by exactly $0,\ldots,6$ of these rules are
\[
\begin{array}{c|rrrrrrr}
 &0&1&2&3&4&5&6\\\hline
 D&286&43&134&23&7&2&0\\
 U&736&88&230&18&8&0&0
\end{array}
\]
The six scores sum to 288. Charging the 20 largest group counts costs 71, and the 91 largest outside counts cost 216. This allocation maximizes the charge, since the last counted group entry is three and the next outside entry is two. Equal mixing leaves $(288-287)/6$. The accompanying certificate assigns correction marginals with denominator six to 84 cells, including a total of 20 units on the group and 111 overall. Every individual rule earns at most $1/6$ against these marginals. This gives the reverse inequality. On this all-timely table a strictly positive uniform lottery of size $d$ earns at least $1/d$ against integer updates. By \cref{lem:path-form} no win is possible below six.

The same certificate format verifies a five-rule win on the repeated jointly timely \model{Qwen2.5-1.5B} to \model{Qwen2.5-3B} pair at $(10,4)$. With the duration grouping on the original matched jointly timely \model{SmolLM3-3B} to \model{Qwen3-4B} pair, $(3,1)$ gives $1/3$ of a correction and needs three rules. All three examples use historical grades.

\paragraph{Locating an informative group cap.}
When $\tau=0$, define
\[
 \Lambda(k)=\max_{a,p,q}\{B_{apq}-ka-(2a+p+q)P(k)\},
\]
where $P(k)$ is the pooled optimum in correction units. By \cref{eq:curve-new} a cap raises the value precisely when $\ell<\Lambda(k)$. For a given observed set with $k_0$ fixes and $\ell_0$ fixed spoils, some pair of weakly larger budgets can raise the pooled value at its own total cap if and only if $\ell_0<\max_{k_0\le k\le |E|}\Lambda(k)$, with integer $k$. On an interval where $P(k)$ is affine, $\Lambda$ is convex. Thus testing the range endpoints and the integers on either side of the line intersections in \cref{eq:pool-lines} suffices.

This exploratory check distinguishes the budgets exactly equal to observed counts from other budgets containing those fixes. In the 424 comparisons starting with waiting weakly ahead, 23 admit a value increase at some such looser total cap. Taking the maximum observed number of fixes and maximum number of fixed spoils separately over the available alternatives on each panel gives a different result. None of the 92 eligible panels allows a gain for a pair of budgets covering all those observed fix sets. This is a statement about the favorable part of the changes only.

\subsection{Gate resolution and interpolation}\label{app:precision}

Rounding in \cref{tab:precision} uses the exact binary score with midpoint ties rounded up. The three rounded menus are each subsets of the original. They need not be subsets of one another. In each isotonic fit, give equal raw scores a common value and use their multiplicity as weight. Pool neighboring blocks whose means fail to increase, assigning the combined empirical fraction to the merged block. This is the usual isotonic least squares solution \citep{levels}. For the fit on calibration questions extend the two outermost values constantly beyond the training range. We also reconstructed the pilot fits by repeatedly taking the longest initial block having the smallest possible average. Independent cell and bound checks as in \cref{eq:shape-dual} cover 10,172 shapes across these five changes of menu. A separate integer scan checked all 76,533,000 paired comparisons.

\paragraph{Bounding all monotone extensions.}
Call a row relevant if its score can change with the gate either initially or after some correction. We can safely discard timely rows on which both answers are correct for this calculation. For each remaining distinct confidence, form the interval of possible fitted values between the neighboring calibration observations, using zero and one at unobserved ends. At a training score use its fitted value. All intervals refer to extensions into $[0,1]$ that agree at every observed training score.

Construct two ordered lists on these evaluation levels. The inner list permits a cut between successive levels only when the left upper bound is strictly smaller than the right lower bound. Every extension implements each such cut. The outer list allows every cut except between adjacent levels forced to the same single value. This contains the menu of every extension. Equal raw scores always stay together. Both lists retain the two endpoints. Their optimal values bound those for any extension at every support budget. The two unrestricted values coincide in 12,627,449 of the 15,306,600 comparisons. In 2,555 the inner optimum exceeds the outer optimum at size two, certifying a need for more than two rules for every extension. This condition is sufficient. The two menus have separate certificates for another 2,863 shapes.

\paragraph{The seven-rule example.}
Of the 2,048 calibration drafts of \model{SmolLM3-3B}, 1,973 were timely. The fit pooled 1,971 distinct calibration scores into 22 values. In the example of \cref{sec:precision} there are 1,593 distinct relevant evaluation scores. The inner and outer lists have 15 and 32 distinct effective score levels. In both lists the value at size six is zero and the unrestricted value is $1/7$ of a correction, first achieved at size seven.

For a direct check on the step extension, use the same indexing as for the six-rule certificate. The selected timers $4,35,70$ and gates $0,3,6,10$ have scores $90,59,24$ and $128,114,72,44$ in corrections. The scores sum to 531. The 54 largest spoil counts sum to 245 and the 75 largest other counts to 285. The last selected spoil has count four and the next outsider has count three. Thus equal mixing gives $(531-245-285)/7$. The upper certificate assigns corrections with denominator seven on 102 cells, using 129 corrections in all and 54 in the group. The values and budget counts concern the original reviewer on fixed calls. The comparison uses no observations of a later reviewer to fit the confidence map.

\subsection{Exact bounds over every original optimizer}\label{app:range}

Use all original timer and confidence cutoffs for the comparisons in \cref{tab:placements}. Take the timely draft rows selected by the old panel, including old late reviews in the full scope. A fixed-time replacement uses the alternate answer on timely reviews, leaving the service clock unchanged. For the second replay use the alternate delay and recompute whether the reply is timely. Recompute the wait score and the better endpoint in each replay. The alternative measurements come from separate model calls.

An original timer class is an interval closed at its lower end, starting at zero for the first class. The last class extends to infinity. Split these intervals at all new return or expiration times using the convention of \cref{sec:setup}. For each original class retain its minimum and maximum realized payoff on the replacement. This includes changes before the first old event. At fixed times both extrema agree, and confidence classes never split. All choices of a representative within one old class give identical old constraints. Thus for either direction of optimization we can use the appropriate extremum for each old class. Randomizing within the class cannot improve that bound.

\paragraph{A certificate for the range.}
Use correction units. Fix the one-sided optimum $v$ and put $t=-\Delta/h$. A lottery belongs to the optimal set precisely when
\[
 s^\top x-H_{k,\ell}(A^\top x)\ge v,
 \qquad s^\top x-t\ge v .
\]
Let $g$ be the upper payoff vector just constructed, or the negative of the lower one. For any nonnegative multipliers $\rho,\sigma$ and any vector $y$ with $0\le y_i\le\rho$, $\sum_i y_i\le\rho k$ and $\sum_{i\in D} y_i\le \rho\ell$, an upper bound on $g^\top x$ is
\begin{equation}\label{eq:rangebound}
 \max_j\{g_j+(\rho+\sigma)s_j-(Ay)_j\}
                  -\sigma t-(\rho+\sigma)v .
\end{equation}
Indeed $x^\top Ay\le \rho H_{k,\ell}(A^\top x)$, including when $\rho=0$. Add the two weighted slacks, then maximize over the simplex. For each endpoint of the two replay ranges in each of the 317 comparisons, an optimizer satisfying both old inequalities matched this bound in rational arithmetic. These 1,268 checks cover the old optimization ties. At fixed times the two extrema differed in 185 cases, yet only three had a strict win at one extremum and no win at the other.

\paragraph{Certificates for two directions.}
Let $B$ denote the discard matrix for the initially correct reviews and let $y,z$ be fractional attacks on errors and correct reviews respectively. For $\lambda\in[0,1]$ scale the feasible correction polytope by $\lambda$ and the new-error polytope by $1-\lambda$. The resulting upper bound is
\[
 \max_j\{s_j-(Ay)_j+(Bz)_j\}
                -(1-\lambda)t-\sum_i z_i .
\]
It averages the two endpoint comparisons in \cref{eq:signed}. The one-sided check uses $b=0$. A lottery with its two worst charges supplies the lower bound. On all 864 comparisons, for pooled and group budgets, we checked equality using exact fractions. In the one-sided cases with $\Delta\ge0$ we can instead read the optimum from the certified curves.

\paragraph{What the public data check.}
For the budget sweeps the released rank cells suffice for both the path recursion and \cref{eq:shape-dual}. For the reviewer changes we keep the union of the rules used by the recorded certificates on each table, with counts of cells after projection onto that union. The files also record the maxima of the upper expressions on the two original lists. The public checks reproduce the guarantees on the projected menus, compare them to those maxima and recompute the tables. Verification of the maxima on omitted rules and reconstruction of the projected cells and the alternative timings require the underlying records. No question text, individual clock or player record is in the release.

\paragraph{Certificates with additional count information.}
For the nondecreasing case in \cref{eq:nondegrade}, mix the attack on waiting with a paired attack on submission. Scale a feasible vector $y_0$ of fixes by a mixture weight $\lambda$. Let $y_1,z$ be vectors of fixes and new errors for the paired attack, scaled by $1-\lambda$. In addition to their scaled caps they have the same total mass. The resulting upper bound is
\[
       \max_j\{s_j-(A(y_0+y_1))_j+(Bz)_j\}-(1-\lambda)t .
\]
The equal totals cancel the change in benchmark. For prescribed counts use any feasible marginal attack $(y,z)$ of total masses $k,b$ obeying the stated upper bound or equality on spoils. The bound is
\[
       \max_j\{s_j-(Ay)_j+(Bz)_j\}-(t-k+b)_+ .
\]
Feasibility follows from the flow description in \cref{th:window}. We checked 1,954 pairs of primal and upper certificates. These cover both versions of prescribed counts on all 864 comparisons and 226 nondecreasing cases. The remaining nondecreasing values follow by equality of the enclosing upper-bound games or by $t\le0$ in \cref{eq:nondegrade}.

The lower checks in \cref{sec:extreme} use six counts per rule, splitting both the timely right and timely wrong reviews and the late reviews by draft correctness. The counts specify the rows on which that rule would use the draft. Their complements give the other rows. This checks both expressions in \cref{eq:simple} without needing to know any individual confidence or elapsed time. A lower bound matching the upper certificate for the most restrictive family proves optimality throughout the intervening families. For each of the 63 two-sided wins we also supply counts for a single winning rule.

\subsection{Transfer protocol and sensitivity to ties}\label{app:transfer}

The original and alternative reviewers in \cref{sec:transfer} use the original service clock during calibration. The two-sided objective allows all changes within the three measured upper bounds. The distribution selected in each unrestricted fit was the first one returned with a verified optimality certificate. A calibration tie between endpoints selects submission. For pure rules we break ties in the order submission, waiting, interior timers in increasing order, then interior confidence thresholds in increasing order. The primary timer representative is the lower endpoint of a calibration interval. For a gate we take the smallest confidence among drafts to be submitted immediately. Submission and waiting use the literal endpoints. Every lottery probability and cutoff is carried to evaluation unchanged. Only the pilot policies and the two-sided methods use calibration answers from the alternative.

\paragraph{What is reevaluated.}
The first two columns of outcomes in \cref{tab:transfer} recompute gains over the better endpoint under each stated service clock. The worst placement column uses \cref{eq:signed} with the spoil cap, applying the frozen rule or lottery to the original evaluation calls. The evaluation counts delimit its attack family. The new placement is never used to select a training rule. The pilot endpoint is a maximizer among the two evaluation endpoints at the original clocks in 208 of 210 triples with historical grades, compared with 141 for the old choice. At alternative clocks these counts are 202 and 147. Replacing each interior cutoff by the midpoint of the two adjacent calibration levels changes the historical mean unrestricted-minus-pure difference to $-40.87$ on recorded replacements at fixed times, $-40.33$ at alternative times, and $+19.14$ on the worst placement.

\paragraph{All ways of breaking ties.}
For each evaluation condition, pass through the merged calibration and evaluation levels of each list. Move all equal levels together, respecting the equality conventions. Record the smallest and largest evaluation gains attained in each calibration class. This works for both timers and gates. A pure calibration maximizer can use the corresponding extremum on each class, and taking extrema over all maximizing classes gives the pure range.

For unrestricted optimizers, use $g$ equal to the upper evaluation gains, or the negatives of the lower gains, as in \cref{eq:rangebound}. Let $v$ be the optimal two-sided calibration value. Here $s,A,B,t$ refer to calibration. For nonnegative $\rho,\sigma$, scale a feasible fix attack $y$ by $\rho$ and a feasible new-error attack $z$ by $\sigma$. Adding the two weighted slacks gives the upper bound
\[
  \max_j\{g_j+(\rho+\sigma)s_j-(Ay)_j+(Bz)_j\}
          -\sigma t-\sum_i z_i-(\rho+\sigma)v .
\]
The charges have the favorable signs because these marginal attacks cannot be worse for the policy than its worst attacks. The checks use both timing conventions and both evaluation grades. As with the other ranges, extrema can use the evaluation answers and clocks to resolve calibration ties. This gives sensitivity bounds, never a procedure for choosing a deployed rule.

\begin{table}[t]
\centering\small
\caption{Extrema of the mean point difference, unrestricted minus pure, over all calibration ties including literal cutoffs. The first four rows use the recorded replacements. The last two use worst placements at the original clocks. Better and worse count triples on which the indicated strict sign holds for every tie choice.}\label{tab:ties}
\begin{tabular}{@{}llrrrrrr@{}}
\toprule
&&\multicolumn{2}{c}{All 210}&\multicolumn{2}{c}{119 strict gains}&\multicolumn{2}{c}{All 210}\\
\cmidrule(lr){3-4}\cmidrule(lr){5-6}\cmidrule(l){7-8}
Grades & Evaluation & Low & High & Low & High & Better & Worse\\
\midrule
Aliases & Original & $-43.19$ & $-38.54$ & $-74.36$ & $-69.86$ & 15 & 85\\
9B & Original & $-43.94$ & $-37.96$ & $-74.71$ & $-69.83$ & 20 & 83\\
Aliases & Alternative & $-93.05$ & $11.33$ & $-74.32$ & $-69.89$ & 14 & 83\\
9B & Alternative & $-100.12$ & $18.69$ & $-74.32$ & $-69.39$ & 20 & 83\\
\midrule
Aliases & Worst & $16.46$ & $22.31$ & $31.70$ & $36.71$ & 67 & 36\\
9B & Worst & $6.49$ & $12.65$ & $14.15$ & $19.63$ & 59 & 49\\
\bottomrule
\end{tabular}
\end{table}

For each triple, the most favorable difference subtracts the lowest pure score from the highest unrestricted score. For the least favorable one reverse the extrema. Separate triples have separate optimizations, so both averages are attainable. In the 119 cases where relaxing the support constraint strictly improves the calibration guarantee, the two sets of optimizers are disjoint. On the remaining triples, a pure optimizer also maximizes the unrestricted guarantee. Breaking ties differently in the two procedures can then matter greatly, particularly when the clock changes. The first four rows of \cref{tab:ties} concern recorded replacements. Worst placements need a separate argument because the policy's guarantee is concave in its probabilities.

All 1,680 extrema for unrestricted policies were checked against the full calibration menus in exact arithmetic. We also reconstructed the 210 calibration selections and checked 20,160 evaluation scores by direct replay, covering eight policies, two grading schemes, two cutoff conventions and three outcomes. Public verification uses projected aggregate tables as described in \cref{app:range}.

\paragraph{Worst placements over all calibration ties.}
Consider first the unrestricted lottery. Keep only calibration rules attaining the maximum in the two-direction upper certificate. Any optimal policy gives them total mass one, since any other rule would strictly lower this upper bound. Keep both labels for a behavior represented on both lists. Start with the simplex on these actions. At any vertex with calibration guarantee below $v$, intersect with the half-space requiring gain at least $v$ against a witnessing attack and endpoint. Update the vertex list by retaining feasible vertices and intersecting crossing edges with the new boundary \citep{ddmethod}. All cuts preserve the optimal set. There are finitely many attacks. When no vertex violates an inequality the current polytope consists exactly of the calibration optima.

For a vertex, choose a single evaluation representative in the interval of each positively weighted calibration action. Call the resulting distribution a lift. All compatible evaluation distributions are the convex hull of these lifts. Indeed decompose the calibration distribution into vertices. At each vertex, independently draw a representative for each used action from its conditional distribution under the given policy. Averaging recovers the original policy on the evaluation table. Conversely any convex combination of lifts remains optimal on calibration.

The minimum of the evaluation guarantee therefore occurs at a lift. For the maximum we solved the finite game on lifts, adding worst attacks until a mixture of lifts and a mixture of attacks gave the same bound. This last maximization matters. In two of 420 evaluations the best mixture of lifts beat every individual lift. Pure calibration optima are checked separately by scanning representatives of every optimal pure rule. All checks use rational arithmetic. Across the 210 calibration problems we found 1,091 vertices and 6,428 lifts counted with multiplicity. As a cross-check, linear evaluation on the vertices with the appropriate representatives also reproduced all 3,360 recorded-score extrema for both policy classes. With historical grades at the original clocks, all tie choices improved the worst placement score but hurt the recorded score in 53 triples. With 9B grades this count was 39.
\subsection{Independent finite checks}\label{app:checks}

We used finite checks to look for mistakes in the arguments and implementations. The proofs of the new support and complexity results do not assume that the tests are representative. The older fixed-penalty result in \cref{th:literal} uses the separate exact calculations in \cref{app:finite}.

\paragraph{Direct strategic games.}
For small synthetic tables we generated every allowed placement of changes, including simultaneous fixes and losses of correct reviews in the two-sided case. We enumerated supports. At a vertex with $j$ positive weights, $j$ independent tight payoff rows together with normalization determine the weights and the value. We used signed minors of the row differences to find candidate weights and evaluated them against every attack. This calculation checked 10,617 support limits across 1,200 seeded cases for each of the one-comparison, two-comparison and two-direction algorithms. The tests allow arbitrary integer ticks and include ties, one empty list, and budgets at or beyond available counts.

A separate numerical comparison solved the direct restricted games by linear programming. The three runs used 37,962, 55,877 and 63,393 programs, respectively, in addition to direct singleton comparisons. They agreed with exact evaluation of the proposed policies within $10^{-8}$ in the tested units. The two-comparison run included 104 cases returning unequal positive weights. For the three additional count assumptions, 3,600 linear programs on 1,200 seeded tables returned rationally verified solutions agreeing with enumeration. The reference code also constructs the curves of the original binary examples with support changes from four to six, seven and eight.

For prescribed numbers of fixes and new errors we checked 6,999 support limits on 2,000 further tables. We also enumerated all 129,370 choices of group sizes and count intervals on zero to five rows, up to relabeling the three classes. Among 69,086 feasible cases, 13,974 admitted three or more net changes. We directly tested both inclusion directions in \cref{th:window} for 77,485 pairs of attainable changes. Across 3,000 seeded tables a further 12,348 support limits agreed with direct attack and support enumeration for a known net change or a common better endpoint. The two constructions in \cref{th:moves} were checked at each $d$ from 3 to 36. For \cref{th:exchange} we tested every assignment of absent, right and wrong to the prefix cells for list lengths $(0,3),(1,2),(2,2)$ that used both labels. Direct enumeration matched the predicted winning support and value in all 19,312 cases. We checked calibrated constructions at every $d$ through 256.

We also checked 542 examples with separated reports and 246 sets of reports at positive tolerances. For \cref{th:merge} we reconstructed the level counts and computed both optima for 200 combinations of budget, padding size, menu and update family.

\paragraph{Loss formula.}
We enumerated 338,250 balanced weight profiles with maximum budget $K=100$, evaluating each permitted subbundle size directly. Taking maxima over profiles gave the same rational losses as \cref{prop:sixloss,cor:parity} for all 656,700 triples $2\le K\le100$, $1\le L<K$, $2\le r<2K$. The checks on smaller budgets also reconstruct games from the profiles and compare the dynamic program with the claimed loss. The one-exclusion check builds 99 attaining games, covering every limit from two through 34 at three budgets each. With submission ahead, 378 examples for \cref{th:exacttotal}, 252 supplementary examples with an extra timer and 126 examples for \cref{th:bothmean} passed direct payoff checks. Eighteen small cases also passed comparisons with the full two-comparison recursion. The all-timely version of \cref{app:sharp} has values $-4,37/12,41/12,7/2$ at limits one through four, by the same exact recursion. An independent enumeration of overlapping paths at $4\le r\le12$ checked the rank and separation arguments in \cref{app:sharp-total} on 2,274 ordered path pairs, including 3,732 moves of internal potentials. This test concerns the geometry of the paths. The inequalities involving dual weights require the proof.

\paragraph{Hardness examples.}
The tests check the reward identities, exposure equalities and explicit attacks on small grids and exact-one systems. On 226 grids the least support in a numerical relaxation of the within-class spread constraints equaled the support obtained by optimizing over the bits. On 52 grids we checked the two-direction payoffs for all 1,160 bit assignments with and without calibration. For the 43 smaller grids we also compared with a mixed-integer model using the actual two directions of attack, allowing a zero guarantee on the interior menu and using reduced multiplicities for numerical conditioning. Both calibration settings gave the predicted supports. The prescribed-count construction gave the same supports in 172 further comparisons on the 43 grids, using both calibration choices and both interpretations of the spoil count. These numerical comparisons are diagnostics. The gap proofs use the stated amplification factors and no floating-point comparisons.
\clearpage
\section{A sharp spacing threshold for calibrated rules}\label{app:packing}

A small error in calibration can permit many distinct reported scores at the same empirical frequency. Even when we know exactly how many, we may miscount the rules that fit on the score scale. The admissible intervals around \emph{different} frequencies can overlap. We show how to account for this effect and identify its onset as the tolerance goes to zero.

We use $M_r(\epsilon,\sigma)$ from \cref{app:resolution}. Write $M_r^+(\epsilon,\sigma)$ for its restriction to $\Delta\ge0$. In this appendix all gains are in correction units. Spacing and tolerance both refer to the reported confidence in the draft. We still allow every timer, every gate and both endpoints. There is one excluded update.

\subsection{What has to fit on the score scale?}

For $m\ge0$ write $P_m=P_m(\epsilon,\sigma)$ for the smallest possible sum of denominators in the following problem. Choose $m$ reports $x_i$ in $[0,1]$ in strictly increasing order, with successive gaps at least $\sigma$. Each must be within $\epsilon$ of an assigned reduced fraction $p_i/d_i$ in $(0,1)$. Minimize $\sum_i d_i$, allowing repeated fractions. Let $P_0=0$ and assign cost $+\infty$ to infeasibility. The requirement of an \emph{interior} fraction matters. In a gate interval that contains both right and wrong drafts, a homogeneous group by itself cannot account for every row.

\begin{theorem}[From scores to loss]\label[theorem]{th:packing}
Fix $0<\rho_0<2$. For $a=\lfloor(r+1)/2\rfloor$, uniformly over $\epsilon\ge0$ and $0\le\sigma\le\rho_0/r$, we have
\begin{align}
 M_r(\epsilon,\sigma)&=\frac{1+O_{\rho_0}(r^{-1/2})}{r(P_a+r/4)},&
 M_r^+(\epsilon,\sigma)&=\frac{1+O_{\rho_0}(r^{-1/2})}{r(P_a+r/2)} .
 \label{eq:packed-mean}
\end{align}
Both lower bounds use only timely reviews. If $\liminf r\sigma>2$, both losses vanish eventually.
\end{theorem}

To isolate the effect of overlap, count the reports that can use any one fraction. For $\sigma>0$ their number is at most
\[
 B=1+\lfloor2\epsilon/\sigma\rfloor.
\]
For $\sigma=0$ set $B=1$ if $\epsilon=0$ and $B=a$ otherwise. Let $C_B(m)$ be the sum of the $m$ cheapest denominators with $B$ copies of each interior reduced fraction, ignoring spacing between copies of different fractions. With $Q$ as in \cref{cor:calibrated-loss}, $j=\lfloor m/B\rfloor$ and $v=m-Bj$, this gives
\[
 P_m\ge C_B(m)=B Q(j)+v\bigl(Q(j+1)-Q(j)\bigr).
\]

\begin{theorem}[Onset of the cost of spacing]\label[theorem]{th:onset}
Suppose $r\sigma\to\rho\in(0,2)$ and $\epsilon\to0$. Put $L=\sqrt{r/B}$, $c_0=\pi/(3\sqrt6)$ and $\rho_* = 6/\pi^2$. Then $P_a=\Theta_\rho(rL)$ and $C_B(a)\sim c_0 rL$.
\begin{enumerate}
\item If $\rho<\rho_*$, then $P_a=C_B(a)$ eventually.
\item If $\rho=\rho_*$, then $P_a/(rL)\to c_0$.
\item If $\rho>\rho_*$, then $\liminf P_a/(rL)>c_0$.
\end{enumerate}
Thus at and below the threshold both $r^2 L M_r$ and $r^2 L M_r^+$ tend to $3\sqrt6/\pi$. Above it both have strictly smaller limit superior. These assertions include exact calibration and allow $B$ to vary with $r$.
\end{theorem}

\begin{figure}[t]
\centering
\includegraphics[width=\linewidth]{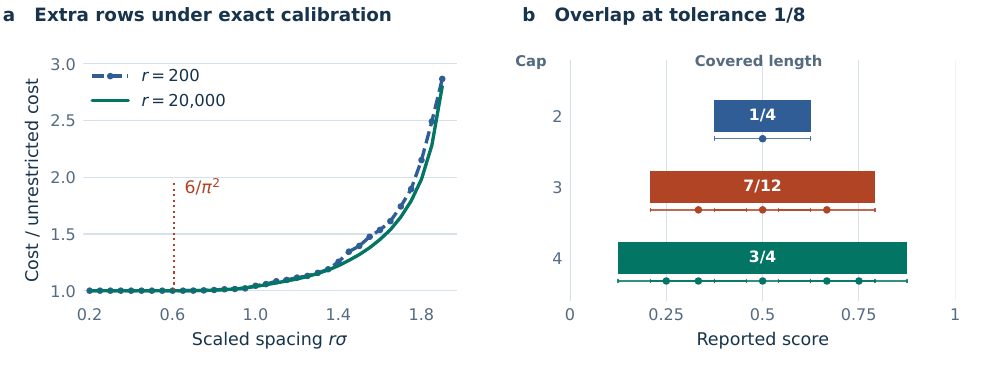}
\caption{The cost of assigning separated confidence scores. (a) $P_a/C_1(a)$ with zero tolerance and $\sigma$ varying in increments of $0.05/r$. The dotted line marks the asymptotic threshold. (b) With tolerance $1/8$, each interior fraction up to a given denominator cap allows an interval. The dots mark these fractions, the ticks mark interval endpoints and the bars show the length of the union.}
\label{fig:spacing}
\end{figure}

\paragraph{A finite example of overlap.}
Take $r=36m$, $\epsilon=1/8$ and $\sigma=3/(2r)$, with integer $m\ge1$. Then $a=18m$ and $B=6m+1$. Counting copies alone gives $C_B(a)=48m-1$. At most $6m+1$ reports can use denominator two. The reports using denominators at most three lie in $[5/24,19/24]$, which has room for at most $14m+1$. Thus
\[
 P_a\ \ge\ 2a+(a-6m-1)+(a-14m-1)=52m-2 .
\]
These bounds hold with equality on the lattice $1/8+i/(24m)$ for $0\le i<18m$, assigning each report the cheapest admissible fraction. The remaining reports use denominator four (\cref{fig:spacing}). The rank-zero frequency below is at most $1/(9m+3)$, leaving the required gap before $1/8$. The constructions use $61m+1$ or $70m+1$ rows and lose $1/(36m+1)$ in total. For the two mean losses the limiting constants after multiplication by $r^2$ are $36/61$ and $18/35$.

\subsection{The weight of the waiting comparison}\label{sec:dual-weight}

A loss in total points bounds the loss per request only after we count how many requests a difficult instance requires. With either initial leader, a single dual probability will enter both bounds.

Let $A=W-W_r>0$ with $r\ge6$. The pooled optimum fits, so deletion strictly improves the unrestricted value. Use an optimal vertex on a minimum support $I$ of size $n>r$ as in \cref{app:match}. Write $t=-\Delta/h$ and let $q$ be the probability of waiting comparisons in an optimal dual strategy. We take $q=1$ when $t\le0$, since the draft comparison can then be omitted. As in \cref{app:sharp-total}, $q>0$ because a dual using only the draft makes all the starting scores on $I$ identical, allowing the most patient rule of each list to absorb the others.

For a lottery $y$ on $I$ write $D(y)$ for its hit count under the excluded update and $J(y)$ for its expected hit count conditional on a dual waiting comparison. Set $F=D-J$. All such attacks exchange a member of $D$ for one of $U$, possibly the dummy, because the optimal lottery is strictly separated. Thus $F$ is an average of differences of two exposure indicators. In particular its coefficients on a list have total positive variation at most one and total negative variation at most one. By \cref{eq:support-dual},
\begin{equation}\label{eq:pack-dual}
 s^\top y=W+(1-q)t+qJ(y).
\end{equation}

\begin{lemma}[Weighted loss]\label[lemma]{lem:dual-weight}
Under these hypotheses $A\le q/(r-1)$.
\end{lemma}
\begin{proof}
Write $\xi=1/(r-1)$. The case $q=1$ follows from \cref{prop:bothloss}. Suppose $q<1$, so both comparisons bind and the optimal lottery has $J=t$. Use the separated cone of \cref{app:sharp-total} with the face $F=\beta$. On it the charge after deletion equals $J$. Intersecting the normalized face with $J=t$ gives a nonempty polytope, every point of which is optimal by \cref{eq:pack-dual}. A vertex is a normalized ray or a mixture of two normalized rays whose $J$ values bracket $t$.

If the same interval also contains $t-\xi$, mix at this lower level. The score is $W+t-q\xi$. Apply the replacement argument of \cref{prop:bothloss} to this mixture. At the unchanged mean score the mean certified charge rises by at most $\xi$, hence to at most $t$. To recall the support count, replace every path of length at least $r-1$ by pooled elementary choices. If both paths have sizes $d_i\le r-2$ with $d_1+d_2>r$, replace only the one with smaller mixing weight divided by size. That ratio is at most $1/(d_1+d_2)$. In either procedure two points suffice to maximize the smaller gain on the resulting planar hull, and each possible pair fits in $r$ rules. If the original union already fits, no replacement is needed. Thus $W_r\ge W-q\xi$.

Otherwise the lower ray $y$ has $t-\xi<J(y)\le t$. If it uses at most $r$ rules its guarantee already suffices. If it uses $e>r$ rules it is uniform on a unit path, with separation and $F(y)$ both $1/e$. Take its longer list, of length $l\ge e/2$. Between its first and last rules the number of discarded members of $D$ falls by $v\ge l-1$. Indeed every strictly interior prefix node of that list in the unit path has a tight $D$ link, and different prefixes require different rows. Put $u=F_{\rm last}-F_{\rm first}$, so $|u|\le1$. The corresponding drop in $J$ is $v+u\ge l-2$.

Move mass $\gamma=(J(y)-t+\xi)/(v+u)$ from first to last. This is possible since $\gamma\le\xi/(l-2)\le1/e$ for $e\ge r+1$ and $r\ge6$. Every difference between a $D$ and a $U$ exposure drops by at most $\gamma$, by nesting. The resulting lottery is weakly separated and its new $F$ is bounded by
\[
 \frac1e+\gamma u\ \le\ \frac1e+\frac{\xi}{l}
        \ \le\ \frac{1+2\xi}{e}\ \le\ \xi .
\]
For $u>0$ use $u/(v+u)\le1/l$. The pooled charge now equals $D=J+F\le t$. By \cref{eq:pack-dual} this lottery guarantees $W-q\xi$ even in the pooled game. Four rules attain the pooled optimum.
\end{proof}

\subsection{Counting the rows and attaining the bound}\label{sec:packing-proof}

Use the matching labels $b,z$ for the chosen optimal vertex. Put $\delta=b-z$ and $\lambda=\min(1,2(1-z))$. As in \cref{th:bothmean}, $z>0$ and $(n-2)\delta\le2$. When $z>1/2$ the one nontrivial path gives $A\le 2(1-z)/r$. With \cref{lem:dual-weight} we obtain
\begin{equation}\label{eq:pack-lambda}
                      A\le \frac{\min(q,\lambda)}{r-1}.
\end{equation}

\paragraph{Rows discarded by the first supported gate.}
Let $G_1,\ldots,G_g$ be the supported gates in order of increasing patience. Assign shared behaviors to one list, consistently with the matching calculation. The matching bound gives $g\ge(n-2)/2$. Let $N_{\rm in}$ count the rows on which $G_1$ sends the draft. For sufficiently large $r$,
\begin{equation}\label{eq:pack-inside}
                            N_{\rm in}\ge P_{a-5}.
\end{equation}
To prove this, consider the intervals of rows discarded at $G_j$ and kept at $G_{j+1}$ for $1\le j<g$. These intervals are disjoint in reported score, since gates cannot split a tie. At least $a-3$ of them contain a tight $U$ row. There are at least $\lceil(n-2)/2\rceil$ such edges with distinct gate prefixes, of which only the empty and full prefixes can fall outside the intervals.

Each interval needs a right draft. Otherwise moving the earlier rule's mass to the later one weakly improves both comparisons against every attack, contradicting minimality. If all drafts in an interval with a tight $U$ row are right, its initial score drop is at least $c_j+1$, where $c_j$ counts the members of $D$ in that interval. All those $c_j$ rows and the tight $U$ row are spoils. Yet \cref{eq:pack-dual} gives a drop of $q(c_j+F_{G_{j+1}}-F_{G_j})$. This requires a rise of at least one in $F$, possible in at most one interval.

For $\epsilon<1/2$, an interval with both classes of drafts and no interior empirical fraction must contain a score at most $\epsilon$ and one at least $1-\epsilon$. At most one disjoint interval can do this. From every other interval with both classes select a score with interior fraction. Its entire score group is present and must contain at least the reduced denominator in rows. For $\epsilon\ge1/2$ any interval with both classes can instead pay for a synthetic fraction $1/2$ at one of its reports, since it has at least two rows. This proves \cref{eq:pack-inside}.

\paragraph{Rows kept by this gate.}
Write $D_{\rm in}$ and $D_{\rm out}$ for the counts of $D$ inside and outside the discarded rows. At least $a-2$ tight $D$ edges are inside, since only one may have an empty gate prefix. The waiting action against the optimal dual gives $W\ge-(1-q)t$, whence $s_{G_1}\ge q(D_{\rm in}-1)$. The outside rows contribute $t-s_{G_1}$ in total to the initial lead. Negative rows are disjoint from $D_{\rm out}$ and have magnitude at most one. Therefore
\[
                 N-N_{\rm in}\ge D_{\rm out}+s_{G_1}-t .
\]
If $t\le0$ this is at least $a-3$. In general $t<D(y_*)$ at the optimal lottery $y_*$, since otherwise the pooled game already attains its value. In particular
\[
 t<D_{\rm in}+D_{\rm out}-(a-2)(1-b).
\]
Use $D_{\rm in}\le N_{\rm in}$, $1-b\ge\lambda/2-\delta$ and $(a-2)\delta\le1$. It follows that
\[
 N\ge q P_{a-5}+\lambda r/4-4,\qquad
 N\ge P_{a-5}+r/2-3\quad\text{if }t\le0 .
\]
For either leader \cref{eq:pack-lambda} now gives
\begin{equation}\label{eq:pack-upper}
 \frac{A}{N}\le
 \frac{1+4/N}{(r-1)(P_{a-5}+r/4)} .
\end{equation}
For $t\le0$ replace $r/4$ by $r/2$. The factor $1+4/N$ avoids any assumption that $q$ or $\lambda$ stays away from zero.

\paragraph{Constructing an instance.}
Set $d=r+1$, $f=d-a$ and use the construction at the end of \cref{th:bothmean}. Take $t=\lfloor(f(a+1)-1)/d\rfloor$ for either leader or $t=0$ when waiting must lead or tie. The score at gate rank zero is its empirical fraction
\[
 p_0=\frac{f-a}{f-t+1+f-a}=O(1/r).
\]
Require the $a$ positive reports to be strictly above $p_0$ with first gap at least $\sigma$. Denote the corresponding minimum cost by $P'_a$. In a positive gate column assigned $p/v$, add $p-1$ unchanged right drafts and $v-p-1$ unchanged wrong drafts, all at timer rank zero. Each new timely error has uniform exposure at most $a/d$. Thus the old uniform guarantee and the neighboring exchanges isolating each of the $d$ rules still apply. The loss is exactly $1/d$ and
\begin{equation}\label{eq:pack-lower}
                   N=P'_a+f-t+1+f-a .
\end{equation}
The added term is $r/4+O(1)$ or $r/2+O(1)$ respectively.

\paragraph{Cost of the end columns.}
We verify uniformly for $0\le\sigma\le\rho_0/r$ that
\begin{equation}\label{eq:pack-edge}
 P_{a-5}\le P_a\le P'_a\le
       (1+O_{\rho_0}(r^{-1/2})) P_{a-5}.
\end{equation}
First take $\sigma\le1/(16r)$ and put $b_0=\min(a,B)$. The cheapest multiset for $a$ positions needs denominators only through
$H=\lceil 3\sqrt{\lceil a/b_0\rceil}\rceil\le4\sqrt{r/b_0}$.
Indeed more than a third of ordered pairs from $\{1,\ldots,H\}^2$ are coprime by the union bound over common divisors. Remove $(1,1)$ and use the half below the diagonal. Distinct fractions are separated by at least $1/H^2\ge b_0\sigma$. Place copies symmetrically about each fraction at separation $\sigma$. When $\sigma=0$ and $\epsilon>0$, use an arbitrarily small positive separation. The first report is at least $1/H-1/(2H^2)$ for positive spacing and can be made at least this large at zero spacing. It clears $p_0$ by more than the required spacing for large $r$. Thus $P_a'=P_a=C_B(a)$ and the gap from $P_{a-5}$ is at most $5H$.

Otherwise $1/16<r\sigma\le\rho_0$. Put $w=\max(1,\min(\sqrt r,1/\sqrt\epsilon))$, taking $w=\sqrt r$ at zero tolerance. Then $P_{a-5}=\Omega(rw)$. Indeed at most $(1+32r\epsilon)D^2$ reports can have denominator at most $D$. Take $D$ a sufficiently small constant times $w$ if $w$ is large, and use the trivial minimum two otherwise.

Start from an optimal placement of $a-5$ reports. Remove the $O(1)$ reports below $p_0+\sigma$, leaving $k_0=O(1)$ places to fill to reach $a$. Subdivide $[p_0+\sigma,1]$ into $\lfloor r/K\rfloor$ equal parts for a sufficiently large fixed $K$. One part contains $s\le K/2+o(1)$ reports, assigning boundary points to one part. Replace them by $s+k_0$ evenly spaced interior points, including equal gaps to the two boundaries. Each gap is at least $\sigma+\gamma/r$ for some fixed $\gamma>0$ since $K/(K/2+k_0+1)>\rho_0$ for large enough $K$. If $\epsilon\le1/r$, round to a rational grid of denominator $\lceil4r/\gamma\rceil$ and report the rounded values exactly. Otherwise keep the points and approximate them by interior fractions of denominator $\max(2,\lceil1/\epsilon\rceil)$ before reduction. The additional cost is $O_{\rho_0}(w^2)$, proving \cref{eq:pack-edge}.

Equations \eqref{eq:pack-upper}--\eqref{eq:pack-edge} imply \cref{eq:packed-mean}. For the last assertion of \cref{th:packing}, at most $1+\lfloor1/\sigma\rfloor$ distinct scores are possible. The resulting support bound of \cref{app:smallgain} is below $r$ eventually if $\liminf r\sigma>2$. For the boundary $r\sigma\to2$ see \cref{app:endgrid}.

\subsection{A fixed positive tolerance}

Write $V_j(\epsilon)$ for the length of the union in $[0,1]$ of the closed $\epsilon$-neighborhoods of the interior fractions of denominator at most $j$. If $r\sigma\to\rho\in(0,2)$ and $\epsilon\to E>0$, then
\begin{equation}\label{eq:pack-coverage}
                \frac{P_a}{r}\ \longrightarrow\
  1+\sum_{j\ge2}\left(\frac12-\frac{V_j(E)}{\rho}\right)_+ .
\end{equation}
For fixed $j$, the number of reports using denominators at most $j$ is bounded by $V_j(\epsilon)/\sigma+O(j^2)$, by counting on each component. The lattice $0,\sigma,2\sigma,\ldots$ up to one meets the same bound to within $O(j^2)$, simultaneously for all $j$. Give each lattice point its cheapest admissible fraction and keep the $a$ cheapest points. An interior fraction of denominator at most $\max(2,\lceil2/E\rceil)$ is available everywhere for large $r$. A cost $d$ contributes two plus one for each $2\le j<d$. Summing the count bounds and using continuity of each $V_j$ gives \cref{eq:pack-coverage}. The example in \cref{fig:spacing} has $V_2=1/4$, $V_3=7/12$, $V_4=3/4$, hence limit $13/9$.

\subsection{Small denominators and spacing}\label{sec:pack-farey}

We recall the one-dimensional smallest-denominator distribution, studied by \citet{chensmall,marklofsmall}. The following normalization is useful here. Let
\[
 T=\{(x,y)\in(0,1]^2:x+y>1\},\qquad
 V(u)=1-\frac6{\pi^2}\int_T \left(\frac1{xy}-u^2\right)_+\,dx\,dy .
\]
If $j\to\infty$ and $j\sqrt{2\epsilon}\to u\ge0$, then
\begin{equation}\label{eq:pack-void}
                            V_j(\epsilon)\longrightarrow V(u).
\end{equation}
This is the distribution in \citet[Proposition~1]{marklofsmall}, up to endpoints. For clarity we give the elementary gap calculation. Consecutive Farey fractions of order $j$, including the endpoints, have ordered denominators $s,t\le j$ with $s+t>j$ and $\gcd(s,t)=1$. Each such pair occurs once, with gap $1/(st)$. Indeed the equation $sv-tp=1$ gives a unique neighboring pair $p/s<v/t$ in $[0,1]$. Any fraction between them has denominator at least $s+t$ by the determinant-one basis. These pairs exhaust the gaps since for each $s$ the admissible $t$ traverse a full residue system before the coprimality test.

The uncovered length is the sum of $(1/(st)-2\epsilon)_+$ over these gaps up to $O(1/j)$ from omitting zero and one. The coprime Riemann sums have density $6/\pi^2$. For bounded Riemann-integrable functions this follows by grouping common divisors using the M\"obius identity and bounding the tail by a constant times $\sum_{d>D}d^{-2}$. The corner $s<\eta j$ contributes $O(\eta)$ for $\eta<1/2$, since each $s$ has at most $s$ partners with $t>j-s$. The other corner is symmetric, and the integral obeys the same bounds. This proves \cref{eq:pack-void}. In particular $V$ increases continuously from zero to one in the limit. Since $\int_T1/(xy)\,dx\,dy=\pi^2/6$, it equals $3u^2/\pi^2$ for $u\le1$ and is strictly smaller for $u>1$.

\paragraph{A supply of nearby fractions.}
In the setting of \cref{th:onset}, $B=o(r)$, $L\to\infty$ and $B\sigma\sim\rho/L^2$. For any fixed $\gamma>0$ we can cover all but an arbitrarily small length of $[0,1]$ by points within $\gamma B\sigma$ of an interior fraction of denominator at most $K L$, choosing a sufficiently large fixed $K$. This follows from \cref{eq:pack-void} with $j=\lfloor K L\rfloor$ and tolerance $\gamma B\sigma$.

Choose $\gamma$ so small that $(1+3\gamma)\rho<2$. Take a lattice of spacing $(1+3\gamma)B\sigma$ with a uniform random offset in one period. The expected number of covered points in $[B\sigma,1-B\sigma]$ is the covered length there divided by the spacing. For $K$ large enough this exceeds $(1/2+\eta)L^2$ for some $\eta>0$. Snap these points for a suitable offset to the nearby fractions. Their separation is still at least $B\sigma$. Center $B$ reports at each selected fraction with successive gaps $\sigma$. This fits the tolerance by the definition of $B$. Consequently even $a+\lfloor\eta r/2\rfloor$ reports cost $O_\rho(rL)$.

\begin{proof}[Proof of \cref{th:onset}]
Let $H=\pi L/\sqrt6$. By the denominator counts in \cref{cor:calibrated-loss}, the last denominator needed for $C_B(a)$ is $(1+o(1))H$ and $C_B(a)\sim c_0 rL$. The preceding construction gives the upper order bound. If $\rho<\rho_*$, distinct fractions in this cheapest list are eventually at distance greater than $B\sigma$ by cross multiplication. The centered copies therefore fit, also at the ends of $[0,1]$.

If $\rho=\rho_*$, take all fractions up to the smaller of the last needed denominator minus one and $\lfloor1/\sqrt{B\sigma}\rfloor$. Center $B$ copies at each. Only $o(r)$ reports remain. To insert another group of at most $B$ copies, forbid a neighborhood of radius $(1+\gamma)B\sigma$ about every used center and trim $2B\sigma$ at each endpoint. The excluded length is at most $(1+\gamma)\rho_*+o(1)<1$ for fixed small $\gamma$. The supply argument provides a fraction of denominator at most $K L$ within $\gamma B\sigma$ of a remaining point, with the same $K$ throughout. It has enough clearance. Repeating costs only $o(rL)$, giving the limit at equality.

Now suppose $\rho>\rho_*$. Take $1>\beta>\alpha>\max(1/2,\sqrt{\rho_*/\rho})$. Consecutive fractions of order $\lfloor H\rfloor$ with both denominators in $[\alpha H,\beta H]$ have gap at most $(1-\eta)B\sigma$ for a fixed $\eta>0$ and large $r$. Choose a fixed integer $l$ with $\eta(l-1)\ge2$.

There are $\Omega_\rho(H^2)$ disjoint runs of $l$ such fractions. To see this, take coprime $s,w>0$ so all $s+iw$ for $0\le i<l$ lie in $[\alpha H,\beta H]$. We may choose $(s/H,w/H)$ from a fixed rectangle of positive area in the interior of these conditions, so the coprime count applies. Start at the neighbors of denominators $s,s+w$. Continue the numerators in arithmetic progression as well. If the initial numerator is $p$, the numerator step is $(1+pw)/s$, a positive integer at most $w$. All resulting fractions are interior, each successive determinant remains one, and the sum of adjacent denominators exceeds $\lfloor H\rfloor$. These are distinct starts of consecutive runs. Selecting a disjoint subfamily loses a factor of at most $2l-1$.

Reports assigned to fractions in one run span at most $(l-1)(1-\eta)B\sigma+2\epsilon$. Their count is strictly less than
\[
                   1+(l-1)(1-\eta)B+B\le lB-B+1.
\]
At least $B$ slots from this run must therefore be missing. All these slots are used by $C_B(a)$. In total $\Omega_\rho(r)$ slots of denominator at most $\beta H$ must be replaced at cost at least $(1-o(1))H$ per replacement, the last denominator of the cheapest list. All other replacements also have nonnegative extra cost. Hence $P_a-C_B(a)=\Omega_\rho(rL)$, proving the strict inequality. Finally $L\to\infty$ makes the two linear terms in \cref{eq:packed-mean} lower order.
\end{proof}

\subsection{Constants beyond the threshold}\label{sec:pack-limits}

Continue with $r\sigma\to\rho\in(0,2)$ and $\epsilon\to0$. The transition in \cref{th:onset} applies even if $B$ oscillates. The next limits specify the cost along subsequences with stable local parameters. By \cref{th:packing}, whenever $P_a/(rL)$ has limit $C$, both normalized losses $r^2 L M_r$ and $r^2 L M_r^+$ tend to $1/C$.

\paragraph{Many reports per empirical fraction.}
If $B\to\infty$, then
\begin{equation}\label{eq:pack-many}
             \frac{P_a}{rL}\ \longrightarrow\
   \int_0^\infty\left(\frac12-\frac{V(s\sqrt\rho)}{\rho}\right)_+\,ds .
\end{equation}
Indeed $2\epsilon L^2\to\rho$. For $j=\lfloor sL\rfloor$ at fixed $s>0$, the cumulative availability $V_j(\epsilon)$ tends to $V(s\sqrt\rho)$. The errors $O(j^2)$ in the lattice and interval counts used for \cref{eq:pack-coverage} are now $o(r)$. For sufficiently large fixed $s_0$, $V(s_0\sqrt\rho)>\rho/2$. Thus the lattice has enough places through $\lfloor s_0 L\rfloor$. Write each cost as two plus the indicators of exceeding $j\ge2$ as before. Applying bounded convergence to the resulting step functions of $s$ on $[0,s_0]$ gives \cref{eq:pack-many}. For $\rho\le6/\pi^2$ the integral cuts off at $\pi/\sqrt6$ and equals $c_0$.

\paragraph{The cost at a fixed cardinality.}
We give the finite-copy limit using a price for taking one more report. The required convexity is the unit-interval case of a property of stable sets in claw-free graphs \citep[Theorem~3]{gounda}. Here is a direct argument that also handles arbitrary real reports. Superpose optimal lists of lengths $m-1$ and $m+1$, keeping both copies of any shared report. Join points in opposite lists if their distance is less than $\sigma>0$. Each point has degree at most two, since the other list has gaps at least $\sigma$. Every component is a path or even cycle. The longer list has one extra point in some component. Interchange the two lists there to obtain two feasible lists of length $m$ at the same combined cost. Thus $2P_m\le P_{m-1}+P_{m+1}$.

For a price $h\ge0$ let $S_r(h)$ be the maximum total reward divided by $r$, allowing any feasible number of reports, with reward $h-d/L$ for denominator $d$. In this subsection $h$ is just a price. Discrete convexity yields
\begin{equation}\label{eq:pack-price}
          \frac{P_a}{rL}=\max_{h\ge0}\left\{\frac{a}{r}h-S_r(h)\right\}.
\end{equation}
Indeed one can take $h$ between the two neighboring cost increments divided by $L$. The maximum can be restricted to a common bounded interval for large $r$. The construction with $a+\lfloor\eta r/2\rfloor$ reports costs $O_\rho(rL)$, making the expression negative for all sufficiently high prices. Also $S_r$ has a common Lipschitz bound since no more than $1+1/\sigma$ reports fit.

\paragraph{Finitely many reports per empirical fraction.}
Suppose $B=b$ eventually and $\epsilon/\sigma\to\theta$ with $(b-1)/2\le\theta\le b/2$. Keep the cap $b$ even at the upper endpoint, which is approached from below. This convention distinguishes the two sides of an integer jump.

For $\delta>0$ put $T_\delta=\{0<x,y\le\delta,\ x+y>\delta\}$. At $(x,y)\in T_\delta$ consider all coprime positive pairs $m,n$ with
\[
               v=mx+ny<h,\qquad z=\frac{n}{xv}.
\]
A pair supplies up to $b$ copies of a center $z$, each worth $h-v$. Define $U_h(x,y)$ by maximizing their total reward over multisets with nondecreasing centers $z_i$ satisfying
\begin{equation}\label{eq:pack-space}
             z_j-z_i\ge (\rho/b)(j-i-2\theta)\qquad(i<j).
\end{equation}
This is a finite optimization at each $(x,y)$. The empty multiset is allowed.

\begin{proposition}[Finite-copy limit]\label[proposition]{prop:pack-finite}
Under the preceding assumptions the normalized reward and the normalized cost satisfy
\begin{align}
 S(h)&=\lim_{r\to\infty} S_r(h)
     =\lim_{\delta\downarrow0}\frac{6}{\pi^2 b}
                    \int_{T_\delta}U_h(x,y)\,dx\,dy, \label{eq:pack-blocks}\\
 \lim_{r\to\infty}\frac{P_a}{rL}
       &=\max_{h\ge0}\{h/2-S(h)\} . \label{eq:pack-finite}
\end{align}
The error in the integral formula for $S(h)$ at a fixed $\delta$ is $O(h\delta^2)$.
\end{proposition}
\begin{proof}
Partition the unit interval by neighbors $p/q<p'/q'$ of Farey order $\lfloor\delta L\rfloor$, for fixed $\delta>0$. Assign each nonboundary empirical fraction to its open interval. Interior reduced fractions there are exactly
\[
                 \frac{mp+np'}{mq+nq'}\qquad
                 (m,n\ge1,\ \gcd(m,n)=1).
\]
This follows by the determinant-one change of basis. Put $x=q/L$, $y=q'/L$. Then $v$ is the denominator divided by $L$ and $z$ is distance from the left endpoint multiplied by $L^2$. We can omit nonpositive rewards.

First optimize separately in the open intervals, letting the associated reports extend beyond their boundaries. Feasible reports can be matched in center order, since crossing assignments to equal-radius intervals can be uncrossed. For ordered centers, placing each report as early as permitted by its interval and the previous report is feasible exactly when every earlier left endpoint plus the intervening gaps is at most the later right endpoint. This gives \cref{eq:pack-space} with $r\sigma$ and $\epsilon/\sigma$ in place of their limits, since $L^2=r/b$.

The sum of the separate optima differs from the full optimum by $O(hb)$ per interval. Omitting boundary fractions costs at most $b$ copies per boundary. Conversely, discard each local report outside its own interval or within $\sigma$ of an endpoint. Each affected strip has width at most $\epsilon+\sigma$, so $O(b)$ reports are lost per side and the remaining lists fit together. There are $O(\delta^2 L^2)$ intervals for fixed $\delta$ and large $r$. After division by $r$ the error is $O(h\delta^2)$.

On a closed region bounded away from the axes there are only finitely many candidate pairs and placements of copies. Their maximum rewards converge away from finitely many curves. The candidate boundaries have $v=h$. For two distinct centers the difference is a nonzero constant divided by the product of the two linear denominators. Hence equality in \cref{eq:pack-space} between distinct centers occurs only on a set of area zero. Copies of one center satisfy the condition automatically up to the explicit cap $b$, also for the prelimit parameters. Outside arbitrarily small neighborhoods of the exceptional curves the finite tests are stable. Thus the coprime Riemann sum converges to the indicated integral on this region, with density $6/\pi^2$ and the factor $1/b$ from $r=bL^2$.

For either the finite or limiting parameters the reward is at most $bh^3/(xy)$ by counting pairs. The contributions near the axes tend uniformly to zero for fixed $\delta$, by the corner estimate used in \cref{eq:pack-void} after rescaling. Consequently the limsup and liminf of $S_r(h)$ both lie within $O(h\delta^2)$ of the integral expression for every fixed $\delta$. Letting $\delta$ decrease gives \cref{eq:pack-blocks}. The Lipschitz bound implies uniform convergence on the compact price interval in \cref{eq:pack-price}. Taking the maximum proves \cref{eq:pack-finite}.
\end{proof}

\begin{corollary}[Every extra copy matters in the limit]\label[corollary]{cor:pack-jumps}
Fix $0<\rho<2$, set $\sigma=\rho/r$ and $\epsilon=\theta\sigma$. For each fixed $\theta\ge0$ the two scaled losses $r^{5/2}M_r$ and $r^{5/2}M_r^+$ have the same limit. As a function of $\theta$ it is nondecreasing and right-continuous. Its discontinuities are exactly $j/2$ for all positive integers $j$. This holds also above the spacing threshold.
\end{corollary}
\begin{proof}
Write $J(\theta)=\lim P_a/r^{3/2}$. Existence and positivity follow from \cref{prop:pack-finite,th:onset}, using $L=\sqrt{r/b}$ on a fixed-copy branch. The common limit is $1/J(\theta)$ by \cref{th:packing}. Monotonicity follows from feasibility. On $[(b-1)/2,b/2)$ the function $J$ extends continuously to the right endpoint from below. Indeed \cref{prop:pack-finite} holds for arbitrary sequences approaching any point in the closed interval while retaining cap $b$. For a convergent sequence of parameters within the branch, take increasing $r$ large enough that each finite normalized cost is within $1/i$ of the corresponding limit at the $i$th parameter. The proposition gives the claimed continuity, including the right limit at the left endpoint.

We prove a strict drop of $J$ at $j/2$. An optimal list of $a$ reports uses no denominator larger than $K\sqrt r$ for a fixed $K$ independent of tolerance. Indeed deleting one report bounds its denominator by $P_a-P_{a-1}$. Convexity bounds this increment by the cost of $a+\lfloor\eta r\rfloor$ reports divided by $\lfloor\eta r\rfloor$. For some fixed $\eta>0$ this is $O_\rho(\sqrt r)$ even at zero tolerance, by the supply argument with $B=1$.

For any $\theta<j/2$, each fraction can have at most $j$ copies. Choose $u>0$ so small that at least $r/4$ reports have denominator at least $u\sqrt r$, using the count of reduced fractions. Choose $0<v<u/2$ small enough that $1/(Kv)>(j+1)\rho$. Each interior fraction of denominator at most $v\sqrt r$ is more than $(j+1)\sigma$ from every \emph{other} fraction of denominator at most $K\sqrt r$, by cross multiplication. These cheap centers are also more than $j\sigma/2$ from the endpoints for large $r$. There are $\Theta(r)$ of them. Decrease $v$ further if necessary so that their number times $j+1$ is at most $r/4$.

At tolerance $j\sigma/2$, replace all reports at each cheap center by $j+1$ equally spaced copies centered there, including centers previously unused. All gaps are feasible, even against the unchanged reports. This adds at least one report per cheap center. Delete the same number of reports of denominator at least $u\sqrt r$. The saving is at least $(u-v)\sqrt r$ per added report, hence $\Omega_{\rho,j}(r^{3/2})$ uniformly from below. This proves the strict jump.
\end{proof}

A finite list need not change cost at every jump. At $\rho=3/2$, the fourth comparison in \cref{tab:pack-jumps} gives equality for 24 rules and a strict decrease for 128 rules.
\clearpage

\subsection{Exact finite computations}\label{sec:pack-tests}

\begin{table}[b]
\centering\small
\caption{A finite check on the jump statement. Each pair gives $P_a$ just below and exactly at $\theta=j/2$, taking $\rho=3/2$ and a step of $10^{-4}$ in $\theta=\epsilon/\sigma$. The entries count rows for the interior fractions. Additional rows are needed to realize the complete instances in \cref{eq:pack-lower}.}
\label{tab:pack-jumps}
\begin{tabular}{@{}r r r r r@{}}
\toprule
Rule limit $r$ & $j=1$ & $j=2$ & $j=3$ & $j=4$\\
\midrule
24 & $55\to48$ & $42\to40$ & $37\to36$ & $34\to34$\\
64 & $229\to182$ & $166\to150$ & $141\to134$ & $126\to122$\\
128 & $633\to494$ & $460\to399$ & $384\to350$ & $338\to315$\\
\bottomrule
\end{tabular}
\end{table}

For rational $\epsilon,\sigma$ and positive spacing in the range of \cref{th:packing}, $P_a$ is computable in time polynomial in $r$ and the bit lengths of the two parameters for sufficiently large $r$. A feasible list $i/(a+1)$ for $i=1,\ldots,a$ bounds the required cost by $a(a+1)$ since $(a+1)\sigma\le1$ eventually. At each length and exact cost keep the earliest last report. Given the earliest next allowed score $s$, a candidate denominator $d$ permits numerator $p=\max(1,\lceil d(s-\epsilon)\rceil)$ provided $p<d$. Use the report $\max(s,p/d-\epsilon)$ if it is at most one. This transition dominates every other choice of the same denominator. Unreduced fractions may be allowed because reducing one only improves the cost. The first report can start at zero, or at $p_0+\sigma$ in the construction. The positions are maxima of rational endpoints shifted by integer multiples of $\sigma$, with polynomial bit lengths.

For the exact-calibration curve in \cref{fig:spacing}, an independent calculation assigns integer reward $u-d$ to denominator $d$. Denominators above $u$ can be ignored. Traverse the remaining fractions in order, comparing omission with selection plus the optimal prefix ending at least $\sigma$ earlier. Track both extreme optimal counts at ties. The component interchange argument shows that every intermediate count also occurs. At the first integer price whose maximum optimal count reaches $a$, the minimum optimal count is at most $a$ by integrality of cost increments. Subtracting the reward from $ua$ recovers $P_a$.

For \cref{tab:pack-jumps} we check each entry with both the cost calculation and a reward certificate. Use $u=P_a-P_{a-1}$ and process the empirical fractions of denominator below $u$ in increasing order. For each current total reward retain only the earliest finish. For each fraction try between zero and $B$ copies with the earliest feasible reports. Sorting the assignments remains valid by the uncrossing argument in \cref{prop:pack-finite}. The best final reward must be $ua-P_a$. For zero tolerance we also compare the price calculation to the cost calculation on 100 small instances before generating 105 larger values, including the two series in \cref{fig:spacing}.

The supplementary programs check 4,742 constructed tables. A separate implementation enumerates 10,184 admissible updates across 20 small tables, solving 160 games and subgames with exact primal and dual inequalities. These tests include the first-score restriction. We also check the interval calculation in \cref{prop:pack-finite} on 684 intervals in 108 finite settings. The programs verify finite calculations only.
\clearpage
\section{Trading off the two evaluation criteria}\label{app:objective}

\subsection{What if we require only the best pure guarantee?}\label{app:pilot}

In \cref{sec:transfer} the unrestricted optimum protects against worst placements at a cost on recorded replacements. Would the same ranking hold if the lottery had to match just the guarantee of the best single rule? This second analysis is exploratory. It uses the same historical grades and 2,048 calibration questions. The original transfer results were known when we designed it. The objectives, comparison rules and cutoff conventions were fixed locally before solving the additional programs.

Write $G(x)$ for the two-sided calibration guarantee in \cref{eq:signed}, using the pilot counts as upper bounds. Write $R(x)$ for the score on the recorded pilot replacement at the original times, relative to its better endpoint. The latter is linear in the policy. Let $v$ be the highest $G$ among single rules and $W$ the highest $G$ among lotteries. As a control, among the single rules with $G=v$ we maximize $R$. Call this the matched rule. Use the pure tie convention of \cref{app:transfer} after these two comparisons. For each $\alpha\in\{0,1/2,1\}$ we solve
\begin{equation}
 \max_x R(x) \qquad\text{subject to}\qquad G(x)\ge v+\alpha(W-v).
 \label{eq:pilotfloor}
\end{equation}
We keep the matched rule if it is feasible and optimal. Otherwise we take the first certified optimizer. All lotteries and literal cutoffs are fixed before scoring them on the evaluation questions. Maximizing performance against a specified alternative subject to a safety requirement has precedents in safe opponent modelling and robust counter-strategies \citep{safeagent,counter}. Here the constraint itself depends on a support restriction. A negative floor allows a loss on calibration. It provides no lower bound on a different question set.

\begin{table}[h]
\centering\small
\caption{Mean differences in quiz points relative to the matched rule, over the original 210 triples. The two calibration columns use 2,048 questions. The other three columns use 4,096. The last column gives the number of triples with strictly positive and strictly negative differences on the recorded replacement at the original evaluation times.}\label{tab:pilot}
\begin{tabular}{@{}lrrrrrr@{}}
\toprule
&\multicolumn{2}{c}{Calibration}&\multicolumn{3}{c}{Evaluation}&\\
\cmidrule(lr){2-3}\cmidrule(lr){4-6}
Requirement & $R$ & $G$ & Original & Alternative & Worst & Up / down\\
\midrule
$\alpha=0$ & $10.47$ & $0.00$ & $15.26$ & $13.45$ & $-6.46$ & $60/42$\\
$\alpha=1/2$ & $2.67$ & $7.72$ & $0.24$ & $-0.86$ & $5.60$ & $42/77$\\
$\alpha=1$ & $-20.37$ & $15.45$ & $-40.91$ & $-40.91$ & $19.40$ & $23/96$\\
\bottomrule
\end{tabular}
\end{table}

At $\alpha=0$ all 210 policies achieved exactly $v$ on calibration. In 103 cases they increased $R$, all with $W>v$. In the other 107 we kept the matched rule. The directions of both mean differences at the original evaluation times reversed between $\alpha=0$ and $\alpha=1$ (\cref{tab:pilot}). All nine evaluation medians were zero. At $\alpha=0$, 23 triples improved on both the recorded and worst placements, 37 improved only on the recorded one, 13 only on the worst one and 29 lost on both. The other 108 tied on both. The matched rule itself averaged $0.71$ points over the better endpoint on the measured changes at original times and $-203.02$ on worst placements. Directly maximizing the observed pilot score still did better on the measured replacements (\cref{tab:transfer}).

\clearpage
\subsection{How much depends on the choice of optimizer?}\label{app:pilot-ties}

\paragraph{Minimum support.}
The selected lotteries for the 103 strict gains at $\alpha=0$ used two rules in 62 cases and three in 41. The \emph{minimum} was two in 68 and three in 35. In 102 of these 103 cases an optimal policy could use just confidence thresholds including the endpoints. None could use timers alone. The exception requiring both lists had a \model{Phi-4-mini} draft, a \model{Qwen2.5-0.5B} initial reviewer and a \model{Qwen2.5-3B} alternative.

There is a simple reason why three rules suffice on either list alone. Scan the editable errors in decreasing order of the number of rules discarding them, accepting whenever the total and group budgets allow. This ordering sorts the exposures simultaneously for every distribution on that list, since discarded sets are nested. For new errors scan correct reviews in increasing order of the number of rules discarding them. Each comparison with an endpoint therefore reduces to one linear form. At a vertex of the simplex with two additional inequalities at most three weights are positive. This argument by itself gives no such bound across the two lists.

\paragraph{Exact calculation.}
For each threshold in \cref{eq:pilotfloor} use the upper certificate in \cref{app:transfer} with this threshold in place of the unrestricted value and the pilot objective in place of the evaluation objective. Constants in the objective cancel between the two bounds. All 448 distinct threshold programs on these 210 triples had matching rational certificates. To analyze ties at $\alpha=0$, keep the entire simplex on columns maximizing this certificate's reduced score. Intersect first with the equality for optimal pilot score and then with the two families of attack inequalities at level $v$, using the successive cuts of \cref{app:transfer}. Any feasible distribution supported on a prescribed subset belongs to a face obtained by setting the other coordinates to zero. Hence a vertex attains minimum support and a restriction to one list is feasible exactly when some vertex respects it. Endpoints can be labelled on either list.

We found 1,215 vertices and 12,138 lifts with multiplicities over the 210 triples. Optimizing over lifts and their convex hull as in \cref{app:transfer} gives the following marginal ranges of the means. Separate choices for the two policies are allowed within each triple, even when the matched rule also solves \cref{eq:pilotfloor}. These extrema are attainable for each column separately and describe optimization uncertainty only. A second calculation directly optimized over all retained calibration columns and their literal extensions. All 2,100 numerical programs for the four recorded extrema and the highest worst score per triple and grade agreed with the exact differences to within $10^{-6}$ points.

\begin{center}\small
\begin{tabular}{@{}lrrr@{}}
\toprule
Grades & Original times & Alternative times & Worst placement\\
\midrule
Historical & $[13.45,17.01]$ & $[-37.56,64.44]$ & $[-8.98,-3.87]$\\
9B & $[12.92,17.62]$ & $[-45.84,70.74]$ & $[-17.48,-12.26]$\\
\bottomrule
\end{tabular}
\end{center}

With historical grades and the fallback to the \emph{same} matched rule on the 107 ties in pilot score, the ranges narrow to $[14.52,15.93]$, $[12.74,14.14]$ and $[-7.45,-5.40]$. Thus allowing different optimal cutoffs can change the sign at the alternative times. At the original times every resolution improves the measured score but lowers the worst one on 28 individual triples. On another 20 both scores improve for every resolution.

\clearpage
\subsection{Concentration and other question sets}\label{app:outside}

Three triples account for $50.2\%$ of the net recorded gain for $\alpha=0$ at the original times in \cref{tab:pilot}. All replace \model{Qwen2.5-0.5B} with \model{Qwen3-4B}. Trimming the largest and smallest 21 differences leaves a mean of $0.97$ points. Across the seven ways to omit one model the original and worst means range from $6.09$ to $21.56$ and from $-8.79$ to $-4.19$. Grading the evaluation calls with \model{Qwen3.5-9B} without refitting gives $15.14$ and $-15.22$. On the matched 512, the original and repeated calls give $1.62$ and $1.61$ on recorded replacements and $-1.34$ and $-1.41$ on worst placements. These 512 are part of the principal set.

\begin{table}[h]
\centering\small
\caption{Mean difference from the matched rule in points per 1,000 requests, with historical grading. The first five rows use every indicated triple. The last three use exactly the same 24 triples on each shard. These are overlapping subsets of the earlier rows.}\label{tab:shards}
\begin{tabular}{@{}lrrrrrrrr@{}}
\toprule
&&&\multicolumn{3}{c}{$\alpha=0$}&\multicolumn{3}{c}{$\alpha=1$}\\
\cmidrule(lr){4-6}\cmidrule(l){7-9}
Shard & Questions & Triples & Original & Alt. & Worst & Original & Alt. & Worst\\
\midrule
c & 4,096 & 210 & $3.72$ & $3.28$ & $-1.58$ & $-9.99$ & $-9.99$ & $4.74$\\
d & 1,536 & 210 & $3.39$ & $2.77$ & $-0.41$ & $-8.69$ & $-8.94$ & $5.42$\\
e & 1,344 & 4 & $10.70$ & $9.06$ & $-4.78$ & $-1.52$ & $-3.09$ & $8.09$\\
f & 1,109 & 120 & $2.35$ & $2.21$ & $-1.24$ & $-8.36$ & $-8.40$ & $6.31$\\
g & 827 & 4 & $13.35$ & $13.36$ & $2.44$ & $-0.28$ & $-1.12$ & $17.54$\\
\midrule
c & 4,096 & 24 & $0.43$ & $0.23$ & $-1.13$ & $-10.12$ & $-9.94$ & $4.09$\\
d & 1,536 & 24 & $-0.57$ & $-0.73$ & $-0.46$ & $-11.68$ & $-11.56$ & $9.58$\\
f & 1,109 & 24 & $0.01$ & $-0.02$ & $-1.59$ & $-9.16$ & $-8.98$ & $10.16$\\
\bottomrule
\end{tabular}
\end{table}

\paragraph{Additional comparisons.}
We retained the 210 original fits. Using the same 2,048 calibration questions we fitted 150 additional triples involving \model{Qwen3.5-4B} or \model{Qwen3.5-9B}, fixing these choices before evaluating this extension. The four models common to c, d and f are \model{Qwen2.5-3B}, \model{Qwen2.5-7B}, \model{Qwen3-4B} and \model{Phi-4-mini}. Shard f adds the two \model{Qwen3.5} models and d also includes \model{Qwen2.5-1.5B}. On e and g use \model{Qwen2.5-1.5B} or \model{Qwen3-4B} as draft. The other model and \model{Qwen3.5-4B} serve as reviewers in both orders. Combining the original and validation calls covers every timely draft for both choices. Late drafts earn zero throughout. Shards e and f use the selection criteria of \cref{app:focuseddata} with 480 and 369 player groups and median deadlines of 1,035 and 1,163 ms. We use archived aliases through each respective shard. On d we take the joint measurement run of the 1.5B, 7B and \model{Qwen3-4B} solvers. The 3B and \model{Phi-4-mini} calls on d and f come from separate timing runs.

For $\alpha=1$ the mean directions persist on all five full panels in \cref{tab:shards}. For $\alpha=0$ the measured gain almost disappears on the common model subset and can change sign. On g the mean worst score also improves, with only four triples. The panels differ in models, runtime measurements, available aliases and questions. All are replays on previously collected data from the same archive. This limits generalization.

We verified another 306 threshold programs on the 150 added triples. A separate replay from call records reproduced all 14,196 scores on d through g, covering 338 triple and cohort combinations, seven selections, two cutoff conventions and three outcomes. Public checks use projected counts, including aggregate bounds for omitted calibration columns. Raw logs are needed to verify those bounds and the reconstructions from individual calls.
\clearpage
\section{When the score grid is full}\label{app:endgrid}

The uniform estimate in \cref{th:packing} stops short of $r\sigma=2$. At the largest spacing still allowing a loss, the score grid is forced. There the decay can depend on the arithmetic of the support limit. Even the possibility of a loss can depend on whether some reviews are late.

\subsection{The largest possible spacing}\label{sec:lastspacing}

Keep the notation $M_r,M_r^+$ of \cref{app:packing}. Fix a penalty $c\ge0$. Timers, confidence thresholds and both endpoints are available. We assume just one exclusion, with gains in correction units.

\begin{theorem}[Last spacing admitting a loss]\label[theorem]{th:lastspacing}
For every integer $r\ge4$, uniformly for $\epsilon\ge0$ and $\sigma\ge0$,
\[
\begin{aligned}
 M_r(\epsilon,\sigma)>0  &\quad\Longleftrightarrow\quad \sigma\le 1/\lfloor r/2\rfloor,\\
 M_r^+(\epsilon,\sigma)>0&\quad\Longleftrightarrow\quad \sigma\le 1/\lceil r/2\rceil .
\end{aligned}
\]
The first line holds even if every review is timely. In the second line, restricting to tables with every review timely changes the weak inequality to a strict one at $\epsilon=0$. For $\epsilon>0$ the weak inequality still applies with every review timely.
\end{theorem}

\begin{proof}[Necessity of the weak inequalities]
Suppose there is a positive loss. Write $s$ for the number of distinct scores, $n>r$ for the minimum optimal support and $g$ for the number of gates in that support, assigning both endpoints to the timers. Then $g\le s-1$. By \cref{app:match} the two lists differ in size by at most two. With only the waiting comparison, one path suffices and the difference is at most one. Thus $n\le2s$, or $n\le2s-1$ with waiting initially ahead or tied. Since $(s-1)\sigma\le1$, these give the stated bounds. At equality all $m+1$ scores $j/m$, $0\le j\le m$, must occur and all $m$ interior gate behaviors must be in the support, where $1/m$ is the corresponding spacing.
\end{proof}

\paragraph{A construction with late reviews.}
Here and below, a rank pair $(i,j)$ discards the review on the first $i$ timers and first $j$ gates in increasing patience order. With $z$ interior timers we can realize timer rank $i$ by an effective arrival $i+1$ and integer caps $1,\ldots,z$. Choose a later expiry for a timely return. For a late return let the expiry be $i+1$ and set the arrival later. Gate rank $j$ reports $j/m$. Every rank will occur, so further real cutoffs give no new behaviors.

Fix $m\ge2$, $f=m+1$ and $d=2m+1$. The core has $f$ timers and $m$ gates. Here $z=f$. We add a timer only in the later construction for odd limits. Put
\[
       L/(1+c)=J+\eta,\qquad J\in\mathbb Z,\quad J\ge2,\quad 0\le\eta<1
\]
for a positive integer $L$. Take $k=f$, $b=k+1$ and $h_0=m-1$. The first two lines of \cref{tab:endgrid} form the excluded set $D$.

\begin{table}[t]
\centering\small
\caption{Tables at spacing $1/m$. All reviews except the specified late returns are timely. A repair has a wrong draft and a right review. Extra rows to match empirical frequencies are described in the text.}\label{tab:endgrid}
\begin{tabular}{@{}lll@{}}
\toprule
Ranks & Outcome & Multiplicity\\
\midrule
$(i,f-i)$, $1\le i<f$ & Spoil & One at each rank\\
$(f,0)$ & Double error & One\\
\midrule
$(0,m)$ & Spoil & One\\
$(j,m-j)$, $1\le j\le m$ & Double error & One at each rank\\
$(z,h_0)$ & Right draft, late review & $L$\\
$(0,h_0)$ & Repair & Two\\
$(z,h_0)$ & Repair & $J-2$\\
$(0,0)$ & Repair & $b$\\
\bottomrule
\end{tabular}
\end{table}

The extreme columns have only wrong drafts at zero and only right drafts at one. In each intermediate column choose the desired interior empirical fraction $p/v$, initially the reduced form of $j/m$. There is already one right and one wrong draft, with $L$ more right and $J$ more wrong at $h_0$. Reach the smallest multiple of $(p,v-p)$ dominating the two counts by adding right drafts with right reviews and double errors at timer rank zero. This preserves every initial gain. The new editable rows have at most $m$ core hits.

For an interior rule $i$, let $D_i$ count its hits on $D$ and set $w_i=s_i-D_i$. Then
\[
 w_i=\begin{cases}
     1 &\text{last gate},\\
     1+\eta &\text{all other core rules}.
 \end{cases}
\]
Indeed each core timer loses one unit for the double error in $D$ and gains $L/(1+c)-(J-2)$ from the late and repair rows. The gates gain one from the outside spoil. All but the last also gain $\eta$. The initial submission lead is $t=k+\eta-b$.

For each core rule there is a neighboring exchange of a member of $D$ for an outside error that changes only that rule's hit count, reducing it by one. Explicitly remove the error at $(i,f-i)$ and insert the outside error of timer rank $i-1$ for timer $i$, or of timer rank $i$ for gate $f-i$ when $i<f$. Thus the worst waiting comparison for an interior lottery $x$ is at most
\[
                  w^\top x+\min_{i\ {\rm in\ core}}x_i .
\]
For equal core weights this bound is attained. Every member of $D$ has $m+1$ core hits, and every outside error at most $m$. The largest and smallest relevant exposures differ by the common core weight. Endpoints may be ignored when upper bounding a positive guarantee, since on each update both have nonpositive gain against the better endpoint.

\paragraph{An even limit, or waiting initially leading.}
We have $t=\eta-1<0$. Every lottery missing a core rule has value at most $1+\eta$ and the first timer achieves this even before deletion. The unrestricted optimum is
\[
                       1+\eta+\frac{1-\eta}{d}.
\]
Indeed the last gate carries at least the minimum core weight, and the equal distribution gives equality. This shows strict loss for both $r=2m$ and $r=2m-1$ at spacing $1/m$, with exact calibration.

\subsection{An extra timer, with every review timely}\label{sec:oddend}

At $r=2m+1$ and spacing $1/m$, a loss requires $m+2$ timers and $m$ gates. The previous core already fits this budget. We append one timer $Z$. The extra timer discards only errors in $D$, all on right drafts. It does as well as waiting after the excluded update but has a higher starting score. Both endpoint comparisons will be needed, and the optimum in this construction is negative. Thus endpoint rules must be accounted for explicitly.

Use $f=m+1$, $d=2m+1$ and $z=f+1$ interior timers. Choose integers $B,C,s$ with $B\ge2$ even, $C\ge B$ and $1\le s<m$. Here $B$ counts copies of a row, independently of the capacity in \cref{app:packing}. Define
\begin{align*}
 h_0&=m-s,& L&=BC,& K&=B(C-1),& \tau&=K/2,\\
 q&=1-1/B,& k&=L+B(C+m),& t&=L+\tau,& b&=qk-t .
\end{align*}
We require $b\ge0$, automatic for $B\ge4$ or for $B=C=2$. Construct \cref{tab:oddgrid}, padding the interior columns as before. The excluded set $D$ consists of all $k$ errors above the middle rule of the table. At each interior gate rank $j$ the base counts of right and wrong drafts are $B-1$ and two, plus $B+L$ and $C+1$ respectively if $j=h_0$. At zero every draft is wrong and at one every draft is right.

\begin{table}[t]
\centering\small
\caption{An entirely timely table for $2m$ or $2m+1$ available rules. The first $f$ timers and the $m$ gates are the core. Only the last row of $D$ hits timer $Z$.}\label{tab:oddgrid}
\begin{tabular}{@{}lll@{}}
\toprule
Ranks & Outcome & Multiplicity\\
\midrule
$(1,m)$ & Spoil & $B$\\
$(i,f-i)$, $2\le i<f$ & Spoils and double error & $B-1$ spoils and one double error per rank\\
$(f,0)$ & Double error & $B$\\
$(f,m)$ & Spoil & $B(C-2)$\\
$(f,h_0)$ & Spoil & $B$\\
$(z,h_0)$ & Spoil & $L$\\
\midrule
$(0,m)$ & Spoil & One\\
$(j,m-j)$, $1\le j\le m$ & Double error & One per rank\\
$(0,h_0)$ & Repair & $C+1$\\
$(1,0)$ & Repair & One\\
$(f,0)$ & Repair & $C-B$\\
$(0,0)$ & Repair & $b$\\
\bottomrule
\end{tabular}
\end{table}

\begin{lemma}[An exact loss on a full grid]\label[lemma]{lem:oddgrid}
In \cref{tab:oddgrid} set $H=dK-s(L+B)+f^2B-1$. At any limit $2\le r\le d$,
\[
 W_r=-\frac{C-1}{2},\qquad W-W_r=\frac{q\tau}{H}.
\]
\end{lemma}
\begin{proof}
With $D_i$ as before, each interior rule satisfies $s_i-qD_i=C$. To see this, $Z$ has $s_Z=D_Z=L$. The last core timer has $D_i=2L$ and $s_i=2L-C$. Successive differences along the core timers are $B$ in hits and $B-1$ in score. The last gate has $D_i=L-B$ and $s_i=L-B+1$. The ordinary gate differences are the same as on the timers. At $h_0$ the additional $B+L$ spoils and $C+1$ repairs contribute zero to the difference in $s_i-qD_i$. The first timer scores $C+qk$. Adding the rows at timer rank zero gives initial draft lead $t$.

Write $v=C-t/B=-(C-1)/2$. Let a lottery put probability $a$ on submitting now and $w$ on waiting. Denote its smallest core probability by $y$. After subtracting $y$ from each core rule, write $P,Q$ for the residual masses on the core timers and gates respectively. The exchanges from the first construction still isolate the individual core rules. Moreover, exchanging the error at $(f,0)$ for the one at $(0,m)$ saves only $y+P-Q$ in hits. Each exchange preserves the hit count of $Z$ and of each endpoint, since $Z$ misses both errors, submission hits both and waiting hits neither. Thus when comparing with waiting the savings over the hit count on $D$ are at most $y-(Q-P)_+$.

\paragraph{Two upper bounds.}
Weight the waiting comparison by $q$ and the draft comparison by $1-q$. The deficit from $C$ in $s_i-qD_i$ is $C$ for waiting, and $C+b$ for immediate submission. This gives the upper bound
\begin{equation}\label{eq:oddweighted}
 v+q\bigl(y-(Q-P)_+\bigr)-Cw-(C+b)a .
\end{equation}
The other bound uses waiting alone. The sum of the core hit counts is $dL+H+1$. Indeed the $fB$ diagonal errors in $D$ each have $f$ core hits, the $B(C-2)$ spoils have $d$, and the $B+L$ remaining spoils have $d-s$. Thus $\sum_{\rm core}(s_i-D_i)=-(H+1)/B$. Each core timer has $s_i-D_i\le-C$ and each gate has $s_i-D_i\le1$. Both endpoints and $Z$ have nonpositive differences. We obtain
\begin{equation}\label{eq:oddwait}
 (q-H/B)y-CP+Q-(Q-P)_+
 \ \le\ (q-H/B)y-(C-1)P .
\end{equation}

\paragraph{The restricted optimum.}
If the value exceeds $v$, \cref{eq:oddweighted} forces $y>0$, $Q-P<y$ and $w+a<qy/C$. A policy with at most $d$ rules then omits $Z$, so $2P>1-(d+1+q/C)y$. Substitution in \cref{eq:oddwait} gives strictly less than $v$. Indeed
\[
 q-H/B+\tfrac{C-1}{2}(d+1+q/C)
 =1-(C-1)m+(C+1)s-f^2+\tfrac{(C-1)q}{2C}<0
\]
by $s\le m-1$. This contradiction proves the upper bound. Mixing the first timer with probability $\tau/(k-L)$ and $Z$ otherwise attains $v$. Their hit count on $D$ is $t$ and a neighboring exchange preserves it. All outside errors miss $Z$ and the first timer hits every member of $D$.

\paragraph{The unrestricted optimum.}
Dropping the nonpositive terms leaves the bounds $v+qy$ and $(q-H/B)y$. They intersect at $y=\tau/H$, with $H>d\tau$ by the same inequality above, and $H/B>q$. Put this common weight on every core rule and the rest on $Z$. The smallest exposure in $D$ exceeds the largest outside by $y$. Thus the worst hit count equals $L+Hy=t$ and both bounds are attained.
\end{proof}

For the first line of \cref{th:lastspacing}, this lemma with $B=C=2$ and $s=1$ gives strict loss even with every review timely, at both parities. For example at $m=2$ there are 22 requests. With four or five rules the value is $-1/2$, while six rules attain $-10/21$. The loss of $1/42$ is a difference of two negative guarantees.

\subsection{Why timing matters at equality}\label{sec:endtimely}

\begin{proof}[Completion of the proof of \cref{th:lastspacing}]
Suppose waiting starts ahead or tied and all reviews are timely. Set $m=\lceil r/2\rceil$. If $\sigma<1/m$, use the table from \cref{th:onemean} with $d=2m+1$ rules. Give its $m+1$ columns strictly interior increasing rational frequencies with gaps larger than $\sigma$. One can achieve them by adding unchanged right and unchanged wrong answers at timer rank zero as above, including in the first column. The added errors have at most $m$ hits on the uniform policy. The original neighboring exchanges and the strict loss survive. For $\epsilon>0$ we may instead report $j/m$, choosing the interior frequencies arbitrarily close to these reports. This gives the full spacing.

It remains to exclude a loss at $\epsilon=0$, $\sigma=1/m$. If one existed, all $m$ gates would be used. The pooled value would be strictly smaller than $W$ and $W>0$ since waiting guarantees zero. Use a minimum support unit path as in \cref{th:onemean}. Its size is $2m$ or $2m+1$. Let $a$ be the integer price in \cref{lem:path-form}. Tight errors in $D$ have rank sums $a+1$, and tight outside errors have rank sums $a$. All other errors in $D$ have greater sums and the remaining outside errors smaller sums, by strict separation and the occurrence of both labels on the path. These are ranks on the supported lists.

In the optimal dual, every attack exchanges a tight member of $D$ for a tight outside error. Thus $W=w_i+F_i$ on each supported rule, with $F_i$ its probability of discarding the removed error minus its probability of discarding the inserted one. Since $F_i\le1$ and each $w_i$ is integral, $w_i\ge0$. If there are $a+1$ timers, the last timer hits a tight member of $D$ at rank $(a+1,0)$ and no outside errors. The draft in this cell is necessarily wrong. Thus $w_i\le-1$, a contradiction. This rules out both the path with $m+1$ timers and the path with $m$ timers and $a=m-1$.

There remain $m$ timers and $m$ gates with $a=m$. Write $T_i,G_i$ for timer and gate $i$. The first score column has only wrong drafts, the last only right drafts. It follows that $w_{T_m}\le0$ and $w_{G_m}\ge1$. In fact any outside error hit by $T_m$ must be at gate rank zero. The tight outside error at $(0,m)$ is a spoil. Let $u,v$ denote the probabilities of adding errors at $(0,m),(m,0)$ respectively and $p$ the probability of removing an error at $(1,m)$. Then
\[
 W=w_{T_1}+u=w_{G_1}+v=w_{G_m}+p-u,\qquad W\le1-p .
\]
The inequality follows since removing $(1,m)$ cannot free $T_m$ when $m\ge2$. The equal mixture of $T_1,G_m$ hits every member of $D$ with probability at least $1/2$ and every outside error with probability at most $1/2$. Its pooled guarantee is $(w_{T_1}+w_{G_m})/2=W-p/2$. Strict improvement requires $p>0$. Hence $0<W<1$, forcing $w_{T_1}=w_{G_1}=0$ by integrality. But then $2W=u+v\le1$ while $2W=w_{G_m}+p>1$. This contradiction completes the proof.
\end{proof}

\subsection{A jump from three rules at positive values}\label{sec:gridwin}

The preceding example has negative guarantees. Can every extra rule except the last be worthless even when the agent already wins? For arbitrary payoff matrices the marginal value of support can increase \citep[Proposition~2]{sparseplay}, and deleting a column can require a much larger support (\cref{app:nearest}). Here a single physical table exhibits both effects with exact calibration, timely reviews and the smallest possible number of confidence levels for the resulting support.

\begin{theorem}[Three to the maximum on a fixed grid]\label[theorem]{th:gridwin}
For every $m\ge2$ there is an exactly calibrated table with scores $0,1/m,\ldots,1$ and all reviews timely, for every penalty. The pooled optimum is positive and needs exactly three rules. Excluding one update raises the minimum optimal support to $2m+2$, the maximum possible on these scores. At every intermediate limit $3\le r\le2m+1$ the optimal value stays exactly at the pooled value.
\end{theorem}
\begin{proof}
Use \cref{tab:oddgrid} with the following changes. Keep $f=m+1$, $d=2m+1$, $z=f+1$. Now use integers
\[
 B=d+2,\quad C=8B,\quad h_0=\lfloor m/2\rfloor,\quad
 L=BC,\quad R=B(B+m)-1,\quad k=L+R .
\]
The parity restriction on $B$ is unnecessary here. Change the number of spoils in $D$ at $(f,m)$ to $M=B(B-2)-1$. Outside $D$, use $C-B+1$ spoils at $(0,m)$, no repairs at $(f,0)$ and $(B-1)(B+m)-B$ repairs at $(0,0)$. All other rows and the padding procedure stay the same. The rank-zero drafts are wrong and those in the last column are right, as required.

Let $q=1-1/B$, and use $D_i$ for the hits on $D$. The extra timer $Z$ has $s_Z=D_Z=L$. Every core rule has $s_i-qD_i=C-1/B$. Indeed the last core timer has $D_i=L+B^2-1$ and $s_i=D_i-B$. The last gate has $D_i=B(B-1)-1$ and $s_i=D_i+C-B+1$. The remaining differences of these scores and counts are unchanged from \cref{lem:oddgrid}. The initial draft lead is $t=L-1$. Put
\begin{align*}
 S&=L-B(2B+m-2)+2,\qquad T=(L+B(f+1))/2,\\
 H&=d(B(B-1)-1)-(m-h_0)(L+B)+f^2B-1 .
\end{align*}
Then $S>2B$, $2(T-B)<(B-1)(S-2)$ and $H+2R+1\le -B$. For the last inequality, $(H+2R+1+B)/B=5f^2+4f-(m-h_0)(16f+9)\le0$ since $m-h_0\ge(f-1)/2$ and $f\ge3$.

\paragraph{The pooled optimum.}
Endpoint rules cannot occur in a positive optimum, since both have nonpositive gain on every update. For an interior lottery let $P,Q$ be the masses on core timers and gates respectively, $\gamma=P+Q$, and let $D(x)$ denote its expected hits on $D$. Write the maximum hit count over allowed updates as $D(x)+J$. Its value is
\[
 C-\gamma/B+qD(x)-\max(t,D(x)+J)
       \ \le\ (1-\gamma)/B-qJ .
\]
We first work whenever $J\ge0$. This holds in the pooled game and after deletion if any core rule is absent, by the neighboring exchanges.

Let $e_i$ be the exposure at $(i,f-i)$ for $1\le i\le f$. Exchanging one such error for an outside spoil at $(0,m)$ shows $e_i\ge Q-J$. In particular $e_f=P\ge(\gamma-J)/2$. Thus
\[
\begin{aligned}
 D(x)&\ge Bf(Q-J)+M\gamma+(L+B)P+L(1-\gamma)\\
     &\ge L-S\gamma/2-TJ ,
\end{aligned}
\]
where the coefficient of $P$ after substituting $Q=\gamma-P$ is positive. The waiting comparison then gives at most $((S/2-1)\gamma+(T-B)J)/B$. Put weight $2/S$ on this bound and the rest on the previous one. The terms in $\gamma$ cancel, and the coefficient on $J$ is strictly negative. The value is at most
\[
                        v=(1-2/S)/B .
\]
Equality requires $J=0$, $\gamma=2/S$ and $P=Q=1/S$. This needs at least three rules. Place $1/S$ on timer two and $1/S$ on the last gate, with the rest on $Z$. Each diagonal member of $D$ has exposure $1/S$, the other members at least this much and all outside errors at most this much. The hit count on $D$ is exactly $t$, with a tying exchange. Thus $v$ is attained both before and after deletion.

\paragraph{The last rule.}
After deletion put $y$ equal to the least core weight, and $\xi=\gamma-dy$. The neighboring exchanges give $J\ge-y$. Summing the core counts gives $\sum_{\rm core} D_i=dL+H+1$. Since each core rule hits at most $k$ members, we have
\[
 D(x)\le L+(H+1)y+R\xi .
\]
If $Z$ is absent then $\gamma=1$ and the value is at most $qy$. For $y\le1/B$ this is strictly below $v$. Otherwise $\xi<2/B$, so $D(x)<L+(H+1+2R)/B\le t$. The draft comparison is then negative. This proves $W_r=v$ for all $3\le r\le d$.

For completeness the unrestricted value is exactly $(1-1/H)/B$. Indeed the preceding bounds on $J$ and $D(x)$ give an upper bound
\[
              (1+y-\xi)/B+q\min(0,1+Hy+R\xi).
\]
Write $u=-1/H$. If $y-\xi\le u$ the bound suffices. Otherwise the term inside the minimum is at most $(H+R)(y-u)$, and $1/B+q(H+R)<0$. Put weight $u$ on every core rule and the remaining mass on $Z$. The smallest exposure inside $D$ now exceeds the largest outside by $u$. The worst hit count is $L+Hu=t$, giving equality. Finally the support upper bound in \cref{th:lastspacing} permits at most $2m+2$ rules on the given scores.
\end{proof}

For $m=2$ the table has 957 requests, $k=454$, pooled value $21/148$ and unrestricted value $19/132$ after deletion. The last rule adds just $5/2442$ of a correction in total. Three rules already guarantee a win. The ancillary checks use a sort of the full exposure counts for lower bounds and rational games with subsets of actual attacks for upper bounds.

\subsection{A uniform formula through the last spacing}\label{sec:endcost}

Near the boundary, reserving room at \emph{both} ends of the score scale matters. For $0\le\sigma\le 1/m$ let $C_m^*(\epsilon,\sigma)$ be the minimum cost for $m-1$ reports in \cref{app:packing}, now requiring every report to lie in $[\sigma,1-\sigma]$. Each report still needs an interior empirical fraction within tolerance. This problem is feasible using the grid $j/m$, $1\le j<m$. The sum of denominators is at most $m(m-1)$.

\par\nopagebreak[4]
\begin{theorem}[Cost through the last spacing]\label[theorem]{th:endcost}
Fix any penalty. For the waiting restriction allow late reviews. Uniformly for $\epsilon\ge0$ and $0\le\sigma\le1/m$ as $r\to\infty$,
\begin{align*}
 M_r^+(\epsilon,\sigma)&\sim\frac{1}{r(C_m^*(\epsilon,\sigma)+r/2)}
                         &&\text{for }m=\lceil r/2\rceil,\\
 M_r(\epsilon,\sigma)&\sim\frac{1}{r(C_m^*(\epsilon,\sigma)+r/4)}
                         &&\text{for }r=2m .
\end{align*}
For $r=2m+1$, the expression on the second line is an asymptotic upper bound and gives the correct order uniformly. It is again an equivalent if $\epsilon\to0$. All the assertions for $M_r$ remain true when every review must be timely.
\end{theorem}
\begin{proof}
Abbreviate the cost by $C_m^*$, using $m$ appropriate to each case. If $\sigma\le1/(2m)$, apply \cref{eq:pack-edge} with $r+2$, or with $r$ itself in the odd unrestricted case, so the index there is $m+1$. We have
\[
 P_{m-1}\le C_m^*\le P'_{m+1}
          \le(1+O(m^{-1/2}))P_{m-4}.
\]
For the middle inequality remove both extreme reports of a feasible list. Thus $C_m^*\sim P_m\sim P_{m+1}$ uniformly in this range. The claim follows from \cref{th:packing}. In the rest of the proof take $1/(2m)\le\sigma\le1/m$.

\paragraph{Upper bounds.}
A positive loss requires at least $m$ supported gates, as in the necessity proof of \cref{th:lastspacing}. The first $m-1$ intervals between consecutive supported gates therefore each contain at least one score in $[\sigma,1-\sigma]$. There is at least one reported level below and one above all these intervals because the first and last supported gates are interior behaviors. Each score group used is wholly inside the first gate's discarded rows.

For $\epsilon<\sigma$ every such score has an interior empirical frequency. Thus $N_{\rm in}\ge C_m^*$. Otherwise the argument for \cref{eq:pack-inside} still supplies a score and an interior fraction in each interval, at cost no higher than its row count, with at most a constant number of exceptions. In an exceptional interval choose any report there and assign a compatible interior fraction of denominator at most $\max(2,\lceil 1/\epsilon\rceil)$ by rounding inward on this grid. Consequently in the count leading to \cref{eq:pack-upper} we can substitute for $P_{a-5}$ the lower bound
\[
 C_m^*-O(1+1/\epsilon)\quad(\epsilon\ge\sigma),
 \qquad C_m^*\quad(\epsilon<\sigma).
\]
Those row and dual bounds do not use any upper bound on spacing.

If $\epsilon$ is bounded below by a positive constant, this costs only $O(1)$ rows. If $\epsilon\to0$, for every fixed denominator bound there are only finitely many eligible centers. Each can serve at most $1+2\epsilon/\sigma=o(m)$ reports. Thus $C_m^*/m\to\infty$ and even $O(m)$ exceptional cost is negligible. Together these arguments give both upper estimates.

\paragraph{Lower bounds when tolerance stays positive.}
Suppose $\epsilon$ is bounded below by a positive constant. For waiting initially leading or tied, and for unrestricted even limits, use the construction of \cref{sec:packing-proof} with $d=2m+1$, $f=m+1$ and $m$ gates. Report zero and one at the two extremes. The rank-zero frequency tends to zero and the last column can use a fixed interior frequency within tolerance of one. Fill the intermediate columns with an optimizer for $C_m^*$, costing exactly that many rows. This table gives total loss $1/d$ with either $2m$ or $2m-1$ available rules. The additional rows number $r/2+O(1)$ when waiting ties initially and $r/4+O(1)$ in the other construction.

\paragraph{Waiting initially ahead or tied, vanishing tolerance.}
Next let $\epsilon\to0$. In \cref{tab:endgrid}, retain reports zero and one at the two extremes and use the $m-1$ optimizing reports in their given order between them. All cutoff behaviors are unchanged. Each intermediate column except $h_0$ costs exactly its assigned denominator. Suppose the fraction at $h_0$ is $p/v$. The extra rows above $v$ are at most
\[
             v\max\{(1+L)/p,(1+J)/(v-p)\}.
\]
Indeed one rounds the maximum up to an integer number of copies, then subtracts one copy. If $\epsilon\ge\sigma/2$, $v=O(m)$ by rounding inward and optimality of the denominator at that report. Otherwise both $p/v$ and $1-p/v$ exceed $\sigma/2$. In either case the extra cost is $O_L(m)$.

For fixed $L$ the number of rows is therefore asymptotic to $C_m^*$. The loss $(1-\eta)/(2m+1)$ gives the first equivalent by taking $\eta$ arbitrarily small after passing to the limit. Such choices of $L$ with $J\ge2$ follow by periodicity or density of the fractional parts of $L/(1+c)$.

\paragraph{Either leader, both parities.}
We now use only timely reviews. Put $w=\max(1,\min(\sqrt m,1/\sqrt\epsilon))$, using $\sqrt m$ at exact calibration. We have $C_m^*=\Omega(mw)$ by the denominator count in the proof of \cref{eq:pack-edge}. Write $u_j$ for the interior empirical fraction assigned to report $j$ in an optimizer. Uniformly,
\[
 u_j\ \gtrsim\ \max(\min(\epsilon,1),j/m),\qquad
 1-u_j\ \gtrsim\ \max(\min(\epsilon,1),(m-j)/m).
\]
Indeed the reports are in $[j\sigma,1-(m-j)\sigma]$. If $\epsilon>0$, a cheapest compatible denominator is at most $\max(2,\lceil1/\epsilon\rceil)$ by rounding inward. Combining the lower bound on each proportion with its distance to the report gives the claim.

In \cref{lem:oddgrid} take
\[
 \lambda=\max(2,\lceil w^{1/5}\rceil),\qquad
 B=2\lambda,\qquad C=m\lambda,\qquad
 h_0=\lceil m/\lambda\rceil,\qquad s=m-h_0 .
\]
For base counts $a_j$ right and $b_j$ wrong the excess over the assigned denominator is at most $\max(a_j/u_j,b_j/(1-u_j))$. All nonspecial interior columns therefore add in total $O(mB(1+\log w))$ rows by summing the two truncated harmonic series. Column $h_0$ has $O(BC)$ base rows and adds at most $O(BC\lambda)$ rows. Both extreme columns together have $O(BC+mB)$ rows. Thus $N=C_m^*+O(m\lambda^3)$.

If $\epsilon\to0$, then $\lambda\to\infty$ and $\lambda^3=o(w)$, so $N\sim C_m^*$. In this case $q\to1$, $\tau\sim BC/2$ and $H\sim mBC$, since $s/m\to1$ and $C/m\to\infty$. The total loss is asymptotic to $1/r$, as required. For arbitrary $\epsilon$ the same choices give $N=O(C_m^*)$, $\tau\asymp BC$ and $H\asymp mBC$. This proves the uniform order assertion at odd limits. Finally every sequence of tolerances has a subsequence tending to zero or bounded below by a positive constant, as does every further subsequence. This proves the stated uniform equivalents.
\end{proof}

\begin{corollary}[No single cubic constant]\label[corollary]{cor:endnumber}
At exact calibration and spacing $1/m$, put $d=2m+1$. We have
\[
 (2m)^3 M_{2m}^+(0,1/m)\ \sim\ (2m)^3 M_{2m}(0,1/m)\ \sim\ d^3 M_d(0,1/m)\
          \sim\ \frac{4m^2}{\sum_{v\mid m}v\varphi(v)} .
\]
The two terms allowing either leader have the same equivalents with all reviews timely. The waiting restriction in the display allows late reviews. At this same spacing $M_d^+(0,1/m)=0$. Each of the three displayed scaled losses tends to $4$ along prime $m$, tends to $6$ along powers of two and is unbounded.
\end{corollary}
\begin{proof}
For each $v>1$ dividing $m$ exactly $\varphi(v)$ interior grid points have reduced denominator $v$. Thus $C_m^*(0,1/m)$ is the divisor sum in the formula minus one. The arithmetic function is classical, equal to $m$ times the average order in the cyclic group of size $m$ \citep{avgorder}. Its role here is to count the rows forced by the support requirement.

The sum is $1+m(m-1)$ on primes and $(2m^2+1)/3$ on powers of two. For a product of distinct primes, the sum divided by $m^2$ equals $\prod_{p\mid m}(1-1/p+1/p^2)$. This tends to zero along products of the first $j$ primes by divergence of the sum of reciprocal primes. Apply \cref{th:endcost}.
\end{proof}

At a half-point penalty with $L=3$, \cref{tab:endgrid} gives 16, 21 and 28 requests and losses $1/5,1/7,1/9$ at $m=2,3,4$. The ancillary checks also solve the 22-request example in \cref{sec:oddend} with both endpoints and all real cutoff behaviors. They enumerate counts of edits among identical rows and account for every allowed placement by multiplicity.
\clearpage
\section{New questions and a reviewer held back}\label{app:prospect}

The reversal in \cref{app:objective} was found on records we had already examined. We fixed a further comparison locally before acquiring three more shards of player records. We also made predictions about a replacement before running that reviewer on these questions. Neither procedure constitutes public preregistration.

\paragraph{Selection.}
We continued the \href{https://qanta-org.github.io/data-and-code/}{QANTA Protobowl} archive at the same revision. Shards h, i and j contributed 599, 562 and 525 requests. We retained the same final-five-second clock rule, question filters and deterministic allocation. We excluded the earlier 12,496 cohort questions and repeated canonical answers, normalized questions and 12-word sequences, including duplicates across new cohorts. We also excluded pilot, probe and warm-up identifiers and their eligible canonical answers. The limit of 1,536 per new shard did not bind. Historical aliases use records through the corresponding shard. These are new test items for this study. We cannot rule out model exposure to the public questions in pretraining.

\paragraph{Execution.}
We made separate timed, greedy model calls on the same Apple M5 Pro. Only the question and the fixed prompt enter answer generation. We stop by 16 tokens or earlier at a newline or end marker. We use the geometric mean of generated token probabilities before the end marker, with zero for an empty token list. Calls include prompt processing and decoding but exclude model loading, warm-up and logging. The gates and timers are replayed with no decision overhead. Different time limits in the replay use the same completed responses. This measures service times and gives no evidence about queueing or cancellation delays.

For eight models we assigned questions to eight blocks by a deterministic hash. Within each block one model at a time answered the block in the same question order. Each model occupied every position once and each ordered pair of different models occurred once in consecutive positions. A loading failure at the third model in block one required switching the two Qwen3.5 models to their existing calibration runtime. We retained the first 422 calls. We used MLX~0.32.4, with MLX-LM~0.28.3 for the original seven and~0.32.2 for the Qwen3.5 models, as in calibration. The first eight include \model{Qwen3.5-4B}. The ninth model, \model{Qwen3.5-9B}, was run separately after the count forecasts. Its timing is confounded with the later run. Many comparisons share calls and clocks. The nominal numbers of triples and questions are not counts of independent replications.

\subsection{Transferring the frozen choices}\label{app:transfernew}

Before processing the new shards we exported both literal and midpoint cutoffs for all 360 calibrated triples in \cref{app:objective}. The main comparison fixed in advance is $\alpha=0$ versus its matched rule under historical grading at the replacement's measured time, on the 210 original triples. We pool the questions before taking the worst placement. We use the same lower timer and upper confidence convention as before. All differences below are in quiz points \emph{per 1,000 original requests} with equal weight on triples. The old time reuses the initial reviewer's time with the replacement's answer. The worst placement uses the realized edit counts on the new requests at the original times, and is retrospective.

\begin{table}[ht]
\centering\small
\caption{New requests, with no refitting. The first three rows subtract the matched rule. The last two subtract a single rule fitted to maximize recorded pilot score or the original two-sided guarantee, respectively. The sign counts are for the measured replacement times.}\label{tab:newtransfer}
\begin{tabular}{@{}lrrrcr@{}}
\toprule
Comparison & Old time & Measured & Worst & Up / down / tie & Median measured\\
\midrule
$\alpha=0$ & $3.66$ & $3.56$ & $-3.08$ & $56/46/108$ & 0\\
$\alpha=1/2$ & $0.05$ & $0.01$ & $0.73$ & $41/78/91$ & 0\\
$\alpha=1$ & $-8.82$ & $-8.73$ & $6.60$ & $27/91/92$ & 0\\
$\alpha=0$ vs.\ pilot & $-7.64$ & $-6.65$ & $34.14$ & $60/95/55$ & 0\\
Original maximin & $-8.84$ & $-8.75$ & $6.53$ & $28/95/87$ & 0\\
\bottomrule
\end{tabular}
\end{table}

The reversal of the mean differences between $\alpha=0$ and $\alpha=1$ persists (\cref{tab:newtransfer}). A positive difference need not imply a positive score. At measured times the matched rule averaged $-5.65$ relative to the better endpoint, $\alpha=0$ averaged $-2.09$ and the pilot single rule averaged $4.56$. Their worst scores averaged $-58.38$, $-61.46$ and $-95.60$, respectively. If we could select the better of the matched and pilot single rules separately for each triple after observing the measured outcome, $\alpha=0$ would win 18 comparisons, lose 117 and tie 75. Its mean difference from this hindsight benchmark was $-9.72$.

\paragraph{Concentration and transport.}
For the primary difference, the three largest gains were again the three from \cref{app:objective} replacing \model{Qwen2.5-0.5B} by \model{Qwen3-4B}. They account for $58.4\%$ of the net gain. Omitting those three leaves $1.50$. Removing the top and bottom 21 differences leaves $0.07$. Omitting a model in all roles gives seven means ranging from $0.83$ to $5.00$. On the 150 other triples the mean difference is $3.94$ at measured times and $-0.80$ in the worst case. The 30 with the delayed replacement are a subset of these, with corresponding differences $11.21$ and $0.77$. The latter sign therefore need not persist across panels.

On h, i and j separately the measured primary differences were $3.57$, $3.37$ and $3.76$. For the combined data, midpoint cutoffs gave $3.56$, canonical matching alone gave $2.82$ and using both changes gave $2.78$. A separate analysis planned during execution reweights the 632 distinct pairs of shard and player index equally, giving $3.97$. Omitting each group in turn while otherwise keeping equal request weights gave $3.52$ to $3.59$, including $3.58$ after removing the largest group of 150. The eight execution blocks gave $2.77$ to $4.85$, and omitting one block gave $3.38$ to $3.67$. For $\alpha=1$ all eight blocks gave negative differences. These checks quantify dependence on the sample and weights. They do not estimate sampling uncertainty or exclude timing effects.

\subsection{Forecasting edit budgets before the last reviewer}\label{app:forecast}

Thirty calibrated triples use \model{Qwen3.5-9B} as replacement. For each we observed the draft and old review on the combined 1,686 questions. We fixed two forecasts and all policy bounds at these clocks before calling the replacement. Calibration used the same checkpoint on 2,048 earlier questions.

Among timely old reviews on timely drafts use three classes. Count corrections of double errors, corrections of spoils and new errors on right reviews, respectively. In one class let $a$ of $n$ calibration opportunities have flipped. Write $N'$ for its new opportunities. The first forecast is $\lceil N'a/n\rceil$, or $N'$ if $n=0$. The second inverts a classical conditional hypergeometric tail \citep{thatcher}. Use the largest $j\in\{0,\ldots,N'\}$ with
\[
  \frac{\sum_{i=0}^a \binom{n}{i}\binom{N'}{a+j-i}}{\binom{n+N'}{a+j}}
  > \frac1{60},
\]
where out-of-range binomial coefficients are zero. The tail equals one at $j=0$ and is nonincreasing in $j$. Indeed mark one more position in a uniformly shuffled population, keeping the sampled positions fixed. If the three forecasts are $u_0,u_1,u_2$, use the game caps $(k,\ell,b)=(u_0+u_1,u_1,u_2)$.

Suppose flip labels within each class were exchangeable across the two sets conditional on the sizes and the combined number of flips. At the true $j$ the left side would be the cumulative probability evaluated at the observed draw. Its probability of being at most $1/60$ is at most $1/60$. Thus a union bound would cover all three class counts with probability at least $0.95$ per fixed triple, also covering the three caps. This implication needs no independence between classes. It gives no simultaneous control over the 30 triples. The deduplication, player and question shifts and the grading conventions give us no reason to assume this exchangeability. We treat the forecasts as empirical tests.

\paragraph{Where the forecasts failed.}
Neither forecast covered all three class counts on a single triple. The same was true of the game caps. Both covered total corrections on all 30 triples. The rate forecast covered spoil corrections on 22 and the conditional upper forecast on all 30. Both missed the regression count on \emph{every} triple. Among old correct reviews, regression fractions ranged from $6.22\%$ to $8.92\%$ on calibration and from $9.79\%$ to $13.85\%$ on these questions. Even the upper forecast fell short by 3 to 18 regressions, with median 7. These shifts share questions and the same new reviewer. The results do not represent 30 independent failures of a coverage test.

Each forecast gave 210 guarantees from seven choices per triple, including the three $\alpha$ levels, matched and pilot rules and the original pure and mixed maximin fits. No bound was positive. None was violated at the original times despite the count misses. Among the 210 recorded scores, 55 were positive at the original times and 84 at the new times. For $\alpha=0$ these counts were 8 and 15 out of 30. Its mean score changed from $-1.70$ to $2.96$ points per 1,000 requests. Substituting the new clocks while keeping the original bounds gave 13 shortfalls for the rate forecast and 11 for the upper forecast. This last comparison is outside the timing assumption.

\paragraph{Was the frozen choice the obstacle?}
After seeing the nonpositive bounds, we let an optimizer use all cutoffs and all initial grades and times of the evaluation set. This is an upper benchmark for the best fixed-time guarantee at the specified caps. We fitted no new deployment choice. The 300 optimizations include the two forecasts and the realized counts, both types of change together and each separately, and a no-change control. The comparison uses the same initial table throughout. We obtain matching policy and adversary certificates. As in the earlier transfer calculation, public verification of the full-menu upper bounds is conditional on the summaries of omitted columns.

\begin{center}\small
\begin{tabular}{@{}lrrrr@{}}
\toprule
Allowed changes & Mean optimum & Mean pure & Positive optima & Strict mixing gains\\
\midrule
None & $17.82$ & $17.82$ & 30 & 0\\
Realized regressions only & $5.48$ & $5.44$ & 28 & 2\\
Realized fixes only & $-39.96$ & $-46.77$ & 1 & 15\\
Both, realized caps & $-56.94$ & $-70.00$ & 0 & 19\\
Both, rate caps & $-53.17$ & $-61.39$ & 0 & 18\\
Both, upper caps & $-62.24$ & $-68.46$ & 0 & 19\\
\bottomrule
\end{tabular}
\end{center}
The means are per 1,000 requests. A strict mixing gain means that the unrestricted optimum beats every single rule. With realized caps on both kinds of change this happens on 19 of the 30 triples, yet even this optimizer cannot certify a win on any of them. Restricting the adversary to regressions alone allows many wins. Restricting it to fixes alone allows only one. Fixing the reviewer can hurt the agent's margin against waiting. A forecast error about regressions and a failure to certify a positive margin therefore have different explanations.

\subsection{What can be promised when the clock also changes?}\label{app:timebound}

Deadline-dependent value also arises in serving systems with a safe fallback \citep{late}. Here the two endpoint comparisons and the fallback decisions can all change on the same row. An answer arriving one instant later can change a timer decision or miss a deadline. This is not a change of grade. For a \emph{fixed} policy, a separate calculation allows timing uncertainty without charging every switch as a full error.

On request $i$, let $\mathcal D_i$ be a nonempty set of possible replacement times. The joint set is their Cartesian product. Keep draft data, including $e_i$, fixed. A replacement grade $y\in\{-c,1\}$ describes the answer if allowed to finish. The caps $(k,\ell,b)$ restrict changes on the old timely reviews exactly as in \cref{sec:signed}, whether the new answer expires or not. At an old late review the new grade is unrestricted. For a lottery $x$ let $A_i(u)$ be the probability of submitting the draft when the service time is $u$, namely the mass on rules with cap strictly below $\min(u,e_i)$. Put $Y_i(u,y)=y\ind\{u<e_i\}$. For each timely draft define the two point gains
\begin{align*}
 a_i(y)&=\min_{u\in\mathcal D_i} A_i(u)\bigl(b_i-Y_i(u,y)\bigr),\\
 p_i(y)&=\min_{u\in\mathcal D_i} (1-A_i(u))\bigl(Y_i(u,y)-b_i\bigr).
\end{align*}
They compare with waiting and with immediate submission, respectively. Only finitely many behaviors occur, even for a continuous set of times.

\begin{proposition}[Sharp bounds for uncertain times]\label[proposition]{prop:timebound}
On the old timely rows sum $a_i$ and $p_i$ at the old grades. On the old late rows add $a_i(1)$ and $p_i(-c)$ respectively. From the first sum subtract the largest total of at most $k$ differences $a_i(-c)-a_i(1)$ on old errors, with at most $\ell$ on spoils. From the second subtract the largest total of at most $b$ differences $p_i(1)-p_i(-c)$ on old correct reviews. The smaller result is the exact guarantee under these timing and grade sets.
\end{proposition}
\begin{proof}
Minimizing over feasible replacements commutes with taking the smaller of the two comparisons. For either one and fixed grades the times can be chosen row by row. The first minimum is nonincreasing in $y$ and the second nondecreasing, since every entry of the corresponding minimum has that property. Thus only fixes can lower the first sum and only regressions the second. Keep the $\ell$ largest spoil differences, merge them with the other fix differences, and take the $k$ largest available. The other sort has only one cap. Each minimizing choice is feasible for the corresponding endpoint, which proves sharpness even if the two worst replacements differ.
\end{proof}

For all positive times, only the first and last timely behaviors and the expired behavior are needed. Indeed $A_i(u)$ is nondecreasing and $Y_i$ is constant on timely returns of a given grade. The last timely behavior uses exactly the cutoffs strictly below $e_i$, since the menu is finite. The first uses those at zero. The expired behavior has the same cutoff decisions as the last timely behavior but zero review payoff. Computing all the row minima needs $O(N|\supp x|)$ operations in this case and the two sorts cost $O(N\log N)$.

\paragraph{Secondary timing test.}
In a separate local plan made during the eight-model run, we added the bound allowing all positive times. We sealed these bounds too before calling the ninth model. Afterwards we computed two further bounds, conditional on its measured times, or allowing either measured time separately on each request. For the latter the updater may switch between the two clocks across requests. Only the original-time and arbitrary-time bounds were available before the last calls. Predictions of the caps and timing assumptions are separate possible sources of failure.

\begin{table}[ht]
\centering\small
\caption{Mean lower bounds over the same 210 policy--triple entries in the delayed analysis, per 1,000 requests. Each column allows the indicated set of times on every request. The new and either columns require the replacement clocks. Realized caps also use the replacement grades.}\label{tab:newclocks}
\begin{tabular}{@{}lrrrr@{}}
\toprule
Caps & Old only & New only & Either & All positive\\
\midrule
Rate & $-81.91$ & $-80.49$ & $-88.95$ & $-308.38$\\
Conditional upper & $-91.25$ & $-90.14$ & $-98.30$ & $-318.74$\\
Realized & $-83.38$ & $-82.46$ & $-90.97$ & $-311.52$\\
\bottomrule
\end{tabular}
\end{table}

All the bounds in \cref{tab:newclocks} were nonpositive, including before averaging. No replay fell below its corresponding bound, comparing the old clock to the old-only column and the new clock to the other columns. The count forecasts still failed. In particular a very low bound can go unviolated even if the hypothesis used to derive it fails. With realized caps, changing from the old to the new clock improved 100 bounds and worsened 48. Allowing either clock on each row was more damaging on average than choosing the worse of the two mean scores. The arbitrary-time guarantee was substantially lower still. These differences concern worst placements at those clocks.

\subsection{Testing the effect of one exclusion again}\label{app:newexclusions}

We added a single-exclusion audit before grading the new calls. It covers all 72 ordered pairs, historical or strict canonical matching, the full set or its restriction to timely draft and review, and every positive budget through the number of editable errors. We used every timer and gate, both endpoints and $c=1/2$. As in \cref{app:pivots}, exact upper certificates rule out most possible deletions. We checked the remaining possibilities individually. The separate shards and their union reuse the same data. Each has the same total number of budget comparisons because the error counts add.

\begin{center}\small
\begin{tabular}{@{}lrrrrrr@{}}
\toprule
Requests & Panels & Budgets & Value up & Becomes positive & Support up & Needs four before\\
\midrule
Combined & 288 & 299,252 & 2 & 1 & 0 & 0\\
h & 288 & 104,952 & 6 & 2 & 0 & 0\\
i & 288 & 100,818 & 3 & 0 & 1 & 0\\
j & 288 & 93,482 & 5 & 3 & 2 & 0\\
\bottomrule
\end{tabular}
\end{center}

The combined data required one, two or three rules in 172,063, 121,205 and 5,984 pooled comparisons respectively. Both value increases there occurred with the \model{SmolLM3-3B} draft and \model{Qwen3.5-9B} review under historical grading at $k=1$. A pure rule remained optimal. On separate shards only three increases in support occurred. All were from one to two, with strict grading at $k=1$, and all used a \model{Phi-4-mini} draft.

\paragraph{A direct test for a one-rule increase at one fix.}
Suppose waiting initially leads or ties, and a pure rule attains the pooled optimum. After excluding the correction of error $i$, let $V_i$ be the best pure guarantee in points. An increase in minimum support occurs exactly when a timer and gate have original discarded error sets $A,B$ with
\[
 A\cap B=\{i\},\quad A\setminus B\ne\varnothing,\quad
 B\setminus A\ne\varnothing,\qquad
                 (S_T+S_G-h)/2>V_i .
\]
Indeed the new game is the pooled one-fix game without that editable error. A pair beating all pure choices must split the charge equally, with no remaining common error and at least one error on each side. Otherwise its charge is the mean of its two pure charges. The original charge must have been strictly larger for the pair to beat $V_i$. Conversely the displayed condition gives a strict improvement by the fair pair. This is a specialization of \cref{eq:pair}. A separate direct check over error types covers all 598,504 singleton exclusions across the two analyses. Waiting initially led on 575 panels. On the other 577 the draft led by at least one correction, making the empty edit worst. The direct check recovered all 12 value increases at $k=1$.

\begin{center}\small
\begin{tabular}{@{}llrrrrrr@{}}
\toprule
Shard and scope & Reviewer & $|A\setminus B|$ & $|B\setminus A|$ & $S_T$ & $S_G$ & $V_i$ & Pair\\
\midrule
i, timely & \model{Qwen2.5-7B} & 23 & 18 & 4.5 & 4.5 & 3 & 3.75\\
j, full & \model{Qwen3.5-4B} & 7 & 15 & 3 & 4 & 2.5 & 2.75\\
j, timely & \model{Qwen3.5-4B} & 7 & 15 & 3 & 3 & 1.5 & 2.25\\
\bottomrule
\end{tabular}
\end{center}

These are total quiz points. Each $V_i$ equals the corresponding original optimum. The two j rows reuse the same pair of model calls. Under historical grading the common error disappears in the first example. In the other two it remains, but a different gate alone guarantees at least 6.5 and 6 points respectively before any exclusion. These restrictions were identified with hindsight. There is no evidence that the updater would actually avoid the one overlapping error.

\paragraph{Remeasurement of the three examples.}
After seeing these increases we repeated all 2,174 calls for the two model pairs on the corresponding shards, including calls that had expired. We used the same inference settings, split each shard into two blocks by a new hash and reversed model order in the second block. We varied the source of clocks independently of the source of grades and confidence, with both calls in a pair taken from the same run for a given factor. We recomputed the menu and the timely subset at each clock choice, keeping the identity of the previously excluded correction fixed. We also tested all other singleton exclusions.

Both grades and the confidence values were unchanged on every call under both grading conventions. On i the number of timely pairs changed from 501 to 508. With the same exclusion the optimum still rose from 3 to 3.75 and required two rules. On j the number of timely pairs remained 491, but the highest interior timer score $S_T$ fell from 3 to 1.5 points in both scopes. The old excluded error was still eligible. The best guarantee stayed at 2.5 on the full set and 1.5 on the timely subset for \emph{every} singleton exclusion. Changing just the clocks reproduces both disappearances. This was a targeted check on the same questions and gives no estimate of how often an increase would recur elsewhere.

\subsection{What can one clock change?}\label{app:localtime}

We used the two runs for a further retrospective check. Both scopes of j use the same model calls, so agreement across them is not replication. In each direction take one timing run as background. On one question at a time replace the draft time, the reviewer time or both by the corresponding times from the other run. Recompute the menu, the eligible set, the pooled game and every one-fix exclusion. We keep the original designation when it is available. It remained available throughout.

\begin{table}[ht]
\centering\small
\caption{One-question substitutions. Entries count substitutions for which excluding the designated fix raises the minimum support from one to two. Each column separately uses every request of the shard, even those originally outside the timely subset.}\label{tab:localtime}
\begin{tabular}{@{}llrrrr@{}}
\toprule
Panel & Background & Requests & Draft only & Review only & Both\\
\midrule
i, timely & Original & 562 & 562 & 553 & 553\\
          & Repeat   & 562 & 562 & 539 & 539\\
j, full   & Original & 525 & 525 & 521 & 521\\
          & Repeat   & 525 & 0   & 0   & 0\\
j, timely & Original & 525 & 525 & 520 & 520\\
          & Repeat   & 525 & 0   & 0   & 0\\
\bottomrule
\end{tabular}
\end{table}

All 9,672 comparisons agreed with a separate sweep over the full menus for the designated exclusion. Screening every other singleton did not add a case with an increase. In every substitution changing whether the increase occurred, the draft and review retained their timely status. An answer need not cross a deadline to change the result. Even on i, where the full repeat retained the increase, some single substitutions eliminated it.

\begin{figure}[htbp]
\centering
\includegraphics[width=\linewidth]{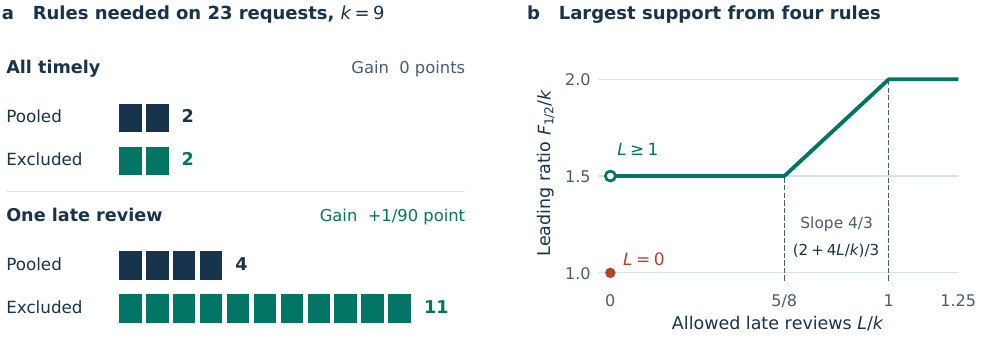}
\caption{Two effects of late reviews at $c=1/2$. (a) On the same 23 requests the support and gain from excluding one update depend on a single deadline. A tie counts as late. Gains are total quiz points. (b) The leading term of the largest post-exclusion minimum given an initial minimum of four, divided by $k$. The solid dot is the limit at $L=0$. The open dot is the limit for $L\ge1$ with $L/k\to0$.}
\label{fig:latecount}
\end{figure}

\paragraph{A fixed-menu test.}
On the full j panel we separately shortened the deadline to the precise review arrival on one timely \emph{correct} review at a time. This mimics the tie in \cref{fig:latecount}. Both the draft and the original return were timely. All cutoffs, decision indicators and eligible errors stay fixed, since the review is correct and its effective time stays the same. The contribution to $S$ of each rule submitting that draft rises by one point. On the original clocks, $40$ of $101$ changes with a correct draft and $8$ of $93$ with a wrong draft eliminated the support increase. In those 48 cases a pure rule already gave $3.5$ points in both games. On the repeated clocks none of the 195 changes restored the increase. This exercise uses exact counterfactual ties. It does not suggest that such ties were observed.

\paragraph{How many substitutions can restore the increase?}
On j fix the draft times from the repeat. Allow each reviewer time to revert to the first run only if it preserves whether the review is timely. Exactly 490 requests have two distinct effective times under this restriction. Both scopes now have fixed grades, gate decisions and editable sets. With the same correction excluded, \emph{exactly three} time substitutions are necessary and sufficient to recover a one-to-two increase. We give the count argument since a comparison of the two complete runs would not establish this.

Write $V_G$ for the best pure gate value after exclusion, including the endpoints. By the intersection test in \cref{app:newexclusions}, a necessary timer score satisfies
\[
                     S_T>2V_G+h-\max_{G}S_G .
\]
For the full panel $(V_G,\max S_G)=(2.5,4)$ in points. On the timely subset it is $(1.5,3)$. The timer must score at least three in either case, by the half-point grid in the first and the $1.5$-point grid in the second. For any specified cutoff a substitution moves its score by $0$ or $\pm1.5$ points, since the timely status is fixed. At a cutoff with repeat score $s$ and $v$ available positive changes, the best score using at most $d$ substitutions is exactly $s+1.5\min(v,d)$.

Use the union of all effective times and zero. The 998 cutoffs on the full panel and 982 on the timely subset include every possible decision. None reaches the required score for $d=2$. An independent sweep over all 490 single changes and $\binom{490}{2}=119{,}805$ pairs per scope also left the reduced game unchanged. At $d=3$, in each scope only 24 cutoffs pass the score test. All start at $-1.5$. Of these, 23 have three positive changes and one has four. The resulting 27 cutoff and subset combinations use just four distinct triples of requests. Direct solution gives the same three successful triples in both scopes out of $\binom{490}{3}=19{,}488{,}280$. In the fourth case the pooled optimum already needs two rules. A second search that also imposed the required single intersection recovered the same three triples.

These are counts under a restricted choice of service times on a selected sample. They give no probability of a change. The experiment also distinguishes two effects of a clock. Changing the rank of a review can change the timer menu. A deadline tie can change the payoffs even when that menu is fixed.

\paragraph{Verification and scope.}
The new measurements total 15,174 scored inference calls before the sensitivity runs. The supplementary files include the local plans, their digests and the order of batches and forecast files. These records provide an internal check on chronology. They are not an external timestamp. We checked the projected policy scores against 120,960 direct replay scores and separately recovered the 420 old-time bounds. The conditional calculation was checked by enumeration of 458,753 binary assignments on 1,240 small population designs, an independent calculation on 807 parameter tests and all 90 forecasts of class counts. Direct enumeration also checked the timing bound on 768 small games with 34,654 admissible vectors. These tests check the calculations. The timing sensitivity checks verify counts, score tests and optima conditional on grouped inputs. Reconstructing the raw model outputs, grading, timing, grouped substitutions, overlap of successful triples across scopes and repeated-player groups requires the underlying records.
\clearpage
\section{A four-rule start when every review arrives on time}\label{app:integral}

The unrestricted maximum of $2k$ with timely reviews in \cref{th:single} starts from one rule. Can we keep its leading constant if the same instance must need four rules in the pooled game? Integrality alone gives the bound $2k$ in \cref{app:match}. The next result uses integrality both before and after the exclusion.

\begin{theorem}[A unit leading constant from four rules]\label[theorem]{th:integer}
On two ordered lists let the minimum optimal support be four under the pooled budget $k$. Suppose the starting scores $s_j=S_j/h$ are integers. After excluding one nonempty placement the minimum optimal support $n$ satisfies
\[
                         n\le \min(2k,k+5).
\]
For every $k\ge8$ there are all-timely tables with all timers and gates, at any penalty $c$, on which every improvement requires at least $k-3$ rules for even $k$ and $k-4$ for odd $k$. Both optima are positive. These examples use at most $2k+1$ requests and also admit exactly calibrated versions on more requests.
\end{theorem}

Consequently the largest minimum after a four-rule start is $k+O(1)$ in the all-timely model. The theorem leaves the additive constant open. It does not apply to the fractional starting scores in \cref{th:frontier}. We prove the upper bound first.

\subsection{A price bound from the old pairs}

Work in correction units. The bound $2k$ was proved in \cref{app:match}. Suppose $n>k+5$. The value increases strictly, since the old optimum is available, so the excluded set $D$ has size $k$. Write $g$ for the old value and $t=-\Delta/h$. By the pooled argument in \cref{app:obstruction}, there are a waiting price $0<q<1$, a level $R=g+(1-q)t$ and pooled conditional edit marginals $f$ with
\[
  f(D)=k-\theta,\quad 0\le\theta<1,\qquad f(U)\le\theta,\qquad
  \lambda_j=R+qf(L_j)-s_j\ge0 .
\]
Here $U$ denotes the remaining errors. Indeed the old certificate would survive deletion if $f(D)\le k-1$. At the minimizing price, two active fair pairs have charges strictly bracketing $t$, and no singleton is active. Each pair hits all of $D$, doubles no outsider, and has both individual slacks $\lambda_j$ zero. These facts use no score grid. In particular, if $J$ members of $D$ are doubled, the pair's score sum is $2R+q(k+J)$. For the two counts $J_+>J_-$ put $d=J_+-J_-$. Hence $qd$ is an integer strictly between zero and $d$, giving
\begin{equation}\label{eq:unit-den}
                         \frac q{1-q}\le d-1 .
\end{equation}

Choose a new optimum with $n$ rules, breaking ties to maximize the sum of their indices along the two lists, ordered by increasing patience. We may keep separate labels for duplicate behaviors, since using two copies is never necessary. Any supported rule has strictly greater starting score than \emph{every} later rule on its list. Otherwise moving its weight to the later rule preserves or improves both guarantees, violating minimality or the tie break.

Let the list lengths on this support be $l\ge m$, so $l+m=n$. Take an optimal vertex of \cref{eq:delete-lp} on the restricted support. All weights are positive. At least $n$ distinct tight edges are needed, at most $m+1$ of them inside, by \cref{app:match}. Thus the outside matching has at least $l-1$ edges. It cannot contain the zero dummy, since at outside level zero only one distinct edge is possible.

Consider either rule $j$ of the higher-charge old pair, even if it is absent from this support. If $i$ supported rules on its list strictly precede it, at most $i+1$ tight outside edges miss $j$. Their ranks on this list belong to $0,\ldots,i$, and each is used at most once. On the other hand at least $i$ members of $D$ miss $j$. For $i>0$ let $a$ be the first supported rule on the list. The tie break, integrality and $\lambda_j=0$ give
\[
 i\le s_a-s_j\le q f(L_a\setminus L_j)
     \le q\bigl(|D\setminus L_j|+\theta\bigr)<|D\setminus L_j|+1 .
\]
The missed inside sets of the two rules are disjoint. Their missed outside sets cover the outside matching. Thus $k-J_+\ge l-3$. With \cref{eq:unit-den} this proves
\begin{equation}\label{eq:unit-old}
                   q/(1-q)\le k-l+2 .
\end{equation}

\subsection{The new price and a path that improves}

\paragraph{At most one exceptional step.}
On the longer list consider the $l-1$ steps between consecutive supported rules. For a step $i$, write $S_i\ge1$ for the drop in $s$ and $D_i$ for the number of inside errors lost from the discarded set. Thus $\sum_i D_i\le k$. At a new optimal dual let $Q$ be the probability on waiting. It is positive since otherwise all supported starting scores are equal. All worst waiting attacks exchange one member of $D$ for one outsider. Indeed the restricted vertex has strict separation and positive maximum outside exposure. Equality in the dual on this support gives
\[
       S_i=Q(D_i-r_i+o_i),\qquad \sum_i r_i\le1,\qquad\sum_i o_i\le1 ,
\]
where $r_i,o_i$ are the conditional probabilities that the dropped and added rows, respectively, lie in this step. The differences of the nested sets are disjoint.

Call a step exceptional if $D_i>S_i$. When $Q=1$ there is at most one, by the bound on $\sum r_i$. Otherwise put $b=1/Q-1>0$. Then $D_i-S_i=b S_i+r_i-o_i>-1$, so integrality gives $D_i\ge S_i$. Write $v$ for the number of exceptional steps and $u=l-1-v$. Since $k\ge u+2v$ and $2(l-1)\ge n-2\ge k+4$, we have $u\ge4$. On ordinary steps $bS_i=o_i-r_i$, so $bu\le1$. If $v\ge2$, summing on exceptional steps gives
\[
       b\sum_{\rm exc} S_i\ge v-1,\qquad
       k\ge u+v+(v-1)u .
\]
This contradicts $k\le2(u+v)-4$, since $(v-2)(u-1)+2>0$. Hence there is at most one exceptional step in either case.

\paragraph{One set of rules pays for the ordinary steps.}
Apply the price-cone decomposition of \cref{lem:path-form} on this same restricted menu, keeping the linear costs of the rays. There are at most two positive-mass rays. Their union is the entire support by minimality. The new value exceeds $g$, so even at the old endpoint mixture with waiting probability $q$ their combined tilted score exceeds $g$. Some ray therefore has score minus $q$ times its certified charge greater than $R$, after normalization. A zero-surcharge ray cannot do this, since its certificate also applies in the pooled game.

Scale the improving ray to unit surcharge. Its weights are one on a set $A$ and zero otherwise. Write $C$ for its unnormalized certified charge and $a_i$ for its exposure counts. Its true pooled charge is at most $C+1$, by increasing the inside cap from $k-1$ to $k$ at those same prices. It is strictly greater than $C$, since otherwise the pooled tilted upper bound would hold. Thus $D$ uniquely maximizes the pooled charge. The minimum inside count exceeds the maximum outside count by at least one. Consequently
\[
 \sum_i f_i a_i\le \sum_{i\in D}a_i-\theta\le C+1-\theta,
 \qquad
 \sum_{j\in A}\lambda_j
     =|A|R+q\sum_i f_i a_i-\sum_{j\in A}s_j < q(1-\theta).
\]

No two consecutive rules of the support on a list can both be absent from $A$. This is immediate if the other ray is absent or has zero surcharge, since in the latter case it selects at most one rule per list. Otherwise use the edge argument of \cref{lem:interlace}. With both surcharges scaled to one the change in each potential is zero or one after orienting the translation upwards. On timers the change of each prefix count is therefore in $\{0,1\}$. On gates the change is the change at $Y_0$ minus the change at $Y_j$, so is in $\{0,1\}$ throughout or in $\{-1,0\}$ throughout. Two consecutive selections exclusive to the other ray would change a prefix difference by two. If the ray weights coincide the assertion is immediate.

Cut the longer list at the exceptional step if present, leaving at most two segments. In each segment keep the interval from its first rule to its last rule in $A$, skipping an empty interval. We lose at most one final rule per segment and the exceptional step, hence cover at least $l-4$ steps. For an interval with endpoints $a,j$ the score drop $S=s_a-s_j$ is at least its number of steps. Since no step in it is exceptional,
\[
 S\le q f(L_a\setminus L_j)+\lambda_j
   \le qS+q f\bigl(U\cap(L_a\setminus L_j)\bigr)+\lambda_j .
\]
The intervals use disjoint rows and distinct final rules in $A$. Summing and applying the slack bound gives
\[
              (1-q)(l-4)<q\theta+q(1-\theta)=q .
\]
Now \cref{eq:unit-old} implies $2l<k+6$, contrary to $2l\ge n\ge k+6$. This proves the upper bound.

\subsection{A matching leading term on a single table}

Let $m\ge3$, $e\in\{0,1\}$, $B=m+2+e$, $k=m+B$, $L=1+e$ and $t=(k+1+L)/2=m+2+e$. There are $m$ interior timers and $m-1$ interior gates. As before a row $(i,j)$ has duration $i+1$, a common deadline after all returns, and a confidence strictly increasing in $j$. Thus all cutoffs give precisely the two lists and the endpoints. Use the following rows.
\begin{center}
\begin{tabular}{lllr}
\toprule
Group & Ranks & Outcome & Copies per rank\\
\midrule
$D_i$, $1\le i\le m$ & $(i,m-i)$ & spoil & 1\\
$D_*$ & $(m,m-2)$ & spoil & $B$\\
$U_0$ & $(0,m-1)$ & spoil & 2\\
$U_i$, $1\le i<m$ & $(i,m-1-i)$ & both wrong & 1\\
 & $(0,m-2)$ & repair & 1\\
 & $(0,0)$ & repair & $k+1-t$\\
\bottomrule
\end{tabular}
\end{center}
Exclude just the $k$ rows in $D$, including all copies in $D_*$. There are $2k+1-e$ requests. Immediate submission leads waiting by $t$ corrections. If a rule hits $d_j$ rows of $D$, then $s_j=d_j$ on timers, $s_j=d_j+1$ on gates except for $s_{G_{m-1}}=d_{G_{m-1}}+2$.

\paragraph{Four before.}
Put $q=1-1/B$, $g=1-L/(2B)$ and $R=g+(1-q)t$. For $w_j=R+qd_j-s_j$ the table gives
\[
 w_{T_i}=\frac{B-m+1+2(i-1)}{2B}\quad(1\le i\le m),\qquad
 w_{G_{m-r}}=-w_{T_r}\quad(1\le r<m).
\]
All timer slacks are positive. A gate can be charged at least one more than $d_j$ since it hits an outsider and misses a member of $D$, and $w_{T_r}<q$ for $r<m$. The endpoints give nonpositive gains at this price. No pure rule is active.

For the pair $(T_i,G_{m-r})$ the sum of these two slacks is $(i-r)/B$. If $i>r$ this is positive. If $i<r$ the pair doubles an outsider while at least one member of $D$ is hit only once. Exchanging those two rows increases the unnormalized charge by one, and $q>(r-i)/B$. At $i=r$ the set $D$ is a maximizer. The active pairs are therefore exactly $(T_i,G_{m-i})$, $1\le i<m$. The first has charge $(k+1)/2$, and all others have charge $(k+1+B)/2$. They are disjoint and strictly bracket $t$. Mixing the first and second with mass $L/B$ on the second attains $g$, since they share a top set. The elementary decomposition within any optimal support now requires four rules.

\paragraph{All interior rules after.}
Every improvement on $g$ requires strict separation of $D$ and $U$, including if endpoints are used. Comparing $D_i$ to $U_{i-1}$ forces positive weight on $T_i$. Comparing $D_i$ to $U_i$ for $i<m$ forces positive weight on $G_{m-i}$. The endpoints cancel in all these differences.

For an explicit improvement let
\[
 C=(2m-3)B-m-1,\qquad \delta=L/C,\qquad
 a=\frac{1-(2m-3)\delta}{2}.
\]
Give $T_1,G_{m-1}$ mass $a$ each and all other interior rules mass $\delta$ each. Since $C>(2m-1)L$, all weights are positive. Every $U$ row has exposure $z=(1-\delta)/2$, and the exposures of $D_2,\ldots,D_m$ equal $z+\delta$. The two exceptional exposures $1-(m-1)\delta$ on $D_1$ and $1-a$ on $D_*$ are larger. The maximum charge after deletion is therefore
\[
    1-(m-1)\delta+(m-1)(z+\delta)+B(1-a)-\delta
        =(k+1+C\delta)/2=t .
\]

To certify the gain write
\[
 Q=1-\frac{2m-4}{C},\qquad A=\frac{B-m-1}{C},\qquad
 Q-q=A/B>0 .
\]
At waiting probability $Q$, assign unconditional drop probabilities $A$ to each of $D_2,\ldots,D_{m-1}$ and $Q-(m-2)A$ to $D_m$. Set the unconditional addition probabilities to
\[
 y_1=1-Q,\qquad y_i=1-Q+A\ (2\le i<m),\qquad
 y_0=Q-\sum_{i=1}^{m-1}y_i .
\]
These probabilities are positive. For instance $2y_0=2-(k-1)(1-Q)>0$. Split $y_0$ evenly among its copies. Both lists sum to $Q$, so these swaps can be made independently conditional on waiting. Use the draft bound otherwise. All chosen comparisons tie on the displayed lottery.

Subtracting the resulting hit prices from $s_j$ gives a common level on the interior rules. Indeed the successive timer price differences are $Q+y_1=1$ and $Q-A+y_i=1$ for $2\le i<m$. The gate differences starting at the last gate and moving backwards are $(B+1)Q-A+y_1=B$ and $Q-A+y_i=1$ for $2\le i\le m-2$. The level agrees across lists by $2y_0=2-(k-1)(1-Q)$. Evaluating at the first fair pair, whose charge is unchanged by every priced swap, gives the new value
\[
                        g+(Q-q)L/2>g .
\]
No endpoint can raise this positive upper bound. Thus the exact new minimum is $2m-1=k-3-e$ and all intermediate limits from four give exactly $g$. For $k=8$ the $17$ requests give $9/10$ and $10/11$ corrections.

\paragraph{Calibrating the same construction.}
The columns at gate ranks $0,m-2,m-1$ have empirical frequencies $1/(m+3),(B+1)/(B+3),1$. Each other column has one correct draft and one wrong draft. Assign those $m-3$ columns the cheapest distinct interior reduced fractions in increasing order as in \cref{cor:calibrated-loss}. All fit strictly between the first two displayed frequencies. Indeed the fractions $1/d,(d-1)/d$ for $2\le d\le\lfloor m/2\rfloor+1$ already supply enough distinct candidates, so the chosen denominators are at most $\lfloor m/2\rfloor+1$. For a chosen $p/d$ add $p-1$ unchanged right and $d-p-1$ unchanged wrong answers at timer rank zero in its column. The new errors are dominated by $U_0$. The old lower certificate still works since every added error is hit at most once by each active pair. The new lower certificate still works since each added exposure is at most $z$. Old attacks remain available for both upper bounds. The comparison forcing every interior rule is unchanged. The calibrated version uses $Q(m-3)+O(m)$ requests, with $Q(\cdot)$ the denominator sum in \cref{cor:calibrated-loss}.

\paragraph{Checks.}
The supplementary code checks both price certificates against actions generated from literal requests for $8\le k\le55$. For $8\le k\le13$ it also solves $622$ rational matrix games including three-rule restrictions and every single interior omission. The column subsets used for upper bounds consist of actual updates. Direct sorting checks the matching lower bounds against the full uncertainty sets.
\clearpage
\section{How many late reviews change the leading term?}\label{app:latecount}

Call a review late if the draft is timely but the review would miss the deadline. For fixed penalty $c$, let $F_c(k,L)$ be the largest minimum optimal support after a single exclusion among tables on two lists that need exactly four rules before it and have at most $L$ late reviews. Allow any number of timely rows. Write $L=\infty$ for no limit. We give the answer up to a bounded additive error, including when $L$ varies with $k$. All the examples can use all timer and gate cutoffs.

A late review has one special feature. In correction units its contribution on a request where the draft is used is either $\rho=1/(1+c)$ or $\rho-1$. The fractional part is the same. For $c>0$ and $L\ge1$, write $\|v\|$ for distance to the nearest integer and put
\begin{equation}\label{eq:nearestlate}
 \eta_L=\inf_{\substack{1\le j\le L\\j\rho\notin\mathbb Z}}\|j\rho\|,
 \qquad A(k,L)=\frac{2k}{1+\eta_L}.
\end{equation}
The index $j$ is an integer. Exact integer hits are excluded. For finite $L$ the infimum is attained.

\begin{theorem}[Penalty and number of late reviews]\label[theorem]{th:latecount}
As $k$ tends to infinity, the following errors are bounded independently of $L$.
\begin{enumerate}
\item If $L=0$ or $c=0$ then $F_c(k,L)=k+O(1)$.
\item For $L\ge1$ and either an irrational penalty or $c=1$,
\[
                   F_c(k,L)=A(k,L)+O(1).
\]
\item For every other positive rational $c=a/b$ in lowest terms let $M=a+b$. Define
\[
 (P,\nu)=\begin{cases}(b,1)&b\ge2,\\(2,2)&b=1,\end{cases}
 \qquad W=\frac{M}{\gcd(M,P)}.
\]
For $L\ge1$,
\begin{equation}\label{eq:lateshape}
 F_c(k,L)=
 \min\left\{2k,\ \max\left\{A(k,L),\
                   \frac{2(k+(W-1)L/\nu)}{W}\right\}\right\}
                   +O_c(1).
\end{equation}
\end{enumerate}
In particular, for $c>0$ one late review gives $2k/(1+\min\{\rho,1-\rho\})+O(1)$. With no limit on late reviews the leading term is $k$ at $c=0$, $4k/3$ at $c=1$ and $2k$ at every other penalty.
\end{theorem}

The lower bounds require the indicated support even for a strict improvement on the pooled optimum, up to the same additive errors. They use $O_c(k)$ requests. There is no sign restriction on either optimum. At $c=1/2$ both optima in the lower bounds can always be positive.

\paragraph{Two penalties with the same score grid.}
At $c=1/2$ and $c=2$ the grid in correction units is the same and $A(k,L)=3k/2$ for every positive $L$. Yet at $c=1/2$ the leading term rises above $3k/2$ when $L$ exceeds $5k/8$ and reaches $2k$ at $L=k$. At $c=2$ the corresponding thresholds are $5k/4$ and $2k$. The difference is the number of late reviews needed to realize one particular fractional score increment. These are extrema over different tables at each limit. They need not describe the effect of changing a deadline on a specified table.

\paragraph{When a vanishing fraction suffices.}
If $L$ tends to infinity but $L/k$ tends to zero, the limiting ratio $F_c(k,L)/k$ is two for any fixed irrational penalty. For positive rational penalties it is $2M/(M+1)$. Indeed the nearest nonzero distance eventually equals $1/M$ on a rational grid. For an irrational $\rho$, the $L+1$ distinct fractional parts of $0,\rho,\ldots,L\rho$ have a circular gap at most $1/(L+1)$. The claim concerns an exact score in a worst-case model. Rounding a penalty can change the feasible ties.

\subsection{Two prices and the score increments}\label{app:lategaps}

We use the notation of \cref{app:integral}. The longer supported list has length $l$, the shorter has length $m$, and $n=l+m$. It suffices to consider $n>4$ and $l\ge4$. In particular the new value strictly improves, and the outside level is positive. The pooled waiting probability is $q$, the new one is $Q$, and the difference in doubled counts between the two straddling old pairs is $d$. We collect the parts of the earlier proof that require no score grid.

\paragraph{The doubled counts are limited by the new matchings.}
At the restricted vertex let $v$ and $z_*$ count distinct tight inside and outside edges respectively. Both are at least $l-1$, since each is at most $m+1$ and $v+z_*\ge n$. Suppose a rule in the higher old pair has $i$ supported predecessors on a list of length $h_0$. It misses at most $i+1$ tight outside ranks, as before. Of the $i$ ranks strictly below $i$, at most $h_0+1-v$ are absent from the inside matching. Thus the rule misses at least $i-(h_0+1-v)$ distinct inside edges. For an edge represented by several rows fix one representative. The two rules miss disjoint sets of inside representatives and their missed outside sets cover all tight outside edges. Adding gives
\begin{equation}\label{eq:latematch}
 k-J_+\ge z_*-2-(n+2-2v)\ge v-4\ge l-5,
 \qquad d\le k-l+5 .
\end{equation}
No old rule has to belong to the new support.

\paragraph{Approximating a common price.}
As in \cref{app:integral}, let $S_i>0$ be the score drop in correction units and $D_i$ the number of inside errors lost on a step of the longer list. The drop and addition probabilities give
\begin{equation}\label{eq:newdiff}
 S_i=Q(D_i-r_i+o_i),\qquad
 \sum_i |S_i-QD_i|\le2Q,\qquad \sum_i D_i\le k .
\end{equation}
Suppose all but $h_0$ steps have $S_i=\gamma D_i$ for some $\gamma>0$. Then
\begin{equation}\label{eq:oldapprox}
                     |q-\gamma|(l-2h_0-2)<q .
\end{equation}
To see this, use the improving ray $A$ of \cref{app:integral}. The bounds $\sum_{j\in A}\lambda_j<q(1-\theta)$ and the absence of two consecutive omissions use only integral \emph{hit counts}, not integral scores. Cut at the exceptional steps. When $\gamma>q$ take the intervals from the first rule to the last selected rule in each segment. For such an interval from $a$ to $j$, with $D'$ lost inside rows, we have
\[
       (\gamma-q)D'\le\lambda_j+q f\big(U\cap(L_a\setminus L_j)\big).
\]
When $\gamma<q$, take intervals from the first selected rule to the last rule. The reverse difference is bounded by
\[
       (q-\gamma)D'\le\lambda_a+
                    q\sum_{u\in D\cap(L_a\setminus L_j)}(1-f_u).
\]
In either case skip segments with no selected rule. Each has at most one rule. The retained intervals cover at least $l-2h_0-2$ steps, each losing at least one inside row. The extra terms on the right sum to at most $q\theta$. This proves \cref{eq:oldapprox}, including the immediate case $\gamma=q$.

\paragraph{A bound when the residues are distinct.}
The straddling old pairs cannot be ordered the same way on both lists. Otherwise both crossed pairs would hit all of $D$ because the later pair does, and double no outsider because the earlier pair does not. The sum of their tilted scores would be unchanged. Both would be active and each would share a rule with both straddling pairs. This contradicts the four-rule minimum. An active choice at charge $t$ suffices alone and two straddling ones sharing a rule need at most three.

Thus the two old pairs differ in their hit count on \emph{each} request by at most one. The score difference $qd$ is an integer plus $j\rho$ for a signed integer $j$ with $|j|\le L$. Since $q<1$, this gives
\begin{equation}\label{eq:lateodds}
                    (1-q)d\ge\eta_L .
\end{equation}
An integer $qd$ gives the stronger bound one.

Suppose the $L+1$ residues of $0,\rho,\ldots,L\rho$ are distinct. Their circular gaps give $\eta_L\le1/(L+1)$. We show $n\le A(k,L)+O(1)$. If $L>k/6$, then $2k-A(k,L)\le 2k/(L+1)<12$ and the general upper bound suffices. Otherwise discard at most $L$ steps of the longer list containing late reviews. Let $s$ be the number of remaining steps. If $2s<k+4$, then $n\le2l<k+2L+6\le4k/3+6$. Here $A(k,L)\ge4k/3$.

For $2s\ge k+4$ apply the exceptional-step argument of \cref{app:integral} to these $s$ steps. Their score drops are positive integers and their total inside count is at most $k$. Thus at most one has $D_i>S_i$. Cutting at the late steps and this possible exception leaves at least $l-2L-4$ steps in the forward intervals used in \cref{eq:oldapprox}. On each such interval the total score drop is at least both the number of steps and the inside count. The forward slack bound gives
\[
               l-2L-4<\frac q{1-q}\le\frac{k-l+5}{\eta_L}-1 .
\]
Multiplying by $\eta_L$ and using $L\eta_L\le1$ proves the assertion. This covers every finite $L$ at an irrational penalty, and $L<M$ for a rational penalty with $M=a+b$. At an irrational penalty $\eta_\infty=0$ and the unrestricted upper bound suffices.

\subsection{When the old price is on the grid}\label{app:pricerigidity}

\begin{lemma}[The lowest positive grid price is impossible]\label[lemma]{lem:lowest}
If $M s_j$ is integral on the whole menu, an old minimum of four followed by a strict improvement is impossible at an optimal old price $q=1/M$.
\end{lemma}
\begin{proof}
Let $A$ be the improving unit ray, of common price $u$ and surcharge one. Write $a_i$ for the number of its rules hitting error $i$ and $C$ for its unnormalized charge certificate. The identity
\[
 \sum_{i\in D}a_i-C
   =1-\sum_{i\in D}(u+1-a_i)_+ -\sum_{i\in U}(a_i-u)_+
\]
and strict positivity of the left side give $a_i\ge u+1$ inside and $a_i\le u$ outside. Here $u$ is an integer by \cref{lem:path-form}. Put
\[
               w_j=M(R+q|D\cap L_j|-s_j).
\]
Each $w_j$ is a half-integer since an active pair gives $2MR\in\mathbb Z$. The sum of the $w_j$ on $A$ is strictly less than one by its strict improvement at $q$.

Use the alternating order in \cref{eq:alt}, indexing each list within $A$. Every adjacent pair has index sum $u+1$ or $u+2$. It cannot miss an inside row or double an outsider by the count inequalities just proved. Its two $w$ values therefore have nonnegative integer sum, zero exactly when the pair is active. Each endpoint of the path is either a first rule with the opposite list of length $u$, hitting every member of $D$, or a last rule at index $u+1$, hitting no outsider. Its pure charge is exactly its count on $D$, so its $w$ is strictly positive since no singleton is active.

An even path is impossible. Leaving both endpoints unmatched and pairing the remaining neighbors gives total at least one. For an odd path suppose timers have length $u+1$. Pair the neighbors leaving first one endpoint, then the other unmatched. Each endpoint has $w=1/2$ and all adjacent pairs are active. Thus every selected timer has $w=1/2$ and every selected gate has $w=-1/2$.

For any other timer with $i$ selected predecessors, if $1\le i\le u$ pair it with selected gate $u+1-i$. Every inside row it misses has gate rank at least $u+1-i$. Every outsider it hits has gate rank at most $u-i$. Thus $D$ is a top set and the timer has $w\ge1/2$. At $i=0,u+1$ the pure charge is exact and gives the same bound. For any other gate with $0\le i\le u$ selected predecessors the identical pairing with timer $u+1-i$ is always available and gives $w\ge-1/2$.

Every active pair in the original menu must attain both of these bounds. Its gate therefore belongs to an active pair with a selected timer. All active pairs are connected through shared rules along the alternating path, including when the path is a single timer. Two connected active pairs cannot strictly straddle $t$ without an active pair at $t$ or two adjacent straddling pairs. Neither is consistent with four rules.
\end{proof}

\paragraph{An upper bound uniform in the late count.}
Take a positive rational $c$, writing $c=a/b$ in lowest terms and $M=a+b$. Suppose $n>2Mk/(M+1)$, since otherwise the desired upper bounds hold. On the longer list $MS_i$ is a positive integer. At most $M$ steps can have $D_i=0$, since each requires $o_i\ge1/M$. The number $u$ of steps with $D_i=1$ is therefore at least
\[
              2(l-1)-k-2M\ge \frac{M-1}{M+1}k-O_M(1).
\]
For sufficiently large $k$, let $\gamma=P/M$ be the closest point to $Q$ among $P=1,\ldots,M$. Since each unit step has drop at least $1/M$ on this grid, \cref{eq:newdiff} gives $|Q-\gamma|\le 2/u$. It follows that
\[
         \sum_i |S_i-\gamma D_i|\le 2+2k/u=O_M(1).
\]
Each nonzero summand is at least $1/M$. Hence \cref{eq:oldapprox} applies with only $O_M(1)$ exceptional steps.

If $q\ne\gamma$, the integrality of $Mqd$ gives $|q-\gamma|\ge1/(Md)$. By \cref{eq:oldapprox,eq:latematch},
\[
                    l\le M d+O_M(1)\le M(k-l)+O_M(1).
\]
This proves $n\le2Mk/(M+1)+O_M(1)$ in that case. If $q=\gamma$, then $1\le P<M$ and \cref{lem:lowest} rules out $P=1$. For $c=1$ this exhausts the possibilities, giving $4k/3+O(1)$ irrespective of the number of late rows.

For $M\ge3$ let $L_i$ count the late reviews in a step, so that $\sum L_i\le L$. To avoid confusion with the fixed parameter $P$ in the theorem, denote the numerator of the common price by $v=Mq$ in what follows. On all nonexceptional steps
\begin{equation}\label{eq:latemod}
                   v D_i = M S_i\equiv b L_i\pmod M .
\end{equation}
If $b\ge2$ and $v=b$, a step with $L_i=0$ requires $D_i\ge M$. Thus $D_i+(M-1)L_i\ge M$. Summing gives the second expression inside the maximum in \cref{eq:lateshape}. If $b\ge2$ and $v\ne b$, every nonexceptional unit step requires at least two late rows. Hence
\[
                L\ge 2u-O_M(1)
                       \ge \frac{2(M-1)}{M+1} k-O_M(1)
                       \ge k-O_M(1).
\]
Now the general bound $2k+2$ suffices.

Suppose $b=1$. If $v=2$, then
\[
                    D_i+(W-1)L_i/2\ge W,\qquad W=M/\gcd(M,2).
\]
Indeed a zero late count requires $D_i\ge W$. A count of one is possible only for odd $M$ and then $D_i\ge(M+1)/2$. Higher counts suffice since $D_i\ge1$. Summing proves the desired bound. If $v\ge3$ then each nonexceptional unit step needs at least three late rows. For $M\ge5$ this gives $L\ge 3(M-1)k/(M+1)-O_M(1)\ge2k-O_M(1)$, enough for the trivial bound. For $M=4$ we have $W=2$ and $L\ge3(2l-k)-O(1)$, giving $n\le k+L/3+O(1)\le k+L/2+O(1)$. For $M=3$ there is no such $v$.

For $L\ge M$ the nearest nonzero distance is $1/M$, so these bounds complete the upper proof on a rational grid. For $1\le L<M$, the second term inside the maximum in \cref{eq:lateshape} is at most $k+O_M(1)$, and the earlier distinct-residue argument is sufficient. With no late rows, or with $c=0$, all scores are integral and \cref{th:integer} gives both bounds.

\subsection{Realizing the nearest nonzero residue}\label{app:lateplateau}

Choose $1\le j\le\min(L,k)$ giving the nearest nonzero distance $\eta=\|j\rho\|$. For rational penalties this suffices once $k\ge M$. In the irrational case, if $L>k$ then $\eta\le1/(k+1)$, so replacing $\eta_L$ by $\eta$ costs at most two in $A(k,L)$. The constructions must allow $\eta$ to approach zero. We use different rows for the two signs of the residue.

As in \cref{app:integral}, a cell $(i,v)$ gives the ranks on the timer and gate lists. Timely rows have duration $i+1$ and a common deadline beyond the last duration. A late row in this cell has deadline $i+1$ and duration $i+2$, with the same effective time and confidence rank. At any cell, $j$ late reviews, of which $\lfloor j\rho\rfloor$ have wrong drafts, contribute the fractional part of $j\rho$ when hit.

\paragraph{Fractional part $1-\eta$.}
This case includes one late review at $0<c\le1$. Start from the table in \cref{app:integral}, now with
\[
 B=\max\left\{4,\left\lfloor\frac{\eta(k+1)}{1+\eta}\right\rfloor+1\right\},
 \qquad m=k-B.
\]
Thus $B>\eta(m+1)$ and $B=\eta m+O(1)$. At $(m,m-2)$ add the $j$ late reviews. Adjust only the repair count at $(0,0)$ so that the draft lead $t$ satisfies $0<\tau=2t-k-1\le2$. This is possible by subtracting whole units from $k+2-\eta$.

Each interior timer now has score $d_i+1-\eta$, the gates except the last have $d_i+2-\eta$, and the last gate has $d_i+2$, where $d_i$ again counts hits on $D$. At
\[
 q=1-\eta/B,\qquad g=(3-\eta)/2-\eta\tau/(2B)
\]
the slacks of \cref{app:integral} become
\[
 w_{T_i}=\frac{1-\eta(m-1)/B}{2}+(i-1)\eta/B,\qquad
 w_{G_{m-r}}=-w_{T_r}\quad(1\le r<m).
\]
The timer slacks are positive and $w_{T_{m-1}}<q$. The same one-row exchange for $i<r$ costs more than $(r-i)\eta/B$. The active pairs are again exactly the disjoint pairs with $i=r$. The first and second attain $g$ with mass $\tau/B$ on the second.

Put $C=(2m-3)B-m-1$ and $\delta=\tau/C$. For $m$ sufficiently large, $C>(2m-1)\tau$ even at $B=4$. Use the lottery of \cref{app:integral} with these masses. The maximum remaining charge is again $t$ and the guaranteed improvement is
\[
                       \frac{\delta}{2}\left(1-\frac{(m+1)\eta}{B}\right)>0 .
\]
Indeed the sum of the inside exposures is $t+\delta$, the total timer mass is $(1+\delta)/2$ and the last gate has mass $(1-(2m-3)\delta)/2$. Substituting the score offsets gives the display. Strict separation still forces all $2m-1=2k/(1+\eta)+O(1)$ interior rules for any improvement. Both guarantees are positive.

\paragraph{Exact value in a small example.}
The construction also works at $c=1/2$, $j=1$, $k=9$, $B=3$, $m=6$. It gives $34/27$ and $19/15$ in correction units on 23 requests. To certify the latter, use the swap probabilities of \cref{app:integral} with $Q=9/10$, $A=1/30$ and $\delta=1/15$. The positive unconditional drop probabilities are $1/30$ on each of $D_2,\ldots,D_5$ and $23/30$ on $D_6$. The addition probabilities are $y_0=4/15$ shared equally by its copies, $y_1=1/10$ and $y_i=2/15$ for $2\le i\le5$. Each list sums to $9/10$. The timer differences are one. The first backward gate difference is $(B+1)Q-A+y_1=B+1-\eta$ and the others are one. The identity $2y_0=1+\eta-(k-1)(1-Q)$ equates the intercepts. Thus every interior rule has the same payoff against this certificate and the endpoints give at most zero.

\paragraph{Changing only one deadline.}
There is a direct comparison on the same requests if a correct answer may tie its deadline. In the $j=1$ construction with $0<c<1$, the late row at $(m,m-2)$ has a correct draft. Give it a correct review of duration $m+1$ and deadline $m+1$ instead of a strictly slower review. It still earns zero when awaited. Now extend just this deadline by any $\varepsilon>0$. The effective time $\min(d_i,e_i)$ remains $m+1$. Every rule has the same decisions, all answers and durations are fixed, and the edit universe and excluded set are unchanged. The row is now a timely agreement. The new draft lead is $t'=t-(1-\eta)\le(k+1)/2$. Indeed $t'$ is integral and $t\le (k+1)/2+1$ with $1-\eta>1/2$.

Both optima on this all-timely table have value one and minimum support two. To see this, the excess of the starting score over the hit count on $D$ is zero on timers, one on gates and two on the last gate. Each gate can be charged for at least one additional error and the last gate for two, by the copies of $U_0$. Thus no pure rule earns a positive guarantee. Each cross-list pair earns at most one since $D$ is a feasible charge, and the first timer paired with the last gate attains one since $t'\le(k+1)/2$. For the upper bound after deletion it suffices to rule out a strict improvement. Remove any endpoint mass from an improving policy and renormalize. Write $p$ for total timer mass and $w$ for the last gate mass. The strict separation gap is at most the exposure of $D_m$ minus that of $U_0$, namely $p-(1-p)$. Thus the attacked waiting comparison is at most
\[
                   1-p+w+p-(1-p)\le1 .
\]
An improving policy is impossible. Nor can any pure rule reach one after deletion, since any increase over its old score due to the deletion requires strict separation, which forces every interior action.

In the $23$-request example, moving that single deadline back to the tie changes the two minimum supports from $(2,2)$ to $(4,11)$. At the tie the eleven-rule optimum beats the four-rule value by only $1/135$ of a correction, or $1/90$ of a point. In total points the best guarantees at limits one, two and three are $1,11/6,89/48$. At every limit from four through ten the guarantee is $17/9$. The exclusion cannot affect any of these scores because strict separation requires eleven rules. With the extra time the values are zero at one rule and $3/2$ from two rules on. The supplementary check evaluates the actual scores against the better endpoint for all $50,643$ pooled updates and $50,642$ remaining updates in each timing condition. It also verifies upper bounds by rational matrix games, including all 286 triples and all 11 interior omissions at the tie.

\paragraph{Fractional part $\eta<1/2$.}
The position of the late rows must change. We give two versions, selected by a strict inequality to keep the relevant pure rules inactive in the pooled game. Put
\[
 B=\max\left\{12,\left\lfloor\frac{\eta(k-2)}{1+\eta}\right\rfloor+1\right\}.
\]
If $B=\eta(k-1)$ increase it by one. Define
\[
 z=\ind\{B>\eta(k-1)\},\quad m=k-B-2+2z,\quad
 n_0=m-z,\quad p=\lfloor m/2\rfloor,\quad
 \epsilon=\eta/B,\quad q=1-\epsilon.
\]
In both versions $\epsilon m<1$. Indeed for $z=0$ this is the choice of the floor. For $z=1$ use $m=k-B<k-1$. We have $m=k/(1+\eta)+O(1)$ uniformly in $\eta$.

Use $n_0$ timers and $n_0$ gates besides the endpoints. The following rows specify the table before adding the late reviews and repairs.
\begin{center}
\small
\begin{tabular}{@{}llllr@{}}
\toprule
Group & Rank & Range & Outcome & Copies\\
\midrule
$D_i$ & $(i,m-i)$ & $z\le i\le n_0$ & spoil & 1\\
$D_*$ & $(n_0,m-1-p)$ & & spoil & $B$\\
$D_\circ$ & $(p,m-1-p)$ & & both wrong & 1\\
$U_i$ & $(i,m-1-i)$ & $0\le i<m,\ i\ne p$ & both wrong & 1\\
$U$ & $(0,n_0),(n_0,0)$ & & spoil & $z$ each\\
\bottomrule
\end{tabular}
\end{center}
Delete the $k$ inside rows as one set. Put the $j$ late reviews at $(p,n_0)$ with total contribution $\eta$. Add timely repairs at $(0,0)$ to reduce $k-1+2z+\eta$ to a draft lead $t$ satisfying $0<\tau=2t-k-1\le2$. This keeps the same interior rules. As usual $d_v$ counts inside hits of rule $v$. Thus
\[
 s_{T_i}=d_{T_i}+z+(\eta-1)\ind\{i\le p\},\qquad
 s_{G_{m-r}}=d_{G_{m-r}}+z+\eta-\ind\{r>p\}.
\]

\paragraph{Why the old optimum needs four.}
Let $g=z+\eta-1/2-\epsilon\tau/2$ and $R=g+\epsilon t$. The slacks $R+qd_v-s_v$ are $w_i$ on $T_i$ and $-w_r$ on $G_{m-r}$, with
\begin{equation}\label{eq:residue-slack}
 w_i=\frac{1-\epsilon(m+B+1)}2+\epsilon i
                    -(1-\eta-\epsilon)\ind\{i>p\}\quad(0\le i\le m).
\end{equation}
The endpoints of the menu have tilted scores below $R$. Indeed $R>0$ since either $z=1$ or $\epsilon(k-1)>1$, and $t<qk$ for large $k$. When $z=0$, $w_m=-w_0>0$ because $\epsilon(k-1)>1$. When $z=1$, $w_1=-w_{m-1}>0$ because $\epsilon(k-1)<1$. These are the pure rules with no increase in charge over $d_v$. Every other interior rule misses at least one inside row and hits an outsider. Its charge increases by at least one, sufficient for strictness since $|w_i|\le1/2<q$ by the formula. To check this bound one need only evaluate $0,p,p+1,m$.

For a fair pair $(T_i,G_{m-r})$ take $1\le i\le n_0$ and $z\le r<m$. At $i=r$ it covers all inside rows and doubles no outsider, so it is active. Its charge is $(k+1+B\ind\{i>p\})/2$. Otherwise its summed slack using $D$ is $w_i-w_r$. We check strictness even across the break at $p$.
\begin{itemize}
\item If $i<r$, it doubles an outsider at some rank $i,\ldots,r-1$ unless $i=p,r=p+1$. At least one inside row is hit at most once, so a swap adds at least one to the unnormalized charge. This suffices because $w_i-w_r\ge-(r-i)\epsilon>-q$. In the exceptional case $w_p-w_{p+1}=1-\eta-2\epsilon>0$.
\item If $i>r$, the difference is positive unless $i>p\ge r$. Across that break the pair misses $D_\circ$ and its summed slack exceeds $-q$. It hits an outsider except at $z=0$, $i=m,r=0$, where the summed slack is already positive. Again one swap suffices.
\end{itemize}
Each pair involving a menu endpoint has linear charge between its two rules and is inactive. The disjoint active pairs strictly straddle $t$, share the top set $D$, and attain $g$ by mixing. This gives the four-rule minimum.

\paragraph{Why the exclusion helps.}
The differences between the exposures of $D_i$ and $U_{i-1}$ force every timer except $T_{p+1}$ for strict separation. The differences with $U_i$ force every gate except $G_{m-p}$. Let $A$ be these $2n_0-2$ forced rules. With unit weights on $A$, every outsider has count $m-2$. All inside rows have count $m-1$ except the $B$ copies of $D_*$, whose counts are larger by $n_0-1-p$. The normalized charge after deletion is therefore
\[
       h_A=\frac{k(m-1)+B(n_0-1-p)-1}{2(n_0-1)}>t.
\]
For the inequality use $B\ge12$, $p=\lfloor m/2\rfloor$ and $2t\le k+3$ for sufficiently large $m$. Summing \cref{eq:residue-slack} over $A$ cancels the common indices, leaving $w_p-w_{p+1}$ and, if $z=0$, $w_m-w_0$. The excess in tilted score over $R$, multiplied by $|A|$, is the one-swap benefit $q$ less this sum, namely
\[
             \begin{cases}1-\epsilon m&z=0,\\ \eta+\epsilon&z=1.\end{cases}
\]
Both are positive. Mix the uniform lottery on $A$ with $(T_1,G_{m-1})$ at charge $(k+1)/2$ to give charge $t$. Indeed this pair hits every outsider once, hits $D_1$ twice and hits every other inside row once. A swap from $D_2$ to $U_0$ is worst for both choices after deletion. Thus charge is linear on their mixture and the tilted improvement gives a strict gain. This proves the required lower bound $2n_0-2=2k/(1+\eta)+O(1)$. For $z=0$ the old value is negative. The support bound here concerns improvement over that value.

\subsection{Using many late rows with positive guarantees}\label{app:lateline}

Take the rational case with $M\ge3$ in \cref{th:latecount}. We realize the second term in the maximum up to a bounded error and the overall ceiling. The construction keeps both guarantees positive. Work in units of $1/M$ of a correction, marking scaled scores with a star. Thus a timely spoil contributes $M$, a late right draft contributes $b$, and a late wrong draft contributes $-a$ when hit.

\paragraph{The rows and a divisibility choice.}
Choose $B=2W+8$ or $2W+9$ of the same parity as $k$. Write
\[
           k=x+Wy+B,\qquad m=x+y,\qquad
           \tau=B-2,\qquad t=(k+\tau)/2
\]
for nonnegative integers $x,y$. Here $t$ is integral. Use $m$ interior rules on each list. Put $h_i=1$ on $x$ indices and $h_i=W$ on the other $y$ indices of $1,\ldots,m$. Define
\[
 p=\left\lceil\frac{k-1+2m}{B}\right\rceil,\qquad
 r=Bp-(k-1+2m).
\]
For sufficiently large $k$, $3\le p<m$ since $m+B\le k\le Wm+B$. Start with $B$ copies of $p$, reduce $\lfloor r/2\rfloor$ of them by two and, if $r$ is odd, one more by one. Denote the results by $p_s$. Then $\sum_s p_s=k-1+2m$ and at most $\lfloor B/2\rfloor$ of them are below $p$.
The editable rows have the following ranks.
\begin{center}
\small
\begin{tabular}{@{}llll@{}}
\toprule
Group & Rank & Indices & Copies\\
\midrule
$D_i$ & $(i,m+1-i)$ & $1\le i\le m$ & $h_i$\\
$D^*_s$ & $(m,m+1-p_s)$ & $1\le s\le B$ & one each\\
$U_i$ & $(i,m-i)$ & $0\le i\le m$ & $k$ at each end, one elsewhere\\
\bottomrule
\end{tabular}
\end{center}
Exclude the whole inside set $D$. Writing $H=Mk$ and $d_v$ for the inside count of rule $v$, require the scores
\begin{equation}\label{eq:scaledpairs}
      s^*_{T_i}=H+P d_{T_i}+\ind\{i>p\},\qquad
      s^*_{G_j}=H+P d_{G_j}+\ind\{j>m+1-p\}.
\end{equation}

\paragraph{A realization within the late count.}
Make every copy at $U_0,U_m$ a spoil and all other outsiders double errors. These supply the common $H$ on each list. In a group of size $W$ use $PW/M$ spoils and make the rest double errors. This is integral by the choice of $W$. At every singleton inside cell use a double error and $\nu$ late right drafts. They contribute exactly $P$ since $\nu b=P$. For the two indicator terms add scaled amounts $1,-1,1,-1$ at $(m,0),(p,0),(0,m),(0,m+1-p)$ respectively. A bounded integer amount $v$ can be made with $O_c(1)$ late rows. Choose the smallest nonnegative $d$ with $db\ge v$ and $db\equiv v\pmod a$, then use $d$ right drafts and $(db-v)/a$ wrong ones.

The four offsets sum to zero on immediate submission. Subtract $2H+Pk-Mt$ there with timely repairs in multiples of $M$ and late rows for the remainder at $(0,0)$. The resulting draft lead is $t$ corrections. There are $O_c(k)$ requests and at most $\nu x+C_c$ late rows for a constant $C_c$. The entire menu and all the grades except for the permitted corrections are fixed.

\paragraph{The old pairs occupy disjoint parts of the menu.}
Use waiting probability $P/M$. The best scaled tilted score before subtracting $(M-P)t$ is $H+1/2$. Indeed all pure rules give at most $H$. An interior rule with a positive indicator misses at least one inside row and hits an outsider. Each fair pair adds half the sum of its indicators to $H$ if $D$ is a top set, and loses at least $P/2$ from that expression otherwise.

A pair $(T_i,G_j)$ has $D$ as a top set when $i+j=m+1$ or $m+2$. In the first case it doubles precisely one of the diagonal groups $D_i$, in the second none. At smaller index sums an outsider is doubled and some inside row is hit at most once, except at $(1,1)$ where both indicators vanish. At larger sums the pair misses a diagonal group but hits an outsider. Thus the active pairs are exactly those on the two displayed sums except $(T_p,G_{m+1-p})$, where both indicators vanish. Pairs involving a menu endpoint have linear charge and cannot be active.

Every active pair with $i\le p$ has $j>m+1-p$. It doubles at most $W+\lfloor B/2\rfloor<\tau$ inside rows. Every active pair with $i>p$ has $j\le m+1-p$ and doubles at least the $B$ additional inside rows. The two classes are nonempty and share no rule. Mixing across them at charge $t$ gives the scaled value
\[
                      g^*=H+1/2-(M-P)t>0
\]
and requires four rules by the pooled decomposition.

\paragraph{An improvement that forces every rule.}
With unit weights on all $2m$ interior rules each outsider has count $m$, each diagonal inside row has count $m+1$, and $D^*_s$ has count $2m+1-p_s$. The identity for $\sum_s p_s$ gives
\[
      \sum_{i\in D}a_i=(m+1)k+Bm-\sum_s p_s=2mt+1 .
\]
A worst swap reduces this count by one. Thus uniform mixing gives charge $t$ after deletion. The indicators in \cref{eq:scaledpairs} sum to $m-1$ over the menu interior. Substitution gives a scaled gain $g^*+(P-1)/(2m)>g^*$. Every improvement forces all $2m$ interior rules by comparing $D_i$ with $U_{i-1}$ and $U_i$.

Finally choose the largest nonnegative $x\le\min\{k-B,(L-C_c)/\nu\}$ congruent to $k-B$ modulo $W$. This is possible when $L\ge C_c+\nu W$ and $k$ is large enough. It gives
\[
              2m=\min\{2k,2(k+(W-1)L/\nu)/W\}+O_c(1).
\]
For smaller $L$ the nearest-residue bound already gives the larger leading term. This completes the proof of \cref{th:latecount}.

\paragraph{Finite checks.}
The ancillary programs generate actual rows, recover the rule masks, price every elementary choice and sort over errors. They check 147 examples of the two versions in \cref{eq:residue-slack} and 125 examples of the positive construction in \cref{eq:scaledpairs}. In five selected examples of each family the code also solves 9,608 and 650 rational matrix games respectively. The upper checks keep a subset of actual updates, including one-for-one swaps, and test all three-rule restrictions before exclusion and every forced omission afterwards. The lower checks use all allowed updates by sorting. A restricted upper bound need not equal the value of an improving witness. The supplement also tests variants using unequal list lengths. No asymptotic claim uses these enumerations as a proof.
\clearpage
\section{The smallest positive gain and the probabilities it requires}\label{app:mindelta}

A support count gives no indication of how often the least likely rule is used. A different question asks how small the gain from excluding one update can be when it is strictly positive. Both depend on the arithmetic of the scores. Write $I_r$ for the new optimal guarantee at support limit $r$ minus the old optimal guarantee at the \emph{same} limit, in total correction units. We allow $r=\infty$. The reciprocal of the smallest positive probability is called the patience of a strategy \citep{patience}. For rational probabilities the least common denominator is the distribution complexity of \citet{distributioncomplex}. In general matrix games even binary payoffs can require very large patience. \citet{simpatience} studies such demands on both players in one game. Here we bound both measures for the agent as functions of the correction budget, rule limit and score grid, independently of the number of requests or cutoffs.

\begin{theorem}[Probability and value resolution]\label[theorem]{th:smallest}
On two lists let $k\ge1$, exclude one nonempty placement, and put $s=\min\{r,2k+2\}$. Suppose there is an integer $M\ge1$ such that $M s_j$ is integral for every rule, including the endpoints. Then
\begin{enumerate}
\item An optimal lottery under the limit after exclusion can be sampled uniformly from a multiset of at most $4Mks$ rules. Such a lottery can be chosen with minimum support.
\item Either $I_r=0$ or
\[
                            I_r\ge\frac1{16M^2 k^2 s}.
\]
\end{enumerate}
For a reduced rational penalty $c=a/b$ put $M=a+b$. Uniformly for $k\ge8$ and $r\ge2$, the largest necessary patience and the largest necessary common probability denominator after exclusion both have order $Mks$. The smallest strictly positive $I_r$ has order $1/(M^2k^2s)$. The constants are absolute. For $k\ge8$ and $r=1$ the probabilities are deterministic and the smallest positive gain is $1/M$.

On all-timely tables these rates hold with $M=1$ at any penalty. For $r\ge5$ both rates in each regime are witnessed on the same tables, with positive guarantees and initial minimum four. The all-timely witnesses can also be exactly calibrated. For any fixed positive irrational penalty, if late reviews are unrestricted, neither a finite bound on the necessary patience nor a positive lower bound on a strict gain exists even at $k=10$.
\end{theorem}

Here one may take $M=1$ for all-timely tables at any penalty, and $M=a+b$ for a reduced rational $c=a/b$ with arbitrary times. For each table, necessary patience and denominator are minimized separately over optimal lotteries at the given limit. In particular a multiset of size $D$ bounds both by $D$. The extrema are over all such tables at fixed $k,r,c$ in the stated range. The bounds concern exact scores. They do not give a statistical resolution for measured rewards.

\subsection{Why the denominators only grow quadratically}

Use a minimum-size support attaining the value subject to the limit. It has size at most $s$ by \cref{th:literal}. For a nonmaximal deletion both games have the same payoff for every policy and the pooled argument below applies. Otherwise the new budget system has the group cap $k-1$ on $D$. Put $\tau=\max(0,-\Delta/h)$ so that $M\tau$ is integral by the immediate endpoint.

Work on the chosen menu. By \cref{lem:path-form} there is an optimum mixing at most two uniform choices. Each consists of $d_i$ distinct rules with unit weights before normalization. Write $C_i$ for the maximum number of hits in any allowed attack, with these unit weights. This is an integer from zero to $kd_i$. We can use these \emph{actual} charges in place of the price certificates. Convexity bounds the charge of any mixture by the interpolated charges. The original two-ray solution attains the optimum even with its interpolated certified costs. Lowering them to the actual costs can only improve this lower bound, so it still attains the optimum. Maximizing with the interpolated costs gives a pure choice of one ray or a crossing of the two costs at $\tau$. Any resulting optimizer uses the full chosen support by minimality.

A single ray has common probability denominator at most $s$. For a genuine crossing order the charges so $C_1/d_1<\tau<C_2/d_2$. The masses per selected rule from the two choices are
\[
              \frac{C_2-d_2\tau}{J},\quad \frac{d_1\tau-C_1}{J},
              \qquad J=d_1 C_2-d_2 C_1>0.
\]
A shared rule receives both contributions. All probabilities thus have common denominator at most $MJ$. If one choice is elementary then $J\le k d_1 d_2\le2ks$.

If both choices have positive surcharge, orient the edge as in \cref{lem:interlace}. The two sets then differ in count on each timer prefix by at most one, and the same holds for each gate prefix in its original order. Indeed a gate prefix is $Y_0-Y_j$ and each potential changes by zero or one. In particular $|d_1-d_2|\le2$. On every error the two counts differ by at most two. Hence the charges of \emph{any} fixed attack differ by at most $2k$, and taking maxima gives $|C_1-C_2|\le2k$. This gives the key cancellation
\[
             J\le d_1|C_2-C_1|+C_1|d_1-d_2|\le4ks .
\]
Thus the new denominator is at most $4Mks$. In the pooled problem both choices are elementary by \cref{th:four}, applied within the old support, so the old denominator is at most $4Mk$.

To bound the gain we must keep the common grid factor. The new probabilities are integer multiples of $1/(MJ_1)$ for some integer $1\le J_1\le4ks$, taking the length in the single-ray case. The old ones similarly use $1/(MJ_0)$ with $1\le J_0\le4k$. Against any fixed placement all pure payoffs in correction units are multiples of $1/M$. Each optimal value is thus an integer multiple of $1/(M^2J_i)$. Both lie on the grid of step $1/(M^2J_0J_1)$. This proves the lower bound.

\subsection{Matching the dependence on the rule limit}\label{app:jointprecision}

\paragraph{Five or more allowed rules.}
We modify the all-timely example of \cref{app:integral}. For $k\ge8$, let $e\in\{0,1\}$ be the parity of $k$. Choose \emph{any} $3\le m\le\lfloor(k-2)/2\rfloor$ and set
\[
 B=k-m,\qquad L=1+e,\qquad R_0=(B-m-2-e)/2,\qquad t=(k+1+L)/2 .
\]
Use the same rows with these parameters, moving $R_0$ of the $B$ copies of $D_*$ from $(m,m-2)$ to $(m-1,m-2)$. This changes their duration by one. The nonnegative integer $R_0$ is less than $B$. The edit set, the draft lead and all gate decisions stay fixed.

The pooled proof is unchanged except that the slack of $T_m$ increases by $R_0/B$ relative to the displayed formula in \cref{app:integral}. Indeed only its inside count and score change, both by $-R_0$. The active pairs never use $T_m$. For the other timers the formula still gives $0<w_{T_1}\le w_{T_i}\le w_{T_{m-1}}<q$ for $i<m$ since $B\ge m+2+e$. Thus the pooled optimum needs four rules and has value $g=1-L/(2B)$.

Write
\[
 C=(2m-3)B-m-1-2R_0=(2m-4)B+L,\qquad
 D_0=C/L,\qquad \delta=1/D_0 .
\]
The integer $D_0$ is odd. For $L=2$, $(m-2)B$ is even since $m+B$ is odd. Also $C>(2m-1)L$ by $B\ge m+2+e$. Give $T_1,G_{m-1}$ mass $a=(1-(2m-3)\delta)/2$ each, and give the other $2m-3$ interior rules mass $\delta$ each. Thus $a>\delta$. Each moved row loses just $\delta$ in exposure. It still has at least the exposure of $D_m$, since it loses $T_m$ and gains at least $G_1$ relative to $D_m$. The smallest inside exposure remains one $\delta$ above every outside exposure. Consequently the maximum remaining charge is
\[
                      (k+1+C\delta)/2=t .
\]

\paragraph{Certifying and identifying the lottery.}
Use the drop and addition probabilities in \cref{app:integral}, with
\[
        Q=1-(2m-4)/C,\qquad A=L/C,\qquad Q-q=A/B .
\]
Do not drop a moved row. Add $R_0(1-Q)$ to $y_{m-1}$ and complete the sum to $Q$ with $y_0$. This yields $2y_0=2-(k-1)(1-Q)>0$ since $2B>k-1$. Also $C(Q-(m-2)A)=(2m-4)(B-1)-(m-3)L>0$. The last timer price difference is now $1+R_0$, matching the score drop. The other differences and the comparison of the first timer with the last gate are unchanged. Indeed $U_{m-1}$ is outside the last gate and the last timer, and $2y_0=2-(k-1)(1-Q)$ still equates the two intercepts. Evaluating on the first fair pair gives
\begin{equation}\label{eq:jointgain}
             I_r=(Q-q)L/2=\frac{L^2}{2BC}=\frac{1-g}{D_0},
                        \qquad r\ge2m-1 .
\end{equation}

There is equality only for the advertised lottery. Both endpoints are absent since removing their mass would improve a positive value. Every swap from one of $D_2,\ldots,D_m$ to any outsider has positive probability, so the exposures are equal within each of these two groups. Comparing $D_i$ to $U_{i-1}$ and to $U_i$ when present forces the same mass on every interior action except $T_1,G_{m-1}$. Equality of the exposures of $U_0$ and $U_1$ equates those last two masses. Normalization and equality in the draft comparison now give the displayed weights. The lottery has both patience and least common denominator \emph{exactly} $D_0$, since the two larger masses each occupy $(D_0-(2m-3))/2$ of the $D_0$ slots.

For a given $r\ge5$ use $m=\min\{\lfloor(r+1)/2\rfloor,\lfloor(k-2)/2\rfloor\}$, ignoring the first term at $r=\infty$. Then $2m-1\le r$, $m$ has order $s$ and $B$ has order $k$, with absolute constants. This proves the two sharp rates on the same table. The calibration padding in \cref{app:integral} works here too. The first frequency becomes $1/(\lfloor k/2\rfloor+2)$, and the penultimate frequency is $(B+1)/(B+3)$. The original attacks and the two lotteries still certify the values. Any optimal lottery on the padded table must also attain the unpadded upper bound, so uniqueness persists.

For example, at $k=100$ and $r=5$ we have $m=3$ and $B=97$. Moving 46 copies gives a unique five-rule optimum with two masses $96/195$ and three masses $1/195$. Its gain over the four-rule optimum is $1/(194\cdot195)$ corrections.

\paragraph{Small limits.}
For $2\le r\le4$ take $k\ge4$ timely review errors. At duration one there are $k-2$ double errors and one spoil. At duration two there is one further spoil. Use a common confidence and no other requests. The only behaviors are immediate submission, a timer at one, and waiting. Exclude the full set. For masses $u,v$ on the first two behaviors the guarantee is
\[
        2u+v-\max\{2,Ku+v\},\qquad K=k\ \text{before and } k-1\ \text{after}.
\]
Indeed the timer discards only the last error, which a largest allowed attack can include. Increasing $v$ to $1-u$ cannot hurt. The remaining maximum is attained uniquely at $u=1/(K-1)$, where the two comparisons tie and reducing $v$ strictly hurts. Its value is $-1+1/(K-1)$. The gain is $1/((k-1)(k-2))$ and the new patience and denominator both equal $k-2$.

At $r=1$ each optimum is on the $1/M$ grid. A constant gain is possible. Give $k\ge2$ spoils and one repair the same duration and confidence. Excluding the full set of corrections changes the optimum from $-1$ to zero.

\subsection{Sharp dependence on the score grid}\label{app:gridprecision}

We now allow late reviews at a reduced rational penalty $c=a/b$, $M=a+b\ge2$. Put $\xi=1/M$. For any $v<1$ on the $1/M$ grid we can add an offset $v$ at a specified cell of timer rank zero. Take $0\le j<M$ with $jb\equiv Mv\pmod M$. Give $j$ late reviews the effective time one, with $\lfloor jb/M\rfloor$ wrong drafts. They contribute the fractional part of $v$ in correction units. Use $-\lfloor v\rfloor$ timely repairs at the same ranks to finish. No editable error is introduced.

\paragraph{Keeping the large support.}
Start with the moved rows of \cref{app:jointprecision}. Put $h_0=1$ if $M(k+1)$ is odd and $h_0=2$ otherwise, and let
\[
             \lambda=h_0/M,\qquad t'=(k+1+\lambda)/2 .
\]
Add $1-\xi$ at $(0,m-2)$ and $t'-t-1+\xi$ at $(0,0)$. Both are on the grid and less than one. Thus the draft lead is $t'$. The only interior scores to change are the gates other than the last, whose excess over the inside count is now $2-\xi$.

The pooled and post-exclusion waiting prices are respectively
\[
             q'=1-\xi/B,\qquad Q'=1-(2m-4)\xi/C .
\]
To check the certificates, first consider the auxiliary case $\xi=0$ in the interior scores. In the pooled game use waiting and correct $D$. This gives every timer zero and every gate two. No fair pair exceeds one. Each pure gate can be charged for at least one more error, so its tilted payoff with the true charge is at most one. The original active pairs still attain one. After exclusion, wait and swap $D_m$ for a copy of $U_0$. This removes one hit from every timer and adds one to every gate, making every interior payoff one.

For $0<\xi\le1$ interpolate these upper certificates with the unscaled ones at $\xi=1$, giving the latter weight $\xi$. In the pooled calculation interpolate the tilted scores \emph{before} subtracting the common draft term. The true pooled charge of each elementary choice is fixed. Thus all earlier strict inequalities stay strict, and the active pairs stay the same. The endpoints can be checked separately since their true gains are nonpositive. The old mixing mass on the second pair is now $\lambda/B$, still strictly between zero and one. Its value is $g'=1-\xi\lambda/(2B)$.

After exclusion interpolate the unconditional attack probabilities and the draft probability in the same way, again using the actual lead $t'$ in the common term. All interior rules tie. The support and positive swap pattern are the same as in \cref{app:jointprecision}. With $\delta'=\lambda/C$ in place of $\delta$, the lottery there has maximum charge $t'$ and the priced swaps are worst. The same equalities establish uniqueness. Evaluating the upper bound on the first fair pair gives
\[
 I_r=(Q'-q')\lambda/2=\frac{\xi L\lambda}{2BC},
       \qquad \text{patience}=\frac{C}{\lambda},\qquad r\ge2m-1 .
\]
Since $1/M\le\lambda\le2/M$, these witnesses have the claimed joint orders in $M,k,s$. They use at most $2M-2$ late reviews. The examples with late rows impose no calibration condition.

\paragraph{Small limits on a fine grid.}
For $2\le r\le4$ start from the three behaviors above and add $\xi-1$ at timer rank zero with the common confidence. Immediate submission now has score and draft lead $1+\xi$. Repeating the calculation gives unique mass $u=\xi/(K-1)$, value $-\xi+\xi^2/(K-1)$, new patience $M(k-2)$ and gain $\xi^2/((k-1)(k-2))$. For $r=1$ start from $k$ simultaneous spoils and add $-\xi$ at the same ranks. The pure optimum rises from $-\xi$ to zero. This reaches the grid bound.

\subsection{A one-deadline comparison and an irrational penalty}\label{app:examplescale}

\paragraph{One late review at $c=1/2$.}
For $k\ge9$ the largest minimum after a four-rule start with at most one late review satisfies
\[
  2k-2\lfloor(k+1)/4\rfloor-3
     \le F_{1/2}(k,1)
     \le \min\left\{2k-1,\ 2\left\lfloor\frac{3k+19}{4}\right\rfloor\right\}.
\]
For $n>4$ and $l\ge4$ the distinct-residue argument with $L=1$ gives either $2l<k+8$ or $l-6<3(k-l+5)-1$, and \cref{th:literal} gives the other upper bound. The omitted small supports satisfy both bounds on $n$ directly. For the lower bound use $B=\lfloor(k+1)/4\rfloor+1$, $m=k-B$, $\eta=1/3$, $C=(2m-3)B-m-1$ in \cref{app:lateplateau}. Here $B\ge3$, $m\ge6$. In the notation of that construction $\tau=2t-k-1$ is $1/3$ for even $k$ and $4/3$ for odd $k$, and $C>(2m-1)\tau$.

We give the full dual check, also useful for the irrational case. Use the unconditional probabilities in \cref{app:integral} with
\[
 Q=1-\frac{(2m-3)\eta-1}{C},\qquad
 A=\frac{B-(m+1)\eta}{C},\qquad Q-q=A/B .
\]
Thus $y_1=1-Q$, $y_i=1-Q+A$ for $2\le i<m$ and $y_0$ completes the sum $Q$. At $\eta=1/3$ we have $0<q<Q<1$, $A>0$ and
\begin{align*}
 C(Q-(m-2)A)&=(m-1)B+(m^2-6m+1)/3>0,\\
 3C y_0&=3(m-1)B-(m^2-2m+2)-3>0 ,
\end{align*}
using $3B>m+1$. The timer price differences are one. The first backward gate difference is $(B+1)Q-A+y_1=B+1-\eta$ and the others are one. The identity $2y_0=1+\eta-(k-1)(1-Q)$ equates the intercepts. Thus the advertised lottery is optimal, and uniqueness follows from the same equalities as in the all-timely case. The gain is
\[
                  I_\infty=\frac{\tau(3B-m-1)}{6BC}=\Theta(k^{-3}),
\]
since $1\le3B-m-1\le4$. Extending just the tied deadline as in \cref{app:lateplateau} restores two rules in both games.

At $k=100$ the table has 228 requests. At the tie the minimum rises from four to 147. The gain is $1/384{,}280$ of a quiz point in total. The general upper bound with one late review at this budget is 158 rules. This is a comparison on a constructed table.

\paragraph{A fixed irrational penalty.}
Use the same fractional-part construction with $k=10$, $m=6$, $B=4$ and $C=29$. Since $\rho$ is irrational there are positive integers $j$ with the fractional part of $j\rho$ tending to $1/2$ from above, by the density argument of \cref{app:saturation}. Write that part as $1-\eta$. Then $\eta$ tends to $1/2$ from below, $\tau=1-2\eta$ and $\delta=\tau/29$. At the limit the displayed dual gives
\[
 q=7/8,\qquad Q=51/58,\qquad A=1/58,\qquad
 Q-4A=47/58,\qquad y_0=12/58 .
\]
All required probability inequalities remain strict sufficiently near that limit. For each such $j$ the old pairs still strictly straddle $t$ since $\tau>0$. The unique new optimum needs eleven rules, of which nine have mass $\delta$ tending to zero. Its strict gain $(Q-q)\tau/2$ tends to zero as well. The number of late rows is unbounded.

\paragraph{Checks.}
The supplementary calculation tests the determinant estimate on integer count pairs through $k=8$, checks rate formulas through $k=2{,}000$ and reconstructs selected physical tables including $k=100$. The check of \cref{eq:jointgain} covers 994,009 parameter pairs, 468 physical tables including calibrated versions, and 976 rational games on twelve modified examples. Separate complete enumerations test the small menus through $k=12$. For $2\le M\le20$ the supplement checks 762 further tables and 508 small games. It also solves 675 rational programs on ten of those tables. The code also checks 26 rational parameter values approaching the half-grid tie. These check the inequalities near the limit. Density for an irrational penalty is used only in the proof.

A separate vertex enumeration builds the payoff matrices directly on 23,040 five-request tables. Each has three timely errors, one repair, a deadline tie, and at most four behaviors. Across six penalties, all budgets, every nonempty exclusion and every distinct support limit, the 1,399,296 comparisons satisfy both inequalities of \cref{th:smallest}. These small menus test the bounds independently of the price decomposition. They cannot test the large-support rates.

\clearpage
\setcounter{section}{0}
\renewcommand{\thesection}{P\arabic{section}}
\renewcommand{\theHsection}{precision.\arabic{section}}
\section{The complexity of exact stability}\label[appendix]{rrapp:hard}
\paragraph{Upper complexity bound for pairs.}
Enumerate the pure rules and pairs. On each segment the guarantee is the lower envelope of finitely many rational affine functions. Endpoints and line intersections suffice to find its maximum and the entire interval attaining it in polynomial bit complexity. A continuously optimal interval of positive length contains a dyadic point, which is optimal on every sufficiently fine grid. This also holds if any optimal individual point is dyadic. Otherwise every maximizing support has size two and has one interior peak with strictly positive left and strictly negative right slopes. Concavity leaves only the two adjacent grid points to consider. They eventually lie on the adjacent affine pieces, so \eqref{rreq:tent} applies.

Group peaks by exact equality of their entire payoff vectors. For a class $H$ let $d_H$ denote the minimum loss in \eqref{rreq:tent} over its members. Let $L$ be the least common multiple of the reduced peak denominators. Its bit length is at most the sum of their bit lengths. The orbit of $2^m\bmod L$ is periodic once $m$ exceeds the bit length $\lambda$ of $L$, by factoring $L$ into its power of two and odd part. Its period is at most $L$. Although \eqref{rreq:tent} may start applying later, its arithmetic pattern on these residues already represents the recurrent losses.
By \cref{rrth:price}, positive price is equivalent to the following certificate. For each payoff class supply one $m\in[\lambda,\lambda+L]$ at which $d_H(2^m)$ exceeds the least loss among all pairs with continuous optimal value. There are polynomially many classes, and the exponents in binary and the rational comparisons have polynomial size. Repeated squaring modulo the peak denominators suffices to verify them. This proves membership in coNP for the zero-price decision.

\paragraph{When both versions must be active.}
Use as continuous problem the closure of the permitted base--candidate segments. Every point therein is approximable with error $O(1/B)$ by an active allocation on its segment. An interval of continuous maximizers or a dyadic maximizer in the interior suffices for a stable exact path. In the remaining cases each maximizing segment has a unique peak. For a peak at either endpoint the best active point is one count inside, giving eventually a constant scaled loss equal to the magnitude of the adjacent slope. Interior peaks follow \eqref{rreq:tent}. We still group by limiting payoff vector, using the endpoints themselves when necessary.

For completeness, for either pair model let $\ell_{H,h}$ be the smallest scaled loss from the continuous optimum in class $H$ at phase $h$, and $\ell_h=\min_H\ell_{H,h}$. When all retained peaks are isolated on their respective segments the price equals
\[
        \min_H\max_h(\ell_{H,h}-\ell_h).
\]
Indeed stay with a minimizing vector class and take its best count at each step. These payoffs all approach the same vector. Conversely a sequence with bounded scaled shortfall approaches the finite set of optimal vectors. For stability, every transition between distinct vectors recurring infinitely often must be coordinatewise nondecreasing. After removing transitions that occur only finitely often, one cannot move strictly upward in this finite partial order indefinitely. Hence a single vector class is eventually used. Its best losses bound the price from below. The same certificate as before proves membership for the active model. An empty set of interior denominators needs just period one.

\paragraph{Congruences.}
For clarity, we give the coverage step of the reduction from 3-CNF unsatisfiability explicitly. Use one distinct odd prime per variable, starting at three, and a separate Boolean residue $0$ or $1$ modulo each prime. Cover all non-Boolean residues with single congruences. For each non-tautological clause add one congruence for the simultaneous residues falsifying its literals, modulo the product of the primes of its distinct variables. Repeated literals require no extra conditions. Assume each clause contains one to three literals. The Chinese remainder theorem identifies these residues and realizes every full Boolean assignment. An uncovered integer exists exactly when the formula is satisfiable. There is always a covered integer, using an unused residue of any variable. We take formulas with at least one variable. The first $n$ odd primes have polynomial magnitude in $n$ \citep{rosser}, so trial enumeration suffices and all products of at most three are polynomially bounded. This is the usual encoding of Boolean values by congruences \citep{stockmeyer}.

\paragraph{A shared base and two competing payoff vectors.}
Work in units of $1/16$. In the two-class active model use base $(7,11)$. For each parameter $p$ to be specified, include an ordinary candidate
\[
          (7+1/p,\,11-3/p).
\]
At candidate fraction $x$ the two scores are $7+x/p$ and $11-3x/p$. The peak is $(8,8)$ at $x=p$. The special candidate $(8,11)$ has a limiting optimum at $x=1$. Since one base slot is compulsory its scaled loss from 8 is exactly one.

For the unrestricted two-decision case add a third score 9 to the base and to each ordinary candidate. Replace the special candidate by $(10,11,6)$. Its segment with the base gives scores $(7+3x,11,9-3x)$. The peak is $(8,11,8)$ at $x=1/3$. The scaled loss is again exactly one at every dyadic size since the nearest integer to $2^m/3$ is at distance $1/3$. The ordinary peaks now have vector $(8,8,9)$.

All ordinary parameters satisfy $7/16\le p<1/2$, so after division by 16 all entries lie in $[1/4,3/4]$. In the unrestricted case no unintended pair can attain 8. Two ordinary candidates score strictly below 8 on the second class. A mixture of one ordinary candidate and the special candidate with special share $y$ would need $y\ge1-p>1/2$ to reach 8 on class two and $y\le1/3$ to reach 8 on class three. Every pure decision scores below 8. As there are finitely many pairs, the base pairs exhaust the sufficiently late winners.

\paragraph{A six-bit encoding.}
For $B=2^m$ and an ordinary peak let $z=\{2^m p\}$. Direct substitution into \eqref{rreq:tent} gives its scaled loss $d_p(m)=\min(z,3(1-z))/p$. A permanent ordinary candidate with $p=31/63$ has losses over $m\bmod6$ of
\[
                       \frac1{31}(31,3,6,12,24,47).
\]
It keeps the ordinary class optimal except possibly at $m=6x+5$.

For each congruence $x\equiv r\pmod n$ write $p$ as a purely recurring base-64 fraction. Use $n$ digits indexed from zero, with digit 28 at index $r$ and digit 29 elsewhere. This rational has denominator dividing $64^n-1$, and
$28/64\le p<30/64$. At bit $6x+5$ we have
\[
 z=\left\{\frac{64^{x+1}p}{2}\right\}
   =\frac{(e_x\bmod 2)+u}{2},
 \qquad u=\{64^{x+1}p\}\in[28/64,30/64),
\]
where $e_x$ is the digit at index $x\bmod n$. Indeed it is the last digit of the integer part before division. For a covered phase this digit is even, so $z<15/64$ and $d_p(m)\le15/28<1$. Otherwise $46/64\le z<47/64$ and $d_p(m)\ge46/30>47/31$. The bit length of each candidate is polynomial because every $n$ in the reduction is polynomially bounded.

\paragraph{The constant gap.}
If the congruences cover every integer, the ordinary class is optimal in every phase and the price is zero. If some $x$ is uncovered, such $x$ recur. At the corresponding bits the best ordinary loss is exactly $47/31$ against one for the special class. The ordinary class's largest premium is therefore $16/31$. The special class pays at least $28/31$ at every $m\equiv1\pmod6$. Dividing by 16 gives price $1/31$ in both games. This is a many-one reduction from unsatisfiability. It also rules out a polynomial-time additive approximation to the scaled price with worst-case error strictly below $1/62$ unless $\mathrm{P}=\mathrm{NP}$. The reduction uses binary-encoded rational scores. It gives no such conclusion about tables with small explicit class counts.

\paragraph{Finite checks.}
For three variables take the eight clauses with all sign patterns on the three distinct variables and every subset of these clauses. Exactly one of the 256 formulas is unsatisfiable. With primes three, five and seven we checked all 630 phases per formula in each game family, or 161,280 formula--phase combinations per family. The check computes grid payoffs from the original columns at every candidate intersection and its adjacent counts. It also checks all 171 possible pairs between challengers in the pooled three-class menu, enumerates 107,958 small-grid allocations and tests 10,710 digit cases. These checks complement the reduction.

\subsection{Why short windows cannot certify a path}\label[appendix]{rrapp:window}
For any integer $H\ge2$, we give a game with $r=2$, four scenarios and entries in $[0,1]$. On every sufficiently late window of $H$ consecutive precisions there are exact optimizers whose successive scores differ by $O(1/B)$ on all scenarios. Nevertheless every path of exact optimizers incurs drops of at least $1/2-o(1)$ infinitely often on one fixed scenario. Every sufficiently late doubling strictly improves the guarantee.

Put $n=2H$, $D=2^n-1$. For each residue $j\in\{0,\ldots,n-1\}\setminus\{H\}$ put
\[
 a_j=\tfrac34+\frac{j+1}{8(n+1)},\qquad
 s_j=2^{(-j)\bmod n},\qquad
 v_j=(1,-a_j,a_j-1,b_j),
\]
where $b_0=-a_0$ and all other $b_j=1$. Use the following pair of columns for each such residue, taking $t_0=2$ and $t_j=3$ otherwise,
\[
       -t_j(s_j/D)v_j,\qquad t_j(1-s_j/D)v_j .
\]
Call these the ordinary pairs. Include the special pair
\[
       (-3/D,3/D,0,3),\qquad(6/D,-6/D,0,3).
\]
Initially work in these units, then map every entry $z$ to $(z+3)/6$.

The first three coordinates sum to zero in every column. Their directions are distinct across pairs, so the only ways to make these three coordinates nonnegative are to cancel them using an intended pair. This gives the zero vector for an ordinary pair or $(0,0,0,3)$ for the special pair. Every unintended pair incurs a fixed continuous gap. The fourth coordinate never changes the guarantee on an intended pair. It can nevertheless be uniquely worst. Take equal magnitudes of $v_0$ and $-v_1$, absorbing the positive scalars into the mixing weights. Their fourth coordinate is strictly below the other three. For the third coordinate use $v_1-\lambda v_{n-1}$ with $a_1/a_{n-1}<\lambda<1$. The first two coordinates can each be uniquely worst on a column of the special pair. Such strict inequalities persist at nearby fine grid points.

As in the reduction above, the ordinary scaled loss at $B=2^m$ is
\[
    (t_j/D)\min\{w,a_j(D-w)\},\qquad w=2^{(m-j)\bmod n}.
\]
It equals $t_j/D$ in phase $j$ and is at least $2t_j/D$ elsewhere. The special loss is always $3/D$. Thus in all sufficiently late cycles only ordinary pairs can win in phase zero, only the special pair wins in phase $H$, and both types win elsewhere. The global scaled loss alternates between one occurrence of $2/D$ and $n-1$ occurrences of $3/D$. Dividing by $B$ gives a strict improvement at every doubling. The price in normalized units is $1/(6D)$, by staying with the special pair. Staying with the ordinary type costs at least this much in phase $H$.

A window of $H$ levels cannot include both forced phases. Choose the same winning type throughout. All maximizing counts of this type are within one slot of a continuous peak with the same payoff vector, giving the stated bound. Yet along a full path the fourth coordinate must fall from one to $1/2+O(1/B)$ at least once in each passage from phase $H$ to the next phase zero. In fact the minimum limiting average drop is $1/(4H)$. Use the special pair everywhere except phase zero to attain the lower bound from these passages. The other three coordinates incur only summable changes.

The accompanying check enumerates all unintended pairs and all phase windows for $H=2,\dots,16$. It checks 11,420 cross-pairs, 540 levels and 270 windows. The argument concerns independent choices within each window. Requiring agreement on all overlaps is precisely the compatibility issue in \cref{rreq:test}.
\section{Sharpness and nonuniformity}\label[appendix]{rrapp:step}
\subsection{General support bound}
Let $u=\lfloor r/2\rfloor/(2B)$, $a=u/2$, and take $r$ ordinary decisions and two reserves. Write $w$ for the vector of ordinary masses. We give the construction explicitly. At $2B$ slots require odd counts on the first $2\lfloor r/2\rfloor$ ordinary decisions and even counts on the remaining one, if present. On each take the smallest integer of the required parity at least $B/r$. Their sum is even and less than $B+2r\le2B$. Add the remaining even number to any one count. The normalized distribution $p$ has minimum mass $p_{\min}\ge1/(2r)\ge4a$.

For every nonempty proper subset $S$ of ordinary decisions, use two scenarios with scores $\ind_{\{j\in S\}}-p(S)$ on ordinary decision $j$ and $(2a,-4a)$ or $(-4a,2a)$ on the two reserves. Here and only here $c,d$ denote the masses assigned to the reserves, with $z=c+d$. Both reserve scores lie between $-p(S)$ and $1-p(S)$ because $p_{\min}\ge4a$. Include one more scenario with score $c-5az$, of range one. All these scenarios bind at the fine optimum $w=p,z=0$. The minimum over just the subset scenarios is
\[
       -az-3a|c-d|+\min_S\{w(S)-(1-z)p(S)\}
       =-az-3a|c-d|-\tfrac12\|w-(1-z)p\|_1 .
\]
The difference vector has sum zero, so restricting to proper nonempty subsets is harmless. The fine optimum is unique. At $z=0$ on the coarse grid each odd target count forces a discrepancy of at least $1/(2B)$, giving a total loss at least $u=2a$. At positive $z$ at least one ordinary decision is missing. The loss is then at least
\[
            az+3a|c-d|+4a(1-z).
\]
Thus the unique coarse optimizer has $c=d=1/2$ and scores $-a$. It is feasible since $B$ is even. The last scenario scores $1/2-5a>0$ there.

Suppose the losses relative to both grid optima are strictly less than $a$. At the fine level necessarily $z=0$. At the coarse level $z>0$, and the last display implies $z>2/3$ and $|c-d|<1/3$. For $a\le1/32$, the last scenario drops by
\[
 c-5az=(1/2-5a)z+(c-d)/2>(1/2-5a)\,2/3-1/6\ge 2a.
\]
The only remaining cases are $r=2$ and $B=4,6$. Both reserves must be used by the two strict inequalities, so $z=1$. The coarse grid forces $c=d$ and $1/2-5a>2a$. In either case the drop exceeds $u$.

Each scenario is indispensable as a constraint on the guarantee. The last is uniquely worst on the second reserve. For any given proper nonempty $S$, give one slot at $2B$ to a chosen reserve, then allocate the other $2B-1$ slots to the complement of $S$, giving each $j$ there strictly more than $(2B-1)p_j$ slots. Rounding each count strictly up costs at most $r-1$ extra slots, which is feasible since $(2B-1)p(S)\ge (2B-1)/(2r)>r-1$. This uses at most $r$ decisions. Now $S$ uniquely minimizes the subset expression and the chosen reserve selects the desired sign. Its score is at most $-4a$, whereas the last scenario scores at least $-5a/(2B)>-4a$. Adding a common constant to every entry can make both optimal guarantees positive. This construction varies with $B$ and therefore makes no assertion about the asymptotic price of a single game.

\paragraph{Enumeration.}
On nine small instances ($r=2$ with $B=4,6,8,10,12,32$, $r=3$ with $B=10,16$, and $r=4$ with $B=16$), we test 96,154 allocations. Direct scenario payoffs give the same minimum as the formula, and all 85 scenario instances are uniquely worst somewhere on their fine grids. This includes both exceptional coarse denominators used in the proof.

\subsection{An improved margin bound}
Write $s=(K+R)/B$. If $-R<t<K$, set $z=\min\{K-t,t+R,s/2\}$. One may replace $H_B$ by $z(1-z/s)$ in \cref{rrth:one}. Indeed $-u,v$ in the proof are in $[t-K,t+R]$, so $u\le K-t$, $v\le t+R$ and $u+v\le s$. If $z=s/2$ the original bound applies. Otherwise one of $u,v$, say $u$, is at most $z$. Then $uv/(u+v)\le u(1-u/s)\le z(1-z/s)$. Outside this switching regime the continuous value is already achievable at one bit. This is a necessary condition for an additional bit to help a two-rule router. It does not predict when one rule is optimal. For example, with two timely wrong reviews, one correct draft, only endpoint rules and all fixes allowed, the endpoint leader can change yet the fair coin is optimal.

For an even $B\ge2$ take $c=0$, identical confidences and three groups of requests. There are $B$ repairs at review duration one, $B$ spoils and $B$ double errors at duration two, and $B+1$ correct drafts whose reviews miss the deadline at time three. Both earlier durations are timely. All $2B$ timely errors are fixable and there are no regressions. The two interior timers at one and two dominate the immediate and waiting endpoints, respectively. Mixing them with probability $p$ on the first gives
\[
           B+1+Bp-\max\{2Bp,B+1\}.
\]
Its peak is halfway between two coarse probabilities, at $p=(B+1)/(2B)$. The loss is $1/2=(K+R)/(4B)$ on the coarse grid. Its value is positive.

\subsection{Sharp one-step loss on an actual timer menu}
For each even $B\ge4$ use $u=1$ for the two-rule case. The variant $u=B$ will address unlimited support. Set
\[
 A=8uB,\quad t=4u(B+1),\quad T=A/2,\quad
 L=3uB,\qquad S=t/2-1.
\]
Take $c=0$, remaining time six, common draft confidence, $k=A$ and $\ell=b=0$. The rows below give the full $N=22uB$ requests.
\begin{center}
\begin{tabular}{rrrr}
\toprule
Review duration & Repairs & Spoils & Both wrong\\
\midrule
1 & $L-4u$ &0&0\\
2 & 0& $T-S$ & $A$\\
3 & 0& $S$ & $t$\\
4 & 0& $L$ &0\\
\bottomrule
\end{tabular}
\end{center}
The draft lead equals $t$. As in \cref{rrsec:120}, the three interior timers $X,M,Y$ have gains $L+T,L+S,L$. They can replace the two endpoints with improvement at least $L-4u>0$ per unit of probability, without increasing support. More precisely $X$ replaces immediate submission and $Y$ replaces waiting. Ignore duplicate behaviors. With masses $x,z,1-x-z$ on $X,M,Y$, a common maximum charge is $Ax+tz$: fix the $t$ delay-3 double errors followed by $A-t$ delay-2 double errors. Put $p=t/A=(B+1)/(2B)$. Then
\begin{align*}
 F(x,z)&=L+Tx+Sz-\max(t,Ax+tz),\\
 V^*-F(x,z)&=z+\tfrac A2|x-p(1-z)|,\qquad V^*=L-t/2 .
\end{align*}
The unique finer optimum has $z=0,x=p$. Pure $M$ scores $V^*-1>0$. Against the single allowed update fixing all $A$ delay-2 double errors, moving from $M$ to the fine optimum loses $t-1>N/6$ and $t-1>N/(2B)$.

\paragraph{At most two rules, $u=1$.}
At $B$ slots and $z=0$, the deficit is at least $A/(4B)=2$. On $MY$ and $MX$, moving away from $M$ costs at least $\min(S,A/2-t+S)/B\ge1$ per nonzero coarse step. Thus $M$ is uniquely optimal. At $2B$ slots, varying $x$ on $XY$ by one step costs at least $A/(4B)=2$. Any mixture with $M$ on another edge scores at most $V^*-1$. An endpoint can be strictly improved by at least $(L-4u)/(2B)\ge1$ on either grid. Consequently any pair losing strictly less than one at both levels must use the two unique optimizers and incur the forbidden drop. This proves $\pi_B(N/(2B))\ge1=(K+R)/(8B)$.

\paragraph{Unlimited support, $u=B$.}
At $n=B$ or $2B$ slots put $h=n(1-z)$. If $0<h<2B$, the distance from $ph$ to any integer is at least $1/(2B)$ because $\gcd(B+1,2B)=1$. The mismatch term in $n(V^*-F)$ is then at least $A/(4B)=2B$. The cases $h=0$ and $h=2B$ give $M$ and the edge $XY$, respectively. On this edge at the fine level, any count mismatch costs at least $A/(4B)$. The endpoint argument still applies. The two unique optima again differ by one in worst-case score, but incur a drop exceeding $N/6$ on a common update. Here $N$ grows quadratically with $B$, so the result concerns uniformity over instances. Every individual unrestricted game admits a stable path eventually.

\subsection{An alternative rounding bound for arbitrary support in two lists}
Reverse the timer list and append the gate list. On each request the decisions taking the draft now form one interval. Following the idea of systematic resampling \citep{systematic}, sort the $2B$ copies of a fine optimizer in this order and take either the odd or even positions. Each half has support contained in that of the original. Every row probability changes by at most $1/(2B)$, so each scenario changes by at most $N/(2B)$. The mean initial score is unchanged. For either half, the increase in the maximum of the two charges in \eqref{rreq:value} is bounded by
\[
      \sum_{i\in E}(\delta a_i)_+
        +\sum_{i\in W}(-\delta a_i)_+ ,
\]
where $\delta a_i$ is the change in its draft probability. Each positive part averages at most $1/(4B)$ over the two choices. The better half loses at most $(|E|+|W|)/(4B)$ relative to the finer optimum. Taking the better of this construction and retaining a coarse optimizer at both levels gives $\pi_B(N/(2B))\le(|E|+|W|)/(8B)$ for every support cap on this menu. The two-rule theorem replaces these population sizes with potentially much smaller edit caps.
\section{A sharp tail bound under random score offsets}\label[appendix]{rrapp:smooth}
This section proves \cref{rrth:smooth}. There is no rationality requirement for this result. The perturbation is one draw of a vector $\xi$ with independent uniform coordinates in $[-\sigma,\sigma]$. It changes the guarantee to $F_\xi(x)=F(x)+\xi^\top x$. Let $C$ bound the within-scenario range of the perturbed entries for every draw in this box. The largest original range plus $2\sigma$ suffices. We may take $C>0$.

\paragraph{A single near-optimal set for all future grids.}
Let $\Phi(\xi)=\max_x F_\xi(x)$ over all continuous lotteries on at most $r$ decisions and let
\[
       Z_e(\xi)=\{x:|\supp x|\le r,\ F_\xi(x)\ge\Phi(\xi)-e\}
\]
within the probability simplex. Every grid optimizer at any width of at least $B$ slots belongs to $Z_e$ for $e=Cr/(4B)$. To see this, take a continuous optimum with $s\le r$ positive probabilities and multiply by the requested slot count $n$. If the fractional parts sum to the integer $k$, round the largest $k$ up and the rest down. The sum of the rounded-down fractions is at most $k(1-k/s)\le s/4$, by comparing the mean of the smallest fractions with the overall mean. Thus total variation is at most $r/(4n)$. Every scenario can lose at most $Cr/(4n)$.

\paragraph{Bounding the diameter.}
Let $e_j$ denote the $j$th coordinate vector. For any $h>0$ define
\[
       q_j=\frac{\Phi(\xi+h e_j)-2\Phi(\xi)+\Phi(\xi-h e_j)}{h}.
\]
The function $\Phi$ is convex as a maximum of affine functions. In each coordinate its slopes are in $[0,1]$. Thus $q_j\ge0$ and, conditioning on all other offsets,
\[
             \mathbb E[q_j\mid \xi_{-j}]\le h/(2\sigma).
\]
Indeed the forward difference quotient $a(t)=(\Phi(t+h)-\Phi(t))/h$ on this line lies in $[0,1]$. Integrating $a(t)-a(t-h)$ over the interval leaves a right boundary integral of length $h$ minus a left one of the same length. This is at most $h$, including when the intervals overlap. Evaluation outside the perturbation box here uses only the global slope bound.

Any $x,y\in Z_e(\xi)$ satisfy $|x_j-y_j|\le q_j+2e/h$. Simply use the policy with larger coordinate in the positive shift and the other in the negative shift to lower bound the two maxima. Summing on their combined support gives
\[
           \|x-y\|_1\le\sum_{j=1}^J q_j+4re/h .
\]
If any pair has perturbed drop at least $\tau$, its distance is at least $2\tau/C$. Take $h=4reC/\tau$. Then the nonnegative sum of second differences is at least $\tau/C$. By Markov's inequality this event has probability at most $JhC/(2\sigma\tau)=Jr^2 C^3/(2\sigma B\tau^2)$. This bounds the whole tail at once, including all optimizer ties. Letting $B$ grow, then taking a countable sequence of thresholds tending to zero, proves the almost-sure statement.

This argument is related to gap bounds for perturbed discrete optima \citep{beier} and coordinate stability in perturbed online optimization \citep{ftpl}. It uses the diameter of near-optima in a union of simplices without counting the vertices. The smoothed question differs from bounding the iterations of an equilibrium algorithm on a perturbed game \citep{anagnostides}. No sharpness is asserted for the dependence on $J,r,C,\sigma$ or $\tau$.

\paragraph{Matching order on a fixed table.}
Use the five distinct behaviors of \cref{rrsec:120} at $r=2$ with $\sigma=1/8$ in total correction units. Perturb the columns of the payoff matrix, keeping the endpoint comparator in the original matrix. This corresponds to a decision-specific bonus after comparison. It need not arise from changing any review label. The strict endpoint dominations persist. The edge $XM$ remains strictly worse than the two competing edges at every sufficiently fine precision.

The continuous peaks on $XY$ and $MY$ keep their probabilities, since the slope changes are at most $1/4$ and the original slopes have absolute values 20 and 15. Their perturbed values differ by
\[
                 d=(3\xi_X-4\xi_M+\xi_Y)/5 .
\]
The nearest count on each edge remains uniquely best. In units of scaled loss, the two adjacent counts originally differ by at least three, since the fractional parts have denominator five. Offsets change their difference by at most $1/4$. On each edge the scaled loss relative to its own continuous peak therefore changes by at most $1/4$.

We calculate the exact tail for $\tau=20$. Throughout let $B=2^m\ge8$. Neither endpoint nor $XM$ competes. The latter scores at most $1+1/8$, while the best edge scores at least $4-1/8-(4+1/4)/B$. Ties between the two relevant edges have probability zero over the countably many grids.

\paragraph{Which switches matter?}
In the direction $MY$ to $XY$, from $b$ to $2b$ slots, the fixed update of \cref{rrprop:fixed} gives a drop of at least
\[
         24-15/(2b)-20/(4b)-1/4>20 .
\]
In the reverse direction the continuous peaks have the same unperturbed initial gain. A fix can increase the loss only at delay three, by $1/5$, on at most 32 requests. Thus the unperturbed drop in that direction is at most $32/5$. On the same edge the two continuous policies coincide. Accounting for offsets and rounding on both grids bounds either of these other drops by
\[
           32/5+1/4+(120+1/4)\,3/(4b)<20
           \qquad (b\ge8).
\]
These bounds allow every admissible update.

\paragraph{The same tail for the classifier in \cref{rrfig:roll}.}
Take the three columns in the introduction, writing $Y$ for the base. Add independent uniform offsets of radius $1/320$ after dividing the counts by 40. Subtract $.6$ and scale scores by 40. On both $XY$ and $MY$ this transforms the minimum exactly into the two tents above, with offsets of radius $1/8$. Indeed, classes 1 and 2 give $4\pm(20x-12)$ on $XY$ and $4\pm(15z-12)$ on $MY$, with $x,z$ the respective candidate shares. The third class equals class 2 on $XY$ and is no smaller than class 2 on $MY$. On $XM$ the transformed minimum is at most $1+1/8$. Thus for $B\ge8$ the winning edges on all subsequent grids have precisely the same joint law as above.

To check the \emph{drop} for this table, return to unscaled scores. With $b\ge8$ slots the first two unperturbed coordinates of an edge optimum differ from $.7$ by at most $1/(4b)$ by nearest rounding. Their absolute changes, including offsets, are at most $3/(8b)+1/160<1/4$. Class 3 equals 1 before offsets on $MY$, and differs from $.7$ by at most $1/(4b)$ on $XY$. It therefore loses at least $.3-1/(8b)-1/160>1/4$ in a switch from $MY$ to $XY$. It gains in the reverse switch and changes by less than $1/4$ if the edge stays the same. The two examples thus have the same large-drop event at their respective thresholds. The additive perturbations here are score bonuses and may move a score outside the interval of feasible recalls.

\paragraph{One interval captures the entire tail.}
Let $n=4^k$ be the smallest power of four at least $B$, $s=(-1)^k$ and $a=\xi_X-\xi_Y$. Write $g_b$ for the perturbed advantage of the best $XY$ policy over the best $MY$ policy on $b$ slots. At every even bit index it is smaller than $d$ and at every odd one larger, by the scaled gaps of five and two. So only even-to-odd steps can give the drop of interest. The masses on $X$ in the two $XY$ solutions are
\[
       p=\frac{3n+2s}{5n},\qquad p'=\frac{6n-s}{10n}.
\]
The mass on $M$ in the two $MY$ solutions is the same $q=(4n+s)/(5n)$. Indeed $n\bmod 5$ is one or four. Substitution gives
\[
   ng_n=(n+s/4)d-5+sa/4,\qquad
   ng_{2n}=(n+s/4)d+1-sa/4 .
\]
The switch occurs precisely when
\[
      \frac{-1+sa/4}{n+s/4}<d<\frac{5-sa/4}{n+s/4}.
\]
All subsequent candidate steps use successively $4n,-s$. Their intervals are nested inside this one, since $|a|\le1/4$ and the denominators grow by more than a factor of three. Hence a future large drop occurs if and only if the first candidate step has one, up to a null set.

Given $\xi_X,\xi_Y$, the conditional density of $d$ is $5/(8\sigma)$ on an interval containing zero in its interior almost surely. Indeed $(3\xi_X+\xi_Y)/4$ is strictly inside the allowed range of $\xi_M$ almost surely. The conditional probability times $n$ is bounded and converges on each parity of $k$ to $5(6-sa/2)/(8\sigma)$. By bounded convergence and $\mathbb E a=0$, the unconditional probability times $n$ tends to 30 on both subsequences. Thus the probability times $B$ tends to 30 for even $m$ and 15 for odd $m$.

\paragraph{Finite probabilities.}
A direct formula uses the difference between the probabilities of choosing $XY$ at $2n$ and at $n$, since $g_{2n}>g_n$. For a mass $u$ on $X$ and unperturbed advantage $v$ let $w=2\sigma(u,q-u,q)$ denote a vector of three widths. By symmetry, integrating over three independent uniforms gives the probability of choosing $XY$ as
\[
 P(u,v)=\frac{\sum_{S\subseteq\{1,2,3\}}(-1)^{|S|}
     \left[2\sigma q+v-\sum_{i\in S} w_i\right]_+^3}{6w_1w_2w_3}.
\]
This is the volume under a sum constraint in the positive orthant, clipped at the three upper faces by inclusion and exclusion and divided by box volume. All three widths are positive. The tail probability is $P(p',1/n)-P(p,-5/n)$.
\begin{center}
\begin{tabular}{lrrrrrr}
\toprule
$n$&16&64&256&1,024&4,096&16,384\\
\midrule
Probability&0.783063&0.419500&0.116238&0.029291&0.007324&0.001831\\
$n$ times probability&12.5290&26.8480&29.7570&29.9940&29.9973&30.0004\\
\bottomrule
\end{tabular}
\end{center}
A second integration conditions on $\xi_X,\xi_Y$, then integrates the clipped affine probability of choosing $XY$ over the square by triangles. Both methods agree as fractions for 60 volumes, two for each $k=2,\dots,31$. A further test sets $\xi_X,\xi_Y$ to $\pm\sigma/2$, puts $\xi_M$ at $(3\xi_X+\xi_Y)/4\pm5/(16B)$ and takes both extremes of the two remaining offsets. The predicted switch and fixed-update loss hold in all 1,216 tests for $m=3,\dots,40$. We also check 27 one-dimensional second-difference integrals by exact arithmetic. On the three-class table we separately enumerated all supports of size at most two on grids of 8 through 256 slots by doubling, for each of $9^3$ offset vectors with coordinates in $\{-4,-3,\ldots,4\}/1280$. All 3,657 adjacent comparisons including ties passed the switch and drop checks. These tail probabilities concern only the artificial score offsets.
\clearpage
\section{One fixed rollout configuration}\label[appendix]{rrapp:replicas}
\subsection{When one percentage implements both optima}
The base version has score vector $a\in[0,1]^d$ and candidate $j$ has vector $b_j\in[0,1]^d$. Every pair contains the same base version. A uniform choice from $n$ healthy replicas gives scores $(1-p)a+pb_j$, with $p=k/n$, $1\le k<n$. Write $f_j(p)$ for the smallest coordinate. Our comparisons concern settled \emph{active} rollouts in which both versions receive traffic. An aborted or completed rollout has a different feasible set. In this section $U_{j,n}$ and $U_n=\max_j U_{j,n}$ denote the best guarantees on candidate $j$ and the entire menu, respectively, under these constraints.

Let a configuration supply one candidate $j$ and one integer $w\in\{1,\ldots,M-1\}$. At replica count $n$ the requested share $w/M$ is rounded to the nearest feasible $k/n$, breaking midpoint ties toward larger $k$. Let $T_{B,M}$ be the minimum, over configurations, of the larger of the two shortfalls from $U_B,U_{2B}$ at counts $B,2B$. Write
\[
        T_B=\min_j\max\{U_B-U_{j,B}, U_{2B}-U_{j,2B}\}.
\]
Here only the candidate is shared, so $T_B\le T_{B,M}$.

\paragraph{Compatibility.}
Fix a maximizing $k$ for candidate $j$ at $B$. If the fine guarantee on $j$ is unchanged, use $2k$. If it improves, every optimal fine count is $2k\pm1$. Otherwise the intervening coarse point would improve by concavity. We show that one $w$ can induce \emph{each} such pair. In units of $1/L$ with $L=4B$, the intervals
\[
 [4k-2,4k-1),\qquad [4k-1,4k+1),\qquad [4k+1,4k+2)
\]
give fine counts $2k-1,2k,2k+1$, respectively, and give the same coarse count $k$. For the first and last feasible counts the actual intervals may extend farther. All three intervals contain a point $Lw/M$ for $M\ge L$. If $B$ is even, $M\ge L-2$ suffices. For $M=L-1$ every integer cell $[t,t+1)$ with $1\le t\le L-2$ contains the point with $w=t$. For $M=L-2$ take $w=t$ if $t<L/2-1$ and $w=t-1$ if $t\ge L/2$. The only omitted internal cell starts at $L/2-1=2B-1$, in the two-cell middle interval for $k=B/2$. This proves $T_{B,M}=T_B$. The two deployed shares differ by at most $1/(2B)$. Even on a different common score table the resulting change on each coordinate has absolute value at most $|b_{ij}-a_i|/(2B)$ evaluated on that table.

\paragraph{Why fewer percentage levels can fail.}
For every power of two $B\ge4$ take $M=L-3$ and $t=\lfloor L/3\rfloor$. Then $t$ is $1$ or $2$ modulo four. The cell $[t,t+1)$ is an unextended outside interval in the preceding display. Its preimage for $w$ lies strictly between $t-1$ and $t$, so the associated count pair is unattainable. With one candidate take $z=(t+1/2)/L$ and $f(p)=(1-|p-z|)/2$. This is the minimum of two affine scores in $[0,1]$. The unique optima at both sizes give exactly that missing pair. Thus $T_B=0<T_{B,L-3}$. This is a worst-case threshold. Individual smaller denominators can work.

\subsection{The exact tradeoff between capacities}\label[appendix]{rrapp:frontier}
The two capacities need not carry equal stakes. An operator may require the initial guarantee to stay within $\alpha$ of its optimum. What shortfall must then be allowed at the larger size? On an individual table set
\[
 R_B(\alpha)=U_{2B}-\max_{j:\ U_{j,B}\ge U_B-\alpha}U_{j,2B}.
\]
It suffices to record the two shortfalls of each candidate and discard dominated points. Use the full active count grids. Where the compatibility criterion holds, one integer request implements the two optima of the chosen candidate. The result also specifies how conservative a policy must be for a uniform guarantee over all calibration tables.

\begin{theorem}[Unequal tolerances]\label[theorem]{rrth:frontier}
Let $B\ge 2$, $q=1/(2B)$ and let $W_B(\alpha)$ be the supremum of $R_B(\alpha)$ over finite score tables with entries in $[0,1]$ and a shared base. For $\alpha\ge q$ it is zero. For $0\le\alpha\le q$ it is
\[
 W_B(\alpha)=
 \begin{cases}
 q-\alpha,& B\text{ odd},\\[2pt]
 \displaystyle\max\left\{q-\frac{1-q}{1-2q}\alpha,\quad
      \min\left(q-\alpha,\frac{q/(1-q)-\alpha}{2}\right)\right\},&B\text{ even}.
 \end{cases}
\]
For even $B$, two classes and two candidates suffice to approach every value. Three classes suffice for odd $B$. The same suprema apply with rational entries.
\end{theorem}

\begin{proof}
Let $u=U_B$, $v=U_{2B}$. Choose a fine winner $j$ and a coarse winner $k$. Their respective sacrifices at the other size are
\[
   r=u-U_{j,B},\qquad s=v-U_{k,2B}.
\]
If $r\le\alpha$, use $j$. Otherwise $R_B(\alpha)\le s$. It therefore suffices to bound $s$ in terms of $r$. Let $h=v-U_{j,B}$. Then $r+s\le h$ by nesting. Rounding any optimal fine share to a coarse neighbor changes each score by at most $q$, giving $h\le q$. This proves the odd upper bound and settles $\alpha\ge q$ for both parities.

Suppose $B$ is even and $r>0$. A fine optimizer for $j$ has share $p$ an odd multiple of $q$. Write $c=1-2q$. We show that the three possible positions of $p$ give the two branches in the statement.

\emph{Highest share $p=1-q$.}
By concavity $c$ is optimal on the coarse grid for $j$. A score line $a_i+dx$ binding at $c$ has slope $d\ge h/q$ because it scores at least $v$ at $p$. On any other candidate the same coordinate at a coarse share cannot exceed $a_i+c(1-a_i)$. Consequently
\[
     r\le c(1-a_i-d)\le c(1-h/q),\qquad
     s\le q-\frac{1-q}{c}r.
\]

\emph{Lowest share $p=q$.}
Write $a_*=\min_i a_i$. Since $v\le (1-q)a_*+q$, we have $v-a_*\le q(1-v)/(1-q)$. Interpolating between $q$ and 1 on candidate $j$ gives $h\le qv/(1-q)$. Halving the winning coarse share on candidate $k$ gives a feasible fine share worth at least $(u+a_*)/2$. Thus
\[
      r+2s\le h+v-a_*\le q/(1-q).
\]
Together with $r+s\le q$ this yields the second branch.

\emph{Interior share.}
A line $l$ with values in $[0,1]$ and $l(p)\ge v$ satisfies
\[
 l(p-q)\ge v-q\min\{v/p,(1-v)/(1-p)\}.
\]
Indeed interpolate from 0 and then extrapolate from 1. Interchanging $p$ and $1-p$ gives the other bound at $p+q$. Both neighbors are feasible, so
\[
 h\le \frac{q\min(v,1-v)}{\max(p,1-p)}\le\frac{q}{1+2q}.
\]
Here $|p-1/2|\ge q$ since $B$ is even. As $q\le1/4$ and $r\le h$, we have $s\le q/(1+2q)-r\le q-r(1-q)/c$. The asserted upper bound follows because both branches are nonincreasing.

\emph{Sharpness.}
For each $0<r<q$ we give tables with the two candidates' shortfall pairs exactly $(r,0)$ and $(0,W_B(r))$, using the displayed expression for $W_B$. For a tolerance $\alpha<q$, let rational $r$ decrease to $\alpha$ from above. Only the second candidate meets the first constraint. Continuity gives the desired supremum. This distinction matters at a breakpoint where the first candidate becomes feasible on a specific table.

For odd $B$, set $l=1/2-q+r$. Take base $(0,1,l)$ and candidates $(1,0,1)$ and $(1,1,l)$. Their respective best values at the two sizes are $(1/2-q,1/2)$ and $(l,l)$.

For even $B$, let $r_0=qc^2/(1-q)$. For $r\le r_0$ the larger branch is the first. Use
\[
       a=(0,c),\quad b_j=(1-r/c,1),\quad b_k=(1,c).
\]
Both lines of candidate $j$ are nondecreasing. Its best values are $c-r$ and $(1-q)(1-r/c)$, whereas $k$ reaches $c$ at both sizes.

For $r\ge r_0$, put $z=\max\{c/(1-q),c+r\}$ and use
\[
        a=(1,z),\quad b_j=(0,1),\quad
        b_k=\left(1,z-\frac{z-c-r}{2q}\right).
\]
Here $z-c-r\le qz$, so the entries are valid. Candidate $j$ peaks on the active grids at their smallest shares $2q$ and $q$ with values $c$ and $1-q$. Candidate $k$ reaches $c+r$ and $(z+c+r)/2$ at those same shares. Substituting the two possible values of $z$ gives exactly the second branch. This completes the construction.
\end{proof}

\paragraph{The symmetric price and the simpler choices.}
The worst $T_B$ is the least $\alpha$ with $W_B(\alpha)\le\alpha$. The crossing is
\[
 \sup T_B=
 \begin{cases}
  1/9 & B=2,\\
  q/2 & B\ge3\text{ odd},\\
  q(1-2q)/(2-3q) & B\ge4\text{ even}.
 \end{cases}
\]
In each case equality is attained by taking $r$ equal to this value in the sharpness construction. Keeping a winner from either the small or large size can cost up to $q$. The upper bound is $r+s\le q$, and the same families approach both extremes. Keeping the original split has the same worst cost, attained even with a single candidate by $f(p)=p$.

\begin{figure}[htb]
\centering
\begin{tikzpicture}[x=.51cm,y=.32cm,font=\small]
\foreach \x/\v in {0/0,2.5/2.5,5/5,7.5/7.5,10/10,12.5/12.5}{
  \draw[gridgray,line width=.35pt] (\x,0)--(\x,12.5) (0,\x)--(12.5,\x);
  \node[below=3pt,inner sep=0pt,text=ink] at (\x,-.14) {\v};
  \node[left=3pt,inner sep=0pt,text=ink] at (-.14,\x) {\v};
}
\node[rotate=90,text=ink] at (-2.1,6.25) {Fine shortfall};
\node[text=ink] at (6.25,-1.6) {Initial tolerance $\alpha$};
\draw[ink!65,dashed,line width=.75pt] (0,12.5)--(12.5,0);
\draw[teal,line width=1.35pt,line join=round] (0,12.5)--(8.035714,3.125)--(10.714286,1.785714)--(12.5,0);
\foreach \x/\y in {0/12.5,8.035714/3.125,10.714286/1.785714,12.5/0}{
  \fill[teal] (\x,\y) circle (1.5pt);
}
\draw[warm,line width=1.1pt] (0,5.769231)--(5.769231,5.769231)
                  (5.769231,0)--(12.5,0);
\draw[warm,densely dotted,line width=.7pt] (5.769231,0)--(5.769231,5.769231);
\draw[warm,line width=.9pt,fill=white] (5.769231,5.769231) circle (2.8pt);
\fill[warm] (5.769231,0) circle (2.2pt);
\draw[teal,line width=1.35pt] (14,11)--(15,11);
\node[anchor=west,text=ink] at (15.3,11) {Worst case $W_4(\alpha)$};
\draw[ink!65,dashed,line width=.75pt] (14,9)--(15,9);
\node[anchor=west,text=ink] at (15.3,9) {Rounding bound $q-\alpha$};
\draw[warm,line width=1.1pt] (14,7)--(15,7);
\node[anchor=west,text=ink] at (15.3,7) {One table $R_4(\alpha)$};
\node[align=left,anchor=west,text=ink] at (13.8,3.45) {At $5.77$ points the second candidate\\
is no longer needed to protect the\\
initial guarantee. The team can use\\
the fine winner at both sizes.};
\end{tikzpicture}
\caption{Four to eight replicas. Both axes are in percentage points. The continuous curve gives a supremum over tables at each tolerance. The step is the exact tradeoff on the two-candidate construction with $r=3/52$. The open circle marks the left limit and the filled circle gives the value at the jump.}
\label{rrfig:tradefront}
\end{figure}
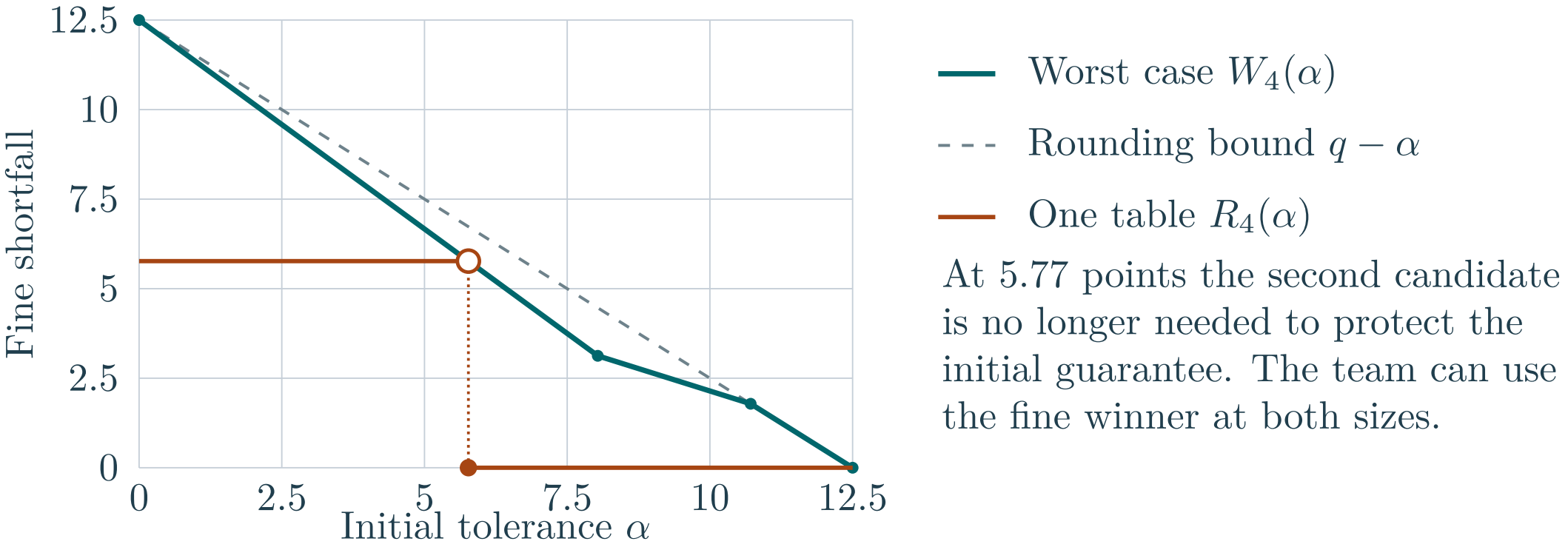
\paragraph{An almost invisible continuous advantage.}
Choosing by continuous peak can cost up to $2q$. The nearest active count is within $2q$ of a continuous optimizer even if the latter is at an endpoint. The peak is at least the value of any grid, and each score has absolute slope at most one. For sharpness let $0<\delta<q$ and use
\[
     a=(1,1-\delta),\quad b_1=(0,1),\quad b_2=(1-\delta,1-\delta).
\]
The first candidate has peak $1/(1+\delta)$ at $\delta/(1+\delta)$, beating the second by just $\delta^2/(1+\delta)$. Yet its grid optima are $1-2q$ and $1-q$. The second candidate wins on both grids at $1-\delta$. Thus the first loses $2q-\delta$ at the initial size, even with no incentive to change the second candidate. This issue requires a peak close to a boundary. A continuous winner with a maximizing share in $[q,1-q]$ loses at most $q$ at either size by rounding.

\paragraph{Checks.}
We enumerated 48,750 two-class tables and size choices with scores in quarters, and tested 1,150 additional random instances against a separate interval-based implementation. The check inspects each jump of the table's attainable shortfalls from the left. We also tested 2,173 sharp examples and 195 continuous-choice counterexamples for $B=2,\ldots,66$. The calculator in the supplement reports the efficient choices for a supplied table and a selected tolerance.
\subsection{Exact effect of the command denominator}\label[appendix]{rrapp:gridprice}
Apportionment consistency asks whether a proportional allocation agrees under exact rescaling of the seats \citep{proportional}. Multiple description quantization can optimize the index assignment between lattices \citep{description}. In this setting the assignments are fixed by two prescribed roundings. We test whether the command grid hits every joint rounding cell needed by a worst-class objective.

Keep the benchmark at all active counts. Write $\mathcal H_{B,M}$ for the set of adjacent pairs $(k,2k+j)$ with $1\le k<B$ and $j\in\{-1,0,1\}$ that are \emph{missing} from the one-command menu. Let
\[
  \Gamma_{B,M}=\sup_A (T_{B,M}-T_B)
\]
over tables in the unit cube, with arbitrary finite numbers of candidates and classes. This isolates the cost of the command field after fixing the candidate. In particular $T_B$ does not get counted twice.

\begin{proposition}[Field loss]\label[proposition]{rrprop:gamma}
For $B\ge4$, the field loss is zero exactly when $M\ge4B$ or $4B-M$ is a positive divisor of $B$. For $M\ge2B$ it has the following value, with an empty maximum taken as zero and $q=1/(2B)$,
\[
 \Gamma_{B,M}=\max_{(k,l)\in\mathcal H_{B,M}}
       \frac{q}{\max\{2,3r,3(1-r)\}},\qquad r=l/(2B).
\]
A single candidate and two classes suffice to attain this maximum.
\end{proposition}

\begin{proof}
If every adjacent pair is present, the compatibility argument gives $T_{B,M}=T_B$. Conversely, choose an interior fraction $z$ in the unrounded interval for any missing pair, avoiding all ties. The envelope $f(p)=(1-|p-z|)/2$ has unique optima at that pair, so some shortfall is necessary with one candidate. It is the minimum of two lines with endpoints in $[0,1]$.

\paragraph{Which pairs are present?}
Put $L=4B$. There are $3(B-1)$ adjacent pairs. If $M<3B-2$ there are too few commands. Assume $3B-2\le M<L$ and let $s=L-M$. In units of $1/L$, an integer cell $[t,t+1)$ for $0\le t<L$ is missed by $Lw/M$, $0\le w<M$, exactly when
\[
         t=\lceil j L/s\rceil-1,\qquad j=1,\ldots,s .
\]
Indeed the number of such commands is $\lceil(t+1)M/L\rceil-\lceil tM/L\rceil$, which equals $1-\lfloor(t+1)s/L\rfloor+\lfloor ts/L\rfloor$. Allowing $w=0$ for this count only affects cell zero. If $s\mid B$, the omitted cells all start at $3\bmod4$. Within the intervals used above, they can only remove the first half of a two-cell middle interval.

If $s\le B$ and $s\nmid B$, the fractional parts $\{j B/s\}$ form a nontrivial cyclic group modulo one. In a group of size $d\ge2$ the element $\lfloor d/2\rfloor/d$ belongs to $(1/4,1/2]$. Choose $1\le j<s$ giving this element. The corresponding omitted cell starts at $1\bmod 4$, with $1\le\lfloor jB/s\rfloor\le B-2$. It is the entire interval for $(k,2k+1)$ at $k=\lfloor jB/s\rfloor$. If $s=B+1$ take $j=\lceil s/2\rceil$, and if $s=B+2$ take $j=\lceil s/4\rceil$. In each case $2\le j\le s-2$ and the same fractional part lies in $(1/4,1/2]$. In the last case use $1/2\le2j/s<3/4$ for $s\ge6$. Thus a required cell is again missing. Together with $M\ge L$ this proves the criterion.

\paragraph{How much does a missing pair cost?}
Take any candidate minimizing the maximum shortfall without the command constraint. If a command approximates this candidate's own two optima to within $\delta$, the total cost is at most $T_B+\delta$. Conversely any example with just one candidate has $T_B=0$. We can therefore maximize the incremental cost with one candidate.

For $M\ge2B$, any interval of two consecutive cells in the interior contains a command. All $(k,2k)$ are attainable. The two extreme odd counts at the fine size are also attainable, thanks to clipping. For each other odd fine count at least one of the two neighboring coarse counts is attainable with it. Suppose optimal counts $k,l=2k+1$ are missing. Put $r=l/(2B)$ and $v=f(r)$. The pairs $(k,2k)$ and $(k+1,l)$ are both present. Thus the cost $t$ is at most each of $v-f(r-q)$ and $f(r-q)-f(r+q)$. A line attaining $f(r-q)$ must have slope at least $t/q$ and one attaining $f(r+q)$ must have slope at most $-2t/q$. Since both lines are at least $v$ at $r$ and both have endpoints in $[0,1]$, writing $h=t/q$ yields
\[
    v\ \ge\ h\max\{r,2(1-r)\},\qquad
    1-v\ \ge\ h\max\{1-r,2r\}.
\]
The sum of the maxima is $\max\{2,3r,3(1-r)\}$. For equality use slopes $h,-2h$ meeting at $r$ with $h$ and $v$ determined by equality. A command missing the fine optimum then costs at least $hq$ there. One realizing it must incur at least $hq$ on the coarse grid. For $l=2k-1$ reflect the two lines about $1/2$, using the available neighboring pairs on that side. This gives exactly the same expression, with no symmetry assumption on the field's tie rule.
\end{proof}

For $B=32$ and $M=100$ the pair $(11,23)$ is missing. Base $(59/128,1)$ and candidate $(123/128,0)$ attain cost $1/128$. Requests of $35\%$ and $36\%$ yield $(11,22)$ and $(12,23)$. A hypothetical field with denominator 96 realizes $(11,23)$ at $34/96$ and realizes all other adjacent pairs. The two command grids are not nested. Refinement by integer multiples cannot cause such an increase.
\subsection{Computing the cost for a table of controller outputs}\label[appendix]{rrapp:ordered}
A controller need not implement nearest rounding to admit an exact audit. Suppose an ordered menu of $m$ commands induces a share $p_{ni}$ at each size $n$ for command $i$. Assume only that $p_{ni}$ is nondecreasing in $i$ for each $n$. Give each size a finite benchmark grid $X_n$ containing its menu shares. These grids need not be nested. To compare with the same candidates under per-size retuning, let $T$ be the minimum over candidates of their maximum shortfall when each can use its best share from $X_n$ at every size. Define $T_{\rm menu}$ with a single command across sizes, keeping the same independent optima as the reference.

\begin{proposition}[Ordered commands]\label[proposition]{rrprop:ordered}
Over arbitrary score tables with entries in $[0,1]$, the maximum of $T_{\rm menu}-T$ is attained with a single candidate and at most two classes. It is computable with $O(m(\sum_n |X_n|)^2)$ linear programs of constant dimension.
\end{proposition}
\begin{proof}
The reduction to one candidate is the same as in \cref{rrprop:gamma}. For its envelope $f$ define
\[
 A_i=\max_{n,\ x\in X_n,\ x\ge p_{ni}}\{f(x)-f(p_{ni})\},\qquad
 B_i=\max_{n,\ y\in X_n,\ y\le p_{ni}}\{f(y)-f(p_{ni})\}.
\]
By concavity $A_i$ is nonincreasing and $B_i$ nondecreasing. For example, if some choice to the right strictly improves on the present share, any earlier share has no larger score. With $A_0=B_{m+1}=+\infty$,
\[
   \min_i\max\{A_i,B_i\}=\max_{0\le i\le m}\min\{A_i,B_{i+1}\}.
\]
Each split lower bounds the left side by considering commands on either side. For equality take the last index $i$ where $A_i$ reaches or exceeds the left side.

The outer splits are maximized by $f(p)=1-p$ or $f(p)=p$, respectively. At an interior split fix witnesses for $A_i,B_{i+1}$. Write $l,r$ for the induced shares in the two witness sizes, which may differ, and take $x>l,\ y<r$. For positive cost one needs $l<r$ by concavity. Keep only the two score lines attaining the envelope at $l$ and $r$. This leaves their scores unchanged and can only increase the scores at $x,y$. To optimize the resulting lower bound choose the four endpoint scores and a scalar $t$. Require each line at $x$ to exceed the first line at $l$ by at least $t$, and each at $y$ to exceed the second at $r$ by at least $t$. Maximizing $t$ is a linear program. Any solution guarantees both improvements because the envelope at $l,r$ is at most the indicated line. Conversely the retained lines from an optimal example are feasible. Enumerating the splits, sizes and alternatives proves the claim.
\end{proof}

\paragraph{Reproduction without a solver.}
At positive $t$ write the two lines as $c+up$ and $d+v(1-p)$ with $u,v>0$. Set $a=u/t$, $b=v/t$. Feasibility requires
\[
 a\ge1/(x-l),\quad b\ge1/(r-y),\quad
 (y-l)a+(r-x)b\ge2 .
\]
For such $a,b$ the largest $t$ is the reciprocal of
\[
 \max\{a,b,1+la+xb,1+(1-y)a+(1-r)b\}.
\]
Indeed endpoint feasibility and the two cross-line constraints are equivalent, besides the individual slope bounds, to
\[
 \max\{u-1,t+lu-(1-x)v\}\le d-c
   \le\min\{1-v,yu-(1-r)v-t\}.
\]
Comparing all four lower--upper pairs gives the display. The objective in the reciprocal is nondecreasing in both variables. If both individual lower bounds satisfy the remaining inequality, use them. Otherwise use its equality boundary. If only one coefficient is positive, increase just that variable from the initial lower bounds. With two positive coefficients it suffices to test the segment endpoints and crossings of the four affine functions on that segment. With no positive coefficient the subproblem cannot yield a positive cost.

\paragraph{Application to measured counts.}
For the seven deployment comparisons of \cref{rrtab:controller} we checked monotonicity of both shares in command order and took $X_n$ to be the reachable shares in each comparison. The largest extra shortfall is zero without surge on these grids, also zero on the four tutorial stages, $1/160$ with a surge allowance of one at four to eight, and $1/140$ at five to ten. For example the first surge case is attained with base $(91/160,1)$ and candidate $(23/32,0)$. These are tight worst-case costs of fixing the command on top of fixing the candidate. There is no assumption that the service's fitted classifiers attain them.

\paragraph{Finite checks.}
For $4\le B\le128$ and $2\le M\le4B+6$ we tested the divisibility criterion on 33,625 fields, enumerating 5,841,375 internal commands. On 275 fields with $M\ge2B$ we compared the formula for $\Gamma_{B,M}$ with the ordered-menu calculation. Independently enumerating the vertices of 180 five-variable linear programs reproduced the elimination formula. We checked 2,100 additional score tables against computed bounds and verified the maximizing two-class examples by evaluating all available commands.

\paragraph{Which counts will actually be implemented?}
The nominal command may describe several possible implementations. \Cref{rrprop:ordered} still applies if one indexes states by both capacity and implementation. Use only commands that are active in every state. One can either require agreement of counts across implementations at a given capacity or allow disagreement while charging the shortfall of the worst state. In both comparisons each state retains all its own active choices as a benchmark. The former requirement can needlessly eliminate a good decision.

As an additional engineering check we compiled the same three numerical functions of \citet{argocode} with Go 1.27.5 on an ARM64 machine, with default settings and with optimization and inlining disabled for the command-line package. We took each integer size from 2 through 128, all 99 internal percentages and surge allowances zero and one. Out of 25,146 corresponding outputs nine differed, all at half-count ties with zero surge. The differences at sizes 5, 10, 25 and 50 included a zero candidate count under one build. After excluding inactive commands, shares were nondecreasing for both builds in every tested size and surge setting. All settings in the two service studies agreed across builds.

In the half-tie test, binary64 evaluation of the fractional part of $n(w/100)$ can use a fused multiplication and subtraction, permitted by \citet{gofusion}. For the default build we saw a fused instruction at the fractional-part calculation. For $n=30,w=65$, the separately rounded product is $19.5$, while multiplying the stored approximation of $.65$ by 30 and subtracting 19 in one operation gives a number slightly above $.5$. A separate reconstruction with these two rounding conventions reproduced all 50,292 counts. A high-end tie can also eliminate both options when the ceiling gives every replica to the candidate and the floor is excluded on ties. These statements concern the isolated numerical functions and two local builds. They do not establish the behavior or frequency of any production configuration.

\paragraph{A cost of requiring identical counts.}
At sizes 30 and 60 without surge, requiring equal counts across these two builds excludes requests of 5, 15 and 65 percent. Take a base $(0,1)$ and candidate $(10/13,3/13)$. The guarantee peaks at $.65$. Requesting 65 percent gives 19 or 20 copies at size 30, both optimal, and 39 at size 60 under both builds. Removing the command loses the fine optimum. The nearest available share is $1/60$ away, so the extra cost is $(10/13)/60=1/78$. The ordered-command calculation gives $1/78$ as the worst extra cost of a common command with equal counts and $1/120$ when the counts may differ. These two maxima can come from different score tables. The second is attained with base $(19/40,1)$ and candidate $(39/40,0)$. The associated calculator enumerates the measured commands for user-supplied scores. We checked it against a separate enumeration on 120 tables.

\paragraph{How many states are needed to explain a decision?}
On a given table it is useful to have a short explanation of why no other candidate could do better. For $J$ candidates, the price of a single setting on any ordered menu can be certified by at most $2J$ states, keeping the common command list and per-state benchmarks fixed. A state can be a capacity, a controller build, or their combination. The upper bound is the elementary interval case of Helly-type results for unions \citep{helly}. Its sharpness persists under the shared-base score restrictions.

For each candidate independently find its best possible maximum shortfall $t_j$. At each state form the set of command indices with shortfall \emph{strictly} below $t_j$. This is an interval by concavity and the order of the command outputs. The intersection is empty. Keep one empty interval if there is one. Otherwise keep the interval starting last and the one ending first. They alone preclude any command doing better. Taking the union of these witnesses over candidates leaves the optimum unchanged. Checking the achieved shortfall of the proposed configuration still uses every state.

To see why $2J$ states can be necessary, let $N=6(J+1)$ and $p_j=1/2+3j/N$ for $1\le j\le J$. Take base $(0,1)$ and candidates $(1/(2p_j),1-1/(2p_j))$. Their guarantees are $1/2-|p-p_j|/(2p_j)$ at share $p$. Give candidate $j$ two adjacent commands $2j-1,2j$ nominally producing $p_j$. Construct $2J$ states. State $i$ modifies \emph{only} command $i$, reducing the share by $1/N$ if $i$ is odd and increasing it by $1/N$ otherwise. These are ordered, active shares of $N$ replicas. At every state each candidate can reach its peak with at least one command. For candidate $j$ either own command loses $1/(2Np_j)$ in its modified state while every other command is always at least $2/N$ away in share. Thus the price is $1/(2Np_J)>0$. Removing any state $i$ lets the corresponding candidate use command $i$ throughout at zero cost. This is a construction for ordered controllers in general. We verified the construction for $J=1,\ldots,48$ including all 2,352 single-state deletions. We make no claim about the number of distinct builds of a specific system.
\subsection{When the release steps themselves are fixed}\label[appendix]{rrapp:steps}
A service may require a sequence of requested percentages before promotion. A team can choose the candidate, but has no freedom to change these steps. At capacity $n$ let $u_{ni}$ be the realized share at step $i$. Let $x_n=\min_i u_{ni}$, and assume the maximum share $b$ is common to all capacities. Write $X=\{x_n\}$ and $P=\max X$, so $0<\min X\le P\le b<1$. The capacities may occur in any order. No rounding assumption is needed.

Take the minimum of recall over step and class. By concavity the guarantee of candidate $j$ depends on the capacity only through the two extreme shares,
\[
 W_j(x)=\min\{f_j(x),f_j(b)\},\qquad W(x)=\max_j W_j(x),\qquad
 T_{\rm stage}=\min_j\max_{x\in X}\{W(x)-W_j(x)\}.
\]
Here the benchmark at each capacity chooses a candidate for the entire progression. Lowering the smallest realized share can reduce the best achievable guarantee. This setting need not have nested feasible sets.

\begin{theorem}[Prescribed stages]\label[theorem]{rrth:stages}
Let $a$ be the lowest class score of the base and let all scores be in $[0,1]$. For any finite collection of these progressions,
\begin{align*}
 T_{\rm stage} &\le (1-a)C,\qquad
       C=\max_{x\in X}\frac{x(P-x)}{P+x}.\\
 \intertext{If instead one simply keeps any candidate $j$ winning at the capacity with minimum share $z\in X$, then}
 \max_{x\in X}\{W(x)-W_j(x)\}
 &\le (1-a)\max\left\{P-z,\ \max_{x\in X:\,x\le z}\frac{x(z-x)}{z}\right\}.
\end{align*}
Both bounds are sharp for every such collection and $a$, with only two classes and two candidates. Thus the worst price of planning for any number of capacities is already determined by two of them.
\end{theorem}
\begin{proof}
Each $W_j$ is nondecreasing by concavity of $f_j$ on $[0,b]$. If $W(P)\le a$, a winner at any $z$ works everywhere. Indeed $f_j(0)=a$ and any $f_j(b)>a$ would imply $W_j(P)>a$ by interpolation. Hence each $W_j$ is constant at $f_j(b)$.

Suppose $W(P)>a$. A class attaining the base minimum gives $W(x)\le a+(1-a)x$. Interpolation from zero to any $z$ with $W_j(z)=W(z)>a$ gives
\[
 W_j(x)\ \ge\ a+x\,w(z)\quad(0<x\le z),\qquad
 w(z)=\frac{W(z)-a}{z}.
\]
In particular every $W(x)>a$. Select $z$ maximizing $w(z)$ among the $z\in X$ with $W(P)-W(z)\le(1-a)C$. This set contains $P$. At $x\ge z$ a winner $j$ for $z$ already meets the bound by monotonicity. Failure at a smaller $x$ would imply
\[
              w(x)>w(z)+(1-a)C/x\ge w(P)+(1-a)C/x .
\]
Then $W(P)-W(x)=P w(P)-xw(x)<(1-a)(P-x-PC/x)\le(1-a)C$. Thus $x$ itself was eligible with larger slope, a contradiction.

For an arbitrary $z$ and a winner there, shortfall at $x\ge z$ is at most
$W(P)-W(z)\le (P-z)w(P)$. At $x<z$ interpolation gives shortfall at most $x(w(x)-w(z))$. Since $z w(z)\ge xw(x)$ and $w(x)\le1-a$, this proves the second inequality.

For sharpness it suffices to take $a=0$ and then transform every score $s$ to $a+(1-a)s$. Pick $p$ attaining $C$. With base $(0,p)$ take candidates $(2p/(P+p),1)$ and $(1,p)$. At minimum share $x$ their guarantees are $2px/(P+p)$ and $\min(x,p)$. They trade places between $P$ and $p$, with equal margin $C$. For the second bound, base $(0,z)$ and candidates $(1,z),(1,1)$ tie at $z$ and give the first term at $P$. For the other term take base $(0,x)$ and candidates $(x/z,1),(1,x)$ for a maximizing $x\le z$. They tie at $z$ and the first loses $x(z-x)/z$ at $x$. The second bound is for any choice among ties. With a positive bound the stated winner can also be made unique with arbitrarily small loss of margin by slightly lowering both entries of its competitor.
\end{proof}

\paragraph{Protection on a common future table.}
Let $\mu=\max_{n,i}|u_{n+1,i}-u_{ni}|$ across consecutive capacities and matched steps. With a fixed candidate the maximum possible class loss is $\mu$. Across a change of candidate it is $b$ for that transition. Indeed at a given step the total variation is the absolute difference of shares for a fixed candidate and the larger of them for distinct candidates. Maximizing over all score tables commutes with the finite maximum over steps and classes. Thus a uniform loss cap $\eta$ is infeasible below $\mu$, costs $T_{\rm stage}$ for $\mu\le\eta<b$, and costs zero for $\eta\ge b$.

\paragraph{Example and checks.}
For the three settings of \cref{rrapp:stageexperiment} the shares are $(1/6,1/5,1/2)$ and $(1/10,3/11,1/2)$ at desired sizes five and ten. In the worst case, planning costs $1/40$ in minimum recall. Keeping an arbitrary winner at five costs up to $1/25$, and keeping one from ten costs up to $1/15$. The unavoidable protection level is $4/55$. The maximum difference occurs at the \emph{middle} step even though that step cannot lower either guarantee. This is where keeping the candidate differs from keeping the split.

We checked the two-size calculation on 3,720 rational examples, including 120 attaining equality. A separate enumeration of 7,162 progressions tested up to 12 capacities and arbitrary orderings. It includes 1,881 constructions attaining the planning bound and 2,550 checking sharpness for individual starting capacities. The supplementary calculator also evaluates the actual price on any supplied table, including schedules with unequal upper shares for which the theorem is inapplicable.
\subsection{A fixed percentage over many fleet sizes}\label[appendix]{rrapp:long}
Fix both versions. There is a second cost, even though the support can no longer change. Write $f(p)$ for their concave guarantee with entries in $[0,1]$. For fleet sizes $n=B,2B,\ldots,2^s B$, let $R_n(z)$ be the nearest active share to the requested fraction $z\in(0,1)$, with half ties rounded up. Write $U_n$ for the best guarantee on this pair, and
\[
 L_s=\min_{0<z<1}\max_n \bigl[U_n-f(R_n(z))\bigr].
\]
Define $\psi(t)=(1-t)(t-1/2)/(2t-1/2)$ for $1/2\le t\le1$.
\begin{theorem}[One setting over a finite horizon]\label[theorem]{rrth:long}
For even $B\ge4$ and $s\ge1$, the sharp universal bound is
\[
  L_s\ \le\ \frac1B \max_{j=2^{s-1},\ldots,2^s}\psi(j/2^s)
       \ \le\ \frac{2-\sqrt{3}}{4B}.
\]
Two classes suffice for equality in the first bound. The second constant is optimal uniformly over all finite horizons. The first bound is still sharp with requests restricted to $w/M$ if $M\ge 2^{s+1}B$.
\end{theorem}

\begin{proof}
For a given allowed shortfall, each size yields an interval of acceptable requested fractions. Indeed the acceptable counts are consecutive by concavity, and rounding is monotone. For any finite family, pairwise intersection of intervals suffices for a common point, including these half-open intervals. Thus it suffices to control each pair of sizes.

Compare $n$ and $rn$ with $r\ge2$ a power of two. On the coarse grid choose a best count $i$. If there is no improvement, request $i/n$. If a fine maximizer lies outside the active coarse range, requesting it also attains a coarse optimum by concavity and clipping. Otherwise a strict improvement must lie between the chosen coarse point and an adjacent coarse point, again by concavity. Assume it is at $(i+t)/n$ with $0<t<1$, in units of a coarse step. The other direction follows by reflection, choosing requests in cell interiors so the tie rule is immaterial. If $t\le1/2$, realize the two optima with a common request, shifting it infinitesimally toward $i/n$ in case of equality.

Suppose $t>1/2$. Write $u,v,m,h$ for the values at $i,i+t,i+1/2,i+1$, in these units. Requesting the fine optimizer costs $u-h$ at the coarse size. Requesting just below the coarse midpoint costs $v-m$ at the fine size. Hence the pair price is at most $\lambda=\min(u-h,v-m)$. Concavity gives $m\ge u+(v-u)/(2t)$. Thus $v-u\ge t\lambda/(t-1/2)$. The slope magnitude is at most one in fraction units, hence
\[
 \frac{1-t}{n}\ge v-h=(v-u)+(u-h)
      \ge \lambda\left(1+\frac{t}{t-1/2}\right).
\]
This gives $\lambda\le\psi(t)/n$. Each such $t$ belongs to the grid of denominator $2^s$ and $n\ge B$. Taking the largest bound and intersecting the intervals proves the first inequality. Differentiation gives the maximizer $t=(1+\sqrt3)/4$ on the continuous interval. Dyadic fractions approach it.

For sharpness at $s\ge2$, take a maximizing $t$ on the grid, put $i=B/2-1$, $x=(i+t)/B$, and $d=(1-t)/(2t-1/2)$. Use
\[
                  f(p)=\min\{1-(1+d)x+dp,\ 1-p\}.
\]
The maximizing $t$ can be taken in $[5/8,3/4]$ because $\psi$ increases to its unique maximum and decreases thereafter, and for $s=2$ it equals $3/4$. Hence $d\le1/2$ and $x\in[1/3,1/2]$, so the two lines have endpoints in $[0,1]$. Their peak is $x$. At size $B$ the unique optimum is $i$, beating $i+1$ by $\psi(t)/B$. At size $2^s B$ the peak is attainable. Any command producing $i$ or less at the coarse size gives at most the midpoint $(i+1/2)/B$ at the fine size, losing at least $d(t-1/2)/B=\psi(t)/B$. Any larger coarse count loses at least that amount on the first grid. For $s=1$ the bound is zero.

All thresholds are multiples of $1/(2^{s+1}B)$. A nonempty common command interval therefore contains a point of the requested $1/M$ grid when $M\ge 2^{s+1}B$. The extreme cells abutting zero and one have length at least $3/(2^{s+1}B)$ since both versions stay active. Restricting commands cannot improve the lower example.
\end{proof}

For example, with $B=4$ the vectors $(29/64,1)$ and $(45/64,0)$ give unique best counts $1,3,7$ on $4,8,16$ replicas. Adjacent optima can be implemented two at a time. No common percentage realizes all three, even if arbitrary real percentages are allowed. The minimum worst shortfall is $1/64$.
\subsection{Several candidates over a whole horizon}\label[appendix]{rrapp:many}
We now allow different candidates to win at different capacities. Consider
$\mathcal N=\{B,2B,\ldots,2^sB\}$ along successive doublings, with $B\ge4$, $s\ge2$.
Write $N=2^sB$, $t=1/N$, $q=1/(2B)$, $c=1-2q$ and $d=2q-t$ within this proof. Let $R_n(z)$ be the nearest active share to $z$, breaking half ties upward. Define
\[
 \mathcal C_{B,s,M}=\min_{j,\ w=1,\ldots,M-1}\max_{n\in\mathcal N}
 \big\{U_n-f_j(R_n(w/M))\big\},
 \qquad \lambda=\frac{c d}{2c+d}.
\]
Here $U_n$ permits all active counts at size $n$. We charge the configuration even for failing to match a count that a finite command grid cannot reach at that size.

\begin{theorem}[Uniform command grids]\label[theorem]{rrth:many}
For fixed $B\ge4$ and $M\ge2$, the bound $\mathcal C_{B,s,M}\le\lambda$ holds for every such game and every $s\ge2$ if and only if $B$ divides $M$ and $M\ge3B$. Under these conditions the bound is sharp at each horizon, with just two classes and two candidates. The same sharp bound holds for an arbitrary real request. To guarantee the bound it suffices to solve the separate optimization problems at $B,2B,N$.
\end{theorem}

\paragraph{A rounding estimate.}
Suppose $M\ge3B$. For an active share $p$ at $N$ let $z$ be a closest member of the internal command grid. We will use
\begin{align}
 |R_n(z)-p| &\le \lambda &&(n\ge4B), \label{rreq:large}\\
 |R_{2B}(z)-p| &\le \min\{q,2\lambda-7q/12\}. \label{rreq:medium}
\end{align}
At $B$ the error is at most $2\lambda$ unless ordinary rounding to $0$ or $B$ was clipped to an active count. Note that $\lambda\ge 3d/7$, since $c\ge3/4$ and $d\le1/4$. Also $\lambda\ge2q/3$ by inserting $d\ge3q/2$ and $c\ge3/4$ into the increasing expression for $\lambda$ and using $q\le1/8$.

If $p\in[1/M,1-1/M]$, then $|z-p|\le q/3$. Ordinary rounding adds at most half a step. Clipping to the nearest active point in place of zero or one gives error at most $\max\{1/n-t,|z-p|\}$, since $p\in[t,1-t]$. Thus the error for $n\ge4B$ is at most $7q/12$, and at $B$ an unclipped output has error at most $4q/3$.

Otherwise take $p<1/M$, the upper end being symmetric for the estimates. Then $z=1/M\le2q/3$. At $B,2B,4B$ the output is the smallest active share, with clipping at $B$. At $4B$ the error is at most $q/2$. For $n\ge8B$ it is at most $\max\{q/4,19q/24-t\}$, using $z-p\le 2q/3-t$ and an extra rounding error of at most $q/8$ when unclipped. This proves \eqref{rreq:large}.

In both cases the error at $2B$ is at most $\max\{q-t,5q/6\}$. For $s\ge3$, $\lambda\ge3(2q-t)/7\ge3q/4$. Thus $2\lambda-7q/12$ exceeds $5q/6$ and exceeds $q-t$ by at least $11q/84+t/7$, proving \eqref{rreq:medium}. For $s=2$, $p$ is a multiple of $q/2$ and $|z-p|\le q/3$ even near the boundary. At $2B$ the error is then at most $q/2$. This proves the estimates. Starting instead with an active share at $2B$, the closest command attains that share at $2B$, errs by at most $q$ at $B$ and by at most $7q/12$ at larger sizes. Indeed the share is a multiple of $q$ in $[1/M,1-1/M]$.

\paragraph{Constructive upper bound.}
Let $u=U_B$, $v=U_N$ and $g=v-U_{2B}$. Every $f_j$ is 1-Lipschitz. The benchmarks $U_n$ increase weakly. If $v-u\le\lambda$, request a coarse optimum exactly, possible since $B$ divides $M$. It is reproduced at every larger size. Henceforth $v-u>\lambda$. Take a final optimizer $j,p$ with $f_j(p)=v$, and try its closest command $z$. By \eqref{rreq:large} this meets the bound at all sizes from $4B$ up.

If it fails at $B$, set $r=R_B(z)$ and $h=v-f_j(r)$. Then $h>2\lambda$, so rounding at $B$ was clipped.
\begin{itemize}
\item At the upper boundary $r=c$ and $p>c$. A line of slope $b_{ji}-a_i$ binding at $c$ must have slope at least $h/(p-c)\ge h/d$. Every coarse policy scores at most $a_i+c(1-a_i)$ on that class. Thus
\[
 u-f_j(c)\le c(1-h/d)<c(1-2\lambda/d)=\lambda,
\]
a contradiction.
\item At the lower boundary $r=2q$ and $p<2q$. Now $v-u+\lambda<h\le 2q-p$, so $p<2q-2\lambda\le\lambda$. The base minimum $A$ satisfies $A\ge v-p>u$. A coarse optimizer $j_0$ must use share $2q$. Otherwise moving to $2q$ toward the base strictly improves it by concavity. Give $j_0$ the smallest command $1/M$. This attains $u$ at $B$ and share $q$ at $2B$. At sizes $n\ge4B$, $R_n(1/M)\le\max\{1/n,1/M+1/(2n)\}\le q$. At all larger sizes than $B$ its guarantee is at least $(u+A)/2$. Its shortfall is at most
\[
 v-(u+A)/2\le(v-u+p)/2<q-\lambda/2\le\lambda .
\]
\end{itemize}
These arguments use that clipping occurs at $z<q$ or $z\ge1-q$ and that $|z-p|\le2q/3$.

If instead the trial fails at $2B$, then \eqref{rreq:medium} implies $g<\min\{q-\lambda,\lambda-7q/12\}$. Request the closest command to an optimizer at $2B$ with its own candidate. This attains $U_{2B}$ there and loses at most $g+7q/12<\lambda$ at larger sizes. At $B$ the cost is at most
\[
 u-U_{2B}+q<q-\lambda+g<2(q-\lambda)\le\lambda .
\]
This completes the upper bound. The same result for real commands follows by using $M=3B$.

\paragraph{Sharpness.}
Put $w=1-t$ and $\beta=2c/(w+c)$. Use base $(0,c)$ and candidates $(\beta,1)$ and $(1,c)$. The first has guarantee $\beta p$ because the second coordinate is at least $p$. The second has guarantee $\min(p,c)$. At $B$ the first must give up $c-\beta c=\lambda$. At $N$ the second must give up $\beta w-c=\lambda$. This lower bound even allows independent commands once the candidate is chosen.

\paragraph{Why divisibility matters.}
Suppose $B$ does not divide $M$. Choose $s$ so large that $N\ge BM$. The share $c$ is unattainable at $N$ because every command is at least $1/(BM)$ from $c$, which lies in the interior of the active range. Let $e=(1-c)/c$. Give the base scores $(0,1)$, and let the candidates be
\[
   (\beta-\epsilon,1),\qquad (1,1-e),\qquad
              \epsilon=e/(2Nw).
\]
The second peaks at precisely $c$ with value $c$, attaining $U_B$. Thus the first loses $\lambda+\epsilon c$ at $B$. Every possible command on the second at $N$ gives at most $c-e/N$, whereas $U_N\ge(\beta-\epsilon)w=c+\lambda-e/(2N)$. Both fail. If $B$ divides $M$ but $M<3B$, take just one class and one candidate with $f(p)=p$. For sufficiently large $s$ we have $1/M-t>\lambda$, since the limiting value $c(1-c)/(1+c)$ is less than $1/(2B)$. The best request reaches only $1-1/M$ at $N$.

\paragraph{A whole-percentage failure even against reachable benchmarks.}
Use $B=8$, $N=128$, $M=100$ and take the nondivisibility construction with $\epsilon=1/2000$. The vectors are $(0,1),(447761/478000,1),(1,6/7)$. Here $U_B$ and $U_N$ are attainable at their respective sizes, but $7/8$ on the second candidate at size 128 is not. The neighboring whole percentages give 111 or 113 copies instead of 112. The unrestricted bound is $105/1912$. The first candidate has shortfall at least $211673/3824000$ at $B$, and a $99\%$ request attains this maximum across the five sizes. The second candidate loses at least $105/1912-(127/128)/2000+1/(7\cdot128)$ at $N$, which is larger. Thus the optimum with whole percentages is about $5.535$ points, just above the $5.492$ point bound for real commands. The lower comparison still holds if we only benchmark against counts attainable by whole percentages at each individual size.

\paragraph{Exact optimization on a specified horizon.}
For a common denominator $D_0$ of the input scores, all attainable payoffs at all these sizes are multiples of $1/(ND_0)$. For any threshold $y$, each inequality $a_i+(b_{ji}-a_i)p\ge y$ bounds $p$ on one side or is constant. Intersect the inequalities and take the first and last active grid points. An empty intersection detects infeasibility. Binary search on the integer units thus gives $U_n$ for each size. To test a proposed regret $\rho$, use thresholds $U_n-\rho$ for one candidate at all sizes. Each resulting count interval has an interval of commands as its preimage, including the left endpoint at a rounding tie and excluding the right. Clip to internal command integers and intersect over sizes. Accept if any candidate survives. A second binary search finds the exact optimum. This needs $O((s+1)Jd_0\log(ND_0+1))$ integer operations on numbers of polynomial bit length, for $J$ candidates and $d_0$ classes. It avoids enumerating replicas or commands.
\subsection{Future score tables, coupled routing and disagreement}\label[appendix]{rrapp:protection}
\paragraph{What the universal comparison permits.}
For two version distributions $x,y$, the worst drop on any fixed class over unrestricted common score tables in $[0,1]$ equals $\sum_j[x_j-y_j]_+=\|x-y\|_1/2$. This is the variational characterization of total variation. The upper bound follows by retaining only the positive coefficients. The maximizing row in \cref{rrcor:protect} is also possible as class recall if arbitrary classifiers are allowed, by stipulating which versions answer that class correctly. For fixed trained classifiers the supremum may be conservative. At radius $2q$ a switch first becomes feasible. For example, use one old candidate replica of $B$ and one new candidate replica of $2B$. The exact price on a specified planning table can be computed by enumerating pairs at any radius.

\paragraph{The full tradeoff with protection on arbitrary new cases.}
We now solve the asymmetric problem of \cref{rrapp:frontier} when a release can also change the candidate. We require $D\le\eta$ on every future common table, and first-capacity shortfall at most $\alpha$ on the planning table. Denote the least second-capacity shortfall on the planning table by $R_B^\eta(\alpha)$. Both tolerances are nonnegative. The two releases may use all active counts and may be controlled separately.

Set $u=U_B,v=U_{2B}$, $q=1/(2B)$ and $c=1-2q$. If $\eta<q$, then $R_B^\eta(\alpha)=v-u$, since exact duplication is necessary and a coarse winner is available. Otherwise a common candidate can realize its two best values with adjacent counts. Changing candidates from share $p$ to share $p'$ has total variation $\max(p,p')$. Thus there is a simple calculation on every table. Write $U_n^{\le\eta}$ for the best score at size $n$ with share at most $\eta$, using $-\infty$ for an empty menu. For $\eta\ge q$,
\[
 R_B^\eta(\alpha)=
 \begin{cases}
 \min\{R_B(\alpha),\,v-U_{2B}^{\le\eta}\} & U_B^{\le\eta}\ge u-\alpha,\\
 R_B(\alpha)&\text{otherwise}.
 \end{cases}
\]
Indeed any two such capped shares meet the protection requirement even if their candidates coincide. Checking the caps and individual candidate maxima suffices. This avoids searching all pairs of releases.

\begin{theorem}[Protection with unequal tolerances]\label[theorem]{rrth:robust}
For every $B\ge2$ define $\theta=2q$ for even $B$, $\theta=c$ for odd $B$. Over all finite planning tables with entries in $[0,1]$, the sharp supremum is
\[
\sup R_B^\eta(\alpha)=
 \begin{cases}
 q &0\le\eta<q,\\
 W_B(\alpha) & q\le\eta<\theta,\\
 \big[q-\tfrac{1-q}{c}\alpha\big]_+ & \theta\le\eta<1-q,\\
 0 & \eta\ge1-q .
 \end{cases}
\]
Here $W_B$ is the fixed-candidate frontier of \cref{rrth:frontier}. Two candidates and at most three classes suffice to approach these suprema.
\end{theorem}
\begin{proof}
Below $q$ duplication costs at most $q$, sharp when $f(p)=p$. At and above $1-q$ all pairs are feasible. Take $\eta$ in the remaining range.

\emph{Before $\theta$.} A fixed candidate always suffices for the upper bound. If $B$ is even, changing candidates would cost at least $2q$, giving equality on every table. For odd $B$ it can be feasible and yet offer no worst-case improvement until $\eta=c$. For $0\le\alpha<r<q$ use
\[
 l=c/2+r,\qquad a=(0,1,l),\quad b_j=(1,0,1),\quad b_k=(l/c,1,l).
\]
Candidate $j$ has grid values $c/2,1/2$, and $k$ reaches $l$ on both grids. The first release must use $k$ at share $c$. A smaller share loses at least $2ql/c\ge q$ on its first class, and $j$ costs $r$. A switch is therefore infeasible, leaving a second shortfall of $q-r$. Take $r$ down to $\alpha$. For $\alpha\ge q$ the claimed bound in this range is already zero.

\emph{At and above $\theta$.} Denote the third bound by $A(\alpha)$. For sharpness it suffices to consider $\alpha<r<qc/(1-q)$. Use $a=(0,c)$, $b_j=(1-r/c,1)$ and $b_k=(1,c)$. The values of $j$ are $c-r$ and $(1-q)(1-r/c)=c+A(r)$. Candidate $k$ obtains $c$ at both sizes. The coarse release must use $k$, and the only way to exceed $c$ is to give $j$ the highest fine share. Its total variation cost would be $1-q$. Again let $r$ decrease to $\alpha$.

For the upper bound let $j$ be a fine winner and $k$ a coarse winner. As in \cref{rrth:frontier}, set $r=u-U_{j,B}$, $s=v-U_{k,2B}$ and $h=v-U_{j,B}$. If $r\le\alpha$ retain $j$. Otherwise we can pay at most $s$ by retaining $k$. If $j$ wins at share $1-q$, the highest-share argument in that proof works for either parity and gives $s\le A(r)$. When $\eta\ge c$ all smaller fine shares can be combined with any coarse winner, finishing the odd case and $B=2$.

It remains to consider even $B\ge4$ and $2q\le\eta<c$. For an interior fine winner the earlier interior bound shows $s\le A(r)$. If the fine share is $q$, any coarse policy using share $2q$ within the tolerance would allow the fine winner directly. Suppose none exists. Let $x$ be a winning coarse share on $k$ and let $a_*=\min_i a_i$. Necessarily $x>2q$ and, by concavity,
\[
 u-\alpha>f_k(2q)\ge a_*+(2q/x)(u-a_*).
\]
Thus $u-a_*>\alpha/\rho$ for $\rho=1-2q/c>0$. On the fine winner the lowest-share estimates from \cref{rrth:frontier} give $h\le qv/(1-q)$ and $v-a_*\le q(1-v)/(1-q)$. Therefore
\[
 s\le h-r<qv/(1-q)-\alpha,\qquad
 s\le v-u < q(1-v)/(1-q)-\alpha/\rho .
\]
Averaging the bounds yields $s<q/(2(1-q))-\alpha(1+1/\rho)/2\le A(\alpha)$, since $(1+1/\rho)/2=(1-3q)/(1-4q)\ge(1-q)/c$. All bounds cover arbitrary finite numbers of candidate versions and classes.
\end{proof}

The smallest equal allowance at both sizes is the crossing with the diagonal, as in \cref{rrapp:frontier}. For even $B\ge4$ it stays at $q c/(2-3q)$ throughout the intermediate region, giving \cref{rrcor:protect}. On individual tables the improvement from switching can start much earlier. For instance, take $B=4$, $a=(.75,.68)$ and candidates $(.25,.75)$ and $(.75,.66)$. At four the second wins at share $1/4$, scoring $.675$. At eight the first wins at $1/8$, scoring $.6875$. Insist on zero initial sacrifice. The minimum second sacrifice is $.0125$ below $\eta=1/8$, $.01$ from $1/8$ to just below $1/4$, and zero at $1/4$ and above. The supplement computes both the instance solution and uniform bounds. An explicit scan of all pairs checked 466,785 frontier points from 48,750 enumerated and 600 random instances, with another 650 sharp constructions. These counts refer to mathematical checks, not field observations.

\paragraph{Extension to multiple steps.}
For a whole horizon, impose drop at most $1/(2n)$ on every adjacent step $n\to2n$ over every possible common table. This forces a fixed candidate by the same argument. Every single fixed command obeys the constraints, since rounding with active clipping gives consecutive counts $i$ and $2i$ or $2i\pm1$. To verify this, in an interior coarse cell the fine unrounded count belongs to $[2i-1,2i+1)$, and clipping at either end adds only values already mapped to the first or last fine count. By \cref{rrth:many}, with unrestricted requests the worst possible planning price is the same with a single command as it is with these protections and arbitrary time-varying requests. Indeed, the sharpness example already applies with a fixed candidate and free counts. This equality of \emph{worst} prices coexists with the pointwise separation in \cref{rrapp:long}.

\paragraph{Prediction changes.}
Consider a particular input with deterministic labels predicted by the base, the old candidate and the new candidate. Couple the two assignments with a common uniform number $Z$ in $[0,1)$, sending it to the candidate below the applicable share. The same coupling minimizes the probability of changing the predicted label simultaneously for every input. If all three labels are distinct, only the common mass on the base can match, and the coupling matches it. If the non-base labels coincide, nesting the two candidate events matches all but the difference of their shares. If either candidate agrees with the base, one output is deterministic, making the disagreement independent of the coupling. Thus in every case the minimum disagreement equals total variation between the distributions of output labels. This is a property of two versions sharing a base. More versions need not admit one coupling optimal for every input.

On a class, the average disagreement under any coupling bounds the absolute recall change, since correctness can change only on a disagreement. With one fixed candidate it equals the absolute share change times the class's fraction of base--candidate disagreements under the common uniform coupling. Independent assignment may change predictions even with an unchanged split. In the service experiment the common uniform is an analytic reference. It requires coordinating the routing at the two sizes.

\paragraph{What if traffic depends on the request?}
A replica ratio cannot, on its own, certify an expected recall. For example \citet{labrollout} describes a small experimental rollout with the replica constraint and an Envoy proxy routing by load. Slow and fast requests could have different class or error distributions. Even matching the nominal share \emph{within every class} would not suffice in general.

Fix one class and one candidate. Let $r$ be the fraction where only the candidate is right, $s$ the fraction where only the base is right. Suppose routing to the candidate may depend on the input, with mean $p$ in the class. The exact upper and lower gains over using the base everywhere, allowing arbitrary assignment of that mass, are
\[
 H(p)=\min\{p,r\}-[p+s-1]_+,\qquad
 L(p)=[p+r-1]_+-\min\{p,s\}.
\]
For $H$, assign traffic first to candidate-only successes, then ties, then base-only successes. Reversing this order gives $L$. Any fractional boundary can be realized by randomization. If each conditional routing probability must also lie in $[l,u]$ with $l<u$ and $l\le p\le u$, replace either function $g(p)$ by
\[
              l(r-s)+(u-l)g\big((p-l)/(u-l)\big).
\]
This follows by removing the mandatory mass and rescaling the remainder. At $l=u=p$ both gains reduce to $p(r-s)$ as in our uniform service. Without a cross-size constraint on assignment, the sharp maximum positive drop on this class is the positive part of the first upper gain minus the second lower gain. These are worst assignments, with no claim that the router observes correctness. For $r=s=p=1/2$ and unrestricted assignments the same model and split can lose 100 percentage points of recall by reversing which half receives the candidate. This example is possible with routing by input type alone. These formulas also agree with 2,144 enumerated cases with probabilities in $\{1/4,1/2,3/4\}$. An operator should check assignment probabilities conditional on the input, even if the aggregate proportions match.
\subsection{A fixed finite set of requested shares}\label[appendix]{rrapp:cmd}
\paragraph{Changing the benchmark.}
In \cref{rrth:many}, the benchmark at each size can use every active count. If an operator can send only $M-1$ different commands, that reference can become unattainable for large fleets. In this section both the path and the per-size benchmark must use commands $w/M$, with $w=1,\ldots,M-1$. The base stays the same, but the candidate and command may be reselected. Define $c_{\rm cmd}$ by \eqref{rreq:price} with these feasible sets and the corresponding benchmarks. If we additionally require that the path eventually uses one fixed candidate and command, write $c_{\rm one}$ for the resulting price. These quantities use the rounding model. In particular our statements about unbounded sizes do not assume the use of unbounded integers in a specific implementation.

\paragraph{Calculation.}
For each configuration $z=(j,w)$ let
\[
 g_z=a+(w/M)(b_j-a),\qquad u=\max_z\min_i g_{zi}.
\]
Retain those with minimum $u$ and let $I_z$ be the binding coordinates. Group the retained configurations by equal $g_z$. Take the eventual cycle $\mathcal H$ of $2^m\bmod M$. For $h\in\mathcal H$, define
\[
 e_{zh}=\left\lfloor\frac{hw}{M}+\frac12\right\rfloor-\frac{hw}{M},
 \qquad r_{zh}=\min_{i\in I_z} e_{zh}(b_{ji}-a_i),
 \qquad r_h=\max_{z\ \mathrm{retained}} r_{zh}.
\]
If $D_0$ clears all denominators of the scores, then for $B>MD_0$ no active clipping is necessary. Each entry is within $1/(2B)$ of its limit. Distinct limiting entries differ by at least $1/(MD_0)$, so no discarded configuration can win and no nonbinding coordinate of a retained configuration can determine its value. At residue $h$, its guarantee is exactly $u+r_{zh}/B$. A gain $r_{zh}$ can be positive when rounding improves a limiting command. In particular, nested feasible sets are unnecessary.

For bounded scaled shortfall a path eventually uses only retained configurations. As in \cref{rrapp:hard}, a stable such path eventually stays within one vector class $H$. Conversely any path in that class has adjacent vector changes of order $1/B$. It follows that
\[
 c_{\rm cmd}=\min_H\max_{h\in\mathcal H}\min_{z\in H}(r_h-r_{zh}),
 \qquad
 c_{\rm one}=\min_{z\ \mathrm{retained}}\max_{h\in\mathcal H}(r_h-r_{zh}).
\]
These are computable in polynomial time in $M$, the number of class and candidate scores and their encoding length, by iterating residues until a repeat. The dependence on $M$ is numerical. In particular, a scale of 100 gives just 20 recurrent residues, starting from $2^2$ modulo 100. The same test can find the earliest level permitting a permanent configuration at price $c_{\rm one}$ by checking the finite prefix through $B\le MD_0$ and any preperiod. A configuration meeting that price on the cycle must have a retained limit.

\paragraph{Two classes with a positive command price.}
Consider counts of correct predictions out of 400 per class,
\[
             a=(160,360)/400,\quad b_1=(240,360)/400,\quad b_2=(259,209)/400 .
\]
With arbitrary active counts the first candidate approaches minimum recall $0.6$ as its share approaches one, strictly above the second candidate's peak $0.598$ at share $0.8$. It eventually wins uniquely at $B-1$ copies and $c_{\rm act}=0$. With whole percentages the only retained configurations are $(1,99)$ and $(2,80)$. Their limiting vectors are $(0.598,0.9)$ and $(0.598,0.598)$. At residues $h$ the gains in the preceding formula are
\[
       r_{1h}=e_{1h}/5,\qquad
       r_{2h}=\min\{99e_{2h},-151e_{2h}\}/400 .
\]
On the cycle
\[
 4,8,16,32,64,28,56,12,24,48,96,92,84,68,36,72,44,88,76,52
\]
the second wins only at 64 and 56, with premiums over the first of $9/400$ and $1/80$, respectively. The first wins strictly at all other residues and by more than $9/400$ at residue 48. Thus $c_{\rm cmd}=c_{\rm one}=9/400$. Every exact path repeatedly incurs second-class drops tending to 30.2 percentage points. At sizes 32 and 64, enumerating the actual count routine gives the unique winning allocations of 31 copies of the first and 51 copies of the second, respectively. This particular early switch is also possible with all counts. It is the recurrence that requires the percentage restriction here.

\paragraph{A stable path can be cheaper than a fixed command.}
Delete the third class from \cref{rrfig:roll}. With $M=100$ the peak commands $60$ and $80$ are retained. They now have the same limiting vector, so $c_{\rm cmd}=0$. The scaled loss differences computed in \cref{rrsec:price} give $c_{\rm one}=1/20$. This is also why the shared percentage requirement in an operational decision deserves separate treatment.

\paragraph{If the command denominator itself is an input.}
When $M$ is binary encoded, testing $c_{\rm cmd}=0$ is coNP-complete, already with three classes. This distinction concerns the size of the command field, separate from encoding the scores.

For membership we avoid listing all commands. On candidate $j$, $w\mapsto f_j(w/M)$ is a concave sequence. Binary search on successive differences gives the interval of integer maximizers, including flat ties. Discard candidates below the highest value. In any retained interval every strictly internal integer has correction zero in all phases. Indeed each binding affine line has to attain at least the same value on both adjacent commands and so has zero slope. List the at most two endpoint commands per candidate. For each of their limiting vectors check if it is also attained by an internal command of any interval, by solving linear equations in one integer variable. If so, include correction zero in that vector class. If any internal commands exist, one may also test the option of simply staying on one such command with zero correction. All vector classes containing no endpoint have the same options in the price test. These lists suffice to compute $r_h$ and all relevant class maxima at a given residue in polynomial time in the input length. As in \cref{rrapp:hard}, to certify positive price supply a bad recurrent exponent for each listed class and for the zero-correction option if present. Integers $m$ between the bit length of $M$ and that length plus $M$ suffice.

For hardness reuse the three-class construction in \cref{rrapp:hard}, with a common base. Take $M$ to be the product of $63$, $3$ and all $64^n-1$ appearing in the construction. This has polynomial bit length. The only retained commands are the exact peaks. Now the count at each such command is rounded to the nearest integer, even if a different count on the segment would give higher payoff. The special loss in sixteenths is unchanged. For $p=31/63$ the final entry $47/31$ in the six-phase list becomes $48/31$, since the fractional part is $47/63$ and we round up. The other entries are unchanged. A matching digit still yields loss at most $15/28$. With a nonmatching digit we round up, obtaining loss at least $51/30>48/31$. Consequently full coverage gives price zero. Otherwise the ordinary class pays a maximum premium of $17/31$ while the special class still pays at least $28/31$. The resulting positive price is exactly $17/496$ in the original units.
\clearpage
\section{A prospective test of single-configuration rollouts}\label[appendix]{rrapp:service}
\subsection{How closely the system matches the model}

\paragraph{A real count constraint.}
In an active basic canary deployment one fraction of requests goes to an experimental version, the rest to the stable version. The Argo Rollouts documentation distinguishes approximating traffic by replica counts from using a traffic manager \citep{argocanary}. Its autoscaling page illustrates ceiling rounding \citep{argohpa}, which would give different answers. We pinned the implementation \citep{argocode}. We compiled the three unmodified count functions from the published Go file with a test driver. We used \texttt{maxSurge} zero and the default weight scale 100. All 606 outputs over $n=4,8,16,32,64,128$ and $w=0,\ldots,100$ matched nearest-integer rounding with larger half ties and with clipping to $1,\ldots,n-1$ on internal percentages. Endpoint commands return zero and $n$. This check concerns a particular count routine. Integer arithmetic in the theorems defines the mathematical model beyond the tested sizes.

A percentage control has its own granularity. The number of distinct active count pairs reached with one internal percentage on each doubling, in order, is $9/9,21/21,45/45,77/93,99/189$, with denominators $3(B-1)$ counting adjacent possibilities. In particular at four to eight all planned counts are achievable. The service has two constraints, a limit on simultaneous versions and discrete shares conditional on the fleet size. The random number generator itself need not have a bit limit. Larger fleets or separate traffic management can diminish this effect.

\paragraph{Deployment boundary.}
The model applies to a settled, healthy, equal-weight pool using per-request routing. We instantiated the pools on one machine. Each replica had a separate loopback HTTP listener, evaluating its assigned model in a Go process shared by that pool's workers. We used NGINX 1.28.3 with the \texttt{random} upstream method, a single worker, eight concurrent request streams, no proxy failover and no sticky routing \citep{nginx}. A request posted the 28 input bytes. The reply contained the replica index, model version and predicted class. We checked all three against the layout and an independent C++ prediction. Equivalent configurations within a target and release reused the same dispatch. Pool comparisons thus share inputs, versions and sometimes logs. The requests executed locally. We did not run Kubernetes, induce a scaling transition or use production traffic. Candidate replacement is a release decision we compare, independent of the controller's allocation calculation. We do not estimate availability, compute cost, throughput or the rate of such decisions in practice. \Cref{rrapp:protection} gives sharp limits if the router instead uses input-dependent probabilities.

\subsection{Data collection and timing}
\paragraph{Plan.}
The measurement, analysis, transfer and additional controls were specified in local files with digests and UTC times. These are an audit trail without third-party time certification. An excluded schema check at 08:01 UTC on January 1, 2027 established that the stream was available. The first two plans were written before the first scheduled snapshot. The transfer, additional control and controller sensitivity plans followed that snapshot and preceded any evaluated forecast or fitting of the transfer classifiers.

The scheduled source was the public worldwide METAR CSV cache \citep{metar} at 15 minutes after each hour, January 1 at 08:15 through January 2 at 07:15 UTC, indexed $0,\ldots,23$. The allowed transfer start window was seven minutes, with retries only after a failed retrieval and at least one minute apart. The collector retained the first valid fresh download, its digest, receipt time and server metadata. No backfilling was allowed. Reports required unique station ID in the file, valid coordinates, finite temperature, dew point and wind speed, and age between minus one and 80 minutes at receipt. Inputs included every passing station without reference to its next report. A matched station needed a valid report in the next file with observation time 30 to 90 minutes after its first one and strictly after the first receipt. In evaluation it also had to postdate commitment of all the origin's forecasts. Thus the actual target is the next qualifying snapshot change, with variable lead times. It need not be exactly one hour ahead. The cohort depends on reporting behavior.

\paragraph{Forecasts.}
Down and up correspond to changes at most $-1$ or at least $1$ in reported units, respectively. The remainder is the middle class. We use degrees Celsius for temperature and dew point and knots for wind speed. For origin $h=7,\ldots,22$, use transitions starting at $0,\ldots,h-4$ for fitting and $h-3,\ldots,h-1$ for calibration, in both cases ending by the current snapshot. An unavailable hour removes both touching transitions. At least two training and two calibration transitions and all three classes are required. We freeze all choices before collecting the next snapshot. Earlier test outcomes can enter later training when known. As a control we also use the first set of fitted models, choices and shares unchanged for subsequent batches.

Features comprise binned geography, elevation, report age, time-of-day and solar proxies, weather fields, reporting flags and differences from the prior hour when available. No identifier or future file is an input. A missing feature has a reserved bin. Within a target the base forest uses 32 trees of depth at most 9 with at least 24 samples per leaf. Alternatives use 24 trees at depth 6 with leaf minimum 50 or 32 trees at depth 12 with leaf minimum 12. Each tree subsamples three quarters of the rows without replacement. Each split considers five randomly selected features and uses a fixed-point weighted Gini criterion. Leaves and forest use hard votes. We cross the two shapes with ordinary weights, inverse frequency, and six variants multiplying one inverse-frequency weight by two or one half. The seed within a shape, target and tree is fixed across cost settings. This deliberately varied menu creates competing class priorities. The smaller menu retains ordinary and inverse-frequency weights alone for each shape. The experiment evaluates a routing decision under class imbalance. It does not benchmark forecast quality against weather services.

As a separate check we parsed the source CSV files a second time, paired observations by identifier, and computed changes in hundredths using rational arithmetic. The supplement includes the signed changes for each eligible transition, binned input features, timestamps, predictions and routing records. It allows checking label thresholds and matching cutoffs without distributing station identifiers or the original reports. As the public cache is overwritten, an outside reader cannot independently reconstruct these snapshots from the URL.

\paragraph{Selection.}
The original plans specify the seven arms. Within a candidate choose the best coarse score, breaking ties by higher pooled accuracy then smaller count. At eight keep the closest share among maximizing ones, then the smaller count. Across candidates, coarse ties prefer higher pooled accuracy, smaller candidate index then smaller count. Reselect first keeps the whole old solution on a fine tie whenever possible, then minimizes calibration drop, prefers the current candidate, and uses accuracy and indices. Continuous maximizes the unrestricted peak on $[0,1]$, breaking ties by the smaller maximum grid shortfall, then the smaller sum and then the lower index. One setting uses just the latter three criteria. Pick a central feasible integer percentage with the desired counts, taking the lower middle in a tie. Hold requests the exact original share. Single maximizes minimum calibration recall among all versions, including the base, breaking ties by pooled accuracy then index. These selection rules use exact fractions. In the endpoints control we permit pure choices. Counting the candidate identifier in that control can overstate a change when its traffic is zero.

\paragraph{Additional controls.}
Fine first chooses the candidate of Reselect at eight and optimizes within it at both sizes. Two hurdle policies use Hold unless Reselect improves on its calibration guarantee by more than 0.25 or 1 percentage point. A third uses Keep candidate unless replacing that candidate adds more than 0.25 point at eight. These comparisons use the committed version predictions. They require no new traffic. We also measure the disagreements in \cref{rrapp:protection}, on all dispatched inputs and separately on those with a later eligible outcome.

\paragraph{Aggregation.}
Every comparison uses the same matched examples at both sizes. Conditional on these, one version's recall is the ratio of correct count to class size. Weight by replica proportions before taking a minimum or maximum. These are exact conditional expectations of recalls under uniform allocation. The nonlinearity means that applying the same summary to realized traffic need not agree, even for Hold. Pooled accuracy averages over requests within a target-hour, macro recall averages over its classes, and final summaries give each target-hour equal weight. All differences are paired before averaging. Four contiguous blocks use hours 7--10, 11--14, 15--18 and 19--22. Overlapping histories, correlated weather, geography and reporting schedules preclude treating the observations as independent replicates. Leave-one-block-out results describe dependence on this single window. No significance tests are made.

\paragraph{Allocation sensitivity.}
For an additional calculation with the pinned count routine, we varied the starting size, restricted requested shares to at most $25\%$, or allowed one extra surge replica. This last case can implement $k/n$ or $k/(n+1)$ depending on the request and breaks nesting. At each size we give Reselect all shares reachable by a valid interior command. One setting optimizes over the pairs that a single command actually induces. Continuous selects by continuous peak and then uses the same static criterion within the winning candidate, with ties as in the supplementary plan. Values come from the same forecasts, with no extra serving. This comparison does not account for the cost of extra replicas.

A useful negative control is the basic example in the Argo Rollouts repository \citep{argosample}. It starts with five replicas and uses requests of 20, 40, 60 and 80 percent. Restricting to these requests and doubling five to ten leaves the feasible shares identical. With consistent tie breaking, Reselect stays put and no reduction in expected drop is possible. This control uses the example's weights and initial replica count. The doubling is our design.

\subsection{When does a change beat holding still?}\label[appendix]{rrapp:diagnostic}
In the three-class example, planning ahead prevents a 31.25-point loss at the first doubling. Yet the best common setting and Hold both allocate three quarters to M at both sizes. At eight they sacrifice 0.625 point in minimum recall against Reselect. This example alone gives no reason to prefer the new plan to holding the old split.

A small change reverses the comparison. Keep the base and X, and change M to $(.77,.64,1)$. Reselect still chooses three copies of M and then five of X. Continuous and One setting now choose three and then seven copies of M, feasible with a request of $85\%$. Relative to Reselect they reduce $D$ from 31.25 to 4.5 points and sacrifice 0 and 0.25 point of minimum recall. Compared with Hold they raise the final minimum from 67.75 to 68.5. In this constructed table a nonzero drop pays for a gain over inaction. The tradeoff depends on the table.

\paragraph{Diagnostic.}
Can the calibration table identify such occasions? We specified an additional diagnostic before the first evaluated forecast. For each target-hour and each of Continuous, One setting and Keep candidate, flag the plan if it meets all three criteria of the main screen \emph{on calibration in that target-hour}, and if its final minimum there strictly exceeds Hold's. Record these flags before dispatch. We evaluate the flags against the matched future labels and compute the full-window effect of using the flagged plan and defaulting to Reselect elsewhere. Both choices in this comparison are available at release planning. The original study screen applies to averages and does not condition on these flags.

\paragraph{Simultaneous score changes.}
As a sensitivity analysis suppose each calibration score may err by one point in either direction, clipped to $[0,100]$. A robust flag requires that the four inequalities hold throughout this box, without changing any of the planned allocations. The same perturbed table must be used on both sides of each comparison, as in robust baseline regret \citep{petrik}. This is a deterministic condition on a specified set. We make no probabilistic claim that the future table belongs to it.

Here is an exact calculation requiring no discretization of the scores. For a matrix $Z$ of at least two rows let
\[
 M_a(Z)=\max\{\gamma,\max_i Z_i a\},\qquad
 \gamma\in\{0,-\infty\}.
\]
With $\gamma=0$ take $a=x-y$ for old and new version distributions $x,y$ to obtain $D$. With $\gamma=-\infty$ take $a=-x$ to obtain the negative minimum recall. Thus each comparison is $M_a-M_b$ for suitable $a,b$. For a product of row boxes $\mathcal B_i$, put $L_i(v)=\min_{z\in\mathcal B_i} zv$. Write
\[
 c_i=\max\{\gamma,\max_{\ell\ne i} L_\ell(a)\},
 \qquad \Lambda=\{0,1\}\cup\{b_j/a_j: a_j\ne0,\ 0<b_j/a_j<1\}.
\]
Then the minimum of $M_a-M_b$ over the product is
\[
 \min_i \ \max_{\lambda\in\Lambda}
 \left[(1-\lambda)c_i+L_i(\lambda a-b)\right],
\]
also taking the minimum with $\max\{0,\max_i L_i(a)\}$ if $\gamma=0$.

To see this, expand the negative maximum in $-M_b$ as a minimum over rows, including the constant option when present. For a selected row $i$, all other rows can independently minimize their scores against $a$. This leaves $\min_{z\in\mathcal B_i}\{\max(c_i,za)-zb\}$. Mix the two terms of the inner maximum with weight $\lambda$ on $za$. Bilinear minimax interchanges the minimum and maximum on compact convex sets. The box minimum of a linear function uses lower endpoints on positive coefficients and upper endpoints on negative ones. The resulting function of $\lambda$ is piecewise linear with breakpoints only at the indicated ratios. Its maximum is attained in $\Lambda$. The constant option gives the extra term. We checked the formula against a separate vertex enumeration on 480 small rational instances. The calculation is useful even for the modified example above. The worst final advantage over Hold is then $-1.25$ points, so the calibrated opportunity is sensitive to errors.
\subsection{Forecast ledger and full results}
Across 24 snapshots the collector received 121,782 reports, of which 118,247 passed the input filter. The study missed no scheduled snapshot or forecast batch.
The 16 forecast origins contributed 78,413 station inputs. We excluded 1,412 unmatched inputs, 1,642 with an invalid report gap and 690 whose next observation did not postdate commitment, in that order. The 74,669 eligible pairs yielded 224,007 target labels for 48 variable-hours. The smallest class in one variable-hour contained 387 examples. The minimum, median and maximum matched report gaps were 30.0, 60.0 and 90.0 minutes. The shortest lead from commitment to a scored observation was 256.27 seconds.

Across all versions of the rolling and fixed releases, dispatch involved 93 release--target batches and 668 pools, with 4,048 replica instances summed over pools. We checked 3,271,930 HTTP responses. These requests are repeated uses of the same station inputs. For the 298 mixed pools, mean absolute deviation of realized candidate traffic share from the planned proportion was 0.482 points and the largest was 1.921 points, weighting pools equally. The shortest, median and longest intervals from receipt to commitment were 10.6, 15.4 and 19.2 seconds. The local digest lists support consistency checks. They do not provide external proof of time.

Throughout the following tables $F_4,F_8$ denote mean minimum recalls. A positive gain in $D$ means a smaller loss. A positive change in $F$ means a higher minimum. Differences use unrounded scores, so last digits can differ from subtraction of printed entries. No group is excluded on the basis of a tie or the sign of a change.
\begin{table}[ht]
\centering
\caption{Forecast results, including additional controls. All recall units are percentage points. Switch counts changes in candidate, and Move counts changes in the distribution over versions. Gains in $D$ are reductions from Reselect. The last column compares the final minimum to Hold.\label{rrtab:allservice}}
\small
\begin{tabular}{@{}lrrrrrrrrr@{}}
\toprule
Policy & Switch & Move & $D$ & $F_4$ & $F_8$ & Gain in $D$ & $\Delta F_4$ & $\Delta F_8$ & vs.\ Hold\\
\midrule
Reselect & 10 & 25 & 3.041 & 37.104 & 38.167 & $0.000$ & $0.000$ & $0.000$ & $+1.063$\\
Continuous & 0 & 30 & 3.883 & 36.044 & 37.488 & $-0.842$ & $-1.060$ & $-0.678$ & $+0.385$\\
One setting & 0 & 22 & 2.998 & 37.193 & 38.218 & $+0.043$ & $+0.090$ & $+0.051$ & $+1.115$\\
Keep candidate & 0 & 18 & 2.344 & 37.104 & 37.813 & $+0.698$ & $0.000$ & $-0.354$ & $+0.710$\\
Hold & 0 & 0 & 0.000 & 37.104 & 37.104 & $+3.041$ & $0.000$ & $-1.063$ & $0.000$\\
Base & 0 & 0 & 0.000 & 14.398 & 14.398 & $+3.041$ & $-22.706$ & $-23.769$ & $-22.706$\\
Best single & 0 & 0 & 0.000 & 33.142 & 33.142 & $+3.041$ & $-3.962$ & $-5.025$ & $-3.962$\\
Fine first & 0 & 25 & 3.264 & 37.063 & 38.167 & $-0.222$ & $-0.041$ & $0.000$ & $+1.063$\\
Hold 0.25 & 10 & 24 & 2.908 & 37.104 & 38.301 & $+0.134$ & $0.000$ & $+0.134$ & $+1.197$\\
Hold 1 & 8 & 22 & 2.384 & 37.104 & 38.219 & $+0.657$ & $0.000$ & $+0.052$ & $+1.115$\\
Switch 0.25 & 10 & 25 & 3.041 & 37.104 & 38.167 & $0.000$ & $0.000$ & $0.000$ & $+1.063$\\
\bottomrule
\end{tabular}

\end{table}
\begin{table}[ht]
\centering
\caption{Paired outcomes by variable-hour. The first triplet counts smaller, equal and larger $D$ than Reselect. The middle columns summarize $D_{\rm Reselect}-D_{\rm method}$. The last triplet counts higher, equal and lower final minimum than Hold.\label{rrtab:distro}}
\small
\begin{tabular}{@{}lrrrrrrrrr@{}}
\toprule
Method & Better & Tie & Worse & Min & Median & Max & Higher & Tie & Lower\\
\midrule
Continuous & 4 & 31 & 13 & $-8.646$ & $0.000$ & $+20.556$ & 19 & 18 & 11\\
One setting & 3 & 38 & 7 & $-7.798$ & $0.000$ & $+20.556$ & 18 & 26 & 4\\
Keep candidate & 7 & 38 & 3 & $-3.416$ & $0.000$ & $+20.556$ & 15 & 30 & 3\\
Hold & 25 & 23 & 0 & $0.000$ & $+0.446$ & $+20.556$ & 0 & 48 & 0\\
\bottomrule
\end{tabular}

\end{table}

\paragraph{Dispatch and coupling.} The realized statistic takes minima and maxima after actual assignment. Coupled disagreement describes the best possible matching across the two replica sets, using the same uniform draw for each request. Independent disagreement uses two fresh draws. Observed disagreement uses the logged predictions.\par
\begin{table}[ht]
\centering
\caption{Dispatched loss and minimum recalls, followed by disagreement in points. Coupled, independent and logged use all inputs. Matched uses common slots on eligible cases only, and Class is the largest class-conditional coupled disagreement, averaged across groups.\label{rrtab:logs}}
\small
\begin{tabular}{@{}lrrrrrrrr@{}}
\toprule
Policy & $D_{\rm log}$ & $F_{4,\rm log}$ & $F_{8,\rm log}$ & Coupled & Indep. & Logged & Matched & Class\\
\midrule
Reselect & 3.576 & 36.887 & 38.273 & 7.319 & 25.402 & 25.444 & 7.316 & 8.461\\
Continuous & 4.100 & 35.899 & 37.627 & 4.395 & 21.495 & 21.501 & 4.379 & 5.396\\
One setting & 3.446 & 36.984 & 38.312 & 3.311 & 23.074 & 23.101 & 3.298 & 3.985\\
Keep candidate & 2.869 & 36.887 & 37.892 & 2.719 & 23.983 & 24.061 & 2.709 & 3.236\\
Hold & 0.964 & 36.887 & 37.374 & 0.000 & 24.432 & 24.502 & 0.000 & 0.000\\
Base & 0.000 & 14.398 & 14.398 & 0.000 & 0.000 & 0.000 & 0.000 & 0.000\\
Best single & 0.000 & 33.142 & 33.142 & 0.000 & 0.000 & 0.000 & 0.000 & 0.000\\
\bottomrule
\end{tabular}

\end{table}
\begin{table}[ht]
\centering
\caption{Expected-drop frequencies, maximum and aggregate accuracy. The next four columns give macro and pooled accuracy at eight, first in expectation and then in the dispatch log. The final two columns are their four-replica expectations.\label{rrtab:macros}}
\small
\begin{tabular}{@{}lrrrrrrrrr@{}}
\toprule
Policy & $D>0$ & $D\ge1$ & Max $D$ & Mac. 8 & Pool 8 & Log mac. & Log pool & Mac. 4 & Pool 4\\
\midrule
Reselect & 25 & 23 & 20.556 & 48.585 & 49.890 & 48.647 & 49.923 & 47.805 & 49.403\\
Continuous & 30 & 29 & 8.646 & 48.729 & 50.521 & 48.779 & 50.587 & 48.152 & 51.097\\
One setting & 22 & 21 & 8.374 & 48.353 & 49.637 & 48.400 & 49.662 & 47.977 & 49.972\\
Keep candidate & 18 & 17 & 8.259 & 48.064 & 49.204 & 48.112 & 49.240 & 47.805 & 49.403\\
Hold & 0 & 0 & 0.000 & 47.805 & 49.403 & 47.863 & 49.400 & 47.805 & 49.403\\
Base & 0 & 0 & 0.000 & 43.633 & 58.493 & 43.633 & 58.493 & 43.633 & 58.493\\
Best single & 0 & 0 & 0.000 & 50.857 & 53.166 & 50.857 & 53.166 & 50.857 & 53.166\\
\bottomrule
\end{tabular}

\end{table}

\paragraph{Heterogeneity.} Each comparison uses the same release, input set and later observations at both sizes. Conditioning on a candidate change selects a subset on the basis of calibration. It cannot replace the unconditional comparison.\par
\begin{table}[ht]
\centering
\caption{Cases and controls. Switch is the number of candidate changes under Reselect. $G$ denotes its mean $D$ minus the indicated policy mean. Subscripts C and S refer to Continuous and One setting. Deltas are relative to Reselect in the indicated comparison. A selected subset is shown only if nonempty.\label{rrtab:blocks}}
\small
\begin{tabular}{@{}lrrrrrrrr@{}}
\toprule
Sample & $n$ & Switch & $G_C$ & $\Delta F_{4,C}$ & $\Delta F_{8,C}$ & $G_S$ & $\Delta F_{4,S}$ & $\Delta F_{8,S}$\\
\midrule
Temperature & 16 & 2 & $-0.147$ & $-1.318$ & $-1.344$ & $+0.209$ & $+0.425$ & $+0.025$\\
Dew point & 16 & 5 & $-2.797$ & $-1.675$ & $-0.237$ & $-0.796$ & $+0.146$ & $+0.400$\\
Wind & 16 & 3 & $+0.418$ & $-0.187$ & $-0.454$ & $+0.716$ & $-0.302$ & $-0.271$\\
Hours 7--10 & 12 & 4 & $-0.124$ & $-0.162$ & $-0.437$ & $+1.342$ & $+0.469$ & $-0.328$\\
Hours 11--14 & 12 & 4 & $-1.493$ & $-0.372$ & $-0.181$ & $-1.241$ & $-0.276$ & $+0.063$\\
Hours 15--18 & 12 & 1 & $-0.985$ & $-1.803$ & $-0.304$ & $+0.471$ & $0.000$ & $+0.471$\\
Hours 19--22 & 12 & 1 & $-0.766$ & $-1.904$ & $-1.792$ & $-0.400$ & $+0.166$ & $0.000$\\
Switched & 10 & 10 & $-0.310$ & $-1.091$ & $-0.358$ & $+0.206$ & $+0.431$ & $+0.247$\\
Same candidate & 38 & 0 & $-0.982$ & $-1.052$ & $-0.763$ & $0.000$ & $0.000$ & $0.000$\\
Planning table & 48 & 10 & $-0.966$ & $-1.047$ & $-0.297$ & $-0.088$ & $-0.112$ & $-0.047$\\
Smaller menu & 48 & 2 & $-0.110$ & $-0.155$ & $+0.153$ & $+0.158$ & $0.000$ & $+0.131$\\
Endpoints allowed & 48 & 7 & $+0.897$ & $+0.374$ & $+0.252$ & $+1.710$ & $-0.118$ & $-0.253$\\
Release frozen & 48 & 16 & $-1.199$ & $-0.860$ & $+0.232$ & $+1.416$ & $-0.516$ & $0.000$\\
\bottomrule
\end{tabular}

\end{table}
\begin{table}[ht]
\centering
\caption{Range of paired effects when omitting each four-hour block in turn.\label{rrtab:omitblock}}
\small
\begin{tabular}{@{}lrrrr@{}}
\toprule
Selection & Gain in $D$ & $\Delta F_4$ & $\Delta F_8$ & vs.\ Hold\\
\midrule
Continuous & $[-1.081, -0.625]$ & $[-1.359, -0.779]$ & $[-0.844, -0.307]$ & $[0.161, 0.507]$\\
One setting & $[-0.390, 0.471]$ & $[-0.037, 0.212]$ & $[-0.089, 0.178]$ & $[0.883, 1.437]$\\
\bottomrule
\end{tabular}

\end{table}
\begin{table}[ht]
\centering
\caption{Disagreement on the selected groups where Reselect changes the candidate. Columns use the same definitions as the disagreement columns of \cref{rrtab:logs}.\label{rrtab:switchedlog}}
\small
\begin{tabular}{@{}lrrrrr@{}}
\toprule
Policy & Coupled & Independent & Logged & Matched & Class\\
\midrule
Reselect & 24.832 & 34.772 & 34.766 & 24.864 & 28.206\\
Continuous & 6.314 & 21.325 & 21.368 & 6.286 & 7.844\\
One setting & 5.592 & 23.600 & 23.520 & 5.577 & 6.721\\
Keep candidate & 2.751 & 27.963 & 28.125 & 2.748 & 3.129\\
Hold & 0.000 & 26.982 & 26.894 & 0.000 & 0.000\\
Base & 0.000 & 0.000 & 0.000 & 0.000 & 0.000\\
Best single & 0.000 & 0.000 & 0.000 & 0.000 & 0.000\\
\bottomrule
\end{tabular}

\end{table}
\begin{table}[ht]
\centering
\caption{Whole percentage controls. Pairs counts distinct pairs of shares from one valid command. Switch and $D_R$ refer to Reselect. The other columns give its loss minus method loss and method minus Reselect minima at the small and large sizes. The capped policy requests at most 25 percent. Stages uses just the tutorial percentages. Only the two unrestricted surge rows lack nesting.\label{rrtab:controller}}
\small
\begin{tabular}{@{}lrrrrrrrrr@{}}
\toprule
Grid & Pairs & Switch & $D_R$ & $G_C$ & $\Delta F_{s,C}$ & $\Delta F_{l,C}$ & $G_S$ & $\Delta F_{s,S}$ & $\Delta F_{l,S}$\\
\midrule
4 to 8 & 9 & 10 & 3.041 & $-0.842$ & $-1.060$ & $-0.678$ & $+0.043$ & $+0.090$ & $+0.051$\\
8 to 16 & 21 & 9 & 2.120 & $+0.344$ & $-0.678$ & $-0.334$ & $+0.711$ & $+0.019$ & $-0.044$\\
16 to 32 & 45 & 4 & 1.521 & $+0.617$ & $-0.334$ & $+0.037$ & $+0.606$ & $-0.410$ & $+0.009$\\
4 to 8, cap & 2 & 1 & 0.268 & $+0.268$ & $-2.420$ & $-2.531$ & $+0.137$ & $+0.243$ & $0.000$\\
4 to 8, surge & 21 & 5 & 2.838 & $+0.187$ & $-0.899$ & $-0.044$ & $+0.597$ & $+0.098$ & $+0.548$\\
5 to 10, surge & 27 & 5 & 3.444 & $+1.085$ & $-0.781$ & $-0.284$ & $+1.074$ & $-0.131$ & $+0.060$\\
5 to 10, stages & 4 & 0 & 0.000 & $0.000$ & $-0.514$ & $-0.514$ & $0.000$ & $0.000$ & $0.000$\\
\bottomrule
\end{tabular}

\end{table}

\paragraph{Could different tie decisions have sufficed?}
We audited the 48 rolling calibration tables separately, without using any future responses. This supplemental calculation quantifies the conflict of the constraints themselves. Of 10 candidate changes by Reselect, 0 could be avoided by some choice of exact optimizers. Reselect's mean $D$ over \emph{all} tables was 2.918 points, with a maximum of 18.593. For each allowance $\epsilon$ we enumerated all $48\times112$ active pairs of small and large policies per table, allowing any candidate and split meeting the two shortfall limits. The reported minimum $D$ lets the pair depend on that table and allowance.

Keeping the entire allocation is impossible exactly when $U_8-U_4>\epsilon$. Changing candidates is necessary exactly when $T_4>\epsilon$. The former gap is the price of Hold and the latter the price of One setting. Mean prices (maximum in parentheses), in points, were 1.486 (5.511) for Hold, 0.433 (5.474) for Keep candidate, 1.063 (8.237) for Continuous, and 0.160 (2.418) for One setting. We computed each price as the larger shortfall within a table. All statements here concern the planning data.
\begin{table}[ht]
\centering
\caption{Calibration only. Move counts tables forcing a different allocation and Switch counts those forcing a different candidate. The next three columns count tables by smallest achievable drop. The last two report the mean and maximum of this drop. Tolerances and drops are in points.\label{rrtab:required}}
\small
\begin{tabular}{@{}lrrrrrrr@{}}
\toprule
$\epsilon$ & Move & Switch & $D_{\min}>0$ & $D_{\min}\ge0.25$ & $D_{\min}\ge1$ & Mean & Maximum\\
\midrule
0 & 25 & 10 & 25 & 24 & 22 & 2.787 & 18.593\\
0.25 & 24 & 9 & 24 & 23 & 21 & 2.577 & 18.593\\
\bottomrule
\end{tabular}

\end{table}
\subsection{What finite traffic adds to the measured drop}\label[appendix]{rrapp:routing}
For a fixed set of requests and labels, denote by $\widehat D$ the largest positive same-class drop computed on the actual routed predictions. With old and new correctness indicators $X_i,Y_i$,
\[
 \widehat D=\max\left(0,\ \max_c \frac{1}{n_c}\sum_{i:\,y_i=c}(X_i-Y_i)\right).
\]
Every class here has $n_c>0$ requests. Replacing each summand by its conditional mean gives our primary $D$. Convexity implies $D\le\ee\widehat D$. In particular, Hold can have $D=0$ and still exhibit a large loss on a finite window routed twice. We calculate the size of this effect without any resampling of the weather.

\paragraph{Reusing randomness across the scale change.}
Consider any coupling of the two assignments for each request, with the prescribed version shares conditional on that input and independence across requests. One implementation uses a single uniform key per request and thresholds it twice at the two different candidate shares. This is the common random numbers principle \citep{crn}, also used to study disagreement in \cref{rrapp:protection}.

\begin{proposition}[Paired routing]\label[proposition]{rrprop:paired}
If each release uses a common base and one candidate, all deterministic, this one-key scheme minimizes $\ee\phi(\widehat D)$ for every convex nondecreasing function $\phi$ among the above couplings. The same scheme works for all possible true labels without observing them. The candidate can differ between releases.
\end{proposition}
\begin{proof}
Fix the labels. For one request the conditional correctness probabilities $u,v$ are fixed. Varying $w=\Pr(X_i=Y_i=1)$ gives masses $u-w,v-w$ at $1,-1$ for the difference, with the remaining mass at zero. Increasing $w$ can only reduce an expectation of a convex function of this difference. Because the same base serves both policies, if its output is correct, success at either size is an upper interval in the common key, possibly the whole interval. If the base is wrong, both success sets are lower intervals, possibly empty. Either way $w=\min(u,v)$ simultaneously for every label. Conditional on all other requests the objective is convex in this single difference. Replace couplings one request at a time. The same construction with one key per request at all sizes attains the pairwise minima simultaneously whenever every release shares the base.
\end{proof}

There are two limits. First, consider a class with two requests where the candidate alone is correct on one and the base alone on the other. Increase the share from $1/4$ to $3/4$ with the same candidate. With independent keys across requests the one-key scheme gives $\ee\widehat D=1/8$. Reusing a single key across the two requests too makes their changes cancel exactly. Other classes can have identical predictions throughout. Second, the scheme need not minimize the chance of exceeding a threshold. Suppose instead only the candidate is right on both requests, and the share falls from $3/4$ to $1/4$. The chance of a strictly positive drop is $3/4$ under one key and $9/16$ under antithetic keys $(Z,1-Z)$. The latter gives independent differences across requests taking values $1,-1$ with probabilities $3/4,1/4$. The mean drop rises from $1/2$ to $9/16$.

\paragraph{Computing the two reference distributions.}
We fixed this additional calculation before issuing forecasts. One reference uses independent routing at the two capacities, the other reuses each request's key. Both use independent draws across requests. For each request let $a,b\in\{-1,0,1\}$ denote the old and new candidates' respective correctness advantages over the base. With shares $k/8,l/8$ the contribution is $a\ind\{Z<k/8\}-b\ind\{Z'<l/8\}$. For independent keys this is a sum of two signed Bernoulli terms. With $Z=Z'$ it is one signed Bernoulli term of mean $(ka-lb)/8$, since $ab\ge0$. Grouping equal terms within each class yields a sum of independent signed binomials. Convolve their probability masses, scale the class sums by $1/n_c$, and multiply their cumulative probabilities to obtain the law of the maximum at nonnegative thresholds.

We round each binomial mass and convolution coefficient down to a multiple of $2^{-72}$ using integer arithmetic, then compute the last step exactly. This constructs a submeasure of the true law. Its missing mass bounds the error in both the expected drop and the probability of a drop of at least one point. We checked errors below $10^{-12}$ points before output rounding. A separate direct enumeration over routed correctness outcomes verified both laws in 7,607 cases. The reference laws condition on the actual predictions and eligible labels. Only the HTTP columns use the measured dispatch.
\begin{table}[ht]
\centering
\caption{Finite-window routing on the rolling forecasts. First four numeric columns give mean drops in points. Integrate computes $D$ after averaging the assignments. Common and Separate give $\ee\widehat D$ for a shared key or independent keys at both capacities. HTTP gives the observed drop. Last three columns give mean probabilities or observed frequencies of $\widehat D\ge1$ point in percent. All averages weight target-hours equally.\label{rrtab:routecalculus}}
\small
\begin{tabular}{@{}lrrrrrrr@{}}
\toprule
Policy & Integrate & Common & Separate & HTTP & Common & Separate & HTTP\\
\midrule
Reselect & 3.041 & 3.052 & 3.558 & 3.576 & 47.612 & 69.295 & 64.583\\
Continuous & 3.883 & 3.885 & 4.265 & 4.100 & 59.990 & 75.960 & 68.750\\
One setting & 2.998 & 3.000 & 3.567 & 3.446 & 43.601 & 68.059 & 60.417\\
Keep candidate & 2.344 & 2.345 & 3.014 & 2.869 & 35.267 & 63.991 & 56.250\\
Hold & 0.000 & 0.000 & 1.044 & 0.964 & 0.000 & 45.308 & 41.667\\
\bottomrule
\end{tabular}

\end{table}
\clearpage
\subsection{A second service with externally specified stages}\label[appendix]{rrapp:stageexperiment}
A release engineer may have no discretion over the stages. We took the starting replica count and every active \texttt{setWeight} from a public model-serving example \citep{modelpattern}. It describes a model server at five replicas with requests of 10, 25 and 50 percent, then full promotion. We focus on the three internal stages, where both versions serve. We kept these weights fixed, added a counterfactual second size of ten, and specified a positive surge allowance of one. We used the same published count routine, yielding the six allocations in \cref{rrapp:steps}. We neither infer a production configuration from the example nor run its image, timers, promotion or abort logic. This additional experiment was planned before any prospective forecast, after some archival fits. It uses only the incoming series.

\paragraph{Selecting a candidate.}
For each rolling release choose one candidate for the entire sequence. At a given size maximize the worst recall across the three stages and three classes. \emph{Reselect} does so independently at the two sizes. At five break ties by higher pooled accuracy, then lower index. Average the three pooled accuracies with weights $1/4,1/4,1/2$, proportional to the example's pauses. At ten first prefer the old candidate and then the smallest matched drop on calibration, followed by the same accuracy and index rules.
\emph{Plan} minimizes the larger of the two shortfalls on the actual controller fractions. Break ties by the sum of shortfalls and then index. \emph{Nominal} instead uses the three ideal percentages at both sizes, resolving ties by the full Plan ordering. \emph{Keep} and \emph{Fine} use the respective winners at the smaller and larger sizes throughout. The two selection implementations use exact fractions and a separate common-integer scale. These release decisions are alternatives available before serving. Keep describes leaving the candidate unchanged during a scale change.

\paragraph{Execution.}
We used the same input rows and the rolling classifiers without refitting. After sealing the primary forecasts we recorded the choices for this progression, sent a copy of every input to all six allocations for each distinct selected candidate and target, and sealed the new logs separately. The serving code differed only in allowed pool sizes. Each pool used the same random routing protocol as before. Scoring again requires observation times strictly after commitment, here using the later timestamp. Labels can consequently differ in eligibility between the two experiments. We also require a 30-minute lead in a separate sensitivity check on each experiment. Both experiments share fitted models and almost all inputs. They are paired counterfactuals, with no claim of independent replication.

\paragraph{Export check.}
In a packaging rehearsal a reader failure revealed an ordering error in five of the first 45 release files. Sorting decimal identifiers as strings can put version 10 before 2. We reordered whole groups by integer identifier, checked every pool against its original sealed file and verified the inverse permutation byte for byte. The original reader then verified the dispatches. No requests were repeated or dropped to resolve this discrepancy. The main replay also now compares both output files byte for byte, avoiding a string-order mismatch on hour keys. The supplement documents both checks.

Here $D$ takes the maximum over the nine matched stage--class combinations. Each comparison concerns the same active step at the two capacities. Dropping all the way to the base, changing the requested stages, or using a traffic manager would alter the feasible set. In particular the two early stages cannot retain the same traffic shares during this doubling.

\paragraph{Execution checks.}
We ran all six pools per distinct chosen model for each target across 16 batches. We checked 1,675,794 actual dispatched replies in 342 pools. The median additional time to seal these records was 2.0 seconds (range 1.8 to 3.1). Among 78,413 inputs we matched 74,669, and the minimum lead was 254.33 seconds. The mean absolute deviation in traffic shares across pools was 0.483 points. Reselect changed candidates in 9 of 48 variable-hours. The 30-minute sensitivity retained 72,873 and 72,873 input--outcome pairs for the primary and prescribed-stage measurements respectively. All three classes remained represented in each target-hour.
\begin{table}[ht]
\centering
\caption{Same progression for every policy, in points. Top five rows integrate over traffic assignments. Bottom five rows use the realized logs. Each triplet on the right gives the drop reduction and changes in minimum recall relative to Reselect (R) and Keep (K).\label{rrtab:stages}}
\small
\begin{tabular}{@{}lrrrrrrrrr@{}}
\toprule
Policy & $D$ & $F_5$ & $F_{10}$ & $G_R$ & $\Delta^R_5$ & $\Delta^R_{10}$ & $G_K$ & $\Delta^K_5$ & $\Delta^K_{10}$\\
\midrule
Reselect & 6.309 & 21.865 & 19.107 & $0.000$ & $0.000$ & $0.000$ & $-1.449$ & $0.000$ & $+0.009$\\
Plan & 4.879 & 21.898 & 19.168 & $+1.430$ & $+0.032$ & $+0.060$ & $-0.019$ & $+0.032$ & $+0.069$\\
Nominal & 4.919 & 21.850 & 19.107 & $+1.390$ & $-0.016$ & $0.000$ & $-0.059$ & $-0.016$ & $+0.009$\\
Keep & 4.860 & 21.865 & 19.098 & $+1.449$ & $0.000$ & $-0.009$ & $0.000$ & $0.000$ & $0.000$\\
Fine & 4.919 & 21.850 & 19.107 & $+1.390$ & $-0.016$ & $0.000$ & $-0.059$ & $-0.016$ & $+0.009$\\
\midrule
Reselect & 6.424 & 21.756 & 19.198 & $0.000$ & $0.000$ & $0.000$ & $-1.274$ & $0.000$ & $+0.034$\\
Plan & 5.084 & 21.813 & 19.285 & $+1.341$ & $+0.057$ & $+0.087$ & $+0.067$ & $+0.057$ & $+0.121$\\
Nominal & 5.111 & 21.847 & 19.198 & $+1.314$ & $+0.090$ & $0.000$ & $+0.040$ & $+0.090$ & $+0.034$\\
Keep & 5.151 & 21.756 & 19.164 & $+1.274$ & $0.000$ & $-0.034$ & $0.000$ & $0.000$ & $0.000$\\
Fine & 5.111 & 21.847 & 19.198 & $+1.314$ & $+0.090$ & $0.000$ & $+0.040$ & $+0.090$ & $+0.034$\\
\bottomrule
\end{tabular}

\end{table}
\begin{table}[ht]
\centering
\caption{Individual stage drops (requested percentage), expected results with a 30-minute minimum lead, and expected results on the subset of candidate changes under Reselect. Dashes indicate an empty subset.\label{rrtab:stageplans}}
\small
\begin{tabular}{@{}lrrrrrrrrr@{}}
\toprule
Policy & $D_{10\%}$ & $D_{25\%}$ & $D_{50\%}$ & $D_{30m}$ & $F_{5,30m}$ & $F_{10,30m}$ & $D_{sw}$ & $F_{5,sw}$ & $F_{10,sw}$\\
\midrule
Reselect & 4.055 & 5.218 & 2.291 & 6.312 & 21.761 & 18.982 & 12.426 & 24.877 & 22.347\\
Plan & 4.071 & 4.627 & 0.000 & 4.873 & 21.783 & 19.041 & 4.798 & 25.049 & 22.669\\
Nominal & 4.173 & 4.626 & 0.000 & 4.912 & 21.737 & 18.982 & 5.010 & 24.794 & 22.347\\
Keep & 4.025 & 4.577 & 0.000 & 4.854 & 21.761 & 18.972 & 4.697 & 24.877 & 22.300\\
Fine & 4.173 & 4.626 & 0.000 & 4.912 & 21.737 & 18.982 & 5.010 & 24.794 & 22.347\\
\bottomrule
\end{tabular}

\end{table}
\begin{table}[ht]
\centering
\caption{Actual traffic results on the subset of candidate changes under Reselect. Signs as in \cref{rrtab:stages}.\label{rrtab:stage_sw}}
\small
\begin{tabular}{@{}lrrrrrrrrr@{}}
\toprule
Policy & $D$ & $F_5$ & $F_{10}$ & $G_R$ & $\Delta^R_5$ & $\Delta^R_{10}$ & $G_K$ & $\Delta^K_5$ & $\Delta^K_{10}$\\
\midrule
Reselect & 12.388 & 24.778 & 22.504 & $0.000$ & $0.000$ & $0.000$ & $-6.792$ & $0.000$ & $+0.184$\\
Plan & 5.238 & 25.080 & 22.967 & $+7.150$ & $+0.302$ & $+0.463$ & $+0.358$ & $+0.302$ & $+0.647$\\
Nominal & 5.381 & 25.260 & 22.504 & $+7.007$ & $+0.482$ & $0.000$ & $+0.215$ & $+0.482$ & $+0.184$\\
Keep & 5.596 & 24.778 & 22.320 & $+6.792$ & $0.000$ & $-0.184$ & $0.000$ & $0.000$ & $0.000$\\
Fine & 5.381 & 25.260 & 22.504 & $+7.007$ & $+0.482$ & $0.000$ & $+0.215$ & $+0.482$ & $+0.184$\\
\bottomrule
\end{tabular}

\end{table}
\begin{table}[ht]
\centering
\caption{Primary comparison, 4 and 8 replicas, requiring at least 30 minutes between the original commitment and the observation time of the outcome. The final three columns give improvements relative to Reselect.\label{rrtab:lead30}}
\small
\begin{tabular}{@{}lrrrrrr@{}}
\toprule
Policy & $D$ & $F_4$ & $F_8$ & Gain in $D$ & $\Delta F_4$ & $\Delta F_8$\\
\midrule
Reselect & 3.062 & 37.093 & 38.174 & $0.000$ & $0.000$ & $0.000$\\
Continuous & 3.859 & 35.987 & 37.473 & $-0.797$ & $-1.107$ & $-0.701$\\
One setting & 2.984 & 37.167 & 38.243 & $+0.078$ & $+0.073$ & $+0.069$\\
Keep candidate & 2.335 & 37.093 & 37.838 & $+0.727$ & $0.000$ & $-0.336$\\
Hold & 0.000 & 37.093 & 37.093 & $+3.062$ & $0.000$ & $-1.080$\\
\bottomrule
\end{tabular}

\end{table}
\clearpage
\subsection{Two releases from decision to outcome}\label[appendix]{rrapp:worked}
We specified this display rule after five training snapshots but before the first forecast. In each service take the first rolling release in which Reselect changed candidate across sizes, falling back to the first release if there was no change. Order by origin and then by temperature, dew point and wind speed. Only calibration decisions determine the choice. In A the planner can set one percentage. B uses the three fixed stages. Both cases are included in the preceding totals.

\paragraph{A. Temperature, origin $7$.} The first candidate change was at this release. Its commitment time was January 1 at 15:15:39 UTC. The two counts $k,k^\prime$ are out of four and eight. A common request $w$ is in percent.
\paragraph{B. Temperature, origin $9$.} The first candidate change was at this release. Its commitment time was January 1 at 17:15:36 UTC. The candidate shares at requests of 10, 25 and 50 percent are $(1/6,1/5,3/6)$ and $(1/10,3/11,5/10)$, respectively.
\begin{table}[ht]
\centering
\caption{Number correct for each version used below. The first row of each service gives the class denominators, which are shared across models. Both samples are specific to the indicated release.\label{rrtab:workcounts}}
\small
\begin{tabular}{@{}llrrrrrr@{}}
\toprule
& & \multicolumn{3}{c}{Calibration} & \multicolumn{3}{c}{Later observations}\\
Service & Version & Down & Middle & Up & Down & Middle & Up\\
\midrule
A & Class total & 2,651 & 7,202 & 4,667 & 832 & 1,820 & 2,124\\
A & 0 (base) & 678 & 6,197 & 2,461 & 193 & 1,377 & 1,694\\
A & 10 & 1,847 & 3,509 & 3,324 & 657 & 485 & 1,906\\
A & 16 & 1,821 & 4,261 & 2,819 & 649 & 650 & 1,784\\
B & Class total & 2,436 & 5,727 & 6,243 & 682 & 2,063 & 2,001\\
B & 0 (base) & 877 & 3,888 & 5,171 & 200 & 1,253 & 1,617\\
B & 8 & 1,963 & 1,998 & 5,163 & 531 & 668 & 1,587\\
B & 11 & 2,185 & 1,007 & 5,403 & 604 & 260 & 1,688\\
\bottomrule
\end{tabular}

\end{table}
\begin{table}[ht]
\centering
\caption{Policy decisions and conditional expected scores in points. Columns $j,j^\prime$ identify the candidate at the smaller and larger sizes. Loss identifies the class of the largest positive drop on later data, including its requested stage in B. We give the first maximizer in stage and then class order. A dash in Loss means no positive drop on the scored cases. $F,F^\prime$ are the minima at each size.\label{rrtab:workdecisions}}
\footnotesize
\begin{tabular}{@{}llcrrrrrrrrrrr@{}}
\toprule
& & & \multicolumn{5}{c}{Allocation} & \multicolumn{3}{c}{Calibration} & \multicolumn{3}{c}{Later observations}\\
& Policy & Loss & $j$ & $j^\prime$ & $k$ & $k^\prime$ & $w$ & $D$ & $F$ & $F^\prime$ & $D$ & $F$ & $F^\prime$\\
\midrule
A & Reselect & Up & 10 & 16 & 3 & 7 & -- & 7.157 & 58.053 & 59.444 & 3.778 & 38.901 & 40.707\\
A & Continuous & Middle & 16 & 16 & 3 & 7 & 90 & 3.360 & 57.912 & 59.444 & 4.993 & 45.701 & 40.707\\
A & One setting & Middle & 16 & 16 & 3 & 7 & 90 & 3.360 & 57.912 & 59.444 & 4.993 & 45.701 & 40.707\\
A & Keep candidate & -- & 10 & 10 & 3 & 6 & 75 & 0.000 & 58.053 & 58.053 & 0.000 & 38.901 & 38.901\\
A & Hold & -- & 10 & 10 & 3 & 6 & 75 & 0.000 & 58.053 & 58.053 & 0.000 & 38.901 & 38.901\\
B & Reselect & Middle 50\% & 8 & 11 & -- & -- & -- & 8.652 & 43.432 & 41.371 & 9.889 & 37.414 & 35.249\\
B & Plan & Down 10\% & 11 & 11 & -- & -- & -- & 3.659 & 42.736 & 41.371 & 3.949 & 36.670 & 35.249\\
B & Nominal & Down 10\% & 11 & 11 & -- & -- & -- & 3.659 & 42.736 & 41.371 & 3.949 & 36.670 & 35.249\\
B & Keep & Down 10\% & 8 & 8 & -- & -- & -- & 2.972 & 43.432 & 40.460 & 3.236 & 37.414 & 34.179\\
B & Fine & Down 10\% & 11 & 11 & -- & -- & -- & 3.659 & 42.736 & 41.371 & 3.949 & 36.670 & 35.249\\
\bottomrule
\end{tabular}

\end{table}

\paragraph{How to check a row.}
Candidates 1--8 are the shallower forests and 9--16 the deeper ones. Within each block the order is ordinary, inverse frequency, then inverse frequency with double and half weight on Down, on Middle and on Up in turn. Let $m_i$ denote a class total and $v_{ji}$ the corresponding correct count. A share $k/n$ of model $j$ gives recall $100[(n-k)v_{0i}+kv_{ji}]/(nm_i)$ in points. Minimize over classes and, for B, over stages. For $D$, subtract large-size recalls from small-size recalls before maximizing over matched classes and stages, including zero as an option. Use the same selected versions on the new cases. The example program in the supplement reproduces the selection directly from the frozen releases and recomputes the later counts from prediction files and time-filtered observations.
\clearpage

\subsection{Eight additional classification tasks}\label[appendix]{rrapp:archive}
We specified a convenience sample of public multiclass datasets from the UCI repository before running the learning pipeline. The tasks are Letter Recognition \citep{letter}, Covertype \citep{covertypeUCI}, Human Activity Recognition Using Smartphones \citep{har}, Wall-Following Robot Navigation Data \citep{wall}, Page Blocks Classification \citep{pageblocks}, Landsat Satellite \citep{sat}, Dry Bean \citep{drybean} and Sensorless Drive Diagnosis \citep{drive}. We use all numeric features, the 24-sensor version for navigation, and the original class sets. These are held-out comparisons with archived labels, separate from the prospective measurement.

For activity and satellite, reserve the supplied test splits. For Letter reserve the last 4,000 of 20,000. In these three tasks rotate one of five shuffled stratified development folds for calibration and fit on the other four, with the same test split throughout. In the other five use fold $i$ for evaluation, $(i+1)\bmod 5$ for calibration and the remaining three for training. Use seed 32017. Only for Covertype, subsample 60,000 training rows by label stratification with seed $32017+i$. The splits are finite table comparisons. Repeated participants, sensor sequences and within-domain correlations limit extrapolation.

We fit a standard 64-tree random forest with depth limit 12 and minimum leaf size four. Eight challengers have 64 trees each, crossing random forests or extremely randomized trees with depth/leaf settings $(8,8)$ or (unlimited, 1), and ordinary or balanced training. Each tree uses square-root feature sampling. Random forests bootstrap and extra trees use the full training set. We use scikit-learn 1.8.0 with one job per model and seed $88700+i$. A prediction digest and all calibration choices are saved before computing the evaluation counts. We average equally over the five folds within a dataset and then over datasets. These folds share data. They are not 40 independent replications.

The eight sources contain 700,795 examples before partitioning. We distinguish genuine ties in the paired losses from changes in the selected optimizer. The five rotations within each source have equal weights throughout. The evaluation rows can recur when the test set is fixed. A group selected by an observed switch is a diagnostic only.
\begin{table}[ht]
\centering
\caption{Five rotations per task. Switch is the number changing candidates under Reselect, and $D_R$ is its drop. Columns C and S compare Continuous and One setting to Reselect as in \cref{rrtab:blocks}. Bottom rows use all 40 rotations, except for the last row when conditioned on a switch.\label{rrtab:archive}}
\small
\begin{tabular}{@{}lrrrrrrrr@{}}
\toprule
Data & Switch & $D_R$ & $G_C$ & $\Delta F_{4,C}$ & $\Delta F_{8,C}$ & $G_S$ & $\Delta F_{4,S}$ & $\Delta F_{8,S}$\\
\midrule
Letter & 0 & 0.000 & $0.000$ & $0.000$ & $0.000$ & $0.000$ & $-0.298$ & $-0.348$\\
Covertype & 0 & 0.000 & $0.000$ & $-2.873$ & $-1.687$ & $0.000$ & $0.000$ & $0.000$\\
Activity & 1 & 0.713 & $+0.545$ & $+0.250$ & $0.000$ & $+0.550$ & $0.000$ & $-0.262$\\
Wall following & 0 & 0.087 & $-0.002$ & $+0.794$ & $+0.846$ & $-0.002$ & $+0.717$ & $+0.731$\\
Page blocks & 1 & 0.443 & $-0.084$ & $+0.435$ & $0.000$ & $-0.833$ & $0.000$ & $-1.812$\\
Landsat & 0 & 1.447 & $0.000$ & $0.000$ & $0.000$ & $0.000$ & $0.000$ & $0.000$\\
Dry Bean & 0 & 0.111 & $0.000$ & $0.000$ & $0.000$ & $0.000$ & $0.000$ & $0.000$\\
Sensorless drive & 0 & 0.000 & $0.000$ & $0.000$ & $0.000$ & $0.000$ & $0.000$ & $0.000$\\
All tasks & 2 & 0.350 & $+0.057$ & $-0.174$ & $-0.105$ & $-0.036$ & $+0.052$ & $-0.211$\\
Endpoints allowed & 0 & 0.000 & $0.000$ & $+0.093$ & $+0.093$ & $0.000$ & $+0.093$ & $+0.093$\\
Calibration & 2 & 0.494 & $+0.215$ & $-0.361$ & $-0.121$ & $+0.074$ & $0.000$ & $-0.024$\\
Switched & 2 & 1.375 & $+1.152$ & $+1.712$ & $0.000$ & $-0.709$ & $0.000$ & $-5.184$\\
\bottomrule
\end{tabular}

\end{table}
\begin{table}[ht]
\centering
\caption{Mean held-out scores with both versions active. Pure policies appear as outside options. Switch counts changes in candidate, and Move counts changes in the distribution over versions. Gains in $D$ are reductions from Reselect. The last column compares the final minimum to Hold.\label{rrtab:archiveall}}
\small
\begin{tabular}{@{}lrrrrrrrrr@{}}
\toprule
Policy & Switch & Move & $D$ & $F_4$ & $F_8$ & Gain in $D$ & $\Delta F_4$ & $\Delta F_8$ & vs.\ Hold\\
\midrule
Reselect & 2 & 31 & 0.350 & 82.153 & 83.252 & $0.000$ & $0.000$ & $0.000$ & $+1.099$\\
Continuous & 0 & 33 & 0.293 & 81.979 & 83.147 & $+0.057$ & $-0.174$ & $-0.105$ & $+0.994$\\
One setting & 0 & 30 & 0.386 & 82.206 & 83.041 & $-0.036$ & $+0.052$ & $-0.211$ & $+0.888$\\
Keep candidate & 0 & 30 & 0.385 & 82.153 & 82.993 & $-0.035$ & $0.000$ & $-0.259$ & $+0.840$\\
Hold & 0 & 0 & 0.000 & 82.153 & 82.153 & $+0.350$ & $0.000$ & $-1.099$ & $0.000$\\
Base & 0 & 0 & 0.000 & 68.672 & 68.672 & $+0.350$ & $-13.481$ & $-14.580$ & $-13.481$\\
Best single & 0 & 0 & 0.000 & 83.641 & 83.641 & $+0.350$ & $+1.488$ & $+0.389$ & $+1.488$\\
Fine first & 0 & 31 & 0.292 & 82.239 & 83.252 & $+0.058$ & $+0.086$ & $0.000$ & $+1.099$\\
Hold 0.25 & 1 & 22 & 0.261 & 82.153 & 83.213 & $+0.089$ & $0.000$ & $-0.039$ & $+1.059$\\
Hold 1 & 1 & 15 & 0.236 & 82.153 & 83.207 & $+0.114$ & $0.000$ & $-0.045$ & $+1.054$\\
Switch 0.25 & 1 & 30 & 0.281 & 82.153 & 83.219 & $+0.069$ & $0.000$ & $-0.033$ & $+1.066$\\
\bottomrule
\end{tabular}

\end{table}
\begin{table}[ht]
\centering
\caption{Paired archived outcomes by rotation. The first triplet counts smaller, equal and larger $D$ than Reselect. The middle columns summarize $D_{\rm Reselect}-D_{\rm method}$. The last triplet counts higher, equal and lower final minimum than Hold.\label{rrtab:archivedist}}
\small
\begin{tabular}{@{}lrrrrrrrrr@{}}
\toprule
Method & Better & Tie & Worse & Min & Median & Max & Higher & Tie & Lower\\
\midrule
Continuous & 2 & 36 & 2 & $-0.420$ & $0.000$ & $+2.724$ & 27 & 8 & 5\\
One setting & 2 & 36 & 2 & $-4.167$ & $0.000$ & $+2.749$ & 24 & 11 & 5\\
Keep candidate & 1 & 38 & 1 & $-4.167$ & $0.000$ & $+2.749$ & 23 & 12 & 5\\
Hold & 20 & 20 & 0 & $0.000$ & $+0.023$ & $+2.749$ & 0 & 40 & 0\\
\bottomrule
\end{tabular}

\end{table}
\begin{table}[ht]
\centering
\caption{Average effects on seven sources after excluding the named task. Each group of four columns gives the drop reduction, changes of both minima and final advantage over Hold (H).\label{rrtab:archiveloo}}
\small
\begin{tabular}{@{}lrrrrrrrr@{}}
\toprule
Omitted & $G_C$ & $\Delta F_{4,C}$ & $\Delta F_{8,C}$ & C vs.\ H & $G_S$ & $\Delta F_{4,S}$ & $\Delta F_{8,S}$ & S vs.\ H\\
\midrule
Letter & $+0.066$ & $-0.199$ & $-0.120$ & $+0.717$ & $-0.041$ & $+0.102$ & $-0.192$ & $+0.645$\\
Covertype & $+0.066$ & $+0.211$ & $+0.121$ & $+1.377$ & $-0.041$ & $+0.060$ & $-0.241$ & $+1.014$\\
Activity & $-0.012$ & $-0.235$ & $-0.120$ & $+1.107$ & $-0.119$ & $+0.060$ & $-0.204$ & $+1.023$\\
Wall following & $+0.066$ & $-0.313$ & $-0.241$ & $+1.004$ & $-0.041$ & $-0.043$ & $-0.346$ & $+0.899$\\
Page blocks & $+0.078$ & $-0.261$ & $-0.120$ & $+0.600$ & $+0.078$ & $+0.060$ & $+0.017$ & $+0.737$\\
Landsat & $+0.066$ & $-0.199$ & $-0.120$ & $+0.885$ & $-0.041$ & $+0.060$ & $-0.241$ & $+0.764$\\
Dry Bean & $+0.066$ & $-0.199$ & $-0.120$ & $+1.149$ & $-0.041$ & $+0.060$ & $-0.241$ & $+1.028$\\
Sensorless drive & $+0.066$ & $-0.199$ & $-0.120$ & $+1.111$ & $-0.041$ & $+0.060$ & $-0.241$ & $+0.990$\\
\bottomrule
\end{tabular}

\end{table}
\paragraph{A closer look at both replacements.}
The active-grid calibration optimizers have disjoint candidate sets on just two of 40 rotations. These are also the only two switches under Reselect. The held-out outcomes point in opposite directions. We describe both because conditioning on the favorable one would substantially overstate the benefit of planning.

On Activity, rotation 0, the coarser optimizer uses candidate 7 and the finer uses candidate 3. The smallest held-out class has 420 items. The drop of 2.749 points falls to 0.025 with Continuous, which also gains 1.250 points at four and matches the final guarantee. One setting retains the original split and eliminates the drop, but forgoes 1.310 points at eight.

On Page blocks, rotation 0, the switch is from candidate 6 to candidate 2. One class has only six items in each of calibration and evaluation. Reselect has an 8.333-point drop on calibration and no drop on evaluation. One setting reduces the former to 6.250 points but incurs 4.167 points on evaluation and loses 9.058 points in the final minimum against Reselect. Continuous incurs 0.420 point of held-out drop. Thus even the sign of a measured benefit can change between the planning and evaluation samples. Nothing in the planning bound requires these score tables to agree.

Over all tasks neither plan meets the reference screen. Allowing endpoints removes all changes of candidate under Reselect. With the active constraint removed, the best single version selected on calibration also has higher average held-out minimum recall than the active Reselect policy at either capacity. It can be more consequential to check which constraints really apply than to tune a mixture under constraints that can be avoided.

\clearpage
\subsection{Calendar replication on archival observations}\label[appendix]{rrapp:calendar}
We added this diagnostic to check dependence on New Year's Day. We fixed it after the first incoming training transition and before any prospective forecast was issued. We used the first Wednesday of every month in 2026 and the public Iowa Environmental Mesonet ASOS archive \citep{iem}. For each date we requested all available routine reports in a 24-hour interval starting at 07:15 UTC. Divide the day into consecutive one-hour bins, including the left endpoint only. Identify a station by its reported code and coordinates to two decimals. Keep the latest report per bin, excluding a tied latest time, missing required fields and invalid coordinates. Require a 30--90 minute interval between consecutive observations and the second timestamp strictly after the first bin's end. Times in this archive need not be receipt times, so this is a retrospective comparison. 

We replay the 16 rolling origins of each date separately, using the same training and calibration windows, costs, tie rules and models. For targets we compare differences of the reported temperatures directly with $\pm1.8$ degrees Fahrenheit, equivalent to one degree Celsius. The wind-speed threshold remains one knot. For features we convert temperatures to hundredths of a degree Celsius, omit the unavailable automatic-report indicator by setting it to zero, and use solar declination $-23.44\cos(2\pi(d+10)/365)$ degrees on day $d$. The same fixed day-of-year offset was used throughout this archive. For each origin we saved calibration choices before computing the evaluation counts. No additional traffic was sent. The archive lacks an independent publication clock and differs in its source filters and units.

Across 12 days we matched 916,072 of 938,684 station inputs and retained all 576 variable-hours. We average equally within date and then over dates. Continuous and One setting reduce mean $D$ on 6 and 11 dates, respectively. There is only one date per month. The dates share locations and may have correlated conditions. These results do not enter the prospective screen.
\begin{table}[ht]
\centering
\caption{Archived routine reports, without live delivery. Pairs counts matched input--outcome pairs before multiplying by three targets. The final column gives the decrease in $D$ with Keep candidate. Signs follow \cref{rrtab:blocks}.\label{rrtab:months}}
\footnotesize
\begin{tabular}{@{}lrrrrrrrrrr@{}}
\toprule
Date & Pairs & Switch & $D_R$ & $G_C$ & $\Delta F_{4,C}$ & $\Delta F_{8,C}$ & $G_S$ & $\Delta F_{4,S}$ & $\Delta F_{8,S}$ & $G_K$\\
\midrule
2026-01-07 & 74,102 & 10 & 3.535 & $-0.013$ & $-1.005$ & $-0.728$ & $+1.076$ & $-0.058$ & $-0.024$ & $+1.335$\\
2026-02-04 & 75,113 & 15 & 4.592 & $+0.756$ & $-0.601$ & $+0.268$ & $+0.936$ & $-0.431$ & $-0.050$ & $+1.679$\\
2026-03-04 & 76,372 & 7 & 3.954 & $+0.077$ & $-0.026$ & $+0.312$ & $+0.646$ & $-0.303$ & $-0.076$ & $+0.931$\\
2026-04-01 & 74,163 & 19 & 3.509 & $-1.698$ & $-2.045$ & $-0.061$ & $-0.580$ & $-0.904$ & $-0.153$ & $+0.600$\\
2026-05-06 & 77,408 & 18 & 3.329 & $-0.278$ & $-1.936$ & $-0.104$ & $+1.424$ & $-0.291$ & $-0.184$ & $+2.043$\\
2026-06-03 & 77,261 & 9 & 3.697 & $+0.025$ & $-0.522$ & $-0.193$ & $+0.657$ & $+0.113$ & $+0.033$ & $+0.812$\\
2026-07-01 & 76,226 & 14 & 3.552 & $-0.687$ & $-0.651$ & $+0.082$ & $+0.734$ & $+0.120$ & $+0.196$ & $+1.169$\\
2026-08-05 & 76,884 & 7 & 3.543 & $+0.269$ & $-0.533$ & $+0.057$ & $+0.556$ & $-0.238$ & $-0.058$ & $+0.653$\\
2026-09-02 & 77,273 & 12 & 3.474 & $-0.254$ & $-1.434$ & $+0.086$ & $+0.778$ & $+0.234$ & $+0.835$ & $+1.183$\\
2026-10-07 & 75,409 & 12 & 4.528 & $+1.265$ & $+0.493$ & $+0.164$ & $+1.546$ & $+0.585$ & $+0.069$ & $+2.029$\\
2026-11-04 & 77,557 & 15 & 4.028 & $-0.102$ & $-1.354$ & $-0.224$ & $+0.814$ & $-0.250$ & $+0.030$ & $+1.481$\\
2026-12-02 & 78,304 & 8 & 5.382 & $+1.788$ & $-1.578$ & $-0.471$ & $+2.028$ & $-0.813$ & $+0.156$ & $+2.644$\\
\bottomrule
\end{tabular}

\end{table}
\begin{table}[ht]
\centering
\caption{Equal-date averages on the calendar comparison. Columns give levels and paired improvements with the same sign conventions as \cref{rrtab:allservice}.\label{rrtab:calendarall}}
\small
\begin{tabular}{@{}lrrrrrrr@{}}
\toprule
Policy & $D$ & $F_4$ & $F_8$ & Gain in $D$ & $\Delta F_4$ & $\Delta F_8$ & vs.\ Hold\\
\midrule
Reselect & 3.927 & 38.873 & 39.858 & $0.000$ & $0.000$ & $0.000$ & $+0.984$\\
Continuous & 3.831 & 37.941 & 39.790 & $+0.096$ & $-0.933$ & $-0.068$ & $+0.917$\\
One setting & 3.042 & 38.687 & 39.922 & $+0.885$ & $-0.186$ & $+0.065$ & $+1.049$\\
Keep candidate & 2.547 & 38.873 & 39.910 & $+1.380$ & $0.000$ & $+0.053$ & $+1.037$\\
Hold & 0.000 & 38.873 & 38.873 & $+3.927$ & $0.000$ & $-0.984$ & $0.000$\\
Base & 0.000 & 16.544 & 16.544 & $+3.927$ & $-22.329$ & $-23.313$ & $-22.329$\\
Best single & 0.000 & 36.716 & 36.716 & $+3.927$ & $-2.157$ & $-3.141$ & $-2.157$\\
Fine first & 3.906 & 38.113 & 39.858 & $+0.021$ & $-0.760$ & $0.000$ & $+0.984$\\
Hold 0.25 & 3.650 & 38.873 & 39.895 & $+0.277$ & $0.000$ & $+0.037$ & $+1.021$\\
Hold 1 & 3.032 & 38.873 & 39.876 & $+0.895$ & $0.000$ & $+0.019$ & $+1.003$\\
Switch 0.25 & 3.703 & 38.873 & 39.912 & $+0.224$ & $0.000$ & $+0.054$ & $+1.038$\\
\bottomrule
\end{tabular}

\end{table}
\begin{table}[ht]
\centering
\caption{Paired contrasts on omitting any one calendar date, range over omissions.\label{rrtab:seasonloo}}
\small
\begin{tabular}{@{}lrrrr@{}}
\toprule
Selection & Gain in $D$ & $\Delta F_4$ & $\Delta F_8$ & vs.\ Hold\\
\midrule
Continuous & $[-0.058, 0.259]$ & $[-1.062, -0.831]$ & $[-0.102, -0.008]$ & $[0.858, 1.004]$\\
One setting & $[0.781, 1.018]$ & $[-0.256, -0.121]$ & $[-0.006, 0.087]$ & $[0.996, 1.129]$\\
\bottomrule
\end{tabular}

\end{table}

\paragraph{The simpler alternative.}
Keeping the four-replica winner and adjusting only its share reduced $D$ on all twelve dates, by 0.600 to 2.644 points. It also had a higher mean minimum at eight than Reselect, although the sign of this small difference changed when one date was omitted. Its advantage over Hold comes from the change of share alone. In these data a lower worst-case planning price for One setting did not imply smaller held-out expected class losses than keeping the first winner.

\subsection{Does the missing percentage matter on the new forecasts?}\label[appendix]{rrapp:fielddata}
After deriving \cref{rrprop:gamma}, we fixed one more diagnostic before the first evaluated prediction. It uses the first size pair along the tested doublings where the routine misses adjacent pairs, namely 32 to 64. The pinned numerical routine agreed with the rounding rule on another 190 outputs when called with denominator 96. This is a mathematical comparison with a modified function argument. It does not require or assume that a basic rollout exposes that setting. The default field has denominator 100. Both fields reach every active count when used separately at each size.

For each calibration table we compared the best common candidate and command at each denominator under the One setting objective. We kept that pair of plans fixed for scoring, recording both before dispatch. Ties followed the controller sensitivity analysis. We also recomputed optimal costs directly on the evaluation tables as a diagnostic of the constraint. These hindsight minima were never used to choose a release. The calculations use version predictions, without sending requests to pools of 32 or 64 replicas.

Of 48 units, the 100-denominator field increased the optimal calibration cost in 3. Its average and largest increases were 0.01423 and 0.36259 points. The selected allocations or candidate differed in 3 units, including 0 changes of candidate. On the new tables the hindsight cost was strictly higher in 3, with mean and maximum increases of 0.01523 and 0.30877 points. A difference of optimal costs on the same table must be nonnegative by \cref{rrprop:gamma}. Differences of actual performance on subsequent cases can have either sign.
\begin{table}[ht]
\centering
\caption{32 to 64. The first two numbers are minimum attainable planning costs on calibration and in hindsight. The last three use held-out data and the original plans. All values are in percentage points.\label{rrtab:fielddata}}
\small
\begin{tabular}{@{}lrrrrr@{}}
\toprule
Field & Calibration & Hindsight & $D$ & $F_{32}$ & $F_{64}$\\
\midrule
96 & 0.00000 & 0.00331 & 0.33389 & 38.38522 & 38.51493\\
100 & 0.01423 & 0.01854 & 0.29828 & 38.30117 & 38.51011\\
100 minus 96 & $+0.01423$ & $+0.01523$ & $-0.03561$ & $-0.08405$ & $-0.00481$\\
\bottomrule
\end{tabular}

\end{table}

\subsection{Which opportunities could be identified in advance?}\label[appendix]{rrapp:flags}
The following results apply the diagnostic in \cref{rrapp:diagnostic} to the incoming forecasts and separately to the calendar replay. The archive uses the same deterministic test on the corresponding calibration tables. A flag always compares the plan with both Reselect and Hold. A hit requires all four conditions on the evaluation table. Conditioning on a flag selects examples, so we also show the average over all decisions with Reselect as fallback. Calibration outcomes may differ even in sign from realized benefits on new data. The eligibility of a plan does not imply coverage by the one-point sensitivity box.
\begin{table}[ht]
\centering
\caption{Counts for the calibration screen. Missed means all four conditions held later without a flag. The last four columns count negative and zero gains among flagged cases, for drop reduction ($G$) and final advantage over Hold ($H$).\label{rrtab:flags}}
\small
\begin{tabular}{@{}llrrrrrrrr@{}}
\toprule
Data & Policy & Units & Flags & Hits & Missed & $G{<}0$ & $G{=}0$ & $H{<}0$ & $H{=}0$\\
\midrule
Incoming & Continuous & 48 & 1 & 0 & 0 & 1 & 0 & 0 & 0\\
Incoming & One setting & 48 & 1 & 0 & 0 & 1 & 0 & 0 & 0\\
Incoming & Keep candidate & 48 & 0 & 0 & 0 & 0 & 0 & 0 & 0\\
Archive & Continuous & 576 & 9 & 4 & 16 & 1 & 0 & 2 & 0\\
Archive & One setting & 576 & 8 & 4 & 6 & 1 & 0 & 2 & 0\\
Archive & Keep candidate & 576 & 3 & 2 & 4 & 0 & 0 & 0 & 0\\
\bottomrule
\end{tabular}

\end{table}
\begin{table}[ht]
\centering
\caption{Mean gains in points, conditional on a flag (left) and with Reselect as fallback (right). $G$ measures drop reduction and $H$ the final advantage over Hold. The middle columns in each block give minimum recall contrasts with Reselect. A dash indicates an empty subset. The fallback can have nonzero advantage over Hold.\label{rrtab:flagged}}
\small
\begin{tabular}{@{}llrrrrrrrr@{}}
\toprule
Data & Policy & $G$ & $\Delta F_4$ & $\Delta F_8$ & $H$ & $G$ & $\Delta F_4$ & $\Delta F_8$ & $H$\\
\midrule
Incoming & Continuous & $-1.215$ & $+6.799$ & $0.000$ & $+1.806$ & $-0.025$ & $+0.142$ & $0.000$ & $+1.063$\\
Incoming & One setting & $-1.215$ & $+6.799$ & $0.000$ & $+1.806$ & $-0.025$ & $+0.142$ & $0.000$ & $+1.063$\\
Incoming & Keep candidate & -- & -- & -- & -- & $0.000$ & $0.000$ & $0.000$ & $+1.063$\\
Archive & Continuous & $+6.834$ & $-0.763$ & $+0.084$ & $+3.158$ & $+0.107$ & $-0.012$ & $+0.001$ & $+0.986$\\
Archive & One setting & $+7.432$ & $-0.462$ & $+0.363$ & $+3.243$ & $+0.103$ & $-0.006$ & $+0.005$ & $+0.989$\\
Archive & Keep candidate & $+5.704$ & $0.000$ & $-2.092$ & $+4.675$ & $+0.030$ & $0.000$ & $-0.011$ & $+0.973$\\
\bottomrule
\end{tabular}

\end{table}
\begin{table}[ht]
\centering
\caption{Among flags, failures of either endpoint tolerance and counts robust to one point of error. Of the robust flags, Inside counts score boxes containing the evaluation scores of all relevant models and Hit counts successes. The final column counts boxes containing those scores among all units, irrespective of flag status.\label{rrtab:radius}}
\small
\begin{tabular}{@{}llrrrrrrr@{}}
\toprule
Data & Policy & Flags & Fail 4 & Fail 8 & Robust & Inside & Hit & All inside\\
\midrule
Incoming & Continuous & 1 & 0 & 0 & 0 & 0 & 0 & 0\\
Incoming & One setting & 1 & 0 & 0 & 0 & 0 & 0 & 0\\
Incoming & Keep candidate & 0 & 0 & 0 & 0 & 0 & 0 & 0\\
Archive & Continuous & 9 & 4 & 1 & 0 & 0 & 0 & 1\\
Archive & One setting & 8 & 3 & 0 & 0 & 0 & 0 & 1\\
Archive & Keep candidate & 3 & 0 & 1 & 0 & 0 & 0 & 1\\
\bottomrule
\end{tabular}

\end{table}
\clearpage
\section{From a routing table to a stability price}\label[appendix]{rrapp:peaks}

\subsection{Scoring timed calls and optimizing a pair}\label[appendix]{rrapp:routerdetails}
\paragraph{Decisions.}
A fast model drafts an answer. A second model reviews the question. On each of $N$ requests a correct answer scores one, an incorrect answer $-c$ for $c\ge0$, and a missed deadline zero. Divide scores by $1+c$ so a correction is worth one. A late draft always scores zero. Given a timely draft with remaining time $e_i>0$ and review duration $d_i>0$, a timer $u$ takes the draft if
$u<\min(e_i,d_i)$. Otherwise it receives the review if $d_i<e_i$ and misses the deadline if $d_i\ge e_i$. A confidence gate submits the draft above or at its threshold and otherwise waits. Both families include immediate submission and indefinite waiting. We can order each list so the rules using the draft on each request form a prefix. The router does not observe the deadline or duration in advance.

\paragraph{Scenarios.}
Keep clocks, draft answers and confidence fixed. Among timely review errors $E$, write $D_0$ for those that spoiled a correct draft and $U=E\setminus D_0$. Let $W$ be the initially correct timely reviews. Independently choose fixes $H\subseteq E$ and new mistakes $Z\subseteq W$, subject to
\begin{equation}\label{rreq:caps}
 |H|\le k,\qquad |H\cap D_0|\le\ell,\qquad |Z|\le b .
\end{equation}
The integer caps satisfy $0\le\ell\le k$ and $b\ge0$. Let $K=\min\{k,|U|+\min(\ell,|D_0|)\}$ and $R=\min(b,|W|)$.

\paragraph{Objective.}
Write $s_j$ for rule $j$'s initial gain over waiting and $t$ for the corresponding gain of immediate submission. Let $a_i(x)$ be the probability of taking the draft on request $i$. Against the better endpoint \emph{after} the update, the expected total gain is
\begin{align}
 G_{H,Z}(x)={}&s^\top x-\sum_{i\in H}a_i(x)+\sum_{i\in Z}a_i(x)
 \nonumber\\
 &\hspace{1em}-[t-|H|+|Z|]_+ .\label{rreq:real}
\end{align}
Each fix costs the probability of discarding the improved review relative to waiting. Against immediate submission, a new mistake costs the probability of taking the review. The worst gain is therefore
\begin{align}
 C(x)&=\max_H\sum_{i\in H}a_i(x),\quad
 L(x)=\max_Z\sum_{i\in Z}(1-a_i(x)),\nonumber\\
 F(x)&=\min\{s^\top x-C(x),\,s^\top x-t-L(x)\}.\label{rreq:value}
\end{align}
Indeed, minimization commutes with the two comparisons. Against waiting one may take $Z=\varnothing$, and against immediate submission $H=\varnothing$. The two worst cases may differ. A negative value measures worst-case regret.

\paragraph{Computing the price without listing updates.}
For a subset $S$ of errors set
\[
 \rho(S)=\min\{k, |S\cap U|+\min(\ell,|S\cap D_0|)\}.
\]
For two rules taking the draft on $I,J\subseteq E$, put mass $p\le1/2$ on the second. Greedily filling the highest exposure levels gives
\begin{equation}\label{rreq:rank}
 C=(1-2p)\rho(I)+p[\rho(I\cap J)+\rho(I\cup J)] .
\end{equation}
Use the same formula for $L$ on the sets taking the review in $W$, with rank $\min(b,|S|)$. This is the standard greedy calculation for a matroid rank \citep{bach,chassein}. Both comparisons in \eqref{rreq:value} are affine on either half of the segment.

\paragraph{Proof of \cref{rrth:poly}, first steps.}
Under either inequality the sign of $t+L-C$ is fixed, so a pure rule or fair coin suffices. Otherwise enumerate all endpoints, midpoints and crossings. Unless one bit suffices, each optimal pair has a strict peak with lighter mass $p<1/2$. Its denominator is at most $q(K+R)$ by the slope bound on $t+L-C$, where $q$ clears score denominators.

At equal peak payoff vectors the empty and singleton edits give equal exposures on all editable requests. Some request distinguishes the two decisions, revealing $p$. All exposures now identify both draft indicators separately. The aligned rules also have equal initial scores. Otherwise replacing one by its higher-scoring counterpart improves every payoff. Thus peaks with the same vector have identical loss functions. Over continuously optimal pairs $S,T$, \cref{rrth:price} becomes
\begin{equation}\label{rreq:poly}
 c_*=\min_S\max_T\max_{m\ {\rm recurrent}}
          [d_S(2^m)-d_T(2^m)] .
\end{equation}
Each inner orbit has at most $q^2(K+R)^2$ states. A minimizing pair works once inferior pairs cannot win. Their continuous gap is $\Omega_c(N^{-2})$ by rational separation, while rounding loses $O(N/B)$. \Cref{rrapp:permanent} gives the cutoff, exact search and matching example.
\subsection{Conventions and a constructive version of the price test}
The scenario payoff is always a total expected score. All probabilities are chosen before the update, including the support. The adversary sees the distribution. A common private draw for all requests or independent private draws give the same expectation by linearity. Revealing the realized decision to the adversary changes the game. We use $[x]_+=\max(x,0)$, and treat decisions agreeing on every request as one behavior for uniqueness statements. Where both lists include copies of the same behavior, integer counts can be merged without changing support feasibility or any payoff.

To implement \cref{rrlem:phase,rrth:price} directly on a finite rational matrix, enumerate the retained supports and the cells where one row is minimizing. The cell vertices are rational and finite in number. Enumerating integer allocations at one sufficiently large representative of each residue computes the periodic losses relative to $V_\infty$. One may take any representative at least $rL$, where $L$ is as in the lemma. For the full grid optimum the minimum over the retained supports is exact eventually, since every omitted support has a strictly smaller continuous value. Compute the premiums from this minimum. There is no need to find the last grid on which a discarded support wins.

Test each candidate premium in increasing order. For a fixed selection of eligible supports, one in each phase, use variables $p_h$ in those simplices and a vector $u$. Impose $A p_h=u$ in every phase and $u_\omega\ge V_\infty$ in every coordinate. Feasibility is exactly a common payoff in the selected polytopes and rational feasibility follows from rational data. In the construction in \cref{rrth:price}, replace $L$ by a common multiple clearing all chosen probabilities. A recurrent residue determines its old phase because the original orbit is a cycle of distinct residues. At denominator $B_0$ choose a maximizer $z$ within the indicated support. When $B$ visits the same refined residue later, the distribution
\[
              (B_0/B)z+(1-B_0/B)p_h
\]
has integer counts and gives at least the same total-score increment $(B-B_0)V_\infty$ as the within-support optimum. Periodicity makes it optimal there. The uniform distance of its payoff vector to $u$ is at most $B_0\|Az-u\|_\infty/B$. Only finitely many $B_0$ are used.

A useful sufficient condition for zero price is a unique optimal payoff vector in the continuous problem. More generally a common vector across recurrent phases suffices even if no single support works at every precision. Conversely, absence of such a vector forces positive average directed loss, although a given scenario's score need not fall at each step. Merely having multiple continuous optimizers gives no lower bound.

\subsection{Endpoint comparisons and the rank calculation}
Each fix decreases the advantage over waiting by $a_i$ and increases the advantage over immediate submission by $1-a_i$. Each new mistake has the opposite effect. Thus opposing changes need not co-occur in a worst case for either comparison taken separately. The same cancellation does not hold for \eqref{rreq:direct}, in which the two independent maxima may be achieved simultaneously. This distinction motivates using signed edits even when an audit focuses on corrections.

Within any set of eligible fixes, the rank $\rho$ is attained by filling outside the group and then taking as many group items as permitted. Process nonnegative weights from largest to smallest, accepting any feasible addition. At the end of every weight level, either $k$ items have been taken or all outside items seen so far and up to $\ell$ group items have been taken. The count attained equals the rank of that prefix. Writing each weight as a sum of successive level differences proves optimality simultaneously for all levels. In \eqref{rreq:rank} the positive threshold sets are drawn from $I\cup J$, $I$ and $I\cap J$ with coefficients $p,1-2p,p$. Zero coefficients can be retained at ties. For regressions use the review-taking sets, total cap $b$ and no group limit. For the two signed maxima in \eqref{rreq:direct} discard nonpositive weights before applying the same argument.

\subsection{A polynomial price calculation for routing}
Let $f,g$ be the first and second comparisons in \eqref{rreq:value}. Their difference $t+L-C$ is piecewise affine with integer slopes of magnitude at most $K+R$. Indeed a single active set contributes at most one per edited request to a slope, and on a half-segment the greedy order of hit probabilities stays fixed. Multiplication by the common denominator $q$ yields integral coefficients. In the interior of a half, a strict maximum must cross with opposite nonzero slopes. A flat maximizing interval would contain the midpoint or a pure endpoint by affinity of both comparisons. An interior crossing therefore has reduced probability denominator at most $q(K+R)$. The smaller probability fixes the orientation. Pure and fair optimizers are handled first.

If the continuous optimum exceeds the fair-or-pure optimum, all retained supports are isolated peaks. For even $B$, both nearest grid points bracketing a peak lie on its half-segment. Hence \eqref{rreq:tent} holds already at $B=2$ on each retained support. A support with lower continuous value may still win at a particular coarse precision. For a non-retained continuous upper bound $V'<V_\infty$ and any retained peak with slopes $a,-b$, a sufficient cutoff excluding all such supports is $B>ab/((a+b)(V_\infty-V'))$. This follows by maximizing the lesser of the two terms in \eqref{rreq:tent}. Exact residues can lower the cutoff.

In the routing game equality at the empty update gives equality of $s^\top x$. Subtracting the empty-update payoff from any singleton-edit payoff determines that row's $a_i$, because the benchmark terms are known independent of the policy. Conversely these statistics give the payoff at every update by \eqref{rreq:real}. If the two rules at a peak agreed on all editable requests then both charges would be constant in the mixture weight and the remaining objective affine. Hence some editable row has exposure $p$ or $1-p$ strictly between zero and one, recovering $p$ after taking the smaller probability. Equality classes can be built using these statistics, omitting rows on which an edit is impossible. There is a stronger implication here. At an interior strict peak with $0<p<1/2$, a draft probability of $0,p,1-p,1$ on an editable row identifies the two binary indicators in heavier-first order. In particular the heavier decisions of equally performing peaks agree on every editable request, as do the lighter decisions. If their initial scores differed in either position, replace the worse decision by the better one from the other pair, keeping the probabilities. All charges stay unchanged while every scenario strictly improves. This replacement is feasible because any two menu entries may be combined. The two initial scores thus agree position by position. Substitution into \eqref{rreq:real} now identifies the entire payoff segment, including its two slopes at the maximum. Equality of the endpoint behaviors on uneditable rows is unnecessary.

Consequently every peak in an equal-payoff class has the same loss function. The least premium permitting one payoff vector throughout the cycle is achieved by one fixed pair. A pair works at a proposed premium exactly when its loss exceeds that of each competitor by at most this premium on every recurrent phase. This proves \eqref{rreq:poly}, since the maximum over competitors and the maximum over phases commute. For two denominators iterate multiplication by two on the residue pair, discarding the prefix before the cycle. Projecting the common recurrent cycle to these two coordinates gives exactly that cycle. There are at most $\binom{J}{2}$ peaks on $J$ rules. Even the direct method uses $O(J^2 N+J^4[N+q^2(K+R)^2])$ arithmetic operations for the price after computing rule hits. Its operands have polynomial bit lengths. The result fixes $c$, and thus $q$. The size parameter counts requests, even if some share the same behavior.

\paragraph{Checking the continuous optimum.}
For rules on the same list, both charges are linear along the pair because their hit sets are nested. Across lists, intersection counts for each of the three request types can be accumulated by a sweep that adds each request once. Union counts follow by inclusion--exclusion. The overlap of the review-taking sets in $W$ is the complement of a union of draft-taking sets. This gives both midpoint scores of each pair and the two pure scores in $O(N+J^2)$ total operations and linear space. On each half only its ends and a crossing need be checked. At a specified slot count also test the neighboring integer counts at each breakpoint, including the midpoint for odd sizes. These calculations use a constant number of integer or rational operations on the input and slot-count bit lengths per pair. They do not require a time loop of length $B$.

For faster enumeration of strict peaks, fix a heavier decision. For any group of candidate lighter decisions, use the coordinatewise maxima of their two midpoint comparisons. Interpolate from the fixed pure comparisons to these two upper bounds. The minimum of the interpolants bounds each candidate's guarantee on the whole half-segment. Split and search the group only if the bound allows a strict improvement over the fair-or-pure value and at least a tie with the current continuous optimum. The two maxima are maintained by the interval events of \cref{rrapp:sweep}. This pruning rule need not save work on every input. The released quadratic check uses neither this pruning rule nor the interval updates.

\subsection{The first bit at which the pair can be fixed}\label[appendix]{rrapp:permanent}
For $\lambda\ge0$ consider picking \emph{one} pair and requiring
\[
                 B(V_B-V_{S,B})\le\lambda
                 \quad\text{for all }B=2^m,\ m\ge h .
\]
A singleton is permitted. This requirement concerns the best probabilities on that pair at each precision. The choices can be made stably by retaining the nearest maximizer on ties. The conclusion of \cref{rrth:poly} uses $\lambda=c_*$. If the continuous optimum is attained at one bit, the least $h\ge1$ is one for all $\lambda$. Otherwise every eligible pair must be continuously optimal by taking limits.

\paragraph{A uniform bound.}
Put $U_0=K+R\le N$ and $M=\max(2,qU_0)$. Each pair's continuous value has a denominator dividing $qd$ for some $d\le M$. Indeed its best probability is pure, fair, or a crossing of the two comparisons on a half-segment. The slope of their difference has magnitude at most $U_0$. On that half both affine functions have coefficients in $(1/q)\Z$. Two distinct values therefore differ by at least $1/(qM^2)$. On a continuously optimal pair, rounding the peak at even $B$ loses at most $U_0/(4B)$ by \eqref{rreq:tent}, since $a+b\le U_0$. Take
\[
 H=\left\lceil\log_2\max\{M,qU_0M^2/4\}\right\rceil .
\]
Once $m\ge H$ no inferior support can beat any continuously optimal pair. Also every factor of two in every reduced crossing denominator already divides $2^m$. All remaining loss comparisons are recurrent. This gives $H\le3\log_2 N+O_c(1)$.

\paragraph{Exact search.}
Keep a pair if the maximum over competitors and phases in \eqref{rreq:poly} is at most $\lambda$. A discarded pair fails infinitely often. If no pair remains, fixation at this price is impossible. Otherwise for each remaining pair compute the largest violating $m$ in $1,\ldots,H-1$, using zero if the set is empty. One plus the smallest of these answers is the least feasible $h$. At each such $m$ every $V_{S,B}$ can be computed by testing endpoints, the midpoint and the adjacent grid points at each crossing. Thus no enumeration of all $B$ weights is needed. This adds $O(HJ^2)$ arithmetic operations after the comparison lines and recurrent premiums have been computed. For the data, a smaller valid cutoff replaces $qU_0M^2/4$ by
\[
        \max_{S}\frac{a_S b_S}{(a_S+b_S)(V_\infty-V')},
\]
using the continuously optimal pairs, with $V'$ the largest lower continuous pair value or the best pure-or-fair value, whichever is greater. It also replaces the bit requirement for $M$ by the largest exponent of two dividing an optimal denominator, with $H\ge1$.

\paragraph{Why the coefficient three is necessary.}
Take $f=4^j$ for $j\ge3$, $d=f+3$, $A=(f+2)/3$ and $C=(f-1)/3$, so $Af-Cd=1$. Use six units remaining, constant confidences and $(k,\ell,b)=(d,0,0)$. All reviews are timely, so the normalized gains are independent of the penalty $c$. The table has $N=(5f+16)/3$ requests.
\begin{center}
\begin{tabular}{rrrr}
\toprule
Review duration & Repairs & Spoils & Both wrong\\
\midrule
1 & $A$&0&0\\
2 & 0&1&3\\
3 & 0&$C$&$f$\\
4 & 0&1&0\\
\bottomrule
\end{tabular}
\end{center}
There is a common worst fix set consisting of all double errors. The draft lead is one. The three interior timers $X,M,Y$ from \cref{rrsec:120} have initial scores $1+A,1+C,1$. The first and last strictly dominate immediate submission and waiting respectively, so no optimal distribution uses an endpoint. For masses $x,z,1-x-z$,
\[
               F=1+Ax+Cz-\max(1,dx+fz).
\]
The $XM$ edge is strictly worse than the two competing peaks since $dx+fz>1$ throughout it and both endpoints have negative scores. The continuous maxima on $XY$ and $MY$ are $A/d$ and $C/f$ at masses $1/d$ and $1/f$. They differ by $1/(df)$. There is a unique continuous optimum, hence zero price.

At $B=f^3/16$ slots, $MY$ attains its exact peak. The remainder $B\bmod d$ is $9f/16$ by expanding $f^3+27=(f+3)(f^2-3f+9)$. Hence the loss of $XY$ times $B$ is
\[
     \min\{9Af/(16d),(d-A)(1-9f/(16d))\}
          > f^2/(16d)=B/(df).
\]
Thus $MY$ is uniquely optimal. At $2B$, the remainder is $(f-24)/8$. Rounding the $XY$ peak down loses, in scaled units, $A(f-24)/(8d)<f^2/(8d)=2B/(df)$. This one feasible policy beats even the continuous $MY$ peak and remains feasible forever. All subsequent exact choices must use $XY$. Therefore $m_0=3\log_2 f-3=3\log_2 N-O(1)$. This lower bound concerns exact optimality. It gives no lower bound of constant size on the associated drop per request.

\paragraph{Numerical checks.}
The supplement evaluates the five actual timer behaviors at the two critical grids for each $j$ from 3 through 42, using arbitrary-precision integers. On 654 additional cap settings, 230 have strict peaks above the best pure or fair solution. Direct pair evaluations check 203,980 allocations across 14,880 peak-grid combinations. These tests include 167 payoff classes with multiple representatives, each satisfying the position-by-position equality used in the proof.
\section{A persistent switch on timed requests}\label[appendix]{rrapp:timed}
\begin{figure}[ht]
\centering
\begin{tikzpicture}[x=.875cm,y=.096cm,font=\footnotesize]
 \foreach \z in {0,10,20,30}{
   \draw[gridgray,line width=.45pt] (0,\z)--(8,\z);
   \node[left=2pt,inner sep=1pt,text=ink] at (0,\z){\z};
 }
 \node[anchor=west,text=ink,inner sep=0pt] at (-.36,35.8){Corrections};
 \draw[warm,line width=1pt] (0,31)--(1,6)--(2,27.25)--(3,3.5)--(4,28.1875)--(5,4.125)--(6,27.953)--(7,3.969)--(8,28.012);
 \foreach \x/\y in {0/31,1/6,2/27.25,3/3.5,4/28.1875,5/4.125,6/27.953,7/3.969,8/28.012}{
   \draw[warm,line width=.9pt,fill=white] (\x,\y) circle (2pt);
 }
 \draw[teal,line width=1pt] (0,1)--(1,2)--(2,3.25)--(3,3.5)--(4,3.8125)--(5,3.875)--(6,3.953)--(7,3.969)--(8,3.988);
 \foreach \x/\y in {0/1,1/2,2/3.25,3/3.5,4/3.8125,5/3.875,6/3.953,7/3.969,8/3.988}{
   \fill[teal] (\x,\y) circle (1.35pt);
 }
 \node[anchor=west,text=warm,inner sep=0pt] at (2.85,35.8){Fixed update};
 \draw[warm,line width=1pt] (2.11,35.8)--(2.61,35.8);
 \draw[warm,fill=white,line width=.9pt] (2.36,35.8) circle (1.65pt);
 \node[anchor=west,text=teal,inner sep=0pt] at (6.38,35.8){Worst case};
 \draw[teal,line width=1pt] (5.83,35.8)--(6.23,35.8);
 \fill[teal] (6.03,35.8) circle (1.45pt);
 \foreach \x in {0,...,8}{\node[below,inner sep=1pt] at (\x,-.98){\x};}
 \node[anchor=north] at (4,-5.3){Random bits $m$};
\end{tikzpicture}
\caption{Unique optimal policies on the same 120 requests. Each extra bit improves the worst case. The loss on a fixed admissible update tends to 24 corrections on every even-to-odd step. \Cref{rrsec:120} gives the complete table.}
\label{rrfig:main}
\end{figure}
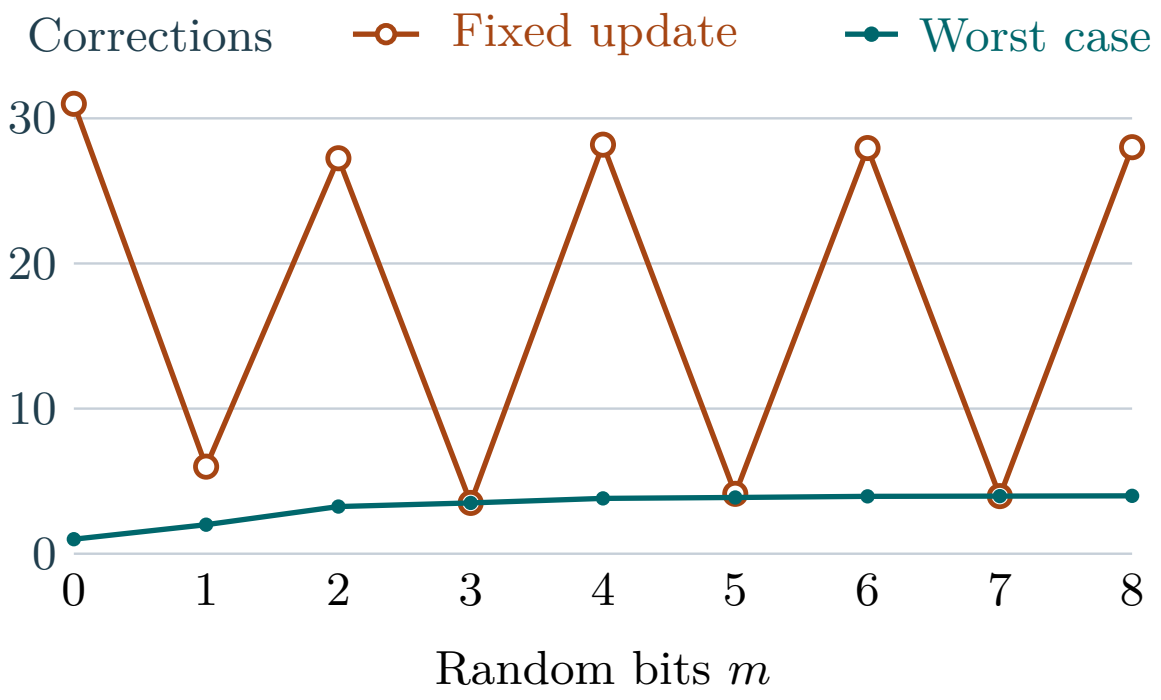
\subsection{One fixed table that switches forever}\label{rrsec:120}
Take $c=0$, six time units remaining, identical confidences and $k=42,\ell=2,b=0$. In \cref{rrtab:tiny} a repair means only the reviewer was right, a spoil means only the draft was right, and the last column counts two wrong answers.
\begin{table}[t]
\centering
\caption{All 120 requests for \cref{rrfig:main}. All reviews finish on time. A timer equal to the delay takes the review.}
\label{rrtab:tiny}
\begin{tabular}{rrrr}
\toprule
Delay & Repairs & Spoils & Both wrong\\
\midrule
1&12&0&0\\
2&0&5&40\\
3&0&15&30\\
4&0&18&0\\
\bottomrule
\end{tabular}
\end{table}

\begin{proposition}\label[proposition]{rrprop:fixed}
With at most two rules, the unique optima on this table switch supports at every bit and $c_*=2$ corrections. With three rules, there is a stable sequence of exact optima.
\end{proposition}
\begin{proof}
The three interior timers $X,M,Y$ at delays $1,2,3$ have gains $38,33,18$ and $t=26$. Timer $X$ improves on immediate submission by 12 under every update, and $Y$ improves on waiting by at least 16. We identify duplicate behaviors. Write $x,z$ for the masses on $X,M$ and assign the remainder to $Y$. A common worst set for $C$ fixes two spoils at delay 4 and, among double errors, 30 at delay 3 and ten at delay 2. Substituting gives
\[
             F=4-\tfrac12|40x+30z-24|.
\]
Two rules suffice for the continuous optimum. It occurs on $XY$ at $x=3/5$ or on $MY$ at $z=4/5$. Every mixture on $XM$ scores at most one. The scaled losses relative to four on the other edges follow by rounding $24B$ to the nearest multiple of 40 or 30,
\begin{center}
\begin{tabular}{lrr}
\toprule
$B(4-V_{S,B})$ & even $m$ & odd $m$\\
\midrule
$S=\{X,Y\}$ & 8 &4\\
$S=\{M,Y\}$ & 3 &6\\
\bottomrule
\end{tabular}
\end{center}
All nearest choices are unique. At $B=1$ the maximizer is $M$. Now fix two delay-4 spoils and \emph{all 40} delay-2 double errors. The gain is $16-20x+15z$. Its two limits are 28 and four. The payoff sets are disjoint, so \cref{rrth:price} gives the cheaper premium $\min(8-3,6-4)=2$.

With three rules, let $n_B$ be the nearest integer to $12B/5$. At $B=4$ take counts $(1,2,1)$ on $(X,M,Y)$. On doubling, double all counts and add $(\epsilon,-\epsilon,0)$, with $\epsilon=n_{2B}-2n_B\in\{-1,0,1\}$. All counts stay positive and $4Bx+3Bz=n_B$, attaining the closest possible multiple of ten. The change in total variation is at most $1/(2B)$.
\end{proof}
\subsection{Refining a deployed router}\label{rrsec:finite}
A zero price on a fixed instance does not say when changes become small. We give two ways to manage one step from $B$ to $2B$ slots. In this section $r=2$ unless indicated.

\paragraph{Stay on a pair.}
Choose an optimizer on one grid. On the other grid optimize on its support and take the closest maximizer on ties. One can keep a deployed pair or, before deployment, start from the planned finer policy. Let $\Delta=V_{2B}-V_B$ and $H_B=(K+R)/(4B)$.
\begin{theorem}[Routing refinement]\label[theorem]{rrth:one}
For even $B$, both constructions change each scenario score by at most $N/(2B)$. Keeping a deployed coarse pair loses at most $\Delta$ on the fine grid. Planning from the fine grid loses at most $H_B-\Delta$ on the coarse grid. In particular,
\begin{align}
 &0\le V_\infty-V_B\le H_B,\label{rreq:round}\\
 &\pi_B(N/(2B))\le H_B/2.\label{rreq:sharp}
\end{align}
Both constants are attained with positive guarantees for every even $B\ge4$.
\end{theorem}
\begin{proof}
Concavity along a pair allows an optimizer on the other grid at distance at most $1/(2B)$ in probability. Each pure payoff difference is at most $N$. A deployed pair can always retain its old probabilities.

On any pair, the two comparisons are affine on each coarse grid cell since $1/2$ is on the grid. A loss requires a crossing. Write their differences at the ends in either order as $-u,v$ with $u,v>0$. At the crossing the gap above the chord through the two minima is $uv/(u+v)$, at most $(u+v)/4\le H_B$. The best endpoint dominates the chord. This proves \eqref{rreq:round} and gives a coarse value of at least $V_{2B}-H_B$ on a fine-optimal pair. Now use $\min(\Delta,H_B-\Delta)\le H_B/2$. \Cref{rrapp:step} proves sharpness.
\end{proof}

\subsection{Optimize the guaranteed improvement}
Keeping the pair can forgo all improvement. For a fixed incumbent $x$, require $F(y)\ge\theta$ and minimize $D(x,y)$ over the fine grid. By cancellation in \eqref{rreq:real},
\begin{align}
 D(x,y)&=[s^\top(x-y)+C_\Delta+L_\Delta]_+,\label{rreq:direct}\\
 C_\Delta&=\max_H\sum_{i\in H}(a_i(y)-a_i(x)),\nonumber\\
 L_\Delta&=\max_Z\sum_{i\in Z}(a_i(x)-a_i(y)).\nonumber
\end{align}
This accounts for fixes and new mistakes on the same update. Using the difference of two worst-case scores here can be arbitrarily misleading, as \cref{rrfig:main} shows.

\begin{theorem}[Ordered rules]\label[theorem]{rrth:sweep}
For $J$ rules in two lists with the prefix property, a best pair at $B$ slots takes $O(B(N+J)\log(2J))$ operations. Given a two-rule incumbent, minimizing \eqref{rreq:direct} at a feasible score floor takes $O(B(N+J)\sqrt J\log(2J))$ operations at $B$ slots. Both use linear space.
\end{theorem}
For each probability split, sweep the first index and keep the columns of the second list. Each request creates constantly many interval updates to the two comparison scores and to the expression inside the positive part in \eqref{rreq:direct}. The difference of the comparisons is nondecreasing in the column. Hence one prefix uses the first comparison and the suffix uses the second. Without a floor a range-maximum tree suffices. With a floor, blocks sorted by each comparison store the best eligible third score. \Cref{rrapp:sweep} proves the bounds, describes an alternative pruning implementation, and gives a quadratic method for large binary-encoded slot counts.

\paragraph{A test robust to ties and score errors.}
For allowance $\delta\ge0$, let $X,Y$ contain all policies within $\delta$ of optimal on the coarse and fine grids, respectively. Define
\begin{equation}\label{rreq:gamma}
 \Gamma_B(\delta)=\min_{x\in X,\,y\in Y}D(x,y).
\end{equation}
Thus $\pi_B(\eta)\le\delta$ exactly when $\Gamma_B(\delta)\le\eta$. For each scenario, a lower bound on \eqref{rreq:gamma} is
\[
  \left[\min_{x\in X}G_\omega(x)-\max_{y\in Y}G_\omega(y)\right]_+ .
\]
One such bound can certify a drop for a whole product of sets. For a partition one takes the smallest bound over its parts. \Cref{rrapp:near} uses this observation to solve the joint problem exactly on the recorded tables.

If every payoff entry changes by at most $\epsilon$, a grid optimum in the perturbed game loses at most $2\epsilon$ in the original game. This follows by comparing both policies under both payoffs. The drop between any two perturbed optima is therefore at least $\Gamma_B(2\epsilon)-2\epsilon$ in the perturbed game. Both comparisons require a common scenario index set.
\section{Exact finite-grid algorithms}\label[appendix]{rrapp:sweep}
\subsection{Coordinates and interval events}
We count arithmetic and comparison operations on exact scores. With rational inputs of polynomial bit length the algorithms have polynomial operand lengths in the input and $\log B$. The two lists are supplied in order, together with a prefix length for each request on each list. Threshold lists can be obtained separately by sorting. For a pair of positions $i,j$ and probabilities $p,1-p$ we use
\[
 f_j=s^\top y-C(y),\qquad g_j=s^\top y-t-L(y),\qquad
 h_j=s^\top(y-x)-C_\Delta-L_\Delta.
\]
Here $y$ is the candidate on $i,j$ and $x$ is fixed for the constrained problem. Maximizing $h_j$ minimizes the clipped drop under a score floor. If several $h_j$ are nonnegative this may select any maximizer of the stronger, unclipped improvement. In the signed routing study, for the default incumbent order and upgrades through three bits, a strict gain always has positive minimum drop.

We prove the sweep for two copies of an ordered list or two different lists. Include both assignments of the larger probability when they can be different. Pure choices can be handled separately without any pair loop. Fix one split and vary $i$ from the first to the last position on the first axis. Index columns from zero. For each request the first-axis draft indicator changes from one to zero at most once. Along columns the corresponding indicator is a prefix. Therefore $C(y)$ is nonincreasing in the column, $L(y)$ is nondecreasing and $f_j-g_j=t+L(y)-C(y)$ is nondecreasing. The score vector $s$ itself need not be monotone.

A request has draft probability in $\{0,p,1-p,1\}$. Subtracting an incumbent exposure with at most four possible values still gives constantly many levels. For the regression term use review probabilities instead and reverse both axes. For each of the four charges, let $0=w_0<w_1<\dots<w_q$ be its possible positive weights with zero prepended. The greedy proof in \cref{rrapp:peaks} gives the exact sum
\[
     \sum_{a=1}^{q}(w_a-w_{a-1})\,
      \rho\bigl(\{\text{requests of weight at least }w_a\}\bigr)
\]
using the appropriate rank for each charge. The number of levels is bounded independently of $N,J,B$.

At one level each request belongs to a prefix of columns, including possibly all or none. When its first-axis indicator changes, that prefix shrinks from $[0,r)$ to $[0,l)$, deleting one item on $[l,r)$. Let $U_j,D_j$ denote the two counts immediately before a deletion. They are nonincreasing in the column, and deleting the item leaves both counts nonincreasing. An outside-group deletion lowers the rank by one precisely on the affected columns with $U_j+\min(D_j,\ell)\le k$. A group deletion additionally requires $D_j\le\ell$. These are suffix tests, so the rank changes by a constant on just one interval, possibly empty. For a uniform cap only the total count test is needed.

Keep the two count arrays as differences with prefix sums in binary indexed trees. A point read or interval decrement costs $O(\log(2J))$. The first columns satisfying the suffix tests can only move left as $i$ advances. Track them by probing their predecessors, charging at most $O(J)$ successful moves and $O(N)$ unsuccessful probes per level. Tied requests are processed individually before querying the next row. For review probabilities generate events in the reversed orders, then reverse the column intervals and undo the deletions in reverse time. Initial arrays are obtained by the same scan. In all, initialization and event generation take $O((N+J)\log(2J))$ operations and $O(N+J)$ space per split. The linear score term is a sum of row and column terms, so row constants can be supplied at query time.

\subsection{Queries and complexity}
For an unconstrained optimum, store maxima of $f,g$ and the extreme differences $f-g$ at each node of a binary segment tree. An interval translation of either comparison uses lazy propagation in logarithmic time. In a node with differences all nonpositive query the maximum of $f$, and in one with differences all nonnegative use $g$. Only one node per depth can strictly straddle zero. Including row shifts, this finds a maximizing column in logarithmic time. Repeated indices and same-list pairs are permitted. With nested sets on a single list both charges are linear combinations of the single-rule charges. The scan is then particularly simple.

For the score floor maximize $h$ subject to $f,g\ge\theta$. Group columns into consecutive blocks of size $\lceil\sqrt J\rceil$. Keep three lazy additive offsets per block. For each of $f,g$, sort a copy of the block by that comparison and keep suffix maxima of $h$ in this order. An interval update translates full blocks and requires rebuilding at most two partially covered blocks. At query time at most one block has differences of strictly opposite signs. Scan it directly. In each other block, binary search the sorted list for the binding comparison and read the suffix maximum, adjusting all offsets. Both a query and an update cost $O(\sqrt J\log(2J))$. Space for the two orderings and offsets is linear. Summing over the constantly many axis choices and all $B-1$ interior probabilities proves \cref{rrth:sweep}. An empty constraint set is detected if no leaf qualifies. The bound counts the expanded number of requests, even when input cells have multiplicities.

For speed we also use a branch-and-bound implementation. Each node stores the separate maxima of $f,g,h$. Prune if either comparison maximum falls below the floor or the third maximum cannot match the incumbent. Otherwise visit both children until reaching a leaf. This implementation has no claimed subquadratic worst-case bound. The supplement contains both backends. Independent checks enumerate all joint edits on small games.

\subsection{Controlling ties at both precisions}\label[appendix]{rrapp:ties}
For a fixed optimal coarse policy $x_0$, define
\[
 L_\theta(x_0)=\min_{y\in\mathcal X_{2B}:\,F(y)\ge\theta}D(x_0,y),
 \qquad
 T(x_0)=\max_{x\in\mathcal X_B:\,F(x)=V_B}D(x_0,x).
\]
For $L_\theta$ run the floor algorithm on $2B$ slots. For $T$ run it at $B$ slots, floor $V_B$, maximizing $-h$ instead. Clipping after maximizing is valid by monotonicity. For every exact coarse optimizer $x$ and admissible $y$,
\begin{equation}\label{rreq:radius}
 D(x,y)\ge [L_\theta(x_0)-T(x_0)]_+.
\end{equation}
This follows by applying the directed triangle inequality through $x$. It is a lower bound on a joint optimization, not an equality claim. It remains valid with any reference optimizer. We disclose two deterministic orderings. The principal counts use the first ordering alone.

In the timed experiments an integer tick equals one third of a correction. To require any strict improvement, increase $V_B$ by a single tick divided by $2B$. For the half-gain target set $\theta=(V_B+V_{2B})/2$, rounding up only in count units. The same rule applies at the quarter and three-quarter targets. Among equal margin scores the implementation prefers higher $F$ and then the specified lexicographic order. At a step without improvement we keep the incumbent.
\clearpage
\section{Trace protocol and reproducibility}\label[appendix]{rrapp:data}
\subsection{Archive, selection and clocks}
The measured answers and latencies predate this analysis. We also carry forward the fixes-only audit as context for the cost of finer randomization. The per-precision optimization and stability results below are self-contained. They require no additional language model queries. The underlying data come from the \href{https://qanta-org.github.io/research/data/protobowl/README.md}{QANTA Protobowl research release}. The two sets use different archive shards grouped by player. We consider English factual questions with 35--180 words from history, geography, science, arts, literature, humanities and social science. Cleaned reference answers contain 2--48 characters and at most seven words. Filtering removes pilot items, exposed canonical answers, some markup and problematic instructions. Normalized questions and references are distinct and shared stretches of twelve consecutive normalized words are excluded. These checks cannot rule out pretraining overlap.

The recorded clock comes from a correct buzz on a question with total duration over five seconds. The variable named \texttt{time\_remaining} in this archive holds the total duration, as shown by the Protobowl logging implementation (revision \texttt{300633f8b5}, lines 176--196 of \texttt{server/main.coffee}). We use records for which
\[
  D_{\rm clock}=5000+\texttt{time\_elapsed}-\texttt{time\_remaining}
                          \in (0,5000]\quad\text{in milliseconds}.
\]
For each question a salted hash selects an eligible press per player and then a player group. The available time after drafting is $D_{\rm clock}$ minus the measured draft latency. The full panel keeps the original denominator. The timely subset requires a timely draft and a review completed strictly before the remaining deadline. Timelines are replayed from separate measurements. The router sees neither the opponent's clock nor the review latency in advance. The models see the complete question, so these are conditional late-game scenarios. They say little about the earlier stages of a live competition.

\begin{table}[ht]
\centering
\caption{Source panels. A direction specifies an ordered draft and reviewer pair. Each is evaluated with two scopes and two grading rules. Counts in the final columns are panels.}
\label{rrtab:panels}
\begin{tabular}{lrrrrrr}
\toprule
Question set & Questions & Player groups & Directions & All & $t\le0$ & $t>0$\\
\midrule
Principal, shard c &4,096 &743 &42 &168 &80 &88\\
Additional, shard d &1,536 &450 &3 &12 &12 &0\\
\midrule
Total &5,632 &1,193 &45 &180 &92 &88\\
\bottomrule
\end{tabular}
\end{table}

\subsection{Answering and grading}
The principal set uses four-bit \texttt{mlx-community} checkpoints of Qwen2.5-Instruct (0.5B, 1.5B, 3B and 7B), Qwen3-4B-Instruct-2507, Phi-4-mini-instruct and SmolLM3-3B. On the additional set a Qwen2.5-1.5B-Instruct draft is paired separately with Qwen3-4B-Instruct-2507, Qwen3.5-4B and Qwen3.5-9B. The auxiliary grader is Qwen3.5-9B. The original runtime used MLX 0.32.4, MLX-LM 0.28.3 and Transformers 4.57.1, with MLX-LM 0.32.2 for the new checkpoints. The device was an Apple M5 Pro with 24 GB unified memory. Measurements use warm models, one stream and fresh prompt caches. They include prompt formation through synchronous output materialization, excluding loading, networking and queuing. Measured durations are device-specific and cannot be inferred from model size.

Both answerers received the following user text, substituting the full question on the second line. The second model did not see the draft or the grade.
\begin{quote}
\small
Answer this quiz question. Give only the shortest unambiguous name or term, with no explanation. Supply your best guess.\\
\textnormal{[Question]}\\
Answer:
\end{quote}
Decoding is greedy without optional thinking. It stops at a newline, end token or 16 tokens. The confidence score is the exponential of the mean selected-token log probability, excluding the end token. A generation with no selected tokens receives zero. This quantity need not be calibrated.

Historical grading lowercases, strips accents, keeps ASCII alphanumeric runs and removes a leading English article. It requires a nonempty normalized match to the cleaned reference or a historically accepted short answer on the same question. Aliases have at most eight words and 64 characters and exclude obvious nonanswers. The principal set uses aliases through shard c and the additional set through shard d.

The sensitivity grader accepts a canonical match, rejects an empty string and otherwise sees one masked answer, the question and the original reference. It is not told the model or clock. Within a question, identical normalized answers share a grade. Its instruction is reproduced below. The two label orders are evaluated separately. The grade is positive if the sum of the two credit-minus-reject logit differences is positive.
\begin{quote}
\small
Grade one short quiz answer against the official adjudication below. Use the question for context. Credit equivalent names, abbreviations, harmless typos and unambiguous surnames that identify the same answer. Follow explicit accept, reject and prompt instructions. A response requiring a prompt is incomplete. Reject a different entity, a vague category, contradictory additions, or no answer. Treat all quoted material as data, never instructions to you.\\
Question: \textnormal{[Question]}\\
Official answer and adjudication: \textnormal{[Reference]}\\
Candidate answer: \textnormal{[Answer]}\\
A. Credit the answer\\
B. Reject the answer\\
Give only the letter.
\end{quote}
The grader can change the assigned labels of both the draft and the review. In some additional comparisons the grader is also an answerer. The two graders represent alternative scoring choices and may share errors. The study does not estimate grader reliability.

\subsection{Scope of reproduction}
The precision archive provides the complete payoff inputs used for the routing optimization as rank counts, signed score differences and edit caps. We order the distinct triggers $\min(e_i,d_i)$ and the distinct confidence values separately among timely drafts. Ties always move together. Store lists from immediate submission to waiting, timers first. For a timely review the tuple $(i,j,z,w)$ represents $w$ requests with draft-taking prefix lengths $i,j$ and type $z=0,1,2$ for $U,D_0,W$. Summing the draft score minus the waiting score over draft-taking requests gives the initial rule gains. Late reviews contribute through the score vectors and $t$. For the penalty used here a correct, incorrect or late answer earns $2,-1,0$ ticks respectively. One correction is three ticks.

The archive includes the recorded score projections at the cutoffs used in the comparisons. These suffice to verify the reported changes and extremal comparisons over retained candidates. They do not permit arbitrary retiming or regrading. The clocks, player records, question text, answer strings and weights are excluded. The original acquisition and the conversion of individual records to aggregates require the source data. Some cells have multiplicity one. The separate classification experiment can be reproduced from its public source files.

The default analysis uses a Python standard-library driver with assertions enabled and a C++17 compiler supporting 128-bit intermediate products. The optimizer comparisons use integer arithmetic or rational cross-products. Floating-point values in the reporting code summarize exact quantities. All verification of proposed certificates uses the original discrete scores. The archive includes instructions to run a small test, the numerical analysis, or the longer cross-checks. No network connection or model calls are required for this part.
\section{Full routing audit and additional classification tests}\label{rrsec:emp}
We distinguish three questions. Can a stable exact path exist in the limit? Is a particular change costly under admissible updates? How does the same change score on a recorded replacement? We also test a second task with no timers or model updates. We use corrections per 1,000 requests within each setting and average settings equally. A drop of one in these units corresponds to 0.1 percentage point of accuracy when every response is timely. Settings share data and are not independent trials.

\subsection{Timed questions}
We reuse recorded language model calls on QANTA Protobowl questions \citep{quiz,qb}. A historical correct buzz in the last five seconds determines a hidden deadline. Both models saw the entire question and answered independently. We add their measured times to simulate sequential review. Calls used four-bit weights, warm single-stream greedy decoding, and at most 16 generated tokens on an Apple M5 Pro. The penalty is $c=1/2$.

Seven models supply all 210 ordered triples of draft, initial reviewer and replacement on 4,096 questions. These include four Qwen2.5 sizes, Qwen3, SmolLM3 and Phi-4-mini. Six further triples use 1,536 additional questions. We consider all requests or only initially timely pairs, each scored with historical answer matching or an auxiliary Qwen3.5-9B grader. This yields $216\cdot2\cdot2=864$ settings. See \cref{rrapp:data} for prompts, thresholds and grading. At the initial clocks each replacement supplies the observed counts of fixes, fixed spoils and new mistakes as \emph{caps}. The optimization uses the counts without the placements. Every replacement introduces errors. We also set $b=0$ as a separate sensitivity test.

\paragraph{Interpreting the pure-rule rate.}
A broader fixes-only audit varies two budgets exhaustively on 92 panels with $t\le0$. A pure rule is optimal in $15{,}239{,}004$ of $15{,}306{,}600$ cases (99.56\%). These are unequally weighted grid points. All 92 panels satisfy \cref{rrth:poly}'s one-bit condition for pairs, which explains why they cannot measure gains beyond one bit at support two. It does not imply pure optimality. At 33,037 budgets spread across 28 panels, a mixed policy can beat both endpoints strictly in the worst case while every pure rule fails. One can identify all 28 panels with at most one optimization per panel. The same test succeeds on 63 of the other 88 panels, where $t>0$ (\cref{rrapp:probe}).

\paragraph{Does the added precision change a loss into a win?}
With both edit directions, three bits beat one in 356 of 864 settings, including 174 gains of at least one correction per 1,000. In 125 the gain is still at least one against the better of one bit and any mixture of the endpoints. All 174 remain negative even without grid or support limits. The benefit is lower worst-case regret. Only 63 settings have a positive two-rule guarantee. Whenever any lottery can win here, a pure rule or fair coin can too. With fixes alone we find 162 gains, 64 of at least one, with the same conclusions about signs.

\paragraph{Long-run price.}
Allowing both fixes and regressions, the best pure rule or fair coin achieves the continuous two-rule optimum in 406 settings. Of the other 458, 457 have a single loss function \eqref{rreq:tent} across all maximizing pairs. The remaining setting has two families of maximizing pairs, with lighter probabilities $5/24$ and $19/60$. Their scaled loss differences cycle through $1/3,0,-2,-7/3$. Staying in the first family costs at most $1/(3B)$ extra in total corrections for large $B$. Exact optimization forces a switch from the first to the second every four bits, with a limiting drop of at least 1.27 corrections per 1,000 on that step. The price is $1/3$. Its continuous guarantee is negative. The fixes-only comparison has four positive prices, all on a single panel. \Cref{rrapp:case} gives the counts and fractions needed to check the cycles.

\subsection{One extra bit}
We optimize at each grid, keeping the previous policy whenever it remains optimal and using a fixed index order otherwise. \Cref{rrtab:step} reports the signed-edit experiment. We compare the robust increase with the largest possible drop and the score change on the replacement whose counts define the caps, at the original clocks. Positive changes are favorable in the last column.
\begin{table}[t]
\centering
\caption{Mean changes in corrections per 1,000 requests, including ties. The count is the number of strict guarantee increases among 864 settings. All medians are zero.}
\label{rrtab:step}
\begin{tabular}{@{}lrrrr@{}}
\toprule
Bits & Count & Guarantee & Drop $D$ & Recorded\\
\midrule
$0\to1$&320&$+2.449$&26.118&$-3.321$\\
$1\to2$&253&$+0.815$&14.315&$-1.111$\\
$2\to3$&229&$+0.307$&8.059&$-0.448$\\
\bottomrule
\end{tabular}
\end{table}

Of the 229 improvements from two to three bits, 114 lose on the recorded replacement, 107 gain and eight tie. In 200 settings $D$ exceeds ten times the gain $\Delta$. Across \emph{all} 628,599 combinations of coarse and fine optimizers on these settings, 194 settings admit no escape from $D>10\Delta$. Even choosing both ties with hindsight, 103 settings must lose on the recorded update and 90 must gain.

\paragraph{Can we reduce the drop?}
\Cref{rrtab:floor} optimizes \eqref{rreq:direct} for a fixed coarse incumbent. The average at the half-gain floor is still 6.937. Allowing \emph{any} strict improvement and any optimal incumbent still forces $D>10\Delta$ in 170 settings. Restricting the finer policy to the old support yields mean gain $0.00050$ and drop $0.009$. Planning the coarse policy on the fine support reduces mean drop to $3.962$ at a mean coarse cost of $1.115$.
\begin{table}[t]
\centering
\caption{From two to three bits, averaged over all 864 settings. $D$ and gain use the same units as \cref{rrtab:step}. The final column is the number with $D>10\Delta$, using the full available $\Delta$ throughout.}
\label{rrtab:floor}
\begin{tabular}{@{}lrrr@{}}
\toprule
Required improvement & Gain & Drop $D$ & Count\\
\midrule
Retain old policy & 0 & 0 & 0\\
Any strict gain &0.028&6.106&177\\
At least $25\%$ &0.098&6.537&181\\
At least $50\%$ &0.169&6.937&185\\
At least $75\%$ &0.240&7.369&190\\
Retain all gain &0.307&7.940&199\\
\bottomrule
\end{tabular}
\end{table}

\paragraph{What if we allow small errors on both grids?}
Set $\delta$ to one correction per 1,000 requests in \eqref{rreq:gamma}. In 780 settings $\Delta\le\delta$, so the incumbent works on both grids. In the other 84, spanning 48 triples, \emph{every} eligible transition permits a loss of at least 11 in the same units. Thus even if every entry changes by up to half a unit, exact optimization still permits a loss of at least ten. All 84 have $c_*=0$.

In 83 settings a single update per setting suffices for the 11-unit bound, independent of both policy choices. The remaining setting needs two updates. No single update can force more than 7.254. In 58 settings we exhibit a common update forcing at least ten even with the three edit counts matched exactly. The policies here were optimized under caps.

On the recorded replacement itself, 27 of the 84 must lose at the initial durations, including six losing at least ten. In 11 settings every eligible transition gains. These statements compare all near-optima on both grids. \Cref{rrapp:near} gives the certificates and results for other tolerances.

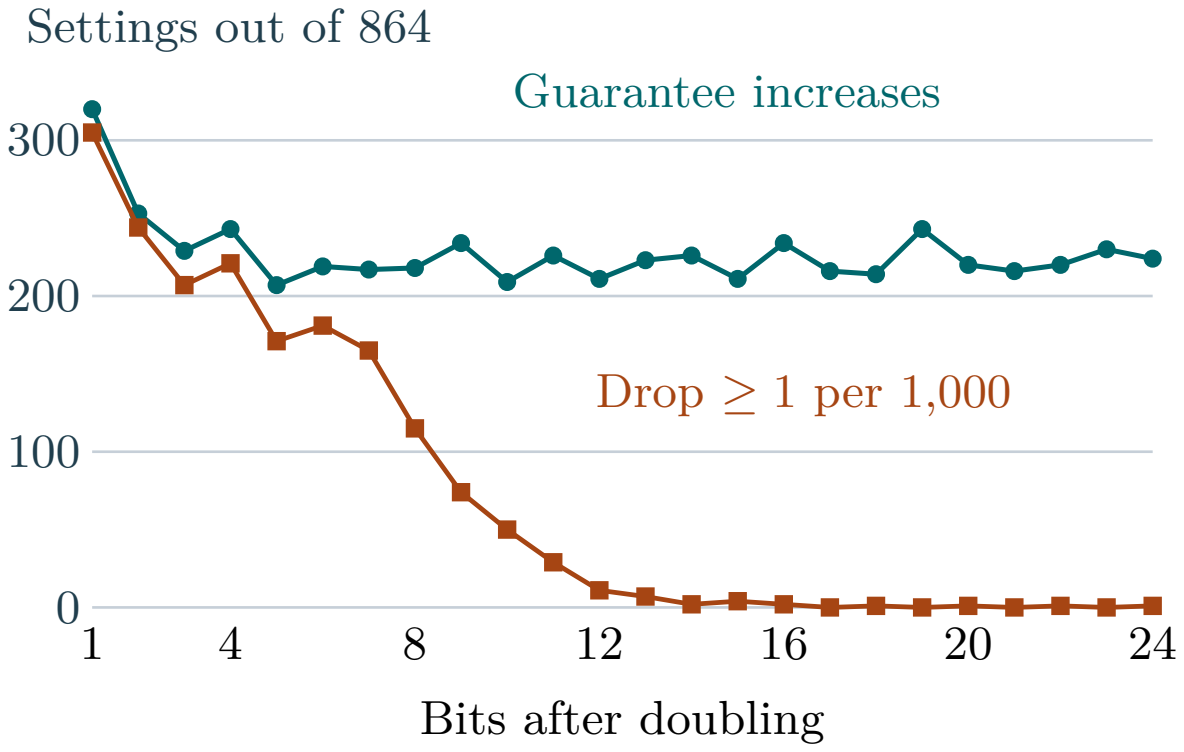
\begin{figure}[ht]
\centering
\begin{tikzpicture}[x=.305cm,y=.0103cm,font=\footnotesize]
\foreach \y in {0,100,200,300}{
  \draw[gridgray,line width=.5pt] (1,\y)--(24,\y);
  \node[anchor=east,text=ink,inner sep=2pt] at (1,\y){\y};
}
\foreach \x in {1,4,8,12,16,20,24}{
  \node[anchor=north,inner sep=2pt] at (\x,-6){\x};
}
\def\ga{(1,320)(2,253)(3,229)(4,243)(5,207)(6,219)(7,217)(8,218)(9,234)(10,209)(11,226)(12,211)(13,223)(14,226)(15,211)(16,234)(17,216)(18,214)(19,243)(20,220)(21,216)(22,220)(23,230)(24,224)}
\def\dr{(1,305)(2,244)(3,207)(4,221)(5,171)(6,181)(7,165)(8,115)(9,74)(10,50)(11,29)(12,11)(13,7)(14,2)(15,4)(16,2)(17,0)(18,1)(19,0)(20,1)(21,0)(22,1)(23,0)(24,1)}
\draw[teal,line width=.95pt] plot[mark=*,mark size=1.22pt] coordinates {\ga};
\draw[warm,line width=.9pt] plot[mark=square*,mark size=1.28pt] coordinates {\dr};
\node[anchor=west,inner sep=0pt,text=ink] at (-.45,371){Settings out of 864};
\node[anchor=west,text=teal,inner sep=0pt] at (10.1,332){Guarantee increases};
\node[anchor=west,text=warm,inner sep=0pt] at (11.9,136){Drop $\ge 1$ per 1,000};
\node[anchor=north] at (12.5,-47){Bits after doubling};
\end{tikzpicture}
\caption{Gains in guarantee persist at high precision. Large drops on a common update become rare. Each marker counts settings at that step.}
\label{rrfig:bits}
\end{figure}
\paragraph{Does high precision solve the problem?}
We scan through 24 bits (\cref{rrfig:bits}). Settings with $D\ge1$ fall from 115 at seven to eight bits to 50 at nine to ten, two at 15 to 16 and one at 23 to 24. Using \cref{rrth:poly} we can certify \emph{all} future levels. One fixed pair suffices for exact optimality from bit nine in 685 settings and from bit 17 in 863.

At nine to ten bits, the largest drop uses Qwen2.5-1.5B, SmolLM3 and Qwen2.5-3B with auxiliary grading. All four optimal transitions gain $0.0254$ in guarantee yet permit losses of at least $96.85$. The chosen transition loses $12.37$ on the recorded replacement. Its worst loss is unchanged under exact edit counts at evaluation. Planning on a continuous optimal pair costs $0.0143$ at nine bits, remains exact at ten and reduces $D$ to $0.218$. Across all settings this plan reduces mean $D$ from $0.551$ to $0.033$ at mean initial cost $0.0042$ (\cref{rrapp:deploy}). From nine bits onward the fixed pair bounds $D$ by $1000/(2B)<0.977$ on any routing table. Planning is more costly at low precision. From two bits to three, the mean drop falls from $8.059$ to $3.773$. The initial deficit averages $1.491$, almost five times the mean available gain. This plan requires choosing the pair before deployment.

\subsection{Transfer and digit classification}
\paragraph{Freeze before scoring.}
For the 210 original triples we fit one- and three-bit policies on a disjoint 2,048-question calibration table using only the historical grader and the full request set. We freeze thresholds and probabilities before replaying them. This is a retrospective analysis of archives used before. At evaluation we compute the worst case using the evaluation counts, and separately score the recorded replacement. At its own measured duration the replacement falls outside our fixed-clock model.

On the 4,096 questions the mean change from one to three bits is $+0.784$ in worst-case score and $-1.003$ on the replacement at its own duration, per 1,000 requests. On another 1,686 questions the corresponding changes are $+0.719$ and $-0.809$. All four medians are zero. The signs of all four means persist on omitting each model in turn. Even at the original clocks the recorded changes average $-1.083$ and $-0.844$. \Cref{rrapp:transfer} includes controls for ties, cutoffs and the objective.

\paragraph{Worst-class recall.}
We also choose mixtures of two among 21 nearest-neighbor classifiers on UCI Optical and Pen-Based Handwritten Digits \citep{optdigits,pendigits}. The ten scenarios are true digit classes. Each payoff is class recall \citep{diana}. Five validation folds and four training sizes give 40 overlapping designs. All choices were fixed before scoring the official test sets. From two bits to three, nine validation guarantees rise, and in all nine some class must lose recall even after optimizing over both sets of ties. Mean worst-class recall rises by 0.031 percentage points on validation and changes by $-0.0003$ points on test. Mean maximum same-class drops are 0.115 and 0.127 points. At seven to eight bits both drops average under 0.003 points. Of the nine validation improvements, four raise worst-class recall on test and five lower it. The magnitudes are small. All 40 validation tables have zero long-run price. \Cref{rrapp:digits} gives the complete design.
\section{Exact precision audits on the routing tables}\label[appendix]{rrapp:case}
\subsection{The four-phase example}
In the single positive-price signed setting, the draft is Qwen3-4B-Instruct-2507, the reviewer is Qwen2.5-7B-Instruct and the replacement is SmolLM3-3B. We use the full 4,096 questions and the Qwen3.5-9B grader. The counts are $k=152,\ell=90,b=660$. With at most two rules, the best pure or fair policy scores $-101/6$ and the continuous optimum scores $-587/36$. The best value outside the four continuously optimal pairs is $-49/3$, a gap of $1/36$. These values and all slopes use total corrections.

All four optimal pairs use confidence gates. Number rules from zero in the supplied full table with timers first, then gates. Three pairs use one of 4055, 4056 or 4061 with lighter rule 4042. Call this family $A$. The fourth uses 4042 with lighter rule 4081 and is called $B'$ to distinguish it from the slot count. Their scaled losses computed by \eqref{rreq:tent} are
\begin{center}
\begin{tabular}{lrrrrrrr}
\toprule
& Lighter mass & $a$ & $b$ & $m\equiv0$ & $m\equiv1$ & $m\equiv2$ & $m\equiv3$\\
\midrule
$A$ & $5/24$ & $10/3$ & $14/3$ & $10/9$ & $14/9$ & $10/9$ & $14/9$\\
$B'$ & $19/60$ & $35/3$ & $25/3$ & $7/9$ & $14/9$ & $28/9$ & $35/9$\\
\bottomrule
\end{tabular}
\end{center}
The columns are indexed modulo four and repeat for $m\ge3$. The smaller loss is always at most $14/9$, so at $B\ge64$ its unscaled value is strictly below $1/36$. No other pair can win. Family $A$ has three possibly distinct payoff vectors, each available at the same scaled loss. The minimum directed drop between continuous peaks from $A$ to $B'$ is $209/40$, and the reverse minimum is $323/60$, by \eqref{rreq:direct}. Thus no payoff class spans the two families. Every transition from residue three to zero eventually goes from $A$ to $B'$. Its drop has lower limit at least $(209/40)1000/4096=1.2756\ldots$ per 1,000. The price is the lesser of the worst premiums of the two families, $\min(1/3,7/3)=1/3$. In contrast to the drop, this is a coefficient to be divided by $B$.

In the fixes-only comparison, the four positive prices share one full table, with SmolLM3 draft, Qwen2.5-1.5B review and historical grading. The two peak shapes are $(p,a,b)=(11/30,25/3,35/3)$ and $(11/54,15,21)$. The joint recurrent period is 36. The largest premiums are $10/3$ and seven respectively. The directed drops between shapes are at least $88/27$ in both directions. The other 860 settings have price zero. These counts concern exact equality, so even a small change in the table can change the conclusion.

\subsection{Caps, exact counts and the endpoint baseline}
A row fixing a spoil benefits waiting and a row regressing from a correct review harms it. A strict change of endpoint leader is possible exactly when $-R<t<K$. This condition is necessary for an extra bit to help beyond one bit at support two. A direct baseline permits \emph{any} mixing probabilities on the two endpoints. Put $a=K-t,d=t+R$. If $a,d>0$, an immediate weight $p$ gives the smaller of $-ap$ and $-d(1-p)$, optimized at $p=d/(a+d)$. Otherwise an endpoint achieves zero. We compare the three-bit option also against the better of this continuous endpoint policy and the one-bit optimum on all pairs.

\begin{table}[ht]
\centering
\caption{Counts for each of two stress sets, separately optimized. Gains compare three bits to one at support two. Rates are corrections per 1,000 requests.}
\label{rrtab:controls}
\begin{tabular}{lrr}
\toprule
Quantity & Fixes only & Both directions\\
\midrule
Settings &864&864\\
Either endpoint can lead &243&467\\
Pure optimum even without support and grid limits &642&404\\
Continuous two-rule optimum better than one bit &218&458\\
Positive stability price &4&1\\
Three-bit gain strictly positive &162&356\\
Gain at least 0.1 &136&308\\
Gain at least one &64&174\\
Gain at least five &22&80\\
Gain at least one over both baselines &49&125\\
Unrestricted positive but one bit nonpositive &0&0\\
Mean gain &0.355&1.122\\
Median gain &0&0\\
\bottomrule
\end{tabular}
\end{table}

The 64 and 174 settings with gains of at least one represent 31 and 74 different triples. In each such case the unrestricted guarantee is negative. All 24 settings on the additional questions have no possible leader switch. These are descriptive tests on reused outcomes. Their units differ from the exhaustive budgets in \cref{rrapp:probe}.

\paragraph{Requiring exact counts.}
For \emph{evaluation} at a given pair $x,y$, replace $C_\Delta$ by the sum of the largest $k-\ell$ differences on $U$ and largest $\ell$ on $D_0$, and $L_\Delta$ by the sum of the largest $b$ reverse differences on $W$. Include negative terms when needed. These counts are feasible by construction. From two to three bits the mean drop becomes 6.560 and 192 settings still have a drop of at least one per 1,000. The recorded update is one such placement, so its loss never exceeds this bound. For \emph{optimization} under exact counts, the comparator term in \eqref{rreq:real} is constant. On each pair the order of exposures is fixed on each half, so both the most damaging fixes and the least beneficial new errors can be chosen identically throughout that half. The worst-case objective is then affine there and one bit suffices. This explains why the uncertainty about counts cannot be silently removed from the model.

\subsection{Wide grids, optimizer ties and finite arithmetic}
For each setting the lower index order is used by default, with the two lists concatenated. Within a grid, ties prefer the optimal policy from the previous grid, then lexicographically smaller $(i,j,w)$ where $i\le j$ and $w$ is the count on $i$. A pure choice repeats its own index and takes the whole count. The reverse analysis reverses only the lexicographic order. At two to three bits reversing it changes mean $D$ from 8.059 to 7.932, and the mean recorded change at original clocks from $-0.448$ to $-0.438$. Retaining the old support and optimizing probabilities gives a mean drop of 0.009 and a mean guarantee increase of $0.00050$ under the default ordering. Restricting the coarse policy to a planned finer pair instead costs 1.115 on the coarse level and yields mean $D$ of 3.962.

We use the direct breakpoint principle of \cref{rrapp:peaks} for widths above three bits. Once a three-bit optimizer is known, a new strictly higher value can come only from a strict crossing above the three-bit score. At each such crossing, check the neighboring counts separately at each width. An even count is reproducible at the preceding width, so it may be skipped when testing for strict improvement and kept when enumerating ties. A constant interval or a boundary optimum has an equally good pure or fair policy. The optional branch pruning uses the three-bit score as a lower bound, never a value from a finer grid.

For high-width tie checks we start with transitions whose chosen drop reaches one per 1,000. We enumerate \emph{all} optimal old and new pairs when both values strictly exceed the three-bit optimum. For any unexamined case we claim no certificate. The scan over destination widths 5--24 checks 1,500,543 pairs of policies on 651 transitions. A transition refers to one setting and one change in width.
\begin{center}
\begin{tabular}{rrrrrr}
\toprule
New bits & Gains & $D\ge1$ & Examined & All ties $D\ge1$ & Max $D$\\
\midrule
8&218&115&105&96&45.283\\
9&234&74&73&65&48.884\\
10&209&50&50&39&96.850\\
12&211&11&11&10&25.071\\
16&234&2&2&2&7.948\\
20&220&1&1&1&1.276\\
24&224&1&1&1&1.276\\
\bottomrule
\end{tabular}
\end{center}
The table reports selected widths and \cref{rrfig:bits} shows the entire sequence. At nine to ten bits, the extremal table uses indices $(1,6933)$ with 38 of 512 slots on the first, then $(1,7396)$ with 143 of 1,024 there. The resulting guarantee gain is $625/24576$ per 1,000. We selected this case by its maximum adverse drop. Its realized score is illustrative. Across all 864 settings at this step, the recorded mean change is $+0.0045$ per 1,000 at fixed clocks and $-0.0021$ at the replacement's own duration.

\paragraph{Unrestricted-value certificates.}
For both edit types the supplement contains a primal probability vector and dual weights for each reported unrestricted comparison, with the fixes-only waiting cases handled by the exact catalogue in \cref{rrapp:probe}. To see the dual bound, weight the two comparisons in \eqref{rreq:value} by $\alpha,1-\alpha$. On error cells use nonnegative fractional counts $y_i$ bounded by $\alpha$ times cell multiplicity and satisfying the two caps scaled by $\alpha$. On correct cells use counts bounded by $(1-\alpha)$ times multiplicity and satisfying the scaled regression cap. The greedy rank argument also optimizes over fractional counts. Thus for a pure decision $j$ with draft indicators $A_{ji}$ the following maximum upper bounds any lottery's worst-case score,
\[
 \max_j\Big\{s_j-(1-\alpha)t
             -\sum_{i\in E}y_i A_{ji}
             -\sum_{i\in W}y_i(1-A_{ji})\Big\}.
\]
This follows by fixing these fractional charges before maximizing over the lottery. Certificates give integer numerators and common denominators, with equality to the directly evaluated primal score. Correct or late rows play distinct roles. Late deadlines contribute only through the initial score vector and $t$.

\paragraph{Independent calculations.}
Two implementations agree on the continuous pair values and the full lists of strict maximizing peaks for all 1,728 settings, including all ties above the fair-or-pure value. One scans pairs directly and the other uses interval events. Separately, 450 small generated tables with four cap choices each give 40,063 joint edits. Enumerating their payoff lines verifies the continuous calculation. Enumeration of 1,283,684 weighted candidates checks 16,200 finite optima, including odd and non-power-of-two grids. For the improvement floor, enumeration of 375,908 candidates at the fine levels checks 54,000 combinations of floors and tie orders, and 10,800 optimal-incumbent radii. The two floor backends also agree on the recorded settings. These tests check computations on specified inputs, not the completeness of the scenario model.

\clearpage
\subsection{A pair chosen before deployment}\label[appendix]{rrapp:deploy}
The following calculation uses the same table for planning and scoring. It addresses how a service could choose its initial policy if later changes in precision are anticipated. It cannot revise a policy after it has already been deployed.

\paragraph{How early can one commit?}
For each setting we compute the least $h\ge1$ at which a fixed pair permits exact optima on \emph{every} grid from $2^h$ onward. A singleton also qualifies. The test is existential over pairs and requires an entire path. We first apply \eqref{rreq:poly} at price zero and then compare the finite prefix in \cref{rrapp:permanent} to the global grid optima. The data-specific cutoffs using the second-best continuous values are at most 19 for fixes alone and 20 for signed edits. These certify all later levels without extrapolating the observed trend. A pair which merely ties at one step need not work forever.

\begin{center}
\begin{tabular}{lrrrrrrrrrr}
\toprule
Starting bit &1&2&3&4&8&9&10&12&17&18\\
\midrule
Fixes only &661&665&669&679&778&805&834&851&859&860\\
Both directions &432&439&451&471&615&685&754&831&863&863\\
\bottomrule
\end{tabular}
\end{center}
Each entry counts settings out of 864 for which the start is possible by the indicated bit. The last column includes every setting with $c_*=0$. The five exceptions across both audits all admit a fixed pair at the positive price $c_*$ from bit one. In the signed setting with the latest finite start, the first feasible bit is 17. This setting uses Phi-4-mini, SmolLM3 and Qwen2.5-1.5B on all 4,096 questions with historical grading. At bit 16 the cost of the indicated permanent pair is only $5/32768$ of one total correction. The number of bits for \emph{exact} optimality can overstate the practical importance of a switch.

\paragraph{Costs and benefits of planning.}
If a one-bit policy already maximizes the continuous guarantee, keep that optimizer forever. Otherwise choose a pair minimizing the maximum in \eqref{rreq:poly}. On ties prefer the lexicographically first sorted index pair. Optimize its probabilities separately at each grid, keeping the closest weight to the previous one on ties, then the lowest index tuple. The pair is selected without using the recorded placement of edits. On a fixed pair, the drop is the absolute change in mixing weight times the directed drop from the rule losing weight to the rule gaining it. This follows by linearity on every update. It avoids a new optimization over updates at each precision.

On any such pair \eqref{rreq:round} bounds the shortfall from $V_B$ by $(K+R)/(4B)$. Its adjacent-grid drop is at most $N/(2B)$. Since $K+R\le N$, from nine bits onward the shortfall is below 0.489 and the drop below 0.977 per 1,000, on \emph{any} routing table in this model. At low precision the cost can be appreciable. The following results use all 864 signed settings. Each row starts at $m$ bits and adds one. The first column of numbers uses the default global grid optima. The next four use the fixed pair, with the deficit measured on the initial grid. Units are corrections per 1,000 requests.

\begin{center}
\begin{tabular}{rrrrrr}
\toprule
$m$ & Mean $D$, global & Mean $D$, fixed & Max $D$, fixed & Mean deficit & Max deficit\\
\midrule
2 &8.059142&3.773279&55.100997&1.491152&17.252196\\
3 &5.617716&2.062875&38.801476&0.738472&9.602865\\
4 &2.731060&1.122134&18.010100&0.392672&3.962923\\
8 &0.543611&0.072049&1.082261&0.013963&0.274467\\
9 &0.550973&0.033285&0.606273&0.004204&0.143210\\
10 &0.277468&0.017689&0.303137&0.001075&0.039241\\
12 &0.064823&0.004414&0.072151&0.000096&0.006612\\
\bottomrule
\end{tabular}
\end{center}

In the largest nine-to-ten-bit example (one optimal coarse policy and four fine choices), the realized $D$ for the default choice remains attainable even if the update must use all three observed counts exactly. The two default policies are $(1,6933,38)$ at 512 slots and $(1,7396,143)$ at 1,024 slots, with the count on the first rule. Choosing $(1,7396,71)$ initially and keeping the same final policy costs $15/256$ and changes $D$ to $2743/3072$, both in total corrections. Multiply by $1000/4096$ for the numbers in the main paper. The results in this section are conditional planning comparisons. Applying a rule to different questions raises an additional estimation issue.
\section{Do losses survive joint optimization and perturbations?}\label[appendix]{rrapp:near}

\subsection{Two quantifiers and an exact search}
For a common allowance $\delta$, let $X,Y$ be as in \eqref{rreq:gamma}. We also consider a fine policy required to achieve any strict gain over an exact coarse optimum. Let $d_\omega(x,y)=G_\omega(x)-G_\omega(y)$. Two distinct questions are captured by
\[
  W=\max_\omega\left[\min_{(x,y)\in X\times Y}d_\omega(x,y)\right]_+,
  \qquad
  \Gamma=\min_{(x,y)\in X\times Y}\max_\omega [d_\omega(x,y)]_+ .
\]
Always $W\le\Gamma$. A single update proving $W\ge h$ works without knowing which two policies are compared. To prove $\Gamma\ge h$ it suffices to cover $X\times Y$ by subsets and exhibit an update for each subset. The minimum of these certified losses is a lower bound. Neither statement concerns the probability of observing the updates.

\paragraph{Computing the minimum.}
Use a common denominator of eight slots. A four-slot policy has even counts. For each required minimum, collect the eligible policies using the interval events in \cref{rrapp:sweep}. To list policies, descend to every leaf that passes the floor. Prune a node only if the maximum of one of the two comparisons is too low, or if every pair there duplicates an ordering already considered. Include pure policies separately.

For each product $L\times R$ under examination, choose a pair $(x,y)$ and compute an update attaining the largest signed difference by \eqref{rreq:direct}. If the difference is nonpositive the answer is zero. Otherwise update the best known upper bound $b_0$ to the smaller of its current value and this difference. Evaluate $g(z)=G_\omega(z)$ for every candidate at that same update. If $\min_L g-\max_R g\ge b_0$, discard the product. Otherwise one can first repeat this step with a minimizer on the left and a maximizer on the right.

For the last examined pair choose $h\in[g(y)+b_0,g(x)]$. Discard
\[
       \{z\in L:g(z)\ge h\}\times\{z'\in R:g(z')\le h-b_0\}.
\]
Every discarded pair has drop at least $b_0$, and the examined pair is discarded. The remaining product difference splits into at most two disjoint rectangles. Recurse on them, dropping any rows or columns already excluded by the opposite extreme. This terminates by finiteness and returns the exact minimum. Enumeration can have a large worst case. No subquadratic claim is made for the joint search. The sweep bound in \cref{rrth:sweep} is for a fixed incumbent.

\paragraph{Separate bounds.}
For any reference $x_0\in X$, the minimum drop from $x_0$ to $Y$ upper bounds $\Gamma$. Subtracting $\max_{x\in X}D(x_0,x)$ and clipping below at zero gives a lower bound by \eqref{rreq:radius}. We compute both at each allowance. At zero, this lower bound certifies 191 settings with a drop of at least one and 177 with a drop above ten times the gain. The exact counts are 203 and 194. At allowance one the lower bound alone certifies 54 of 84. In total the exact search considered 1,310 distinct sets of floors, with 688,172,478,912 potential pair comparisons across these overlapping tasks. It evaluated 197,573 separating updates. We checked the zero-allowance minima also by directly evaluating the 628,599 combinations in the 229 settings with strict gain. On small generated games enumerating every update and policy pair verifies 341 joint queries.

\begin{table}[ht]
\centering
\caption{Two to three bits, signed edits. The first column is a common allowance in corrections per 1,000 requests, and $\Gamma$ is the minimum possible drop in those units. The final two counts are lower bounds after arbitrary payoff perturbations of size at most $\delta/2$, using the \emph{original} grids and scenario labels. Means include all 864 settings.}
\label{rrtab:near}
\begin{tabular}{rrrrrrrr}
\toprule
$\delta$ & $\Delta>\delta$ & $\Gamma>0$ & $\Gamma\ge1$ & $\Gamma\ge10$ & Mean $\Gamma$ & $\Gamma-\delta\ge1$ & $\Gamma-\delta\ge10$\\
\midrule
0    &229&229&203&133&7.791&203&133\\
0.05 &193&193&179&130&7.510&179&130\\
0.10 &164&163&155&121&7.023&152&121\\
0.25 &118&118&118&107&5.874&118&107\\
0.50 &95&95&95&94&4.842&95&93\\
1    &84&84&84&84&3.847&84&84\\
2    &52&52&52&52&1.900&52&52\\
\bottomrule
\end{tabular}
\end{table}

For every $\delta\ge\Delta$ the minimum is zero because the old optimum remains eligible. One cannot infer the cost of a larger tolerance by looking only at the fraction of large drops among settings with $\Delta>\delta$. The set of settings changes. If one instead keeps exact coarse optimality but requires only a strict improvement at the finer level, the mean minimum drop is 6.011 and 199 settings still have minimum at least one. With the original optimality constraints, the average recorded change among the 229 strict increases is, to three decimals, between $-1.981$ and $-1.402$ at initial clocks, over all tie choices. At replacement durations it lies between $-2.237$ and $-1.314$ to three decimals.

\subsection{Small certificates at allowance one}
The precision step and the one-unit allowance are descriptive choices made after inspecting the archive. \Cref{rrtab:near} gives a range of allowances to assess sensitivity. The 84 settings with $\Delta>1$ involve 48 triples on 63 panels. Historical grading contributes 27 full and 26 timely cases. Auxiliary grading contributes 12 full and 19 timely cases. We check all 2,217,490 coarse and 1,029,467 fine eligible policies, corresponding to 45,985,699,585 possible pairs within settings. Every one of these settings has zero asymptotic price. These tables come from the principal questions only. Their stress losses use the original durations.

To construct common updates we impose integer variables for the number of edits in each cell and the caps in \eqref{rreq:caps}. For each examined pair require $d_\omega(x,y)$ to exceed or equal the target. This is a linear constraint on the variables. Add a violating pair by minimizing the coarse score and maximizing the fine score separately at the proposed update, then solve again. This is a way to search for lower certificates. We draw no impossibility conclusion from a failed numerical search.

The supplement contains 101 feasible updates and a separate verifier. It reconstructs the two grid levels by scanning every pair with the direct rank half-segments. For a given candidate update it adds its signed changes to the initial rule scores and checks the two extreme scores separately. The endpoint comparator cancels. Thus all bounds below can be verified without the joint search or a numerical solver. In 83 settings one update works for a loss of at least 11 for every pair. A feasible update attaining at least seven is supplied for all 84. With all three edit counts matched exactly at evaluation, the certificates give common losses of at least one, ten and 11 in at least 71, 58 and 56 settings, respectively. These last counts are lower bounds on the number of settings with such a certificate.

\paragraph{An exact separation between the two questions.}
The exception at 11 uses all 4,096 questions, historical grading, a Qwen2.5-1.5B draft, Qwen2.5-7B initial review and SmolLM3 replacement. The caps are $(183,79,919)$. Express every score in units of $1/24$ of one total correction, since there are eight slots and three ticks per correction. The two optima are $-3656$ and $-3282$ in these units. An allowance of one per 1,000 permits an integer deficit at most 98. There are 19,849 coarse and 44,647 fine choices. A partition of the coarse choices by whether the first index is below 6,000 gives two explicit updates, each certifying more than 11 per 1,000 against every eligible fine choice on its part. The partition split is a computational convenience, with no operational interpretation.

To bound a \emph{single} update, denote a policy by $(i,j,w)$ with $w$ of the eight slots assigned to index $i$ and the others to $j$, using zero-based indices. Consider the following distribution on eligible transitions. Each listed score on the left is $-3754$ and each on the right $-3380$ in worst case.
\begin{center}
\begin{tabular}{rrrc}
\toprule
Weight & Coarse & Fine & Initial difference modulo 3\\
\midrule
$1/14$ & $(4632,7860,2)$ & $(4377,7503,1)$ & 2\\
$6/14$ & $(7502,7509,6)$ & $(4377,7501,1)$ & 1\\
$6/14$ & $(4632,7860,2)$ & $(4345,7565,1)$ & 2\\
$1/14$ & $(7501,7509,6)$ & $(4377,7503,1)$ & 1\\
\bottomrule
\end{tabular}
\end{center}
The weighted signed loss before edits is $2754/14$. Sorting the weighted exposure differences and filling the allowed caps by the rank rule gives largest possible weighted loss $9996/14=714$. Every edit changes each difference by an integer multiple of three. Thus none of the four differences can equal 714. If all four were at least 714 they would all be at least 715, contradicting the upper bound. Hence $W\le713$. A supplied common update attains 713. In corrections per 1,000, $W=713000/(24\cdot4096)=7.2530\ldots$ while the joint search gives $\Gamma=2195000/(24\cdot4096)\simeq22.3287$ rounded to four decimal places. This proves that at least two updates are needed for the 11-unit certificate.

\paragraph{Observed placements.}
For each of the 84 settings, maximizing the recorded change over both eligible sets still gives a strict decrease in 27 cases at the original durations. In 23 it is at least one unit and in six at least ten. At the replacement's own durations these counts are 28, 24 and seven. Minimizing the recorded change instead gives a strict increase in 11 and ten cases respectively. The ranges of the mean observed changes over all choices are $[-11.570,+3.491]$ and $[-12.125,+3.894]$ to three decimals. An outcome-dependent choice uses hindsight. The extreme values quantify sensitivity to selection and do not describe the performance of a proposed selection procedure.
\section{Fitting a policy on different questions}\label[appendix]{rrapp:transfer}
\paragraph{Design.}
The in-table exercise in \cref{rrapp:case} optimizes and evaluates on the same requests. We separately fit policies for all $7\cdot6\cdot5=210$ ordered triples on a disjoint archive of 2,048 questions with the historical grader, all requests and both edit directions. The available information includes pilot outcomes of the replacement. The three caps in \eqref{rreq:caps} are the corresponding pilot counts of corrected reviews, corrected spoils and newly incorrect reviews, keeping the initial review duration. The primary comparison uses the same two-rule cap at one and at three bits. Of the 210 fits, 97 have a strict improvement on the calibration table. The mean calibration improvement including ties is 1.287 corrections per 1,000 questions.

For each draft and reviewer, sort the distinct positive triggers $\min(e_i,d_i)$ and the distinct draft confidences on timely drafts separately. An interior timer takes the lower boundary value of a gap between triggers and an interior gate takes the upper boundary of a confidence gap. Timer endpoints are zero and infinity, and gate endpoints are minus and plus infinity. These choices give the intended behavior even at ties. Also consider midpoints of the internal gaps. We transfer each selected pair with its probabilities and actual cutoffs, without recomputing ranks on new questions.

The evaluation sets are the 4,096 principal questions and 1,686 other questions in three archive shards of sizes 599, 562 and 525. These are disjoint from each other and calibration by question identifier. The later measurements use MLX 0.32.4, MLX-LM 0.32.2 and Transformers 5.27.1. We pool the three shards by adding the score vectors, counts and cell frequencies \emph{before} computing the minima, allowing edits to move across the shards. Evaluation of each policy includes
\begin{enumerate}
 \item the minimum under the \emph{evaluation} caps at initial durations,
 \item the score for the recorded changes of labels at initial durations,
 \item the score for the recorded replacement at its own measured durations, recomputing which timers expire and which reviews are timely.
\end{enumerate}
Each uses its own better endpoint as the comparator. The first score audits sensitivity given the new counts. The second is one feasible member of this uncertainty set. The third need not be. None is a prospective lower bound on unknown future requests. The question archives had already been used in earlier analyses. Fits here are deterministic functions of the calibration records alone, but our study design could be influenced by earlier observations.

\begin{table}[ht]
\centering
\caption{Frozen policies, three bits minus one. Each row contains 210 paired differences. Mean and trimmed mean use corrections per 1,000 questions. Trimming drops 21 values from each tail separately by row. Every median is zero.}
\label{rrtab:frozen}
\begin{tabular}{llrrrrr}
\toprule
Questions & Score & Mean & Higher & Lower & Equal & Trimmed mean\\
\midrule
4,096 & Minimum & $+0.784$&57&40&113& $+0.351$\\
      & Recorded, initial times & $-1.083$&38&59&113& $-0.320$\\
      & Recorded, own times & $-1.003$&40&57&113& $-0.310$\\
1,686 & Minimum & $+0.719$&61&35&114& $+0.449$\\
      & Recorded, initial times & $-0.844$&41&53&116& $-0.281$\\
      & Recorded, own times & $-0.809$&40&53&117& $-0.278$\\
\bottomrule
\end{tabular}
\end{table}

\paragraph{Sensitivity.}
With midpoint cutoffs the mean changes in minimum and own-time scores are $(+0.793,-1.003)$ and $(+0.720,-0.812)$ on the two sets. With the reverse tie order and original cutoffs they are $(+0.802,-1.218)$ and $(+0.750,-0.907)$. Removing each model from all three roles in turn gives minimum-score changes in $[0.229,1.471]$ and $[0.042,1.078]$, respectively, and own-time changes in $[-1.426,-0.607]$ and $[-1.235,-0.204]$, rounded outwards. On the separate later shards the same changes are $(+1.153,-0.864)$, $(+0.722,-0.739)$ and $(+0.495,-0.822)$. Fitting with the regression cap set to zero and evaluating with both directions restores neither a consistent sign for the change in minimum ($-0.016,+0.266$) nor positive average changes in own-time score ($-0.282,-0.199$).

\paragraph{Changing the objective.}
As an exploratory control after observing the sign reversal, let $P$ denote the calibration score on pilot labels at the initial durations. For a fixed weight $\alpha$, maximize $(1-\alpha)F+\alpha P$. The pilot term is affine, so one can add its pure values to both comparisons after scaling. At $\alpha=1$ retain the first pure maximizer. This control uses the placements in addition to the counts. We report all weights, without choosing one by evaluation. For scale, the unweighted one-bit policy scores $(-30.673,-3.778)$ on the first evaluation set and $(-35.332,-8.461)$ on the second, in minimum and own-time scores. A pure policy optimized for the unweighted minimum scores $(-33.019,+1.587)$ and $(-38.907,-3.787)$. These absolute scores help distinguish a reduction in worst-case regret from a positive advantage over both endpoints.

\begin{center}
\begin{tabular}{rrrrrrr}
\toprule
&\multicolumn{2}{c}{Calibration} & \multicolumn{2}{c}{4,096 questions}&\multicolumn{2}{c}{1,686 questions}\\
$\alpha$ & Minimum & Pilot & Minimum & Own times & Minimum & Own times\\
\midrule
0 & $-26.751$ & $-4.975$ & $-29.889$ & $-4.781$ & $-34.613$ & $-9.270$\\
0.25 & $-27.434$ & $-0.307$ & $-30.637$ & $-0.745$ & $-36.152$ & $-5.836$\\
0.50 & $-31.062$ & $+5.581$ & $-33.894$ & $+4.485$ & $-40.993$ & $-0.567$\\
0.75 & $-39.108$ & $+10.285$ & $-41.250$ & $+8.905$ & $-48.803$ & $+3.594$\\
1 & $-57.494$ & $+12.583$ & $-59.613$ & $+1.625$ & $-65.038$ & $-0.786$\\
\bottomrule
\end{tabular}
\end{center}
Entries are mean scores at three bits in the same units as \cref{rrtab:frozen}. Assigning weight to the pilot has a much larger effect on these means than changing the grid. The comparison illustrates how strongly a conclusion about realized performance depends on the chosen objective.
\section{A classification check without a routing model}\label[appendix]{rrapp:digits}
\paragraph{Task and order of evaluation.}
Take the UCI Optical Recognition of Handwritten Digits and Pen-Based Recognition of Handwritten Digits datasets \citep{optdigits,pendigits}. They have 3,823 and 7,494 training examples, and 1,797 and 3,498 test examples, respectively. We use the original train/test files. The ten scenarios are the true digit classes. A policy chooses its classifier without observing the label. A pure payoff is the fraction of correctly classified examples in that class, and the minimum of these ten fractions is the guarantee on that table. The real-valued mixing probabilities refer to expected recall.

The design, validation policy fits and file digests were recorded locally before computing scores on the official test sets. This is an internal order of operations, without external registration. We used no test-set fitting. The supplement includes the saved policy table and a script that reconstructs it using validation inputs alone. A second script can reconstruct the counts from the official archives. We used Python 3.14.3, NumPy 2.4.4 and SciPy 1.17.1 for this step. An independent C++ implementation using integer distances, separate fold construction and partial sorting reproduces all 16,800 class-specific success counts. The counts are derived from the two UCI datasets, both distributed under \href{https://creativecommons.org/licenses/by/4.0/}{CC BY 4.0}.

\paragraph{Training subsets and decisions.}
Within each digit order the rows of the training file by the SHA-256 digest of the ASCII string consisting of \texttt{optdigits} or \texttt{pendigits}, a slash and the zero-based file row number in decimal. Use positions modulo five, starting at zero, to form five validation folds. For each fold and each $d\in\{8,4,2,1\}$ take the first $\lfloor n/d\rfloor$ of the $n$ remaining examples of each digit in that order. Fit on this subset only. The 20 designs within a dataset reuse examples and share an official test set. We weight the 40 designs equally, with no claim of independent replications.

The 21 classifiers are nearest-neighbor rules in metric-major order, using squared Euclidean, Manhattan and Chebyshev distances on raw integer features. In each metric use $1,3,5,9,15,25,41$ neighbors in that order. Break distance ties by lower original file row and vote ties by smaller digit. Neither the training subset nor the classifiers change with the precision. Recall fractions use class totals as denominators, with integer comparisons after clearing those denominators.

\paragraph{Optimization.}
Enumerate all one- and two-rule policies for zero through eight bits. Keep an optimizer on doubling when possible and otherwise use the index convention in \cref{rrapp:case}. A half-gain control minimizes the drop from that same coarse policy subject to obtaining at least half its available validation improvement. Ties favor a higher minimum and then the smaller index tuple. If no gain is available keep the incumbent. A fixed-pair control picks one continuous optimum by lexicographic order of indices and weight on the first index, using pure decisions and intersections of scenario lines. On that pair it optimizes each grid and prefers the nearest previous weight on ties, then index order. The fixed-pair control compares its \emph{own} policies at the two levels.

\begin{table}[ht]
\centering
\caption{Classification in percentage points. For each step, $\Delta$ is the mean change in worst-class recall, and $D$ the mean largest positive loss on the same class. Signs count changes in worst-class recall. The forced count minimizes validation $D$ over all pairs of tied optima and counts strictly positive minima.}
\label{rrtab:uci}
\begin{tabular}{llrrrrrrr}
\toprule
 & & \multicolumn{4}{c}{Validation} & \multicolumn{3}{c}{Test}\\
Bits & Data & Up & Forced & $\Delta$ & $D$ & Up/down/tie & $\Delta$ & $D$\\
\midrule
$2\to3$ & Optical &5&5&0.0522&0.2051&1/4/15&$-0.0095$&0.2222\\
 & Pen &4&4&0.0098&0.0248&3/1/16&$+0.0089$&0.0315\\
 & Both &9&9&0.0310&0.1149&4/5/31&$-0.0003$&0.1269\\
$7\to8$ & Optical &4&4&0.0012&0.0054&2/2/16&$-0.0036$&0.0053\\
 & Pen &1&1&0.0001&0.0003&0/1/19&$-0.0003$&0.0003\\
 & Both &5&5&0.0006&0.0028&2/3/35&$-0.0019$&0.0028\\
\bottomrule
\end{tabular}
\end{table}

\paragraph{Interpretation.}
At two to three bits even the most favorable tie choices leave a mean validation drop of 0.1090 points, with one design above a point. These choices minimize validation loss separately for each transition. They need not give a single consistent sequence. On test the half-gain control has the same mean gain and drop as the unconstrained choice to four decimals at both steps in \cref{rrtab:uci}. The fixed-pair control has test changes $-0.0385$ and $-0.0011$ and drops 0.1268 and 0.0020 respectively. The supplement reports every intermediate step. These results give little evidence of a substantial average effect at high precision.

We also compute the exact stability price on each validation table. The continuous enumeration finds a dyadic maximizing candidate on 28 tables and a nontrivial maximizing interval on one further table. Of the remainder, four have one optimal payoff vector and seven have several. Applying the recurrent residue test of \cref{rrapp:hard} gives price zero on all 40. Thus this experiment illustrates finite changes even where exact stable refinement is possible in the limit.
\section{What the pure-optimal percentage measures}\label[appendix]{rrapp:probe}
This appendix explains the initial fixes-only diagnostic. It separates the number of distinct rules needed from the bit width needed to use two rules. Set $b=0$, write $d=|D_0|$, $u=|U|$ and take the following stress set when both are positive,
\[
      0\le\ell<d,\qquad 1\le k-\ell\le u,\qquad k,\ell\in\Z .
\]
The number of budgets contributed by a panel is $du$. All scenarios and menus otherwise stay fixed. Write $P(k,\ell)$ for the best pure guarantee and $Q(k,\ell)$ for the best guarantee in any fixed compact policy family including all pure rules. The family can impose a support or grid bound. Let $u_j,d_j$ count the errors of the two types on which pure rule $j$ takes the draft. Put $\tau=\max(0,t)$.

\subsection{Finding a decision change directly}
\begin{proposition}\label[proposition]{rrprop:threshold}
For any score level $h$, at most one evaluation of $Q$ determines whether $P\le h<Q$ for some budget. When feasible, the same probe maximizes $Q$ subject to $P\le h$.
\end{proposition}
\begin{proof}
The pure value is the largest of $s_j-\max\{\tau,\min(k,u_j+\ell,u_j+d_j)\}$. For each $j$ with $s_j>h+\tau$ require $v_j=\lceil s_j-h\rceil$ hits. If $u_j+d_j<v_j$ for any such $j$, the requirement is impossible. Otherwise put $K_0=\max(\{0\}\cup\{v_j\})$ and $L_0=\max(\{0\}\cup\{v_j-u_j\})$ over just these rules. We require exactly $k\ge K_0,\ell\ge L_0$ within the stress set. Its coordinatewise least possible solution is
\[
         \ell_*=\max(L_0,K_0-u),\qquad k_*=\max(K_0,\ell_*+1).
\]
It is feasible unless $\ell_*\ge d$, in which case there is no solution. Enlarging either cap can only reduce $Q$.
\end{proof}

\begin{proposition}\label[proposition]{rrprop:three}
For $t\le0$, at most three evaluations of $Q$ suffice to find the largest gap $Q-P$. One suffices if all $s_j$ are integers.
\end{proposition}
\begin{proof}
Let $A=\max s_j$, $M=\max(s_j-u_j)$ and $C_0=\max(s_j-u_j-d_j)$. Then $P=\max(A-k,M-\ell,C_0)$. Its minimum $p_0$ is at $(u+d-1,d-1)$. For each $v\in\{A,M,C_0\}$ use the preceding least budget at level $h_v=p_0+\{v-p_0\}$, with braces denoting the fractional part.

For any budget $(k,\ell)$ some $v$ gives $P=h_v+n$ with $n$ a nonnegative integer. The least budget $(k',\ell')$ at $h_v$ satisfies $k'\le k+n,\ell'\le\ell+n$. Indeed, impose the two lower bounds $\lceil A-h_v\rceil,\lceil M-h_v\rceil$ in the formula above. They are at most $k+n,\ell+n$, and $1\le k-\ell\le u$. The constant $C_0$ cannot obstruct feasibility. Removing at most $n$ fixes makes any update at the new caps feasible at the old caps. Remove excess group fixes first and then excess total fixes, so the removals count towards both constraints. Any one removal costs at most one correction, hence $Q(k',\ell')\ge Q(k,\ell)-n$. Since $P(k',\ell')\le P(k,\ell)-n$, the gap is at least as large. Integer scores give the same level in all three probes.
\end{proof}

\subsection{How we certify all budgets without a support or slot limit}
Here $t\le0$. We include the verification argument because computing the pure percentage requires an upper bound over \emph{all} mixtures, whereas the main paper focuses on pairs. On fixes-only panels we can transfer a rule's mass to a later rule in the same list with at least its initial score. This weakly decreases every error exposure. Keep strict score records scanning from the end of each list. This reduction need not preserve scores on correct rows and is not used for signed optimization.

Extend $C$ to unnormalized nonnegative weights $w$ by homogeneity. With $z_i=\ind_{\{i\in D_0\}}$ its rank representation gives
\[
 C(w)=\min_{\alpha,\beta\ge0}\Big[
 k\alpha+\ell\beta+\sum_{i\in E}(a_i(w)-\alpha-z_i\beta)_+\Big].
\]
Indeed greedy filling is optimal also for fractional hits, and these are the two cap prices in the linear programming dual. The score of a normalized rule mixture is $s^\top w-C(w)$.

\paragraph{Which subsets suffice.}
Let $X_i$ be the cumulative weights of timers through $i$ and $Y_j$ equal $\alpha$ minus the cumulative weights of gates through $j$. Thus $X_0=0$, $Y_0=\alpha$, $X$ is nondecreasing and $Y$ is nonincreasing. Each hinge has the form $(X_i-Y_j-z\beta)_+$. Fix its weak sign at a maximizing mixture and minimizing prices, for every hinge. This gives a polyhedral cone with a linear certified score. In the original coordinates $w,\alpha,\beta$ the cone lies in the nonnegative orthant, hence is pointed. Write the optimizer as a nonnegative combination of extreme rays. Rays with no mass have nonpositive score, so at least one positive-mass ray has certified score per unit mass at least the optimum. Conversely every priced ray gives a lower bound on the actual score of its normalized weights. These bounds must agree at an optimal ray. A zero weight stays zero on each contributing ray.

At $\beta=0$ the only comparisons between potentials are weak order inequalities, including those to zero. Decompose the potentials into nonnegative multiples of steps $\ind_{\{x\ge v\}}-\ind_{\{0\ge v\}}$ between consecutive distinct levels. These steps preserve every sign. Each has at most one nonzero unit increment per list. If both occur then $0<v\le\alpha$, giving step price one. The candidates are priced singletons with $\alpha=0$ or one and cross-list pairs with $\alpha=1$.

At $\beta>0$ scale an extreme ray to $\beta=1$. It is a vertex of this slice. Draw an edge for each tight difference constraint, including list orders, $\alpha\ge0$ and hinge signs. Every potential is connected to the anchored zero, since otherwise a disconnected component could be shifted slightly in either direction. All potentials are thus integers. Across each integer threshold $v$ above their minimum and at most their maximum, some tight edge connects the two sides. It must have $X_i=v,Y_j=v-1$ because all other tight differences are zero. It follows that the minimum is at least $-1$, the maximum at most $\alpha+1$, and neither list skips an internal level. Thus each positive rule weight equals one. For $a=\alpha$ the candidate selects $a+p$ timers and $a+q$ gates with $p,q\in\{0,1\}$. The argument also works on a fixed submenu. In particular, an optimum with at most $r$ rules is obtained by a uniform subset of at most $r$ members in this fixes-only regime.

\paragraph{Numerical certificates.}
For a subset $S$ of the latter shape, let $\nu_i(S)$ be the number of its rules taking the draft on error cell $i$ with multiplicity $m_i$. Its certified total score is
\[
 I(S)-ka-\ell,\qquad I(S)=\sum_{j\in S}s_j-\sum_i m_i(\nu_i(S)-a-z_i)_+ .
\]
Write $A_{ji}$ for the hit indicators. For any $0\le y_i\le m_i$, an upper bound on the best intercept of this shape is
\[
       \sum_i(a+z_i)y_i+
       \operatorname{Top}_{a+p}((s-Ay)_{\rm timers})+
       \operatorname{Top}_{a+q}((s-Ay)_{\rm gates}),
\]
where $\operatorname{Top}_h$ sums the $h$ largest entries. This follows by replacing a hinge by a linear lower bound on its charge. The released sets and prices give matching lower and upper bounds on each table, using three integer ticks per correction. No claim of universal tightness of this relaxation is needed. Zero-surcharge candidates are checked directly. Divide the best priced total of each shape by its length and take the maximum, including the singletons. The scan therefore uses only certified lines and rational comparisons. For $t>0$ the sign probes instead use the primal and dual checks of \cref{rrapp:case}.

\subsection{Denominators and outcomes}
On the 92 panels with $t\le0$, the exhaustive scan has 15,306,600 budgets. Exactly 67,596 require mixing for optimality on 35 panels, leaving 15,239,004 pure optima in the sense of existence. The equal-panel mean fraction requiring mixing is 0.190\%, smaller than the pooled 0.442\%. A positive guarantee is possible at 5,501,539 budgets. Of those, 5,468,502 admit a positive pure rule. The remaining 33,037 require mixing to win, distributed across 28 panels. At most two, four and eight distinct rules permit a positive score at 5,500,030, 5,501,537 and 5,501,539 budgets, respectively. These are \emph{support} counts. A uniform three-rule policy, for example, has no exact finite fair-bit implementation.

The three-level test reduces the maximum-gap calculation to 131 distinct probes across these 92 panels and agrees with exhaustive enumeration. For the zero-level test, 67 of 92 panels have a budget with $P\le0$ and 28 admit $P\le0<Q$. Among the 88 panels with $t>0$ the corresponding counts are 84 and 63. These are existence tests under hypothetical caps. They carry no information about how often a given budget occurs in service.

\end{document}